\pdfoutput=1
\documentclass[aps,prb,reprint,amsmath,amssymb]{revtex4-2}
\usepackage{xr-hyper}
\usepackage{amsthm,mathtools}
\usepackage[T1]{fontenc}
\usepackage{lmodern}
\ifdefined\pdfgentounicode
  \input{glyphtounicode}
  \InputIfFileExists{glyphtounicode-cmr.tex}{}{}
\fi
\usepackage{xcolor}
\usepackage{enumitem}
\usepackage{booktabs}
\usepackage{array}
\usepackage{tikz}
\usepackage{pgfplots}
\usepackage{pgfplotstable}
\pgfplotsset{compat=1.17}
\usepgfplotslibrary{groupplots}
\usepackage[hidelinks,pdfusetitle]{hyperref}
\definecolor{sA}{HTML}{2A78D6}
\definecolor{sB}{HTML}{EB6834}
\definecolor{sC}{HTML}{1BAF7A}
\definecolor{sD}{HTML}{EDA100}

\newtheorem{theorem}{Theorem}[section]
\newtheorem{lemma}[theorem]{Lemma}
\newtheorem{proposition}[theorem]{Proposition}
\newtheorem{corollary}[theorem]{Corollary}
\newtheorem{conjecture}[theorem]{Conjecture}
\theoremstyle{definition}
\newtheorem{definition}[theorem]{Definition}
\theoremstyle{remark}
\newtheorem{remark}[theorem]{Remark}
\newcommand{\E}{\mathbb E}
\newcommand{\Prob}{\mathbb P}
\newcommand{\Tr}{\operatorname{Tr}}
\newcommand{\CN}{\mathcal{CN}}
\newcommand{\Contr}{\operatorname{Contr}}
\newcommand{\norm}[1]{\left\|#1\right\|}
\newcommand{\rank}{\operatorname{rank}}
\newcommand{\Hs}{\mathcal H}

\newcommand{\cyc}{\operatorname{cyc}}
\newcommand{\out}{\operatorname{out}}

\newcommand{\papertitle}{Bath-induced locality in random projected entangled pair states:\texorpdfstring{\\}{ }%
classical simulability, sampling, and the sign problem}
\newcommand{\paperauthor}{%
  \author{Song Cheng}%
  \email{chengsong@bimsa.cn}%
  \affiliation{Beijing Institute of Mathematical Sciences and Applications, Beijing 100080, China}%
  \date{December 18, 2026}%
}

\begin{document}
\title{\papertitle}
\paperauthor

\begin{abstract}
We give a deterministic classical algorithm for local observables and connected
two-point correlations at arbitrary separation in random projected entangled
pair states. On the $N$-site square torus with independent, identically distributed
zero-mean complex Gaussian tensors, fix physical and bond dimensions
$p,D\ge2$ with $(p,D)\ne(2,2)$. Any prescribed Hermitian $O$ on finitely many
sites is estimated to additive error $\epsilon\|O\|$ with probability
$\ge1-\eta$ in $\mathrm{poly}(N,\epsilon^{-1},\eta^{-1})$ arithmetic time.
Through bath-induced locality, tracing unmeasured physical legs suppresses
distant influence on local cavities, giving relative norm and local-weight
estimates. On the same typical inputs, however, the paired virtual-index norm expansion
retains an exponentially small average sign even under input-dependent
invertible bond gauges and bounded-component contraction; unbiased importance
sampling of these terms has exponential sample complexity at fixed relative
root-mean-square (RMS) error. At $p=D=2$, a common mean $\mu$ of magnitude
at least six standard deviations also gives polynomial-time relative norm estimates.

On even zero-mean tori ($p\ge2$, $D\ge6$), we adaptively sample a checkerboard color to total
variation error $\epsilon$, and at any fixed $p,D\ge2$ we sample all sites on
joined strips of density approaching $1$, with identity double tensors outside.
Noiseless full projection removes all traces: under replica weighting, two-hole
correlations then decay exponentially at $D=2$ and stay uniformly positive at
$D\ge3$, while under the original law their mean trace-norm correlation tends to
its maximum $2$ as $D\to\infty$ for $N\le D^h$ (fixed $h$). By contrast, binary
readout noise ($0<q\le1/2$) leaves a partial trace per qubit, restoring cavity
locality at large fixed $D$ to sample all $N$ reported bits \mbox{in polynomial time}.
\end{abstract}

\maketitle

\section{Introduction}
\label{sec:intro}
Two-dimensional projected entangled pair states (PEPS)~\cite{peps2004} are the
standard tensor-network ansatz for area-law quantum many-body states on
two-dimensional lattices. Unlike one-dimensional matrix product states, their
exact contraction is \#P-hard in the worst case, even for injective
PEPS~\cite{schuch,harley}. For independent complex Gaussian tensors with
$D=\mathrm{poly}(N)$, Haferkamp et al.\ prove average-case hardness for
exact contraction and give a worst-to-average reduction at output precision
$2^{-\mathrm{poly}(N)}$~\cite{haferkamp}. In practice,
approximate contraction schemes such as boundary matrix-product-state
environments~\cite{lubaschenvironments} and tensor-network belief
propagation~\cite{alkabetz,tindallfishman} routinely succeed at fixed physical
and bond dimensions $(p,D)$. Identifying what separates classically tractable
from hard contractions of typical 2D PEPS therefore remains an open problem.

Previous work has approached this boundary along three lines. Rigorous
polynomial-time contraction or local approximation has been proved under strong
extra structure: for PEPS ground states and uniformly gapped injective
PEPS~\cite{anshulocal,schwarzlocal}, for belief propagation and cluster
expansions under strong injectivity requiring $p$ to grow with $D$ and
$\log N$~\cite{midhazhang,midhabp}, for positively biased single-layer random
networks~\cite{jiang}, and for shallow 2D random circuits~\cite{napp,bgm}.
For unbiased random tensor networks at fixed $(p,D)$, replica mappings to
classical spin models~\cite{hayden,vasseur,gonzalez} predict that traced
physical legs act as a symmetry-breaking field stabilizing a boundary area-law
phase for norms, whereas fully projected amplitudes lose this field and show an
entanglement transition near $D\approx2$~\cite{vasseur,levyclark} (see
Ref.~\cite{mcginley} for Born-weighted bounds). Separately, studies of the
Monte Carlo sign problem~\cite{troyer,hangleiter} in tensor-network
contraction~\cite{chen} find low boundary entanglement coexisting with
severe phase~cancellation.

None of these results settles the unweighted independent and identically
distributed (i.i.d.) zero-mean Gaussian ensemble at
fixed, non-injective dimensions ($p<D^4$), where parent-Hamiltonian gaps,
growing $p$, and positive entry bias are all absent. Three questions remain
open directly under the original Gaussian law: when deterministic
polynomial-time contraction succeeds, whether virtual-index sign cancellation
still blocks classical simulation on those same inputs after arbitrary bond
gauging and local block contraction, and how simulability changes as
measurement density and readout noise vary. For individual random PEPS on the
$N$-site square torus, we address these questions by exploiting the physical
indices left unmeasured (or only partially projected under readout noise).
Given one realization of the tensors, we study two classical prediction tasks:
estimating prescribed observables on a fixed number of spins and sampling
joint outcomes on a set whose size grows with the lattice.

Our contraction algorithm exploits the locality induced by traced physical legs.
In the double-layer representation, tracing every physical leg gives the
squared norm, projecting a subset onto measurement outcomes gives their
unnormalized Born weight, and projecting every site gives a squared amplitude
(Sec.~\ref{sec:model}). Rather than contracting the full lattice at once, we
telescope the norm and local measurement weights into successive single-site
cavity ratios and bound the influence of distant tensors on each cavity
(Sec.~\ref{sec:cavity}). Each traced physical leg acts as a local environment
(Lemma~\ref{lem:purification}) whose mixing suppresses distant influence
exponentially in the mean for all fixed $p,D\ge2$ except the unresolved
pair $p=D=2$. This yields deterministic polynomial-time
relative estimates of the squared norm and prescribed local Born weights, and
hence additive estimates for any prescribed local observable and for connected
two-point correlations at distances of order~$L$
(Theorem~\ref{ext:thm:fullobservables}).

Cavity locality also decouples tractability from virtual-index sign
cancellation and organizes how simulability varies with measurement density and
readout noise. On the same typical inputs where local observables are computed
in polynomial time, the conjugate-paired virtual-index norm expansion retains
an exponentially small average sign even after arbitrary invertible bond
gauging and bounded-component contraction, so unbiased importance sampling
requires exponentially many samples (Sec.~\ref{sec:sign}). For extensive joint
measurements, where accuracy is measured in total variation distance to the
Born law, leaving one checkerboard color traced on even tori ($L\ge4$, $p\ge2$,
$D\ge6$) preserves enough bath for adaptive sampling of all $N/2$ complementary
sites, including outcome-dependent site and basis choices
(Theorem~\ref{ext:thm:checkerboardsixqubits}). Removing every traced leg
through noiseless full projection leaves pure two-hole cavities in which
long-range entanglement can obstruct uniform clustering, distinguishing replica
weighting from the original Gaussian law (Sec.~\ref{sec:amplitudes}). By
contrast, independent binary readout errors of any fixed rate $0<q\le1/2$ leave
a partial trace at every qubit, restoring cavity locality at sufficiently large
fixed $D$ to sample all $N$ reported bits in polynomial time
(Corollary~\ref{cor:readout-sampler}).

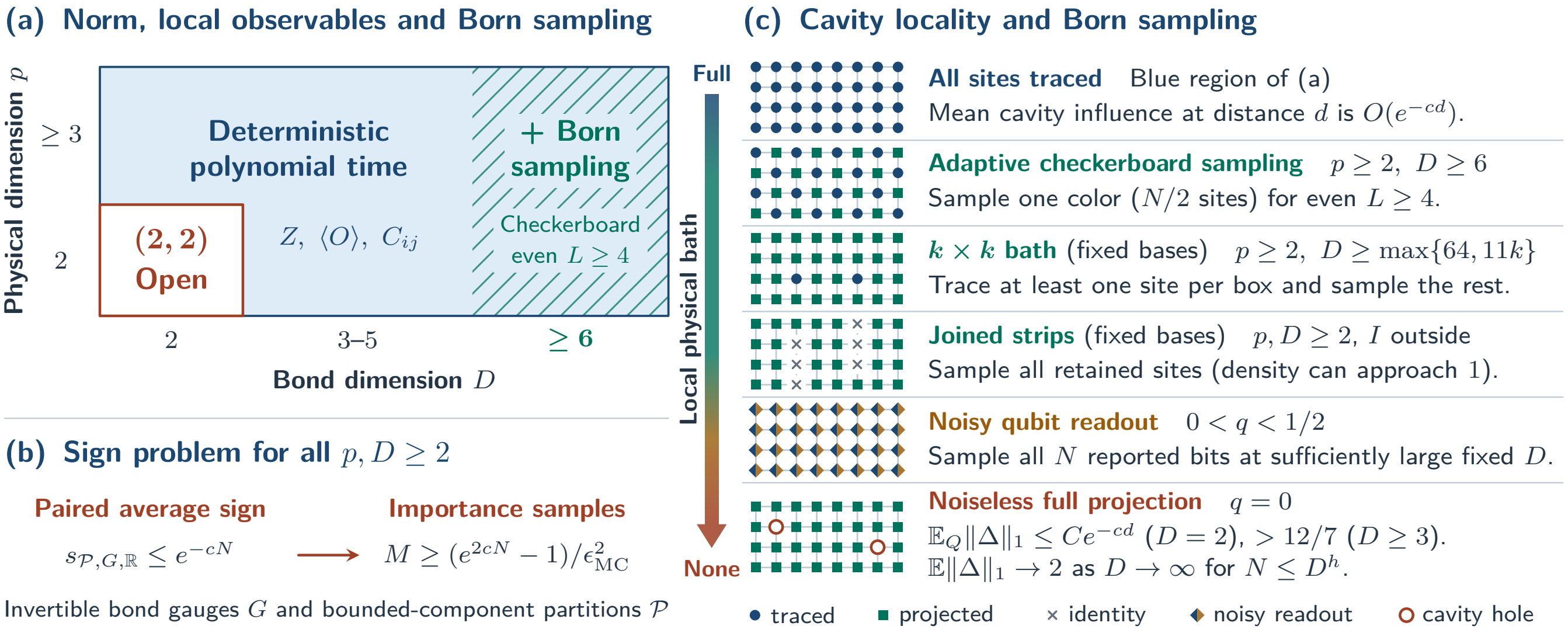
\begin{figure*}[tbp]
\centering
\definecolor{mapInk}{HTML}{233445}%
\definecolor{mapBlue}{HTML}{1B4873}%
\definecolor{mapLight}{HTML}{DEECF7}%
\definecolor{mapRule}{HTML}{BBCAD5}%
\definecolor{mapGreen}{HTML}{00735C}%
\definecolor{mapGold}{HTML}{995B07}%
\definecolor{mapRust}{HTML}{A03F24}%
\begin{tikzpicture}[
  x=1cm,y=1cm,line cap=round,line join=round,
  every node/.style={font=\sffamily\fontsize{8.2}{10.2}\selectfont,
    text=mapInk,inner sep=0pt,outer sep=0pt},
  title/.style={anchor=west,font=\sffamily\bfseries\fontsize{9.6}{11}\selectfont,
    text=mapBlue},
  labeltext/.style={font=\sffamily\bfseries\fontsize{8.4}{10}\selectfont},
  detail/.style={font=\sffamily\fontsize{7.6}{9}\selectfont},
  rule/.style={draw=mapRule,line width=.42pt}]
\path[use as bounding box] (0,0) rectangle (17.65,7.15);

\node[title] at (0,6.90) {(a)\enspace Norm, local observables and Born sampling};
\begin{scope}[shift={(1.08,3.57)}]
  \fill[mapLight] (0,0) rectangle (6.44,2.82);
  \begin{scope}
    \clip (4.22,0) rectangle (6.44,2.82);
    \foreach \i in {-12,...,9}
      \draw[mapGreen!72!mapLight,line width=.58pt]
        (4.22+.25*\i,0)--++(2.82,2.82);
  \end{scope}
  \draw[mapBlue,line width=.7pt] (0,1.26)--(0,2.82)--(6.44,2.82)
    --(6.44,0)--(1.62,0);
  \draw[mapRust,fill=white,line width=.85pt] (0,0) rectangle (1.62,1.26);
  \node[align=center,text=mapRust,font=\sffamily\bfseries\fontsize{9.6}{11}\selectfont]
    at (.81,.63) {$\boldsymbol{(2,2)}$\\[2pt]Open};
  \node[align=center,text=mapBlue,font=\sffamily\bfseries\fontsize{9.6}{11.3}\selectfont]
    at (2.25,1.87) {Deterministic\\polynomial time};
  \node[text=mapBlue] at (2.83,.88) {$Z,\ \langle O\rangle,\ C_{ij}$};
  \begin{scope}[every node/.append style={align=center,text=mapGreen,
                                         fill=mapLight,inner sep=2pt}]
    \node[font=\sffamily\bfseries\fontsize{9.6}{11.3}\selectfont]
      at (5.33,1.87) {+ Born\\sampling};
    \node[detail] at (5.33,.85) {Checkerboard\\[1pt]even $L\ge4$};
  \end{scope}
  \node at (-.44,2.04) {$\ge3$};
  \node at (-.44,.63) {$2$};
  \node[labeltext,rotate=90] at (-.95,1.41) {Physical dimension $p$};
  \node at (.81,-.27) {$2$};
  \node at (2.92,-.27) {$3$--$5$};
  \node[text=mapGreen] at (5.33,-.27) {$\boldsymbol{\ge6}$};
  \node[labeltext] at (3.22,-.72) {Bond dimension $D$};
\end{scope}

\draw[rule] (0,2.41)--(7.52,2.41);
\node[title] at (0,2.00) {(b)\enspace Sign problem for all $p,D\ge2$};
\node[labeltext,text=mapRust] at (1.65,1.37) {Paired average sign};
\node[labeltext,text=mapRust] at (5.69,1.37) {Importance samples};
\node at (1.65,.85) {$s_{\mathcal P,G,\mathbb R}\le e^{-cN}$};
\draw[mapRust,->,>=stealth,line width=.85pt] (3.33,.86)--(4.02,.86);
\node at (5.69,.85) {$M\ge (e^{2cN}-1)/\epsilon_{\rm MC}^2$};
\node[detail] at (3.76,.23) {Invertible bond gauges $G$ and bounded-component partitions $\mathcal P$};

\begin{scope}[shift={(8.36,0)}]
  \node[title] at (0,6.90) {(c)\enspace Cavity locality and Born sampling};
  \begin{scope}[shift={(-.35,0)}]
    \pgfdeclareverticalshading{physicalBath}{.15cm}{
      color(0cm)=(mapRust!85); color(.96cm)=(mapGold!80);
      color(1.93cm)=(mapGreen!80); color(3.87cm)=(mapGreen!80);
      color(4.88cm)=(mapBlue!85)}
    \node[anchor=south] at (0,1.20) {\pgfuseshading{physicalBath}};
    \fill[mapRust!85] (-.17,1.21)--(.17,1.21)--(0,.94)--cycle;
    \node[rotate=90,font=\sffamily\bfseries\fontsize{7.8}{9}\selectfont]
      at (-.24,3.53) {Local physical bath};
    \node[text=mapBlue,detail] at (0,6.32) {\textbf{Full}};
    \node[text=mapRust,detail] at (0,.71) {\textbf{None}};
  \end{scope}
  \foreach \y in {5.56,4.59,3.62,2.65,1.68}{
    \draw[rule] (0,\y)--(9.29,\y);
  }
  \def\traced{\fill[mapBlue] (0,0) circle[radius=1.7pt];}
  \def\projected{\fill[mapGreen] (-.054,-.054) rectangle (.054,.054);}
  \def\noisy{\fill[mapBlue] (0,.082)--(-.082,0)--(0,-.082)--cycle;
    \fill[mapGold!83] (0,.082)--(.082,0)--(0,-.082)--cycle;}
  \def\inactive{\fill[white] (0,0) circle[radius=.108cm];
    \draw[mapInk!70,line width=.65pt] (-.043,-.043)--(.043,.043)
                                         (-.043,.043)--(.043,-.043);}
  \def\hole{\draw[mapRust,fill=white,line width=.85pt] (0,0) circle[radius=2.1pt];}
  \foreach \row/\cy in {0/6.045,1/5.075,2/4.105,3/3.135,4/2.165,5/1.065}{
    \begin{scope}[shift={(.15,\cy-.345)}]
      \draw[step=.23cm,draw=mapRule,line width=.5pt] (0,0) grid (1.61,.69);
      \foreach \ix in {0,...,7} \foreach \iy in {0,...,3}{
        \begin{scope}[shift={(.23*\ix,.23*\iy)}]
          \let\site\projected
          \ifcase\row
            \let\site\traced
          \or
            \ifodd\numexpr\ix+\iy\relax \let\site\traced\fi
          \or 
            \ifnum\iy=1
              \ifnum\ix=2 \let\site\traced\fi
              \ifnum\ix=5 \let\site\traced\fi
            \fi
          \or 
            \ifnum\ix=2 \ifnum\iy<3 \let\site\inactive\fi\fi
            \ifnum\ix=5 \ifnum\iy>0 \let\site\inactive\fi\fi
          \or
            \let\site\noisy
          \or
            \ifnum\ix=1 \ifnum\iy=2 \let\site\hole\fi\fi
            \ifnum\ix=6 \ifnum\iy=1 \let\site\hole\fi\fi
          \fi
          \site
        \end{scope}
      }
    \end{scope}
  }
  \node[anchor=west,align=left] at (2.10,6.045)
    {{\color{mapBlue}\textbf{All sites traced}}\quad Blue region of (a)\\[1pt]
     Mean cavity influence at distance $d$ is $O(e^{-cd})$.};
  \node[anchor=west,align=left] at (2.10,5.075)
    {{\color{mapGreen}\textbf{Adaptive checkerboard sampling}}\quad $p\ge2,\ D\ge6$\\[1pt]
     Sample one color ($N/2$ sites) for even $L\ge4$.};
  \node[anchor=west,align=left] at (2.10,4.105)
    {{\color{mapGreen}\textbf{$\boldsymbol{k\times k}$ bath}} (fixed bases)\quad $p\ge2,\ D\ge\max\{64,11k\}$\\[1pt]
     Trace at least one site per box and sample the rest.};
  \node[anchor=west,align=left] at (2.10,3.135)
    {{\color{mapGreen}\textbf{Joined strips}} (fixed bases)\quad $p,D\ge2$, $I$ outside\\[1pt]
     Sample all retained sites (density can approach $1$).};
  \node[anchor=west,align=left] at (2.10,2.165)
    {{\color{mapGold}\textbf{Noisy qubit readout}}\quad $0<q<1/2$\\[1pt]
     Sample all $N$ reported bits at sufficiently large fixed $D$.};
  \node[anchor=west,align=left] at (2.10,1.065)
    {{\color{mapRust}\textbf{Noiseless full projection}}\quad $q=0$\\[1pt]
     $\E_Q\|\Delta\|_1\le Ce^{-cd}$ ($D=2$), $>12/7$ ($D\ge3$).\\
     $\E\|\Delta\|_1\to 2$ as $D\to\infty$ for $N\le D^h$.};
  \foreach \x/\marksite/\word in {.14/\traced/traced,1.59/\projected/projected,
            3.51/\inactive/identity,5.15/\noisy/noisy readout,7.52/\hole/cavity hole}{
    \begin{scope}[shift={(\x,.18)}]
      \marksite
      \node[detail,anchor=west] at (.18,0) {\word};
    \end{scope}
  }
\end{scope}
\end{tikzpicture}
\caption{Classical simulation of zero-mean i.i.d.\ complex Gaussian PEPS on
the $L\times L$ square torus ($L\ge3$, $N=L^2$).
(a)~Among fixed $p,D\ge2$, only $(2,2)$ remains open for polynomial-time
relative approximation of the squared norm $Z$. At this point we can
estimate $N^{-1}\log Z$ in polynomial time (Theorem~\ref{thm:striplog}).
Throughout the blue region, the deterministic algorithm estimates $Z$
with relative error $\epsilon$ on typical inputs. The additive error is
$\epsilon\|O\|$ for a prescribed local observable $O$ and $\epsilon$ for
connected correlations of unit-norm operators at any separation
(Proposition~\ref{ext:prop:p}, Theorem~\ref{ext:thm:fullobservables}).
Green hatching marks the part of the blue region ($D\ge6$) where we
also prove adaptive Born sampling on one checkerboard color for even
$L\ge4$ (Theorem~\ref{ext:thm:checkerboardsixqubits}).
(b)~For sufficiently large $L$, the paired sign bound holds with high
probability even at $(2,2)$, uniformly over the indicated gauges $G$ and
partitions $\mathcal P$ chosen after seeing the input
(Theorem~\ref{thm:invertiblegrouping}). On the same
typical inputs as in (a), unbiased importance sampling of conjugate-paired
groups requires exponentially many samples $M$ at fixed relative RMS error
$\epsilon_{\rm MC}$ (Corollary~\ref{cor:adaptivegroupedseparation}).
(c)~The arrow connects the fully traced and fully projected limits without
ranking the intermediate cases by bath strength. All four samplers achieve
total variation error $\epsilon$ in polynomial time. A checkerboard
protocol fixed before the draw may adapt sites and
bases to earlier outcomes. The box and strip samplers use bases fixed
before the draw. For fixed $k$, a traced site in every translate of the
$k\times k$ box suffices ($k=3$ shown, Theorem~\ref{ext:thm:densebath}).
Widely spaced periodic bridges join alternating pairs of strips
(spacing schematic). We sample all retained sites, including bridges,
with identity double tensors elsewhere (SM Corollary~\ref{ext:cor:densereconnectedborn}).
For qubit readout in fixed bases, independent flips at fixed rate
$0<q\le1/2$ leave a partial trace at each site. At $q=1/2$, independent
fair bits are exact for every $D$. Full projection ($p_x=1$) leaves a pure cavity
at two nonadjacent holes a distance $d$ apart ($L\ge6$). The last row
compares their trace-norm correlation under replica weighting ($\E_Q$)
and the original law ($\E$) with $h$ fixed in the large-$D$ limit
(Sec.~\ref{sec:amplitudes}).}
\label{fig:phase}
\end{figure*}

Figure~\ref{fig:phase} shows where efficient contraction coexists with
exponential sign cancellation and how measurements change the physical bath.
Table~\ref{tab:main-summary} collects the hypotheses, models, error metrics,
and extensions. SM Table~\ref{tab:ledger} indexes auxiliary results and open cases.
Sections~\ref{sec:model} and~\ref{sec:cavity} introduce the ensemble and reduce
norm estimation to cavity locality; Sec.~\ref{sec:strongbath} proves locality
in the presence of physical traces, and Sec.~\ref{sec:sign} establishes
exponential sign cancellation and sampling separation on the same inputs.
Turning to full-lattice measurements, Sec.~\ref{sec:amplitudes} analyzes the
noiseless amplitude limit ($q=0$) and Sec.~\ref{sec:readout-locality} treats
binary readout noise ($0<q\le1/2$). Finally, Sec.~\ref{sec:frontier} addresses
the undecorated zero-mean frontier $p=D=2$, and Sec.~\ref{sec:discussion}
discusses scope, related work, and open problems.

\section{Random PEPS ensemble and double-layer formulation}
\label{sec:model}

We define the random PEPS ensemble and express every quantity studied in this
paper as a single double-layer contraction, interpolating from the squared
norm (all physical legs traced) to a squared amplitude (all sites~measured).

\subsection{Gaussian PEPS ensemble and double-layer contraction}

Let $G=(V,E)$ be a finite graph without self-loops; our principal case is
the $L\times L$ square torus, with $N=L^2$ sites and $|E|=2N$ bonds. Each
bond carries a virtual space $\mathbb C^D$, and each site $x\in V$ carries
$\Hs_x=(\mathbb C^D)^{\otimes\deg x}$. The site tensor at $x$ is
\[
 A_x=\sum_{s=1}^{p}|s\rangle\otimes|a_{x,s}\rangle\in\mathbb C^p\otimes\Hs_x ,
\]
where all coordinates of the vectors $a_{x,s}$ ($x\in V$, $1\le s\le p$) are
independent standard complex Gaussians $\CN(0,1)$ (circularly symmetric with
$\E|z|^2=1$, i.e., independent real and imaginary parts of variance $1/2$). We write
$A=(A_x)_{x\in V}$ for the full tensor realization and $|\psi\rangle\in(\mathbb C^p)^{\otimes N}$
for the PEPS obtained by contracting the virtual indices along $E$~\cite{peps2004}.

All contractions below take place on the double layer. Given a family
$O=(O_x)_{x\in V}$ of operators on $\Hs_x$, let $\Contr[O]$ denote the sum of
$\prod_x(O_x)_{i_x,i'_x}$ over all virtual ket multi-indices $i_x$ and bra
multi-indices $i'_x$, identifying the ket indices---and separately the bra
indices---at the two ends of each bond. At a \emph{traced} site, the normalized
double tensor is
\[
 \begin{gathered}
  M_x=\frac1p\sum_{s=1}^p|a_{x,s}\rangle\langle a_{x,s}|, \\
  M_x\succeq0,\quad \rank M_x\le p,\quad \E M_x=I .
 \end{gathered}
\]
We also write $E_x=pM_x=\sum_s|a_{x,s}\rangle\langle a_{x,s}|$ for the
unnormalized double tensor, which satisfies $\E E_x=pI$. Placing the identity
$I$ on $\Hs_x$ defines an \emph{inactive} site: it identifies the ket and bra
indices on each incident leg, tracing every virtual leg terminating at $x$.

\subsection{Partial measurements, Born weights, and partial contractions}

For a subset $X\subseteq V$ and an outcome string $y\in\{1,\dots,p\}^X$, the
unnormalized Born weight of $y$ on~$X$~is
\begin{equation}
 \begin{aligned}
  Z_X(y)&=\langle\psi|\textstyle\bigotimes_{x\in X}|y_x\rangle\langle y_x|\,|\psi\rangle \\
  &=p^{\,N-|X|}\,\Contr\bigl[M_x\ (x\notin X); \\
  &\hspace{5.9em}|a_{x,y_x}\rangle\langle a_{x,y_x}|\ (x\in X)\bigr].
 \end{aligned}
 \label{eq:ZX}
\end{equation}

\begin{table*}[tbp]
\caption{Technical summary of main guarantees, computational models, accuracy
metrics, and extensions beyond the zero-mean square torus, complementing the
overview in Fig.~\ref{fig:phase}. Unless noted otherwise,
runtime bounds are in the arithmetic model and hold with probability at least
$1-\eta$ over the original i.i.d.\ complex Gaussian tensors; SM
Table~\ref{tab:ledger} indexes the complete claims ledger.}
\label{tab:main-summary}
\centering
\footnotesize
\setlength{\tabcolsep}{4.2pt}
\renewcommand{\arraystretch}{1.12}
\begin{tabular}{@{}%
 >{\raggedright\arraybackslash}p{2.45cm}%
 >{\raggedright\arraybackslash}p{2.90cm}%
 >{\raggedright\arraybackslash}p{3.90cm}%
 >{\raggedright\arraybackslash}p{4.95cm}%
 >{\raggedright\arraybackslash}p{2.40cm}@{}}
\toprule
Task / regime & Graph \& probability law & Sufficient dimensions / conditions & Guarantee, accuracy metric \& model & Reference \\
\midrule
Squared norm $Z$ &
Full $L\times L$ torus ($L\ge3$), zero-mean i.i.d. &
$p,D\ge2$ with $(p,D)\ne(2,2)$ &
Det.\ poly-time relative-$\epsilon$ approximation; rounded inputs in the bit model at $p=2,D\ge3,L\ge4$ &
Thm.~\ref{fd:thm:lowcorner}, Prop.~\ref{ext:prop:p}; SM Thm.~\ref{fd:thm:finitebit} \\
\addlinespace[3pt]
Local $\langle O\rangle$ \& connected $C_{ij}$ &
Full torus ($L\ge3$), zero-mean i.i.d.; prescribed $|X|\le m$ &
Same $p,D$ as for $Z$, arbitrary separation, $\|A_i\|,\|B_j\|\le1$ &
Det.\ poly-time relative-$\epsilon$ Born weights; additive $\epsilon\|O\|$ for $\langle O\rangle$ and $\epsilon$ for $C_{ij}$ &
Thm.~\ref{ext:thm:fullobservables}; Cor.~\ref{ext:cor:frontierobservables} \\
\addlinespace[3pt]
General graphs, strips \& fixed bias &
Loopless/$h$-regular graphs; bridged strips (density $\to1$); biased $p=D=2$ torus ($L\ge4$) &
Graphs: $p\ge2$, $D\ge30$ ($D\ge26$, $h\ge4$); strips: any fixed $p,D\ge2$; bias: $|\mu|/\sigma\ge6$ ($\ge9$ bit model) &
Relative-$\epsilon$ norm (poly on planar lattices, strips, biased torus; quasipoly on $d$-tori; full-strip Born sampling) &
Thm.~\ref{bias:thm:constant}; SM Thms.~\ref{fd:thm:main}, \ref{bias:thm:finitebit}; SM Cors.~\ref{fd:cor:densescaffold}, \ref{ext:cor:graph}, \ref{ext:cor:densereconnectedborn} \\
\addlinespace[3pt]
Extensive \& adaptive Born sampling &
Full torus, zero-mean i.i.d.\ (Born-tilted histories) &
Checkerboard: even $L\ge4$, $p\ge2,D\ge6$; $k\times k$ box bath ($L\ge3$): $D\ge\max\{64,11k\}$; sparse sets: tilted percolation criterion &
Poly-time sequential sampler to $\mathrm{TV}\le\epsilon$; covers adaptive site/basis protocols on checkerboard &
Thms.~\ref{ext:thm:sampler}, \ref{ext:thm:densebath}, \ref{ext:thm:checkerboardsixqubits} \\
\midrule
Virtual-index sign \& MC barrier &
Full torus, zero-mean i.i.d.\ (\emph{same typical inputs as row~1}) &
Fixed basis: $p=2,D\ge2$; input-dependent $\mathrm{GL}(D)$ gauges \& $B$-site blocks: all $p,D\ge2$ &
Paired average sign $\le e^{-cN}$ (prob.\ $\ge1-e^{-c'N}$); unbiased sample-mean MC needs $M\ge(e^{2cN}-1)/\epsilon_{\mathrm{MC}}^2$ samples (adaptive gauges, blocks, proposals) &
Thms.~\ref{thm:phase}, \ref{thm:invertiblegrouping}; Cor.~\ref{cor:adaptivegroupedseparation} \\
\midrule
Noiseless amplitudes ($q=0$) &
Full torus, $p=1$; two nonadjacent holes ($L\ge6$) or last prefix &
Replica: $D=2$ vs.\ $D\ge3$; i.i.d.: $D\to\infty$, fixed $h$, $N\le D^h$ (two holes) or $1\le r<L/4$, $2r(r+1)\le D^h$ (last prefix) &
Replica: exp.\ decay ($D=2$) vs.\ $>12/7$ ($D\ge3$); i.i.d.: trace-norm error $\to2$, insertion gap $\to\gamma_{\rm E}$ (cylinder: $\xi\approx2.6W$ at $D=2$) &
Prop.~\ref{prop:replicaorder}; Thm.~\ref{amp:thm:finitepowers}; Fig.~\ref{fig:xi} \\
\addlinespace[3pt]
Noisy full readout ($0<q\le1/2$) &
Full torus ($L\ge3$), $p=2$, i.i.d.\ bit-flip rate $q$ (all $N$ qubits) &
Fixed $q>0$, large fixed $D$ (e.g., $D\ge16$ for $q\ge1/16$; $D\ge13$ for $q\ge2/25$; $D\ge6$ near $q=1/2$) &
Poly-time sampling of all $N$ reported bits to $\mathrm{TV}\le\epsilon$; exact at $q=1/2$ &
Cor.~\ref{cor:readout-sampler}; SM Thm.~\ref{thm:readout-born-locality} \\
\midrule
Undecorated $p=D=2$ frontier &
Full torus, zero-mean i.i.d.\ (relative $Z$ open) &
Log norm: $L\ge3$; $K$-term radius-$r$ product sums: $r=o(\log N/\log\log N)$, $K^2(r+1)=o(\log N)$ &
Poly-time $N^{-1}\log Z$ to $O(1/\log N+N^{-1}\log(2/\eta))$; product sums fail at any fixed $\epsilon\in(0,1)$; relative $Z$ follows from actual-prefix locality &
Conj.~\ref{conj:M}; Cor.~\ref{cor:M}; Thms.~\ref{thm:striplog}, \ref{thm:signedlocalproducts}; SM Table~\ref{tab:prefix} \\
\bottomrule
\end{tabular}
\end{table*}
Each \emph{measured} site $x\in X$ carries the rank-one operator
$|a_{x,y_x}\rangle\langle a_{x,y_x}|$, where $a_{x,y_x}$ is again a standard
complex Gaussian vector. In distribution, a measured site is therefore a
traced site of effective physical dimension one. We encode this with a site
profile $(p_x)$ assigning $p_x=1$ on $X$ and $p_x=p$ on $V\setminus X$.
Fixing $y$, we relabel $a_{x,y_x}$ as $a_{x,1}$ at each $x\in X$ and write
uniformly $M_x=p_x^{-1}\sum_{s\le p_x}|a_{x,s}\rangle\langle a_{x,s}|$,
$E_x=p_xM_x$, and $\bar p=\prod_xp_x$. As $X$ varies, this family interpolates
between two extremes:
\begin{itemize}
 \item $X=\varnothing$: $Z_\varnothing=\langle\psi|\psi\rangle=:Z$ is the
 squared norm, with $\E Z=p^ND^{|E|}$;
 \item $X=V$: $Z_V(y)=|\langle y|\psi\rangle|^2$ is a squared amplitude, equal
 in law to the squared norm of an i.i.d.\ Gaussian PEPS with $p=1$.
\end{itemize}
Both expectation values of product projectors and Born marginals on $X$ take
the form $Z_X(y)/Z$ (Sec.~\ref{ext:sec:obs}). Sequential site-by-site Born
sampling across $V$~\cite{ferrisvidal} queries conditional marginals at every
intermediate density of measured sites, so the entire interpolating family
enters classical simulation. For a fixed profile $(p_x)$, we define the
normalized partial contraction
\[
 F(U)=D^{-|E|}\Contr\bigl[M_x\ (x\in U);\ I\ (x\notin U)\bigr],\quad U\subseteq V .
\]
Then $F(\varnothing)=1$, $F(V)=Z_X(y)/(\bar pD^{|E|})$, and $F(V)=Z/\E Z$ when
$X=\varnothing$. For every $U\subseteq V$, $F(U)\ge0$ everywhere and $F(U)>0$
almost surely (SM Sec.~\ref{app:cavity}).

\subsection{Support expansion and replica weights}
\label{sec:support}

Decomposing each double tensor into its mean and a zero-mean fluctuation
organizes the second moments.

\begin{lemma}[Support moments]
\label{lem:support}
Let $N_x=E_x-p_xI$ and $Y_S=D^{-|E|}\Contr[N_x/p_x\ (x\in S);\ I\ (x\notin S)]$
for $S\subseteq V$. Then $F(V)=\sum_SY_S$, $Y_\varnothing=1$, and
\begin{equation}
 \E\bigl[Y_S\overline{Y_T}\bigr]=\mathbf 1_{S=T}\,D^{-|\partial S|}\prod_{x\in S}p_x^{-1},
 \label{eq:supportmoment}
\end{equation}
where $\partial S$ denotes the set of bonds with exactly one \mbox{endpoint in $S$}.
\end{lemma}

The lemma follows from multilinearity and single-site Wick contraction
(SM Sec.~\ref{app:cavity}). Summing~\eqref{eq:supportmoment} over
$S\subseteq V$ identifies $\E|F(V)|^2$, up to an overall factor, with the
partition function of a ferromagnetic Ising model on $G$: traced sites feel
an external field $\tfrac12\log p_x$, whereas measured sites feel zero field.
This recovers the two-replica picture of~\cite{hayden,vasseur}; in the
heuristic of~\cite{gonzalez}, the field induced by traced physical legs
destroys the ordering transition. At fixed $D$, however, second moments do
not control typical instances (SM Remark~\ref{rem:replica}), so we work directly
with typical cavity states instead. SM Sec.~\ref{app:cavity} also rewrites
$F$ as a hard-core polymer gas~\cite{kp} with activities $Y_C$ on connected subsets
$C$, and collects the higher replica moments and lattice-animal counts used
later.

\section{Cavity telescoping and algorithmic reduction to locality}
\label{sec:cavity}

To reduce global norm estimation to local contractions, we decompose the
squared norm into a product of single-site cavity ratios. On the square torus,
exponential decay of the mean trace-norm error from truncating these cavities
along the prefixes of a single fixed contraction order suffices for
deterministic polynomial-time relative approximation of $Z$
(Theorem~\ref{thm:A}).

\subsection{Cavity operators and the telescoping identity}

In PEPS contraction, the environment of a site is obtained by leaving its
virtual legs open while contracting the surrounding tensors~\cite{lubaschenvironments}.
Here the environment of a missing site determines the change in $F$ when
that site is inserted. These single-site cavity ratios \mbox{telescope to $F(V)$}.

\begin{definition}[Cavities]
\label{def:cavity}
For a retained set $U\subseteq V$ and a set of holes $H\subseteq V\setminus U$,
the \emph{cavity operator} $\rho_H[U]$ on $\Hs_H=\bigotimes_{h\in H}\Hs_h$ is
defined by
\[
 \begin{gathered}
  \Contr\bigl[M_x\ (x\in U);\ O\ \text{on}\ H;\ I\ \text{elsewhere}\bigr] \\
  ={}\Tr\bigl(\rho_H[U]\,O\bigr)\quad\text{for all operators $O$ on $\Hs_H$.}
 \end{gathered}
\]
The operator $\rho_H[U]$ is positive semidefinite; when $\Tr\rho_H[U]>0$
(which holds almost surely), we write $\hat\rho_H[U]=\rho_H[U]/\Tr\rho_H[U]$
for the normalized cavity state. For a single hole $v\notin U$, the
\emph{cavity ratio} is
\[
 R(v\,|\,U)=\frac{F(U\cup\{v\})}{F(U)}=\Tr\bigl(\hat\rho_v[U]\,M_v\bigr),
\]
where $\hat\rho_v[U]$ is independent of $A_v$.
\end{definition}

\begin{lemma}[Telescoping]
\label{lem:telescope}
For any ordering $v_1,\dots,v_N$ of $V$ with prefixes
$U_i=\{v_1,\dots,v_{i-1}\}$,
\[
 \begin{gathered}
  Z_X(y)=\bar p\,D^{|E|}\prod_{i=1}^NR(v_i\,|\,U_i), \\
  \text{in particular}\quad Z=p^ND^{|E|}\prod_{i=1}^NR(v_i\,|\,U_i).
 \end{gathered}
\]
\end{lemma}

\begin{proof}
Use $F(V)=\prod_{i=1}^N F(U_{i+1})/F(U_i)$ with $U_1=\varnothing$, $U_{N+1}=V$, and $F(\varnothing)=1$.
\end{proof}

\subsection{Cavity purification and bath-induced mixedness}

The next lemma identifies the exact origin of cavity mixedness for any site
profile, bond dimension $D$, retained set $U$, and hole set $H$.

\begin{lemma}[Purification of cavities]
\label{lem:purification}
Let $E_U$ consist of the physical legs of all sites in $U$ together with the
virtual legs joining $U$ to $V\setminus(U\cup H)$. Let $\Phi_U$ be the
single-layer contraction of $\{A_x\}_{x\in U}$ along the bonds internal to
$U$, leaving open the legs in $E_U$ and the bonds between $U$ and $H$. Then
\[
 \begin{aligned}
  \rho_H[U]={}&c\,\bar p_U^{-1}\,\overline{\Tr_{E_U}|\Phi_U\rangle\langle\Phi_U|} \\
  &\otimes I_{H\to\mathrm{out}}\otimes\bigotimes_{b\in E_{HH}}|\Omega_b\rangle\langle\Omega_b| ,
 \end{aligned}
\]
where $\bar p_U=\prod_{x\in U}p_x$, $I_{H\to\mathrm{out}}$ is the identity on
the hole legs pointing to $V\setminus(U\cup H)$, and $E_{HH}$ is the set of
bonds with both endpoints in $H$, each carrying the unnormalized Bell state
$|\Omega_b\rangle=\sum_k|k\rangle|k\rangle$. Here $c=D^{n_{\mathrm{out}}}$,
where $n_{\mathrm{out}}$ is the number of bonds with both endpoints in
$V\setminus(U\cup H)$, and the overline denotes entrywise complex
conjugation, which preserves spectra, trace distances and~entanglement.
\end{lemma}

Separating the ket and bra layers across $U$ produces $\Phi_U$ and
$\overline{\Phi_U}$, while inactive sites act as partial traces
(SM Sec.~\ref{app:cavity}). The rank of
$\Tr_{E_U}|\Phi_U\rangle\langle\Phi_U|$ equals the Schmidt rank of
$\Phi_U$ across $E_U$ and the legs from $U$ to $H$.
Each traced physical leg of dimension $p_x\ge2$ and each virtual leg from
$U$ to an inactive site belongs to $E_U$. A fully projected physical leg
has dimension one. Hole legs pointing directly to inactive sites carry
the separate identity \mbox{factor $I_{H\to\mathrm{out}}$}.

For a row-major prefix $U_i$ and its next site $v_i$,
Lemma~\ref{lem:purification} identifies $\hat\rho_{v_i}[U_i]$ as a reduced
state of the single-layer boundary state of $U_i$, with its physical and
inactive-frontier legs traced out (SM Corollary~\ref{cor:boundary}
in~Sec.~\ref{app:cavity}).

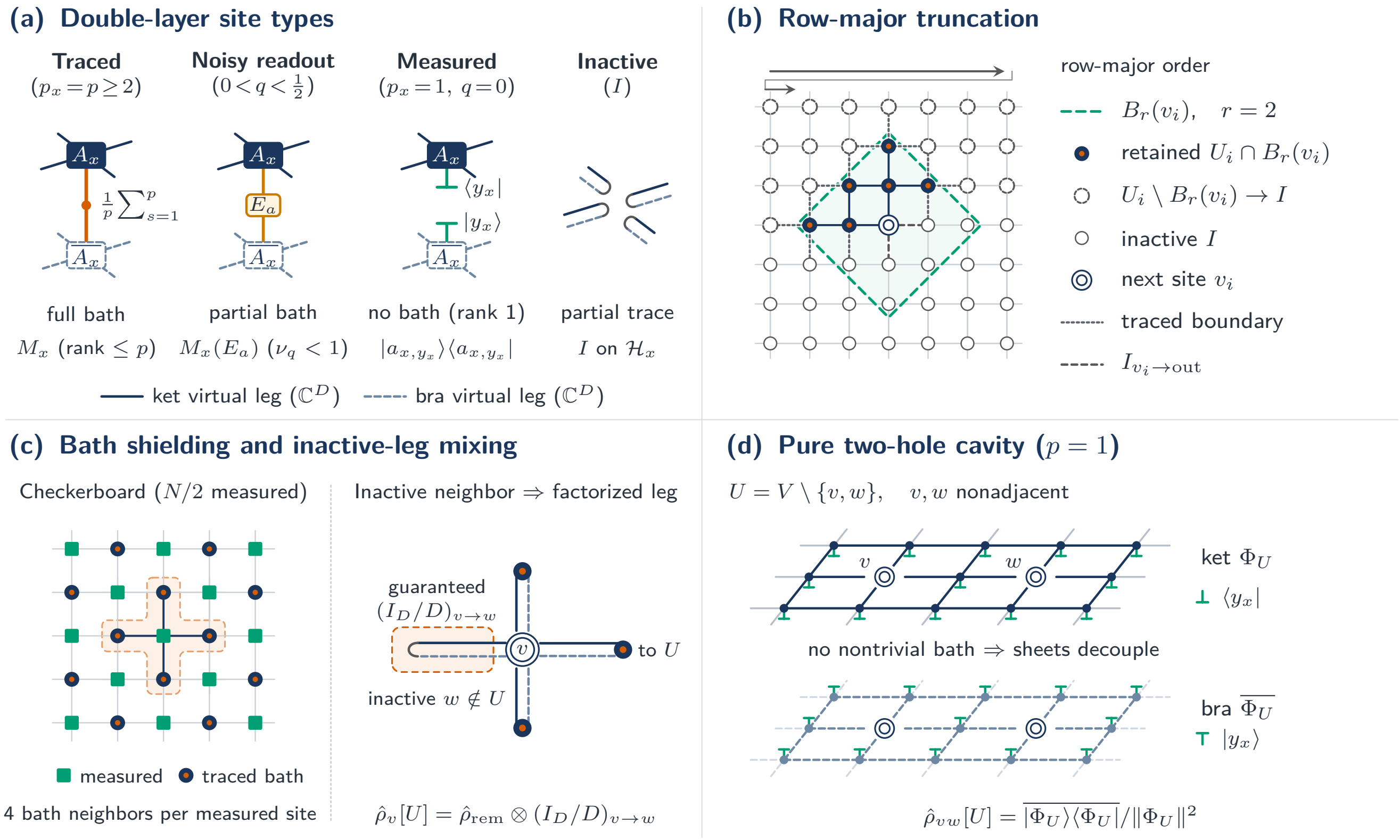
\begin{figure*}[tbp]
\centering
\begingroup%
\definecolor{cavKet}{HTML}{1B365D}%
\definecolor{cavBra}{HTML}{6E88A4}%
\definecolor{cavTrace}{HTML}{D55E00}%
\definecolor{cavNoisy}{HTML}{C97A00}%
\definecolor{cavNoisyFill}{HTML}{FFF4DF}%
\definecolor{cavProj}{HTML}{009E73}%
\definecolor{cavInk}{HTML}{28323D}%
\definecolor{cavGray}{HTML}{595959}%
\definecolor{cavGrid}{HTML}{CCD1D5}%
\definecolor{cavWarm}{HTML}{FDF1E7}%
\begin{tikzpicture}[
  x=1cm,y=1.07cm,line cap=round,line join=round,
  every node/.style={font=\sffamily\fontsize{8}{9.4}\selectfont,
    text=cavInk,inner sep=1.1pt,outer sep=0pt},
  head/.style={anchor=west,font=\sffamily\bfseries\fontsize{9.3}{11}\selectfont,
    text=cavKet,inner sep=0pt},
  subhead/.style={font=\sffamily\bfseries\fontsize{8.0}{9.4}\selectfont,align=center},
  smalltext/.style={font=\sffamily\fontsize{7.5}{8.9}\selectfont},
  tinytext/.style={font=\sffamily\fontsize{7.1}{8.5}\selectfont},
  ket/.style={draw=cavKet,line width=.88pt},
  bra/.style={draw=cavBra,line width=.85pt,dash pattern=on 2.2pt off 1.25pt},
  bath/.style={draw=cavTrace,line width=1.25pt},
  noisywire/.style={draw=cavNoisy,line width=1.05pt},
  noisybox/.style={draw=cavNoisy,fill=cavNoisyFill,rounded corners=1.6pt,
    line width=.8pt,minimum width=.42cm,minimum height=.27cm,inner sep=.6pt,
    text=cavInk},
  projection/.style={draw=cavProj,line width=1.05pt},
  gridline/.style={draw=cavGrid,line width=.45pt},
  active/.style={circle,draw=cavKet,fill=cavKet,inner sep=0pt,
    minimum size=4.8pt,line width=.45pt},
  measuredsite/.style={rectangle,draw=cavProj,fill=cavProj,inner sep=0pt,
    minimum size=4.5pt,line width=.45pt,rounded corners=.4pt},
  inactive/.style={circle,draw=cavGray,fill=white,inner sep=0pt,
    minimum size=4.5pt,line width=.48pt},
  omitted/.style={inactive,minimum size=5.1pt,dash pattern=on 1.3pt off .78pt,
    line width=.65pt},
  hole/.style={circle,draw=cavKet,fill=white,double=white,double distance=1.05pt,
    line width=.6pt,minimum size=5.2pt,inner sep=0pt},
  cut/.style={draw=cavProj,line width=.94pt,dash pattern=on 3.2pt off 2pt},
  tensorK/.style={draw=cavKet,fill=cavKet,rounded corners=1.4pt,
    minimum width=.48cm,minimum height=.32cm,inner sep=.6pt,text=white},
  tensorB/.style={draw=cavBra,fill=white,rounded corners=1.4pt,line width=.7pt,
    dash pattern=on 2pt off 1pt,minimum width=.48cm,minimum height=.32cm,
    inner sep=.6pt,text=cavKet}]
\path[use as bounding box] (0,0) rectangle (17.65,10.0);
\draw[draw=cavGrid!75,line width=.37pt] (8.75,.20)--(8.75,9.84);
\draw[draw=cavGrid!75,line width=.37pt] (.10,5.05)--(17.40,5.05);

\begin{scope}[shift={(.14,5.12)}]
  \node[head] at (0,4.57) {(a)\enspace Double-layer site types};
  \node[subhead] at (0.96,3.93) {Traced\\[-1pt]{\mdseries\sffamily\fontsize{7.2}{8.4}\selectfont ($p_x\!=\!p\!\ge\!2$)}};
  \node[subhead] at (3.16,3.93) {Noisy readout\\[-1pt]{\mdseries\sffamily\fontsize{7.2}{8.4}\selectfont ($0\!<\!q\!<\!\tfrac12$)}};
  \node[subhead] at (5.44,3.93) {Measured\\[-1pt]{\mdseries\sffamily\fontsize{7.2}{8.4}\selectfont ($p_x\!=\!1,\,q\!=\!0$)}};
  \node[subhead] at (7.56,3.93) {Inactive\\[-1pt]{\mdseries\sffamily\fontsize{7.2}{8.4}\selectfont ($I$)}};

  \foreach \cx in {0.96,3.16,5.44}{
    \foreach \cy/\style in {3.00/ket,1.84/bra}{
      \foreach \dx/\dy in {-.56/-.16,.56/.16,-.35/.25,.35/-.25}
        \draw[\style] (\cx,\cy)--++(\dx,\dy);
    }
  }
  \draw[bath] (0.96,2.94)--(0.96,1.90);
  \fill[cavTrace] (0.96,2.42) circle[radius=1.7pt];
  \node[tinytext,anchor=west] at (1.08,2.42) {$\tfrac1p\!\sum_{s=1}^{p}$};

  \draw[noisywire] (3.16,2.94)--(3.16,2.56);
  \draw[noisywire] (3.16,1.90)--(3.16,2.28);
  \node[noisybox,tinytext] at (3.16,2.42) {$E_a$};

  \draw[projection] (5.44,2.96)--(5.44,2.63) (5.32,2.63)--(5.56,2.63);
  \draw[projection] (5.44,1.88)--(5.44,2.21) (5.32,2.21)--(5.56,2.21);
  \node[tinytext,anchor=west] at (5.60,2.62) {$\langle y_x|$};
  \node[tinytext,anchor=west] at (5.60,2.22) {$|y_x\rangle$};

  \foreach \cx in {0.96,3.16,5.44}{
    \node[tensorK,smalltext] at (\cx,3.00) {$A_x$};
    \node[tensorB,smalltext] at (\cx,1.84) {$\overline{A_x}$};
  }

  \begin{scope}[shift={(7.56,2.42)}]
    \draw[ket] (-.66,-.11)--(-.22,.015);
    \draw[bra] (-.62,-.25)--(-.18,-.125);
    \draw[draw=cavGray,line width=.82pt] (-.22,.015)
      .. controls (-.11,.045) and (-.07,-.095) .. (-.18,-.125);
    \draw[ket] (.62,.25)--(.18,.125);
    \draw[bra] (.66,.11)--(.22,-.015);
    \draw[draw=cavGray,line width=.82pt] (.18,.125)
      .. controls (.07,.095) and (.11,-.045) .. (.22,-.015);
    \draw[ket] (-.36,.44)--(-.12,.27);
    \draw[bra] (-.46,.32)--(-.22,.15);
    \draw[draw=cavGray,line width=.82pt] (-.12,.27)
      .. controls (-.04,.21) and (-.14,.09) .. (-.22,.15);
    \draw[ket] (.46,-.32)--(.22,-.15);
    \draw[bra] (.36,-.44)--(.12,-.27);
    \draw[draw=cavGray,line width=.82pt] (.22,-.15)
      .. controls (.14,-.09) and (.04,-.21) .. (.12,-.27);
  \end{scope}

  \node[smalltext] at (0.96,1.16) {full bath};
  \node[smalltext] at (3.16,1.16) {partial bath};
  \node[smalltext] at (5.44,1.16) {no bath (rank 1)};
  \node[smalltext] at (7.56,1.16) {partial trace};
  \node[tinytext] at (0.96,.75) {$M_x$ (rank $\le p$)};
  \node[tinytext] at (3.16,.75) {$M_x(E_a)$ ($\nu_q<1$)};
  \node[tinytext] at (5.44,.75) {$|a_{x,y_x}\rangle\langle a_{x,y_x}|$};
  \node[tinytext] at (7.56,.75) {$I$ on $\mathcal H_x$};

  \draw[ket] (1.15,.20)--(1.66,.20);
  \node[anchor=west,smalltext] at (1.74,.20) {ket virtual leg ($\mathbb C^D$)};
  \draw[bra] (4.42,.20)--(4.93,.20);
  \node[anchor=west,smalltext] at (5.01,.20) {bra virtual leg ($\mathbb C^D$)};
\end{scope}

\begin{scope}[shift={(9.05,5.12)}]
  \node[head] at (0,4.57) {(b)\enspace Row-major truncation};
  \begin{scope}[shift={(2.02,2.19)},x=.49cm,y=.49cm]
    \foreach \v in {-3,...,3}{
      \draw[gridline] (-3.38,\v)--(3.38,\v) (\v,-3.38)--(\v,3.38);
    }
    \fill[cavProj!5] (0,2.34)--(2.34,0)--(0,-2.34)--(-2.34,0)--cycle;
    \foreach \v in {-3,...,3}{
      \draw[gridline] (-3,\v)--(3,\v) (\v,-3)--(\v,3);
    }
    \draw[cut] (0,2.34)--(2.34,0)--(0,-2.34)--(-2.34,0)--cycle;
    \foreach \x/\y/\xx/\yy in {-2/0/-1/0,-1/0/0/0,-1/0/-1/1,-1/1/0/1,
       0/0/0/1,0/1/0/2,0/1/1/1}{
      \draw[ket,line width=.72pt] (\x,\y)--(\xx,\yy);
    }
    \foreach \x/\y in {0/2,-1/1,0/1,1/1,-2/0,-1/0}{
      \foreach \dx/\dy in {1/0,-1/0,0/1,0/-1}{
        \pgfmathtruncatemacro{\tx}{\x+\dx}
        \pgfmathtruncatemacro{\ty}{\y+\dy}
        \pgfmathtruncatemacro{\toCut}{!((\tx==0)&&(\ty==0)) &&
          !(((\ty>0)||((\ty==0)&&(\tx<0))) && (abs(\tx)+abs(\ty)<=2))}
        \ifnum\toCut=1
          \draw[draw=cavInk!75,line width=.78pt,densely dotted,
            preaction={draw=white,line width=1.5pt}] (\x,\y)--(\tx,\ty);
        \fi
      }
    }
    \foreach \tx/\ty in {1/0,0/-1}{
      \draw[draw=cavGray,line width=.82pt,dash pattern=on 2pt off 1.5pt,
        preaction={draw=white,line width=1.6pt}] (0,0)--(\tx,\ty);
    }
    \foreach \x in {-3,...,3}{\foreach \y in {-3,...,3}{
      \pgfmathtruncatemacro{\isPast}{(\y>0)||((\y==0)&&(\x<0))}
      \pgfmathtruncatemacro{\inBall}{abs(\x)+abs(\y)<=2}
      \ifnum\isPast=1
        \ifnum\inBall=1
          \node[active] at (\x,\y) {};
          \fill[cavTrace] (\x,\y) circle[radius=.95pt];
        \else \node[omitted] at (\x,\y) {}; \fi
      \else
        \ifnum\x=0 \ifnum\y=0 \node[hole] at (\x,\y) {};
        \else \node[inactive] at (\x,\y) {}; \fi
        \else \node[inactive] at (\x,\y) {}; \fi
      \fi
    }}
    \draw[->,>=stealth,draw=cavGray,line width=.75pt] (-3,3.90)--(2.94,3.90);
    \draw[draw=cavGray!65,line width=.45pt] (3.13,3.90)--(3.13,3.68)
      --(-3.13,3.68)--(-3.13,3.44);
    \draw[->,>=stealth,draw=cavGray,line width=.6pt] (-3.13,3.44)--(-2.36,3.44);
  \end{scope}
  \node[smalltext,anchor=west] at (4.12,4.03) {row-major order};
  \draw[cut] (4.17,3.51)--(4.68,3.51);
  \node[anchor=west] at (4.87,3.51) {$B_r(v_i)$,\quad $r=2$};
  \node[active] at (4.42,3.02) {};
  \fill[cavTrace] (4.42,3.02) circle[radius=.95pt];
  \node[anchor=west] at (4.87,3.02) {retained $U_i\cap B_r(v_i)$};
  \node[omitted] at (4.42,2.53) {};
  \node[anchor=west] at (4.87,2.53) {$U_i\setminus B_r(v_i)\to I$};
  \node[inactive] at (4.42,2.04) {};
  \node[anchor=west] at (4.87,2.04) {inactive $I$};
  \node[hole] at (4.42,1.55) {};
  \node[anchor=west] at (4.87,1.55) {next site $v_i$};
  \draw[draw=cavInk!75,line width=.78pt,densely dotted] (4.17,1.06)--(4.68,1.06);
  \node[anchor=west] at (4.87,1.06) {traced boundary};
  \draw[draw=cavGray,line width=.85pt,dash pattern=on 2pt off 1.5pt] (4.17,.57)--(4.68,.57);
  \node[anchor=west] at (4.87,.57) {$I_{v_i\to\mathrm{out}}$};
\end{scope}

\begin{scope}[shift={(.14,.08)}]
  \node[head] at (0,4.65) {(c)\enspace Bath shielding and inactive-leg mixing};

  \node[smalltext] at (1.92,4.12) {Checkerboard ($N/2$ measured)};
  \begin{scope}[shift={(1.92,2.46)},x=.57cm,y=.54cm]
    \foreach \v in {-2,...,2}{
      \draw[gridline] (-2.42,\v)--(2.42,\v) (\v,-2.42)--(\v,2.42);
    }
    \fill[cavWarm,rounded corners=2.5pt] (-.36,-1.34) rectangle (.36,1.34);
    \fill[cavWarm,rounded corners=2.5pt] (-1.34,-.36) rectangle (1.34,.36);
    \draw[draw=cavTrace!60,dash pattern=on 2pt off 1.5pt,line width=.55pt,
      rounded corners=2pt]
      (-.36,1.34)--(.36,1.34)--(.36,.36)--(1.34,.36)--(1.34,-.36)
      --(.36,-.36)--(.36,-1.34)--(-.36,-1.34)--(-.36,-.36)
      --(-1.34,-.36)--(-1.34,.36)--(-.36,.36)--cycle;
    \foreach \v in {-1,0,1}{
      \draw[gridline] (-1.34,\v)--(1.34,\v) (\v,-1.34)--(\v,1.34);
    }
    \draw[ket,line width=.72pt] (-1,0)--(1,0) (0,-1)--(0,1);
    \foreach \x in {-2,...,2}{\foreach \y in {-2,...,2}{
      \pgfmathtruncatemacro{\parity}{mod(abs(\x+\y),2)}
      \ifnum\parity=0
        \node[measuredsite] at (\x,\y) {};
      \else
        \node[active] at (\x,\y) {};
        \fill[cavTrace] (\x,\y) circle[radius=.95pt];
      \fi
    }}
  \end{scope}
  \node[measuredsite] at (.68,.84) {};
  \node[tinytext,anchor=west] at (.84,.84) {measured};
  \node[active] at (2.20,.84) {};
  \fill[cavTrace] (2.20,.84) circle[radius=.95pt];
  \node[tinytext,anchor=west] at (2.36,.84) {traced bath};
  \node[tinytext] at (1.88,.38) {4 bath neighbors per measured site};

  \draw[draw=cavGrid,densely dotted,line width=.55pt] (4.00,.32)--(4.00,4.22);

  \node[smalltext] at (6.30,4.12) {Inactive neighbor $\Rightarrow$ factorized leg};
  \begin{scope}[shift={(6.38,2.30)}]
    \filldraw[fill=cavWarm,draw=cavTrace,dash pattern=on 2pt off 1.8pt,
      line width=.6pt,rounded corners=3pt] (-1.62,-.26) rectangle (-.36,.26);
    \draw[ket] (-.21,.078)--(-1.30,.078);
    \draw[bra] (-.21,-.078)--(-1.30,-.078);
    \draw[draw=cavGray,line width=.85pt] (-1.30,.078)
      .. controls (-1.45,.078) and (-1.45,-.078) .. (-1.30,-.078);
    \draw[ket] (.22,.074)--(1.24,.074) (-.075,.22)--(-.075,.90)
      (-.075,-.22)--(-.075,-.90);
    \draw[bra] (.22,-.074)--(1.24,-.074) (.075,.22)--(.075,.90)
      (.075,-.22)--(.075,-.90);
    \foreach \x/\y in {0/.91,1.25/0,0/-.91}{
      \node[active,minimum size=6.0pt] at (\x,\y) {};
      \fill[cavTrace] (\x,\y) circle[radius=1.2pt];
    }
    \node[hole,minimum size=.35cm] at (0,0) {};
    \node[smalltext] at (0,0) {$v$};
  \end{scope}
  \node[tinytext,align=center] at (5.32,2.87) {guaranteed\\$(I_D/D)_{v\to w}$};
  \node[tinytext] at (5.32,1.74) {inactive $w\notin U$};
  \node[tinytext,anchor=west] at (7.78,2.30) {to $U$};
  \node[smalltext] at (6.30,.38)
    {$\hat\rho_v[U]=\hat\rho_{\mathrm{rem}}\otimes(I_D/D)_{v\to w}$};
\end{scope}

\begin{scope}[shift={(9.05,.08)}]
  \node[head] at (0,4.65) {(d)\enspace Pure two-hole cavity ($p=1$)};
  \node[smalltext,anchor=west] at (0,4.12)
    {$U=V\setminus\{v,w\},\quad v,w$ nonadjacent};
  \foreach \ly/\style/\tone/\dir in {2.78/ket/cavKet/-1,1.02/bra/cavBra/1}{
    \begin{scope}[shift={(.72,\ly)},x={(.94cm,0cm)},y={(.31cm,.39cm)}]
      \foreach \x in {0,...,4}{
        \draw[\style,opacity=.32,line width=.65pt] (\x,-.52)--(\x,0) (\x,2)--(\x,2.52);
      }
      \foreach \y in {0,...,2}{
        \draw[\style,opacity=.32,line width=.65pt] (-.44,\y)--(0,\y) (4,\y)--(4.44,\y);
      }
      \foreach \x in {0,...,4}{\foreach \y in {0,...,2}{
        \pgfmathtruncatemacro{\thisHole}{(\y==1)&&((\x==1)||(\x==3))}
        \ifnum\x<4
          \pgfmathtruncatemacro{\nextHole}{(\y==1)&&((\x+1==1)||(\x+1==3))}
          \draw[\style,line width=.82pt] ({\x+.27*\thisHole},\y)
            --({\x+1-.27*\nextHole},\y);
        \fi
        \ifnum\y<2
          \pgfmathtruncatemacro{\nextHole}{(\y+1==1)&&((\x==1)||(\x==3))}
          \draw[\style,line width=.82pt] (\x,{\y+.34*\thisHole})
            --(\x,{\y+1-.34*\nextHole});
        \fi
      }}
      \foreach \x in {0,...,4}{\foreach \y in {0,...,2}{
        \pgfmathtruncatemacro{\thisHole}{(\y==1)&&((\x==1)||(\x==3))}
        \ifnum\thisHole=1
          \fill[white,opacity=.92] (\x,\y) circle[radius=.17cm];
          \node[hole,minimum size=5.2pt,double distance=.95pt,line width=.58pt] at (\x,\y) {};
        \else
          \begin{scope}[shift={(\x,\y)},x=1cm,y=1cm]
            \draw[projection,line width=.82pt] (0,0)--(0,{\dir*.13})
              (-.062,{\dir*.13})--(.062,{\dir*.13});
          \end{scope}
          \fill[\tone] (\x,\y) circle[radius=1.55pt];
        \fi
      }}
      \ifnum\dir=-1
        \node[smalltext,anchor=south east,fill=white,fill opacity=.90,
          text opacity=1,inner sep=.6pt] at (.76,1.24) {$v$};
        \node[smalltext,anchor=south east,fill=white,fill opacity=.90,
          text opacity=1,inner sep=.6pt] at (2.76,1.24) {$w$};
      \fi
    \end{scope}
  }
  \node[anchor=west] at (5.86,3.36) {ket $\Phi_U$};
  \node[anchor=west] at (5.86,1.64) {bra $\overline{\Phi_U}$};
  \draw[projection,line width=.85pt] (5.92,2.98)--(5.92,2.85) (5.85,2.85)--(5.99,2.85);
  \node[smalltext,anchor=west] at (6.12,2.90) {$\langle y_x|$};
  \draw[projection,line width=.85pt] (5.92,1.20)--(5.92,1.33) (5.85,1.33)--(5.99,1.33);
  \node[smalltext,anchor=west] at (6.12,1.26) {$|y_x\rangle$};
  \node[smalltext] at (3.20,2.29) {no nontrivial bath $\Rightarrow$ sheets decouple};
  \node[smalltext] at (4.16,.38) {$\hat\rho_{vw}[U]=\overline{|\Phi_U\rangle\langle\Phi_U|}/\|\Phi_U\|^2$};
\end{scope}
\end{tikzpicture}%
\endgroup%
\caption{(a)~Double-layer site types: traced sites sum the ket and bra physical
indices (full bath); noisy readout inserts a mixed effect $E_a$ with purity
$\nu_q<1$ (partial bath, Sec.~\ref{sec:readout-locality}); projective
measurement decouples the copies (no bath); and inactive sites close each
virtual leg independently. (b)~In the row-major norm algorithm, truncation
retains the active prefix within radius $r$ and replaces farther sites by
inactive ones, giving polynomial-time relative norm approximation across
Proposition~\ref{ext:prop:p}(\ref{ext:item:fulltorus}). (c)~Left: measuring
one checkerboard color leaves every measured site surrounded by four traced
bath neighbors (Theorem~\ref{ext:thm:checkerboardsixqubits}). Right: an
inactive neighbor $w\notin U$ factors off a maximally mixed leg
$(I_D/D)_{v\to w}$ on the cavity at $v$ (Lemma~\ref{lem:purification}, used in
the deletion and inverse-moment bounds of Sec.~\ref{sec:strongbath}).
(d)~Imposing a noiseless product outcome at every other site ($p=1$) removes
all nontrivial baths, decoupling $\Phi_U$ and $\overline{\Phi_U}$ so the
two-hole cavity $\hat\rho_{vw}[U]$ is pure for nonadjacent holes
(Sec.~\ref{sec:amplitudes}).}
\label{fig:cavity-mechanism}
\end{figure*}

We illustrate the double-layer site types, row-major truncation, bath shielding
and leg factorization, and pure two-hole cavity in Fig.~\ref{fig:cavity-mechanism}.

\subsection{Logarithmic stability under a Gaussian probe}

Because $\hat\rho_v[U]$ is independent of the fresh tensor $A_v$, the next
lemma converts trace-norm errors between candidate cavity states into mean
errors of their log \mbox{cavity ratios}.

\begin{lemma}[Gaussian log-probe]
\label{lem:probe}
Let $p\ge2$ and $M=p^{-1}\sum_{s=1}^p|a_s\rangle\langle a_s|$, with
independent standard complex Gaussian vectors $a_s\in\mathbb C^n$. For all
density matrices $\rho,\sigma$ on $\mathbb C^n$, including singular ones,
\[
 \E_M\bigl|\log\Tr(\rho M)-\log\Tr(\sigma M)\bigr|\le\frac{p}{p-1}\,\norm{\rho-\sigma}_1 .
\]
\end{lemma}

The proof combines $\E[M/\Tr(\tau M)]\preceq\frac p{p-1}I$ for every density
matrix $\tau$---since each diagonal entry of $M$ has mean reciprocal
$p/(p-1)$---with integration along the line segment from $\rho$ to $\sigma$
(SM Sec.~\ref{app:cavity}). At $p=2$ the Lipschitz constant is $2$; at
$p=1$ no linear bound holds (SM Proposition~\ref{prop:nolipschitz}), but a
square-root bound remains valid (Remark~\ref{rem:probep1}).

\subsection{Actual-prefix locality and the telescoping algorithm}

Our baseline norm algorithm truncates each cavity in row-major order to the
graph-distance ball $B_r(v)=\{x\in V:d(x,v)\le r\}$; it requires only that
these truncations be accurate in mean trace norm.
This suffices for norm approximation at the open $p=D=2$ frontier
(Sec.~\ref{sec:frontier}) if the decay bound below holds.
Section~\ref{sec:amplitudes} examines the final prefix at $p=1$ as $D$ grows.

\begin{definition}[Actual-prefix locality]
\label{def:apl}
Fix the row-major order of the $L\times L$ torus and a uniform profile
$p_x\equiv p$. The ensemble has \emph{actual-prefix locality} with constants
$C,\beta>0$ if, for all $L$, all $1\le i\le N$ and all $1\le r<L/4$,
\begin{equation}
 \E\norm{\hat\rho_{v_i}[U_i]-\hat\rho_{v_i}[U_i\cap B_r(v_i)]}_1\le C(4r+4)\,e^{-\beta r}.
 \label{eq:apl}
\end{equation}
\end{definition}

Definition~\ref{def:apl} refers solely to the deterministic prefixes $U_i$
and ball truncations $U_i\cap B_r(v_i)$ queried by the algorithm; it takes no
supremum over retained sets, priors or boundary operators. In particular, when
every site in $U_i$ is measured ($p_x=1$), Definition~\ref{def:apl} compares
single-site marginals of the pure boundary states approximated in boundary-MPS
methods.

\begin{theorem}[Polynomial-time approximation from actual-prefix locality; conditional]
\label{thm:A}
Fix $p\ge2$ and $D\ge2$, and assume actual-prefix locality with constants
$C,\beta$. For all $\epsilon,\eta\in(0,1)$, a deterministic algorithm outputs
$\widehat Z$ satisfying $\Prob\{|\widehat Z-Z|>\epsilon Z\}\le\eta$ in
$N\,(N/(\epsilon\eta))^{O(\log D/\beta)}$ arithmetic operations, up to a
prefactor depending only on $p,D,C,\beta$.
\end{theorem}

\begin{proof}[Proof idea]
By Lemma~\ref{lem:telescope}, $Z=p^ND^{2N}\prod_{i=1}^N R_i$ with
$R_i=R(v_i\,|\,U_i)$. The algorithm outputs
$\widehat Z_r=p^ND^{2N}\prod_{i=1}^N R_{i,r}$, computing each truncated ratio
$R_{i,r}=R(v_i\,|\,U_i\cap B_r(v_i))$ exactly by strip contraction at cost
$D^{O(r)}$. Since both cavities at $v_i$ are independent of $A_{v_i}$,
Lemma~\ref{lem:probe} bounds $\E|\log R_{i,r}-\log R_i|$ by $\frac p{p-1}$
times the left-hand side of~\eqref{eq:apl}. Summing over $i$ and applying
Markov's inequality shows that $r=O(\beta^{-1}\log(N/(\epsilon\eta)))$
suffices. The full proof in SM Sec.~\ref{app:cavity} adapts Weitz's
correlation-decay scheme~\cite{weitz} to mean decay of operator-valued
cavities.
\end{proof}

\begin{remark}[The probe at $p=1$]
\label{rem:probep1}
At $p=1$ a H\"older-$1/2$ bound replaces Lemma~\ref{lem:probe}. Let
$M=|a\rangle\langle a|$ with $a\in\mathbb C^n$ standard complex Gaussian, so
that $\E M=I$. For all density matrices $\rho,\sigma$ with
$\delta=\norm{\rho-\sigma}_1$,
\begin{equation}
 \E_M\bigl|\log\Tr(\rho M)-\log\Tr(\sigma M)\bigr|\le2\sqrt{2\delta}.
 \label{eq:probep1}
\end{equation}
Theorem~\ref{thm:A} therefore still holds at $p=1$ with $\beta$ replaced by
$\beta/2$, at the same arithmetic cost
$N\,(N/(\epsilon\eta))^{O(\log D/\beta)}$ (SM Sec.~\ref{app:cavity}).
SM Proposition~\ref{prop:nolipschitz} rules out a uniform linear probe
bound in this case.
\end{remark}

\subsection{Uniform two-hole clustering, cross-ratios, and measured sites}
\label{sec:uniformcluster}

A stronger sufficient condition bounds two-hole cavities uniformly over all
retained sets $U\subseteq V$, rather than along fixed prefixes. Writing $U+v$
for $U\cup\{v\}$, define for distinct $v,w\notin U$ the connected two-hole
operator
$\Delta_U(v,w)=\hat\rho_{vw}[U]-\hat\rho_v[U]\otimes\hat\rho_w[U]$ (where each
single-hole marginal treats the other hole as inactive) and the cavity
cross-ratio $Q_U(v,w)=F(U+v+w)F(U)/(F(U+v)F(U+w))$.

\begin{proposition}[Clustering and cross-ratios]
\label{prop:cluster}
Let $p\ge2$, $0<t<s<1$ and $p'=2/(2-s)$. For every $U\subseteq V$ and all
distinct $v,w\notin U$,
\[
 \begin{gathered}
  \E|Q_U(v,w)-1|^s\le p^{-s}C_{sp'}^{2/p'}\,\E\norm{\Delta_U(v,w)}_2^s, \\
  \E\norm{\Delta_U(v,w)}_2^t\le C_{p,s,t}\bigl(\E|Q_U(v,w)-1|^s\bigr)^{t/s}.
 \end{gathered}
\]
Here $\|\cdot\|_2$ denotes the Hilbert--Schmidt norm, $C_q=2^q\Gamma(2-q)$ bounds the inverse moments of a cavity ratio for
every $p\ge2$ (SM Eq.~\eqref{fd:eq:inverse}), and $C_{p,s,t}$ depends only on $p,s,t$.
On the $L\times L$ torus with $D\ge2$, if
$\E\norm{\Delta_U(v,w)}_2^s\le Ce^{-d(v,w)/\xi}$ holds for all $U$ and all
distinct $v,w\notin U$ with $C,\xi$ independent of $N$, then $Z$ admits a
polynomial-time relative approximation algorithm
(SM Corollary~\ref{ext:cor:cluster}; see SM Corollary~\ref{ext:cor:graph} for
general graphs).
\end{proposition}

Proposition~\ref{prop:cluster} combines SM Proposition~\ref{ext:prop:cluster}
and SM Corollary~\ref{ext:cor:cluster} (proved in SM Sec.~\ref{app:cluster}). At
$p=1$, the set $U=V\setminus\{v,w\}$ lies in this uniform family;
Sec.~\ref{sec:amplitudes} examines what uniform clustering requires there.

Measured sites enter Lemma~\ref{lem:telescope} as rank-one double tensors. Our
algorithms for local product-projector expectations and sparse Born sampling
keep these sites active and divide out their contributions through exact
single-site ratios, so every cavity to which locality is applied has traced
holes. Because the retained set then departs from plain row-major prefixes,
those algorithms rely on uniform cross-ratio decay rather than~\eqref{eq:apl}
(Secs.~\ref{ext:sec:obs}--\ref{ext:sec:sampling}).

\section{Bath-induced locality and tractable regimes}
\label{sec:strongbath}

On the full square torus we prove cavity locality in the Gaussian ensemble
by bounding the effect of activating a distant site. Counting connected
supports joining two holes reaches $p=2,D\ge6$
(Theorem~\ref{fd:thm:toruscontours}), while direct
boundary-state deletion reaches $D=5$ (Theorem~\ref{fd:thm:fivefull}),
then $D=3,4$ and the last missing pair at $p=3$
(Theorem~\ref{fd:thm:lowcorner}). Theorem~\ref{fd:thm:fullfrontier}
covers the remaining low-bond pairs at $p\ge3$, and SM
Proposition~\ref{fd:prop:sixfull} covers $D\ge6,p\ge2$.
Section~\ref{sec:ext} gives sufficient dimension thresholds for full-torus norm approximation
(Proposition~\ref{ext:prop:p}) and the unified local-observable guarantee
(Theorem~\ref{ext:thm:fullobservables}), before extending to general graphs
and extensive Born sampling (Theorems~\ref{ext:thm:sampler}--\ref{ext:thm:checkerboardsixqubits}).
Section~\ref{sec:smallD} treats a common complex Gaussian mean across low
dimensions (and notes an edge-decorated zero-mean construction at $p=D=2$).
Complete proofs appear in SM Secs.~\ref{app:fixedD}--\ref{app:decorated},
alongside the growing-$D$ algorithms in SM Sec.~\ref{app:growingD}.

\subsection{Relative norm approximation at fixed bond dimension}
\label{sec:fixedD}

Activating a distant site $w$ shifts the log cavity ratio at $v$ by
$\log Q_U(v,w)=\log R(v\,|\,U+w)-\log R(v\,|\,U)$, so $Q_U(v,w)=1$ whenever
$w$ has no effect on the local insertion at $v$. Expanding $Q_U(v,w)-1$
cancels every fluctuation that does not connect $v$ to $w$, leaving only
connecting supports suppressed by traced interior sites and boundary edges.
Exponential decay of this shift in mean allows the algorithm to evaluate
the telescoping sum for $\log Z$ by contracting balls of logarithmic radius
around each site.

\begin{theorem}[Relative norm approximation on the square torus]
\label{fd:thm:toruscontours}
On the $L\times L$ square torus, $L\ge3$, take independent standard complex
Gaussian tensor entries, physical dimension $p=2$, and any fixed integer
$D\ge5$. For every $\epsilon,\eta\in(0,1)$, a deterministic algorithm
approximates the squared norm $Z$ in $N(N/(\epsilon\eta))^{c_D}$
arithmetic operations, where $N=L^2$ and $c_D$ depends only on~$D$,~with
\[
 \Prob\{|\widehat Z/Z-1|>\epsilon\}\le\eta .
\]
For every retained set $U\subseteq V$ and distinct $v,w\notin U$, writing
$s=0.999$ and $d=d(v,w)$, the original Gaussian law satisfies
\[
 \max\bigl\{\E|Q_U(v,w)-1|^s,\ \E|\log Q_U(v,w)|\bigr\}
 \le C_\rho\rho^d .
\]
Here $\rho$ may be any number in $(0.991,1)$ for $5\le D\le12$ and in $(0.917,1)$
for $D\ge13$. In each range $C_\rho$ is uniform in $D,L,U,v,w$.
\end{theorem}

For $D\ge6$ the proof counts connected sets joining the holes, keeping
their boundary edges when the torus is cut open. At $D=6$, integrating adjacent tensors
together exploits their common Wishart matrix
(SM Sec.~\ref{fd:sec:sixfull}). The contour count gives the faster rate
at $D\ge13$ (SM~Sec.~\ref{fd:sec:toruscontours}).

For $p=2$, fixed $D\ge3$ and $L\ge4$, SM Theorem~\ref{fd:thm:finitebit}
also gives a polynomial bit-cost algorithm. For rational
$0<\epsilon,\eta\le1/2$, let $\widetilde A$ be the theorem's clipped,
rounded version of the Gaussian draw $A$. Its law is independent of
$\epsilon$. Each real or imaginary part uses
$b=O\bigl(N[1+\log D+\log\log(ND/\eta)]+\log(N/\eta)\bigr)$
fractional bits. On the same event of probability at least $1-\eta$, the
output has relative error at most $\epsilon$ for $Z(\widetilde A)$ and
at most $\max\{\epsilon,2^{-N}\}$ for~$Z(A)$.

\begin{theorem}[Full square torus at bond dimension five]
\label{fd:thm:fivefull}
Let $D=5$, $p\ge2$ be fixed, and take the original i.i.d.\ complex
Gaussian tensors on the $L\times L$ square torus, $L\ge3$.
For all retained sets $U$ and distinct $v,w\notin U$,
\[
 \E|Q_U(v,w)-1|+\E|\log Q_U(v,w)|
 \le C_p(49/50)^{d(v,w)/2}.
\]
The mean trace norm of the cavity difference at $v$ upon activating
$w$ obeys the same bound, uniformly in $L,U,v,w$.
For every $\epsilon,\eta\in(0,1)$, the squared norm admits a deterministic
relative-$\epsilon$ approximation with input failure probability at most
$\eta$ in polynomial arithmetic time, and prescribed local observables on
any fixed set of sites admit the guarantees of
Theorem~\ref{ext:thm:fullobservables}.
\end{theorem}

\paragraph{Proof idea: same-input boundary-state deletion.}
At $D=5$, the local-window contour relaxation of SM Sec.~\ref{fd:sec:sixfull}
at $z=0.3695$ with $2\times2$ and $2\times3$ tile counts has per-site factor
greater than $1.015$ (SM Remark~\ref{fd:rem:fivecontour}), so that bound gives
no decay for unrestricted connecting supports. To prove decay instead, we
couple the two activity profiles (differing only at $w$) on the same tensor
realization and peel sites away one by one from $v$, tracking the difference
between the two normalized joint states on a set $Q$ of exposed virtual legs;
inserting the common tensor $A_v$ at the end recovers
$Q_U(v,w)=R(v\mid U+w)/R(v\mid U)$. At each step, deleting a site $x$ with the
largest number $o$ of selected legs---together with $c$ legs already separately
traced---applies a local random map $T\mapsto X(T)/\Tr X(T)$ built from $A_x$,
independent of the remaining network, where $X(T)$ contracts $A_x$ and
$\overline{A_x}$ against the incoming boundary state $T$ while tracing its
physical and $c$ separately traced legs. The resulting output difference splits
into a traceless linear propagation term and a scalar normalization
fluctuation. Whenever taking a marginal omits an exposed leg, that leg becomes
an independently traced leg ($I_D/D$) at its undeleted neighbor
[Fig.~\ref{fig:cavity-mechanism}(c)], enlarging that site's effective bath
dimension to $a=pD^c$. Independent Haar-rotation invariance on the remaining
endpoints of exposed legs in $Q$ (the spectator sites) then decouples the
scalar normalizer from the spectator matrix norm. Tracking both selected and
separately traced legs bounds the one-step squared contraction factor by
$49/50$ for every boundary size (SM Sec.~\ref{fd:sec:fivefull}; the same
deletion step underlies Theorem~\ref{fd:thm:fullfrontier} at $p\ge3$, SM
Sec.~\ref{fd:sec:fullfrontier}). Jensen's inequality supplies the $D=5$
fractional moment in Theorem~\ref{fd:thm:toruscontours}, since
$(49/50)^{0.999/2}<0.991$.

\begin{theorem}[Low-dimensional full-torus approximation]
\label{fd:thm:lowcorner}
For $(D,p)=(3,2),(4,2),(2,3)$ on the $L\times L$ square torus,
$L\ge3$, take i.i.d.\ standard complex Gaussian entries. For every
fixed retained set $U$ and distinct $v,w\notin U$, with
$d=d(v,w)$ and $\lambda=49/50$,
\[
 \max\{\E|Q_U(v,w)-1|,\E|\log Q_U(v,w)|\}
 \le 200\lambda^{d/2}.
\]
The mean trace norm of the difference between the two cavity states
at $v$ is at most $100\lambda^{d/2}$.
The squared norm and fixed-support observables admit the guarantees
of~Theorem~\ref{fd:thm:fivefull}.
\end{theorem}

\paragraph{How the normalization enters.}
Two refinements are needed at small dimensions. First, we differentiate
the normalized output along a segment of input states. Computing the
mixed term between the matrix and scalar responses with the same
Gaussian tensor reduces the cost of normalization. Second, the inverse
moment of the normalizer depends on the purity of the incoming density.
At each input neighbor a fresh rotation of the open leg together with
its physical leg controls this purity even when weighted by the squared
error being propagated. In all three cases the scalar response uses at most
three neighbors of a single deleted site. Expanding the recursion
for these four possible shapes for up to four steps gives the additional
gain needed for contraction (SM Sec.~\ref{fd:sec:lowcorner}).

\paragraph{Periodically bridged strips at arbitrary fixed bond dimension.}
To probe the remaining point $p=D=2$, we
ask whether deleting a sparse periodic web of sites restores locality at
arbitrary fixed $p,D\ge2$. Keep $a$ consecutive columns out of every $a+1$, and
in each intervening column restore one site every $2(g+1)$ rows, staggering the
bridges so that consecutive bridge rows join opposite pairs of strips. For
fixed $a$ and sufficiently large fixed $g$, the original-law mean
$\E|\log Q_U(v,w)|$ decays exponentially in the square-lattice distance for
every retained subset and every pair of holes in this pattern, yielding
deterministic polynomial-time relative approximation of its squared norm
(SM Theorem~\ref{fd:thm:sparserelinks}). On tori with side divisible by
$2(a+1)$ and $2(g+1)$, the retained fraction is
$a/(a+1)+1/[2(a+1)(g+1)]$. The proof expands positive strip transfers in two
copies: wherever both copies select a term separating the ends of a strip
segment, the copies can be exchanged on one side, so only connections across
the remaining segments contribute to the two-hole estimate. Moreover, $a$ and
$g$ can grow slowly with $L$ along a sequence whose retained fraction tends to
one while both the numbers of strips and bridge rows diverge; contracting a
vertical slab of logarithmic width through the full height then gives a single
algorithm with a uniform polynomial bound across all subsets
(SM Corollary~\ref{fd:cor:densescaffold}).

\subsection{Extensions to higher physical dimension, general graphs, and measurements}
\label{sec:ext}

The arguments of Sec.~\ref{sec:fixedD} and SM Sec.~\ref{ld:sec:polylog}
use $p=2$, the square-torus geometry and the observable $Z$ in only a few
places, and extend to general physical dimension $p\ge2$, general graphs,
local observables and Born sampling. A measured site lacks a traced
physical leg. For a dense measurement pattern, it suffices to retain a
traced site in each box of a fixed size and to take $D$ large enough in
terms of that size (Theorem~\ref{ext:thm:densebath}). Measuring every site
produces a squared amplitude. The proofs appear in SM~Secs.~\ref{fd:sec:main}
and~\ref{app:ext}.

\subsubsection{General physical dimension \texorpdfstring{$p\ge2$}{p>=2}}
\label{ext:sec:p}

Increasing $p$ strengthens the bath. Normalizing by $p$ in place of $2$ keeps
$F=Z/(p^ND^{2N})=Z/\E Z$. This extends both the logarithmic-$D$
cluster-expansion norm algorithm (SM Theorem~\ref{ld:thm:polylog}) and the
fixed-$D$ cavity-truncation bounds to every $p\ge2$.

\begin{proposition}[Norm approximation at physical dimension $p\ge2$]
\label{ext:prop:p}
Let $p\ge2$.
\begin{enumerate}
 \item The logarithmic-$D$ cluster-expansion algorithm of
 SM Theorem~\ref{ld:thm:polylog} uses the normalization $\E Z=p^ND^{2N}$ in
 place of $2^ND^{2N}$ and incurs an extra factor $p$ in the cost of forming the
 double tensors.
 \item\label{ext:item:fulltorus} On the full $L\times L$ square torus, $L\ge3$, take the original
 i.i.d.\ complex Gaussian tensors. Among $D\ge2$, the lowest sufficient
 bond dimensions proved here are
 \[
 \begin{array}{c|cc}
 p & 2 & \ge3\\
 \hline
 D_0(p) & 3 & 2
 \end{array}
 \]
 For each fixed pair $(p,D)$ with $D\ge D_0(p)$ there are $C,c>0$
 depending only on $(p,D)$ such that, for every retained set $U$
 and distinct $v,w\notin U$, the cross-ratio
 $Q=Q_U(v,w)$ satisfies
 \[
   \E|Q-1|^{0.999}+\E|\log Q|\le C e^{-c d(v,w)} .
 \]
 For all $\epsilon,\eta\in(0,1)$ a deterministic algorithm approximates
 the squared norm $Z$ to relative error $\epsilon$ with input probability
 at least $1-\eta$, in time polynomial in $L^2,\epsilon^{-1},\eta^{-1}$
 in the arithmetic model.
\end{enumerate}
\end{proposition}
SM Sec.~\ref{ext:sec:physicaldimensionproof} proves part~\ref{ext:item:fulltorus} by combining
the cavity estimates of Theorems~\ref{fd:thm:fivefull},
\ref{fd:thm:lowcorner} and~\ref{fd:thm:fullfrontier} with
\mbox{SM Proposition~\ref{fd:prop:sixfull}}.
\begin{theorem}[Low-bond-dimension norm approximation for $p\ge3$]
\label{fd:thm:fullfrontier}
On the full $L\times L$ square torus, $L\ge3$, take i.i.d.\ standard
complex Gaussian tensors. At $D=2$ take $p\ge4$, and at $D=3,4,5$
take $p\ge3$. At each fixed pair $(p,D)$ there are constants $C,c>0$
such that, for every retained set $U$ and all distinct $v,w\notin U$,
\[
    \E|\log Q_U(v,w)|\le C e^{-c d(v,w)} .
\]
The mean trace distance between the two normalized cavities at $v$
with and without $w$ satisfies the same bound. For any
$0<\epsilon,\eta<1$, the squared norm admits a deterministic
relative-$\epsilon$ approximation in arithmetic time polynomial in
$L^2,\epsilon^{-1},\eta^{-1}$, with input failure probability at most $\eta$.
\end{theorem}

\begin{corollary}[Measurements on a bounded set]
\label{ext:cor:frontierobservables}
At the dimensions of Theorem~\ref{fd:thm:fullfrontier}, let $X$ contain
at most $m$ sites for a fixed $m$. A prescribed product outcome on $X$
can be estimated to relative error $\epsilon$, and the expectation
of any Hermitian observable supported on $X$ with operator norm at most
one can be estimated to additive error $\epsilon$, each with input
failure probability at most $\eta$ in polynomial arithmetic time.
The set, bases and observable are fixed before the Gaussian draw.
\end{corollary}

Theorem~\ref{fd:thm:fullfrontier} uses the same single-site boundary-state
deletion step as Theorem~\ref{fd:thm:fivefull}, now exploiting the stronger
physical bath $p\ge3$ to obtain contraction for every boundary size
(SM Sec.~\ref{fd:sec:fullfrontier}), while
Corollary~\ref{ext:cor:frontierobservables} follows by starting the deletion
from the multi-site hole set $H=X$. Sharper rates and sufficient spacings for
measured sites at small $D$ are given in
SM Secs.~\ref{ext:sec:physicalcontours}--\ref{ext:sec:weylqutritfive}.

\subsubsection{Site percolation on finite graphs}
\label{ext:sec:graphs}

On a finite loopless graph, a support joining two holes carries an interior
weight $x_s(p)$ for each site in the support and an exterior-neighbor weight
$\theta(p)$ for each adjacent site outside it
(defined explicitly in SM Eq.~\eqref{fd:eq:unconditioned-graph}). Whenever
$x_s(p)+\theta(p)<1$, summing site-percolation cluster probabilities gives
exponential decay of the mean absolute log cross-ratio. With all physical sites
traced and $p\ge2$, this holds at $D\ge30$ on every finite loopless graph and
at $D\ge26$ on every $h$-regular graph with $h\ge4$
(SM Theorem~\ref{fd:thm:main}). For bounded-degree graphs of polynomial growth,
the contraction cost depends on the treewidth of a logarithmic-radius ball,
yielding polynomial time on the triangular, honeycomb and kagome lattices and
quasi-polynomial time on fixed-dimensional tori~\cite{markovshi}
(SM Corollary~\ref{ext:cor:graph}). For measured sites we apply the same
percolation sum with weights modified by the projectors or by the Born
probabilities of \mbox{previous outcomes}.

\subsubsection{Local observables and product projectors}
\label{ext:sec:obs}

For PEPS ground states, Anshu, Arad, and Jain used a local patch to bound
an observable's expectation from above and below~\cite{anshulocal}.
Schwarz, Buerschaper, and Eisert proved a local approximation bound for
injective PEPS under a uniform gap along a sequence of parent
Hamiltonians~\cite{schwarzlocal}. Here the estimate comes from the Born
weights of product projectors in the Gaussian ensemble.

Measuring a bounded set of sites multiplies the runtime by only a constant
factor. Given $X\subseteq V$ and unit vectors $\phi_x\in\mathbb C^p$ ($x\in X$),
set $P=\bigotimes_{x\in X}|\phi_x\rangle\langle\phi_x|$ and
$\langle P\rangle=\|P\psi\|^2/\|\psi\|^2$.
Projecting site $x$ onto $\phi_x$ gives an effective $p_x=1$ Gaussian
site. Combining the low-bond-dimension and $D\ge6$ estimates yields our
main full-torus guarantee for local observables across the entire range
of~Proposition~\ref{ext:prop:p}(\ref{ext:item:fulltorus}).

\begin{theorem}[Local observables and connected correlations on the full torus]
\label{ext:thm:fullobservables}
On the full $L\times L$ square torus ($L\ge3$, $N=L^2$) with i.i.d.\ standard
complex Gaussian tensors, fix dimensions $p,D\ge2$ with $(p,D)\ne(2,2)$,
and fix an integer $m\ge1$. For any subset
$X\subseteq V$ of at most $m$ sites, any prescribed local unit vectors
$(\phi_x)_{x\in X}$, any Hermitian observable $O$ supported on $X$,
any distinct sites $i,j\in V$ with Hermitian $A_i,B_j$ of norm at most one, and any
$\epsilon,\eta\in(0,1)$, all fixed before the tensor draw, a deterministic
algorithm running in $\mathrm{poly}(N,\epsilon^{-1},\eta^{-1})$ arithmetic
operations (with constants depending only on $p,D,m$) achieves with
probability at least $1-\eta$ over~the~tensors:
\begin{enumerate}[label=(\roman*),nosep,leftmargin=*]
 \item a relative-$\epsilon$ approximation of both $\|P\psi\|^2$ and the
 Born probability $\langle P\rangle=\|P\psi\|^2/\|\psi\|^2$ for
 $P=\bigotimes_{x\in X}|\phi_x\rangle\langle\phi_x|$;
 \item an additive-$\epsilon\|O\|$ approximation of the normalized
 expectation $\langle\psi|O|\psi\rangle/\langle\psi|\psi\rangle$; and
 \item an additive-$\epsilon$ approximation of the connected correlation at
 arbitrary separation,
 \[
  C_{ij}=\langle A_iB_j\rangle-\langle A_i\rangle\langle B_j\rangle .
 \]
\end{enumerate}
\end{theorem}

\begin{proof}
The bounded-support estimates follow from Corollary~\ref{ext:cor:frontierobservables}
for $D=2,p\ge4$ or $D\in\{3,4\},p\ge3$, from the same fixed-set argument
using Theorem~\ref{fd:thm:fivefull} at $D=5,p\ge2$ and
Theorem~\ref{fd:thm:lowcorner} at $(D,p)=(2,3),(3,2),(4,2)$,
and from SM Proposition~\ref{ext:prop:sixoutcomes} for $D\ge6,p\ge2$.
For~(i), estimate $\langle P\rangle$ and $Z$ (Proposition~\ref{ext:prop:p})
each to relative error $\epsilon/3$ with failure probability at most $\eta/6$.
Their product estimates $\|P\psi\|^2$ to relative error at most
$2\epsilon/3+(\epsilon/3)^2<\epsilon$. Use failure probability $\eta/3$
for the estimate of $\langle O\rangle$ in~(ii). For~(iii), estimate each of
$\langle A_iB_j\rangle$, $\langle A_i\rangle$ and $\langle B_j\rangle$ to
additive error $\epsilon/4$ with failure probability at most $\eta/9$.
Then the error in $C_{ij}$ is at most $3\epsilon/4+(\epsilon/4)^2<\epsilon$.
A union bound gives all three conclusions with probability at least $1-\eta$.
\end{proof}

Note that resolving the sign of a weak connected correlation $C_{ij}$ still
requires an additive tolerance smaller than $|C_{ij}|$. Moving beyond bounded
supports to a growing set $X$, the sparse-set estimate counts the measured
sites touching a connecting support: each such site incurs a penalty factor
$\gamma$, so at pairwise distance at least $r$ the running time remains
polynomial uniformly in $|X|$ whenever $\gamma^{2/r}(x_s+\theta)<1$
(SM Propositions~\ref{ext:prop:obs} and~\ref{ext:prop:sparse}).

\subsubsection{Sequential Born sampling on sparse sublattices}
\label{ext:sec:sampling}

Sampling measurement outcomes from $|\psi|^2$ is a proposed benchmark for
quantum advantage in random circuits~\cite{boixosampling}, and for variational
PEPS Vieijra et al.~\cite{vieijra} draw independent samples from an auxiliary
distribution using importance weights to estimate observables. Here we sample
the Born marginal directly on a growing prescribed set $X=\{x_1,\dots,x_k\}$,
beginning with sparse sublattices to introduce the Born-tilted analysis used in
the dense sampling theorems below. Sequential sampling~\cite{ferrisvidal} draws
$y_1,\dots,y_k$ one by one from conditional marginals estimated via
SM Proposition~\ref{ext:prop:sparse} on an $r$-separated set $X$ with
computational-basis Born marginal $P_A$. Because the queried outcomes are
random and depend on the tensor instance $A$, accuracy must be controlled under
the Born-tilted joint law of $(A,y)$. SM Proposition~\ref{ext:prop:tilted}
establishes cross-ratio decay at rate $\vartheta\in(0,1)$ with constant
$C<\infty$ under this tilted law whenever
$(\gamma^{\mathrm B})^{2/r}(x_s^{\mathrm B}+\theta^{\mathrm B})<1$, where
$x_s^{\mathrm B},\theta^{\mathrm B},\gamma^{\mathrm B}$ are explicit tilted
analogues of $x_s,\theta,\gamma$ (defined in SM Sec.~\ref{app:ext}).

\begin{theorem}[Born sampling on sparse sets]
\label{ext:thm:sampler}
On the $L\times L$ torus with fixed $p\ge2$, let $X=\{x_1,\dots,x_k\}$ be
$r$-separated ($r\ge2$) and suppose the tilted percolation condition
$(\gamma^{\mathrm B})^{2/r}(x_s^{\mathrm B}+\theta^{\mathrm B})<1$ of
SM Proposition~\ref{ext:prop:tilted} holds, yielding Born-tilted
cross-ratio decay with rate $\vartheta\in(0,1)$ and prefactor $C<\infty$.
Then for all $\epsilon,\eta\in(0,1)$ there is a ball radius
$\ell=O\bigl(\log(C_1pkN/(\epsilon\eta))/\log(1/\vartheta)\bigr)$ such that,
with probability at least $1-\eta$ over $A$, the output distribution
$\mathcal S_A$ of the sequential sampler satisfies
$\mathrm{TV}(\mathcal S_A,P_A)\le\epsilon$. Generating one sample takes
$k\,p\,N\,(pkN/(\epsilon\eta))^{O(\log D/\log(1/\vartheta))}$ arithmetic
operations, times a factor $C_1^{O(\log D/\log(1/\vartheta))}$ with
$C_1=O(C/(1-\vartheta)^2)$
(absorbed into the exponent for $L\ge4$ since $N\ge16$).
\end{theorem}
The proof combines the chain rule for relative entropy with Pinsker's
inequality (SM Sec.~\ref{app:ext}, where the dependence of $C$ on the
auxiliary H\"older parameters is also recorded). For each fixed $p\ge2$ and
$r\ge3$, the criterion holds at all sufficiently large fixed $D$
(\mbox{SM Corollary~\ref{ext:cor:samplerlarge}}).

\subsubsection{Dense measurement profiles and adaptive Born sampling}

Moving beyond sparse sublattices, two explicit regimes allow measuring a
constant fraction of all sites on the torus: arbitrary subsets whose
complement meets every $k\times k$ box (Theorem~\ref{ext:thm:densebath}),
and an entire checkerboard color of $N/2$ sites down to $D=6$
(Theorem~\ref{ext:thm:checkerboardsixqubits}).

\paragraph{Bounded-box traced bath and dense profiles.}
\begin{theorem}[Dense measurements with a traced site in every box]
\label{ext:thm:densebath}
On an $L\times L$ square torus, $L\ge3$, take i.i.d.\ standard complex
Gaussian tensors of physical dimension $p\ge2$. Fix a set $X$ of sites
to measure. Suppose its complement meets every translate of the
$k\times k$ square in the periodically extended lattice, for a fixed
integer $k\ge1$. All the statements below hold for
\[
 D\ge\max\{64,11k\}.
\]

\begin{enumerate}[label=(\roman*),nosep,leftmargin=*]
\item For any prescribed local unit vectors on any $Y\subseteq X$, use
one projected physical row at each site of $Y$ and trace the other
sites. The corresponding cross-ratio obeys
$\E|\log Q_U(v,w)|\le C e^{-c d(v,w)}$ for every active set $U$ and
distinct holes $v,w\notin U$, including projected holes.
\item A deterministic algorithm approximates both the unnormalized Born
weight and the Born probability of the prescribed outcome to relative
error $\epsilon$ with input probability at least $1-\eta$.
\item For prescribed local orthonormal bases on $X$, a sequential
sampler produces a law $\mathcal S_A$ satisfying
$\Prob_A\{\mathrm{TV}(\mathcal S_A,P_A^X)>\epsilon\}\le\eta$.
\end{enumerate}
For $0<\epsilon,\eta<1$ the arithmetic cost in (ii) and per sample in
(iii) is polynomial in $N,\epsilon^{-1},\eta^{-1}$ at fixed $k,p,D$.
The locality constants and polynomial are uniform in $L$, the locations
and number of measured sites, the prescribed bases and outcomes, the
active set and the holes. For example, tracing $(k\mathbb Z)^2$ for
$k\mid L$ allows the measured fraction $1-1/k^2$.
\end{theorem}

The proof in SM Sec.~\ref{ext:sec:densebath} counts both traced sites
inside a connecting support and edges on its boundary. A support
that misses many of the traced sites must pay for boundary edges.
The same count works under the joint law of the Gaussian input and its
previously sampled outcomes.
More structured bath placements admit much sharper bond-dimension thresholds:
with a traced site in every $2\times2$ square, sampling holds from $D\ge11$ and
prescribed-outcome estimation from $D\ge12$, dropping further to $D\ge9$ and
$D\ge10$ when the measured sites form an independent set
(SM Theorem~\ref{ext:thm:directprofiles}, building on the one-step true-history
error control of \mbox{SM Theorem~\ref{ext:thm:directbornsix}}).

\paragraph{Measurements on one checkerboard color.}
\begin{theorem}[Joint Born sampling on a checkerboard color]
\label{ext:thm:checkerboardsixqubits}
Fix $p\ge2$ and $D\ge6$ on an even $L\times L$ square torus, $L\ge4$, with
$N=L^2$ independent Gaussian site tensors under the original law.
Before seeing the tensors, choose any subset of one checkerboard color,
an order on that subset and a projective basis at each chosen site. The subset may fill the
whole color. For $0<\epsilon,\eta<1$, the sequential ball sampler with
radius $O(\log(N/(\epsilon\eta)))$ has conditional output law within
total variation distance $\epsilon$ of the joint Born law with input
probability at least $1-\eta$. The guarantee also holds for the complete transcript of any protocol
fixed before the tensors are drawn that uses earlier outcomes to
choose a new site of the same color and an orthonormal basis, or to stop.
The arithmetic cost per sample is polynomial in $N,\epsilon^{-1},\eta^{-1}$
in addition to executing the protocol.
\end{theorem}
For $p=2,D=6$, the proof tracks the difference between the full and truncated
boundary states on the same tensor draw [Fig.~\ref{fig:cavity-mechanism}(c)].
Weighting their squared difference by the true Born probability of the observed
history cancels one partition-function denominator (the unnormalized history
weight) in the expectation, after which integrating out a traced site together
with its measured neighbors contracts the remaining local error
(SM Sec.~\ref{fd:sec:checkersixstars}); SM Theorems~\ref{ext:thm:checkerboardseven}
and~\ref{ext:thm:checkerboardsixthree} supply the remaining dimensions. On this
same color, a prescribed outcome admits a relative estimate at $p\ge2,D\ge7$ or
at $p\ge4,D=6$ (SM Corollary~\ref{ext:cor:checkerboardsevenfixed} and
Theorem~\ref{ext:thm:checkerboardsixthree}).

\paragraph{Further bridged-strip, low-$D$, and adaptive extensions.}
The same bath-shielding principle extends in three further directions. First,
on the periodically bridged strips of SM Theorem~\ref{fd:thm:sparserelinks}
(with identity double tensors outside), virtual legs facing the intervening
columns supply an additional bath, allowing joint Born sampling and
prescribed-outcome relative estimation on all retained sites across all subsets
and outcomes on a single good-input event
(SM Corollary~\ref{ext:cor:densereconnectedborn}). Second, on the full torus,
sufficiently separated sites admit both joint Born sampling and relative
outcome estimates down to $p=2,D=5$
(SM Corollary~\ref{ext:cor:fivesparsefrontier}), and at smaller $D$ once $p$ is
large enough (SM Theorem~\ref{ext:thm:sparsenormcascade}). Third, beyond the
checkerboard protocol of Theorem~\ref{ext:thm:checkerboardsixqubits}, adaptive
protocols fixed before the draw also succeed on sparse sets whenever the
required separation is maintained along every measurement path
(SM Corollary~\ref{ext:cor:adaptivebornprotocol}); even under input-dependent
postselection of subsets, bases, and outcomes, if the allowed superset fixed
before the draw has bounded connected components and $p$ is sufficiently large,
a single high-probability event covers all local projectors and bases
(SM Theorem~\ref{ext:thm:measuredislands}).

\subsection{A common Gaussian mean on the square torus}
\label{sec:smallD}
\label{bias:sec:constant}

At $p=D=2$ the zero-mean relative norm problem on the full square torus
remains open. Adding a common nonzero mean supplies a product tensor at each
site around which the contraction can be expanded.

\begin{theorem}[Fixed bias on the square torus]
\label{bias:thm:constant}
Let $p=D=2$, $L\ge4$, $N=L^2$, and let the site tensor entries be
independent copies of $z=\mu+\sigma g$, where $g\sim\CN(0,1)$,
$\mu\in\mathbb C$ and $\sigma>0$. If
\begin{equation}
 \kappa=|\mu|/\sigma\ge6,
 \label{bias:eq:constantthreshold}
\end{equation}
then for every $0<\epsilon,\eta<1$, a deterministic algorithm outputs
$\widehat Z>0$ satisfying
\[
 \Prob\{ |\widehat Z-Z|\le\epsilon Z\}\ge1-\eta
\]
in $N(N/(\epsilon\eta))^{O(1)}$ arithmetic operations, with an absolute
exponent uniform over $\kappa\ge6$.
\end{theorem}

Only the magnitude of the mean enters: writing $\mu=|\mu|e^{i\theta}$ and
multiplying every site tensor by $e^{-i\theta}$ preserves the joint law of the
independent centered Gaussian entries by circular symmetry while leaving each
local double tensor $E_v=\sum_{s=1}^p|a_{v,s}\rangle\langle a_{v,s}|$---and
hence the squared norm and every cavity ratio---unchanged. In a product basis,
the normalized tensor becomes a fixed product tensor plus Gaussian noise of
size $(\sqrt{32}\,\kappa)^{-1}$; because every contribution to the cavity error
must connect the two holes, bounding the total weight of connecting supports
gives exponential decay for $\kappa\ge6$ (SM Sec.~\ref{app:bias}). At larger
dimensions, SM Corollary~\ref{bias:cor:dimensions} lowers the sufficient ratio
to $\kappa\ge 15/4, 5/2, 9/4$ at $(p,D)=(2,3),(2,4),(3,2)$, and down to $80/49$
at $(2,\ge7)$ and $2$ at $(\ge3,\ge3)$.

At $p=D=2$ and $\kappa\ge9$, SM Theorem~\ref{bias:thm:finitebit} provides a
finite-bit counterpart by quantizing the tensors in the normalized product
basis for rational $\tau^2=(32\kappa^2)^{-1}$: for $L\ge4$ and rational
$0<\epsilon,\eta\le1/2$, the same output estimates the normalized squared norm
to relative error at most $\epsilon$ for the rounded tensors and
$\max\{\epsilon,2^{-N}\}$ for the coupled continuous tensors with probability
at least $1-\eta$, and for rational $\operatorname{Re}\mu,\operatorname{Im}\mu,\sigma$,
rescaling by $(32|\mu|^2)^N$ preserves these relative errors in the original
basis. As a complementary modification at zero mean and $p=D=2$, subdividing
each lattice edge with $k\ge8$ degree-two sites also yields a polynomial-time
relative norm algorithm (SM Theorem~\ref{small:thm:decorated}).

\section{Exponential sign cancellation and sampling separation}
\label{sec:sign}
\label{sec:phase}

The average sign of the standard virtual-index expansion does not separate
tractable instances from hard ones. Unlike Sec.~\ref{sec:strongbath} and
SM Sec.~\ref{app:growingD}, which group terms by the support of sites
deviating from their mean, here we expand $Z$ completely into individual
assignments of all ket and bra virtual indices. We first bound the cost of
sampling individual summands. We then allow the sampler to inspect the
input, re-gauge virtual bonds by arbitrary invertible matrices, and contract
spatial blocks exactly before sampling the remaining indices.
At zero mean and $p=2$, the average sign is exponentially small on every
graph with $D^{|E|/|V|}>\pi$ (Theorem~\ref{thm:phase}). This regime
includes one-dimensional rings with $D\ge4$---where exact contraction is
elementary---as well as the fixed-$D$, logarithmic-$D$, and polynomial-$D$
square-torus inputs on which our deterministic norm algorithms succeed
(Sec.~\ref{sec:coexistence} and SM Sec.~\ref{app:sign}). Eldar and Mehraban~\cite{eldarmehraban}
establish an analogous separation for permanents of random matrices whose
nonzero entry mean tends to zero with matrix size.

\subsection{Exponential sign cancellation under gauges and spatial grouping}

Write $N=|V|$ and $m=|E|$. For ket and bra bond assignments
$x,y\in\{1,\ldots,D\}^{E}$, write $x|_v,y|_v$ for their restrictions to the
bonds incident to $v$, and put
\[
 \begin{gathered}
  w(x,y)=\prod_{v\in V} E_v(x|_v,y|_v),\qquad Z=\sum_{x,y}w(x,y), \\
  Z_{\rm abs}=\sum_{x,y}|w(x,y)|,\qquad s=Z/Z_{\rm abs}.
 \end{gathered}
\]
Almost surely $0<Z\le Z_{\rm abs}$, so $s\in(0,1]$, and each summand
$w(x,y)$ can be computed in polynomial time. We first bound $s$ in a virtual
basis fixed before drawing the tensors (Theorem~\ref{thm:phase}), before
allowing arbitrary input-dependent invertible gauges and local block
contraction (Theorem~\ref{thm:invertiblegrouping}).

\begin{theorem}[Phase cancellation on a finite graph]
\label{thm:phase}
For $p=2$ on any finite graph without self-loops, in the notation above,
\begin{equation}
 \E_A\sqrt{s}\ \le\ \pi^{N/2}D^{-m/2}.
 \label{eq:phasegraph}
\end{equation}
On the square torus, put $\gamma_D=\log(D^2/\pi)>0$ for \mbox{$D\ge2$}.~Then
\begin{equation}
 \Prob_A\{s>e^{-\gamma_D N/2}\}\le e^{-\gamma_D N/4}.
 \label{eq:phaseprob}
\end{equation}
\end{theorem}
The proof bounds $Z_{\rm abs}$ from below via the arithmetic--geometric mean
inequality, uses the reciprocal Gram moments of SM Lemma~\ref{lem:gram} to
obtain $\E Z_{\rm abs}^{-1}\le D^{-2m}(\pi/2)^N$, and combines this with
$\E Z=2^ND^m$ by Cauchy--Schwarz (SM Sec.~\ref{app:sign}). On a ring, $m=N$
and the same sign bound decays exponentially at $D\ge4$, even though transfer
matrices give the exact norm in $O(ND^6)$ operations (SM Remark~\ref{rem:mps}).
The same argument extends to open square lattices and any integer $p>1$, while
a fractional-moment variant covers real Gaussian tensors and the $p=1$
amplitude expansion, whose sign is likewise exponentially small on the square
torus for all $D\ge2$ (SM Remark~\ref{rem:otherp}).

\paragraph{Variance of termwise importance sampling.}
For sampling with probabilities proportional to the absolute weights, the
average sign determines the relative variance~\cite{troyer}. More generally, for any (possibly instance-dependent) proposal distribution $q$
over configurations $\omega=(x,y)$ that is positive on every nonzero weight,
attaining relative RMS error $\epsilon_{\rm MC}$ with the unbiased estimator
$\widehat Z=M^{-1}\sum_{k=1}^M w(\omega_k)/q(\omega_k)$ for i.i.d.\ $\omega_k\sim q$
requires $M\ge\epsilon_{\rm MC}^{-2}(s^{-2}-1)$ samples
(SM Proposition~\ref{prop:sampling}). Pairing conjugate configurations via
$w(y,x)=\overline{w(x,y)}$ combines each off-diagonal pair into
$2\operatorname{Re}w(x,y)$ (equivalently replacing each weight by
$\operatorname{Re}w(x,y)$), which replaces $s$ by the real conjugate-paired
sign $s_{\mathbb R}=Z/Z_{\rm abs}^{\mathbb R}\ge s$, where
$Z_{\rm abs}^{\mathbb R}=\sum_{x,y}|\operatorname{Re}w(x,y)|$. Because phases
remain uniform off the diagonal $x=y$, exponential cancellation persists: with
$C_{1/2}=\Gamma(1/4)/(\sqrt\pi\,\Gamma(3/4))$, on the square torus one has
$\Prob\{s_{\mathbb R}>e^{-\gamma_DN/2}\}\le C_{1/2}^{2/5}e^{-\gamma_DN/10}$
over the random input tensors (SM Proposition~\ref{prop:realphase}). Under the
minimum-variance conjugate-paired proposal, the RMS lower bound upgrades to a
constant failure-probability bound for independent samples
(SM Proposition~\ref{prop:idealhp}). Moreover, the variance lower bound extends
to termwise proposals chosen adaptively from \mbox{earlier samples}
(SM Sec.~\ref{app:sign}).

\paragraph{Spatial block contraction and invertible virtual gauges.}
For a spatial partition $\mathcal P$, contract each block exactly
and let $W_{\mathcal P,G}(x,y)$ be the resulting weight at fixed
ket and bra indices on the bonds between blocks, in single-layer virtual
gauges $G$ (with conjugate gauges on the bra layer, preserving
$W_{\mathcal P,G}(y,x)=\overline{W_{\mathcal P,G}(x,y)}$).
The conjugate-paired sign is
\[
 s_{\mathcal P,G,\mathbb R}
 =\frac{Z}{\sum_{x,y}|\operatorname{Re}W_{\mathcal P,G}(x,y)|}.
\]
We omit $G$ from the notation when the basis is fixed. Let $\mathfrak P_B$
consist of all partitions in which each connected component of each
block has at most $B$ sites.

\begin{theorem}[Arbitrary invertible virtual gauges]
\label{thm:invertiblegrouping}
Fix $p,D\ge2$ and an integer $B\ge1$. On the square torus of $N=L^2$
sites with i.i.d.\ standard complex Gaussian tensors, apply
$G_e\in\mathrm{GL}(D,\mathbb C)$ and $G_e^{-1}$ at the two ends of
each ket virtual bond, with complex-conjugate gauges on the bra layer
(preserving $|\psi\rangle$ and $Z$). There are $c,c'>0$ depending only on $p,D,B$ such
that, for all sufficiently large $L$,
\[
 \Prob_A\!\left\{\sup_{G,\,\mathcal P\in\mathfrak P_B}
       s_{\mathcal P,G,\mathbb R}>e^{-cN}\right\}\le e^{-c'N}.
\]
The gauges and partition may depend on the entire input, with arbitrary
gauge condition numbers. For $B=B(N)=o(\log N/\log\log N)$ the supremum
is at most $2^{-g_N}$ with probability at least $1-e^{-g_N/4}$ for a
deterministic $g_N=N^{1-o(1)}$. The sampling bounds of
SM Corollary~\ref{cor:gaugeideal} apply to these grouped weights.
\end{theorem}
\paragraph{Proof idea: entangled three-wire corridor.}
An input-dependent oblique gauge $G_e\in\mathrm{GL}(D,\mathbb C)$ breaks
fixed-basis and unitary-gauge arguments because it can rescale singular
values arbitrarily across every cut between blocks. By Grassmannian dimension
counting, however, three parallel $D$-dimensional wires admit an entangled
subspace $S\subset(\mathbb C^D)^{\otimes3}$ such that both $S$ and $S^\perp$
stay bounded away from all product vectors:
$\|\Pi_S u\|,\|\Pi_{S^\perp}u\|\ge\gamma>0$ for every unit product state $u$.
We realize the orthogonal endpoint maps $\Pi_S$ and $\Pi_{S^\perp}$ on a
finite square-lattice gadget joined by three straight identity wires of
length at least $B+1$. Their coherent contraction vanishes
($\Pi_S\Pi_{S^\perp}=0$). Any admissible partition $\mathcal P\in\mathfrak P_B$, however, must cut each
wire at least once; picking one crossing bond $e_\ell$ on each wire
($\ell=1,2,3$) and summing all other crossing indices coherently (which can
only reduce the absolute grouped sum by the triangle inequality) inserts a
rank-one gauge idempotent
$P_{j_\ell}=G_{e_\ell}|j_\ell\rangle\langle j_\ell|G_{e_\ell}^{-1}$ on each
chosen bond. Every rank-one idempotent has eigenvalue $1$ and therefore
satisfies $\|P_{j_\ell}\|\ge1$ regardless of the condition number of
$G_{e_\ell}$. Factoring out the norms of the three wire idempotents from
$P_{j_1}\otimes P_{j_2}\otimes P_{j_3}$ leaves a unit-norm product rank-one
operator $|u\rangle\langle v|$ across the three wires, for which the corridor
map $\Pi_S(|u\rangle\langle v|)\Pi_{S^\perp}$ has norm
$\|\Pi_S u\|\|\Pi_{S^\perp}v\|\ge\gamma^2$ (whose square uniformly
lower-bounds the diagonal ket--bra terms on the cut wires). Typical i.i.d.\ Gaussian realizations
contain $\Theta(N)$ disjoint perturbations of this gadget with probability
$1-e^{-c'N}$, making the absolute grouped sum exponentially larger than $Z$
uniformly over all $G$ and $\mathcal P\in\mathfrak P_B$
(SM Sec.~\ref{app:invertiblegrouping}).

For $p=1$ the fixed-basis grouping bound still holds
(SM Theorem~\ref{thm:adaptivegrouping}). On the high-probability input event of
Theorem~\ref{thm:invertiblegrouping} for fixed $B$, the mean of $M$ independent
samples from the minimum-variance paired proposal has exponentially small
success probability if $M\le e^{(2-\delta)cN}$
for fixed $0<\delta<2$ and fixed relative tolerance in $(0,1)$
(SM Corollary~\ref{cor:gaugeideal}). For unrestricted unbiased proposals, by
contrast, large variance can be hidden in exponentially rare samples---allowing
a single sample to succeed with high probability if the proposal encodes a pilot
estimate of $Z$ (SM Proposition~\ref{prop:pairedproposalboundary})---which is
why Corollary~\ref{cor:adaptivegroupedseparation} states an RMS lower bound
rather than a failure-probability bound in that setting.

\subsection{Coexistence with polynomial-time norm approximation}
\label{sec:coexistence}

Condition on the input, virtual gauges $G$, and partition $\mathcal P$. If
$w_j$ is a paired real group weight, the importance sample $w_J/q_J$ with
$J\sim q$ has second moment $\sum_{j:q_j>0}w_j^2/q_j\ge(\sum_j|w_j|)^2$ for
every proposal positive on the nonzero weights. Equality holds at
$q_j\propto |w_j|$. Even with this optimal proposal, averaging $M$ independent samples gives
conditional relative mean-square error $(s_{\mathcal P,G,\mathbb R}^{-2}-1)/M$,
and orthogonality of conditionally unbiased increments extends this variance
lower bound to adaptive step-by-step choices of $\mathcal P,G,q$
(\mbox{SM Corollary~\ref{cor:gaugeideal}}).

\begin{corollary}[Efficient norm approximation and adaptive spatial grouping]
\label{cor:fixedDseparation}
\label{cor:adaptivegroupedseparation}
Fix a component size bound $B$ and dimensions $p,D\ge2$
with $(p,D)\ne(2,2)$. For each $\epsilon,\eta\in(0,1)$ and all sufficiently
large square tori, there is an input event of probability at least
$1-\eta-e^{-c'N}$ on which the deterministic algorithm achieves
$|\widehat Z/Z-1|\le\epsilon$ in $N(N/(\epsilon\eta))^{c_{p,D}}$ arithmetic
operations. On each such input, for every choice of invertible virtual bond gauges and
partition in $\mathfrak P_B$, unbiased importance sampling of whole
conjugate-paired groups requires at least
\[
 M\ \ge\ (e^{2cN}-1)/\epsilon_{\rm MC}^{2}
\]
samples for relative RMS error at most $\epsilon_{\rm MC}$. The partition,
gauges and full-support proposal may use the input and earlier samples.
The constants $c,c'>0$ depend only on $p,D,B$.

At $p=2,D\ge3$, for individual terms in a basis fixed in advance there
is also an explicit bound
at every $L\ge3$. Set $\gamma_D=\log(D^2/\pi)$. With input probability at
least $1-\eta-C_{1/2}^{2/5}e^{-\gamma_DN/10}$ the norm guarantee holds and
$s\le s_{\mathbb R}\le e^{-\gamma_DN/2}$. On this event the complex and
paired real estimators each require $M\ge(e^{\gamma_DN}-1)/\epsilon_{\rm MC}^2$,
and for $\epsilon_{\rm MC}\in(0,1)$ and
$M<(e^{\gamma_DN}-1)/(2\epsilon_{\rm MC}^2)$, SM Proposition~\ref{prop:idealhp}
gives failure probability at least $1/16$ for independent samples from the
ideal paired proposal.
\end{corollary}

The same-input comparison also holds at growing bond dimension
(SM Corollaries~\ref{cor:polylogsep} and~\ref{cor:explicitseparation}).

\section{Projected amplitudes and breakdown of cavity locality}
\label{sec:amplitudes}

Projecting all physical legs gives a single amplitude. The two-hole cavity
with all other sites active ($U=V\setminus\{v,w\}$) is then a pure state on
the virtual legs of the holes [Fig.~\ref{fig:cavity-mechanism}(d)]. If $P$ denotes the purity of either one-hole marginal, testing on the
joint pure state gives $\|\Delta_U(v,w)\|_1\ge2(1-P)$
(SM Proposition~\ref{prop:pure}). Distant holes can therefore retain
correlations through the entanglement of their shared state.

\subsection{Two holes under replica weighting}
\label{sec:replicaorder}

For two nonadjacent holes $v,w$, write $\Phi$ for the unnormalized
single-layer contraction with their legs open, viewed as an operator between
the virtual spaces of the two holes, and set
$Y=(\Tr\Phi\Phi^\dagger)^2$ and $X=PY$. Reweighting the Gaussian inputs by
$Y/\E Y$ replaces the mean purity by $\E X/\E Y$. Wick contraction
identifies this ratio with $(1-m)/(1+m)$, where $m$ is the two-point
function of the zero-field square-lattice Ising model at coupling
$\tfrac12\log D$ (SM Lemma~\ref{lem:replicaidentity}).

\begin{proposition}[Replica-weighted amplitude correlations]
\label{prop:replicaorder}
Let $p=1$, take nonadjacent holes $v,w$ with all other sites active, and
use the replica-weighted law $Q(dA)=Y\,\Prob(dA)/\E Y$.
On every square torus of side $L\ge6$ and for every integer $D\ge3$,
\[
 \E_QP<1/7,\qquad \E_Q\norm{\Delta_U(v,w)}_1>12/7 .
\]
At $D=2$ there are constants $C,c>0$ independent of $L,v,w$ such that
$\E_Q\norm{\Delta_U(v,w)}_1\le C e^{-c d(v,w)}$.
\end{proposition}

The Ising critical bond dimension is $1+\sqrt2$~\cite{onsager}.
The square-torus conclusion also persists for any fixed number of
prescribed traced qubits, with constants that can depend on their number
(SM Propositions~\ref{prop:mixedreplica} and~\ref{amp:prop:mixedclustercut}).

\subsection{Two holes and the last prefix under the original law}

Because the replica law $Q$ tilts toward large-norm realizations, establishing
an obstruction for our contraction algorithm requires returning to the original
unweighted Gaussian law $\Prob$, both for two distant holes and for the final
row-major prefix actually queried by Definition~\ref{def:apl}. At the final
row-major site $v$, the full cavity $\hat\rho_v[U]$ with $U=V\setminus\{v\}$
contracts all other sites and is pure, whereas the radius-$r$ cavity
$\hat\rho_v[S]$ with $S=B_r(v)\setminus\{v\}$ traces the virtual legs leaving
$B_r(v)$ and can be mixed. Write $P_r=\Tr(\hat\rho_v[S]^2)$ for its purity,
$G_r=\|\hat\rho_v[U]-\hat\rho_v[S]\|_1$ for its trace-norm distance from the
full cavity, and
$\delta_r^{\mathrm{ins}}=\E_{\Prob}[\log R(v\mid S)-\log R(v\mid U)]$ for
the signed final-prefix insertion gap. Since $\log R(v\mid U)$ has the law
of $\log E_1$ for a standard exponential variable $E_1\sim\mathrm{Exp}(1)$
(mean $-\gamma_{\rm E}$, minus Euler's constant) while
$\log R(v\mid S)$ concentrates near $0$ when $P_r\to0$, mixedness forces
$\delta_r^{\mathrm{ins}}$ away from zero (SM Proposition~\ref{amp:prop:lastprefix}).

\begin{theorem}[Original-law amplitude obstruction at every fixed volume power]
\label{amp:thm:finitepowers}
Fix a positive integer $h$. Take $p=1$ on the square torus under the original i.i.d.\ Gaussian law.
Let $P$ be either the purity at one of two nonadjacent holes on a torus
of side $L\ge6$ with every other site active ($n=L^2-2$), or the
truncated final-prefix purity $P_r$ for
$1\le r<L/4$ ($n=2r(r+1)$; SM Proposition~\ref{amp:prop:lastprefix}).
In both cases there are $D_h<\infty$ and positive
constants $c_h,C_h$ independent of size and distance such that
\[
 \E_{\Prob}(1-P)\ge c_h\exp(-C_h n D^{-h}),\qquad D\ge D_h .
\]
Consequently the square two-hole torus has a constant original-law
lower bound on $\E_{\Prob}\|\Delta_U(v,w)\|_1$ at $N\le D^h$. The last actual prefix
has constant original-law lower bounds on $\E_{\Prob} G_r$ and on the signed
insertion gap $\delta_r^{\mathrm{ins}}$ [SM Eq.~\eqref{amp:eq:lastprobe}] for
$1\le r<L/4$, $r\le D^{h/2}$. The constants can depend on $h$. In fact, uniformly for $n\le D^h$,
$\E_{\Prob}P\to0$ as $D\to\infty$. Both mean trace-norm errors
($\E_{\Prob}\|\Delta_U(v,w)\|_1$ and $\E_{\Prob}G_r$) then
tend to two, and the signed final-prefix insertion gap
$\delta_r^{\mathrm{ins}}$ tends to Euler's constant $\gamma_{\rm E}$
(SM Sec.~\ref{amp:sec:edgecorrect}; see SM Corollary~\ref{amp:cor:insertionexpansion}
for the $D^{-4}$ and $D^{-6}$ corrections).
\end{theorem}

The transfer back to the Gaussian law uses local positive rescalings,
which leave a normalized cavity invariant. Correcting fluctuations on
successively larger patches bounds the replica weights for each fixed
volume exponent $h$ (SM Sec.~\ref{amp:sec:edgecorrect}). In the two-hole
geometry the leading mean purity is $2D^{-4}$, and in the punctured
radius-$r$ ball $S$ it is $D^{-4}$. Even after tracing $k$ prescribed physical
qubits, the mean trace-norm obstruction tends to two when $2^k\le D^{8-\delta}$
for two holes or $2^k\le D^{4-\delta}$ for the final prefix, for fixed
$\delta>0$ under the same volume bounds
(SM Theorem~\ref{amp:thm:mixedpurity}). For the last prefix only the
ball volume enters the estimate: taking $r$ proportional to $\log N$
gives a truncation obstruction throughout $D\ge(\log N)^\alpha$ for
each fixed $\alpha>0$ (by choosing $h>2/\alpha$ so that
$n=2r(r+1)=O(\log^2 N)\le D^h$).

\begin{figure*}[tbp]
\centering
\begin{tikzpicture}
\definecolor{w18}{HTML}{12356B}
\definecolor{w14}{HTML}{256BB8}
\definecolor{w10}{HTML}{1B9E8A}
\definecolor{w06}{HTML}{E08E26}
\begin{groupplot}[
 group style={group size=2 by 1,horizontal sep=1.35cm},
 width=0.475\textwidth,height=0.355\textwidth,
 tick label style={font=\scriptsize},
 label style={font=\footnotesize},
 tick align=inside,
 major tick length=3pt,
 minor tick length=1.6pt,
 grid=major,grid style={black!8,line width=0.3pt},
 axis line style={black!65,line width=0.55pt},
 legend style={font=\scriptsize,draw=none,fill=none,
   inner sep=1.5pt,row sep=-1pt},
 legend image post style={xscale=0.75},
 legend cell align=left,
 title style={font=\footnotesize,yshift=-3pt}]

\nextgroupplot[
 xmode=log,ymode=log,xmin=1.8,xmax=25,ymin=1e-4,ymax=3,
 xtick={2,3,4,6,8,12,16,22},xticklabels={2,3,4,6,8,12,16,22},
 xminorticks=false,yminorticks=true,
 xlabel={circumference $W$},ylabel={$\Delta(W)=\gamma_1-\gamma_2$},
 title={(a)~Transfer-matrix Lyapunov gap},
 legend style={at={(0.02,0.02)},anchor=south west,font=\fontsize{6.6}{7.8}\selectfont,
   draw=none,fill=none,inner sep=1pt,row sep=-1.5pt}]

\addplot[color=sD,line width=0.95pt,mark=diamond*,mark size=1.6pt,
  error bars/.cd,y dir=both,y explicit,error bar style={line width=0.45pt}] coordinates {
  (2,0.79828) +- (0,0.00139) (3,0.929207) +- (0,0.00117) (4,1.00762) +- (0,0.00117) (5,1.02848) +- (0,0.00164)
  (6,1.0303) +- (0,0.00113) (7,1.02747) +- (0,0.00108) (8,1.02835) +- (0,0.00203) (9,1.02102) +- (0,0.0023)
};
\addlegendentry{norm, $D=2$}

\addplot[color=sB,line width=0.95pt,mark=square*,mark size=1.35pt,
  error bars/.cd,y dir=both,y explicit,error bar style={line width=0.45pt}] coordinates {
  (2,0.247879) +- (0,0.00299) (3,0.146977) +- (0,0.0028) (4,0.115947) +- (0,0.00225) (5,0.0856177) +- (0,0.00222)
  (6,0.0733563) +- (0,0.00209) (7,0.0649114) +- (0,0.00177) (8,0.055512) +- (0,0.000861) (9,0.0493883) +- (0,0.00105)
  (10,0.0415075) +- (0,0.00119) (11,0.0400079) +- (0,0.0012) (12,0.037778) +- (0,0.00157) (13,0.0326712) +- (0,0.00147)
  (14,0.0308392) +- (0,0.0028) (15,0.0280168) +- (0,0.00163) (16,0.0324162) +- (0,0.00185) (17,0.0264993) +- (0,0.00209)
  (18,0.0274083) +- (0,0.00203)
};
\addlegendentry{amp., $D=2$ (real)}

\addplot[color=sA,line width=0.95pt,mark=*,mark size=1.4pt,
  error bars/.cd,y dir=both,y explicit,error bar style={line width=0.45pt}] coordinates {
  (2,0.207861) +- (0,0.0017) (3,0.133995) +- (0,0.00249) (4,0.0991946) +- (0,0.000996) (5,0.0755696) +- (0,0.00149)
  (6,0.0658307) +- (0,0.00138) (7,0.0548015) +- (0,0.0018) (8,0.0469518) +- (0,0.0015) (9,0.042078) +- (0,0.00103)
  (10,0.0389306) +- (0,0.00151) (11,0.0349289) +- (0,0.00113) (12,0.0328349) +- (0,0.000912) (13,0.0279077) +- (0,0.000927)
  (14,0.0256378) +- (0,0.000744) (15,0.0250418) +- (0,0.00081) (16,0.0238428) +- (0,0.000745) (17,0.022453) +- (0,0.000776)
  (18,0.0213543) +- (0,0.000878) (19,0.0203508) +- (0,0.000942) (20,0.0186887) +- (0,0.000974) (21,0.0152703) +- (0,0.0011)
  (22,0.0172577) +- (0,0.00168)
};
\addlegendentry{amp., $D=2$}

\addplot[color=sC,line width=0.95pt,mark=triangle*,mark size=1.6pt,
  error bars/.cd,y dir=both,y explicit,error bar style={line width=0.45pt}] coordinates {
  (2,0.07389) +- (0,0.00221) (3,0.0272343) +- (0,0.000808) (4,0.0156633) +- (0,0.00139) (5,0.0075334) +- (0,0.000679)
  (6,0.00530812) +- (0,0.000323) (7,0.00321538) +- (0,0.000308) (8,0.00254858) +- (0,0.000333)
  (9,0.000962996) +- (0,0.0000884) (10,0.000674778) +- (0,0.000137)
};
\addlegendentry{amp., $D=3$}

\addplot[black!60,dashed,line width=0.65pt,domain=3.5:22,samples=2,forget plot] {0.20/x};
\node[font=\scriptsize,text=black!75,anchor=north,align=center] at (axis cs:13.8,0.0135) {$\propto 1/W$\\[-1pt]\textcolor{sA!90!black}{\scriptsize($W\Delta\!\approx\!0.386$)}};
\node[font=\scriptsize,text=sD!85!black,anchor=west] at (axis cs:10.0,1.02) {$\xi\approx1$};
\addplot[sC!75!black,densely dotted,line width=0.7pt,domain=2.2:10.4,samples=30,forget plot] {0.1955*pow(0.544,x)};
\node[font=\scriptsize,text=sC!85!black,anchor=west] at (axis cs:10.8,0.00085) {$\sim 0.54^W$};

\nextgroupplot[
 ymode=log,xmin=0,xmax=100,ymin=0.008,ymax=2.6,
 xtick={0,20,40,60,80,100},
 yminorticks=true,
 xlabel={hole separation $d$},ylabel={$\E\,|\log Q_U(v,w)|$},
 title={(b)~Two-hole cross-ratio (amplitude, $D=2$)},
 every mark/.append style={line width=0.25pt},
 legend columns=2,legend pos=north east,
 legend style={/tikz/every even column/.append style={column sep=6pt}}]

\addplot[color=w18,line width=0.9pt,mark=*,mark size=0.9pt] coordinates {
  (1,0.8413) (2,0.7817) (3,0.7628) (4,0.8042) (5,0.826) (6,0.7887) (7,0.7484) (8,0.7381)
  (9,0.7213) (10,0.7456) (12,0.7243) (16,0.6648) (20,0.6333) (24,0.5445) (28,0.55) (32,0.5495)
  (36,0.5176) (40,0.4721) (44,0.4672) (48,0.4624) (52,0.4564) (56,0.4065) (60,0.3804) (64,0.3992)
  (68,0.3658) (72,0.356) (76,0.323) (80,0.3047) (84,0.2606) (88,0.2514) (92,0.2369) (96,0.2313)
  (100,0.2)
};
\addlegendentry{$W=18$}

\addplot[color=w14,line width=0.9pt,mark=square*,mark size=0.9pt] coordinates {
  (1,0.9087) (2,0.8596) (3,0.8424) (4,0.8195) (5,0.7988) (6,0.7733) (7,0.7826) (8,0.7487)
  (9,0.7451) (10,0.6884) (12,0.7103) (16,0.656) (20,0.6215) (24,0.5302) (28,0.4978) (32,0.4749)
  (36,0.4404) (40,0.3956) (44,0.3769) (48,0.3594) (52,0.3249) (56,0.3198) (60,0.2972) (64,0.2781)
  (68,0.2642) (72,0.2601) (76,0.2209) (80,0.2252) (84,0.2031) (88,0.1996) (92,0.1893) (96,0.1839)
  (100,0.1715)
};
\addlegendentry{$W=14$}

\addplot[color=w10,line width=0.9pt,mark=triangle*,mark size=1.05pt] coordinates {
  (1,0.832) (2,0.7226) (3,0.6685) (4,0.6769) (5,0.637) (6,0.6075) (7,0.6029) (8,0.609)
  (9,0.5743) (10,0.5649) (12,0.5272) (16,0.4627) (20,0.4287) (24,0.399) (28,0.3627) (32,0.3231)
  (36,0.2965) (40,0.2819) (44,0.2582) (48,0.2294) (52,0.2181) (56,0.1896) (60,0.1628) (64,0.1475)
  (68,0.1393) (72,0.1298) (76,0.1184) (80,0.09945) (84,0.1001) (88,0.09048) (92,0.08427) (96,0.07554)
  (100,0.05875)
};
\addlegendentry{$W=10$}

\addplot[color=w06,line width=0.9pt,mark=diamond*,mark size=1.05pt] coordinates {
  (1,0.7776) (2,0.7339) (3,0.7107) (4,0.6579) (5,0.62) (6,0.5929) (7,0.6012) (8,0.5506)
  (9,0.514) (10,0.4896) (12,0.4362) (16,0.3659) (20,0.3168) (24,0.2785) (28,0.2172) (32,0.1824)
  (36,0.1631) (40,0.1344) (44,0.1106) (48,0.09137) (52,0.07725) (56,0.06933) (60,0.06017) (64,0.05647)
  (68,0.04615) (72,0.04017) (76,0.03637) (80,0.03151) (84,0.02742) (88,0.0215) (92,0.01738) (96,0.01521)
  (100,0.01024)
};
\addlegendentry{$W=6$}
\end{groupplot}

\begin{axis}[
 at={(group c2r1.south west)},anchor=south west,
 xshift=0.74cm,yshift=0.52cm,
 width=0.220\textwidth,height=0.155\textwidth,
 axis background/.style={fill=white,fill opacity=0.95},
 ymode=log,xmin=0,xmax=12,ymin=0.025,ymax=1.45,
 xtick={0,4,8,12},ytick={0.1,1},yticklabels={$10^{-1}$,$10^0$},
 tick align=inside,major tick length=2pt,yminorticks=false,
 tick label style={font=\tiny},
 label style={font=\tiny},
 xlabel={$d/W$},xlabel style={yshift=3pt},
 grid=major,grid style={black!7,line width=0.25pt},
 axis line style={black!60,line width=0.45pt}]
\addplot[color=w18,line width=0.7pt] coordinates {
  (0.056,0.8413) (0.111,0.7817) (0.167,0.7628) (0.222,0.8042) (0.278,0.826) (0.333,0.7887) (0.389,0.7484) (0.444,0.7381)
  (0.500,0.7213) (0.556,0.7456) (0.667,0.7243) (0.889,0.6648) (1.111,0.6333) (1.333,0.5445) (1.556,0.55) (1.778,0.5495)
  (2.000,0.5176) (2.222,0.4721) (2.444,0.4672) (2.667,0.4624) (2.889,0.4564) (3.111,0.4065) (3.333,0.3804) (3.556,0.3992)
  (3.778,0.3658) (4.000,0.356) (4.222,0.323) (4.444,0.3047) (4.667,0.2606) (4.889,0.2514) (5.111,0.2369) (5.333,0.2313)
  (5.556,0.2)
};
\addplot[color=w14,line width=0.7pt] coordinates {
  (0.071,0.9087) (0.143,0.8596) (0.214,0.8424) (0.286,0.8195) (0.357,0.7988) (0.429,0.7733) (0.500,0.7826) (0.571,0.7487)
  (0.643,0.7451) (0.714,0.6884) (0.857,0.7103) (1.143,0.656) (1.429,0.6215) (1.714,0.5302) (2.000,0.4978) (2.286,0.4749)
  (2.571,0.4404) (2.857,0.3956) (3.143,0.3769) (3.429,0.3594) (3.714,0.3249) (4.000,0.3198) (4.286,0.2972) (4.571,0.2781)
  (4.857,0.2642) (5.143,0.2601) (5.429,0.2209) (5.714,0.2252) (6.000,0.2031) (6.286,0.1996) (6.571,0.1893) (6.857,0.1839)
  (7.143,0.1715)
};
\addplot[color=w10,line width=0.7pt] coordinates {
  (0.1,0.832) (0.2,0.7226) (0.3,0.6685) (0.4,0.6769) (0.5,0.637) (0.6,0.6075) (0.7,0.6029) (0.8,0.609)
  (0.9,0.5743) (1.0,0.5649) (1.2,0.5272) (1.6,0.4627) (2.0,0.4287) (2.4,0.399) (2.8,0.3627) (3.2,0.3231)
  (3.6,0.2965) (4.0,0.2819) (4.4,0.2582) (4.8,0.2294) (5.2,0.2181) (5.6,0.1896) (6.0,0.1628) (6.4,0.1475)
  (6.8,0.1393) (7.2,0.1298) (7.6,0.1184) (8.0,0.09945) (8.4,0.1001) (8.8,0.09048) (9.2,0.08427) (9.6,0.07554)
  (10.0,0.05875)
};
\addplot[color=w06,line width=0.7pt] coordinates {
  (0.167,0.7776) (0.333,0.7339) (0.500,0.7107) (0.667,0.6579) (0.833,0.62) (1.000,0.5929) (1.167,0.6012) (1.333,0.5506)
  (1.500,0.514) (1.667,0.4896) (2.000,0.4362) (2.667,0.3659) (3.333,0.3168) (4.000,0.2785) (4.667,0.2172) (5.333,0.1824)
  (6.000,0.1631) (6.667,0.1344) (7.333,0.1106) (8.000,0.09137) (8.667,0.07725) (9.333,0.06933) (10.000,0.06017) (10.667,0.05647)
  (11.333,0.04615) (12.000,0.04017)
};
\addplot[black!65,dashed,line width=0.6pt,domain=2.0:11.5,samples=2] {0.62*exp(-0.24*x)};
\node[font=\tiny,text=black!75,anchor=north east] at (axis cs:11.7,1.25) {$\propto e^{-0.24\,d/W}$};
\end{axis}
\end{tikzpicture}
\caption{(a)~Top Lyapunov gap $\Delta(W)=\gamma_1-\gamma_2$ (inverse decay
length) versus cylinder circumference $W$, for complex Gaussian entries except
where marked real; error bars show one standard error, points within two
standard errors of zero are omitted ($D=3$, $W=11,12$), and reference guides
indicate $1/W$ scaling ($W\Delta\approx0.386$) and the $D=3$ exponential drop
($\sim0.54^W$). (b)~Mean absolute log cross-ratio of the $p=1$, $D=2$
amplitude versus axial hole separation $d$ on $W\times104$ cylinders with
$U=V\setminus\{v,w\}$ and both holes in the same row ($400$ instances for
$W=6,10,14$; $200$ for $W=18$); inset: collapse of the same data versus
$d/W$ with slope $-0.24\,d/W$.}
\label{fig:xi}
\end{figure*}
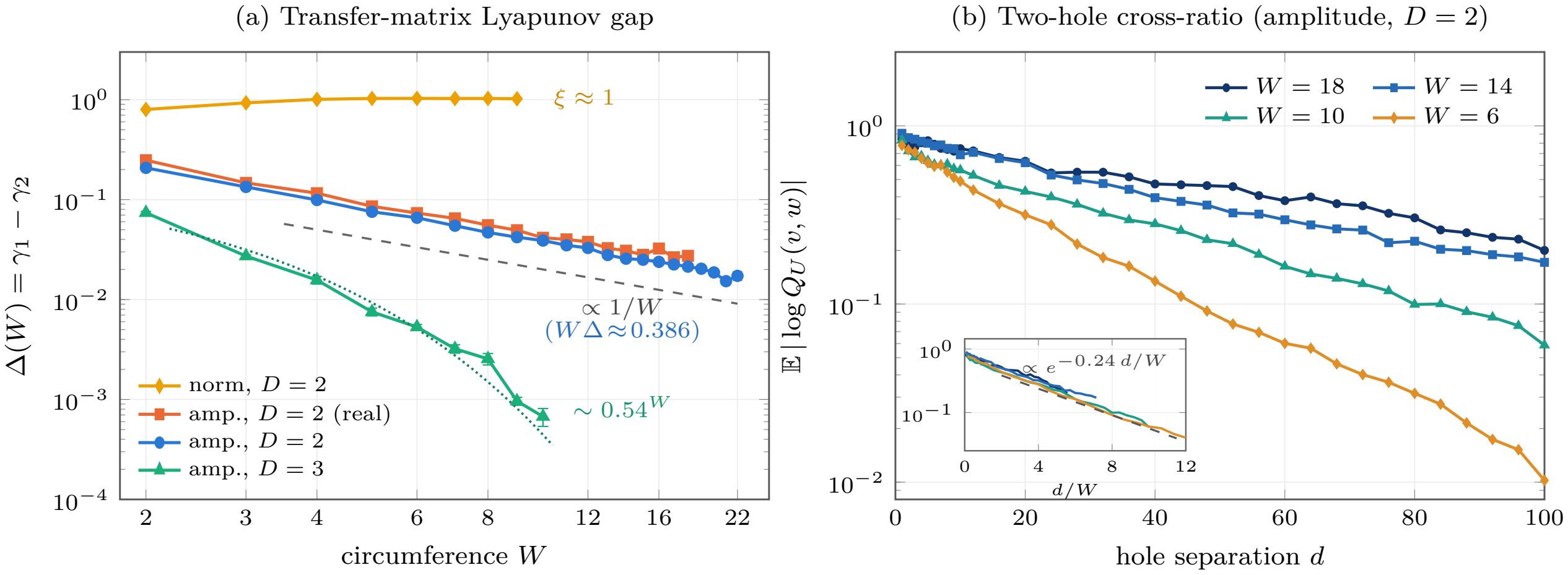

\subsection{Finite-cylinder numerical diagnostics}
\label{sec:ampnumerics}

At fixed $D$ we estimate the axial decay length $\xi(W)$ on a cylinder
of circumference $W$ under the original Gaussian law. It is the inverse
of the gap $\Delta(W)=\gamma_1-\gamma_2$ between the two largest Lyapunov
exponents of the column transfer matrices. For the complex $D=2$ amplitude,
a constant fit to $W\Delta(W)$ gives $0.386\pm0.002$ over $4\le W\le20$ (with
robustness widths $W=21,22$ included in Fig.~\ref{fig:xi}(a)), consistent with
$\xi(W)\propto W$ on these widths; real Gaussian entries exhibit the same $1/W$
scaling with $W\Delta(W)\approx0.44$ over $4\le W\le18$. By contrast, for the
$D=2$ norm the measured $\xi$ stays local, ranging from $0.97$ to $0.99$ to two
decimal places over $4\le W\le9$. On long cylinders ($L_x=104$) with
$U=V\setminus\{v,w\}$, the typical rate of $|\log Q_U(v,w)|$ matches
$\Delta(W)$, whereas the mean $\E|\log Q_U(v,w)|$ decays more slowly, at about
$0.24/W$ per site over $d=20,\dots,100$, due to sample-to-sample fluctuations
[Fig.~\ref{fig:xi}(b), SM Table~\ref{tab:xi}].

At $D=3$ the amplitude gap decreases by a fitted factor of about $0.54$ per
unit width over $2\le W\le7$, and the larger-width data through $W=10$ continue
this rapid drop before falling within two standard errors of zero at $W=11,12$
[Fig.~\ref{fig:xi}(a)]. On cylinders of length $L_x=14$ at hole separation
$d=10$, the quenched mean one-hole purity $\E P$ and the annealed ratio
$\E X/\E Y$ closely track each other, giving $0.120$ and $0.140$ at
$(D,W)=(3,7)$, and $0.084$ and $0.086$ at $(4,4)$ (SM Table~\ref{tab:purity}).
The original-law thermodynamic behavior at fixed $D$ and the complexity of
relative amplitude approximation there remain open.

\section{Readout noise, cavity locality, and classical sampling}
\label{sec:readout-locality}

In contrast to the noiseless full projection of Sec.~\ref{sec:amplitudes},
imperfect readout prevents the local physical bath from disappearing
completely even when every spin is measured. We consider the $L\times L$
square torus ($L\ge3$) with physical dimension $p=2$ and independent standard
complex Gaussian site tensors, measuring every qubit in a basis fixed before
the draw. A detector independently flips each outcome
with probability $q\in[0,1/2]$~\cite{maciejewskireadout}. Reporting $a\in\{0,1\}$
inserts the physical effect [Fig.~\ref{fig:cavity-mechanism}(a)]
\[
 E_a=(1-q)|a\rangle\langle a|+q|1-a\rangle\langle1-a|.
\]
A noiseless report ($q=0$) selects the rank-one physical projector
$|a\rangle\langle a|$. At $q=1/2$ both effects are $I_2/2$, and the reported
bits are independent fair coins.

For a prescribed history let $W_x$ be the reported effect at site $x$,
or $I_2/2$ at an unread site, so that $\Tr W_x=1$. Replacing the traced
double tensor $M_x$ by
$M_x(W_x)=\sum_{s,t}(W_x)_{ts}|a_{x,s}\rangle\langle a_{x,t}|$ keeps
$\E M_x(W_x)=I$, while centering $N_x=M_x(W_x)-I$ defines the support
activities $Y_S=D^{-|E|}\Contr[N_x\ (x\in S);\ I\ (x\notin S)]$ (the analogue
of Lemma~\ref{lem:support}). The same single-site Gaussian pairing then gives
\[
 \E|Y_S|^2=D^{-|\partial S|}\prod_{x\in S}\Tr W_x^2 .
\]
Each reported site therefore contributes
\begin{equation}
 \nu_q=\Tr E_a^2=(1-q)^2+q^2,\qquad \lambda_q=-\log \nu_q .
 \label{eq:readout-purity}
\end{equation}
For $q>0$ this factor is strictly below one, so the second moment decays
with the number of sites in the support even when every qubit is reported.

\subsection{Classical simulation of the full readout record}
\label{sec:readout-sampler}

For a given tensor draw $A$, let $P_A$ be the noisy Born law and $h$ the
reports preceding the next site $v$ in a fixed order. To approximate
$P_A(\cdot\mid h)$, contract $B_R(v)$ with $E_a$ ($a\in\{0,1\}$) at $v$ and the
reported effects from $h$ inside $B_R(v)$, tracing unread physical legs and
exposed virtual bonds, and normalize. Denote this law by
$P_{A,R}(\cdot\mid h)$. For each fixed $0<q<1/2$ and sufficiently large
fixed $D$, there are $C=C(D,q)$ and $0<\vartheta=\vartheta(D,q)<1$ such~that
\[
 \E_A\sum_h P_A(h)\,\operatorname{TV}\!\left(
 P_A(\cdot\mid h),P_{A,R}(\cdot\mid h)\right)
 \le C(1-2q)\vartheta^R
\]
uniformly in the torus size, ordering and step (explicitly, $D\ge64$ and
$D^2\lambda_q\ge48$ yield $\vartheta=e^{-\lambda_q/8}$; SM
Theorem~\ref{thm:readout-born-locality}). Here $P_A(h)$ is the true history
probability on input $A$; the mean cavity trace distance also decays
exponentially along these histories at large fixed $D$
(\mbox{SM Theorem~\ref{thm:readout-tilted-cavity}}).

Equation~\eqref{eq:readout-purity} controls a fixed report string, whereas
sequential sampling queries histories drawn from the input-dependent law
$P_A(h)$. Weighting the conditional error by $P_A(h)$ cancels one
partition-function denominator in $P_A(h)|P_A(a\mid h)-P_{A,R}(a\mid h)|$ and
allows a direct one-root connected expansion around the next site $v$. The
centered effect $E_a-I_2/2=(1-2q)(|a\rangle\langle a|-I_2/2)$ extracts the
overall factor $1-2q$ at $v$. Each nonroot site on a surviving support pays
at most $\nu_q^{1/2}<1$ in the four-copy estimate (an eight-copy comparison
against fully traced sites reaches $D\ge6$ near $q=1/2$), while outside the
support the completeness identity $E_0+E_1=I_2$ averages all report strings
pointwise to one (SM Sec.~\ref{app:readout-born-bound}).

\begin{corollary}[Sampling all reported qubits]
\label{cor:readout-sampler}
Fix $p=2$ and $0<q\le1/2$ on the $L\times L$ square torus ($L\ge3$, $N=L^2$).
For every sufficiently large fixed $D$, any prescribed single-qubit measurement
bases, and all $\epsilon,\eta\in(0,1)$, a classical algorithm samples an
$N$-bit string within total variation $\epsilon$ of the complete noisy Born law
with input probability at least $1-\eta$, in $\mathrm{poly}(N,\epsilon^{-1},\eta^{-1})$
arithmetic time. The same guarantee holds in each finite-$D$ range of SM
Theorem~\ref{thm:readout-born-locality} (including $D\ge16$ for $q\ge1/16$,
$D\ge13$ for $q\ge2/25$, and down to $D\ge6$ near $q=1/2$). At $q=1/2$
independent fair bits are exact for every input and every $D$.
\end{corollary}

\begin{proof}
Draw each bit from the radius-$R$ conditional. Couple it maximally to
the exact next bit while the two histories agree. For each input the
probability of a first disagreement is at most the sum of the one-step
errors averaged over exact histories. The expected total variation of
the joint laws is therefore at most $NC(1-2q)\vartheta^R$. For $q<1/2$,
choose $R=O_{D,q}(\log(N/(\epsilon\eta)))$ to make this at most
$\epsilon\eta$ and apply Markov's inequality over the tensors. Each ball
has contraction width $O(R+1)$, costing $D^{O(R+1)}\mathrm{poly}(R+1)$;
when the chosen $R$ satisfies $R\ge L/2$, the algorithm instead contracts the
full torus directly in width $O(L)=O(R+1)$ with zero error.
\end{proof}

Equivalently, $E_a=(1-2q)|a\rangle\langle a|+2q(I_2/2)$ keeps each ideal
outcome with probability $1-2q$ and replaces the rest by fair coins (a local
traced bath), flipping each bit with probability $q$
(cf.\ noisy IQP sampling~\cite{bremnerreadout}).

\section{The undecorated zero-mean regime at \texorpdfstring{$p=D=2$}{p=D=2}}
\label{sec:frontier}

On the undecorated $L\times L$ torus ($N=L^2$) with zero-mean i.i.d.\ complex
Gaussian tensors at $p=D=2$, the traced physical legs still act as a bath,
but polynomial-time relative approximation of $Z$ remains open.

\subsection{Actual-prefix locality conjecture and conditional tractability}
\label{sec:conjM}

\begin{conjecture}[Actual-prefix locality at $p=D=2$; open]
\label{conj:M}
The zero-mean i.i.d.\ Gaussian PEPS at $p=D=2$ on the $L\times L$ torus satisfies
actual-prefix locality (Definition~\ref{def:apl}) for some $C,\beta>0$.
\end{conjecture}

\begin{corollary}[Conditional]
\label{cor:M}
If Conjecture~\ref{conj:M} holds, then for every $\epsilon,\eta\in(0,1)$ a
deterministic algorithm approximates the squared norm $Z$ of the zero-mean
$p=D=2$ PEPS on the torus to relative error $\epsilon$, with failure
probability at most $\eta$, in arithmetic
time~$\mathrm{poly}(N,\epsilon^{-1},\eta^{-1})$.
\end{corollary}

The corollary follows from Theorem~\ref{thm:A}. Each fixed initial row
does exhibit exponential forgetting, with a decay rate depending on its
depth (SM Theorem~\ref{thm:prefixstrip}), while uniform control of the bulk
prefixes remains open. Direct exact-contraction diagnostics on cylinders of
circumference $W=6,8,10$ with traced top legs support Conjecture~\ref{conj:M}:
the mean actual-prefix trace-norm error is nearly width-independent and decays
by roughly a factor of $0.48$ per unit radius (from $0.195$ at $r=1$ to $0.022$
at $r=4$ for $W=10$, versus slow decay from $0.52$ to $0.27$ for the $p=1$
amplitude; SM Table~\ref{tab:prefix}), alongside partial-measurement decay
diagnostics at $D=2$ in SM Tables~\ref{tab:fraction} and~\ref{tab:fill}.

\begin{theorem}[Log norm per site on the full torus]
\label{thm:striplog}
At zero mean and $p=D=2$ on the $L\times L$ square torus ($L\ge3$, $N=L^2$),
a deterministic polynomial-arithmetic-time estimator $\widehat\ell$ for
$\log Z$ achieves, with probability at least $1-\eta$ ($0<\eta<1$) under the
original Gaussian law,
\[
 \frac{|\widehat\ell-\log Z|}{N}
 \le O\!\left(\frac1{\log N}+\frac{\log(2/\eta)}{N}\right).
\]
\end{theorem}

Removing every $(w+1)$st row with $w=\min\{L-1,\lceil\log N\rceil\}$, keeping
the normalized trace $\Tr(M_v)/16$ on $\Hs_v=\mathbb C^{16}$ at deleted sites,
and contracting the remaining strips exactly yields $\widehat\ell$ via a
two-sided restoration bound (SM Proposition~\ref{frontier:prop:stripwidth}),
with multiplicative uncertainty $\exp[O(N/\log N)]$ at fixed confidence.

\subsection{A limitation of local products}
\label{sec:separatorcancel}

Theorem~\ref{thm:A}'s telescoping estimator is a single product of radius-$r$
local factors. Even sums of $K$ such products fail at relative accuracy when
$r$ and $K$ are small, showing that near-logarithmic radius is unavoidable for
local-product estimators at $p=D=2$.

\begin{theorem}[Sums of signed local products]\label{thm:signedlocalproducts}
Let $Z$ be the squared norm on the $L\times L$ square torus under the
original i.i.d.\ Gaussian law $\Prob$ at $p=D=2$, and let $N=L^2$.
Let $\widehat Z$ be a sum of $K\ge1$ finite products of
complex-valued measurable factors. Each factor and its radius-$r$
ball are specified before the input is drawn, and the factor depends
only on the tensors in that ball. Suppose $r$ is a positive integer
and, as $L\to\infty$,
\[
 r=o(\log N/\log\log N),\qquad K^2(r+1)=o(\log N).
\]
For every fixed $0<\epsilon<1$,
\[
 \Prob\bigl(|\widehat Z/Z-1|<\epsilon\bigr)\longrightarrow0,
 \qquad \liminf_{N\to\infty}\E|\widehat Z/Z-1|\ge1 .
\]
\end{theorem}

Varying the ends of disjoint tubes yields a matrix of exact norms to which
each local product contributes rank at most one
(SM Sec.~\ref{app:signedlocalproducts}). The mean relative error achievable
by a single product remains open, for example at
$r=\lfloor\log N/\sqrt{\log\log N}\rfloor$ and at $r=\lceil\log N\rceil$
(the radius scale used in Theorem~\ref{thm:A}).

\section{Discussion}
\label{sec:discussion}

Exponential decay of the mean error from truncating cavities suffices for
polynomial-time relative norm approximation (Theorem~\ref{thm:A}).
For the zero-mean Gaussian square torus, Table~\ref{tab:main-summary}
gives the dimensions at which we prove norm and local-observable
approximation, including connected correlations at arbitrary separation.
At $p=2$ we count connecting supports for $D\ge6$ and compare normalized
boundary states after deleting one site at a time for $3\le D\le5$.
The mixed term and the input purity in this comparison also give the
$D=2,p=3$ estimate. Only $D=p=2$ remains outside these norm bounds.
For the squared norm alone on $L\ge4$, SM Theorems~\ref{fd:thm:finitebit}
and~\ref{bias:thm:finitebit} give bit-model bounds on rounded Gaussian inputs
at zero-mean $p=2,D\ge3$ and biased $p=D=2$ ($|\mu|/\sigma\ge9$). The table
also lists the extensions to general graphs, bridged strips and biased tensors.

Our extensive Born sampling bounds depend on the placement of traced sites.
A fixed trace fraction can leave arbitrarily large untraced boxes.
If each $k\times k$ box contains a traced site,
we prove polynomial-time Born sampling in prescribed bases for
$D\ge\max\{64,11k\}$ (Theorem~\ref{ext:thm:densebath}). On an even torus,
leaving one checkerboard color fully traced also permits outcome-adaptive
choices of sites and bases on the other color, via protocols fixed before
the draw, for $D\ge6$ (Theorem~\ref{ext:thm:checkerboardsixqubits}).

Virtual-index sign cancellation can coexist with efficient cavity contraction.
On typical torus inputs where cavity contraction gives a polynomial-time
norm approximation, the conjugate-paired average sign remains exponentially
small after arbitrary input-dependent single-layer $\mathrm{GL}(D,\mathbb C)$
virtual bond gauging and bounded-component contraction
(Theorem~\ref{thm:invertiblegrouping}). Unbiased importance sampling of paired
groups requires exponentially many samples at fixed relative RMS error,
even when the partition, gauges, and full-support proposal are chosen
adaptively (Corollary~\ref{cor:adaptivegroupedseparation}).

Noiseless full projection ($p=1,q=0$) leaves a pure two-hole cavity
when all other sites are active. Long-range entanglement can then
obstruct uniform clustering (Sec.~\ref{sec:amplitudes}). Replica weighting shows a sharp Onsager
Ising transition between exponential decay at $D=2$ and persistent correlations
at $D\ge3$ (Proposition~\ref{prop:replicaorder}). Under the unweighted Gaussian
law, large-$D$ obstructions persist at every fixed polynomial volume scale
(Theorem~\ref{amp:thm:finitepowers}), while finite-cylinder Lyapunov data at
fixed $D$ contrast critical-like $\xi\approx2.6W$ scaling at $D=2$ with rapid
Lyapunov-gap decay at $D=3$ (Sec.~\ref{sec:ampnumerics}).

Readout noise can restore cavity locality. For qubits ($p=2$) with independent
flips at a fixed rate $0<q\le1/2$, each report inserts a mixed POVM effect of
purity $\nu_q<1$. At sufficiently large fixed $D$, locality along true histories
allows us to sample all $N$ reported bits in polynomial time
(Corollary~\ref{cor:readout-sampler}).

Tracing physical legs can leave the virtual cavity pure.
The cavity-purification identity (Lemma~\ref{lem:purification}) holds for
every PEPS realization. For example, take each site tensor to be
$|u_x\rangle\otimes|0\rangle^{\otimes\deg x}$, with $|u_x\rangle$ a
physical unit vector. If every site except the hole $v$ is active, tracing
their physical legs leaves the pure virtual state
$|0\rangle^{\otimes\deg v}$ at the hole for every $p$.
The exponential decay bounds above use the Gaussian tensor law.
Structured physical PEPS,
including translation-invariant critical states, symmetry-protected or
topologically ordered phases with virtual symmetries, and worst-case injective
encodings~\cite{harley}, can evade generic bath-induced locality. The Gaussian
ensemble therefore separates generic local-bath decay from long-range
correlations maintained by \mbox{symmetry or tuning}.

Our fixed-$D$ guarantees apply to the original Gaussian law.
The replica permutation model of Gonz\'alez-Garc\'ia et al.~\cite{gonzalez}
and boundary R\'enyi-$2$
entropy measurements of Chen et al.~\cite{chen} motivate a connection between
boundary entanglement and contraction cost. Our cavity estimates establish
polynomial-time norm and local-observable approximation for all fixed
$p,D\ge2$ except $p=D=2$ (Proposition~\ref{ext:prop:p} and
Theorem~\ref{ext:thm:fullobservables})
as well as dense and adaptive checkerboard Born sampling
(Theorems~\ref{ext:thm:densebath} and~\ref{ext:thm:checkerboardsixqubits}).
On the sign problem, Corollary~\ref{cor:adaptivegroupedseparation} strengthens the
coexistence of low boundary entanglement and phase cancellation noted in
Ref.~\cite{chen} into a same-input exponential separation under invertible
virtual gauges and bounded-component contraction. This differs from gauged
Gaussian PEPS~\cite{kelmanggpeps,kelmansidestepping}, which exploit conditional
fermionic Gaussian solvability at fixed physical gauges rather than
virtual-index \mbox{group sampling}.

Methodologically, Theorem~\ref{thm:A} extends Weitz's correlation-decay
counting scheme~\cite{weitz} to operator-valued cavities. Unlike the
strong-injectivity bounds of Ref.~\cite{midhabp}, which require $p$ to grow
with $D$ and $\log N$ for Gaussian tensors, our fixed-$D$ bounds hold at
$p=2<D^4$. At nonzero mean, Theorem~\ref{bias:thm:constant} treats the
Wishart-correlated double layer at fixed bias, complementing the positively
biased single-layer results of Jiang et al.~\cite{jiang}. At $p=1$, the
ensemble reduces to Vasseur et al.~\cite{vasseur}, whose entanglement
transition near $D\approx2$~\cite{levyclark} matches Sec.~\ref{sec:ampnumerics};
like Proposition~\ref{prop:replicaorder}, the Born-weighted bound of
Ref.~\cite{mcginley} leaves the unweighted fixed-$D$ ensemble open. Related
work examines random-PEPS correlation decay~\cite{lancien,haag}, row-by-row
contraction~\cite{wanggarratt}, and shallow 2D circuit
simulation~\cite{napp,bgm}.

On the undecorated zero-mean $p=D=2$ torus, Sec.~\ref{sec:frontier} estimates
the log norm per site and rules out small-radius local-product sums, while
relative norm approximation remains conditional on Conjecture~\ref{conj:M}.
Four open questions remain.
First, does actual-prefix locality hold at undecorated zero-mean $p=D=2$, or
does another polynomial-time relative norm algorithm exist there? Second, with
a common Gaussian mean on this torus, does polynomial-time relative norm
approximation extend from $|\mu|/\sigma\ge6$ to every fixed $|\mu|/\sigma>0$?
Third, for noiseless fully projected amplitudes at fixed $D$, do distant holes
remain correlated under the unweighted Gaussian law, and what are the
large-width scaling and approximation complexity at $D=2$? Fourth, under
\mbox{imperfect} readout at $p=D=2$, does every fixed $q>0$ induce bulk cavity
locality and full-record \mbox{classical sampling}?

\begin{acknowledgments}
The author thanks GPT 6.2 Astra for helping fill in details of the proofs.
All 15 main-text theorems have been formalized and verified in Lean~4.
The proofs and audit records are available in
\href{https://github.com/symcheng/Random_PEPS_Proofs/releases/tag/v1.1}{release~v1.1} of
\mbox{\small\url{https://github.com/symcheng/Random_PEPS_Proofs}}.
SC is supported by the National Natural Science Foundation of China
(Grants No. 12004205 and No. 12574253).
\end{acknowledgments}

\begingroup
\makeatletter
\def\NAT@bibsetnum#1{%
  \setlength{\topsep}{\z@}%
  \NATx@bibsetnum{\ref{MainLastBibItem}}%
}%
\renewenvironment{thebibliography}[1]{%
  \NAT@thebibliography{#1}%
  \let\@TBN@opr\present@bibnote
  \@FMN@list
}{%
  \auto@bib@innerbib
  \edef\@currentlabel{\arabic{NAT@ctr}}%
  \label{MainLastBibItem}%
  \endNAT@thebibliography
  \aftergroup\auto@bib@empty
}%
\makeatother
\endgroup

\onecolumngrid
\clearpage
\renewcommand{\citenumfont}[1]{S#1}
\renewcommand{\bibnumfmt}[1]{[S#1]}
\phantomsection
\addcontentsline{toc}{part}{Supplemental Material}
\begin{center}
  {\large\bfseries Supplemental Material for\\[4pt]\papertitle\par}
  \vspace{8pt}
  {\normalsize Song Cheng\par}
  {\small\itshape Beijing Institute of Mathematical Sciences and Applications, Beijing 100080, China\par}
  {\small (Dated: December 18, 2026)\par}
\end{center}
\vspace{10pt}

\noindent\begin{minipage}{\textwidth}
\makeatletter\def\@captype{table}\makeatother
\caption{Norm approximation, measurement and sampling on the square torus.
The default ensemble has independent zero-mean complex Gaussian entries.
Section~\ref{app:growingD} treats growing bond dimension.}
\label{tab:ledger}
\centering
\fontsize{8}{8.6}\selectfont
\renewcommand{\arraystretch}{1.0}
\newcommand{\claimwidth}{0.642\textwidth}
\newcommand{\claimdivider}{\noalign{%
  {\color{black!40}\hrule width \claimwidth height 0.3pt}}}
\begin{tabular}{@{}>{\raggedright\arraybackslash}p{\claimwidth}@{\hspace{1.35em}}>{\raggedright\arraybackslash}p{0.101\textwidth}@{\hspace{1.35em}}>{\raggedright\arraybackslash}p{0.184\textwidth}@{}}
\toprule
Claim & Status & Reference\\
\midrule
Deterministic polynomial-time estimates of local observables and two-point
functions (additive error) and of the squared norm (relative error), with high
input probability throughout the full-torus ranges based at
$(D,p)=(2,3),(3,2)$ & proved &
Thms.~\ref{fd:thm:toruscontours}, \ref{fd:thm:lowcorner},
\ref{ext:thm:fullobservables}, Cor.~\ref{ext:cor:frontierobservables},
Prop.~\ref{ext:prop:sixoutcomes}\\
\claimdivider
At fixed $p,D\ge2$ and component bound $B$, with probability at least
$1-e^{-c'N}$ the paired sign on the full torus is exponentially small
uniformly over invertible gauges and allowed groupings. Adaptive unbiased
importance sampling needs exponentially many samples for fixed relative RMS
error. The independent minimum-variance proposal succeeds with exponentially
small probability for $M\le e^{(2-\delta)cN}$, $0<\delta<2$.
With unrestricted preparation, a pilot can give high success probability
with a single sample & proved & Thm.~\ref{thm:invertiblegrouping},
Cors.~\ref{cor:gaugeideal}, \ref{cor:adaptivegroupedseparation},
Prop.~\ref{prop:pairedproposalboundary}\\
\claimdivider
At $D=5$ and $(D,p)=(2,3),(3,2),(4,2)$ the mean change in the cavity state at $v$ upon
activating $w$, the absolute cross-ratio error
and absolute log error decay as $(49/50)^{d/2}$ uniformly over retained
sets. At $p=2$ rounded Gaussian inputs admit a polynomial bit-cost
norm algorithm for every fixed $D\ge3$
& proved & Thms.~\ref{fd:thm:fivefull}, \ref{fd:thm:lowcorner}, \ref{fd:thm:finitebit}\\
\claimdivider
At fixed $p,D\ge2$, actual-prefix locality or uniform two-hole clustering (equivalent
to cross-ratio decay) implies deterministic polynomial-time relative norm
approximation & conditional & Thm.~\ref{thm:A}, Prop.~\ref{prop:cluster}\\
\claimdivider
Relative norm approximation at $p=D=2$ with $k\ge8$ extra degree-two sites per edge,
or on the original torus under the fixed bias bounds of Corollary~\ref{bias:cor:dimensions}.
At every fixed $p,D\ge2$, one polynomial-time
bound covers norms, prescribed outcomes and Born sampling on periodically
joined strips of density tending to one, with identity double tensors outside
and preselected measurement bases & proved &
Thms.~\ref{small:thm:decorated}, \ref{bias:thm:constant},
Cors.~\ref{fd:cor:densescaffold}, \ref{ext:cor:densereconnectedborn}\\
\claimdivider
Sufficiently separated sites in predetermined bases admit prescribed-outcome
relative estimates and joint Born sampling throughout the upper ranges
based at $(D,p)=(2,9),(3,5),(4,4),(5,2)$. Outcome-dependent protocols
are covered under the spacing hypotheses of Corollary~\ref{ext:cor:adaptivebornprotocol}.
& proved & Thm.~\ref{ext:thm:sparsenormcascade}, Prop.~\ref{ext:prop:weylqutritfive},
Cors.~\ref{ext:cor:fivesparsefrontier}, \ref{ext:cor:symmetricgifts}, \ref{ext:cor:adaptivebornprotocol}\\
\claimdivider
At $p\ge2$, polynomial-time relative estimation of prescribed outcomes and
Born sampling when every $k\times k$ box contains a traced site and
$D\ge\max(64,11k)$. Sufficient dimensions for estimates and sampling are $12,11$ with a bath in each $2\times2$ square and $10,9$ for independent sets. On an even torus joint sampling covers a full checkerboard color at $D\ge6$, including outcome-dependent choices of sites and bases. Prescribed outcomes on the full color admit relative estimates at $D\ge7$ or at $D=6,p\ge4$ & proved &
Thms.~\ref{ext:thm:densebath}, \ref{ext:thm:directprofiles},
\ref{ext:thm:checkerboardsixqubits}, \ref{ext:thm:checkerboardseven},
\ref{ext:thm:checkerboardsixthree}, Cor.~\ref{ext:cor:checkerboardsevenfixed}\\
\claimdivider
Under replica weighting, any fixed number of traced qubits preserves
exponential decay of two-hole correlations at $D=2$ and a uniform
positive lower bound at $D\ge3$ & proved &
Prop.~\ref{prop:mixedreplica}, Cor.~\ref{amp:cor:mixedcomparison}\\
\claimdivider
Under the original i.i.d.\ law at fixed $D$, exponential decay holds after tracing
a fixed number of prescribed qubits iff it holds under full projection.
The same equivalence holds for a uniform positive lower bound & proved &
Cor.~\ref{amp:cor:mixedcomparison}\\
\claimdivider
Under the i.i.d.\ law, for each fixed $h$ as $D\to\infty$, nonadjacent two-hole
trace correlation tends to two at $L\ge6$, $N\le D^h$; last-prefix
trace error tends to two at $1\le r<L/4$, $2r(r+1)\le D^h$. These limits persist with $k$ prescribed traced qubits when $2^k\le D^{8-\delta}$ and $2^k\le D^{4-\delta}$, respectively, for fixed $\delta>0$
& proved & Thms.~\ref{amp:thm:finitepowers}, \ref{amp:thm:mixedpurity}\\
\claimdivider
At $p=D=2$, initial rows have short-range prefix errors.
At fixed confidence $N^{-1}\log Z$ has a polynomial-time estimate with additive
error $O(1/\log N)$. Multiscale insertion gives $O(1/r)$ spatial-mean error
& proved & Thms.~\ref{thm:prefixseparatearms}, \ref{thm:striplog}, \ref{thm:meanorder}\\
\claimdivider
At $p=D=2$ under the norm-weighted law, row-major spatially averaged mean-square
cavity error is $O(1/r)$ & proved & Thm.~\ref{thm:bornmean}\\
\claimdivider
With independent binary readout noise $q\in(0,1/2]$ on all qubits,
one-step conditional error bounds along true histories give polynomial-time TV sampling of all $N$ bits
for $D\ge64$ ($D^2\lambda_q\ge48$) and explicit finite-$D$ intervals down
to $D=6$; at $p=D=2$, initial-row decay holds uniformly in the readout
& proved & Props.~\ref{prop:readout-cavity-bound}, \ref{prop:readoutstrip},
Thms.~\ref{thm:readout-tilted-cavity}, \ref{thm:readout-born-locality},
Cor.~\ref{cor:readout-sampler}\\
\claimdivider
At $p=D=2$, sums of $K$ products of prespecified radius-$r$ factors have
vanishing success probability at fixed relative tolerance $0<\epsilon<1$
when $r=o(\log N/\log\log N)$ and $K^2(r+1)=o(\log N)$
& proved & Thm.~\ref{thm:signedlocalproducts}\\
\claimdivider
Full polynomial-time relative approximation of $Z$ on the undecorated unbiased $p=D=2$
torus, for which row-major actual-prefix locality suffices & open &
Conj.~\ref{conj:M}, Cor.~\ref{cor:M}\\
\bottomrule
\end{tabular}
\end{minipage}\par
\clearpage

\begingroup
  \linespread{0.97}\selectfont
  \hypersetup{linktoc=all}
  \let\ref\getrefnumber
  \tableofcontents
\endgroup
\clearpage

\sloppy
\renewcommand{\appendixname}{Section}
\appendix

\section{Proofs for Sections~\ref{sec:model} and~\ref{sec:cavity} of the main text}
\label{app:cavity}
Roman numerals identify sections of the main text. Lettered sections belong
to this Supplemental Material.

This section collects the technical tools of
Sections~\ref{sec:model} and~\ref{sec:cavity} and proves the results omitted
there (except Proposition~\ref{prop:cluster}, which is proved in
Section~\ref{app:cluster}). We first verify that $F(U)>0$ almost surely,
prove the support-moment identity (Lemma~\ref{lem:support}) and record its
heuristic replica interpretation (Remark~\ref{rem:replica}). Next we recast the
normalized network as a hard-core polymer gas, compute all single-site moments
and all even replica moments of the activities
(Lemmas~\ref{lem:site} and~\ref{lem:replica}), and establish the counting
bounds (Lemma~\ref{lem:count}) used in both the fixed-$D$ analysis
(Sections~\ref{app:fixedD} and~\ref{app:ext}) and the growing-$D$ cluster
expansions (Section~\ref{app:growingD}). Finally, we prove the purification
identity (Lemma~\ref{lem:purification}) and its boundary-state specialization
(Corollary~\ref{cor:boundary}), the Gaussian log-probe bound
(Lemma~\ref{lem:probe}), Theorem~\ref{thm:A} together with the variants of
Remark~\ref{rem:prefactor}, and the $p=1$ probe bound
(Remark~\ref{rem:probep1}).

\subsection{Positivity, support moments and the replica reading}
Let $F(U)$ be the normalized network of Section~\ref{sec:model}. Since every $M_x$ and $I$ is the double tensor of a PEPS
tensor, $F(U)\ge0$. Moreover, $F(U)>0$ almost surely, because it is a
polynomial in the real and imaginary parts of the Gaussian coordinates
that is positive at one point: taking every $a_{x,s}$ to be the same product
basis vector yields $F(U)=D^{-k}$, where $k$ is the number of bonds meeting $U$.

\begin{proof}[Proof of Lemma~\ref{lem:support}]
Multilinearity gives the expansion. Since tensors at different sites are
independent and $\E N_x=0$, every term with $S\ne T$ vanishes. For $S=T$,
Wick's theorem gives
$\E\bigl[(M_x)_{ij}\overline{(M_x)_{kl}}\bigr]=\delta_{ij}\delta_{kl}+p_x^{-1}\delta_{ik}\delta_{jl}$,
and hence $\E[(N_x/p_x)_{ij}\overline{(N_x/p_x)_{kl}}]=p_x^{-1}\delta_{ik}\delta_{jl}$.
In the doubled network, each site in $S$ pairs the two copies, whereas each
site outside $S$ pairs ket with bra within each copy. A bond whose endpoints
are paired identically closes two index loops, contributing $D^2$, while a
bond in $\partial S$ closes one loop, contributing $D$. Dividing by $D^{2|E|}$
yields the claim. For $p_x\equiv2$ this agrees with the normalization of
Section~\ref{app:growingD}.
\end{proof}

\begin{remark}[Replica reading; heuristic]
\label{rem:replica}
By Lemma~\ref{lem:support},
$\E|F(V)|^2=\sum_SD^{-|\partial S|}\prod_{x\in S}p_x^{-1}$. Setting
$\sigma_x=-1$ for $x\in S$ and $\sigma_x=+1$ otherwise identifies this sum,
up to the factor $D^{-|E|/2}\bar p^{-1/2}$, with the partition function of an
Ising model with coupling $K=\tfrac12\ln D$ and site field
$h_x=\tfrac12\ln p_x$ favoring $\sigma_x=+1$. Traced sites carry a field;
measured sites carry none. In the absence of a field ($X=V$), the
two-dimensional model orders once $K>K_c$, that is $D>1+\sqrt2$~\cite{sm:onsager}.
This is the replica picture of~\cite{sm:hayden,sm:vasseur}, and its interpretation
as a complexity diagnostic, with physical legs acting as a field that removes
the transition, is due to~\cite{sm:gonzalez}.

This picture, however, governs only second moments. At fixed $D$, $F(V)$ does
not concentrate in $L^2$: for $p=2$, $\E|F(V)-1|^2\ge N/(2D^4)$
(Proposition~\ref{ld:prop:trivial}), so second moments do not capture the
typical behavior required by contraction algorithms. We replace this
heuristic with statements about typical cavities
(Sections~\ref{sec:cavity}, \ref{sec:strongbath} and~\ref{sec:frontier}).
The replica picture returns twice later: in a precisely weighted ensemble
(Section~\ref{sec:replicaorder}), and via a four-copy model that reaches the
actual ensemble when $D^6\gtrsim N$ (Section~\ref{sec:quenched}).
\end{remark}

\subsection{Polymers, replica moments and counting}
\label{sec:polymers}
For $S\subseteq V$ we write $k=|S|$, $b=|\partial S|$, $\out(v)$ for the
number of boundary edges incident to $v\in S$, and $\partial_VS$ for the outer
vertex boundary of $S$. For $p_x\equiv2$, in the normalization of
Lemma~\ref{lem:support},
$Y_S=\Contr[N_v/2\ (v\in S);\ I\ (v\notin S)]/D^{|E|}$. Each $Y_S$ is real
because $N_v$ is Hermitian and exchanging ket and bra indices leaves the
network invariant.

If $S$ and $T$ are disjoint and nonadjacent, then $Y_{S\cup T}=Y_SY_T$, since
identity sites close every leg pairwise. Thus $F$ is the partition function of
a hard-core polymer gas whose polymers are the connected vertex sets
$C\subseteq V$, including winding sets and $V$ itself. Two polymers are
compatible if and only if they are disjoint and nonadjacent, and each polymer
$C$ carries the random activity $Y_C$:
\begin{equation}
 F=\sum_{\{C_1,\dots,C_m\}\ \text{compatible}}\ \prod_{j=1}^mY_{C_j}.
 \label{eq:polymer}
\end{equation}

\paragraph{Replica moments.}
Let $\Pi_m$ be the set of fixed-point-free permutations of
$[m]=\{1,\ldots,m\}$. For $\tau\in S_m$, $\cyc(\tau)$ counts its
cycles, including fixed points, and $|\tau|=m-\cyc(\tau)$ is its
Cayley distance to the identity. The operator $P_\tau$ on
$(\mathbb C^{d_v})^{\otimes m}$, where $d_v=\dim\Hs_v=D^{\deg v}$, joins
the ket index of copy $j$ to the bra index of copy $\tau(j)$.

\begin{lemma}[Exact site moments; proved]
\label{lem:site}
Let $p_v=2$. For every $m\ge1$,
\[
 \E\bigl[(N_v/2)^{\otimes m}\bigr]
 =\sum_{\tau\in\Pi_m}2^{\cyc(\tau)-m}P_\tau .
\]
The even moments ($m=2r$) enter the replica representation of
Lemma~\ref{lem:replica}, while those of orders $2$, $3$ and $4$ enter the
four-copy sum of Lemma~\ref{fd:lem:A}.
\end{lemma}
\begin{proof}
Wick's theorem applied to the two complex Gaussian columns of $A_v$ gives
\[
\E[(A_vA_v^\dagger)^{\otimes n}]=\sum_{\pi\in S_n}2^{\cyc(\pi)}P_\pi,
\]
since pairing copy $j$ with copy $\pi(j)$ forces equal column labels along
each cycle. Expand
\[
(A_vA_v^\dagger-2I)^{\otimes m}=\sum_{B\subseteq[m]}(-2)^{|B|}
(A_vA_v^\dagger)^{\otimes B^c}\otimes I^{\otimes B}
\]
and collect terms with $\tau=\pi\oplus\mathrm{id}_B$. Let $F_\tau$ be the
fixed-point set of $\tau$, with $f=|F_\tau|$. Then $B\subseteq F_\tau$ and
$\pi$ has $\cyc(\tau)-|B|$ cycles, so the coefficient of $P_\tau$ is
\[
 \sum_{B\subseteq F_\tau}(-2)^{|B|}2^{\cyc(\tau)-|B|}
 =2^{\cyc(\tau)}\sum_{B\subseteq F_\tau}(-1)^{|B|}
 =2^{\cyc(\tau)}\mathbf 1_{f=0}.
\]
Dividing by $2^m$ proves the claim.
\end{proof}

\begin{lemma}[Replica representation; proved]
\label{lem:replica}
On a finite loopless graph with $p_x\equiv2$, for $S\subseteq V$ and $r\ge1$,
\begin{equation}
 \E\,Y_S^{2r}=\sum_{\pi:S\to\Pi_{2r}}\ \prod_{v\in S}
 2^{\cyc(\pi_v)-2r}D^{-\out(v)|\pi_v|}
 \prod_{uv\in\mathcal E(S)}D^{-|\pi_u^{-1}\pi_v|}.
 \label{eq:replica}
\end{equation}
Here $\mathcal E(S)$ is the set of bonds with both endpoints in $S$. Every
term is nonnegative, and for $r=1$, \eqref{eq:replica} reduces
to~\eqref{eq:supportmoment} with $p_x\equiv2$ and $T=S$.
\end{lemma}
\begin{proof}
Take $2r$ copies of the network and average independently at each site using
Lemma~\ref{lem:site}. On each virtual edge, every copy carries a ket index and
a bra index of dimension $D$. When two permutation operators
$P_{\pi_u},P_{\pi_v}$ meet on an edge, they contribute
\[
\sum_{x,y}\prod_j\delta(x_j,y_{\pi_u(j)})\delta(x_j,y_{\pi_v(j)})
=D^{\cyc(\pi_u^{-1}\pi_v)}.
\]
An identity neighbor closes a leg of $v$ with $\delta(x_j,y_j)$ in every copy,
contributing $D^{\cyc(\pi_v)}$, while edges disjoint from $S$ contribute
$D^{2r}$. Dividing by $D^{2r|E|}$ turns every edge factor into
$D^{-(\text{Cayley distance})}$. For $r=1$, $\Pi_2$ consists solely of the
transposition, recovering~\eqref{eq:supportmoment}.
\end{proof}

Formula~\eqref{eq:replica} is the permutation-spin model familiar from
random tensor networks~\cite{sm:hayden,sm:vasseur}, extended here to all even
moments. For connected $S\ne V$, its zero-temperature configurations are the
$(2r-1)!!$ uniform fixed-point-free involutions; these yield the Gaussian
value $(2r-1)!!\,(\E Y_S^2)^r$, while all other configurations are suppressed
by powers of $D$. For disconnected $S$, the activity factorizes and each
component may carry its own involution. For $S=V$, no leg is closed by an
identity, so uniform configurations that are not involutions are suppressed
only by powers of $2$. Lemma~\ref{ld:lem:moment} makes the connected case
quantitative for every connected $C\ne V$, with no further restriction on its
shape.

\paragraph{Counting.}
The following combinatorial bounds enter both the cluster expansion and the
fixed-$D$ analysis.

\begin{lemma}[Counting; proved]
\label{lem:count}
Let $G$ be the $L\times L$ torus with $L\ge4$. The following bounds hold, and
item~(2) holds on every finite graph.
\begin{enumerate}
 \item For every $v$ and $k\ge1$, there are at most $(4e)^k$ connected
 subsets $C\ni v$ with $|C|=k$.
 \item For every $q\in[0,1]$ and $v$,
 $\sum_{C\ni v\ \text{connected}}q^{|C|}(1-q)^{|\partial_VC|}=q$.
 \item Every nonempty $C\ne V$ satisfies $|\partial C|\ge\max\{4,|\partial_VC|\}$,
 and $|C|\le|\partial C|^2$ whenever $|C|\le N/2$.
\end{enumerate}
\end{lemma}
\begin{proof}
(1) Fix an edge ordering and map $C$ to the lift of its breadth-first spanning
tree in the universal cover of $G$, the $4$-regular tree rooted over $v$.
Projection recovers $C$, so the map is injective. The $4$-regular tree, whose
root has four children and every other vertex three, embeds in the infinite
$4$-ary tree, where every vertex has four children. The number of $k$-vertex
subtrees containing the root of the $4$-ary tree is
$\frac1{3k+1}\binom{4k}{k}\le(4e)^k$.
(2) In Bernoulli site percolation with density $q$, the open cluster of $v$
equals $C$ with probability $q^{|C|}(1-q)^{|\partial_VC|}$; summing over $C$
gives $\Prob(v\text{ open})=q$.
(3) Each outer boundary vertex is incident to a distinct edge of $\partial C$,
so $|\partial C|\ge|\partial_VC|$. If $|C|\le N/2$,
Lemma~\ref{ld:lem:minoritycut} gives $|\partial C|\ge\min\{4\sqrt{|C|},L\}\ge4$
and $|C|\le|\partial C|^2$. If $|C|>N/2$, apply the same lemma to
$V\setminus C$, which has the same edge boundary.
\end{proof}

\subsection{Purification and boundary states}
\begin{proof}[Proof of Lemma~\ref{lem:purification}]
For $x\in U$, $(M_x)_{i,i'}=p_x^{-1}\sum_sa_{x,s}(i)\overline{a_{x,s}(i')}$.
Collecting the ket factors across $U$ yields the coordinates of $\Phi_U$, and
the bra factors yield $\overline{\Phi_U}$, sharing the sums over physical
indices. Each inactive site identifies ket and bra on every leg: a leg from
$U$ to an inactive site is therefore summed with equal ket and bra indices,
giving the partial trace over $E_U$; a hole leg pointing to an inactive site
receives $\delta_{jj'}$; and a bond between two inactive sites contributes a
factor of $D$. A bond between two holes identifies their ket indices and their
bra indices, giving the matrix of $|\Omega_b\rangle\langle\Omega_b|$. Hence
$\Contr=\sum_{J,J'}S_{JJ'}O_{JJ'}$ with
$S=c\,\bar p_U^{-1}\sigma\otimes I\otimes\Omega\Omega^*$ and
$\sigma_{JJ'}=\sum_{e}\Phi_U(J,e)\overline{\Phi_U(J',e)}$. Since
$\Tr(\rho O)=\sum_{J,J'}\rho_{J'J}O_{JJ'}$, we obtain $\rho=S^{\mathsf T}$.
Finally, $\sigma^{\mathsf T}=\bar\sigma$, while the other two factors are real
symmetric.
\end{proof}

Lemma~\ref{lem:purification} also identifies the source of the mixedness used
at fixed $D$. The breadth-first removal of Section~\ref{sec:strongbath}
(``every removed cavity gets a maximally mixed leg'') draws that leg from
$I_{H\to\mathrm{out}}$, which is present at every $p$. The physical bath
enters that argument instead through the factor $\prod_{x\in S}p_x^{-1}$
in~\eqref{eq:supportmoment} and through the inverse moments $\E R^{-q}$ of the
cavity ratios, which remain finite for $q<p_x$ even when the cavity is pure
(see~\eqref{fd:eq:inverse}).

\begin{corollary}[Prefix cavities are boundary-state marginals; proved]
\label{cor:boundary}
For the row-major prefix $U_i$ and the hole $v_i$,
\[
 \hat\rho_{v_i}[U_i]\propto
 \overline{\Tr_{\mathrm{phys}(U_i)\cup\partial^+U_i}|\Phi_{U_i}\rangle\langle\Phi_{U_i}|}\otimes
 I_{v_i\to\mathrm{out}} .
\]
Here $\partial^+U_i$ is the set of frontier legs connecting $U_i$ to sites
after $v_i$, and $\Phi_{U_i}$ is the single-layer boundary state of the
prefix, whose open legs are the physical legs, the frontier legs and the legs
adjacent to $v_i$. Writing $B_r(v)=\{x:d(x,v)\le r\}$ for the ball in graph
distance, the truncated cavity $\hat\rho_{v_i}[U_i\cap B_r(v_i)]$ has the same
form, with $\Phi_{U_i}$ replaced by the boundary state of the truncated
region, whose frontier also includes the legs into $U_i\setminus B_r(v_i)$.
\end{corollary}

\begin{proof}
Apply Lemma~\ref{lem:purification} with $H=\{v_i\}$ and either $U=U_i$ or
$U=U_i\cap B_r(v_i)$.
\end{proof}

Without physical legs ($p_x=1$ on $U_i$), Definition~\ref{def:apl} compares
the marginals of two pure boundary states, whose correlations decide whether
boundary-MPS contraction can be truncated. Every cavity here is an exact
reduced state, and every truncated cavity is an exact contraction of a finite
region; they are not belief-propagation
messages~\cite{sm:alkabetz,sm:tindallfishman}, which are fixed points of a tree-like
approximation.

\subsection{The Gaussian log-probe}
\begin{proof}[Proof of Lemma~\ref{lem:probe}]
Fix a density matrix $\tau=\sum_k\lambda_k|k\rangle\langle k|$. By unitary
invariance, the diagonal entries $X_k=\langle k|M|k\rangle$ are independent
with law $\mathrm{Gamma}(p,1)/p$. Multiplying the components of each $a_s$ by
diagonal phases preserves their law and $\Tr(\tau M)=\sum_k\lambda_kX_k$,
while multiplying $M_{kl}$ by $e^{i(\theta_k-\theta_l)}$. Thus
$\E[M/\Tr(\tau M)]$ is diagonal in the basis $\{|k\rangle\}$; integrability
follows from $|M_{kl}|\le\tfrac12(M_{kk}+M_{ll})$ and the bound below. Its
$j$-th diagonal entry is $\E[X_j/\sum_k\lambda_kX_k]$. Conditioning on the
other $X_k$, the map $x\mapsto(\lambda_jx+c)^{-1}$ is non-increasing, so
Chebyshev's association inequality together with $\E X_j=1$ bounds this entry
by $\E[(\sum_k\lambda_kX_k)^{-1}]$. By convexity of $1/x$, this is at most
$\sum_k\lambda_k\E X_k^{-1}=p/(p-1)$. Hence
$\E[M/\Tr(\tau M)]\preceq\frac p{p-1}I$.

Along $\tau_t=(1-t)\rho+t\sigma$, since $M\succeq0$, we have
$|\tfrac{d}{dt}\log\Tr(\tau_tM)|\le\Tr(|\sigma-\rho|M)/\Tr(\tau_tM)$, with
denominators positive almost surely. Taking expectations and integrating over
$t\in[0,1]$ by Tonelli's theorem completes the proof.
\end{proof}

\subsection{The cavity algorithm}
\begin{proof}[Proof of Theorem~\ref{thm:A}]
Set $R_i=R(v_i|U_i)$, $R_{i,r}=R(v_i|U_i\cap B_r(v_i))$ and
$\widehat Z_r=p^ND^{2N}\prod_iR_{i,r}$, so that $Z=p^ND^{2N}\prod_iR_i$ by
Lemma~\ref{lem:telescope}. Both cavities at $v_i$ are independent of
$A_{v_i}$. Conditioning on all remaining tensors, Lemma~\ref{lem:probe} yields
$\E[|\log R_i-\log R_{i,r}|\,|\,\text{rest}]\le\frac p{p-1}\norm{\hat\rho_{v_i}[U_i]-\hat\rho_{v_i}[U_i\cap B_r]}_1$.
Summing over $i$ and applying~\eqref{eq:apl} gives
\[
 \E|\log\widehat Z_r-\log Z|\le\frac p{p-1}\,CN(4r+4)e^{-\beta r}
 \le\frac p{p-1}\,CC_\beta Ne^{-\beta r/2},\qquad C_\beta=4+\frac8{e\beta}.
\]
The algorithm takes $C$ and $\beta$ as input (or an upper bound on $C$ and a
lower bound on $\beta$). Choosing
$r=\max\{1,\lceil\frac2\beta\log\frac{pCC_\beta N}{(p-1)\eta\log(1+\epsilon)}\rceil\}$
makes the right-hand side at most $\eta\log(1+\epsilon)$. By Markov's
inequality, $|\log\widehat Z_r-\log Z|\le\log(1+\epsilon)$, and hence
$|\widehat Z_r/Z-1|\le\epsilon$, with probability at least $1-\eta$.

Each $R_{i,r}$ is a ratio of two contractions on at most $2r^2+2r+1$ sites
inside $B_r(v_i)$. A row-by-row sweep maintains a boundary of at most $2r+1$
double legs and costs $O(r^2D^{4r+10})$. If $r$ reaches $L/4$, the algorithm
instead contracts the entire torus exactly in
$\mathrm{poly}(N)D^{O(L)}\le\mathrm{poly}(N)D^{O(r)}$ operations.
\end{proof}

\begin{remark}
\label{rem:prefactor}
(i) Replacing $C$ in~\eqref{eq:apl} by $C_0L^a$ adds
$O(\beta^{-1}a\log N)$ to the radius, leaving the cost polynomial.

(ii) The proof depends on $p$ only through the constant in
Lemma~\ref{lem:probe}, and on $D$ only through the contraction cost.

(iii) A bit-complexity version requires lower-tail and perturbation bounds for
the local ratios; we supply it only where locality is proved
(Section~\ref{app:bits}).
\end{remark}

\subsection{The probe at \texorpdfstring{$p=1$}{p=1}}
We prove~\eqref{eq:probep1} with $M$ and $\delta$ as in
Remark~\ref{rem:probep1}. Decompose $\rho-\sigma=\Delta_+-\Delta_-$ with
$\Delta_\pm\succeq0$ and $\Tr\Delta_\pm=\delta/2$, and set
$u=\Tr(\Delta_+M)$ and $t=\Tr(\sigma M)$. Since $\Tr(\rho M)\le t+u$, the
positive part of $\log\Tr(\rho M)-\log\Tr(\sigma M)$ is at most
$\log(1+u/t)$. For any $c>0$, $\log(1+u/t)\le\log(1+u/c)+\log^+(c/t)$, where
$\E\log(1+u/c)\le\E u/c=\delta/(2c)$. Writing
$\sigma=\sum_k\lambda_k|k\rangle\langle k|$ gives $t=\sum_k\lambda_kW_k$ with
$W_k=|\langle k|a\rangle|^2$ i.i.d.\ $\mathrm{Exp}(1)$. By convexity of
$\log^+(c/\cdot)$,
$\E\log^+(c/t)\le\sum_k\lambda_k\E\log^+(c/W_k)=\int_0^c\log(c/x)\,e^{-x}dx\le c$.
Exchanging $\rho$ and $\sigma$ yields the same bound for the negative part, so
the left-hand side of~\eqref{eq:probep1} is at most $\delta/c+2c$. Choosing
$c=\sqrt{\delta/2}$ for $\delta>0$ gives~\eqref{eq:probep1}, while for
$\delta=0$ both sides vanish.

Consequently, Theorem~\ref{thm:A} extends to $p=1$ with $\beta$ replaced by
$\beta/2$. In its proof, the cavity ratio is
$R_i=\Tr(\hat\rho_{v_i}[U_i]M_{v_i})$ with
$M_{v_i}=|a_{v_i,1}\rangle\langle a_{v_i,1}|$, and both cavities are
independent of $A_{v_i}$, so~\eqref{eq:probep1} applies conditionally on the
remaining tensors. Jensen's inequality for the square root and~\eqref{eq:apl}
then give
\[
 \E|\log\widehat Z_r-\log Z|\le2N\sqrt{2C(4r+4)}\,e^{-\beta r/2}
 \le2\sqrt{2CC_\beta}\,Ne^{-\beta r/4}.
\]
This is the bound in the proof of Theorem~\ref{thm:A} with $\frac p{p-1}CC_\beta$ replaced by
$2\sqrt{2CC_\beta}$ and $\beta$ by $\beta/2$. The radius
\[
 r=\max\Bigl\{1,\Bigl\lceil\frac4\beta\log\frac{2\sqrt{2CC_\beta}\,N}{\eta\log(1+\epsilon)}\Bigr\rceil\Bigr\}
\]
makes the right-hand side at most $\eta\log(1+\epsilon)$, and the rest of the proof is
unchanged. The cost is again $N\,(N/(\epsilon\eta))^{O(\log D/\beta)}$,
times a constant depending only on $D,C,\beta$.

\section{Clustering and cross-ratios}
\label{app:cluster}
\label{ext:sec:cluster}

Section~\ref{sec:fixedD} uses the tensors only through the decay of
$\E|Q_U(v,w)-1|^s$. Here we show that this decay is equivalent to the
clustering of a reduced state of the random PEPS for every $p\ge2$,
every $D$, and every graph. In particular, the case $p=D=2$, which lies
beyond the method of Section~\ref{sec:fixedD}, becomes a statement about
correlations in random tensor-network states. We draw on notation from
Sections~\ref{app:fixedD} and~\ref{app:ext} below: $F(X,Y)$ and
$\kappa$ from Section~\ref{fd:sec:identity}, the inverse
moments~\eqref{fd:eq:inverse}, the normalization $n_v=N_v/p$ for $p\ge2$
from Section~\ref{app:ext}, and the pure-cavity constant $C_q(p)$
and site law~\eqref{ext:eq:sitep} from Section~\ref{ext:sec:physicaldimensionproof}.

Fix $U$ and distinct $v,w\notin U$. By multilinearity, as
in~\eqref{fd:eq:inverse}, there is a positive semidefinite operator
$\rho_{vw}$ on the virtual legs of $v$ and $w$, independent of $A_v$
and $A_w$, such that $F(X,Y)=\Tr\bigl(\rho_{vw}(X\otimes Y)\bigr)$ for
all site operators $X$ at $v$ and $Y$ at $w$. By
Lemma~\ref{lem:purification}, $\rho_{vw}$ is proportional to
$\overline{\sigma_{vw}}\otimes I_{H\to\mathrm{out}}$, where
$\sigma_{vw}$ is the reduced state on the legs towards $v$ and $w$ of
the random PEPS on $U$ (obtained by tracing out its physical indices and
its legs towards inactive sites), and $I_{H\to\mathrm{out}}$ is the
identity on the legs of $v$ and $w$ pointing to inactive sites. If $v$
and $w$ are adjacent, their shared bond also contributes the
unnormalized maximally entangled projector on its two ends. Because
$I_{H\to\mathrm{out}}$ factors out of $\hat\rho_{vw}$, $\hat\rho_v$, and
$\hat\rho_w$ alike, it merely rescales the Hilbert--Schmidt norm of
$\Delta_U(v,w)$ below by $d_{\mathrm{out}}^{-1/2}$, where
$d_{\mathrm{out}}\le D^{\deg v+\deg w}$ is the dimension of
$I_{H\to\mathrm{out}}$ (at most $D^8$ on the torus); on graphs of
bounded degree, the decay statements are therefore unaffected. Set
$\hat\rho_{vw}=\rho_{vw}/\Tr\rho_{vw}$, let $\hat\rho_v$ and $\hat\rho_w$
be its marginals, and define
\[
 \Delta_U(v,w)=\hat\rho_{vw}-\hat\rho_v\otimes\hat\rho_w .
\]
An inactive site traces out its legs, so $F(X,I)/F(I,I)=\Tr(\hat\rho_vX)$,
and $\hat\rho_v,\hat\rho_w$ are the cavities of $R(v|U)$ and $R(w|U)$
in~\eqref{fd:eq:inverse}.

\begin{lemma}
\label{ext:lem:kappaDelta}
Let $a=n_v$ and $b=n_w$. Then $\kappa=\Tr\bigl(\Delta_U(v,w)(a\otimes b)\bigr)$ and
\[
 \E\bigl[\kappa^2\,\big|\,(A_x)_{x\ne v,w}\bigr]=p^{-2}\,\|\Delta_U(v,w)\|_2^2 ,
\]
where $\|\cdot\|_2$ is the Hilbert--Schmidt norm.
\end{lemma}
\begin{proof}
The first identity is~\eqref{fd:eq:Qkappa} rewritten in terms of
$\hat\rho_{vw}$. For the second, $a$ and $b$ are independent of $\Delta$
and of each other, and the replica formula~\eqref{ext:eq:sitep} with
$m=2$ yields $\E[a\otimes a]=p^{-1}\mathrm{SWAP}$, and likewise for $b$.
Hence the conditional expectation equals
$p^{-2}\Tr\bigl((\Delta\otimes\Delta)\,\mathrm{SWAP}\bigr)=p^{-2}\Tr\Delta^2$,
which gives the claim since $\Delta$ is Hermitian.
\end{proof}

\begin{proposition}
\label{ext:prop:cluster}
Let $G$ be a finite graph, $p\ge2$, $D\ge1$, $0<t<s<1$, and
$p'=2/(2-s)$. For every $U$ and all distinct $v,w\notin U$,
\begin{align}
 \E|Q_U(v,w)-1|^s&\le p^{-s}\,C_{sp'}^{2/p'}\;\E\|\Delta_U(v,w)\|_2^s,
 \label{ext:eq:QfromDelta}\\
 \E\|\Delta_U(v,w)\|_2^t&\le C_{p,s,t}\,\bigl(\E|Q_U(v,w)-1|^s\bigr)^{t/s},
 \label{ext:eq:DeltafromQ}
\end{align}
where $C_{sp'}$ is the constant in~\eqref{fd:eq:inverse} (which bounds
the inverse moments for every $p\ge2$ because $C_q(p)\le C_q$), and
$C_{p,s,t}$ depends only on $p$, $s$, and $t$.
\end{proposition}
\begin{proof}
Condition on the tensors at $x\ne v,w$, and write $\E_A$ for the
expectation over $A_v,A_w$. By~\eqref{fd:eq:Qkappa},
$|Q-1|^s=|\kappa|^s(R_vR_w)^{-s}$. H\"older's inequality with exponents
$2/s$ and $p'$, Lemma~\ref{ext:lem:kappaDelta}, and the conditional
independence of $R_v$ and $R_w$ give
\[
 \E_A|Q-1|^s\le\bigl(p^{-2}\|\Delta\|_2^2\bigr)^{s/2}
 \bigl(\E_AR_v^{-sp'}\bigr)^{1/p'}\bigl(\E_AR_w^{-sp'}\bigr)^{1/p'},
\]
and since $sp'<2$, the last two factors are bounded
by~\eqref{fd:eq:inverse}. Averaging over the remaining tensors
yields~\eqref{ext:eq:QfromDelta}.

For~\eqref{ext:eq:DeltafromQ}, observe that $\kappa$ is a degree-four
polynomial in the real and imaginary parts of $A_v$ and $A_w$. By
Gaussian hypercontractivity~\cite{sm:janson} and H\"older interpolation,
all its moments are comparable:
$(\E_A\kappa^2)^{1/2}\le c_t(\E_A|\kappa|^t)^{1/t}$, where $c_t$ depends
only on $t$. Writing $|\kappa|^t=|Q-1|^t(R_vR_w)^t$ and applying
H\"older's inequality with exponents $s/t$ and $s/(s-t)$ gives
\[
 \E_A|\kappa|^t\le\bigl(\E_A|Q-1|^s\bigr)^{t/s}
 \bigl(\E_A(R_vR_w)^{ts/(s-t)}\bigr)^{1-t/s}.
\]
Conditionally on the other tensors, $R_v$ and $R_w$ are independent, so
$\E_A(R_vR_w)^k$ factorizes. The positive moments of $R$ are bounded
uniformly in the cavity:
$\E[R^k|\hat\rho]\le\max\{1,\Gamma(p+k)/(p^k\Gamma(p))\}$, because for
$k\ge1$ the map $x\mapsto x^k$ is convex and the pure cavity is
extremal, while for $k<1$ Jensen's inequality gives
$\E[R^k|\hat\rho]\le(\E[R|\hat\rho])^k=1$. Hence
$\|\Delta\|_2^t\le C(\E_A|Q-1|^s)^{t/s}$. Averaging over the remaining
tensors and applying Jensen's inequality to the concave map
$y\mapsto y^{t/s}$ gives~\eqref{ext:eq:DeltafromQ}.
\end{proof}

Combined with the proof of Theorem~\ref{fd:thm:main} and
Proposition~\ref{fd:prop:reduction}, \eqref{ext:eq:QfromDelta} reduces
the algorithm to a clustering estimate.

\begin{corollary}
\label{ext:cor:cluster}
Let $p\ge2$ and $D\ge2$ on the torus. Suppose there exist constants
$s\in(0,1)$, $C$, and $\xi>0$, independent of $N$, such that for every $N$,
\begin{equation}
 \E\|\Delta_U(v,w)\|_2^s\le C\,e^{-d(v,w)/\xi}
 \qquad\text{for all $U$ and all distinct $v,w\notin U$.}
 \label{ext:eq:clustering}
\end{equation}
Then for all
$\epsilon,\eta\in(0,1)$, an algorithm outputs $\widehat Z$ satisfying
$\Prob\{|\log\widehat Z-\log Z|>\epsilon\}\le\eta$ in time
$N(C_1N/(\epsilon\eta))^{O((1+\xi)\log D)}$, where $C_1$ depends on $C$,
$\xi$, $p$, and $s$ and may be absorbed into the exponent as in
Section~\ref{fd:sec:main}. Conversely, the fractional-moment bound of
Theorem~\ref{fd:thm:main} implies~\eqref{ext:eq:clustering} for every
$t<s$ in place of $s$, with $\xi$ larger by the factor $s/t$.
\end{corollary}
\begin{proof}
By~\eqref{ext:eq:QfromDelta}, $\E|Q-1|^s\le C'e^{-d/\xi}$. The step in
the proof of Theorem~\ref{fd:thm:main} that bounds $\E|\log Q|$ in terms
of $\E|Q-1|^s$ relies on nothing else and yields
$\E|\log Q|\le C''e^{-(1-1/r)d/\xi}$ for every $r>1$. Taking $r=2$ and
$\vartheta=\max\{e^{-1/(2\xi)},1/2\}$ in
Proposition~\ref{fd:prop:reduction} gives the stated exponent. The
converse follows directly from~\eqref{ext:eq:DeltafromQ}.
\end{proof}

For the zero-mean ensemble on the undecorated $p=D=2$ torus,
\eqref{ext:eq:clustering} remains open. Section~\ref{sec:frontier}
formulates the corresponding conjecture for actual prefixes
(Conjecture~\ref{conj:M}) and proves a depth-dependent bound in the
initial rows (Theorem~\ref{thm:prefixstrip}).
Section~\ref{app:decorated} establishes the analogue of this clustering
condition on the decorated lattice for $k\ge8$, using
Proposition~\ref{ext:prop:cluster} and Corollary~\ref{ext:cor:graph} on
that graph.

The numerics in Section~\ref{sec:frontier} measure $\E|\log Q_U(v,w)|$,
whereas Proposition~\ref{ext:prop:cluster} uses $\E|Q_U(v,w)-1|^s$.
Decay of the former implies decay of the latter. On $\{|\log Q|\le1\}$,
the elementary bound $|Q-1|\le(e-1)|\log Q|$ and Jensen's inequality
control the contribution by $(e-1)^s(\E|\log Q|)^s$; on the complement,
Markov's and H\"older's inequalities with the finite moments
$\E Q^{\pm sm}$ ($1<m<1/s$) bound it by a power of $\E|\log Q|$. Thus
the two forms of decay are equivalent up to the exponents.

\section{Fixed bond dimension}
\label{app:fixedD}
This section proves Theorems~\ref{fd:thm:toruscontours} and~\ref{fd:thm:lowcorner},
covering the fully traced $p=2$ norm on the square torus at every fixed $D\ge3$. The
estimates on individual connected supports give the graph criterion of
Theorem~\ref{fd:thm:main}.
Section~\ref{app:ext} develops the extensions to $p\ge2$, other graphs
and measured sites. Section~\ref{app:bits} analyzes bit complexity.

\paragraph{Outline of the proof.}
\begin{enumerate}
 \item Proposition~\ref{fd:prop:reduction} reduces the algorithm to a
 bound $\E|\log Q_U(v,w)|\le C\vartheta^{d(v,w)}$ on cross-ratios, and
 \eqref{fd:eq:logfromQ} reduces that bound further to a fractional moment
 $\E|Q_U(v,w)-1|^s$.
 \item Proposition~\ref{fd:prop:identity} expresses $Q-1$ as an exact sum
 over supports $\Gamma$ connecting $v$ to $w$, with random denominators
 given by cavity ratios.
 \item Proposition~\ref{fd:prop:fm} splits each term via H\"older's
 inequality into the second moment of a doubled activity and an inverse
 moment of the denominators.
 \item Lemma~\ref{fd:lem:A} bounds the second moment by
 $2K_D^{|\Gamma|}2^{-|\Gamma|}D^{-|\partial\hat\Gamma|}$, and
 Lemma~\ref{fd:lem:bfs} bounds the inverse moment by
 $C_{q,D}^{|N[\hat\Gamma]\cap U|}$ using a breadth-first removal order.
 \item Theorem~\ref{fd:thm:main} sums these bounds over connected
 supports using the percolation identity of Lemma~\ref{lem:count}(2).
 At $s=0.999$ the criterion holds for $D\ge30$ on finite loopless
 graphs and for $D\ge26$ on regular ones of degree at least four.
 Sections~\ref{fd:sec:main} and~\ref{fd:sec:torus} also give the
 unconditioned weights used for measurements and finite-bit estimates.
 Counting the full edge boundary in
 Section~\ref{fd:sec:toruscontours} proves exponential decay there for
 $D\ge12$. Section~\ref{fd:sec:toruspeeling} covers $8\le D\le11$ by a
 second moment, and Sections~\ref{fd:sec:torusseven}--\ref{fd:sec:sevencount}
 cover $D=7$ by a fourth moment. Section~\ref{fd:sec:sixfull} proves
 the $D=6$ bound by integrating adjacent sites and counting tile patterns.
 \item At $D=5$, Section~\ref{fd:sec:fivefull} proves exponential decay
 directly for the normalized cavity difference at every boundary size.
 Section~\ref{fd:sec:lowcorner} controls the mixed term and the weighted
 input purity to reach $D=3,4$ at $p=2$ and $D=2$ at $p=3$.
\end{enumerate}

\subsection{Cavity ratios and cross-ratios}
\label{fd:sec:setting}
We keep the notation of Section~\ref{sec:model}. Unless stated otherwise,
in Section~\ref{sec:fixedD} and this section $p=2$ and every site is traced
($p_x\equiv2$); Proposition~\ref{ext:prop:p} treats $p\ge2$ and
Section~\ref{ext:sec:obs} treats measured sites. For $U\subseteq V$ on the
torus $G=(V,\mathcal E)$, define
\[
 F(U)=\Contr[E_x/2\ (x\in U);\ I\ (x\notin U)]/D^{2N} .
\]
As shown in Section~\ref{app:cavity}, $F(U)\ge0$ everywhere and $F(U)>0$
almost surely: at $a_{x,1}=(1,\dots,1)$ and $a_{x,2}=0$, for instance,
every $E_x$ is the all-ones matrix, so the polynomial $F(U)$ is positive
there and thus nonzero almost everywhere. For $v\notin U$, the \emph{cavity
ratio}
\[
 R(v\,|\,U)=\frac{F(U\cup\{v\})}{F(U)}=\Tr\bigl(\hat\rho\,E_v\bigr)/2
\]
involves a density matrix $\hat\rho$ on the four legs of $v$
($\Tr\hat\rho=1$) that does not depend on $A_v$. Hence
\begin{equation}
 \E\bigl[R\,\big|\,\hat\rho\bigr]=1,\qquad
 \E\bigl[R^{-q}\,\big|\,\hat\rho\bigr]=:f_q(\hat\rho)\le C_q:=2^q\Gamma(2-q)
 \quad(0\le q<2),
 \label{fd:eq:inverse}
\end{equation}
with equality when $\hat\rho$ is pure. In the notation
$C_{q,D}=\E\bar G_{2D}^{-q}$ of Lemma~\ref{fd:lem:bfs}, $C_q=C_{q,1}$.
Indeed, $R=\sum_{a,i}\lambda_i|g_{ai}|^2/2$, where $(\lambda_i)$ is the
spectrum of $\hat\rho$ and the $g_{ai}\sim\mathcal{CN}(0,1)$ are i.i.d. As a
function of $(\lambda_i)$, $f_q$ is permutation symmetric and convex (being
the expectation of a convex function of a linear form), hence Schur-convex.
Because a pure spectrum majorizes every other, it maximizes $f_q$. More
generally, any spectrum with $\lambda_{\max}\le1/2$ is majorized by
$(\tfrac12,\tfrac12,0,\ldots)$, so both $f_q$ and $\E\log(1/R)$ are bounded
above by their rank-two values. Writing $U+v$ for $U\cup\{v\}$, we define
the \emph{cross-ratio} for distinct $v,w\notin U$ by
\[
 Q_U(v,w)=\frac{F(U+v+w)\,F(U)}{F(U+v)\,F(U+w)} .
\]

\subsection{Reduction to mean cross-ratio decay}
\label{fd:sec:reduction}

\begin{lemma}
\label{fd:lem:logmoments}
We have $\E\log^2R(v|U)\le 1.6$, and hence $\E\log^2Q_U(v,w)\le6.4$. More
generally, for every $r\ge1$,
\[
 \E|\log R(v|U)|^r\le c_r:=\frac{\Gamma(2+r)}{2^r}+2\Bigl(\frac re\Bigr)^r,
\]
and $\E|\log Q_U(v,w)|^r\le2^rc_r$.
\end{lemma}
\begin{proof}
For $R\ge1$, $\log^2R\le(R-1)^2$ with $\E(R-1)^2=\Tr\hat\rho^2/2\le1/2$;
for $R<1$, $\log^2R\le(4/e^2)R^{-1}$ with $\E R^{-1}\le2$. For general $r$,
when $R\ge1$ we use $|\log R|^r\le R^r$ together with
$\E R^r\le\Gamma(2+r)/2^r$ (since $x\mapsto x^r$ is convex, the pure cavity
maximizes $\E R^r$, where $R\sim\mathrm{Gamma}(2,1)/2$); when $R<1$ we use
$\log^r(1/R)\le(r/e)^rR^{-1}$. The bounds on $Q_U(v,w)$ follow from
$\log Q_U(v,w)=\log R(v|U+w)-\log R(v|U)$.
\end{proof}

\begin{proposition}[Reduction]
\label{fd:prop:reduction}
Let $D\ge2$. Suppose there are constants $C_0$ and $\vartheta<1$ such that
$\E|\log Q_U(v,w)|\le C_0\vartheta^{d(v,w)}$ for all $U$ and all distinct
$v,w\notin U$; raising $C_0$ or $\vartheta$ only weakens this hypothesis,
so we may assume $C_0\ge1$ and $\vartheta\ge1/2$. Then there is an
algorithm that, given any $\epsilon,\eta\in(0,1)$, outputs $\widehat Z$
satisfying $\Prob\{|\log\widehat Z-\log Z|>\epsilon\}\le\eta$ with
operation count
\[
 N\,(C_1N/(\epsilon\eta))^{O(\log D/\log(1/\vartheta))},
\]
where $C_1=8C_0/(1-\vartheta)^2$ and the implied constant in the exponent
is absolute. If the truncation radius $\ell$ chosen in the proof is at
least $\lfloor L/2\rfloor$, the algorithm contracts the torus exactly at cost
$D^{O(L)}\le D^{O(\ell)}$, so the same bound holds in all cases.
\end{proposition}
\begin{proof}
Order the sites $v_1,\dots,v_N$ and write $\log F=\sum_i\log R_i$ with
$U_i=\{v_1,\dots,v_{i-1}\}$ and $R_i=R(v_i|U_i)$. Let $R_i^{(\ell)}$ be the
same ratio with every active site outside the ball $B_\ell(v_i)$ replaced
by $I$. Because identity sites cut every leg, $R_i^{(\ell)}$ reduces to a
ratio of two contractions on a single ball, costing $D^{O(\ell)}$ in the
strip order.

Restore the active sites $w_1,\dots,w_m$ of $U_i\setminus B_\ell(v_i)$ one
by one and set $W_t=(U_i\cap B_\ell(v_i))\cup\{w_1,\dots,w_t\}$.
Telescoping gives
\[
 \log R_i-\log R_i^{(\ell)}=\sum_{t=1}^m\log Q_{W_{t-1}}(v_i,w_t).
\]
At most $4d$ sites of the torus lie at distance $d$ from $v_i$. Hence
\[
 \E|\log R_i-\log R_i^{(\ell)}|\le C_0\sum_{d>\ell}4d\,\vartheta^d\le C_1\ell\vartheta^\ell,
 \qquad C_1=\frac{8C_0}{(1-\vartheta)^2}.
\]
Summing over $i$ and applying Markov's inequality shows that the output
$2^ND^{2N}\exp\sum_i\log R_i^{(\ell)}$ fails with probability at most
$NC_1\ell\vartheta^\ell/\epsilon$. Choose
$\ell=\lceil2\log(C_1N/(\epsilon\eta))/\log(1/\vartheta)\rceil$ and set
$\delta=\epsilon\eta/(C_1N)$, so that $\delta\le(1-\vartheta)^2/8\le1/32$
and $\vartheta^\ell\le\delta^2$. Since
$\log(1/\vartheta)\ge1-\vartheta\ge\sqrt{8\delta}$, we have
$\ell\delta\le\sqrt{\delta/2}\,\log(1/\delta)+\delta<1$, and the failure
probability is at most $(\ell\delta)\,\eta<\eta$. Moreover,
$\log(1/\delta)\ge\log32>\log(1/\vartheta)$ implies
$\ell\le3\log(1/\delta)/\log(1/\vartheta)$, yielding the stated cost.
\end{proof}

Because the hypothesis controls expectations rather than worst-case events,
a rare bad region enters only through its probability, avoiding any union
bound over the $N$ sites. Such rare regions are the source of the Griffiths
singularities that expansions for disordered systems must
control~\cite{sm:frohlichimbrie,sm:vdkp}. Working with means is the crux of the
program; the price is that the failure probability $\eta$, which is over
instances and cannot be amplified, enters the cost polynomially as
$1/\eta$ (by contrast, Theorem~\ref{ld:thm:polylog} pays for $\eta$ only in
its threshold $D\gtrsim\log(N/\eta)$, not in the cost).

By Lemma~\ref{fd:lem:logmoments}, it suffices to bound a fractional moment
$m=\E|Q-1|^s$: for every $r>1$ and $0<s\le1$, with $c_r$ as in
Lemma~\ref{fd:lem:logmoments},
\begin{equation}
 \E|\log Q|\le2^sm+(2^rc_r)^{1/r}(2^sm)^{1-1/r}.
 \label{fd:eq:logfromQ}
\end{equation}
Indeed, let $A=\{|Q-1|>1/2\}$. On $A^c$, $|\log Q|\le2|Q-1|\le(2|Q-1|)^s$,
so $\E[|\log Q|;A^c]\le2^sm$. On $A$, Markov's inequality gives
$\Prob(A)\le2^sm$, and applying H\"older's inequality with exponents $r$
and $r/(r-1)$ together with $\E|\log Q|^r\le2^rc_r$ yields
$\E[|\log Q|;A]\le(2^rc_r)^{1/r}(2^sm)^{1-1/r}$.

\subsection{An exact connecting-support identity}
\label{fd:sec:identity}

Fix $U$ and two holes $v,w\notin U$, set $a=N_v/2$ and $b=N_w/2$, and let
$F(X,Y)$ denote the network on $U$ with $X$ at $v$ and $Y$ at $w$. Because
$E/2=I+N/2$ and $F$ is multilinear in the site operators,
\begin{equation}
 Q-1=\frac{\kappa}{R(v|U)\,R(w|U)},\qquad
 \kappa=\frac{F(a,b)F(I,I)-F(a,I)F(I,b)}{F(I,I)^2}.
 \label{fd:eq:Qkappa}
\end{equation}

\begin{proposition}[Only connecting supports contribute]
\label{fd:prop:identity}
Let $\Delta_x=(I+n_x)^{\otimes2}-I^{\otimes2}$ with $n_x=N_x/2$,
$\mathsf H_v=a\otimes I-I\otimes a$, and
$\mathsf H_w=b\otimes I-I\otimes b$. For $\Gamma\subseteq U$, set
$\hat\Gamma=\Gamma\cup\{v,w\}$ and let $T(\Gamma)$ be the contraction of
the \emph{doubled} network carrying $\Delta_x$ on $\Gamma$, $\mathsf H_v$
and $\mathsf H_w$ at the holes, and $I^{\otimes2}$ elsewhere, normalized by
$D^{2|\mathcal E|}=D^{4N}$. Writing $N[S]=S\cup\partial_VS$ for the closed
vertex neighborhood, we have
\begin{equation}
 \kappa=\frac12\sum_{\substack{\Gamma\subseteq U\\ \hat\Gamma\ \text{connected}}}
 T(\Gamma)\left(\frac{F(U\setminus N[\hat\Gamma])}{F(U)}\right)^{2},
 \label{fd:eq:identity}
\end{equation}
and every support in which $v$ and $w$ lie in different components
contributes zero.
\end{proposition}
\begin{proof}
Bilinearity gives
$F(X,Y)F(I,I)-F(X,I)F(I,Y)=\frac12F^{\otimes2}(X\otimes I-I\otimes X,
Y\otimes I-I\otimes Y)$, where $F^{\otimes2}$ is the doubled network with
site operators $M_x\otimes M_x$. Expand $M_x\otimes M_x=I^{\otimes2}+\Delta_x$
on $U$ and decompose each resulting support, together with the holes, into
its connected components.

Swapping the two copies leaves $M_x\otimes M_x$, $\Delta_x$, and
$I^{\otimes2}$ invariant while reversing the sign of $\mathsf H_v$ and
$\mathsf H_w$. A component containing exactly one hole is closed off by
$I^{\otimes2}$ and thus has a scalar value that is odd under a symmetry
leaving it invariant, so it vanishes. Components containing neither hole
resum into the doubled-network vacuum factor $F(U\setminus N[\hat\Gamma])^2$;
dividing by $F(I,I)^2=F(U)^2$ gives~\eqref{fd:eq:identity}.
\end{proof}

Numerical checks of~\eqref{fd:eq:identity} appear in
Section~\ref{app:checks}.

\subsection{A fractional-moment inequality}
\label{fd:sec:fm}

As in the fractional-moment method of~\cite{sm:aizenmanmolchanov}, we bound
$\E|\cdot|^s$ for $s<1$ by integrating out one site variable at a time with
the others held fixed.

\begin{proposition}
\label{fd:prop:fm}
For $0<s<1$, set $p'=2/(2-s)$ and $q=2sp'$. Then
\begin{equation}
 \E|Q_U(v,w)-1|^s\le C_{sp'}^{2/p'}
 \sum_{\substack{\Gamma\subseteq U\\ \hat\Gamma\ \text{connected}}}
 \bigl(\E\,T(\Gamma)^2\bigr)^{s/2}\,M_q(\Gamma)^{1/p'},
 \label{fd:eq:fm}
\end{equation}
where $M_q(\Gamma)=\E\prod_{j}R_{x_j}^{-q}$, $x_1,x_2,\dots$ enumerates
$N[\hat\Gamma]\cap U$ in any fixed order, and
$R_{x_j}=R\bigl(x_j\,\big|\,U\setminus\{x_1,\dots,x_j\}\bigr)$ is the
removal ratio of $x_j$ at its turn. By telescoping,
$\prod_jR_{x_j}=F(U)/F(U\setminus N[\hat\Gamma])$, so $M_q(\Gamma)$ is
independent of the order (only the sequential bounds used below depend on
it). When $q<2$, $M_q(\Gamma)\le C_q^{|N[\hat\Gamma]\cap U|}$; if
$M_q(\Gamma)$ is infinite, the inequality holds trivially. The constant
$C_{sp'}$ is finite because $sp'<2$.
\end{proposition}
\begin{proof}
By~\eqref{fd:eq:Qkappa}, \eqref{fd:eq:identity}, and the subadditivity of
$t\mapsto t^s$ (dropping the factor $2^{-s}\le1$ from the prefactor
$\frac12$ in~\eqref{fd:eq:identity}), each connecting support $\Gamma$
contributes at most $|T(\Gamma)|^s\Pi$, where
$\Pi=(R_vR_w)^{-s}\prod_jR_{x_j}^{-2s}$: the factor $(R_vR_w)^{-s}$ comes
from~\eqref{fd:eq:Qkappa}, and the removal ratios telescope to
$\prod_jR_{x_j}^{-2s}=(F(U\setminus N[\hat\Gamma])/F(U))^{2s}$. Apply
H\"older's inequality with exponents $2/s$ and $p'$, noting that $T(\Gamma)$
is a contraction of Hermitian site operators and hence real, so $|T|^2=T^2$.
To bound $\E\Pi^{p'}$, integrate first over $A_v$ (which appears only in
$R_v$), then over $A_w$, and then over the removed sites in order. Each
$A_{x_j}$ enters only $R_{x_j}$ and ratios already integrated out, and
$R_v,R_w$ do not depend on the removal order. At every step the ratio being
integrated has the form $\Tr(\hat\rho E_x)/2$ with $\hat\rho$ independent
of the integration variable, so~\eqref{fd:eq:inverse} applies.
\end{proof}

\subsection{Doubled activities}
\label{fd:sec:balance}

For a single polymer, Lemma~\ref{lem:replica} gives
$\E Y_\Gamma^2=2^{-|\Gamma|}D^{-|\partial\Gamma|}$; the doubled activities
satisfy a bound of the same form. For any (not necessarily connected)
$B\subseteq V$, set
\[
 Y_B=\Contr[n_x\ (x\in B);\ I\ (x\notin B)]/D^{2N},\qquad n_x=N_x/2,
\]
so that the hole fillings are $a=n_v$ and $b=n_w$.

\begin{lemma}[Doubled activities]
\label{fd:lem:A}
For every $U$, every $\Gamma\subseteq U$ with $\hat\Gamma$ connected,
and every $D\ge1$,
\[
 \E\,T(\Gamma)^2\le2K_D^{|\Gamma|}
 2^{-|\Gamma|}D^{-|\partial\hat\Gamma|},\qquad
 K_D=1+\frac5{2D}+\frac9{2D^2}+\frac3{D^3}\le1+\frac{10}D.
\]
\end{lemma}
\begin{proof}
\emph{Step 1: reduction to single-layer activities.} Expanding
$\Delta_x=n_x\otimes I+I\otimes n_x+n_x\otimes n_x$ assigns each
$x\in\Gamma$ to copy~$1$, copy~$2$, or both, while $\mathsf H_v$ and
$\mathsf H_w$ assign each hole to a single copy, with sign $+$ if both
holes occupy the same copy and $-$ otherwise. Because the doubled
contraction factorizes over the two copies and is invariant under swapping
them,
\[
 T(\Gamma)=2(P-M),\qquad
 P=\sum_{S_1\cup S_2=\Gamma}Y_{S_1\cup\{v,w\}}Y_{S_2},\qquad
 M=\sum_{S_1\cup S_2=\Gamma}Y_{S_1\cup\{v\}}Y_{S_2\cup\{w\}}.
\]
Moreover, $\E[PM]$ is a sum of expectations
$\E[Y_{B_1}Y_{B_2}Y_{B_3}Y_{B_4}]$, each nonnegative by the four-copy
formula of Step~2 below (derived independently). Hence
$\E T^2=4(\E P^2-2\E PM+\E M^2)\le4(\E P^2+\E M^2)$.

\emph{Step 2: a four-copy replica sum.} Lemma~\ref{lem:site} with $m$
copies reads
\[
 \E[n^{\otimes m}]=\sum_{\tau\in\Pi_m}2^{\cyc(\tau)-m}P_\tau .
\]
Its replica argument then gives, for any $B_1,\dots,B_4\subseteq V$,
\[
 \E\prod_{c=1}^4Y_{B_c}=\sum_{\tau}\ \prod_x2^{\cyc_{\Omega_x}(\tau_x)-|\Omega_x|}
 \prod_{xy\in\mathcal E}D^{-|\tau_x^{-1}\tau_y|}.
\]
Here $\Omega_x=\{c:x\in B_c\}$, $\tau_x$ ranges over the fixed-point-free
permutations of $\Omega_x$ extended by the identity to $\{1,2,3,4\}$ (with
$\tau_x=\mathrm{id}$ when $\Omega_x=\emptyset$), and $\cyc_{\Omega_x}$
counts the cycles inside $\Omega_x$. Every term is nonnegative.

Expanding $\E P^2$ over $(S_1,S_2)$ and $(S_3,S_4)$ amounts to summing over
site patterns $\Omega_x$ satisfying $\Omega_x\cap\{1,2\}\ne\emptyset$ and
$\Omega_x\cap\{3,4\}\ne\emptyset$ for $x\in\Gamma$, with
$\Omega_v=\Omega_w=\{1,3\}$. Thus $\E P^2$ is the partition function of a
spin model on $\hat\Gamma$ in which each $x\in\Gamma$ has $21$ states:
\begin{itemize}
 \item $4$ transpositions ($|\Omega_x|=2$);
 \item $8$ three-cycles ($|\Omega_x|=3$);
 \item $3$ fixed-point-free involutions and $6$ four-cycles ($|\Omega_x|=4$).
\end{itemize}
The holes are frozen in the transposition $(13)$.

\emph{Step 3: a tree bound.} Factor out $2^{-1}D^{-\out(x)}$ at each
$x\in\hat\Gamma$, giving an overall prefactor
$2^{-|\Gamma|-2}D^{-|\partial\hat\Gamma|}$. Relative to this reference, a
state $(\Omega,\tau)$ at $x$ carries weight
$a_x=2^{\cyc_\Omega(\tau)-|\Omega|+1}D^{-\out(x)(|\tau|-1)}$. Because
$|\tau|\ge1$, this weight equals $1$, $1/2$, $1/2$, or $1/4$ times a
nonpositive power of $D$ for the four state types, so $a_x\le1$ always.
Root a spanning tree of $\hat\Gamma$ at $v$ and drop all non-tree edges.
The message from $x\in\Gamma$ given parent state $t$ is then at most
$m(t)=\sum_sa(s)D^{-|t^{-1}s|}$, where $a(s)\in\{1,\tfrac12,\tfrac14\}$ is
the $D$-independent part of $a_x$ and $t$ ranges over the $21$ states
(which include the hole states $(13)$ and $(24)$). Direct enumeration
(\path{kexact.py}) shows that $m(t)$ takes five distinct
values, with the maximum attained when $t$ is a transposition: the
remaining states then have total weight $5/2$, $9/2$, and $3$ at Cayley
distances $1$, $2$, and $3$, giving $m(t)=K_D$. Indeed, with
$\varepsilon=1/D$, the differences between $K_D$ and the other four values
factor as $\frac12(1-\varepsilon)^2(1+\varepsilon)$,
$\frac14(2-\varepsilon)(1-\varepsilon)(1+\varepsilon)$,
$\frac12(1+3\varepsilon)(1-\varepsilon)(1+\varepsilon)$, and
$\frac14(3-2\varepsilon)(1-\varepsilon)(1+\varepsilon)$, all nonnegative
for $D\ge1$. Since $5/2+9/2+3=10$, we obtain $K_D\le1+10/D$ for $D\ge1$.
The frozen hole $w$ contributes a local factor at most $1$ (the factors
from its subtree are already accounted for in $K_D^{|\Gamma|}$), so
$\E P^2\le2^{-|\Gamma|-2}D^{-|\partial\hat\Gamma|}K_D^{|\Gamma|}$.

The same bound holds for $\E M^2$, where the holes are frozen in $(13)$ and
$(24)$. Combining these estimates with Step~1 yields
$\E T^2\le4\cdot2\cdot2^{-|\Gamma|-2}D^{-|\partial\hat\Gamma|}K_D^{|\Gamma|}$,
proving the lemma.
\end{proof}

\begin{remark}[Sharpness]
The bound is far from tight, though the true ratio is not uniformly close
to one. Over all $\hat\Gamma$ with $|\Gamma|\le2$ and all hole pairs,
$\E T^2/(2^{-|\Gamma|}D^{-|\partial\hat\Gamma|})$ ranges from $0.48$ to
$3.03$ at $D=2$, peaking for adjacent holes with $\Gamma$ a two-site path
attached to one of them (\path{hypA.py}), still well
below $2K_2^2\approx28.1$. For compact shapes with holes at corners, the
ratio grows with $|\Gamma|$ roughly as $1.24^{|\Gamma|}$ at $D=2$,
$1.012^{|\Gamma|}$ at $D=4$, and $1.0003^{|\Gamma|}$ at $D=10$
(\path{growth.py}). All these shapes are
polyominoes in $\mathbb Z^2$, which embed with the same induced graph and
edge boundary in every torus whose side length $L$ exceeds their extent
($L\ge11$ suffices for all of them). The effective per-site constant
therefore approaches one faster than $K_D$, because the tree bound drops
the domain-wall cost on non-tree edges.
\end{remark}

\subsection{Cavities along a breadth-first removal}
\label{fd:sec:bfs}

The bound $M_q(\Gamma)\le C_q^{|N[\hat\Gamma]\cap U|}$ in
Proposition~\ref{fd:prop:fm} assumes the worst case of~\eqref{fd:eq:inverse},
a pure cavity. By the Jensen criterion below, that constant is too large to
sum the bound over compact $\Gamma$ (a limitation of the bound, not of the
true sum). Proposition~\ref{fd:prop:fm}, however, permits any removal
order, and choosing the order appropriately rules out pure cavities
altogether.

\begin{lemma}[Breadth-first cavities]
\label{fd:lem:bfs}
Let $U\subseteq V$, let $v,w\notin U$ be distinct, and let
$\Gamma\subseteq U$ have $\hat\Gamma$ connected. Enumerate
$N[\hat\Gamma]\cap U$ as $x_1,x_2,\dots$ in nondecreasing order of graph
distance from $v$ in the induced subgraph $G[N[\hat\Gamma]]$, breaking ties
by a fixed rule independent of the tensors. Then at every step $j$:
\begin{enumerate}
 \item The site $x_j$ has a neighbor outside
 $U\setminus\{x_1,\dots,x_{j-1}\}$.
 \item The normalized cavity $\hat\rho_j$ of
 $R_{x_j}=R(x_j\,|\,U\setminus\{x_1,\dots,x_j\})$ has all eigenvalues at
 most $1/D$.
 \item For $0\le q<2D$, the conditional inverse moment satisfies
 \[
  \E\bigl[R_{x_j}^{-q}\,\big|\,\hat\rho_j\bigr]\le C_{q,D}:=
  \frac{(2D)^q\,\Gamma(2D-q)}{\Gamma(2D)}.
 \]
\end{enumerate}
Consequently, $M_q(\Gamma)\le C_{q,D}^{|N[\hat\Gamma]\cap U|}$ for this
order.
\end{lemma}
\begin{proof}
(1) Because $\hat\Gamma$ is connected, so is $N[\hat\Gamma]$, which
contains $v$. Every $x\in N[\hat\Gamma]\setminus\{v\}$ has a neighbor
$y\in N[\hat\Gamma]$ closer to $v$ by one step. Either $y\notin U$ (as when
$y=v$) or $y\in U$ and $y$ precedes $x$ in the order; in both cases
$y\notin U\setminus\{x_1,\dots,x_{j-1}\}$ when $x=x_j$.

(2) An inactive site carries
$I=\bigotimes_{\rm legs}\delta(\text{ket},\text{bra})$, which closes each
of its legs independently. The environment of $x_j$ on the leg toward $y$
is therefore $\delta(\text{ket},\text{bra})$, independent of the rest of
the network. Hence the cavity factorizes as $I_D\otimes\rho'$, so after
normalization every eigenvalue is at most $1/D$.

(3) As noted after~\eqref{fd:eq:inverse}, $f_q$ is Schur-convex in the
spectrum. Every spectrum with $\lambda_{\max}\le1/D$ is majorized by the
uniform distribution on $D$ states, for which $R=G/(2D)$ with
$G\sim\mathrm{Gamma}(2D,1)$, giving $f_q=\E(G/2D)^{-q}=C_{q,D}$.

The final bound follows by integrating out the removed sites in order, as
in the proof of Proposition~\ref{fd:prop:fm}, and applying (3) pointwise.
\end{proof}

Explicitly, $\log C_{q,D}=q\,(\log2D-\psi(2D))+O(q^2/D)$, which is of
order $q(q+1)/(4D)$. Thus each removal in breadth-first order costs only
$1+O(1/D)$; for instance, $C_{1/4,2}=1.0425$, and in the regime used below
($s=0.999$, $q\approx3.99$) we have $C_{q,27}\approx1.21$,
$C_{q,31}\approx1.18$, and $C_{q,100}\approx1.05$. Moreover,
$C_{q,D}=\E[\bar G_{2D}^{-q}]$, where $\bar G_n$ is the mean of $n$
independent standard exponentials. Since $\bar G_n$ decreases in convex
order with $n$, $C_{q,D}$ decreases in $D$. By Jensen's inequality
$C_{q,D}\ge(\E\bar G_{2D})^{-q}=1$, and likewise $K_D\ge1$; both
inequalities are used below when we replace exponents by upper bounds.

\begin{remark}[Why the order matters]
Controlling $T$ via its second moment imposes an intrinsic threshold on the
fractional-moment balance. Applying~\eqref{fd:eq:fm} with H\"older
exponents $a$ for $T$ and $b$ for the product of ratios gives $q=2sb$. By
Jensen's inequality,
$(\E\prod_jR_{x_j}^{-q})^{1/b}\ge\exp(2s\sum_j\E\log(1/R_{x_j}))$, whereas
the $T$ factor bounded through $\E T^2$ decays at best as $2^{-s/2}$ per
vertex. (If $sa<2$, Lyapunov's inequality allows $(\E|T|^{sa})^{1/a}$ to be
smaller; this threshold belongs to the second-moment route, not to the
problem itself.) The interior balance can therefore close only if
$\E\log(1/R)<\tfrac14\log2\approx0.173$ on average over the removed sites.

A pure cavity has $\E\log(1/R)=\log2-\psi(2)\approx0.270$, so the
worst-case sequential bound cannot close the balance. Although the sum
$\sum_j\E\log(1/R_{x_j})=\E\log(F(U\setminus N[\hat\Gamma])/F(U))$ is
independent of the order, the breadth-first order makes it easy to bound:
every cavity along that order has a maximally mixed leg, so for any order
\[
 \sum_j\E\log(1/R_{x_j})\le|N[\hat\Gamma]\cap U|\,(\log2D-\psi(2D)),
\]
which is of order $|N[\hat\Gamma]\cap U|/(4D)$. No typicality of the
environment is needed: the maximally mixed leg is supplied by the
already-removed sites. The inverse-moment factor thus leaves ample room;
the unconditioned sum $x_s+\theta$ approaches one near its certified
endpoint $D=31$ because of $K_D$ and the boundary cost $\theta$.
\end{remark}

Numerical checks of Lemmas~\ref{fd:lem:A} and~\ref{fd:lem:bfs} appear in
Section~\ref{app:checks}.

\subsection{Summation over connecting supports}
\label{fd:sec:main}

\begin{theorem}[Site-percolation criterion for cavity locality]
\label{fd:thm:main}
Let $G=(V,\mathcal E)$ be a finite loopless graph, allowing parallel
edges, with independent standard complex Gaussian site tensors, physical
dimension $p\ge2$, bond dimension $D$, and all physical legs traced.
Fix $0<s<1$. For $U\subseteq V$ and distinct $v,w\notin U$, expand
$Q_U(v,w)-1$ over connected supports $S=\Gamma\cup\{v,w\}$,
$\Gamma\subseteq U$, as in~\eqref{fd:eq:Qkappa}--\eqref{fd:eq:identity}.
Suppose the $s$-moment of the absolute value of each summand is at most
$H x^{|\Gamma|}\theta^{|\partial_V S|}$, uniformly in $U,v,w$, where
$H<\infty$, $x,\theta>0$, and $x+\theta<1$. Here $\partial_V S$ is the
set of exterior vertices adjacent to $S$. With $d=d_G(v,w)$,
\begin{equation}
 \E|Q_U(v,w)-1|^s\le A\rho^d,\qquad
 A=H/x,\quad \rho=x/(1-\theta).
 \label{fd:eq:fmdecay}
\end{equation}
For every $r>1$, $\E|\log Q_U(v,w)|\le C_r\vartheta_r^d$ with
$\vartheta_r=\rho^{1-1/r}$ and $C_r$ depending only on $A,s,r$.
For holes in different components, $Q_U(v,w)=1$.

At $s=0.999$, the following sufficient ranges hold for every $p\ge2$.
The last column bounds $x+\theta$ at the indicated lower endpoint,
uniformly in the graph size.
\[
\begin{array}{lcc}
 \toprule
 G & D & x+\theta\\
 \midrule
 \text{Any finite loopless graph} & \ge30 & <4981/5000\\
 h\text{-regular},\ h\ge4 & \ge26 & <4993/5000\\
 \bottomrule
\end{array}
\]
\end{theorem}

\begin{proof}[Proof of Theorem~\ref{fd:thm:main}]
Write $S=\Gamma\cup\{v,w\}$, $g=|S|-2$, $b=|\partial S|$ for the
number of boundary edges counted with multiplicity, and
$\beta=|\partial_V S|$ for the number of outer boundary vertices.
If the holes are in distinct graph components, the network factorizes
and $Q_U(v,w)=1$. Otherwise put $d=d(v,w)$.
Every connected $S$ containing both holes has $|S|\ge d+1$.
By~\eqref{fd:eq:Qkappa} and~\eqref{fd:eq:identity} each such $S$ contributes
one signed summand to $Q_U(v,w)-1$. Suppose that its $s$-moment is at
most $H x^g\theta^\beta$. Subadditivity for $0<s<1$ bounds the
$s$-moment of the sum by the sum of these bounds. For $x<x'\le1-\theta$,
\[
 x^g\theta^\beta\le
 x^{-2}(x/x')^{d+1}(x')^{|S|}(1-x')^\beta .
\]
The last two factors are the probability that $S$ is the occupied
cluster of $v$ in independent site percolation of density $x'$.
The sum over all connected sets containing $v$ is $x'$. Requiring
$w\in S$ and $S\setminus\{v,w\}\subseteq U$ only restricts the sum.
Thus $\E|Q_U(v,w)-1|^s\le(H/x)(x/x')^d$. At $x'=1-\theta$ put
$A=H/x$ and $\rho=x/(1-\theta)$. Equation~\eqref{fd:eq:logfromQ} gives,
for every $r>1$,
\[
 \E|\log Q_U(v,w)|\le
 \bigl[2^s A+(2^r c_r)^{1/r}(2^sA)^{1-1/r}\bigr]
 \rho^{(1-1/r)d}.
\]
The logarithmic moment estimate is uniform for $p\ge2$ by
Sec.~\ref{ext:sec:physicaldimensionproof}.

\emph{A weight on every finite loopless graph.}
Set $\gamma=s/2$, $p'=2/(2-s)$, $q=2sp'$, and
$H=2^\gamma C_{sp'}^{2/p'}$, using the $p=2$ bound at each hole.
For integer $j<pd$ the inverse moment of the mean of $pd$ unit
exponentials is $(pd)^j/\prod_{i=1}^j(pd-i)$ and decreases with $p$.
For the explicit bounds take $D\ge3$ and write
\[
 B_{j,d}=\frac{(2d)^j}{\prod_{i=1}^j(2d-i)},\qquad
 J_d=K_d B_{4,d},\qquad V_D=B_{2,D}.
\]
Choose a rooted order of $S$ from $v$ so that each nonroot vertex has
an earlier neighbor. Delete $\Gamma$ in that order, skipping both holes,
and then delete $\partial_V S\cap U$. Each internal deletion has a
closed leg to an earlier vertex, and each outer deletion has a closed
leg into $S$. These assertions hold also when two sites share
multiple edges, since the inactive tensor is the product of the
identities on all its incident legs.

In the $s$-moment of this summand discard the prefactor $2^{-s}\le1$
from~\eqref{fd:eq:identity}. Condition on all tensors outside $S$
before applying H\"older as in
Proposition~\ref{fd:prop:fm}. The outer removal ratios now depend only
on the conditioned tensors, while $T(\Gamma)$ uses only the tensors
in $S$. Apply H\"older inside $S$ to $|T(\Gamma)|^s$ and
$(R_v R_w)^{-s}\prod_{y\in\Gamma}R_y^{-2s}$. In the second factor
integrate the two holes first, then the internal sites in deletion
order. A site with $i$ closed legs has conditional inverse moment
at most $C_{q,D^i}(p)$ by Lemma~\ref{fd:lem:bfs}, uniformly in the
exterior tensors. Take the $1/p'$ power and integrate the outer
ratios in their deletion order. Their exponent is $2s$. Lyapunov's
inequality gives the two costs
\[
 C_{q,D^i}(p)^{1/p'}\le B_{4,D^i}^{\gamma},\qquad
 C_{2s,D}(p)\le V_D^s .
\]
Skipped outer sites have cost one. The doubled-activity estimate is
$\E T(\Gamma)^2\le2p^{-g}D^{-b}K_D^g$. As shown in
Sec.~\ref{ext:sec:physicaldimensionproof}, the two frozen holes and
the two replica sums give a prefactor at most $8/p^2\le2$, and each
tree message is bounded by $K_{D,p}\le K_D$.
Its proof uses one spanning tree of $S$ and discards the other edge
weights, each at most one. It holds for every vertex degree. Combining
the bounds and using $b\ge\beta$ yields the claimed support weight with
\begin{equation}
 x=(J_D/p)^\gamma,\qquad
 \theta=(V_D^2/D)^\gamma .
 \label{fd:eq:conditioned-graph}
\end{equation}
The regular-graph row follows from the edge count in
Sec.~\ref{fd:sec:torus}. On the square torus take $C_0\ge1$ at least
the log-moment prefactor and $\vartheta=\max\{1/2,\rho^{1-1/r}\}$.
For log tolerance $\epsilon$ and failure probability $\eta$,
Proposition~\ref{fd:prop:reduction} gives cost
$N(C_1N/(\epsilon\eta))^a$, where $C_1=8C_0/(1-\vartheta)^2$
and $a=O(\log D/\log(1/\vartheta))$. When $L\ge4$,
$N/(\epsilon\eta)\ge16$, so multiplying $a$ by
$1+\log C_1/\log16$ absorbs $C_1$. Fixing $s,r$ and the weights at
each $(p,D)$ gives the exponent $c_{D,p}$ ($c_D$ at $p=2$).
Smaller tori can be contracted exactly in $O_{p,D}(1)$ operations.
On general graphs the cost of contraction is given in
Corollary~\ref{ext:cor:graph}.
\end{proof}

For the extensions that integrate all removal ratios with the same
exponent $q$, Proposition~\ref{fd:prop:fm} instead gives
$H x_s(p)^g\theta(p)^\beta$, where
\begin{equation}
 x_s(p)=(K_{D,p}/p)^\gamma C_{q,D}(p)^{1/p'},\qquad
 \theta(p)=D^{-\gamma}C_{q,D}(p)^{1/p'} .
 \label{fd:eq:unconditioned-graph}
\end{equation}
Here $C_{t,d}(p)=(pd)^t\Gamma(pd-t)/\Gamma(pd)$ for $t<pd$.
At $p=2$, $s=.999$ the bound $x_s+\theta<9959/10000$ for $D\ge31$
is certified in \path{D0_certificate.py}.

\subsection{Edge counting on regular graphs}
\label{fd:sec:torus}

Suppose $G$ is $h$-regular with $h\ge4$. For each nonroot vertex of
$S$ let $k_i$ count its edges to earlier vertices in the rooted order
above. Each internal edge of $S$ is counted once. If $e(S)$ denotes
their number, then $2e(S)=h(g+2)-b$ and $1\le k_i\le h$. Thus the
number $m$ of vertices of $\Gamma$ with $k_i=1$ satisfies
\[
 (h-1)m\le\sum_{i\ne0}(h-k_i)=h(g+1)-e(S)=(hg+b)/2.
\]
A vertex with $k_i\ge2$ has at least two closed legs at its deletion
and pays at most $B_{4,D^2}^\gamma$. In the replica sum, keep two edges
of that vertex to earlier vertices with weights $w_e,w_f$. Dropping the
other such edges costs at most one, and
$w_e w_f\le(w_e^2+w_f^2)/2$. Expanding the averages gives rooted trees
with one selected predecessor edge per vertex. Each squared edge has
the replica weight for bond dimension $D^2$, so its interior vertex
pays at most $K_{D^2}$ in the tree recursion of Lemma~\ref{fd:lem:A}.
The two-edge argument applies also to distinct edges with the same
endpoint. The frozen hole $w$ has message at most one.

Using $J_{D^2}\ge1$, the interior factors are at most
$J_{D^2}^{\gamma g}J_D^{\gamma m}$. Put $a_h=h/[2(h-1)]$ and
$t_h=1/[2(h-1)]$. The remaining edge factor is
$(J_D^{t_h}/D)^{\gamma b}$. Whenever the following $\theta$ satisfies
$x+\theta<1$, this edge base is below one since $V_D\ge1$.
Using $b\ge\beta$ gives the regular-graph row
\begin{equation}
 x=(J_{D^2}J_D^{a_h}/p)^\gamma,\qquad
 \theta=(J_D^{t_h}V_D^2/D)^\gamma .
 \label{fd:eq:conditioned-regular}
\end{equation}
Both exponents decrease with $h$. Also $K_d$ and each factor
$2d/(2d-i)$ in $B_{j,d}$ decrease with $d$. Hence the largest
weights in the regular row for $D\ge26$, $h\ge4$, $p\ge2$ occur at
$(26,4,2)$, and those in~\eqref{fd:eq:conditioned-graph} for
$D\ge30$, $p\ge2$ occur at $(30,2)$.

\begin{table}[tbp]
\caption{Strict rational upper bounds at $p=2$ and $s=999/1000$.
The fractional-moment rate is bounded by $\bar x/(1-\bar\theta)$
using $x'=1-\theta$.}
\label{fd:tab:constants}
\centering
\begin{tabular}{@{}lcccc@{}}
\toprule
Graph & $D$ & $\bar x$ & $\bar\theta$ & $\bar x+\bar\theta$\\
\midrule
Loopless & 30 & $8038/10000$ & $1924/10000$ & $4981/5000$\\
$4$-regular & 26 & $7851/10000$ & $2135/10000$ & $4993/5000$\\
\bottomrule
\end{tabular}
\end{table}
The first row of Table~\ref{fd:tab:constants} follows by raising
$\bar x$ and $\bar\theta$ to the power $2000$ and comparing with
$(J_D/2)^{999}$ and $(V_D^2/D)^{999}$. For the second row the
comparisons are
\[
 \bar x^{6000}>(J_{D^2}^3 J_D^2/8)^{999},\qquad
 \bar\theta^{12000}>[J_D(V_D^2/D)^6]^{999}.
\]
All four comparisons use integer arithmetic in
\path{site_percolation_certificate.py}.

\emph{Four-regular weights with the same exponent on all removals.}
The edge counts also apply to the unconditioned H\"older estimate used
for the earlier extensions. Write $K_i=K_{D^i,p}$ and
$C_i=C_{q,D^i}(p)$ for $i=1,2$. At $h=4$ the tree factor is
$K_2^g K_1^{(2g+b/2)/3}$. To bound the inverse moments in
Proposition~\ref{fd:prop:fm}, order $W=N[S]\cap U$ by breadth-first
distance from $v$ in $G[N[S]]$. At site $j$ let $l_j$ count the legs to
already inactive sites. Then $1\le l_j\le4$ by Lemma~\ref{fd:lem:bfs}.
Every edge incident to $\Gamma$ contributes once, so
\[
 \sum_j l_j\ge4g-e(\Gamma)\ge4g-e(S)=2g-4+b/2.
\]
Consequently at most $(2g+4\beta+4-b/2)/3$ removals have $l_j=1$.
Each costs $C_1$, and a site with $l_j\ge2$ costs at most $C_2$,
both before taking the $1/p'$ power. Since $|W|\le g+\beta$, the
boundary factors after multiplying by the tree estimate are at most
\[
 (C_1^{4/3}C_2)^{\beta/p'}
 (D^{-\gamma}K_1^{\gamma/6}C_1^{-1/(6p')})^b .
\]
The last base is below one for $D\ge2$, since
$K_1\le K_D\le1+10/D<D^6$ and $C_1\ge1$. Substitution of
$b\ge\beta$ bounds the complete support weight by
$H C_1^{4/(3p')}\tilde x_s(p)^g\tilde\theta(p)^\beta$, where
\begin{equation}
 \begin{aligned}
 \tilde x_s(p)&=p^{-\gamma}(K_1^{2/3}K_2)^\gamma
                       (C_1^{2/3}C_2)^{1/p'},\\
 \tilde\theta(p)&=D^{-\gamma}K_1^{\gamma/6}
                       (C_1^{7/6}C_2)^{1/p'} .
 \end{aligned}
 \label{fd:eq:unconditioned-regular}
\end{equation}
At $p=2$, $s=.999$ this estimate gives the sufficient value $D=27$
certified in \path{fixed_d_finite_bit.py}. All four site factors
in~\eqref{fd:eq:unconditioned-regular} decrease weakly with $p$ and
$D$, as in Sec.~\ref{ext:sec:physicaldimensionproof}.

\begin{remark}[One event for every precision]
\label{fd:rem:allepsilon}
Although Theorem~\ref{fd:thm:toruscontours} is stated for a fixed pair
$(\epsilon,\eta)$, a single event serves all precisions simultaneously. For
$k\ge1$, let $E_k$ be the success event of the algorithm at
$(\epsilon_k,\eta_k)=(2^{-k},\eta2^{-k})$; then
$\Prob(\bigcap_kE_k)\ge1-\eta$. On this event, any requested
$\epsilon\in(0,1)$ is met by running the algorithm with
$k=\lceil\log_2(1/\epsilon)\rceil$, so that $\epsilon_k\ge\epsilon/2$ and
$\eta_k\ge\eta\epsilon/2$. The cost is at most
$N(4N/(\epsilon^2\eta))^{c_D}$, doubling the degree in $1/\epsilon$.
Because the argument uses only that the hypotheses are independent of
$\eta$, it applies equally to Theorems~\ref{ext:thm:sampler},
\ref{small:thm:decorated}, and~\ref{bias:thm:constant}, but not to
Theorem~\ref{ld:thm:perimeterpoly}, whose threshold $D_0$ depends on
$\eta$.
\end{remark}

\subsection{Full edge-boundary weights on the square torus}
\label{fd:sec:toruscontours}

\begin{proof}[Contour estimate for Theorem~\ref{fd:thm:toruscontours} at $D\ge12$]
Fix $s=999/1000$, $p'=2/(2-s)$, $q=2sp'$. For a connecting support write
$g=|\Gamma|$, $S=\hat\Gamma$, $n=|S|=g+2$, $b=|\partial S|$ for its
edge boundary, and $\beta=|\partial_V S|$ for its outer vertex boundary.
Put $K_i=K_{D^i}$ and $C_i=C_{q,D^i}$ for $i=1,2$.

\emph{Local weights.}
Take $h\ge K_1/K_2$ and $j\ge C_1/C_2$, with $h,j\ge1$.
Multiplying the one- and two-edge tree bounds of
Section~\ref{fd:sec:torus} gives $K_2^g h^{n'_1}$, where $n'_1$
counts the one-edge interior vertices. Multiplying the corresponding
cavity bounds gives $C_2^{|N[S]\cap U|}j^{n_1}$.
The edge counts in that proof give
\[
 n'_1\le (2g+b/2)/3,\qquad
 n_1\le(2g+4\beta+4-b/2)/3 .
\]
Use $|N[S]\cap U|\le g+\beta$ and replace
$(j^{4/3}C_2)^{\beta/p'}$ by $(j^{4/3}C_2)^{b/p'}$, since
$\beta\le b$ and the base is at least one. The summand inside the sum
in~\eqref{fd:eq:fm} is then bounded by $2^{s/2}j^{4/(3p')}x^g t^b$,
where
\begin{align*}
 x&=2^{-s/2}(h^{2/3}K_2)^{s/2}(j^{2/3}C_2)^{1/p'},\\
 t&=D^{-s/2}h^{s/12}(j^{7/6}C_2)^{1/p'} .
\end{align*}
In particular each shared edge with an exterior vertex retains its
own factor in $t^b$.

\emph{Counting connected sets in the plane.}
Let $g_l$ count the unoriented edge sets of simple square-lattice
polygons of length $l$ up to translation, and put
$G(z)=\sum_l g_lz^l$. For connected sets $A$ of $n$ cells, rooted
at a specified cell in $\mathbb Z^2$, we claim
\begin{equation}
 \sum_A z^{|\partial A|}\le (2n+1)^2 G(z)[1+G(z)]^n .
 \label{fd:eq:planarcontours}
\end{equation}
Fill all finite four-neighbor components of the complement. The filled
shape and each individual hole are connected and have connected
complement. For a hole, its complement is connected because each other
empty component touches the connected occupied set. The boundary of any
such finite shape is a simple lattice polygon. Indeed, a degree-four
boundary corner would have alternating occupied and empty quadrants.
Paths joining the two occupied quadrants and the two empty quadrants
would join alternating points outside a small disk about the corner.
After compactifying the plane these paths would cross in its
complementary disk. All boundary vertices thus have degree two, and a
second disjoint cycle would disconnect the shape or its complement.
The lengths of the outer polygon and all hole polygons sum to
$|\partial A|$ since each boundary edge has a unique empty neighbor.

The outer polygon has at most $(2n+1)^2$ translations compatible with
the root, as the coordinate spans of the connected $n$ cells are at
most $n-1$. In row-major order, the first cell of every hole has an
occupied left neighbor. Record the rank of this neighbor among the $n$
occupied cells, together with the translation class of the hole.
These ranks are distinct. To decode, scan the filled polygon in order,
skipping cells of holes already located. At each recorded occupied
rank, place its hole with first cell immediately to the right.
Every encoding of a valid shape thus reconstructs it. Summing the
perimeter weights of all encodings gives~\eqref{fd:eq:planarcontours}.

\emph{Opening a periodic support.}
In either coordinate direction the $L$ possible cuts together cross at
most $n$ internal edges of $S$. Cut in each direction where at most
$n/L$ internal edges cross. The pieces are now planar. The graph on
these pieces joined by the deleted edges is connected. Along a spanning
tree of this graph, translate each child piece by a vector in
$L\mathbb Z^2$ so its chosen edge to its parent is restored. Distinct
pieces have disjoint cell residues modulo $L$, hence their translates
are disjoint. Their union $A$ is connected, has $n$ cells and, after
translating the lift of $v$ to the fixed root, projects back to $S$.
Using coordinates relative to $v$ and fixing all ties yields an
injection $S\mapsto A$. At most $2n/L$ original internal edges were
cut, and each lost edge raises the perimeter by two. Consequently
$|\partial A|\le b+4n/L$, including when $S$ winds or fills the torus.

Connectedness gives $b=4n-2e(S)\le2n+2$. For $0<z<1$ put
$a=\max(1,t/z)$. Then $t^b\le a^{2n+2}z^{-4n/L}z^{|\partial A|}$.
With $\lambda_L=x(1+G(z))a^2z^{-4/L}$, these factors and
\eqref{fd:eq:planarcontours} give
\begin{equation}
 \sum_{\substack{S\ni v\\ |S|=n,\ S\ {\rm connected}}}x^{n-2} t^b
 \le x^{-2}a^2(2n+1)^2G(z)\lambda_L^n .
 \label{fd:eq:toruscontours}
\end{equation}

\emph{Summing connected supports.}
Suppose $A_{L,h}$ is bounded by a sum of nonnegative rooted support
contributions with $n\ge h$. If the size-$n$ total is at most
$P(n)(\lambda H^{1/L})^n$ for a fixed polynomial $P\ge0$,
$H\ge1$ and $0<\lambda<1$, then for all sufficiently large $L$,
\begin{equation}
 A_{L,h}\le C_\rho\rho^h,\qquad \lambda<\rho<1 .
 \label{fd:eq:supporttail}
\end{equation}
Indeed, fix $\lambda<\lambda'<\rho$ and take $L$ with
$\lambda H^{1/L}\le\lambda'$. One can use
$C_\rho=\sum_{n\ge0}P(n)(\lambda'/\rho)^n$. When $h$ is bounded
on each fixed torus, a uniform bound on $A_{L,h}$ at each remaining
side length extends the estimate to all $L$. Connecting two holes
requires $n\ge d(v,w)+1$. For $A_{L,h}=\E|Q-1|^s$, $0<s\le1$, with uniform log
moments of all orders, apply~\eqref{fd:eq:supporttail} at a rate
$\lambda<\rho_1<\rho$ and take $r>1$ with $\rho_1^{1-1/r}<\rho$
in~\eqref{fd:eq:logfromQ} to retain the desired log rate.

For per-support weight $C_0H^{n/L}x^nt^b$, \eqref{fd:eq:toruscontours}
gives base $x(1+G(z))\max(1,t/z)^2$ and cut factor $(Hz^{-4})^{n/L}$.
For counts with a log base affine in $(b/n,k/n)$, where $k=b-\beta$,
it suffices to check the vertices $(0,0),(2,0),(2,3/2)$.
Indeed $0\le k\le3b/4$ since each exterior site meets at most four
boundary edges. With $b\le2n+2$, the normalized pair lies in the
triangle dilated by $1+1/n$, which costs a constant in the size-$n$ bound.

\emph{Rational constants.}
Take $z=73/200$. The finite polygon and walk counts give
$G(z)<35020/10^6$. Specifically, use the exact polygons through
length 110 from Guttmann and Jensen~\cite[Table~4]{sm:guttmannjensen2009}
and the rooted walks $c_i$ through length 71 from
Jensen~\cite{sm:jensen2004}.
Deleting the last edge after choosing a directed start on a polygon gives
$2l g_l\le c_{l-1}$. Write $l-2=70u+r$, $0\le r<70$.
Starting with $r+1$ steps, each additional 70-step block with a
specified incoming edge has at most $c_{71}/4$ continuations. Thus
$c_{l-1}\le c_{r+1}(c_{71}/4)^u$. Bound $l=112,114,\ldots,180$ this
way and sum the subsequent groups with ratio $(c_{71}/4)z^{70}<1$.

Write $B_m=(2m)^4/\prod_{i=1}^4(2m-i)$. Log convexity gives
$C_{q,m}\le B_m^{q/4}$. For $D=12$ use $h=K_1/K_2$, $j=C_1/C_2$.
The ratio
\[
 j=D^{-q}\prod_{k=2D}^{2D^2-1}(1-q/k)^{-1}
\]
also has convex logarithm in $q$ and equals one at zero. Hence
$j\le (B_D/B_{D^2})^{q/4}$. For $D\ge13$ use $h=K_1$, $j=C_1$.
With $J=B_D/B_{D^2}$ in the first case and $J=B_D$ in the second,
$q/(4p')=s/2$ gives
\begin{align*}
 x&\le [(hJ)^{2/3}K_2B_{D^2}/2]^{s/2},\\
 t&\le [h^{1/6}J^{7/6}B_{D^2}/D]^{s/2}.
\end{align*}
In the second case every factor decreases with $D$, so evaluation at
$13$ suffices. Raising the two bounds to powers $6000$ and $12000$,
respectively, gives the following strict rational bounds (entries are
rounded upward):
\[
\begin{array}{c|ccc}
 D & x & t & x(1+G(z))a^2\\ \hline
 12 & .88941 & .37985 & .997\\
 \ge13 & .8856 & .3637 & .917
\end{array}
\]
The certificate \path{torus_contour_certificate.py}
performs these comparisons and the polygon tail sum by integer
arithmetic. The independent certificate
\path{torus_contour_short_check.py} verifies $D\ge13$
by enumerating walks of at most eleven steps.
For $D\ge15$ an elementary count suffices. Take $z=.326$, use
$(g_4,g_6,g_8)=(1,2,7)$, and for $l\ge10$ use
$2lg_l\le4\cdot3^{l-2}$ by counting nonbacktracking walks. Summing
through $l=150$ and then a geometric tail gives $G(.326)<.151$.
At $D=15$ the second choice of $h,j$ gives $x<.8562$, $t<.3255$,
and $x(1+G(z))<.986$.

\emph{Uniform decay and the approximation algorithms.}
For $L\ge5000$, $z^{-4/L}<1.001$. If $X,T$ are the first two
numerical bounds in either row, the rational product
$1.001X(1+35020/10^6)\max(1,T/z)^2<.998$ bounds $\lambda_L$ in
\eqref{fd:eq:toruscontours}. Put $\lambda=.998$.
For $m=\E|Q_U(v,w)-1|^s$, every connecting support
has $n\ge d(v,w)+1$. The prefactor independent of $n$ in
\eqref{fd:eq:fm} and~\eqref{fd:eq:toruscontours} is bounded by
$16\cdot1005^2$. Indeed $C_{sp'}<1005$ follows from
$sp'=1998/1001$ and $\Gamma(4/1001)<1001/4+1$ by splitting the
gamma integral at one. Also $j^{4/(3p')}\le B_{12}^{2s/3}<2$,
$x^{-2}\le2$, $a^2<2$, $G(z)<1$. Taking $\tau=.999$, using
$(2n+1)^2\le9n^2$ and summing $\sum n^2(\lambda/\tau)^n$ yields
$m\le10^{18}\tau^{d(v,w)}$. At every size, use
$Q=R(v|U+w)/R(v|U)$ and Cauchy--Schwarz. For either insertion,
$\E R^{2s}\le1+\E R^2\le5/2$ and the pure-cavity negative-moment
bound gives $\E R^{-2s}\le 2^{2s}\Gamma(2-2s)<2004$ (split the
gamma integral at one). Hence $m\le1+\E Q^s<72$. Since $d\le L$
and $\tau^{500}\ge1/2$ by Bernoulli's inequality, this proves the same
bound for $L<5000$ and even up to $20000$ ($\tau^{20000}\ge2^{-40}$).
Equation~\eqref{fd:eq:logfromQ} with $r=2$ now gives
$\E|\log Q|\le 3\cdot10^{18}\tau^{d(v,w)/2}$, while
Lemma~\ref{fd:lem:logmoments} gives $\E|\log Q|<3$ for all $L$.
Taking the geometric mean with respective exponents $1/5$ and $4/5$
and using $.99991^{10}>\tau$ and $3(10^{18})^{1/5}<20000000$ gives
the explicit bound for all $D\ge12$ and $L\ge3$,
\begin{equation}
 \E|\log Q_U(v,w)|\le 20000000\,(99991/100000)^{d(v,w)} .
 \label{fd:eq:contouruniform}
\end{equation}

For the table bases $.917$ and $.997$, \eqref{fd:eq:supporttail} gives
the corresponding log rates using $m<72$ and the log moments of
Lemma~\ref{fd:lem:logmoments}, uniformly in $D,L,U,v,w$.
At $D=12$, Proposition~\ref{fd:prop:sixfull} gives the sharper base $.991$.

Apply Proposition~\ref{fd:prop:reduction} at log tolerance
$\log(1+\epsilon)\ge\epsilon\log2$. Its success event gives relative
error at most $\epsilon$. For fixed $D$, absorbing the fixed
prefactor into the exponent as in Section~\ref{fd:sec:main} yields
the claimed arithmetic cost.
\end{proof}
\subsection{The square torus at bond dimensions eight through eleven}
\label{fd:sec:toruspeeling}

We derive a contour bound for $8\le D\le11$ in
Theorem~\ref{fd:thm:toruscontours}. Fix $s=999/1000$, $\gamma=s/2$,
$p'=2/(2-s)$ and $q=2sp'$. For a connecting support let
$S=\Gamma\cup\{v,w\}$, $n=|S|$, $g=n-2$, $b=|\partial S|$,
$O=\partial_VS$ and $\beta=|O|$. We will use
$k=b-\beta$, the count of boundary contacts beyond the first at each
outer neighbor.

\emph{A rooted order with at most two earlier neighbors.}
Open the torus support into a connected set $A$ in the plane as in
Section~\ref{fd:sec:toruscontours}. The cuts in the two directions
each break at most $n/L$ internal edges. Translating the pieces along
a spanning tree of their adjacency graph restores connectedness,
the residues of their cells remain distinct, and $A$ recovers $S$ by
projection. Hence at most $2n/L$ internal edges are missing and
$b_A=|\partial A|\le b+4n/L$.

Any finite connected induced square-lattice graph admits an ordering
from a designated root in which each later vertex has one or two
earlier neighbors. To construct the reverse order, use the tree of
blocks and cut vertices. A leaf block meets the rest at one cut
vertex. Choose a leaf block whose non-cut vertices exclude the root
when there is more than one block. A bridge allows deletion of its
leaf end. In a two-connected leaf block, vertices of maximum and
minimum $x+y$ each have degree at most two in the block. Choose one
distinct from the attaching cut vertex. It has no neighbors outside
the block, and its deletion leaves the block connected. For a single
block, use the same extrema (or the two bridge ends) to avoid the
root. Iterating gives the order. Fix root $v$ in $A$. Summing the
numbers of earlier neighbors gives $e(A)=2n-b_A/2$, so exactly
$b_A/2-2$ of the $n-1$ nonroot vertices have only one. Put
$m=b/2+2n/L$. Projection can only add edges. In particular, removing
the sites of $\Gamma$ in this order, with the two holes already
inactive, incurs at most $m$ steps with just one closed leg.

\emph{Four-copy weights.}
Use the $21$ interior permutation states of Lemma~\ref{fd:lem:A}.
Write $|t|$ for transposition length, $a(t)=2^{1-|t|}$, and assign
weights
\[
 f(t)=
 \begin{cases}
 1 & |t|=1,\\
 1/4 & |t|=2,\\
 723/10000 & |t|=3.
 \end{cases}
 \qquad
 H_i=\max_t
 \frac{\sum_{y} a(y) f(y)^{4-i}D^{-i|y^{-1}t|}}{f(t)^i}
 \quad(i=1,2).
\]
After removing the common factor $2^{-g-2}D^{-b}$ from each of the
two replica sums in that lemma, each true exterior edge at state $y$
supplies $D^{-(|y|-1)}\le f(y)$. Discard any torus edge missing from
$A$ by bounding its weight by one. Supply one $f$ at each resulting
half-edge at cost at most $(\min f)^{-1}$ per half-edge; the total
cost is at most $(\min f)^{-4n/L}$.

Sum the spins in reverse rooted order. A site with $i$ earlier
neighbors then has a factor $f(y)$ for each of its other $4-i$
lattice directions. If its predecessor states are $t_1,\ldots,t_i$,
H\"older's inequality gives
\[
 \sum_y a(y)f(y)^{4-i}\prod_{j=1}^i D^{-|y^{-1}t_j|}
 \le\prod_{j=1}^i
 \left(\sum_y a(y)f(y)^{4-i} D^{-i|y^{-1}t_j|}\right)^{1/i}
 \le H_i\prod_{j=1}^i f(t_j).
\]
The frozen hole $w$ exports the same factors at cost one:
for a transposition $y$, $|y^{-1}t|\ge |t|-1$. The root $v$ is
also frozen, with weight one.
The two replica sums therefore give, with $h=H_1/H_2\ge1$ as verified
below,
\begin{equation}
 \E T(\Gamma)^2\le
 2\,2^{-g}D^{-b}(\min f)^{-4n/L}H_2^g h^m .
 \label{fd:eq:peelingspin}
\end{equation}

\emph{External deletion and repeated contacts.}
After deleting $\Gamma$, every site of $O$ has a closed leg into $S$.
In each nearest-neighbor component of $O$, start at a site with two
contacts with $S$ if possible and grow a connected order from there.
Every site after the first then has at least two closed legs. Sites
already inactive are skipped and still count as closed neighbors.
Write $r$ for the number of components in which every site has only
one contact with $S$. At most $r$ outer deletions have only one
closed leg. We claim
\begin{equation}
 r\le k+4+b/L .
 \label{fd:eq:peelingcontacts}
\end{equation}
Choose a boundary edge for each such component and extend its
straight boundary run in both directions. In the next pair of cells
the outer cell cannot be occupied, since the previous outer cell
would then have two contacts. If the inner cell is occupied the run
continues, with the new outer cell in the same component; otherwise
it ends at a corner with a single occupied quadrant. A closed run
winds straight for $L$ edges. Distinct components use disjoint
runs, and at most two runs can end at any one corner. Thus
$r\le t_1+b/L$, where $t_1$ counts single-quadrant corners.

For the union of the closed cells of $S$, write $\chi$ for its Euler
characteristic. Write $t_3$ for three-quadrant corners and $t_\times$
for opposite pairs of occupied quadrants. Allocating faces, edges
and vertices to their corners gives $4\chi=t_1-t_3-2t_\times$.
Let $n_j$ count outer cells with $j$ occupied neighbors. Counting
perpendicular pairs of occupied neighbors gives
$t_3+2t_\times\le n_2+2n_3+4n_4$. Filling the $n_4$ cells adds one
face each, with all boundary edges and vertices already present.
The resulting connected cell complex has Euler characteristic at most
one. For a proper subcomplex of this kind any two-cycle has equal
coefficients on adjacent faces and zero on a missing face, so its
second homology vanishes; the whole torus has Euler characteristic
zero. Hence $\chi+n_4\le1$ and $t_1\le4+n_2+2n_3\le4+k$.
This proves~\eqref{fd:eq:peelingcontacts}, including $O=\varnothing$.

\emph{Conditioning before H\"older.}
In the proof of Proposition~\ref{fd:prop:fm}, use the removal
order just constructed, all of $\Gamma$ first and then $O\cap U$.
Before applying H\"older, condition on all tensors outside $S$.
The outer removal ratios depend only on those tensors because all of
$S$ is inactive at their turns. The conditional second moment of
$T(\Gamma)$ equals its unconditional second moment, since $T$ depends
only on the tensors of $S$. Apply H\"older inside $S$ to $|T|^s$
and $(R_vR_w)^{-s}\prod_{x\in\Gamma}R_x^{-2s}$.
In the second factor, first integrate the two holes, each of which
appears only in its own insertion ratio; this costs
$C_{sp',1}^{2/p'}<\infty$ after taking the $1/p'$ power. Then
integrate the internal deletion ratios in order with exponent $q$.
All resulting bounds are uniform in the conditioned tensors.
Finally integrate the outer ratios in their order, now with exponent
$2s$. A site with $i$ closed legs has inverse moment at most
$C_{t,D^i}$ at exponent $t$, by Lemma~\ref{fd:lem:bfs}.

For $j=2,4$ set $B_{j,d}=(2d)^j/\prod_{i=1}^{j}(2d-i)$, and put
$J=B_{4,D}/B_{4,D^2}$, $V_i=B_{2,D^i}$.
Both $\log C_{t,d}$ and
$\log(C_{t,D}/C_{t,D^2})$ are convex in $t$ and vanish at zero.
For the ratio this follows from the gamma product in
Section~\ref{fd:sec:toruscontours}. Interpolation at $4$ for the
internal deletions and at $2$ for the outer ones bounds their total
cost, apart from the hole constant, by
\[
 B_{4,D^2}^{\gamma g}J^{\gamma m}
 V_2^{s\beta}(V_1/V_2)^{sr}.
\]
Here $q/(4p')=\gamma$. The factors are at least one, so a skipped
outer site also obeys the estimate. Combining with
\eqref{fd:eq:peelingspin} and \eqref{fd:eq:peelingcontacts}, the
contribution of a single support is at most
\[
 C e^{c n/L} X^n T^b V_2^{s\beta}(V_1/V_2)^{sk},\qquad
 X=(H_2 B_{4,D^2}/2)^\gamma,\quad
 T=(\sqrt{hJ}/D)^\gamma .
\]
The constants absorb $g=n-2$, the four extra outer components, and
the cut corrections, using $b\le4n$.

\emph{Summation.}
Take $z=739/2000$, $u=3/10$ and $P=397/1000$.
On the torus $P^n(1-P)^\beta$ is the independent site-percolation
probability that $S$ is the occupied cluster of the chosen root.
The sum of these probabilities is at most one. By
\eqref{fd:eq:planarcontours} and the injection $S\mapsto A$ above,
the sum of $z^b$ over rooted supports of size $n$ is at most
$(2n+1)^2G(z)[(1+G(z))z^{-4/L}]^n$. Extract
$(z^b)^{1-u}[P^n(1-P)^\beta]^u$ from each weight and apply
H\"older over the supports. The residual boundary weight is
$F_0^kF_1^\beta$, with
\[
 F_0=Tz^{u-1}(V_1/V_2)^s,qquad
 F_1=Tz^{u-1}V_2^s(1-P)^{-u}.
\]
At $z=739/2000$ we have $G(z)<0.035118$. Use the polygons through
length $110$ and rooted walks $c_j$ through length $71$ cited in
Section~\ref{fd:sec:toruscontours}. For $l\ge112$, the final
twelve edges of a rooted directed polygon must reach a specified
endpoint. Enumerating the $324932$ self-avoiding twelve-step walks
gives at most $3712$ per endpoint. With $l-13=70j+a$ and
$0\le a<70$, we thus have
$2l g_l\le3712 c_{a+1}(c_{71}/4)^j$. Sum the bounds for
$l=112,114,\ldots,180$ and extend by the geometric ratio
$(c_{71}/4)z^{70}<1$.

The following entries are strict upper bounds, all checked by
clearing rational exponents in \path{torus_eight_check.py}. The area column bounds
$X P^{-u}(1+0.035118)^{1-u}$.
\[
\begin{array}{c|ccc}
 D&F_0&F_1&\text{area}\\\hline
 8&.998&.999&.997\\
 9&.907&.920&.988\\
 10&.835&.856&.982\\
 11&.777&.804&.977
\end{array}
\]
For a finite-size bound retain the terms independent of $n$ and the
losses per cut. Set
\[
 H=(\min f)^{-4\gamma}(hJ)^{2\gamma}(V_1/V_2)^{4s}z^{-4(1-u)} .
\]
The first factor pays for missing spin edges, the second for the
$2n/L$ extra internal steps, the third for the $b/L\le4n/L$
extra outer steps, and the fourth for the increase in planar
perimeter. The prefactor after extracting $X^n$ is bounded by
$2^\gamma X^{-2}(V_1/V_2)^{4s}C_{sp',1}^{2/p'}$,
since $G(z)<1$. The same rational certificate checks $H<2^{20}$
and $2^\gamma X^{-2}(V_1/V_2)^{4s}<16$ at each dimension.
As $C_{sp',1}<1005$, the summed contribution at size $n$ is at most
\[
 16\cdot1005^2(2n+1)^2[.997 H^{1/L}]^n.
\]
For $L\ge20000$, $H^{1/L}<2^{1/1000}<1.001$ by the binomial
theorem, so the bracket is below $.998$. The explicit summation and
small-torus estimate ($m<72$ for $L<20000$) in
Section~\ref{fd:sec:toruscontours} give~\eqref{fd:eq:contouruniform}
for $8\le D\le11$. Equation~\eqref{fd:eq:supporttail} with base $.997$
and Lemma~\ref{fd:lem:logmoments} give the log bound for every
$.997<\rho<1$. Proposition~\ref{fd:prop:reduction} gives the relative
norm approximation. Proposition~\ref{fd:prop:sixfull} sharpens the base to $.991$.
\subsection{The fourth moment at bond dimension seven}
\label{fd:sec:torusseven}

We derive a fourth-moment bound for Theorem~\ref{fd:thm:toruscontours} at $D=7$.
The squared-activity bound in Section~\ref{fd:sec:toruspeeling}
uses an interior inverse moment of order nearly four. Taking the
fourth moment of the activity instead lowers this order to less than
$8/3$, even when interior and exterior sites are removed together.
We use $s=999/1000$, $\gamma=s/4$, $e=1-\gamma$, and $q=2s/e$.
Write $S=\Gamma\cup\{v,w\}$, $n=|S|$ and $b=|\partial S|$.

\paragraph{An eight-copy sum.}
In the proof of Lemma~\ref{fd:lem:A} we wrote $T(\Gamma)=2(P-M)$.
Both $P$ and $M$ are real, hence $|T|^4\le128(P^4+M^4)$.
Each fourth power expands into eight single-layer copies in four
labeled pairs. At an interior site the active labels meet each pair.
The centered Gaussian moment identity of Lemma~\ref{lem:site} sums
over derangements of those labels. Extending a derangement by the identity
gives a permutation $t\in S_8$ whose moved labels recover the active
set uniquely. Thus every such permutation occurs once, with vertex
weight $2^{-|t|}$ and edge weight $D^{-|t^{-1}u|}$, where $|t|$
is the transposition length. Each hole has exactly one prescribed
active label per pair, and four labels admit nine derangements.
All weights in the two replica sums are nonnegative.

Each allowed permutation moves at least four labels, so $|t|\ge2$.
After extracting $4^{-n}D^{-2b}$, the remaining site weight is
$a(t)=2^{2-|t|}$ and a leg leaving $S$ carries $D^{-(|t|-2)}$.
There are $37577$ allowed states in $148$ orbits under simultaneous
relabeling of the pairs and exchange within each pair.
The script \path{torus_fourth_check.py}
specifies a rational weight $f(t)$ on each orbit. With
$f_*=32712/10^7$, $h_1=61/50$ and $h_2=207/200$ it verifies
\begin{align*}
 f_*\le f(t)\le1,\qquad &D^{-(|t|-2)}\le f(t),\\
 \sum_y a(y)f(y)^{4-i}D^{-i|y^{-1}t|}
 &\le h_i f(t)^i\qquad(i=1,2).
\end{align*}
The certificate generates the group orbits from all $8!$ permutations
and clears denominators in every representative row, summing over all
allowed $y$. By the reverse summation in Section~\ref{fd:sec:toruspeeling},
a nonroot site with $i$ predecessors costs $h_i$. The nonroot hole
obeys the same inequality by enlarging its nine-state sum. Each of the
nine root terms satisfies $a(t)f(t)^4\le1$. Paying for the cut
half-edges and using at most $m=b/2+2n/L$ one-predecessor steps gives
\[
 \E T(\Gamma)^4\le
 2304\,4^{-n}D^{-2b} f_*^{-4n/L}
 h_2^{n-1}(h_1/h_2)^m .
\]

\paragraph{The perimeter of the closed neighborhood.}
For a connected torus support $S$ write $n=|S|$, $b=|\partial S|$,
$O=N[S]\setminus S$, $\beta=|O|$, and $k=b-\beta$.
The two geometric bounds needed below are
\begin{align}
 |\partial N[S]|&\le b+8+4n/L, &
 |E(O)|&\ge b-2k-4-2n/L ,
 \label{fd:eq:seven-dilation}
\end{align}
where $E(O)$ consists of the nearest-neighbor edges with both ends in $O$.

First work on the plane with any finite connected set $A$, using subscripts
$A$ for the same quantities. Let $h$ count the bounded four-neighbor
components of the complement. The cell complex of closed occupied squares
has Euler characteristic $1-h$. Indeed, the faces of its connected
one-skeleton are the occupied cell interiors and the complementary
components. Let $t_1,t_3,t_\times$ count corners incident to one occupied
cell, three occupied cells, and two diagonally opposite occupied cells,
respectively. Each contributes $1/4,-1/4,-1/2$, respectively, to the Euler
characteristic when edges and faces are divided among their corners.
All remaining corners contribute zero. Write $n_j$ for the number of
exterior cells with $j$ occupied neighbors. Counting perpendicular pairs of
occupied neighbors at each exterior cell gives
\[
 M:=t_3+2t_\times\le n_2+2n_3+4n_4=k_A+n_4 .
\]
Every exterior cell with four occupied neighbors is a singleton hole,
so $n_4\le h$. Thus $t_1=4-4h+M$.

Follow the outer polygon and each of the $h$ hole polygons from
\eqref{fd:eq:planarcontours}, assigning to each edge the exterior cell
touching it. At a straight vertex successive cells are four-neighbors.
At a corner surrounding one exterior quadrant they coincide, including
at an alternating corner where the polygon follows that particular
complementary component. A break between successive cells in the
four-neighbor graph on $O_A$ can therefore occur only at a corner with
one occupied cell. The outer polygon has a convex corner of this type.
A polygon with $j>0$ such corners visits at most $j$ components of $O_A$.
A hole polygon with no such corner visits one. Since every exterior cell
touches a polygon edge, $O_A$ has at most $t_1+h\le4+k_A$ components.
Consequently $|E(O_A)|\ge\beta_A-k_A-4$, and the degree sum gives
\[
 |\partial N[A]|=4\beta_A-b_A-2|E(O_A)|\le b_A+8 .
\]
Choose the connected planar lift $A$ used in~\eqref{fd:eq:toruscontours}.
It has $b_A\le b+4n/L$, and projection modulo $L$ sends $N[A]$ onto
$N[S]$. Every outgoing edge of $N[S]$ lifts to an outgoing edge of $N[A]$
by choosing a preimage of its initial site. Distinct torus edges have
disjoint lifts. This proves the first inequality of~\eqref{fd:eq:seven-dilation}.
The torus degree identity $|\partial N[S]|=4\beta-b-2|E(O)|$ gives the second.

\paragraph{Counting turns.}
For $0<z,y\le1$ let $G(z,y)=\sum_P z^{|P|}y^{T(P)}$, where $P$ ranges
over unoriented simple square-lattice polygons up to translation and
$T(P)$ counts direction changes including the closing vertex.
The total turn count of the outer and hole polygons of $A$ is
\[
 T_A=t_1+t_3+2t_\times=4-4h+2M\le4+2k_A .
\]
Here each alternating corner is traversed once in each of two exterior
quadrants. Each torus exterior vertex has a preimage in $O_A$, obtained
by lifting an incident boundary edge from its occupied endpoint.
Hence $\beta_A\ge\beta$, $k_A\le k+4n/L$, and
$T_A\le 4+2k+8n/L$. The outer-polygon and ranked-hole encoding
in~\eqref{fd:eq:planarcontours} preserves both total length and total turns.
If $G(z,y)$ is finite, its weighted count on the torus consequently satisfies
\begin{equation}
 \sum_{\substack{S\ni v,\ |S|=n\\ S\ {\rm connected}}}
 z^b y^{2k}
 \le (2n+1)^2G(z,y)y^{-4}
 \big[(1+G(z,y))z^{-4/L}y^{-8/L}\big]^n .
 \label{fd:eq:seven-turn-count}
\end{equation}

\paragraph{Removing the whole neighborhood.}
Put $W=N[S]$ and apply the same rooted planar opening and ordering to $W$,
with root $v$. Skip the two inactive holes and every site outside $U$.
Any earlier neighbor in this ordering gives a closed leg when its
successor is removed. By~\eqref{fd:eq:seven-dilation} and $|W|\le5n$,
at most
\[
 |\partial W|/2+2|W|/L\le b/2+4+12n/L
\]
removals have just one closed leg. This order can interleave
interior and exterior sites. Apply H\"older to the original summand in
the proof of Proposition~\ref{fd:prop:fm}, with conjugate exponents
$4/s$ and $1/e$. Integrate the two insertion denominators first and
then remove the sites in this fixed order. A deletion with at least
$i$ closed legs costs at most $C_{q,D^i}^e$, where
$C_{t,d}=(2d)^t\Gamma(2d-t)/\Gamma(2d)$.

For $i=1,2$ put
\[
 c_i=C_{2,D^i}^{\,3e-2s}C_{3,D^i}^{\,2s-2e},\quad
 J=c_1/c_2,\quad X=(h_2/4)^\gamma c_2,\quad
 T=D^{-s/2}(h_1/h_2)^{\gamma/2}J^{1/2}.
\]
Both exponents defining $c_i$ are positive.
Log convexity between $2$ and $3$ bounds
$C_{q,D^2}^e\le c_2$ and $(C_{q,D}/C_{q,D^2})^e\le J$, as in
Section~\ref{fd:sec:toruspeeling}. There are at most $n+\beta$
deletions. The contribution of this support is therefore at most
\begin{equation}
 C_0 H_0^{n/L}X^n T^b c_2^\beta,\qquad
 \begin{aligned}
 C_0&=2304^\gamma C_{s/e,1}^{2e}J^4,\\
 H_0&=f_*^{-4\gamma}(h_1/h_2)^{2\gamma}J^{12}.
 \end{aligned}
 \label{fd:eq:sevenlocal}
\end{equation}

\subsection{Counting the connecting supports at bond dimension seven}
\label{fd:sec:sevencount}

We bound the sum of $X^nT^b c_2^\beta$ over connected sets $S$
containing a prescribed root, at fixed $n=|S|$. Here $b$ counts
boundary edges, $\beta=|O|$ counts outer neighbors and $k=b-\beta$.
The local weights $X,T,c_2$ are defined in~\eqref{fd:eq:sevenlocal}.

\emph{Two contour counts.}
Use the ordinary contour variable $z_0=739/2000$ from
Section~\ref{fd:sec:toruspeeling}, and take $z=47/100$ and $y=5/8$
in~\eqref{fd:eq:seven-turn-count}. The corresponding polygon series
satisfy $G(z_0,1)<0.035118$ and $G(z,y)<1/20$.
For the latter bound, enumerate polygons of lengths through twelve
with weight $y$ per turn, including the two turns at the closing step
when present. For even $l\ge14$, cut an oriented rooted polygon into
an $(l-10)$-step walk and a ten-step walk with prescribed endpoint.
Omitting turns at the two joins increases its weight. Write $M$ for
the maximum weighted sum of ten-step self-avoiding walks with a
specified displacement, with the first and last directions free.
This finite enumeration bounds $2l$ times the weighted polygon count
at length $l$ by $M W_{l-10}$, where $W_j$ majorizes the weighted
walks of length $j$.

To compute $W_j$ for $j\ge7$, retain only the last seven steps,
forbidding the next step to revisit any vertex of that segment.
Normalize the first direction of each segment by rotation; its six
subsequent turns specify one of $543$ states. Let $K$ be the
nonnegative transition matrix on these states, each admissible turn
having weight $y$ and each straight step weight one. The initial row
$u$ assigns four times the internal turn weight to each state. Take
$W_{7+i}=uK^i\mathbf1$ for $0\le i\le40$ and count shorter walks
directly. The componentwise inequality
$K^{41}\mathbf1\le(423/200) K^{40}\mathbf1$, verified by integer
arithmetic, allows the choice
$W_{47+i}=W_{47}(423/200)^i$ for $i\ge0$. Sum the polygon bounds
through $l=400$; from $l=402$ onward use $2l\ge804$ and the geometric
ratio $(423z/200)^2<1$. The resulting upper bound is below $.047769$.

\emph{A row measure on the torus.}
Let $\alpha=9/20$ and $a=23/40$ and use a binary stationary Markov
chain with $\pi_1=\alpha$, $P_{11}=a$, $P_{01}=c=\alpha(1-a)/(1-\alpha)$.
Put
\[
 A=a/\alpha,\qquad B=(1-c)/(1-\alpha),\qquad C=c/\alpha=(1-a)/(1-\alpha).
\]
Give each cyclic row of length $L$ probability proportional to the
product of its transition probabilities around the row, independently
of the other rows; define the analogous column measure.
For each $S$ the event that $S$ is the occupied cluster of the root
requires all sites of $S$ occupied and all sites of $O$ empty.
In a row touching these prescribed sites, summing the other spins
gives a product of transition kernels $P^j$ between successive
prescriptions, divided by $\operatorname{tr}P^L=1+(a-c)^L$.
For a gap of length $j\ge2$, neither endpoint can be occupied,
as the site immediately next to an occupied endpoint would also be
prescribed. Thus the factor $P^j_{00}/\pi_0$ is at least one since
$P^j_{00}=1-\alpha+\alpha(a-c)^j$. This applies also to a row with a single
prescription. Since $0<a-c<1/4$, the row normalization costs at
most $2^{1/L}$: indeed
$(1+4^{-L})^L\le1/(1-L4^{-L})\le2$. At most $n+\beta\le5n$
rows require this factor.

A prescribed nearest-neighbor transition supplies a factor
$P_{ij}/\pi_j$ beyond its marginal. This is $A$ for two occupied
sites, $B$ for two outer sites, and $C$ for a mixed edge.
Take the geometric mean of the row and column cluster probabilities.
Each constrained edge is now counted with exponent $1/2$. There are
$2n-b/2$ edges in $S$, $b$ mixed edges, and
$e_O\ge b-2k-4-2n/L$ edges within $O$
by~\eqref{fd:eq:seven-dilation}. Because $B>1$, the geometric
mean is at least
\[
 B^{-2}(2^5 B)^{-n/L}\,a^n
 (1-\alpha)^\beta A^{-b/4}C^{b/2}B^{(b-2k)/2}.
\]
For each of the two measures the root-cluster probabilities sum
to at most one. Cauchy--Schwarz gives the same bound for their
geometric mean, including after restriction to size $n$.

\emph{Interpolation.}
Use weights $\lambda=238/1000$, $\mu=266/1000$ and $\nu=496/1000$
for the ordinary contour, the weighted contour and the Markov count,
respectively. From each local term extract the weighted product of
$z_0^b$, $z^b y^{2k}$ and
$a^n(1-\alpha)^\beta A^{-b/4}C^{b/2}B^{(b-2k)/2}$ with these exponents.
The remaining boundary factor is $R^b V^k$, with
\begin{align*}
 R&=T c_2 z_0^{-\lambda}z^{-\mu}
 \big[(1-\alpha) A^{-1/4} C^{1/2} B^{1/2}\big]^{-\nu},\\
 V&=c_2^{-1}y^{-2\mu}[(1-\alpha)B]^\nu .
\end{align*}
Every outer vertex has at most four contacts, giving $0\le k\le3b/4$.
Raising the products to common integer powers verifies
\[
 R<.9999,\qquad RV^{3/4}<.9995,\qquad
 X(1+.035118)^\lambda(1+.05)^\mu a^{-\nu}<.997 .
\]
Thus $R^bV^k\le1$. H\"older's inequality for the sum over supports
bounds their contribution at size $n$ by
\[
 (2n+1)^2\,y^{-4\mu}B^{2\nu}
 \left[.997\left(z_0^{-4\lambda}z^{-4\mu}y^{-8\mu}
       (2^5 B)^\nu\right)^{1/L}\right]^n .
\]
Here the first two counts use~\eqref{fd:eq:seven-turn-count} with
$y=1$ and $y=5/8$, respectively; their polygon prefactors are
less than one. The rational checks, including both polygon series,
are reproduced by \path{torus_seven_count.py}.

\paragraph{Uniformity in the side length.}
Combine the last bound with~\eqref{fd:eq:sevenlocal}. With the notation of
Section~\ref{fd:sec:sevencount}, the correction per $n/L$ and the
constant prefactor are
\begin{align*}
 H&=H_0 z_0^{-4\lambda}z^{-4\mu}y^{-8\mu}(2^5B)^\nu,\\
 C&=C_0 y^{-4\mu}B^{2\nu}.
\end{align*}
Since $1<s/e<4/3$, splitting the gamma integral at one gives
$C_{s/e,1}=2^{s/e}\Gamma(2-s/e)
\le 2^{4/3}(3/2+1)<8$.
The integer comparisons in \path{torus_seven_count.py} give
$H<2^{20}$ and $C<16\cdot1005^2$. Thus the contribution at size $n$
is at most $16\cdot1005^2(2n+1)^2(.997 H^{1/L})^n$.
This is exactly the finite-size estimate of
Section~\ref{fd:sec:toruspeeling}. Its large- and small-$L$ arguments
give both~\eqref{fd:eq:contouruniform} and decay for every
$.997<\rho<1$. Proposition~\ref{fd:prop:reduction} gives the norm approximation.
Proposition~\ref{fd:prop:sixfull} sharpens the base to $.991$.
\subsection{Connecting supports controlled at bond dimension six}
\label{fd:sec:sixpositive}

\begin{proposition}
\label{fd:prop:sixpositive}
At $D=6$ and $s=.999$, consider the positive upper bound obtained by
applying subadditivity to the connecting-support identity for
$\E|Q_U(v,w)-1|^s$. For $n=|S|$ put $B=|\partial S|/n$ and
$K=(|\partial S|-|\partial_VS|)/n$. The contribution of supports
satisfying any one of the following conditions is at most
$C_\rho\rho^{d(v,w)}$ for every $.9995<\rho<1$:
\begin{enumerate}[label=(\roman*),nosep,leftmargin=*]
\item $B\le .79$ or $B\ge1.83$;
\item $B\ge1.8$ and $K\ge .46$;
\item $S$ is the bijective image modulo $L$ of a connected planar lift
of perimeter at most $|\partial S|+4n/L$
in which the occupied cells of each column lie within eight consecutive
rows, after a possible rotation. The row interval may vary by column.
\end{enumerate}
For (ii) alone one may take any $.998<\rho<1$, and for (iii) alone any
$(22/25)^{1/8}<\rho<1$. The constant is uniform in $L,U,v,w$.
If the selected class or union contains all connecting supports for
these holes, its rate also holds for $\E|\log Q_U(v,w)|$.
\end{proposition}
\begin{proof}
As in~\eqref{fd:eq:sevenlocal}, write $b=|\partial S|$, $\beta=|\partial_V S|$,
$k=b-\beta$, $\gamma=s/4$, $e=1-\gamma$ and $q=2s/e$.
The $D=6$ orbit weights in \path{torus_six_weights.py} certify
$h_1=1.335$, $h_2=1.042$ for the two eight-copy row bounds.
The deletion costs $C_{q,6}^e$ and $C_{q,36}^e$ are bounded above
by $c_1=1.40$ and $c_2=1.054$, respectively. To verify these last
two inequalities, write $m=2d$ and shift the gamma function from $m$ to $180$:
\[
 C_{q,d}=(m/180)^q
 \prod_{j=m}^{179}\frac{j}{j-q}\, C_{q,90}.
\]
At shape $180$ use log convexity between orders two and three. The
remaining comparisons have rational bases and exponents.

Charge every single-leg deletion $c_1$ and every remaining deletion
$c_2$. Their total number is at most $n+\beta$, and at most
$b/2+4+12n/L$ have a single leg. Thus, with constants independent of
the support and size, its contribution is at most
\[
 C H^{n/L} X^n T^b c_2^\beta,\qquad
 X=(h_2/4)^\gamma c_2,\quad
 T=6^{-s/2}(h_1/h_2)^{\gamma/2}(c_1/c_2)^{1/2}.
\]
Here $c_1/c_2$ is the ratio of the two assigned charges.

\emph{Perimeter ranges.} Use the weighted polygon bound of
Section~\ref{fd:sec:sevencount}, with $z=.47$, $y=5/8$, $G(z,y)<.05$.
Set $v_0=11/200$. For the small-$B$ range, use the ordinary contour
count at $z_0=.3695$ with $A_0=1.035118$. For the large-$B$ range,
use the count by area alone, taking $z_0=1$ and $A_0=4.526$.
Indeed, Barequet and Shalah bound the growth constant for planar
polyominoes up to translation by $4.5252$~\cite{sm:barequetshalah}.
Thus there are at most $C n(4.526)^n$ rooted planar shapes of size $n$,
and the injection of Section~\ref{fd:sec:toruscontours} gives the
same upper bound on the torus.

Interpolate the chosen count with the weighted polygon count, with
exponents $1-v_0,v_0$. Apart from a polynomial and the cut correction,
the per-site bound is
\[
 X A_0^{1-v_0}(1.05)^{v_0}
 [T c_2 z_0^{v_0-1}z^{-v_0}]^B
 [y^{-2v_0}/c_2]^K.
\]
The last base is below one. The base raised to $B$ exceeds one for
the ordinary count and is below one for the area count. At $B=.79$
and $B=1.83$, respectively, the resulting bounds are both below $.9995$.
For condition (ii), the area count alone gives
$4.526 X(Tc_2)^B c_2^{-K}<.998$ at $(B,K)=(1.8,.46)$,
and the expression decreases with both arguments. These comparisons
are certified in \path{torus_six_weights.py}.

\emph{Bounded column height.} Take $x=.76$ and $u=.517$, upper bounds
on $X$ and $Tc_2$. On a qualifying lift $A$, each term is bounded by
$C(Hu^{-4})^{n/L}x^n u^{|\partial A|}$.
Scan its columns from left to right. A state consists of the occupied
positions in the current column, translated to have lowest position
zero, partitioned by connectivity through the columns already scanned.
For a new mask $m$, record its offset $j$ from the old mask $p$.
Each old component must meet the new column to remain connected to
the final shape. Merge vertical runs of $m$ that meet the same old
component. The weight of this transition is
\[
 x^{|m|}u^{2r(m)+|p\triangle(m+j)|},
\]
where $r(m)$ counts its vertical runs. These two perimeter terms count
the top and bottom edges of the new runs and the edges between columns.
Dropping the first and last boundary charges weakens the estimate.
The mask sequence and offsets recover the shape up to translation;
at most $n$ translations place the root in it.

The integer certificate \path{torus_six_shapes.py} generates all
$512$ reachable partitions and $305830$ transitions. For their
nonnegative matrix $M$ it verifies $M h\le(22/25)h$ for a strictly
positive vector $h$. Summing over column counts $t\ge n/8$
therefore costs at most $C n(22/25)^{n/8}$.

The three size bases in~\eqref{fd:eq:supporttail} are $.9995$, $.998$
and $(22/25)^{1/8}$, respectively, with polynomial prefactors and a
fixed cut factor $H_1^{n/L}$. The deletion estimates bound each positive
summand on the finitely many smaller tori. When all supports qualify,
Lemma~\ref{fd:lem:logmoments} also gives the claimed absolute log bound
via~\eqref{fd:eq:logfromQ}.
\end{proof}
\subsection{Uniform mixing at bond dimension six}
\label{fd:sec:sixfull}

\begin{proposition}
\label{fd:prop:sixfull}
For the square torus at all integers $D\ge6$, $p\ge2$ and $s=.999$, for every
$.991<\rho<1$ there is a finite constant $C_\rho$, independent of
$p,D,L,U,v,w$, such that
\[
 \E|Q_U(v,w)-1|^s+\E|\log Q_U(v,w)|
 \le C_\rho\rho^{d(v,w)} .
\]
The explicit estimate~\eqref{fd:eq:contouruniform} also holds at $D=6$.
\end{proposition}

\begin{proof}
Write $S=\Gamma\cup\{v,w\}$ for a connecting support, $W=N[S]$,
$O=W\setminus S$, $n=|S|$, $b=|\partial S|$, $\beta=|O|$, and
$e_O=|E(O)|$. Let $\ell$ count the vertices of degree one in $W$.
These vertices lie in $O$ and their unique neighbor in $W$ lies in $S$.
Set $\gamma=s/4$, $e=1-\gamma$, $q=2s/e$, $K=1.0546$, $J=1.025$,
$D=6$, $h_1=1.335$ and $h_2=1.042$.

\paragraph{Conditional deletion in adjacent pairs.}
Each support in the proof of Proposition~\ref{fd:prop:fm} has two
insertion denominators and a product of removal ratios over $W\cap U$.
Condition on tensors outside $W_0$,
where $W_0$ is $W$ without its leaves. The removal ratios telescope
if the core is removed before the leaves, so the leaf product is
measurable under this conditioning. Apply H\"older with exponents
$4/s$ and $1/e$ inside this conditional expectation. The activity's
fourth moment is unchanged since it only uses tensors in $S$.
In the other factor integrate the two hole tensors first, paying the
uniform constant $C_{s/e,1}^{2e}$ as in Section~\ref{fd:sec:torusseven}.
The inverse moment order is $q$ on the core. Once it has been
integrated out, it is $2s$ at each leaf.

In a core deletion let $i$ count the edges from a site to previously
removed vertices, including inactive ones. Write $C_t(a)=a^t\Gamma(a-t)/\Gamma(a)$.
A singleton with $i\ge2$ costs $C_q(2D^i)^e$. Two adjacent sites with
$i,j\ge1$ such external edges cost at most $(\E Z^{-q})^e$, where
\[
 Z=\|GH\|_F^2/(aDb'),\qquad
 a=2D^i,\quad b'=2D^j ,
\]
and $G,H$ are independent standard complex Gaussian matrices of sizes
$a\times D,D\times b'$. To verify the comparison, normalize the block
environment to have all-identity value one and purify its positive
boundary operator. The readout is a Gaussian multilinear output's
squared norm. At either endpoint Schmidt-decompose the exterior-leg
group from the other lists of indices, keeping the closed legs as
independent maximally mixed states. Conditional on the other endpoint,
slices of the first Gaussian in the Schmidt basis are independent, so
the output covariance is a convex combination of the covariances for
the Schmidt product terms. For a standard Gaussian $g$ the function
$\Sigma\mapsto\E(g^*\Sigma g)^{-q}$ is convex. Applying this bound and
then splitting off the second exterior-leg group in the same manner
reduces the estimate to a product of two external vectors. Unitary
invariance gives the stated distribution, with its scale fixed by its
unit mean. An inactive site in a predetermined block may be filled with
an independent Gaussian site of mean identity. Conditional Jensen
increases its inverse moment and leaves the block-deleted denominator
fixed.

The exact bounds on these conditional costs are
\begin{equation}
 C_q(2D^i)^e\le KJ^{2-i}\quad(2\le i\le4),\qquad
 (\E Z^{-q})^e\le K^2J^{3-i-j}\quad(1\le i,j\le3).
 \label{fd:eq:sixdimer}
\end{equation}
Here are details of their finite evaluation. Set $X=D\Tr(\rho_a\rho_{b'})$
for independent normalized $D$-dimensional Wishart matrices with
$a,b'$ columns. The two independent radial factors in $Z$ contribute
$C_t(aD)C_t(b'D)$ to its inverse moment. For $k\ge0$ Wick's formula
for a normalized Wishart gives
$\E\rho_a^{\otimes k}=\sum_{\pi\in S_k}a^{\#\mathrm{cyc}(\pi)}P_\pi/(aD)_k$,
where $(u)_k$ is the rising factorial. Taking the trace of the product
of the two such moments on Schur--Weyl sectors gives
\[
 \E(X/D)^k=
 \frac{\sum_{\lambda\vdash k,\ \ell(\lambda)\le D}
  \dim U_\lambda(D)\dim S_\lambda\,(a)_\lambda(b')_\lambda}
 {(aD)_k(b'D)_k},\qquad (u)_\lambda=\prod_{(i,j)\in\lambda}(u+j-i).
\]
Indeed the permutation sum acts on sector $\lambda$ by the content
product, by inserting the labels successively into cycles.
For $t=2,3$ subtract the Taylor polynomial of $x^{-t}$ at one
through degree nine. The remainder is
$(1-x)^{10}\sum_{j=0}^{t-1}\binom{9+j}{j}x^{j-t}$.
Cauchy--Schwarz bounds each term using $\E(1-X)^{20}$ and
$\E X^{-2(t-j)}\le\E(DY)^{-2(t-j)}$, where
$Y\sim\mathrm{Beta}(b',(D-1)b')$. The latter inequality is Jensen
on the eigenweights of $\rho_a$, using the diagonal entries of
$\rho_{b'}$ in the eigenbasis of $\rho_a$. Interpolate the two integer inverse moments with exponents
$3e-2s$ and $2s-2e$. The nine resulting rational comparisons and
the leaf bound $C_{2s}(12)\le C_2(12)^s<1.31$ are verified in
\path{propagated_six_check.py}.

Every square incident to an edge of $S$ lies in $W$. These squares
form an edge-connected family. The two on a common occupied edge
share that edge. Perpendicular occupied edges at one vertex share
a square, and collinear ones have adjacent squares on either side.
Start at one such square incident to $v$, treating this inactive
root as closed. Its other three sites can be added singly, each
with at least one closed edge, at a bounded initial cost. Add the
remaining squares across shared edges. If a new square contributes
one vertex, it has at least two closed edges. If it contributes two,
they are adjacent and each has at least one closed edge. The resulting
set contains $S$. Now repeatedly add any pair of adjacent remaining
vertices in $W$. Each already has a closed edge into $S$. When no
such pair remains, the remaining vertices have all their $W$-neighbors
closed. Add singletons of degree at least two, leaving precisely the
true leaves for the $2s$-order integration.

To sum the exponents of $J$, each edge in $W_0$ contributes once
to the counts of earlier neighbors, except for a pair's one internal
edge. The constant terms $2$ per singleton and $3$ per pair cancel
this exception, giving $2|W_0|-|E(W_0)|=|\partial W_0|/2$, up to
the bounded initial square. The degree identity gives
$|\partial W_0|=4\beta-b-2e_O-2\ell$.
With the eight-copy numerator from Section~\ref{fd:sec:sixpositive},
a support thus contributes at most $C H^{n/L}\exp A(S)$, where
$C,H$ are absolute constants and
\begin{align*}
 A(S)={}&\gamma n\log(h_2/4)
  +\tfrac12(\gamma\log(h_1/h_2)-s\log D)b
  +(n+\beta)\log K\\
 &+\tfrac12(4\beta-b-2e_O)\log J
   +\ell\log(1.31/(KJ)).
\end{align*}

\paragraph{Three normalized weights on shapes.}
Let $\chi(S)$ be the Euler characteristic of the closed occupied squares
with their edges and vertices. Put $z=.3695$, $u=.231$, $g=.035118$.
For $P_0(S)=z^b u^{-\chi(S)}/(1+ug)^n$,
\[
 \sum_{S\ni v,\ |S|=n}P_0(S)\le C(2n+1)^2 H^{n/L},
\]
where the sum is over connected supports. Indeed the connected planar
lift $A$ of Section~\ref{fd:sec:toruscontours} projects bijectively on
occupied squares and surjectively on their vertices. The number of
distinct edges in a square complex is $2n+b/2$, hence
$\chi(S)\le\chi(A)+(b_A-b)/2\le\chi(A)+2n/L$.
The planar shape has $h=1-\chi(A)$ holes. In the ranked-hole count in
\eqref{fd:eq:planarcontours} each recorded hole now carries a factor
$u$, so the area factor is $(1+uG(z))^n$ with $G(z)<g$.
The extra $u^{-1}$, the outer polygon count and $b_A-b\le4n/L$
give the stated estimate.

For $B=2\times2,2\times3$, take the fixed positive laws $p_B$ on
binary tile configurations specified by the six and twenty-four
orbit masses in \path{propagated_six_data.py}. The order is lexicographic
on the least row-major binary word in each rectangle-symmetry orbit,
and mass is uniform within an orbit. Color $S$ by 1, $O$ by 0, and
the remainder by $*$ (a free bit). For each translated and oriented
tile window let $q_B$ be its probability of matching these constraints.
Define
\[
 \log P_B(S)=|B|^{-1}\sum_x
  \operatorname{av}_{\omega}\log q_B(x,\omega),
\]
where $x$ ranges over all torus anchors, averaging over the eight square
symmetries of the tile placement. Then $\sum_{S\ni v,\ |S|=n}P_B(S)
\le H^{n/L}$. Indeed, tile an $h\lfloor L/h\rfloor$ by
$w\lfloor L/w\rfloor$ rectangle by independent $h\times w$ tiles
and fill the leftover strips with independent fair bits. Translate
and orient the entire partition uniformly. For each fixed partition
the matching event says exactly that $S$ is the occupied component of
$v$, so these events are disjoint. The coefficient of any log tile
marginal in the averaged log probability is
$\lfloor L/h\rfloor\lfloor L/w\rfloor/L^2\le1/|B|$
before orientation averaging, and log marginals are nonpositive.
The leftover required bits contribute on average at most
$O(|W|/L)=O(n/L)$ in absolute log value. H\"older's inequality for
the geometric mean of these cluster probabilities gives the bound.

\paragraph{The finite shape inequality.}
With $(\lambda_0,\lambda_1,\lambda_2)=(.407,.208,.385)$ one has
\begin{equation}
 \exp A(S)\le C(.991)^n
 P_0(S)^{\lambda_0}P_{2\times2}(S)^{\lambda_1}
 P_{2\times3}(S)^{\lambda_2}.
 \label{fd:eq:sixwindow}
\end{equation}
We specify how the rational certificate proves the local-to-global step.
Let $n_4$ count exterior cells with four occupied neighbors. For a connected
torus shape, $\chi(S)+n_4\le2$. For a proper shape, thicken its closed
square complex slightly to a connected orientable surface with boundary
and the same Euler characteristic. Each singleton hole has its own
boundary circle, since all four surrounding edges are occupied; its
interior remains a complementary disk. The surface Euler formula thus
gives the claim. For the full torus $\chi=n_4=0$.
At a lattice corner let $T$ be $-1$ for one occupied quadrant, $1$
for three, $2$ for two diagonally opposite ones and zero otherwise.
Summing vertex, edge and face contributions gives $\sum T=-4\chi(S)$.

Write the logarithm of the left side of~\eqref{fd:eq:sixwindow}
divided by its three $P$ factors as a sum of densities on $3\times3$
windows. Put $n,\beta,b,\ell,n_4$ at the center using their defining
indicator or neighbor count. Count $e_O$ by half the number of
$0$--$0$ edges of the top left $2\times2$ face, and use that face for
$T$. Take tile logs from the top left rectangle of the specified size.
Average these local terms over all eight symmetries. This leaves all
global counts unchanged. The certificate subtracts from each density
$.1037576$ times the local contribution to $4(\chi+n_4)$, and the
symmetry average of $f(\mathrm{left})-f(\mathrm{right})$,
where the two $3\times2$ strips differ by one translation and $f$ is
the rational table in \path{propagated_six_data.py}. The latter terms
sum to zero on the torus. On each remaining nonempty window orbit the
result is at most
\[
  \mathbf{1}_{\{\mathrm{center}\in S\}}\log(.99)+10^{-6}.
\]
The all-free window contributes zero. The checker enumerates all $3^9$
ternary words, retaining all $261$ nonempty orbits in which no $1$ is
adjacent to a free bit and each nonfree center has an occupied neighbor.
The latter holds since $S$ is connected with at least two sites. It
uses rational enclosures for logarithms by the $\operatorname{arctanh}$
series with geometric remainder. At most $25n$ windows meet $W$ since
their centers lie within coordinate distance two of $S$.
Thus the per-site factor is at most $.99\exp(25\cdot10^{-6})<.991$;
the Euler upper bound contributes only a fixed prefactor.

H\"older with the three indicated weights and the normalized shape
sums now bounds the total at size $n$ by $C(2n+1)^2(.991 H^{1/L})^n$.
Equation~\eqref{fd:eq:supporttail} gives every log rate $.991<\rho<1$
using $m<72$ on bounded tori and Lemma~\ref{fd:lem:logmoments}.

For the explicit estimate the numerator cut factor is at most
$f_*^{-4\gamma}(h_1/h_2)^{2\gamma}<2^9$, using
$f_*=68980/10^7$. The contour contributes
$(z^{-4}u^{-2})^{.407}<2^6$. In the two tilings the fractions of
leftover sites are at most $2/L$ and $3/L$, respectively. Their
combined loss per $n/L$ is at most
$2^{10(.208)+15(.385)}<2^8$. Thus $H<2^{23}$.
In the prefactor the initial three nonroot sites cost at most $1.4^3$;
their formal $K,J$ weight together with the root exceeds one since
$2|B|-|E(B)|\ge0$ on the seed square $B$. The remaining factors
are bounded by $2304^\gamma C_{s/e,1}^{2e}e^{8(.1037576)}$, using
$G(z)/u<1$ and $C_{s/e,1}<8$ as in Section~\ref{fd:sec:torusseven}.
Their product with $1.4^3$ is below $16\cdot1005^2$. For $L\ge5000$
we have $.991(2^{23})^{1/L}<.998$. The geometric sum, the
size-independent bound below $L=5000$, and the interpolation with the
uniform log moment in Section~\ref{fd:sec:toruscontours} now give
\eqref{fd:eq:contouruniform}.

For general $p\ge2$ and $D\ge6$ keep the base-pair charges. In the
spin expansion $p^{-|t|}$ and every edge weight decrease before any
ratios of charges are taken; the same external-leg gauges suffice.
A singleton normalized Gamma moment decreases by uniform subsampling.
For a dimer, enlarging either outer dimension $a$ or $b'$ in $Z$
replaces the normalized Frobenius norm squared by an average over
uniform subsets of rows or columns. Conditional Jensen decreases its
inverse moment. At fixed $a,b'$, conditional on $G$, the matrix
$GH/\sqrt D$ has the law of $(GG^*/D)^{1/2}Y$ with $Y$ an independent
$a\times b'$ standard Gaussian matrix. At fixed $Y$ its squared
Frobenius norm is linear in $GG^*/D$. Subsampling the columns of $G$
and applying the same Jensen argument proves monotonicity in the
shared dimension as well. All bounds above, including the explicit
log bound, therefore apply throughout the claimed range.
\end{proof}

\subsection{Normalized cavity decay on branching trees}
\label{fd:sec:periodicjunction}
\begin{proposition}[Simultaneous remote perturbations on a branching cavity]
\label{fd:prop:branchingcavity}
Take $p=2,D=5$ and independent standard complex Gaussian tensors.
A rooted tree of ordinary sites carries one virtual bond to the
parent and up to three further tree children at every site.
At a spare child slot use a separate trace, or attach any finite
tensor network through a single virtual leg. Each such attachment
has a fresh ordinary Gaussian endpoint, and its other tensors are
disjoint from all tree sites and other attachments. The two
comparisons use identical attachments. At the terminal edges at a
common generation $t$ prescribe any two lists of product boundary
densities. Together with the attachment interiors, those lists must
be jointly independent of the tree tensors and fresh endpoints;
deterministic boundary data suffice. Root-to-terminal paths can split at every generation.
Branches ending earlier with no change may be included among the
attachments. Write $M_t,M'_t$ for the two trace-one messages on the
parent leg at the root, with the same Gaussian draw in both.
There are absolute constants $C,c>0$ such that
\[
 \big(\E\|M_t-M'_t\|_2^2\big)^{1/2}
 \le C(98/99)^{t/2},\qquad
 \E\|M_t-M'_t\|_1\le C e^{-ct}.
\]
An analogous bound holds for the cavity on all four legs of an
unoccupied root joined to four such disjoint branches. Both the
expected absolute difference and the second moment of the difference
of the two log insertion costs at that root decay exponentially.
The estimates are uniform in the tree degrees, the location and
number of terminal changes, and the dimensions of the attached
networks. Only the bond dimensions next to the tree are fixed.
\end{proposition}

\begin{proof}
Orient every tree bond towards the root. At one fresh site with the
three incoming slots grouped, put $k=pD=10$, and for Hermitian $A$
use the unnormalized and normalized outgoing matrices
\[
 G(A)=\frac1k\sum_{a=1}^p G_a A G_a^*,\qquad
 z_A=\Tr G(A),\qquad F(A)=G(A)/z_A .
\]
Here the $G_a$ are independent $D\times D^3$ standard Gaussian
matrices. The common scalar convention makes $\E z_A=\Tr A$.
Complex transpositions at a virtual connection preserve all the
norms and will be implicit. Put $QX=X-(\Tr X)I/D$.
For any fixed density $T$ and Hermitian $A$ we have
\begin{equation}
\label{fd:eq:branchmatrix}
 \E\frac{\|QG(A)\|_2^2}{z_T^2}
 \le \frac{k^2}{(k-1)(k-2)}\frac{1-D^{-2}}p\,\|A\|_2^2
 =\frac23\|A\|_2^2.
\end{equation}
Indeed, integrate $z_T^{-2}$ as a positive Laplace integral.
Under each normalized Gaussian tilt the input covariance is
$C_t=(I+tT/k)^{-1}\preceq I$, identical on each of the $k$
output--physical rows. Wick pairing gives
$\E_t\|QG(A)\|_2^2=(1-D^{-2})
\|C_t^{1/2}AC_t^{1/2}\|_2^2/p$; the mean is a scalar matrix
and drops out. Now $z_T$ is a convex combination of mean-one
Gamma variables of shape $k$, so $\E z_T^{-2}\le k^2/[(k-1)(k-2)]$.

For traceless $A$ the pure quadratic reciprocal bound from the
Gaussian Ward computation gives
\begin{equation}
\label{fd:eq:branchscalar}
 \E\frac{|z_A|^2}{z_T^2}
 \le \frac{k^2}{(k-1)(k-2)}\left(1+\frac2k\right)
                  \frac{\|A\|_2^2}{k}
 =\frac16\|A\|_2^2.
\end{equation}
Here is a direct verification. Write $\Lambda=I_k\otimes T/k$,
$B=I_k\otimes A/k$; after conjugating the input, take $\Lambda$
diagonal with entries $\lambda_i$. Off-diagonal terms in the
quadratic form $g^*Bg$ are orthogonal after integrating the
independent coordinate phases. Their squared tilted norm divided
by $\E z_T^{-2}$ is at most their unweighted norm, since the
tilted variances decrease. For the diagonal entries put $r_i=|g_i|^2$.
The Gram matrix of the variables $1-r_i$ at each Laplace tilt has
nonnegative entries, and hence also after mixing. Its $i$th row
sum after dividing by $\E z_T^{-2}$ is $1+\E_\mu d_i$, where
$d_i=t\lambda_i/(1+t\lambda_i)$ and
$d\mu\propto t\prod_j(1+t\lambda_j)^{-1}dt$.
To see this, the entry in a distinct column $j$ is the averaged
$d_i d_j$, and the diagonal adds $(1-d_i)^2$. Integration by parts
on $t^2 d_i\prod_j(1+t\lambda_j)^{-1}$ gives
$\E_\mu[d_i\sum_j d_j]=3\E_\mu d_i-\E_\mu d_i^2$.
The boundary terms vanish because the largest positive eigenvalue
repeats at least $k$ times. The law of $t$ relative to
$t(1+t\lambda_{\max})^{-k}dt$ has decreasing likelihood ratio,
so $\E_\mu d_i\le2/k$ by the beta integral. The maximum row sum
bounds the operator norm. Since $\Tr B=0$, the diagonal part is a
linear combination of these centered variables; its unweighted
squared norm is the sum of squared coefficients. This proves~\eqref{fd:eq:branchscalar}.

The first bound implies $\E\Tr F(T)^2\le 1/5+(2/3)\Tr T^2$.
A second bound valid for every $T$ is $P_*=7/11$. Indeed,
diagonalize $T$. Conditional on the Gaussian column radii, the
normalized outgoing state is a convex combination of independent
induced densities on a $D$-space obtained from Haar vectors in
$\mathbb C^D\otimes\mathbb C^p$. Their mean purity is
$(D+p)/(Dp+1)=7/11$ by the two-copy Haar formula. Convexity gives
the claim, including for the fresh endpoint of any attached network
after conditioning on its remaining tensors. A separate trace sends $I/D$.

For two input densities $T,T'$, put $A=T-T'$. The exact difference
is $[QG(A)-z_A(F(T')-I/D)]/z_T$. With
$\|F(T')-I/D\|_2^2\le4/5$, Eqs.~\eqref{fd:eq:branchmatrix} and~\eqref{fd:eq:branchscalar}, and Minkowski give
\[
 \E\|F(T)-F(T')\|_2^2
 \le (\sqrt{2/3}+\sqrt{2/15})^2\|T-T'\|_2^2
 <(7/5)\|T-T'\|_2^2 .
\]
This pointwise input comparison retains both actual normalizations.

Condition on any initial product terminal data and all attachment
interiors other than their fresh endpoints. Along different child
branches the pairs of messages are now independent, and every
unchanged attached input has expected purity at most $P_*$. Prune
unchanged terminal branches. At a vertex having $j\in\{1,2,3\}$
continuing children, write $P$ for an upper bound on their purities
in expectation in both histories. The product input has expected
purity at most $P^j P_*^{3-j}$. After the first fresh vertex
$P\le P_*$. Hence at subsequent levels an upper bound obeys
$P_{i+1}=1/5+(2/3)P_i P_*^2$, starting with $P_1=P_*$.
In particular $P_i\le5/18$ for all $i\ge5$.

If $e$ bounds the root-mean-square Hilbert--Schmidt differences at
the $j$ inputs, telescope the difference of their tensor products,
leaving the $3-j$ attachments fixed. Independence between the
branches and Minkowski bound its root-mean-square norm by
$j e P^{(j-1)/2}P_*^{(3-j)/2}$. Thus after the first five levels
the squared difference has multiplier at most
\[
 \max_{1\le j\le3}(7/5)j^2(5/18)^{j-1}(7/11)^{3-j}
 =98/99 .
\]
All earlier differences have squared norm at most two. This proves
the first assertions, using $\|X\|_1\le\sqrt D\|X\|_2$. At an
unoccupied root no contraction between its four incoming branches
has yet been made; the trace norm between the two normalized product
states is bounded by the sum of their four one-leg differences.

For a fresh occupied root write its unit-mean scalar insertion as
$R(T)$ for an incoming density on the four legs. Uniformly
$\E R(T)^{-3/2}\le C$, by convexity over shape-$p$ Gamma variables.
In the eigenbasis of $A=T-T'$ the centered $R(A)$ is a linear
combination of at most $D^4$ independent unit-mean Gamma variables.
Its third absolute moment is at most $C\|A\|_1^3$ by Minkowski.
The inequality $|\log x-\log y|\le |x-y|(x^{-1}+y^{-1})$
and H\"older give a conditional absolute log error at most
$C\|T-T'\|_1$. Its fourth moment is uniformly bounded by the
positive first and negative first moments of the two readouts.
Interpolation gives exponential decay of the second moment as well.
\end{proof}

\subsection{Deleting one site with the other exposed legs retained}
\label{fd:sec:fullfrontier}
\begin{proof}[Proof of Theorem~\ref{fd:thm:fullfrontier}]
Delete a set of sites $H$, leaving a separate open leg on the
remaining side of each cut edge. Select any nonempty collection $Q$
of these legs, trace all others separately and normalize to a
density $T_Q(H)$. Use two fixed activity profiles on the same tensors
which differ only at $w$, and denote their density difference by
$\delta_Q(H)$. Write $\Pi_Q$ for the tensor product of the
Hilbert--Schmidt orthogonal projections onto the traceless matrices,
one on each leg of $Q$. The norm below is Hilbert--Schmidt.

Choose a remaining site $x$ incident to the largest number $o$ of
selected legs, breaking ties deterministically. Write $O$ for these
legs and $R=Q\setminus O$, $r=|R|$. Of the other legs of $x$,
$c$ go to $H$ and are separately traced, and $i=4-o-c$ go to
remaining sites. Delete $x$ and select the $i$ newly exposed legs
$P$, as well as $R$. Call the two resulting joint states $T,T'$.
These states are independent of the tensor at $x$. For every
$J\subseteq P$ their reductions to $R\cup J$ are exactly the
states obtained with deletion set $H\cup\{x\}$ and selection $R\cup J$.
This also holds for reductions to $J$ alone.

If $x$ is active in both profiles, take $a=pD^c$, $k=aD^o$, and group
its tensor as a $k$-by-$D^i$ standard complex Gaussian matrix $G$.
Put $X(B)=\Tr_a[(G\otimes I_R)B(G^*\otimes I_R)]/k$ and
$z_T=\Tr X(T)$. The desired state before deletion is $F(T)=X(T)/z_T$.
This identity uses the same Gaussian in both profiles. If $x$ is
inactive in both, an independent identity factor on $O$ makes the
projected difference zero.

Suppose first that $i>0$, and put $\Delta=T-T'$,
$\Delta_P=\Tr_R\Delta$, and
\[
 C_k=\frac{k^2}{(k-1)(k-2)},\quad
 f(o,c)=\frac{a(D^2-1)^o}{k^2-1},\quad
 A=C_k(1-D^{-2})^o/a,\quad
 B=C_k(1+2/k)f(o,c)/k .
\]
The projected difference equals
$[\Pi_Q X(\Delta)-(\Tr X(\Delta))\Pi_QF(T')]/z_T$.
The squared mean of its first numerator divided by $z_T$ is at most
$A\E\|\Pi_R\Delta\|_2^2$. Indeed, condition on the joint input.
The Laplace representation of $z_T^{-2}$ has the same input
covariance $(I+t T_P/k)^{-1}\preceq I$ on every row of $G$.
Against any orthonormal observable traceless on each leg of $O$,
the conditional mean vanishes. Wick covariance contracts the two
input copies by a Hilbert--Schmidt contraction, also for each
spectator matrix coordinate. The squared norm of the row observable
including $I_a$ is $a$, and there are $(D^2-1)^o$ such observables.
Finally $\E_G z_T^{-2}\le C_k$ by convexity for a mixture of
mean-one Gamma variables of shape $k$.

For the scalar term, $\Tr X(\Delta)$ depends only on $\Delta_P$.
The centered quadratic estimate~\eqref{fd:eq:branchscalar}, whose
proof applies at every $k>2$, gives the conditional bound
\[
 \E_G |\Tr X(\Delta)/z_T|^2
 \le C_k(1+2/k)\|\Delta_P\|_2^2/k .
\]
To keep the output normalization on the same sample, rotate the full
$k$ row coordinates of $G$ by an extra independent Haar unitary.
At each other endpoint $y$ of selected legs rotate its $j_y$ selected
legs together with its physical leg, using independent Haar unitaries.
These rotations exclude all legs pointing towards $x$ and all other
legs connecting undeleted sites. As contractions with every selected
output traced, $\Tr X(\Delta)$ and $z_T$ are invariant pointwise.
This includes adjacent endpoints and endpoints also carrying a leg
of $P$ in the deleted network. A selected inactive endpoint of $T'$
already has zero projection.

For a combined output with bath $a$ and $o$ selected $D$-dimensional
legs, the Haar average of the squared projected output norm is
$f(o,c)$ times the squared norm after projecting to the traceless
space of all $k$ row coordinates. This follows by averaging the
two-copy products of the same $(D^2-1)^o$ traceless observables.
On several outputs the independent averages give the product of
these factors. The remaining joint projection is orthogonal and its
input is a normalized positive joint state of squared norm at most one,
even conditional on the unrotated tensors. Thus the squared scalar
term is bounded by
$B\big(\prod_{y}f(j_y,0)\big)\E\|\Delta_P\|_2^2$.
These averages use the unconditioned law of the other sites only
after the pointwise invariance of the scalar has been used.

For $i=0$ the output on $O$ is a separate common state independent
of the spectator network. Its projected second moment is at most
$f(o,c)$, so the squared difference is at most
$f(o,c)\E\|\Pi_R\delta_R(H\cup\{x\})\|_2^2$.
In particular it is zero when $R$ is empty.

We now propagate squared bounds. Write $W_0=0$ and take positive
weights $W_n$ for $n\ge1$. Orthogonality of the identity and
traceless subspaces gives the exact decomposition
\[
 \|\Pi_R\Delta\|_2^2=\sum_{J\subseteq P}D^{-(i-|J|)}
  \|\Pi_{R\cup J}\Delta_{R\cup J}\|_2^2 .
\]
When $R$ is empty the empty term is zero since $\Tr\Delta=0$.
For the reduced difference $\Delta_P$ the corresponding sum uses
$\Pi_J\Delta_J$ and always omits its empty term.
Put $V_{i,r}=\sum_{j=0}^i\binom ij D^{j-i}W_{r+j}$.
Let $b_o(0)=1$, and for $r>0$ let
$b_o(r)=\max_{1\le j\le\min(r,o)} f(j,0)b_o(r-j)$.
This bounds the spectator Haar product because each $j_y\le o$.
By Minkowski the necessary inequalities at a squared rate $\lambda<1$ are
\[
 \left(\sqrt{A V_{i,r}}+\sqrt{B V_{i,0}b_o(r)}\right)^2
 \le\lambda W_{r+o}\quad(i>0),\qquad
 f(o,c) W_r\le\lambda W_{r+o}\quad(i=0).
\]
The rational verifier \path{ward_full_frontier_check.py} checks
these inequalities at $(D,p)=(2,4),(3,3),(4,3)$ with
$\lambda=0.93,0.995,0.93$, respectively. The same $D=4$ weight sequence verifies
$D=5,p=3$ at squared rate $.93$. The first seven weights, scaled by $10^5$, are
\[
\begin{array}{c|rrrrrrr}
 (D,p)\backslash j&1&2&3&4&5&6&7\\ \hline
 (2,4)&100000&44144&22536&13989&8648&4006&2253\\
 (3,3)&100000&54948&34538&24630&21039&11561&8001\\
 (4,3)&100000&61811&45255&33901&33087&20452&15903
\end{array}
\]
Set
$W_{7+j}=W_7(4/5)^j$. For each $o$ the verifier also gives
$\sigma_o\le4/5$ with $f(j,0)\le\sigma_o^j$ for all $1\le j\le o$.
It checks all $r<40$ directly. For $r\ge40$, use
$b_o(r)\le\sigma_o^r$. Upon division by $W_{r+o}$ the matrix
contribution is constant and the scalar contribution decreases with
$r$, so testing $r=40$ suffices. All charges decrease as $p$ increases
at fixed $D$.

To start the induction at arbitrary distance, apply the extra
endpoint rotations to either profile separately. Its projected
second moment on $n$ selected legs is at most $(4/5)^n$,
including inactive endpoints. The squared difference is at most
four times that bound, hence at most $C_0W_n$ for all $n$.
If $w$ is at least $t$ lattice steps from all selected endpoints,
one deletion leaves every new endpoint at distance at least $t-1$,
even if an unselected site from an earlier layer is reached later.
The inequalities prove by induction
$\E\|\Pi_Q\delta_Q(H)\|_2^2\le C_0W_{|Q|}\lambda^t$.
The choice of $x$ and of every subsequent deleted set depends only
on the selected geometry and never conditions the tensor at $x$.

Start with $H=\{v\}$ and the four exposed legs. Recover the full
cavity difference by its orthogonal expansion over their nonempty
subsets. Each has endpoints at distance at least $d(v,w)-1$.
Cauchy--Schwarz in the fixed $D^4$-dimensional hole space proves
the mean trace distance bound. For the insertion at $v$, the
one-site positive effect has bounded third moment of its norm,
and its scalar applied to a trace-one input has uniformly bounded
inverse $3/2$ moment by the $p$ physical rows. H\"older bounds the
conditional mean absolute log difference by a constant times the
input trace distance. This yields the cross-ratio and, by telescoping
truncations at radius $O(\log(L^2/(\epsilon\eta)))$, the asserted
algorithm. The construction applies to the ordinary square torus
for $L\ge3$ and does not require a bipartite coloring.
\end{proof}

\begin{proof}[Proof of Corollary~\ref{ext:cor:frontierobservables}]
Start instead with $H=X$. At most $4m$ legs are exposed. Delete every
site at distance greater than $R$ from $X$, one at a time. The frontier
estimate for all subsets and the triangle inequality bound the mean
trace distance of the true and truncated exterior states $T,T'$ by
$C_m N e^{-cR}$. Both are independent of the tensors in $X$. A positive
local readout $h(T)$ fills $X$ either with ordinary Grams or with the
fixed projected tensors. Its deterministic scale can be chosen to give
mean one for each trace-one input. Conditional Jensen at each filled
site bounds its inverse half moment uniformly, since at least one
physical Gaussian row remains. Its local effect has finite positive
moments of all fixed orders in fixed dimension. The scalar inequality
\[
 |\log a-\log b|\le4|a-b|^{1/4}(a^{-1/4}+b^{-1/4})
\]
and Cauchy--Schwarz conditionally on $T,T'$ give a mean absolute log
error at most $C_m(\E\|T-T'\|_1)^{1/4}$. The exterior scalar cancels
in the ratio of projected to ordinary readouts. Choose
$R=O_{m,p,D}(\log(N/(\epsilon\eta)))$ and apply Markov's inequality.
The union of $m$ balls costs $\operatorname{poly}(N) D^{O(mR)}$ by a row
sweep. A fixed finite basis of product projectors spans the Hermitian
matrices on $X$; for an observable of norm at most one its expansion
has bounded total coefficient norm at fixed $m,p$. Estimating those
projectors to the corresponding accuracy proves the additive claim.
\end{proof}
\subsection{The full torus at bond dimension five}
\label{fd:sec:fivefull}

\begin{remark}[Limitation of the contour and tile relaxation at $D=5$]
\label{fd:rem:fivecontour}
At $p=2,D=5$, the local-window relaxation of Section~\ref{fd:sec:sixfull} at
$z=0.3695$---allowing arbitrary positive probability laws on the $2\times2$
and $2\times3$ tiles, any positive contour hole weight, and any convex
combination of these three counts under the same translation, Euler,
exterior-edge, and perimeter constraints---cannot yield decay for unrestricted
connecting supports: for every $0<s<1$ and all singleton, dimer, and leaf
charges obeying the $D=5$ analogue of~\eqref{fd:eq:sixdimer}, the relaxed
per-site factor exceeds $1.015$. Indeed, the $39$-orbit feasible window
profile in \path{propagated_five_barrier.py} (with zero Euler and
isolated-hole densities and edge, exterior, and leaf densities $b=1.30502$,
$\beta=0.95606$, and $u=0.15944$) bounds every tile law via the tangent
inequality $\log q(t)\le\log q_0(t)+q(t)/q_0(t)-1$, bounds the contour count
by $-b\log z$, and applies the lower bounds $K\ge C_2(50)^s$,
$K^2J\ge C_2(50)^{2s}$, and leaf charge $\ge C_1(10)^{2s}$ on $s\ge4/5$
(and $1$ on $s<4/5$) with unit spin charges; checking the affine endpoints
with rational log enclosures gives the strict lower bound $>1.015$. This
motivates switching from support counting to direct same-input boundary-state
deletion below.
\end{remark}

\begin{proof}[Proof of Theorem~\ref{fd:thm:fivefull}]
Use the one-site deletion identity and the projected matrix and
scalar moment bounds of Section~\ref{fd:sec:fullfrontier}. We keep
track of the selected and separately traced legs at each neighboring
site when it remains in the network. For a deletion set $H$ and
selected legs $Q$, let $s_y$ count the selected legs at each undeleted
site $y$ and $c_y$ its other legs directed towards $H$. Give this
boundary the squared weight $W(H,Q)=\prod_y w(s_y,c_y)$, with
$w(0,c)=1$ and the remaining positive entries
\[
\begin{array}{c|rrrr}
 s\backslash c&0&1&2&3\\ \hline
 1&.581&.1151&.023&.0046\\
 2&.5052&.0994&.0195&\\
 3&.4725&.0935&&\\
 4&.4488&&&
\end{array}
\]
These are rational numbers. In the notation of that section put
$f(s,c)=pD^c(D^2-1)^s/[(pD^{s+c})^2-1]$ for $s>0$. Every
entry $w(s,c)$ is at least $f(s,c)$ at $D=5,p=2$ and hence at
fixed $D=5$ for every $p\ge2$.

Choose $x$ with maximal $o=s_x$, put $c=c_x$ and $i=4-o-c$.
Its $i$ undeleted neighbors are distinct on the square torus for
$L\ge3$. Denote their types by $(s_j,t_j)$, $1\le j\le i$.
They satisfy $s_j\le o$ and $s_j+t_j\le3$ because their edge to $x$
was neither selected nor traced. Let $R$ denote the original selected
legs away from $x$, and write $W_R=\prod_{y\ne x}w(s_y,c_y)$,
so $W(H,Q)=w(o,c)W_R$.

For the matrix numerator, expand the input difference over the
orthogonal traceless projections on subsets $J$ of the $i$ fresh
input legs, always keeping $R$. When the leg from $j$ is in $J$,
its type becomes $(s_j+1,t_j)$. When the leg is omitted, its type
becomes $(s_j,t_j+1)$ and the squared norm supplies a factor $1/D$.
Every other spectator keeps its previous type. Summing the new
weights times their orthogonal expansion coefficients and dividing
by $W_R$ gives
\[
 V=\prod_{j=1}^i
 \frac{D^{-1}w(s_j,t_j+1)+w(s_j+1,t_j)}{w(s_j,t_j)}
       -\mathbf1_{R=\varnothing} D^{-i}.
\]
If $R$ is empty, all $s_j=0$ and the empty input term vanishes.
For the scalar normalization the input difference is first reduced
to the $i$ legs alone. The former $s_j$ selected spectator legs are
now traced individually, along with the $t_j$ previous traces.
The sum for this marginal, before spectator Haar factors, is
\[
 U=\prod_{j=1}^i [D^{-1}+w(1,s_j+t_j)]-D^{-i}.
\]
The second subtraction always applies because both incoming densities
have trace one. In particular, tracing the spectators takes place
in the actual network with $x$ already deleted.

At each spectator endpoint average a Haar unitary on its selected
legs, its physical leg and its $c_y$ previously traced legs. The
scalar difference and its normalizer are invariant, as in
Section~\ref{fd:sec:fullfrontier}: none of the rotated coordinates
points to $x$ or to any other undeleted site. The scalar term therefore
has squared spectator factor at most $W_R H_R$, where
$H_R=\prod_{y:s_y>0,\,y\ne x}f(s_y,c_y)/w(s_y,c_y)$.
To upper bound $H_R$, multiply the factors at the input neighbors
with $s_j>0$ and omit all others. If there are no such neighbors
but $R\ne\varnothing$, retain the bound
$\max_{1\le s\le o,\,s+t\le4} f(s,t)/w(s,t)$
for one of the other endpoints. This yields $H_R^*\ge H_R$.

With $A,B$ the two site charges of Section~\ref{fd:sec:fullfrontier},
the finite inequalities are
\[
 (\sqrt{A V}+\sqrt{B U H_R^*})^2\le(49/50)w(o,c)
       \qquad(i>0).
\]
For $i=0$ the entire output at $x$ factors off, and the condition
is simply $f(o,c)\le(49/50)w(o,c)$. The checker
\path{ward_five_full_check.py} verifies all $235$ multisets and
spectator cases with $i>0$, and the four cases with $i=0$, using
rational arithmetic. The larger physical dimensions follow termwise
from the decrease of $f,A,B$ in $p$. The matrix, scalar and spectator
bounds here are conditional or averaged over the same tensors
as in the one-site proof.

For each profile separately, the independent endpoint rotations give
$\E\|\Pi_Q T_Q(H)\|_2^2\le W(H,Q)$. An inactive selected endpoint
gives zero. Hence $4W(H,Q)$ is a uniform initial bound for the
squared difference. If the changed site $w$ is at least $t$ steps
from every selected endpoint, the same deletion induction now gives
\[
 \E\|\Pi_Q\delta_Q(H)\|_2^2\le4W(H,Q)(49/50)^t .
\]
All choices depend only on the geometry. Starting at $H=\{v\}$ and
summing the nonempty sectors of its four open legs gives the stated
mean trace distance. The original-law log estimate follows by the
local insertion argument of Section~\ref{fd:sec:fullfrontier}.
For the absolute cross-ratio error, divide the difference of the
two linear readouts by the readout on the first cavity. Conditionally
on both cavity states, the third moment of the local effect norm is
bounded and the inverse $3/2$ moment of the first readout is bounded,
as $p\ge2$. H\"older therefore gives the same bound by the first
moment of their trace distance. The norm and fixed-support algorithms
follow by the telescoping and fixed-set proofs in that section.

For the finite-bit algorithm at $p=2$, the four distinct neighbors
of the initial hole have single selected legs. Summing their squared
bounds over the nonempty subsets gives at most
$4[(.581+1/5)^4-(1/5)^4](49/50)^{d-1}<4(49/50)^{d-1}$.
Thus the mean trace norm is at most $50(49/50)^{(d-1)/2}$.
The normalized root effect $G^*G/2$ has operator norm bounded by its
trace, distributed as a Gamma variable of shape $1250$ and scale
$1/2$. The cube root of its third moment is at most $626$.
For either trace-one input the inverse $3/2$ moment of the root
readout is at most $2^{3/2}\Gamma(1/2)<6$. Applying H\"older to
both inverse readouts in the log difference gives
$\E|\log Q_U|\le260000(49/50)^{d/2}$.
In particular the rational values $C_*=20000000$ and
$\rho_*=99991/100000$ in Section~\ref{fd:sec:finitebit} apply.
\end{proof}

\subsection{Normalized deletion at \texorpdfstring{$(D,p)=(2,3),(3,2),(4,2)$}{the three low-dimensional pairs}}
\label{fd:sec:lowcorner}

\begin{proof}[Proof of Theorem~\ref{fd:thm:lowcorner}]
Use the cut, selected legs and two profiles of Section~\ref{fd:sec:fullfrontier}.
All expectations are under the original Gaussian law. Write
$e(H,Q)=\E\|\Pi_Q\delta_Q(H)\|_2^2$ and $e(H,\varnothing)=0$.
At a selected endpoint $x$ write $o=s_x$, $c=c_x$, $n=o+c$,
$i=4-n$, $a=pD^c$, $k=pD^n$, and retain the notation $O,R,P$ for
the selected legs at $x$, the remaining selections, and the $i$ new
legs. Put
\[
 f(s,c)=\frac{pD^c(D^2-1)^s}{p^2D^{2(s+c)}-1}\quad(s>0),\qquad
 h_R=\prod_{y\ne x:s_y>0} f(s_y,c_y),\qquad
 A=f(o,c)(1-k^{-2}),\qquad B=f(o,c)(1+2/k)/k .
\]
We use the following deletion inequality if all selected endpoints
are at distance at least two from the changed site. A selected inactive
endpoint then gives zero. Set $H'=H\cup\{x\}$. For $i>0$ we have
\begin{align}
 m_j&=D^{j-i}\big[1+(C_k-1)\alpha_0^{i-j}\alpha_1^j\big],
 \qquad C_k=\frac{k^2}{(k-1)(k-2)},\nonumber\\
 V&=\sum_{J\subseteq P}m_{|J|}e(H',R\cup J),\qquad
 U=\sum_{J\subseteq P}m_{|J|}e(H',J),\nonumber\\
 e(H,Q)&\le A V+B h_R U+\frac{7A}{3k}\sqrt{V h_R U}.
 \label{fd:eq:lowdelete}
\end{align}
Here $(\alpha_0,\alpha_1)$ are given below. For $i=0$ use
$e(H,Q)\le f(o,c)(1-1/k)e(H',R)$, since the separate state on
the combined rows is pure and has squared traceless norm $1-1/k$.
The two improvements in~\eqref{fd:eq:lowdelete} concern the mixed
term in the square and the inverse moment in $m_j$.

\paragraph{The mixed term.}
Interpolate the two normalized joint inputs by $S=T'+s\Delta$,
$\Delta=T-T'$, $0\le s\le1$. Write $\sigma=S_P$, $E=\Delta_P$,
$Y=\Pi_R\Delta$, and $W(X)=(G\otimes I_R)X(G^*\otimes I_R)/k$,
suppressing spectator identities as appropriate. Set $z=\Tr W(S)$,
$z_E=\Tr W(E)$ and $\mu_2=\E_G z^{-2}$. Both endpoint normalizers
are positive almost surely, so the segment is admissible. Apply Jensen
to the integral of the derivative. By the row Haar average of
Section~\ref{fd:sec:fullfrontier}, the squared derivative costs $f(o,c)$
times the expected squared norm of
\[
       \frac{\mathcal Q W(Y)}{z}
       -\frac{z_E}{z^2}\mathcal Q W(\Pi_R S),
\]
where $\mathcal Q$ removes the identity on all $k$ rows.
For now take $V_s=\E[\mu_2\|Y\|_2^2]$ and $U_s=\E[\mu_2\|E\|_2^2]$.
The first and second squares, including $f(o,c)$, are bounded by
$A V_s$ and $B h_R U_s$, respectively. Indeed the proofs
of~\eqref{fd:eq:branchmatrix} and~\eqref{fd:eq:branchscalar} retain the
actual Laplace mass $\mu_2$ until the final worst-case comparison.
For the second square the rotation at each spectator endpoint acts on
all its selected and separately traced legs and its physical coordinate,
as in Section~\ref{fd:sec:fivefull}. It leaves $\sigma,E,z,z_E$ invariant.
The remaining output before projection is a density on the same draw.

For the cross term let
\[
 C=(I+t\sigma/k)^{-1},\qquad Z(t)=\det(C)^k,\qquad b=\Tr(\sigma C).
\]
Write $\tau=\sigma C/b$, $m=\Tr(\tau E)$, $u=tb$ and
$h=-k\Tr(CE)=u m$ since $\Tr E=0$.
Define $M=C^{1/2} E C^{1/2}-hI/2$ and $J_t=C^{1/2} S C^{1/2}/b$.
The mixed term, including its sign and row factor, is the exterior
expectation of
\begin{equation}
 -\frac{2A}{k}\int_0^\infty\frac{t^2 Z(t)b}{2}
 \left\langle C^{1/2}Y C^{1/2},\,\Pi_R(MJ_t+J_tM)\right\rangle dt .
 \label{fd:eq:lowmixed}
\end{equation}
To see this, insert the Laplace integral for $z^{-3}$.
For a pair of Hermitian spectator coefficients $X,X'$ the two-copy
Gaussian integral with $e^{-tz}$ is
$Z(t)(1-k^{-2})\Tr(C X C X')$ after the full row projection.
To insert $z_E$, differentiate with a minus sign after replacing
$t\sigma$ by $t\sigma+\epsilon E$ at fixed $t$.
The log mass derivative is $-\Tr(CE)=h/k$ and the covariance derivative
is $-CEC/k$. These give precisely the three terms above.
Absolute integrability for exchanging the mixed integral follows by
Cauchy--Schwarz from the two square bounds.

Since $Z'=-bZ$, the measure $t^2 Z b\,dt/2$ has mass $\mu_2$ by
integration by parts. We first integrate the $h$ term by parts as
well. Put
\[
 q=tm'=\Tr[\tau C(E-mI)],\qquad
 F=C^{1/2}(E-mI)C^{1/2},\qquad
 N=F-(m+q)I/2 .
\]
In~\eqref{fd:eq:lowmixed} we may replace $M$ by $N$.
Indeed in the eigenbasis of $\sigma$, with $c_l$ the eigenvalues of $C$,
$t c_l'=-c_l(1-c_l)$ and every matrix entry in the scalar term uses
\[
 \int_0^\infty t^2 Z c_l c_j u m\,dt
 =\int_0^\infty t^2 Z c_l c_j\big[(1+c_l+c_j)m+q\big]\,dt.
\]
The boundary terms vanish since $k\ge6$, $Z(t)=O(t^{-k})$
and $m$ is bounded.

Before the spectator Haar averages, keep the rotated coordinates
open in each normalized input, then interpolate and form $J_t$.
This is a joint density with marginal $\tau$ on $P$. The spectator
average of the squared norm of $\Pi_R(NJ_t+J_tN)$ is therefore at
most $h_R$ times
\[
 \|NJ_t+J_tN\|_2^2\le 2\Tr(\tau N^2)+2(\Tr\tau N)^2.
\]
In fact, in an eigenbasis of $N$ the squared norm of the $(l,j)$
block of a positive joint density is at most $\tau_{ll}\tau_{jj}$
by its two-by-two principal minors. Multiply by the squared sum of
the two eigenvalues and sum. Now $\Tr(\tau F)=q$ and
\[
 L=\Tr[\tau(E-mI)^2]-\Tr(\tau F^2)
 \ge\sum_l\tau_{ll}(1-c_l)(E_{ll}-m)^2\ge q^2,
\]
in the common eigenbasis of $\tau,C$, by Cauchy--Schwarz.
Consequently the last norm bound is
\begin{align*}
 2\Tr(\tau E^2)-m^2-2L-2mq-q^2
 &\le 2\Tr(\tau E^2)-m^2+m^2/3
 \le (4/3)\|E\|_2^2.
\end{align*}
For the last step let $-a_0\le0\le b_0$ be the extreme eigenvalues
of $E$. Then $\Tr(\tau E^2)\le (b_0-a_0)m+a_0 b_0$, so
$2\Tr(\tau E^2)-m^2\le a_0^2+b_0^2\le\|E\|_2^2$.
Dropping the contractions in the first factor of~\eqref{fd:eq:lowmixed}
and applying Cauchy--Schwarz over the rotations, $t$ and the exterior
tensors gives the mixed bound $(7A/(3k))\sqrt{V_s h_R U_s}$ since
$2\sqrt{4/3}<7/3$.

\paragraph{Purity weighted by the squared error.}
For $P_2=\Tr\sigma^2$, Jensen with the eigenvalues of $\sigma$
as probability weights and the convex function
$\log(1+tx/k)/x=\int_0^{t/k}(1+vx)^{-1}dv$ gives
$Z(t)\le(1+tP_2/k)^{-k/P_2}$. Integrating and using the chord on $[0,1]$,
\[
 \mu_2\le [(1-P_2/k)(1-2P_2/k)]^{-1}\le 1+(C_k-1)P_2 .
\]
Expand $\|Y\|_2^2$ and $\|E\|_2^2$ over the orthogonal input sectors
as in Section~\ref{fd:sec:fullfrontier}. For each squared signal
$X_J$ (with or without spectators) we will show
$\E[P_2 X_J]\le\alpha_0^{i-|J|}\alpha_1^{|J|}\E X_J$.
The spectator rotations used for the mixed estimate have already
been integrated out. In the remaining original-law expectations
we may introduce fresh independent rotations on the $i$ distinct
input neighbors, each on its physical leg and the leg toward $x$.
Tracing this pair preserves both normalizers. Any selected side legs
at the same neighbor stay outside the rotation. The interpolated
state lifts by the same convex combination of the normalized states
with these physical legs open.

Write $m=pD$, $f_1=f(1,0)$ and $L_U X=\Pi_D\Tr_p(UXU^*)$ for one
such Haar rotation. For traceless Hermitian $X$ on $\mathbb C^m$,
\[
 \E\|L_U X\|_2^2=f_1\|X\|_2^2,\qquad
 \E\|L_U X\|_2^4=b_2(\Tr X^2)^2+b_4\Tr X^4
 \le\beta f_1\|X\|_2^4,\qquad \beta=(b_2+b_4/m)/f_1 .
\]
The coefficients and resulting factors are
\[
\begin{array}{c|rr|r|rr}
 (D,p)&b_2&b_4&\beta&\alpha_0&\alpha_1\\ \hline
 (2,3)&5/42&-1/21&35/81&5/7&209/243\\
 (3,2)&11/42&-1/21&5/9&5/7&43/54\\
 (4,2)&39/154&-4/231&29/55&2/3&313/440
\end{array}
\]
For reproducibility, twirl the product of the two virtual swaps
$(V_D(12)-I/D)(V_D(34)-I/D)$ with bath identity on four copies.
For each virtual permutation $V_D(\tau)$ solve the permutation Gram
system with entries $m^{\cyc(\pi^{-1}\nu)}$ and right side
$D^{\cyc(\pi^{-1}\tau)}p^{\cyc(\pi)}$. This is the Hilbert--Schmidt
projection onto the permutation commutant, with $m\ge4$. Terms with a
fixed point vanish against $X^{\otimes4}$. Summing the remaining
coefficients by cycle types $(2,2)$ and $(4)$ gives $b_2,b_4$.
The inequality uses $b_4<0$ and $\Tr X^4\ge(\Tr X^2)^2/m$.

For a joint density $\rho$ with side system $B'$ and a signal $X$
with arbitrary side coordinates, first remove the local identity of
the signal if this leg is selected. Expand both matrices in orthonormal
Hermitian side bases. Cauchy--Schwarz and the fourth moment bound each
product of squared traceless output norms by $\beta f_1$ times the
two squared input norms in expectation. Summing the coefficients gives
\[
 \E_U\big[\|\Tr_p(U\rho U^*)\|_2^2\|L_U X\|_2^2\big]
 \le f_1\|X\|_2^2
 \left[(D^{-1}-\beta/m)\|\rho_{B'}\|_2^2+\beta\|\rho\|_2^2\right].
\]
Here the squared norm of the local traceless part of $\rho$ is
$\|\rho\|_2^2-\|\rho_{B'}\|_2^2/m$. For an unselected leg the signal
has already been traced there, so the outer factor $f_1$ is omitted
and $\beta$ is replaced by $f_1$ inside the brackets.
Both coefficients are nonnegative in each case. Iterate on the remaining
legs for each density or marginal, using purity at most one at the end.
The selected factors $f_1$ reproduce exactly the unweighted mean squared
signal by the two-copy identity. This proves the stated comparison with
$\alpha_0=D^{-1}+(1-1/m)f_1$ and $\alpha_1=D^{-1}+(1-1/m)\beta$.
A common inactive neighbor gives zero when selected and an independent
$I/D$ otherwise. Thus $V_s\le V$, $U_s\le U$ for every $s$, proving
\eqref{fd:eq:lowdelete}.

\paragraph{Two simultaneous bounds.}
Put $\lambda=49/50$, $w(0,c)=1$, $w(s,c)=f(s,c)r_{s+c}$ for
$s>0$, and $W(H,Q)=\prod_y w(s_y,c_y)$, with
\[
\begin{array}{c|rrrr}
 (D,p)&1000 r_1&1000 r_2&1000 r_3&1000 r_4\\ \hline
 (2,3),(4,2)&1400&1300&1200&1100\\
 (3,2)&1200&1104&1053&1015
\end{array}
\]
Call a selection a star if its $j\in\{1,2,3\}$ distinct
endpoints each have one selected leg and share a neighbor in $H$.
The selected legs need not point toward that neighbor. Set
$(b_0^*,b_1^*,b_2^*,b_3^*)=(0,.180,.105,.056)$.
If every selected endpoint is at graph distance at least $\ell$
from the changed site, we prove simultaneously
\[
 e(H,Q)\le 24\lambda^\ell W(H,Q),\qquad
 e(H,Q)\le 24\lambda^\ell b_j^*\quad\text{on stars}.
\]
For $\ell\le11$ the independent endpoint rotations on the two
profiles separately give $e(H,Q)\le4\prod_{s_y>0} f(s_y,c_y)$.
This suffices since $r_m\ge1$ and
$4(10/21)^j\le24\lambda^{11} b_j^*$ for $1\le j\le3$.
This initial bound includes any selected endpoint at the changed site.
For $\ell\ge12$ the torus has $L\ge12$ and every deletion lowers
the available distance by at most one. Use strong induction on $\ell$.

\paragraph{General selection.}
Choose a selected endpoint of maximal $n=s_x+c_x$.
With no inputs the required comparison is $f(o,c)(1-1/k)\le\lambda w(o,c)$.
Otherwise, as in Section~\ref{fd:sec:fivefull}, let $(s_l,t_l)$
be the old types of the $i$ input neighbors. Enumerate all multisets
with $s_l+t_l\le3$ and $s_l+t_l\le n$ whenever $s_l>0$.
Use bits $q_l\in\{0,1\}$ with $j=\sum_l q_l$ and set
\[
 v=\sum_q m_j\prod_l\frac{w(s_l+q_l,t_l+1-q_l)}{w(s_l,t_l)},\qquad
 u=\sum_q m_j b_j^* .
\]
In the scalar term all former spectators have been traced and
the new selections form a star about $x$ if $j>0$. We may keep
the empty term in $v$ even without spectators.
Let $h=\prod_{l:s_l>0} r_{s_l+t_l}^{-1}$. This bounds $h_R$ divided
by the old weight of the spectators, since all other ratios are
at most one. The induction at $\ell-1$
and~\eqref{fd:eq:lowdelete} reduce the step to
\[
            A v+B h u+\frac{7A}{3k}\sqrt{v h u}\le\lambda w(o,c).
\]
Including the four cases without inputs there are $125$ checks for
each pair. The largest left sides divided by $w(o,c)$ at
$(2,3),(3,2),(4,2)$ are below $.903,.97915,.908$, respectively.
Each check subtracts the two rational terms from the right side,
checks nonnegativity and squares.

\paragraph{Stars.}
For the second induction bound expand~\eqref{fd:eq:lowdelete} for
up to four steps. To specify the finite computation, represent a state
by $H$ and the counts $s_y$ at the selected endpoints. Set its terminal
value to zero for no selection, to $W$ otherwise, taking the minimum
with $b_j^*$ on stars. At positive depth one may stop with this value
or choose any selected endpoint and substitute the child values at
one less depth for the $e$'s on the right of~\eqref{fd:eq:lowdelete},
dividing by $\lambda$ after the step. For no inputs use the corresponding
separate-state bound divided by $\lambda$. The first step is compulsory.
Every terminal value is therefore justified at a strictly smaller
distance parameter, including a star encountered again. No restriction
on endpoint priority is needed in this expansion.

It suffices to start from just one deleted center. Indeed, compare
with a larger deletion set leaving the same selected endpoints and
counts. The terminal bounds can only decrease, since $w(s,c)$
decreases in $c$ and a common deleted neighbor persists. At a chosen
endpoint every extra deleted neighbor removes an input. In the smaller
deletion set retain just the terms omitting that input. For one extra
trace, the three products $A m_j,B m_j,(7A/(3k))m_j$ at $(o,c)$
are at most their counterparts at $(o,c-1)$ for all surviving $j$.
For the last input the comparison is
$f(o,c)(1-1/k)\le (A m_0)_{o,c-1}$. These finite comparisons are
checked with the local inequalities. Also $h_R$ can only decrease.
Both sums have the same coefficients $m_j$, so the third comparison
applies to their geometric mean. The retained children have identical
selected counts and nested deletion sets. This transports any chosen
sequence of bounds to the larger deletion set. Only counts matter
because permutations of cut legs at an endpoint preserve the law.
A square of radius five about the center contains every accessed
vertex and has no periodic identifications or extra edges for $L\ge12$.

The following are upper bounds after the four-step computation,
including the factor $\lambda^{-1}$ for every deletion:
\[
\begin{array}{c|rrrr}
 \text{initial arms}&1&2\ \text{opposite}&2\ \text{adjacent}&3\\ \hline
 (2,3)&.071&.031&.030&.011\\
 (3,2)&.169&.095&.104&.055\\
 (4,2)&.048&.031&.040&.026\\ \hline
 b_j^*&.180&.105&.105&.056
\end{array}
\]
For a reproducible choice, evaluate every possible next endpoint
with terminal values on its children, minimize the rounded one-step
bound and recompute that choice to the remaining depth.
In ties choose the smallest
$x_1+13x_2$ for coordinates $(x_1,x_2)$ about the deleted center,
starting from subsets of $(1,0),(-1,0),(0,1)$ as in the table. The verifier
\path{low_dimension_norm.py} checks the Haar systems, all local comparisons
and this recursion. It rounds nonnegative coefficients, products,
square roots and divisions upwards to a grid of spacing $10^{-12}$.
This proves both induction bounds.

\paragraph{Readout.}
For the initial hole the four neighbors are distinct even at $L=3$.
Summing the nonempty sectors and using the dimension of the hole gives
\[
 \E\|\hat\rho_v[U+w]-\hat\rho_v[U]\|_1
 \le D^2\sqrt{24[(w(1,0)+1/D)^4-D^{-4}]}\,\lambda^{(d(v,w)-1)/2}
 \le 100\lambda^{d(v,w)/2}.
\]
The last comparison uses $w(1,0)+1/D<1$ in all three cases.
For the log readout use Lemma~\ref{lem:probe}. For the absolute
cross-ratio error use
$\E_{M_v}[M_v/\Tr(\tau M_v)]\preceq pI/(p-1)$ for the denominator
state $\tau$ and bound the signed input difference by its operator
absolute value. Both cost at most twice the trace norm of the difference.
The general selection bound also starts at any bounded set of holes.
The norm and observable algorithms now follow from
Proposition~\ref{fd:prop:reduction} and the proof of
Corollary~\ref{ext:cor:frontierobservables}, with all radii chosen
before the tensor draw.
\end{proof}

\begin{theorem}[An original-law two-dimensional family at fixed bond and physical dimension]
\label{fd:thm:sparserelinks}
Fix integers $D,p\ge2$ and a strip width $a\ge1$. There exists a
computable integer $g_0(a,p,D)$. Fix $g\ge g_0$ and use a square
torus whose side is divisible by $2(a+1)$ and $2(g+1)$. Define a
retained-site scaffold $R$ as follows. Keep $a$ full columns, leave
one column empty, and repeat around the torus. Index the resulting
strips by $i$. At the row of height $j(g+1)$ restore the site in the
empty column to the right of strip $i$ if $i+j$ is even. Thus the
strips are joined in alternating pairs. For every deterministic
$U\subseteq R$ and distinct $v,w\in R\setminus U$, under the
original i.i.d.\ Gaussian tensor law,
\[
  \E_P|\log Q_U(v,w)|\le C e^{-c\,\operatorname{dist}(v,w)}
  \qquad(c>0).
\]
Here distance is on the original square torus. The constants may
depend on $a,p,D,g$ and are uniform in the torus, $U,v,w$. The norm
$F(U)$ of every such retained network has a deterministic
relative-$\epsilon$ algorithm with input success probability
$1-\eta$ and arithmetic cost polynomial in $N,\epsilon^{-1},\eta^{-1}$
at those fixed parameters. The scaffold has occupied fraction
$a/(a+1)+1/[2(a+1)(g+1)]$; its transverse connections have positive
density for every fixed choice of parameters.
\end{theorem}
\begin{proof}
The identity Gram at an inactive site traces its four virtual legs
separately. Between consecutive bridge rows, each strip therefore
gives a transfer on $a$ vertical legs, independent of all the other
strip segments. A junction consists of the two width-$a$ rungs paired
at the bridge row together with their intervening bridge site; it can
be treated as one positive tensor with four incident strip segments.
All joins of the resulting positive boundary operators use Bell
projections. This gives nonnegative contractions, monotone in each
positive block in the Loewner order, even for entangled environments.
It applies also when the bridge or any of the rung sites is inactive.

Let $t_0=2(D-1)$. There exist $0<\alpha<\beta$ and an event for
$t_0$ successive unmarked rows of a strip of probability $\delta>0$
on which its unnormalized transfer Choi matrix satisfies
\[
             \alpha I_{\mathrm{in}}\otimes I_{\mathrm{out}}
                \preceq J\preceq\beta I_{\mathrm{in}}\otimes I_{\mathrm{out}}.
\]
The \emph{same event} suffices for every choice of inactive sites in
the block. To see this first make all of them active. Prescribe
Gaussian entries equal to zero unless both horizontal legs have
index zero. In this slice, take the two vertical Kraus matrices
selected by the first two physical rows to be $I,V$, with other rows
zero. In the first $D-1$ layers set $V=\operatorname{diag}(1,\ldots,D)$,
and in the next $D-1$ set $V$ equal to the cyclic shift. The Kraus
products contain all matrices $V_{\rm shift}^{b}V_{\rm diag}^{c}$,
$0\le b,c<D$, on each vertical wire. The powers of the diagonal
matrix span all diagonal matrices by the Vandermonde determinant;
the shifts have disjoint cyclic diagonals. Thus the simultaneous
products on all $a$ wires span the full matrix algebra and the Choi
matrix is positive definite. Replacing any target Gram by the
identity preserves a positive lower bound: the identity dominates
some fixed positive multiple of that target Gram. Monotonicity in
each local Gram and finiteness of the patterns give a common positive
lower and finite upper bound at the target. Entries of the local
contraction vary continuously in the active Gaussian coordinates.
A sufficiently small product neighborhood of all targets gives the
claim, including the unused Gaussian coordinates at inactive sites.
Independent blocks give independent such events.

For definiteness the constants can be found by finite arithmetic.
At the displayed rational targets the finitely many Gram and Choi
matrices have rational entries up to common known normalizations.
Rational strict eigenvalue bounds can be obtained by principal minors.
Enclose the entries of the polynomial contractions on successively
smaller rational cubes until the same bounds hold with slack. A
positive rational lower bound on the Gaussian measure of this cube
follows from its volume and the minimum density there.

Fix the complete input. In each successful block introduce two
positive terms in the contraction, a cut $\alpha I_{\rm in}\otimes
I_{\rm out}$ and the remainder $J-\alpha I$. Keep all other blocks
intact. Normalizing their positive scalar contributions gives a
probability law on the choices of terms. Conditional on every other
choice of positive probability, the probability of a cut at a
successful block is at least $b=\alpha/\beta$, by the upper operator
bound. The same bound holds when conditioning on fewer choices.
This statement allows arbitrary positive junctions, including
either condition at each hole. In two independent copies of any
two of the contractions under comparison, both copies cut a
successful block with conditional probability at least $b^2$, also
when the tensors in the copies are identical.

Tile each length-$g$ segment by $k=\lfloor g/t_0\rfloor$ disjoint
short blocks and a possible remainder. On the degree-four junction
graph declare a segment open if it has no short block cut in both
copies. For a fixed simple path of $j$ segments, conditioning
successively on the label pairs bounds its open probability given
the tensor sample by $(1-b^2)$ to the power of the number of
successful blocks on the path. The tensor events on its distinct
segments are independent under $P$. The input-averaged open probability
of this path is consequently at most $u^j$, where
$u=(1-\delta b^2)^k$. Choose $g_0$ so that $3u<1$ for $g\ge g_0$.

If a hole occurs inside a segment, contract that whole segment
into its two incident junctions, identifying these as one marked
junction. Do this for each hole and omit the contracted segments
from the label argument. At most two edges were merged. Two
coincident marked junctions cost only a bounded fine distance.
Otherwise the unmarked junctions still have degree at most four,
and each marked junction has degree bounded by twelve. The expected
probability of an open path between the two marks is bounded by
$C\sum_{j\ge h}3^j u^j$, where $h$ is their distance in the
merged graph. Indeed a simple path has at most twelve choices at
the start and at most three at each subsequent unmarked vertex.
Parallel edges on small periodic graphs respect this count.
Junctions have horizontal diameter at most $2a$, and a strip
segment has vertical extent $g+1$. Following a path on the junction
graph in the embedding, also across torus seams, gives
$\operatorname{dist}(v,w)\le C_{a,g}(h+1)$. These estimates hold
uniformly for either doubled insertion pattern.

Write $Z_{ij}$ for the four contractions with the two holes in
conditions $i,j\in\{0,1\}$. In the products $Z_{11}Z_{00}$ and
$Z_{10}Z_{01}$ let $P_0,P_1$ be the conditional probabilities, at
fixed input, that the marked junctions are connected by open
segments. Their disconnected contributions agree exactly:
\[
               Z_{11}Z_{00}(1-P_0)=Z_{10}Z_{01}(1-P_1).
\]
Indeed a doubly cut block separates its left and right boundary
operators in each copy. On a disconnected contribution exchange
the copies throughout the component of the second mark in the
union of the two uncut diagrams. This exchanges the two hole
conditions at that mark only, including all internal labels. At a
boundary of the exchange both terms are the same cut tensor,
factorized across its two ends, so no contraction changes. This is
a weight-preserving involution. The definition with open segments
is equivalent to connectivity in this subdivided union graph.

On $P_0+P_1\le1/2$ the identity bounds $|\log Q|$ by
$2(P_0+P_1)$. Its complement has exponentially small original-law
probability by Markov and the path estimate. There is a uniform
second moment of $\log Q$ also on the present geometries: with the
tensor at $v$ fresh, either same-site insertion ratio, relative to
its mean, is a convex combination of mean-one Gamma variables of
shape $p$. Its first and inverse first moments are bounded by
$1$ and $p/(p-1)$, respectively. Hence the two squared logarithms
have uniformly bounded means and their difference does also.
Cauchy--Schwarz on the exceptional inputs proves the displayed
original-law decay.

For the algorithm, telescope actual site insertions through $U$.
In each factor restrict earlier sites to distance at most $r$ from
the inserted site. Adding the omitted earlier sites one at a time
changes the log factor by the corresponding two-hole $\log Q$.
The total mean absolute log error is at most $CN^2e^{-cr}$. Take
$r=O_{a,p,D,g}(\log(N/(\epsilon\eta)))$, and apply Markov with log
tolerance $\log(1+\epsilon)$. Each truncated square-lattice
contraction has sweep width $O(r)$ and costs $\operatorname{poly}(N)
D^{O(r)}$; when the torus is this small the whole contraction has
that width. All site choices in the telescope remain in the scaffold.
\end{proof}
\begin{corollary}[A uniform algorithm along scaffolds of asymptotically full density]
\label{fd:cor:densescaffold}
Fix $p,D\ge2$. There are square tori with side $L\to\infty$ and
deterministic scaffolds $R_L$ of occupied fraction tending to one
such that the relative norm algorithm applies to every
$U\subseteq R_L$ with a single polynomial arithmetic bound in
$N=L^2,\epsilon^{-1},\eta^{-1}$ throughout the sequence.
The periodic graph of joined strips has an unbounded number of strips
and of bridge rows. In particular this assertion includes $p=D=2$.
\end{corollary}
\begin{proof}
Use the notation and the short-block construction of
Theorem~\ref{fd:thm:sparserelinks}. For every integer strip width
$a\ge1$, choose $g=g(a)$ sufficiently large that
$3(1-\delta b^2)^{\lfloor g/t_0\rfloor}\le e^{-2a}$. Take
any compatible $L$ with $L\ge\max(e^a,(g+1)^2)$ and let $a$ tend
to infinity. The numbers $L/(a+1)$ and $L/(g+1)$ tend to infinity.
One may enlarge $g(a)$ to at least $a$.

Associate to a fine site its junction if it belongs to one, and
otherwise the lower endpoint of its vertical strip segment, using
the fixed upward orientation on the torus. Let $h_0$ be the distance
between the two associated junctions. Merging the at most two
segments containing the holes decreases this distance by at most
two. For $h_0>2$ the path estimate in the proof gives
\[
 \E_P(P_0+P_1)\le C_0 e^{-2a(h_0-2)}
\]
with an absolute $C_0$: the initial path count is bounded by twelve
per copy and the ratio of the geometric series is at most $e^{-2}$.
The second log moment uses only $p$ and therefore
$\E_P|\log Q|\le C_p e^{-a(h_0-2)}$ uniformly over the entire
family. This estimate uses distance on the varying coarse graph.

The algorithm can dispense with the scaffold parameters entirely.
Use a vertical slab of horizontal radius
$R=\lceil2\log(200N^4/(\epsilon\eta))\rceil$ about the insertion
and retain all earlier sites within that slab, including all heights.
Indeed take the horizontal coordinate of a junction to be its bridge
column. Each coarse step changes this cyclic coordinate by at most
$a+1$; a fine site assigned to a junction differs by at most $a+1$.
Thus $h_0\ge d_x/(a+1)-2$, where $d_x$ is fine horizontal distance.
The path count above allows $C_0=28$. Each normalized single-site
ratio has squared log moment at most three, using
$(\log x)^2\le x+x^{-1}$ and $p\ge2$. The squared log moment of $Q$
is at most twelve. Markov and Cauchy--Schwarz as in the theorem
therefore allow $C_p=100$, including the bounded coarse distances.
We obtain the uniform bound
$\E|\log Q|\le100e^{4a-d_x/2}\le100N^2e^{-d_x/2}$.
At most $N^2$ omitted pairs give mean log error at most
$100N^4 e^{-R/2}\le\epsilon\eta/2$.
Each row contains at most $2R+1$ retained columns, so a sweep around
the vertical cycle costs $D^{O(R)}$ per row, including the closing
contraction. The slab radius uses only the input size and accuracy
parameters. The density assertion follows from the fraction in the theorem.
\end{proof}

\section{Extensions of the fixed-\texorpdfstring{$D$}{D} theorem}
\label{app:ext}
This section proves the extensions stated in Section~\ref{sec:ext}:
Proposition~\ref{ext:prop:p} for physical dimension $p\ge2$,
Theorem~\ref{fd:thm:main} and Corollary~\ref{ext:cor:graph} for
general graphs, Proposition~\ref{ext:prop:obs} and
Corollary~\ref{ext:cor:obs} for local observables,
Proposition~\ref{ext:prop:sparse} for sparse defects, and
Theorem~\ref{ext:thm:sampler} and Corollary~\ref{ext:cor:samplerlarge}
for Born sampling on sparse sets. Most of the proofs follow
Theorem~\ref{fd:thm:main}, changing only the site factors in the replica
sums, the cavity constants, or the count of measured sites near a
connecting support; the sampler additionally requires localizing the Born
tilt.

\subsection{Physical dimension \texorpdfstring{$p\ge2$}{p>=2}}
\label{ext:sec:physicaldimensionproof}
For general $p$, we replace $2$ by $p$ in the centering and normalization:
$N_v=E_v-pI$, $n_v=N_v/p$, $F=Z/(p^ND^{2N})=Z/\E Z$, and
$R(v|U)=\Tr(\hat\rho E_v)/p$, with $E_x/p$ in place of $E_x/2$ in $F(U)$.

\begin{proof}[Proof of Proposition~\ref{ext:prop:p}]
Each cycle of a Wick pairing carries a free physical index, so
$\E[E_v^{\otimes m}]=\sum_{\pi\in S_m}p^{\cyc(\pi)}P_\pi$. Expanding
$(E_v-pI)^{\otimes m}$ and summing over the fixed points of $\pi$ by
inclusion--exclusion gives
\begin{equation}
 \E[n_v^{\otimes m}]=\sum_{\tau}p^{\cyc(\tau)-m}P_\tau,
 \label{ext:eq:sitep}
\end{equation}
the sum running over fixed-point-free $\tau\in S_m$. For $p=2$ this is
Lemma~\ref{lem:site}. Since $\cyc(\tau)\le m/2$, each site factor obeys
\begin{equation}
 p^{\cyc(\tau)-m}=p^{-m/2}p^{\cyc(\tau)-m/2}\le\Bigl(\frac2p\Bigr)^{m/2}2^{\cyc(\tau)-m}.
 \label{ext:eq:sitecompare}
\end{equation}

(1) The replica sum of Lemma~\ref{lem:replica} has the same terms for
every $p$, with site factors $p^{\cyc(\pi_v)-2r}$. By
\eqref{ext:eq:sitecompare}, $\E Y_C^{2r}$ is at most $(2/p)^{r|C|}$
times its value at $p=2$, so Lemma~\ref{ld:lem:moment} holds verbatim.
Likewise $\E|Y_V|^2=p^{-N}\le2^{-N}$,~\eqref{eq:supportmoment} holds
with $p^{-|S|}$, and the normalization $\E Z$ becomes $p^ND^{2N}$. The rest of
Section~\ref{ld:sec:polylog} uses the activity law only through these
bounds and the nonnegativity of the replica weights.

(2) Set $s=0.999$ and $Q=Q_U(v,w)$. For $D\ge6$ and $p\ge2$,
Proposition~\ref{fd:prop:sixfull} gives the stated bound directly.
For $D=5$ and $p\ge2$, and for $(D,p)=(2,3),(3,2),(4,2)$,
Theorems~\ref{fd:thm:fivefull} and~\ref{fd:thm:lowcorner} give
exponential decay of both $\E|Q-1|$ and $\E|\log Q|$.
By concavity, $\E|Q-1|^s\le(\E|Q-1|)^s$.

It remains to treat $D=2$ with $p\ge4$ and $D=3,4$ with $p\ge3$.
Theorem~\ref{fd:thm:fullfrontier} bounds $\E|\log Q|$ and the mean
trace distance between $\sigma=\hat\rho_v[U+w]$ and
$\tau=\hat\rho_v[U]$ exponentially in $d(v,w)$. Condition on all
tensors except $A_v$. Both states are then fixed, and the same fresh
$M_v$ enters the numerator and denominator of
$Q=\Tr(\sigma M_v)/\Tr(\tau M_v)$. For every density matrix $\tau$,
the proof of Lemma~\ref{lem:probe} gives
$\E_{M_v}[M_v/\Tr(\tau M_v)]\preceq \tfrac{p}{p-1}I$.
Since $M_v\succeq0$, it follows that
\[
 \E_{M_v}|Q-1|
 \le \Tr\!\left(|\sigma-\tau|\,\E_{M_v}
             \frac{M_v}{\Tr(\tau M_v)}\right)
 \le \frac{p}{p-1}\norm{\sigma-\tau}_1 .
\]
Averaging over the conditioned tensors and applying concavity as at
$D=5$ gives exponential decay of the $s$-moment. A first-moment bound
$C_0e^{-c_0 d}$ gives $C_0^s e^{-s c_0 d}$, so the constants remain
uniform in $L,U,v,w$ at each fixed $(p,D)$. Throughout these ranges,
apply Proposition~\ref{fd:prop:reduction} to the log bound with
tolerance $\log(1+\epsilon)$. Its telescoping product estimates
$F(V)=Z/(p^ND^{2N})$, so multiplying by $p^ND^{2N}$ gives the
relative norm estimate.
\end{proof}

\begin{proof}[Local weights of Theorem~\ref{fd:thm:main} at physical dimension $p\ge2$]
The cavity ratio is $R=\sum_{a\le p,\,i}\lambda_i|g_{ai}|^2/p$. Let $\bar G_n$ denote
the mean of $n$ independent standard exponentials. A pure cavity gives
$R\sim\bar G_p$, while a cavity with $\lambda_{\max}\le1/D$ is majorized by
the uniform cavity, which gives $\bar G_{pD}$. Since $\bar G_n$ decreases
in convex order as $n$ grows, the hole bound~\eqref{fd:eq:inverse}
holds with $C_t(p)=\E\bar G_p^{-t}\le C_t$ for $0<t<2$.
At $q=2sp'$ the mixed-leg bound of Lemma~\ref{fd:lem:bfs} holds with
$C_{q,D}(p)=\E\bar G_{pD}^{-q}\le C_{q,D}$. Lemma~\ref{fd:lem:logmoments}
holds verbatim, since $\E(R-1)^2=\Tr\hat\rho^2/p\le1/2$,
$\E R^{-1}\le p/(p-1)\le2$, and $\E R^r\le\E\bar G_p^r\le\Gamma(2+r)/2^r$.
Propositions~\ref{fd:prop:identity} and~\ref{fd:prop:fm}
use only multilinearity and conditional independence.

In Lemma~\ref{fd:lem:A}, the site factors become
$p^{\cyc_\Omega(\tau)-|\Omega|}$. Take the reference factor $p^{-1}D^{-\out(x)}$
per site. Because the exponent is nonpositive, the relative weights
$p^{\cyc_\Omega(\tau)-|\Omega|+1}$ are at most
$2^{\cyc_\Omega(\tau)-|\Omega|+1}$. Hence the tree messages are at most
$K_{D,p}=\max_t\sum_up^{\cyc_{\Omega_u}(u)-|\Omega_u|+1}D^{-|t^{-1}u|}\le K_D$,
where $u$ ranges over the $21$ states with patterns $\Omega_u$, and
\[
 \E\,T(\Gamma)^2\le\frac8{p^2}K_{D,p}^{|\Gamma|}p^{-|\Gamma|}D^{-|\partial\hat\Gamma|}
 \le2K_{D,p}^{|\Gamma|}p^{-|\Gamma|}D^{-|\partial\hat\Gamma|}.
\]
Combining this estimate with the breadth-first cavity bound gives the
weights in~\eqref{fd:eq:unconditioned-graph}, with the same endpoint
bound $C_{sp'}^{2/p'}2^{s/2}$ as at $p=2$.

For monotonicity, compare $p$ with $p+1$ instead of with $2$. Because the
exponents $\cyc_{\Omega_u}(u)-|\Omega_u|+1$ are nonpositive, $K_{D,p}$ is
nonincreasing in $p$; $p^{-s/2}$ decreases; and
$C_{q,D}(p)=\E\bar G_{pD}^{-q}$ decreases because $\bar G_{pD}$ decreases
in convex order as $p$ grows. Thus the $p=2$ certificate in
Section~\ref{fd:sec:main} gives $x_s(p)+\theta(p)<1$ at $s=0.999$
for every $p\ge2$ and $D\ge31$.

For the edge count of Section~\ref{fd:sec:torus}, the reference factor
$p^{-1}D^{-\out(x)}$ gives tree messages $K_{D,p}$ and $K_{D^2,p}$.
The cavity with one mixed leg is dominated in convex order by
$\bar G_{pD}$ and the cavity with two mixed legs by $\bar G_{pD^2}$.
These bounds give~\eqref{fd:eq:unconditioned-regular}, including the
endpoint multiplier $C_{q,D}(p)^{4/(3p')}$.
Both weights are nonincreasing in $p$, so the $p=2$ certificate of
Lemma~\ref{fd:lem:bitdecay} gives
$\tilde x_s(p)+\tilde\theta(p)<1$ at $s=0.999$ for every $p\ge2$
and $D\ge27$ on the square torus.
\end{proof}

The site-percolation weights of Eq.~\eqref{fd:eq:unconditioned-graph}
also decrease with $p$. For that criterion, a floating-point search over
$s\in(0,1)$ gives candidate sufficient values $D=14,10,5,2$ at
$p=3,4,8,10^6$, respectively, independent of $N$. On a
graph of maximum degree $\Delta$, Midha et al.~\cite[Theorem~4]{sm:midhabp}
prove $\varepsilon_0$-injectivity with probability at least $1-\eta$ when
$0<\varepsilon_0<1$ and
$p\ge64\varepsilon_0^{-2}(2D^\Delta\log 9+\log(2N/\eta))$.

\subsection{Certified pairs of physical and bond dimensions}
\label{ext:sec:physicalcontours}
\begin{proposition}[Norm approximation at higher physical dimension]
\label{ext:prop:physicalcontours}
Consider the original i.i.d.\ Gaussian model on the $L\times L$ square
torus, $L\ge3$. Fix $D\ge D_0$ and $p\ge p_0$ for one of the following
pairs $(D_0,p_0)$:
\[
 (2,18),\quad (3,9),\quad (4,5),\quad (5,4),\quad (6,3).
\]
For every $.99<\rho<1$, every active set $U$ and every pair of
distinct holes $v,w$,
\[
 \max\bigl\{\E|Q_U(v,w)-1|,\,\E|\log Q_U(v,w)|\bigr\}
 \le C_{p,D,\rho}\,\rho^{d(v,w)}.
\]
A deterministic algorithm approximates the squared norm to relative
error $\epsilon$ with input probability at least $1-\eta$, in
arithmetic time polynomial in $N,\epsilon^{-1},\eta^{-1}$. The
locality constant and the polynomial are uniform in $L$.
Proposition~\ref{fd:prop:sixfull} gives a fractional-moment bound
and the same algorithmic conclusion for all $D\ge6$, $p\ge2$.
\end{proposition}

\begin{proof}[Proof of Proposition~\ref{ext:prop:physicalcontours}]
It suffices to check the five base pairs $(d,p_0)$ in the first two
columns below. Set the fractional exponent to one. The triangle inequality
in Proposition~\ref{fd:prop:identity} then bounds $\E|Q-1|$ by the sum
of absolute contributions. For the $m$th moment of its activity use
$m=2$ or $4$, $g=1/m$, $e=1-g$, $q=2/e$. Write $n=|S|$,
$b=|\partial S|$, $k=b-|\partial_VS|$. The extracted physical and
virtual weights are $p_0^{-n/2}d^{-b/2}$ after taking the $g$ power.
Indeed~\eqref{ext:eq:sitep} gives $p^{-|t|}$ for an allowed spin $t$
on $2m$ labels touching each pair. Such spins have $|t|\ge m/2$.

The four- or eight-copy rooted summation of Sections~\ref{fd:sec:toruspeeling}
and~\ref{fd:sec:torusseven} uses a positive rational gauge $f(t)\le1$ with
$f(t)\ge d^{m/2-|t|}$. For $i=1,2$, the certificate verifies
\[
 \sum_y p_0^{m/2-|y|}f(y)^{4-i}d^{-i|y^{-1}t|}\le h_i f(t)^i .
\]
It enumerates all $21$ or $37577$ states; in the latter case conjugation
by the stabilizer of the four pairs gives $148$ representative parent
rows. Neither the extracted weights nor any term on the left increases
when $p\ge p_0$ and $D\ge d$. The same gauge therefore works throughout
each stated range.

Write $C_j(a)=a^j\Gamma(a-j)/\Gamma(a)$. Assign cost $c_i\ge C_q(p_0d^i)^e$
to a deletion with $i$ closed legs, using $i=2$ if more legs are closed.
The hole insertion moments $C_{1/e}(p)$ are finite in all five ranges.
The following table gives upper bounds for $1000(h_1,h_2,c_1,c_2)$.
The last three entries are the weights in the geometric interpolation,
also in thousandths.
\[
\begin{array}{rr|r|rrrr|rrr}
 d&p_0&m&1000h_1&1000h_2&1000c_1&1000c_2&
 1000\lambda&1000\mu&1000\nu\\\hline
 2&18&2&1821&1228&1157&1074&747&72&181\\
 3&9 &2&1373&1058&1218&1066&424&136&440\\
 4&5 &4&1828&1106&1214&1048&241&254&505\\
 5&4 &4&1466&1067&1214&1038&31&308&661\\
 6&3 &4&1306&1059&1243&1035&85&311&604
\end{array}
\]
When $q=4$ the inverse moment is rational. For $q=8/3$, shift the
Gamma shape to $4096$ by the Gamma recurrence, then use log convexity
between orders two and three. Each single assigned charge bounds every
larger shape by Gamma convex ordering. In particular the ratios below
are ratios of the fixed charges at the base pair.

Apart from a constant and $H^{n/L}$, the local upper bound is
$X^n (T u)^b v^k$, with
\[
 X=h_2^g p_0^{-1/2}c_2,\qquad
 T=d^{-1/2}(h_1/h_2)^{g/2}(c_1/c_2)^{1/2}.
\]
For $m=4$, remove the whole neighborhood as in~\eqref{fd:eq:sevenlocal}.
This gives $(u,v)=(c_2,c_2^{-1})$.
For $m=2$, first condition outside $S$, as in
Section~\ref{fd:sec:toruspeeling}. Delete $S$ before its exterior
neighbors. The inner deletions apply the $q$ moment with at most
$b/2+O(1+n/L)$ one-leg steps. Outside, at most $k+O(1+n/L)$ of the
$b-k$ sites pay the one-leg order-two charge. With $V_i=C_2(p_0d^i)$
this gives $(u,v)=(V_2,V_1/V_2^2)$. Conditioning or rooting at inactive
sites has the same interpretation as in those two sections.

At fixed $B=b/n$, $K=k/n$, interpolate three counts. In the first
four rows the first count is the area bound $4.526^n$ from
Proposition~\ref{fd:prop:sixpositive}; for $d=6$ use the perimeter count with
$z_0=.3695$, $1+G(z_0)<1.035118$. The second count uses $(z,y)=(.47,5/8)$,
$1+G(z,y)<1.05$. The last is the Markov row count from
Section~\ref{fd:sec:sevencount}, now with $(\alpha,a)=(2/5,21/40)$
in the first four rows and $(9/20,23/40)$ in the fifth. Both choices
satisfy $0<a-c<1/4$ for $c=\alpha(1-a)/(1-\alpha)$, so the cyclic row
normalization bound applies without change.

Explicitly, put $A=a/\alpha$, $J=(1-c)/(1-\alpha)$, $C=c/\alpha$.
The interpolated per-site factor is
\[
 X(Tu)^B v^K G_0(B)^\lambda
 [1.05 z^{-B}y^{-2K}]^\mu
 \left[a^{-1}\big((1-\alpha)A^{-1/4}C^{1/2}J^{1/2}\big)^{-B}
           ((1-\alpha)J)^K\right]^\nu ,
\]
where $G_0(B)=4.526$ or $1.035118 z_0^{-B}$ as specified above.
Its logarithm is affine in $(B,K)$, so the three vertices of
Section~\ref{fd:sec:toruscontours} suffice. At each
vertex the factor is strictly below $.99$ in every row. The script
\path{physical_dimension_check.py} verifies all comparisons by rational
arithmetic with a geometric remainder for logarithms.

The cut and root charges cost $C_0H^{n/L}$, the counts add only
polynomial and cut factors, and the per-support moment bounds cover
bounded tori. Equation~\eqref{fd:eq:supporttail} and the uniform hole
log moments thus give mean absolute-log decay at every rate $.99<\rho<1$.
Proposition~\ref{fd:prop:reduction} then gives the relative algorithm.
At $D\ge7$ compare the actual site weights $p^{-|t|}$ and all hole
and deletion inverse moments to their $p=2$ bounds at that same $D$,
before applying Theorem~\ref{fd:thm:toruscontours}. This preserves
its fractional exponent, two stated rate ranges, and uniform constants.
\end{proof}
\subsection{Paired deletions with larger physical dimension}
\label{ext:sec:physicaldimers}
\begin{proposition}[Norm bounds from paired deletions]
\label{ext:prop:physicaldimers}
On the original i.i.d.\ Gaussian square torus with $L\ge3$, choose
a column of the following table:
\[
\begin{array}{c|ccccc}
 D_0 &2&2&3&4&5\\
 p_0 &16&17&7&4&3\\
 \theta &.997&.981&.990&.988&.960
\end{array}
\]
For every fixed $D\ge D_0$, $p\ge p_0$ and $\theta<\rho<1$, all
active sets $U$ and all distinct holes $v,w$ satisfy
\[
 \E |Q_U(v,w)-1|+\E|\log Q_U(v,w)|
 \le C_{p,D,\rho}\,\rho^{d(v,w)} .
\]
The deterministic relative norm approximation of
Proposition~\ref{ext:prop:physicalcontours} applies throughout these ranges.
\end{proposition}
\begin{proof}[Proof of Proposition~\ref{ext:prop:physicaldimers}]
Use $s=1$, activity moment $m=2$ in the first four columns and $m=4$ in
the last. Put $g=1/m$, $e=1-g$ and $q=2/e$. The orbit computation
in Section~\ref{ext:sec:physicalcontours}, with the gauges in
\path{physical_dimer_data.py}, gives the bulk term
$p_0^{-n/2}h_2^{gn}$ and boundary term
$d^{-b/2}(h_1/h_2)^{gb/2}$ up to $C H^{n/L}$. The insertion inverse
order is $1/e<p_0$ in all columns.

Apply the core and leaf decomposition in Section~\ref{fd:sec:sixfull}.
For $C_t(a)=a^t\Gamma(a-t)/\Gamma(a)$, the singleton cost with $i$
closed legs is at most $C_q(p_0d^i)^e$. For an adjacent pair with
$i,j$ such legs the cost is at most $(\E Z^{-q})^e$ for the product
of Gaussian matrices with dimensions $(p_0d^i,d,p_0d^j)$. The order
is four when $m=2$. When $m=4$ the product of the order-two and
order-three inverse moments raised to powers $1/4$ and $1/2$ bounds
the charge by log convexity. The leaf cost is $C_2(p_0d)$.
The Schur--Weyl evaluation with bounded Taylor remainder
in Section~\ref{fd:sec:sixfull} applies in all columns. In particular
both external dimensions are at least fifteen, so the beta inverse
moment at order eight is finite. The charged moments are nonincreasing
in the three matrix dimensions by the sample-covariance comparison of
Section~\ref{fd:sec:sixfull}. Thus the same constants apply above
each base pair.

For each column the certificate assigns $KJ^{2-i}$, $K^2J^{3-i-j}$ and
$L_0$ to the nine singleton or pair types and the leaf. In the notation
of Section~\ref{fd:sec:sixfull}, the resulting log weight per
support, apart from the root and cut, is
\begin{align*}
 A={}&n(g\log h_2-\tfrac12\log p_0)
      +\tfrac b2(g\log(h_1/h_2)-\log d)
      +(n+\beta)\log K \\
     &+\tfrac12(4\beta-b-2 e_O)\log J+\ell\log(L_0/(KJ)).
\end{align*}
Here the initial square costs a bounded factor since the three
nonroot sites have a closed leg and $p_0d>q$.

Use the planar animal count $P_a=4.526^{-n}$ and the two normalized
tile weights $P_B$ on $B=2\times2,2\times3$ defined in
Section~\ref{fd:sec:sixfull}. Each of their sums over rooted torus
supports has polynomial prefactor and cut loss $H^{n/L}$. The
certificate checks
$\exp A\le C H^{n/L}\theta^n P_a^{\lambda_a}
\prod_B P_B^{\lambda_B}$, with fixed nonnegative weights summing
to one in each column. Explicitly, in the local $3\times3$ density of
$A-\lambda_a\log P_a-\sum_B\lambda_B\log P_B$ subtract the tabulated
nonnegative multiples of $4(\chi+n_4)$ and $2\beta-b-e_O$, and the
translate difference of the tabulated $3\times2$ function. These
three quantities sum to at most $8$, $4+2n/L$ and zero, respectively,
by~\eqref{fd:eq:seven-dilation} and Section~\ref{fd:sec:sixfull}.
For each of the $261$ nonempty window orbits the remainder is at most
$(\log\theta-25\cdot10^{-6})\mathbf1_{\mathrm{center}\in S}+10^{-6}$.
At most $25n$ windows meet the closed neighborhood.
\path{physical_dimer_check.py} verifies these rational log bounds as
well as the orbit and paired inverse charges. Apply H\"older over supports
and~\eqref{fd:eq:supporttail} with the finite-torus and log-moment bounds
of Section~\ref{ext:sec:physicalcontours}.
\end{proof}
\subsection{Connected Pauli labels at bond dimension two}
\label{ext:sec:weylten}
\begin{proposition}[Nine physical dimensions at bond dimension two]
\label{ext:prop:weylten}
On the original i.i.d.\ Gaussian square torus with $L\ge3$, $D=2$ and
$p\ge9$, every $.998<\rho<1$ admits a constant $C_\rho$ bounding
\[
 \E|Q_U(v,w)-1|+\E|\log Q_U(v,w)|\le C_\rho\rho^{d(v,w)}
\]
uniformly over $p,L$, the retained set and distinct holes. For $p\ge10$, every $.99<\rho<1$ suffices. In
particular the deterministic relative norm algorithm applies at all
fixed $p\ge9$ and $D\ge2$, using Proposition~\ref{ext:prop:physicaldimers}
for $D\ge3$.
\end{proposition}
\paragraph{A connected set of active bonds.}
For each active Gaussian site use the Gram matrix $D^4 M/\Tr M$,
so that its identity coefficient is one. The scalar factors cancel in
$Q$. On each bond take any Hermitian matrix basis orthonormal for the
normalized trace, with identity as element zero and transposed basis at
the other end. Let $t_x(\alpha_x)$ be the site coefficient with the
specified four incident bond labels; $t_x(0)=1$. In the two-copy
antisymmetrization of Proposition~\ref{fd:prop:identity}, at a hole
$x$ the coefficient is
\[
 t_x(\alpha_x)\mathbf1_{\beta_x=0}-
 \mathbf1_{\alpha_x=0}t_x(\beta_x).
\]
It vanishes unless exactly one of the two incident multi-indices is
nonzero. At other active sites the coefficient is
$t_x(\alpha_x)t_x(\beta_x)$. For a term of this sum let its edge set
consist of the bonds having a nonzero label in at least one copy.
Swapping the two copies throughout any one connected component leaves
these bonds in place. Components with a single hole cancel, and an
untouched hole already has zero coefficient. If $K$ is the vertex set
of the component containing both holes, define $T_K$ by summing the
labels within $K$ whose union of nonzero bonds connects and spans $K$.
All crossing bond labels are zero in both copies. Summation outside $K$
yields $F(U\setminus K)^2$ even when active outside sites touch $K$.
Thus in~\eqref{fd:eq:identity} one may use $T_K$ and the factor
$[F(U\setminus K)/F(U)]^2$, summing over the connected vertex sets
$\{v,w\}\subseteq K\subseteq U\cup\{v,w\}$.

\paragraph{Conditional cost on $K$.}
Let $s=1$, activity-moment order $m=2$, $e=1/2$ and $q=2s/e=4$.
For the denominator $F(U\setminus K)/F(U\cup\{v\})$ use root $w$,
which is inactive, and exchange $v,w$ in the other denominator. The
ordinary conditional H\"older and Cauchy--Schwarz steps then give the
geometric mean of the two $q$th inverse-moment bounds to power $e$.
Open the induced graph on $K$ as in Section~\ref{fd:sec:toruspeeling}
and use the reverse of its order rooted at the inactive hole. Each
nonroot vertex has $o_x=1$ or $2$ future neighbors, and $d_x-o_x$
earlier ones, where $d_x$ is its degree in the opened graph. There are
$|\partial K|/2+O(1+|K|/L)$ vertices with $o_x=1$. Keep the edges
of this lift for the following bound. A missing torus bond can be
regarded as a normalized maximally entangled boundary state on its two
ends. Normalizing the pairing divides both the readout and its
all-identity value by the same $D$ per cut bond. Reduce the exterior to product vectors on the
separate sites by the Schmidt argument of Section~\ref{fd:sec:sixfull}.
More explicitly, first use convexity in the normalized boundary
density to restrict to a pure boundary. Split off the exterior legs
of one site by Schmidt decomposition. Conditional on all other sites,
distinct Schmidt slices of its tensor are independent Gaussians. The
output vector has covariance linear in the Schmidt weights, so the
convex function $\Sigma\mapsto\E(g^*\Sigma g)^{-q}$ bounds the inverse
moment by the mixture of the product-state cases. Apply this argument
at each site and include the cut-bond boundary states among the exterior
legs. The identity root simply traces its incident bonds independently.

\emph{One available Wishart direction.} Work first with Gaussian site
tensors before removing their radial factors. Choose one future neighbor
per nonroot vertex as its recipient. In the moment bound we can retain
on this edge a normalized Wishart state $\rho_p$ of dimension $D$ and
$p$ columns. On all other outgoing edges it suffices to retain pure
states. These states from different vertices are independent of the
Gaussian sites remaining to be integrated.

For details, view a prefix input as a product of the independent incoming
states. Retain one mixed direction if present. Each other mixed state
is a convex combination of pure states; the subsequent inverse readout
is convex in that input, and the Gaussian at the current site is
unitarily invariant on that leg. With the retained density diagonalized
and eigenvalues $\lambda_i$, the normalized output operator on the
$o=o_x$ future legs is a sum $\sum_i\lambda_i G_i S_i$ before its trace
is divided out. Here $G_i$ are independent mean-one Gamma variables
of shape $k=pD^o$; $S_i$ are independent trace-one Wisharts on the
$D^o$ output with $p$ columns, independent of the $G_i$. For a pure
input there is one term. Conditional on the $G_i$ the direction is a
convex combination of the $S_i$. Against each fixed positive future
environment its inverse readout is convex in this direction. Averaging
therefore allows one fresh $S_i$ independent of the charge
$(\sum_i\lambda_iG_i)^{-q}$. The expected charge for a pure input is
$C_q(k)$, where $C_q(k)=k^q\Gamma(k-q)/\Gamma(k)$. For a retained
$\rho_p$ it is
\[
 L_q(p,k)=C_q(Dk)\,\E[(D\Tr(\rho_p\rho_k))^{-q}]
\]
with independent normalized Wisharts, by separating the radius and
direction of a $D\times k$ Gaussian matrix.

For $o=2$ purify $S_i$ to a Haar vector on
$\mathbb C^D_{\mathrm{other}}\otimes
 (\mathbb C^D_{\mathrm{recipient}}\otimes\mathbb C^p)$ and split it
across the displayed cut. For a fresh Gaussian at the other neighbor,
the same covariance convexity permits choosing a single Schmidt pair
with its squared Schmidt weight. If that neighbor is the identity root,
its partial trace already gives this mixture without invoking a Gaussian.
The resulting pair of projected vectors is independently Haar on its
two sides: its law is invariant under independent unitary rotations on
the two sides, which act transitively on their product of projective
spaces. Tracing $\mathbb C^p$ leaves $\rho_p$ on the chosen edge.
The inequality was averaged over the as-yet-unprocessed neighbor with
all other future tensors fixed. Its right side uses exactly the original
Gaussian law there, so that neighbor remains available for the next
step. A message aimed at the identity root is simply traced. This
proves the claim inductively, including branches of the graph.

Dividing out the independent site radial moment $C_q(pD^4)$ gives
the unit-direction cost at a site: write
$a_o=[C_q(pD^o)/C_q(pD^4)]^e$ without a received direction, and
$b_o=[L_q(p,pD^o)/C_q(pD^4)]^e$ with one. In particular $b_o\le a_o$
by convexity. One may choose the recipients independently and uniformly
among the one or two future neighbors. A vertex of degree $d$ with $o$
future neighbors receives a message with probability at least
$1-2^{-(d-o)}$. Some deterministic choice therefore has total log
cost at most the sum of the logarithms of
\[
 c_{d,o}=a_o^{2^{-(d-o)}}b_o^{1-2^{-(d-o)}}.
\]
This step averages only a deterministic bound over the choice of edges.
At most $O(|K|/L)$ sites are incident to a removed torus edge; using
true induced degrees instead in the tariffs costs a factor $H^{|K|/L}$.
The root has no scalar cost. For every $J\ge1$ one may use
$K_d=\max_o c_{d,o}/J^{2-o}$ (over $1\le o\le\min(d,2)$) and charge
$C H^{|K|/L}J^{|\partial K|/2}\prod_{x\in K}K_{\deg_K(x)}$.

At $D=2$, write $R_j$ for the Bloch radius of $\rho_j$; its square
has law $\mathrm{Beta}(3/2,j-1)$. For an independent uniform
$u\in[-1,1]$, $2\Tr(\rho_p\rho_k)=1+R_pR_k u$. Its fourth inverse
moment is
\[
 \sum_{j\ge0}\frac{(4)_{2j}(3/2)_j(1/2)_j}
 {(2j)!(p+1/2)_j(k+1/2)_j}.
\]
Symmetrize before expanding so all terms are nonnegative. This series
is nonincreasing in each shape. The radial ratios $C_4(ap)/C_4(bp)$
also decrease with $p$ for $a\le b$, by the four integer factors.
Thus the charges verified at any base $p$ remain valid at every larger
physical dimension for $D=2$. Exact rational upper bounds for this
series and the resulting costs are given in
\path{edge_connected_cavity_check.py}.

\emph{Keeping additional Wishart directions.}
For $D=2,3$ let $B_D(p,k)=\E[(D\Tr(\rho_p\rho_k))^{-4}]$.
For $D=2$ this is the angular series above. With $h$ independent
incoming Wishart directions and $k=pD^o>4$, the squared cost is at most
\begin{equation}
 R_h(k)=\frac{C_4(D^h k)}{C_4(pD^4)}
            \prod_{j=0}^{h-1} B_D(p,D^j k).
 \label{ext:eq:weyldirections}
\end{equation}
Diagonalize one input, with eigenvalues $\lambda_i$, and let $\mu_b$ be
the product eigenvalues of the others. For each $b$ the $D$ independent
Gamma probes of shape $k$ split into their mean $G_b$ of shape $Dk$
and proportions $U_b\sim\mathrm{Dirichlet}(k,\ldots,k)$ independent
of all means. The readout is
\[
 \left(\sum_b\mu_bG_b\right)
 \sum_b\frac{\mu_bG_b}{\sum_c\mu_cG_c}\,D\sum_i\lambda_i U_{b,i}.
\]
Convexity of the inverse fourth power bounds the second factor's
charge by the weighted mean of the individual inverse powers.
Averaging $U_b$ and the independent first spectrum costs $B_D(p,k)$,
since the diagonal of $\rho_k$ has this Dirichlet law. The first factor
has one fewer direction and shape $Dk$. Iteration and division by the
site's radial moment prove~\eqref{ext:eq:weyldirections}. The outgoing
direction stays fresh by the preceding covariance and Schmidt argument.

At $D=2$, since a site can discard any
received message, its tariff can always be made nonincreasing with
$h$. The number received stochastically dominates a
$\mathrm{Binomial}(d-o,1/2)$ variable. Thus the refined squared degree
tariff is at most the geometric mean of the corresponding $R_h$ with
these binomial weights. All five base rows in the checker use decreasing
upper bounds for $R_h$ itself.

\emph{Diagonal sweeps at $D=2$, $p\ge8$.}
Here $p>q=4$, so sinks with no future neighbor have finite inverse
moments. Pad the missing root by an independent Haar direction with
mean site operator equal to the identity. Conditional on all other
sites, its mean restores the original denominator; Jensen bounds the
inverse moment by that of the fully populated $K$. The numerator
$F(U\setminus K)$ is independent of the padding, and this estimate
is applied after the activity has been separated by H\"older. Thus
there is no prescribed root or connectivity requirement on this
order. Cut one horizontal and one vertical torus seam, choosing them
to break at most $2|K|/L$ induced bonds in total by averaging the
positions. Replace their pairings by boundary vectors as above and
work in the resulting square rectangle without reconnecting pieces.

Process $K$ by increasing sum of coordinates, breaking ties
arbitrarily. No lattice edge ties. Choose independently and uniformly
one recipient among the east and south neighbors in $K$, if present.
At $x$ let $o$ be their number. Each west or north neighbor is an
earlier potential donor. It sends with probability one if its other
future neighbor lies outside $K$ and probability $1/2$ otherwise.
These other future neighbors are respectively the southwest and
northeast diagonals of $x$. Write $u$ for the number of certain
donations and $v$ for the number of remaining eligible donors.
The count at this site is exactly $u+\mathrm{Binomial}(v,1/2)$.
When $o=0$, the last scalar has probe shape $p$ and no outgoing
direction is needed. All previous reductions and $R_h$ therefore
apply at every site. The expected log charge is the local value
\[
 \frac1{2^{v+1}}\sum_{j=0}^v \binom{v}{j}\log R_{u+j}(p2^o).
\]
There is a deterministic assignment with at most the sum of these
values. Each of the four rotated sweeps gives a valid bound; their
logarithms can be averaged. After this average the cost is determined
by a $3\times3$ occupancy window at $x$. Every window whose charge
differs on the torus and its opened rectangle touches a broken induced
bond or one of its endpoints within one lattice step. Their number is
$O(|K|/L)$, with uniformly bounded charges on the finite window types.
Consequently the torus bound uses the same local tariff up to
$H^{|K|/L}$. The function \texttt{single\_sweep\_log} in the checker
returns an upper bound on the displayed log charge as a rational
number before rotation averaging.

One may instead choose a common priority direction (east or south)
for every site of a sweep, taking the other edge only if the preferred
edge is absent. Average the two priorities with equal weight. One
flexible predecessor still donates with probability $1/2$. When the
west and north predecessors are both flexible they donate in
complementary directions, so the total number of received messages
is exactly one. Accordingly \texttt{priority\_sweep\_log} replaces
the binomial average for $v=2$ by $\tfrac12\log R_1(p2^o)$. Averaging
the logarithms again bounds the best deterministic sweep and priority.

\paragraph{Four replicas and the bond sum for $D=2,3$.}
Use the Pauli basis on a qubit and the Weyl basis on a qutrit, indexed by
$\mathbb F_D^2$ with identity at zero. Products add labels up to a
unit phase, and only the identity has nonzero trace. For $D=2$ the
transposed Pauli basis at the other end gives the Kronecker trace
pairing, and $T_K$ is real because the site coefficients are expectations of Hermitian Pauli products. For $D=3$ pair $W_{ab}=X^a Z^b$ with $\overline{W}_{ab}$,
where $X$ is the cyclic shift and $Z$ the diagonal clock. Their bond
contraction gives the same delta by Hilbert--Schmidt orthogonality.
Thus the connected expansion above applies in both bases. In
$|T_K|^2$, taking adjoints in the conjugate replica pair negates its
Weyl labels up to phases. At the opposite end of an edge complex
conjugation acts by the same invertible coordinate map on all four
labels, so a cycle trace requires their sum on that cycle to vanish
at each incident edge.

In each replica pair the nonzero bonds connect and span $K$. Write $F$
for their union over both pairs, $n=|K|$ and $b=|\partial K|$.
At an ordinary site the coefficients are $\langle u,(I_p\otimes P)u\rangle$
for virtual products $P$ and a Haar unit vector in dimension $N=pD^4$.
Omit identity coefficients, which equal one. The other $k$ products
are traceless, so in the Haar moment the permutation $x$ moves
all $k$ labels and fixes the omitted ones. Each pair contributes at
least one moved label, giving a set $\mathcal S$ of $24-2-2+1=21$ spins.
For transposition length $|x|$, each nonzero cycle trace has modulus
$N$, so the moment denominator $(N)_k$ gives the site bound
\[
 W_x(N)=N^{-|x|}\prod_{i=0}^{k-1}(1+i/N)^{-1}.
\]
The holes constrain which label in each pair may be nonzero; expanding
their antisymmetrizations and relaxing this constraint costs only a
constant.

On an edge with spins $x,y$, join the cycles containing the same replica
label in the two permutations. The resulting bipartite graph has four
edges and $o(x,y)$ components, the joint orbits. Negating the equations
on the $y$ side gives its oriented incidence matrix over $\mathbb F_D$.
On each component the rows sum to zero and the columns of a spanning
tree are independent. Thus the flows in each coordinate have dimension
$r_{xy}=|x|+|y|-4+o(x,y)\le\min(|x|,|y|)$, the last bound following
from the equations at either endpoint alone. Counting both coordinates
gives $D^{2r_{xy}}-1$ assignments on an occupied edge. Dropping phases
and summing the independent site moments therefore bounds $\E|T_K|^2$
by the sum over connected spanning $F\subseteq E(K)$ and spins on $K$
of the site weights times these edge counts, up to the hole constant.

For $q=D^2$ set
\begin{equation}
 w_x=\sqrt{(q^{|x|}-1)/(q-1)},\qquad
 B_{xy}=(q^{r_{xy}}-1)/[(q-1)w_xw_y]\le1 .
 \label{ext:eq:weyledge}
\end{equation}
For bounds $W_x(N)\le A_x/\nu$, extract $\nu^{-n}(q-1)^{|F|}$.
Keep $B$ only on a spanning tree of $F$. A positive gauge satisfying
\[
 \sum_y B_{xy} A_y w_y^d g_y^j\le h_d g_x\eta^{j-1},
 \qquad 1\le d\le4,\quad 0\le j<d
\]
allows each nonroot site of degree $d$ in $F$ and $j$ children to be
summed from the leaves inward. The remaining exponent of $\eta$ is
minus the root's number of children, of magnitude at most four.
The finite root sum costs a constant, giving $C\prod_i h_{\deg_F i}$.

Summing $(q-1)^{|F|}$ over bond sets amounts to an independent bond
law of density $u=1-1/q$ times $q^{|E(K)|}$. Drop connectedness with
$h_0=0$. Each independent edge enters two vertex factors, so successive
Cauchy--Schwarz bounds their product expectation by the product of
their $L^2$ norms. Since $2|E(K)|=4n-b$, this yields
\begin{equation}
 \begin{aligned}
 (\E|T_K|^2)^{1/2}&\le C(D^4/\nu)^{n/2}D^{-b/2}
                         \prod_{i\in K} a_{\deg_K i},\\
 a_d^4&=\sum_{j=1}^d \binom{d}{j}u^j(1-u)^{d-j}h_j^2 .
 \end{aligned}
 \label{ext:eq:weylbondsum}
\end{equation}

\begin{proof}[Proof of Proposition~\ref{ext:prop:weylten} for $p\ge10$]
Use~\eqref{ext:eq:weylbondsum} with $D=2$, $\nu=16p$,
$A_x=160^{1-|x|}$ and $u=3/4$. Using the rational gauge in
\path{weyl_ten_data.py}, the companion script
\path{weyl_ten_check.py} verifies all $21$ rows with
$(h_1,h_2,h_3,h_4)=(1.0247,1.0706,1.1679,1.5495)$.

\emph{Deleting just the vertices of $K$.}
Use the one-received-direction cost above at $s=1$, $q=4$. For
$J=1.079$ the exact checker verifies
$a_d\max_o c_{d,o}/J^{2-o}\le t_d$, with
\[
 10^5(t_1,t_2,t_3,t_4)=(110966,111802,112579,119474).
\]
The unconditioned spin second moment is valid conditional on the
exterior since $T_K$ uses only the independent tensors in $K$.
Cauchy--Schwarz on the activity and then on the two ratios, with
the inactive opposite hole as the root in each, bounds the size
contribution by the rooted sum of
\[
 C H^{n/L}\,10^{-n/2}(J/2)^{b/2}\prod_{i\in K}t_{\deg_K i}.
\]
To sum this charge take the geometric interpolation of the area
count $(4.526)^n$ with weight $.291$ and a $2\times2$ tile law with
weight $.709$. The six orbit masses before normalization are
$(20550,18469,36260,5289,13583,5849)$, in the lexicographic order of
least dihedral representatives. The translation, Euler and exterior-edge
constraints and the torus tiling losses are as in
Section~\ref{ext:sec:physicaldimers}. The checker verifies all $261$
admissible windows using rational log enclosures. It gives a per-site
factor at most $.99$ after the $25n$-window allowance and before
$H^{n/L}$. Sum over $n\ge d(v,w)+1$ and treat bounded tori as in that
section. The pure-cavity bound on inverse moments and the log
moments are uniform in $p\ge10$, so the same argument converting the
first moment to a mean log bound gives every stated rate.
\end{proof}
\begin{proposition}[Six physical dimensions at bond dimension three]
\label{ext:prop:weylqutrit}
On the original i.i.d.\ Gaussian square torus with $L\ge3$, $D=3$ and
$p\ge6$, every $.979<\rho<1$ admits $C_\rho<\infty$ such that
\[
 \E|Q_U(v,w)-1|+\E|\log Q_U(v,w)|
 \le C_\rho\rho^{d(v,w)}
\]
uniformly in $p,L,U$ and distinct holes. Thus the deterministic relative
norm algorithm applies at all fixed $D\ge3,p\ge6$, using
Proposition~\ref{ext:prop:physicaldimers} for $D\ge4$.

At $D=3,p\ge6$, for measured sites at pairwise distance at least
$4100$, the algorithms of Theorem~\ref{ext:thm:sparsenormcascade}
relatively estimate any prescribed outcome and sample the true joint
Born law with the guarantees stated there. Prescribed projections at
the holes are allowed. For an outcome-dependent protocol
with preselected rules, Corollary~\ref{ext:cor:adaptivebornprotocol}
holds on a fixed allowed set at this spacing, or with separation
$5000$ on each path without a fixed allowed set.
\end{proposition}
\subsection{Connected Weyl labels at bond dimension three}
\label{ext:sec:weylqutrit}
\begin{proof}[Proof of Proposition~\ref{ext:prop:weylqutrit}]
For $D=3$ use the conjugate Weyl pairing and signed edge equations of
Section~\ref{ext:sec:weylten}. At $N=81p\ge486$ the full site weight
$W_x(N)$ decreases since its logarithmic derivative with respect to $\log N$
is at most $-|x|+6/486<0$. In~\eqref{ext:eq:weylbondsum} take
$\nu=486$, $A_x=486 W_x(486)$ and $u=8/9$. The rational gauge in
\path{weyl_qutrit_data.py} gives
$10^5(h_1,h_2,h_3,h_4)=(93984,102536,115046,139144)$.
For the connected support $S$ this bounds $(\E|T_S|^2)^{1/2}$ by
$C6^{-n/2}3^{-b/2}\prod_{v\in S}a_{\deg_S(v)}$, with $n=|S|$ and
$b=|\partial S|$.

\emph{Ordinary inverse moments.}
Use the absent opposite hole as root of the connected order on the
planar lift of $S$. Sites previously inactive can be filled by
conditional Jensen with independent mean-identity ordinary tensors
while keeping the root inactive. A nonroot site with $i=1$ or $2$
previous neighbors has fourth inverse moment at most
$C_4(p3^i)/C_4(81p)$, where
$C_4(j)=\prod_{a=1}^4(1-a/j)^{-1}$. This follows from the Gaussian
one-site comparison with the closed legs, dividing out the
independent unmeasured radial moment. Each factor of this ratio
decreases with $p$; use $c_1=C_4(18)/C_4(486)$ and
$c_2=C_4(54)/C_4(486)$. There are $b/2+O(1+n/L)$ sites with one
predecessor, the others having two. Cauchy--Schwarz first on the
activity and then on the two ratios adds at most
$C H^{n/L}c_2^{n/2}(c_1/c_2)^{b/4}$.

For the size sum take the $2\times2$ tile law with the six orbit
masses proportional to $(20321,18185,36297,5278,12710,7209)$.
Use the Euler constraint and translated strip potentials of
Section~\ref{fd:sec:sixfull}, the exterior-edge bound~\eqref{fd:eq:seven-dilation},
and the perimeter bound $b\le2n+2$ of Section~\ref{fd:sec:toruscontours}. The rational checker \path{weyl_qutrit_check.py} verifies
the tree rows and all $261$ admissible ternary window orbits; the
base $.979$ already includes the $25n$-window allowance.
The torus closure, finite-size treatment, and uniform log-moment
conversion are those of Proposition~\ref{ext:prop:weylten}.

\emph{Sparse measured sites.}
Use a common unmeasured radius for all outcomes. The four-factor
marked weight of Section~\ref{ext:sec:sparsenormcascade} is at most
$81^{-|x|}$, so relative to $W_x(486)$ its multiplier is at most
$M=6^3\prod_{i=0}^3(1+i/486)$. Outside the ball one replica has only
zero labels and at the test root the all-zero coefficient cancels.
For the prescribed and true-history determinants,
\eqref{ext:eq:angularstar} thus costs at most
$81^8 C_4(6)^2\sqrt{C_4(81)M}<2^{62}$ per mark.
The spacing bound $I\le1+2(n-1)/r$ and $.979^{4100}2^{124}<1$
give the prescribed and fixed-set sampling claims. For a causal
protocol without a fixed allowed set use the fixed-region grouping
of Corollary~\ref{ext:cor:adaptivebornprotocol}. Its criterion here is
$.979^{5000}\,3(5000)^2 2^{124}<1$. Both comparisons are verified by
\path{weyl_qutrit_check.py}.
\end{proof}
\subsection{Qutrit leaf constraints and Wishart overlap moments}
\label{ext:sec:weylqutritfive}
\begin{proposition}[Five physical dimensions at bond dimension three]
\label{ext:prop:weylqutritfive}
On the original i.i.d.\ Gaussian square torus with $L\ge3$, $D=3$ and
$p\ge5$, every $.9994<\rho<1$ admits $C_\rho<\infty$ such that
\[
 \E|Q_U(v,w)-1|+\E|\log Q_U(v,w)|
 \le C_\rho\rho^{d(v,w)}
\]
uniformly in $p,L,U$ and the distinct holes. The deterministic
relative norm algorithm therefore applies for all fixed $D\ge3,p\ge5$.
At $D=3,p\ge5$ and spacing $250000$, the algorithms of
Theorem~\ref{ext:thm:sparsenormcascade} relatively estimate every
prescribed outcome, including projections at the holes, and sample the
true joint Born law with the guarantees stated there. For preselected
causal rules the same spacing suffices on a fixed allowed set, and
spacing $300000$ suffices on every possible path as in
Corollary~\ref{ext:cor:adaptivebornprotocol}.
\end{proposition}
\begin{proof}[Proof of Proposition~\ref{ext:prop:weylqutritfive}]
It suffices to treat $p=5$ by Proposition~\ref{ext:prop:weylqutrit};
for $D\ge4$ use Proposition~\ref{ext:prop:physicaldimers}.
We sharpen the numerator at degree-one vertices and retain incoming
Wishart directions in the denominator.

\emph{Leaf labels.} Write $F$ for the union of occupied replica
edges before taking a spanning tree. If an ordinary vertex $y$
has degree one in $F$, each replica moved by its site permutation
must carry a nonzero label on this unique edge. Indeed absent
replicas were removed before the ordinary Haar expansion.
On the edge from its parent $x$ replace $9^{r_{xy}}-1$ by the
number of flows whose values on all moved coordinates of $y$ are
nonzero. For a subset $J$ of these coordinates let $r_{xy}(J)$ be
the cycle rank of the incidence graph with the replica edges $J$
removed. Inclusion--exclusion gives the improved count
\[
 \sum_{J\subseteq\operatorname{supp}(y)}(-1)^{|J|}9^{r_{xy}(J)} .
\]
If the connected support has at least three vertices, two leaves
cannot share their edge. Root
the tree at a nonleaf. The two-vertex case costs an absolute constant.
Use the improved count in the $d=1$ tree row with the denominator
$8w_xw_y$ of~\eqref{ext:eq:weyledge} at $D=3$. At $N=405$
the rational gauge in \path{weyl_qutrit_five_data.py} gives
\[
 10^7(h_1,h_2,h_3,h_4)=(9036345,10284810,11891653,15990577).
\]
The original count at an exceptional leaf satisfies the same row with
$2h_1$. Thus the holes cost at most a constant and a measured site
costs at most one additional factor two before taking the square
root. The tree and independent-edge inequalities give the numerator
$C5^{-n/2}3^{-b/2}\prod_{v\in S}a_{\deg_S(v)}$ with these $h_d$.

\emph{Diagonal deletion.} Pad the absent hole and any previously
inactive sites by ordinary independent tensors in the denominator,
using conditional Jensen as in Section~\ref{ext:sec:weylten}. Take
the diagonal sweep with one common priority and choose the two priorities
and the orientations uniformly. Conditional on the geometry each site
has $o\in\{0,1,2\}$ outgoing neighbors and $h\in\{0,1,2\}$
received mixed directions. Here $p=5>4$, including at a sink. Taking $k=5\cdot3^o$ in~\eqref{ext:eq:weyldirections} gives
\[
 R_h(k)=\frac{C_4(3^h k)}{C_4(405)}
             \prod_{i=0}^{h-1}B(5,3^ik),\qquad
 B(5,b)=\E(3\Tr\rho_5\rho_b)^{-4}.
\]
Here the overlap uses independent normalized $3\times 5$ and
$3\times b$ Wishart directions.

\emph{Rational overlap bounds.} For $b=5,15,45,135$ respectively we use
\[
 B(5,b)<1.44352,\quad1.121660,\quad1.038159,\quad1.012469.
\]
Here is a finite verification including the small-overlap tail.
Let $X=3\sum_i\lambda_i U_i$, where $\lambda$ is the spectrum of
$\rho_5$ and $U$ is independent Dirichlet$(b,b,b)$. The unordered
fixed-trace Wishart density on its simplex is proportional to
$\prod_i\lambda_i^2\prod_{i<j}(\lambda_i-\lambda_j)^2$:
diagonalizing the Gram matrix gives the squared Vandermonde and
separating the trace removes its exponential. Expanding the two
Vandermonde determinants gives terms indexed by permutations
$\sigma,\tau$ of $0,1,2$, with Dirichlet parameters
$\alpha_i=3+\sigma_i+\tau_i$ and sign
$\operatorname{sgn}(\sigma\tau)$. For each term and each $m$, the
coefficient of $z^m$ in
\[
 \prod_{i=1}^3\sum_{j=0}^{m}(\alpha_i+j-1)!\binom{b+j-1}{j}z^j
\]
is obtained by multiplying the three finite polynomials. Let $c_m$ be
the signed sum of these coefficients. The two simplex integrals give
$\E(2X/3)^m=2^m m!c_m/[c_0(15)_m(3b)_m]$, where the subscripts denote
rising factorials.

For $b>8$, convexity on the first spectrum gives
$\E X^{-8}\le3^{-8}\prod_{i=1}^8(3b-i)/(b-i)$.
For $b=5$, order $\lambda_1\ge\lambda_2\ge\lambda_3$.
Then $X\ge U_1$ and $X\ge3\lambda_2(U_1+U_2)$.
The ordered density has normalizing factor
$K=6\,14!/[\prod_{j=0}^2(4-j)!(3-j)!]$, also obtained from the same
simplex integral. Discarding the factors from $\lambda_1$ in the
density bounds $\Pr(\lambda_2<u)$ by
$K\int_0^u\int_0^v v^2s^2(v-s)^2\,ds\,dv=Ku^8/240$.
Integrating this bound capped at one gives
$\E\lambda_2^{-4}\le2\sqrt{K/240}$. As $V=U_1/(U_1+U_2)$ and
$W=U_1+U_2$ are independent Beta$(5,5)$ and Beta$(10,5)$ variables,
\[
 \E X^{-8}\le3^{-4}\E\lambda_2^{-4}\E V^{-4}\E W^{-8}.
\]
These beta moments are rational.

Set $y=1-2X/3$. The finite expansion of $X^{-4}$ is
$(2/3)^4\sum_{j<m}\binom{j+3}{3}y^j$ plus the remainder
$y^m\sum_{a=0}^3\binom{m-1+a}{a}(2/3)^a X^{a-4}$.
Exact moments give its polynomial expectation.
Bound the remainder in absolute mean by Cauchy--Schwarz,
using $(\E y^{2m})^{1/2}$ and
$(\E X^{-8})^{(4-a)/8}$. The four truncation orders are
$150,64,32,32$. All operations, including the outward square-root
rounding, are verified in \path{weyl_qutrit_five_angle.py}.

\emph{Size sum and marks.} In each oriented $3\times3$ ternary
window charge $\frac12\log R_h(5\cdot3^o)$, averaging over the two
common priorities. Each eligible west or north donor is certain
when its other destination is absent and otherwise flexible. With
two flexible donors exactly one reaches the center; with one, the
two priorities split equally. The two seam cuts change charges only
within a constant distance of $O(n/L)$ broken induced bonds.
The $3\times3$ binary tile law and translation potentials in
\path{weyl_qutrit_five_data.py} satisfy all $261$ local inequalities
with the Euler, exterior-edge and perimeter constraints of
Section~\ref{fd:sec:sixfull}. The executable
\path{weyl_qutrit_five_check.py} verifies them, including the $25n$
window allowance, at base $.9994$. Summing the size contributions
$C H^{n/L}(.9994)^n$ and applying the same finite-size and
logarithmic conversion gives the stated rates.

For each projected site use~\eqref{ext:eq:angularstar} followed by
the ordinary padded sweep. Its full Haar factor relative to the base spin
is at most $M=5^3\prod_{i=0}^3(1+i/405)$; the factor two above allows
an unrestricted leaf at the mark. Including both numerator enlargements
and the inverse moments gives at most
$81^8C_4(5)^2\sqrt{2C_4(81) M}<2^{75}$ per marked site.
The fixed-set and pathwise counts of Section~\ref{ext:sec:weylqutrit}
are absorbed by $(.9994)^{250000}2^{150}<1$ and
$(.9994)^{300000}\,3(300000)^2 2^{150}<1$, respectively.
\end{proof}
\paragraph{The remaining physical dimension nine.}
We prove the $D=2$, $p=9$ part of Proposition~\ref{ext:prop:weylten} for every $.998<\rho<1$. Retain the normalized spherical moment
at a site with spin $x$. If $k(x)$ of its four labels move, its
spanning-tree weight, after extracting $(16p)^{-1}$, is
\[
 A_x=144^{1-|x|}\prod_{j=0}^{k(x)-1}\frac{144}{144+j}.
\]
Indeed, the included Pauli products are traceless, so the included
labels are precisely the support of the extended derangement. The
same $21$-state tree inequality of Section~\ref{ext:sec:weylten}
holds with this $A_x$ and
$10^5(h_1,h_2,h_3,h_4)=(102559,107051,117339,160138)$.

Set $T=25/16$. Every connected spanning bond set $F$ has at least
$n-1$ bonds. Before dropping connectedness multiply the Bernoulli
integrand by $T^{|F|-n+1}\ge1$. Since
$2|F|=\sum_{x\in K}\deg_F(x)$, the product-measure Cauchy--Schwarz
step gives
\[
 (\E T_K^2)^{1/2}\le C(9T)^{-n/2}2^{-b/2}
       \prod_{x\in K} a_{\deg_K(x)},\qquad
 a_d^4=\sum_{j=1}^d\binom dj(3/4)^j(1/4)^{d-j}T^j h_j^2 .
\]
The initial constant absorbs $T^{1/2}$. The conditional denominator
bound is the diagonal-sweep tariff with a common priority direction
from the same section. It depends only on the nine sites in the
window around each occupied vertex, up to the usual $H^{n/L}$ cut
factor. In particular it allows vertices with no future neighbor
because $p=9>4$.

Interpolate the area count and the $2\times2$, $2\times3$ tile
laws of Section~\ref{fd:sec:sixfull} with respective weights
$.11444,.70910,.17646$. The rational gauge, tile masses, geometric
multipliers and translation potential are in
\path{edge_connected_tiles_data.py}. The companion
\path{edge_connected_tiles_check.py} checks the tree inequalities and
all $261$ nonempty window orbits. The local logarithmic allowance
$10^{-6}$ occurs on at most $25n$ windows; the certificate has already
deducted this amount in its $.998$ per-site bound. Summation over
sizes, the bounded side lengths, and the mean log estimate now follow
as in Proposition~\ref{ext:prop:weylten}. Together with its $p\ge10$
estimate this covers all $p\ge9$.

\subsection{Other graphs}
For a finite loopless graph $G=(V,\mathcal E)$, each normalized virtual
edge contributes $D^{-1}$ in $F$ and in a polymer activity $Y_B$, and
$D^{-2}$ in the doubled activity $T(\Gamma)$. In particular
$F=Z/(p^{|V|}D^{|\mathcal E|})$. With these normalizations the support
identity and fractional-moment bound (Propositions~\ref{fd:prop:identity}
and~\ref{fd:prop:fm}) hold verbatim. In the tree estimate of
Lemma~\ref{fd:lem:A}, every edge outside the tree, including any
parallel edge, contributes a factor at most one. In
Lemma~\ref{fd:lem:bfs}, the maximally mixed leg comes from a single edge
to an inactive neighbor. The percolation identity of
Lemma~\ref{lem:count}(2) holds on every finite graph, and
$|\partial\hat\Gamma|\ge|\partial_V\hat\Gamma|$ because each outer
boundary vertex has a boundary edge of its own. In particular, the $21$
states and the constant $K_D$ of Lemma~\ref{fd:lem:A} are defined per
tree edge and do not depend on vertex degrees, while the cavity constants
$C_{q,D}$ require only one inactive neighbor. This gives the
degree-independent support estimate in Theorem~\ref{fd:thm:main}.

The algorithm requires two further properties of $G$: few sites at each
distance, so that the telescoping sum in
Proposition~\ref{fd:prop:reduction} converges, and balls that can be
contracted cheaply. Write $S_d(v)=\{u:d(u,v)=d\}$, and let $w(\ell)$ be
the largest treewidth of an induced ball $G[B_\ell(v)]$.

\begin{corollary}
\label{ext:cor:graph}
Let $G$ be a finite loopless graph of maximum degree $\Delta$ and polynomial growth,
$|S_d(v)|\le c_G(1+d)^\kappa$ for all $v$ and $d$. Suppose $p,D\ge2$ and
$\E|\log Q_U(v,w)|\le C_0\vartheta^{d(v,w)}$ uniformly in
$N,U,v,w$, for some $C_0<\infty$ and $0<\vartheta<1$.
Then an algorithm outputs
$\widehat Z=p^ND^{|\mathcal E|}\exp\sum_i\log R_i^{(\ell)}$ with
$\Prob\{|\log\widehat Z-\log Z|>\epsilon\}\le\eta$ in
$N\,(N/(\epsilon\eta))^{O(1)}D^{O(\Delta w(\ell))}$ operations, where
$\ell=O\bigl(\log(N/(\epsilon\eta))/\log(1/\vartheta)\bigr)$ and the
implied constants depend on $c_G$, $\kappa$, $p$, $D$, $C_0$ and $\vartheta$.
If every induced ball is planar, then $w(\ell)\le3\ell+1$ and the cost is
$N(N/(\epsilon\eta))^{O(\Delta\log D/\log(1/\vartheta))}$.
Theorem~\ref{fd:thm:main} supplies the decay hypothesis for the fully
traced ensemble at $D\ge30$ and, for regular graphs of degree at least four,
at $D\ge26$.
\end{corollary}
\begin{proof}
Repeat the proof of Proposition~\ref{fd:prop:reduction} with the given log
bound. The telescoping sum is now at most
$C_0c_G\sum_{d>\ell}(1+d)^\kappa\vartheta^d\le
C_1\ell^\kappa\vartheta^\ell$, which changes only the constants in
$\ell$. A tensor network on a graph $H$ of maximum degree $\Delta$ can
be contracted in $|V(H)|\,D^{O(\Delta\,\mathrm{tw}(H))}$ operations,
because the treewidth of its line graph is at most
$\Delta(\mathrm{tw}(H)+1)$~\cite{sm:markovshi}. A tree decomposition of
width $O(w(\ell))$ can be found in
$2^{O(w(\ell))}|B_\ell|^2$ operations~\cite{sm:rs13,sm:cygan}. Finally, a
planar graph of radius $\ell$ has treewidth at most $3\ell+1$~\cite{sm:rs3},
and the induced ball $G[B_\ell(v)]$ has radius at most $\ell$ from $v$,
since shortest paths from $v$ remain inside the ball.
\end{proof}

On a two-dimensional periodic lattice---such as the triangular, honeycomb,
or kagome lattice on a torus of linear size $L$---balls of radius below a
constant multiple of $L$ are planar, while larger balls are subgraphs of
the torus and have treewidth $O(L)$. Hence $w(\ell)=O(\ell)$, and the
algorithm runs in polynomial time whenever the log-decay
hypothesis holds. At $p\ge2$ the theorem gives $D\ge30$ on the honeycomb
lattice and $D\ge26$ on the triangular and kagome lattices. On the $d$-dimensional torus,
$w(\ell)=O(\ell^{d-1})$ and the corollary gives quasi-polynomial time
$N\exp\bigl(O(\log^{d-1}(N/(\epsilon\eta)))\bigr)$, with a constant
depending on $D$.

The logarithmic-$D$ theorem (Theorem~\ref{ld:thm:polylog}) also relies on
the torus via Lemma~\ref{lem:count}(1) and~(3): the count of connected
sets, the bound $|\partial C|\ge4$, and the isoperimetric inequality
behind the strip contraction. Bounded-degree analogues exist, but we do
not pursue them.

\subsection{Local observables}
We use the notation $X$, $\phi_x$, $P$, and $\langle P\rangle$ from
Section~\ref{ext:sec:obs}. Contracting $\phi_x$ into the physical index
gives $b_x=\sum_a\overline{\phi_x(a)}\,a_{x,a}$. By unitary invariance,
$b_x$ has i.i.d.\ $\CN(0,1)$ entries and is independent of all other tensors.
Hence $\langle\psi|P|\psi\rangle=Z^X$ is the norm of an i.i.d.\ Gaussian PEPS
with physical dimension one on $X$ and $p$ elsewhere, and
\[
 \langle P\rangle=\frac{Z^X}{Z}=p^{-|X|}\,\frac{F^X}{F},\qquad
 F^X=\frac{Z^X}{p^{N-|X|}D^{2N}}=\frac{Z^X}{\E Z^X}.
\]
For $x\in X$ the site operator in $F^X(U)$ is $E_x=b_xb_x^\dagger$,
and $n_x=E_x-I$.

\begin{proposition}[Product-projector observables; proved]
\label{ext:prop:obs}
Let $G$ be the square torus, $p\ge2$ and $D\ge4$, and let $s\in(0,1)$ satisfy
$x_s(p)+\theta(p)<1$ (at $p=2$, any $D\ge31$ suffices). For every
$X\subseteq V$ and every choice of unit vectors $\phi_x$, a deterministic
algorithm takes $\epsilon,\eta\in(0,1)$ and outputs $\widehat P$ satisfying
$\Prob\{|\log\widehat P-\log\langle P\rangle|>\epsilon\}\le\eta$ in
$N\,(N/(\epsilon\eta))^{c_D}D^{O(|X|)}$ arithmetic operations, times an
$(N,\epsilon,\eta)$-independent factor $\gamma^{O(c_D|X|)}$. Here
$c_D=c_{D,p}$ is the torus contraction exponent obtained with the
weights in~\eqref{fd:eq:unconditioned-graph}, and $\gamma$ is
the defect multiplier in this subsection (at $p=2$ and $s=0.999$, $\gamma<1.63$ for
$31\le D\le10^4$, and $\gamma\to2^{s/2}$ as $D\to\infty$).
\end{proposition}
\begin{proof}[Proof of Proposition~\ref{ext:prop:obs}]
\emph{Cross-ratios with defects.} Consider the network of $F^X$, and let
$v,w\notin X$. We claim that
\begin{equation}
 \E|Q_U(v,w)-1|^s\le A\gamma^{|X|}\Bigl(\frac{x_s}{x'}\Bigr)^{d(v,w)}
 \label{ext:eq:defect}
\end{equation}
for all $U\subseteq V\setminus\{v,w\}$ and $x_s<x'\le1-\theta$, with $x_s=x_s(p)$ and
$\theta=\theta(p)$ from~\eqref{fd:eq:unconditioned-graph},
$\gamma=\max\{x_s^{(1)}/x_s,\ \theta^{(1)}/\theta,\ 1\}$ and
\[
 x_s^{(1)}=(K_D^{(1)})^{s/2}C_{q,D}(1)^{1/p'},\qquad
 \theta^{(1)}=C_{q,D}(1)^{1/p'}D^{-s/2},
\]
\[
 K_D^{(1)}=\max_t\sum_uD^{-|t^{-1}u|}\le1+\frac{20}D .
\]
Here $t$ and $u$ range over the $21$ states of Lemma~\ref{fd:lem:A}, and
$C_{q,D}(1)=D^q\Gamma(D-q)/\Gamma(D)$ is finite because $q<4\le D$.
The crude bound $1+20/D$ simply counts the $20$ states $u\ne t$.
Enumerating the five distinct messages, as for $K_D$, gives the exact
value $K_D^{(1)}=1+6/D+10/D^2+4/D^3$ ($1.204$ at $D=31$, versus $1.645$).
Both $\gamma<1.63$ in the statement and the separations in
Proposition~\ref{ext:prop:sparse} use this exact value; the crude bound
would give $\gamma\approx1.90$ at $D=31$.

Propositions~\ref{fd:prop:identity} and~\ref{fd:prop:fm} hold verbatim,
and because $v,w\notin X$, the hole ratios $R_v,R_w$ are integrated with
the $p\ge2$ bound. At a defect $x\in X$, the replica site factor of
Lemma~\ref{fd:lem:A} is $1^{\cyc(\tau)-m}=1$; with reference factor
$D^{-\out(x)}$, the message from $x$ is at most $K_D^{(1)}$. In
Lemma~\ref{fd:lem:bfs}, a defect has $R_x=\sum_i\lambda_i|g_i|^2$, so its
inverse moment is at most $\E\bar G_D^{-q}=C_{q,D}(1)$. In the unconditioned
estimate of Section~\ref{fd:sec:main}, the contribution of $\Gamma$ is therefore at
most $2^{s/2}x_s^{|\Gamma|}\theta^\beta$ multiplied by $x_s^{(1)}/x_s$
for each defect in $\Gamma$ and $\theta^{(1)}/\theta$ for each defect
among the removed boundary sites. This proves~\eqref{ext:eq:defect}, and
the bound on $\E|\log Q|$ follows as before with $A\gamma^{|X|}$ in place
of $A$.

\emph{Algorithm.} Order the sites with $X=\{x_1,\dots,x_k\}$ first and
write $\log F^X=\sum_i\log R_i$. For $i\le k$, the ratio $R_i$ involves
only active sites in $X$ and is computed exactly in $D^{O(|X|)}$
operations. For $i>k$, let $R_i^{(\ell)}$ be the ratio with active set
$(U_i\cap B_\ell(v_i))\cup X$; its contraction involves only the active
sites of $B_\ell(v_i)\cup X$ and costs $D^{O(\ell+|X|)}$. The telescoping
of Proposition~\ref{fd:prop:reduction} restores the sites of
$U_i\setminus(B_\ell(v_i)\cup X)$. None of these is a defect,
so~\eqref{ext:eq:defect} applies to every cross-ratio. This approximates
$\log F^X$ to within $\epsilon/2$ with probability at least $1-\eta/2$,
and the same argument with $X=\varnothing$ estimates $\log F$. Output
$\widehat P=p^{-|X|}\widehat F^X/\widehat F$.
\end{proof}

\begin{corollary}
\label{ext:cor:obs}
Under the assumptions of Proposition~\ref{ext:prop:obs}, for every
operator $O$ acting on $X$, an algorithm outputs $\widehat O$ with
$\Prob\{|\widehat O-\langle O\rangle|>\epsilon(4p^2)^{|X|}\|O\|\}\le\eta$,
at a cost equal to $p^{2|X|}$ times that of Proposition~\ref{ext:prop:obs}
with $\epsilon$ and $\eta$ replaced by $\epsilon/2$ and $\eta p^{-2|X|}$.
\end{corollary}
\begin{proof}
Let $P_i=|e_i\rangle\langle e_i|$, and let $P_{ij}^{+}$ and
$P_{ij}^{+\mathrm i}$ project onto $(e_i+e_j)/\sqrt2$ and
$(e_i+\mathrm ie_j)/\sqrt2$. Then for $i<j$,
$|e_i\rangle\langle e_j|=\tfrac12\bigl[(2P_{ij}^+-P_i-P_j)+\mathrm i(2P_{ij}^{+\mathrm i}-P_i-P_j)\bigr]$
and
$|e_j\rangle\langle e_i|=\tfrac12\bigl[(2P_{ij}^+-P_i-P_j)-\mathrm i(2P_{ij}^{+\mathrm i}-P_i-P_j)\bigr]$,
using $p^2$ projectors per site with coefficients of absolute sum $4$.
Expanding $O$ in products of matrix units yields $p^{2|X|}$ coefficients
of modulus at most $\|O\|$, and each matrix unit expands with coefficient
absolute sum at most $4$ per site. Thus $O=\sum_kc_kP^{(k)}$ for at most
$p^{2|X|}$ distinct product projectors $P^{(k)}$, with
$\sum_k|c_k|\le(4p^2)^{|X|}\|O\|$. Estimate each $\langle P^{(k)}\rangle$
via Proposition~\ref{ext:prop:obs} to logarithmic accuracy $\epsilon/2$
with failure probability $\eta p^{-2|X|}$. Then
$|\widehat P^{(k)}-\langle P^{(k)}\rangle|\le(e^{\epsilon/2}-1)\langle P^{(k)}\rangle\le\epsilon$,
and the claim follows from $\sum_k|c_k|\le(4p^2)^{|X|}\|O\|$.
\end{proof}

\subsection{Sparse defects and sublattice marginals}
\label{ext:sec:sparse}

Proposition~\ref{ext:prop:obs} pays a factor of $\gamma$ for every defect.
When the defects are well separated, a connected set meets only a few of
them, so this cost can be amortized over the sites of the set. Call $X$
\emph{$r$-separated} if $d(x,x')\ge r$ for all distinct $x,x'\in X$.

\begin{lemma}
\label{ext:lem:steiner}
If $X$ is $r$-separated and $S$ is connected, then
$|S\cap X|\le1+2|S|/r$.
\end{lemma}
\begin{proof}
Let $k=|S\cap X|\ge2$. A closed walk around a spanning tree of $S$ has
length $2(|S|-1)$ and visits every vertex of $S$. Between consecutive
first visits to vertices of $S\cap X$, and from the last back to the
first, the walk takes at least $r$ steps, so $kr\le2(|S|-1)$.
\end{proof}

\begin{proposition}
\label{ext:prop:sparse}
In the setting of Proposition~\ref{ext:prop:obs}, let $X$ be
$r$-separated with $r\ge2$, and suppose that
$\gamma^{2/r}(x_s+\theta)<1$. Then~\eqref{ext:eq:defect} holds with
$A\gamma^{|X|}$ replaced by $A\gamma^{1+4/r}$, with $x_s$ replaced by
$\gamma^{2/r}x_s$, and for every $x'$ with
$\gamma^{2/r}x_s<x'\le1-\gamma^{2/r}\theta$. The algorithm of
Proposition~\ref{ext:prop:obs} then runs in
$N\,(N/(\epsilon\eta))^{c}$ operations, with $c$ and the prefactor
independent of $|X|$. For $p=2$, a numerical search finds admissible
separations $r=205$ (with $s$ close to $1$), $17$, $10$, $5$, and $3$ at
$D=31$, $40$, $50$, $100$, and $1000$
(\path{sparse_defects.py}); global minimality over
$s\in(0,1)$ is not certified.
\end{proposition}
\begin{proof}
In the proof of~\eqref{ext:eq:defect}, only defects in $N[\hat\Gamma]$
contribute a factor, at most $\gamma$ each. Since $N[\hat\Gamma]$ is
connected and has $|\Gamma|+2+\beta$ sites, Lemma~\ref{ext:lem:steiner}
implies that it contains at most $1+2(|\Gamma|+\beta+2)/r$ defects. The
contribution of $\Gamma$ is therefore at most
$2^{s/2}\gamma^{1+4/r}(\gamma^{2/r}x_s)^{|\Gamma|}(\gamma^{2/r}\theta)^\beta$,
and the percolation argument applies for
$\gamma^{2/r}x_s<x'\le1-\gamma^{2/r}\theta$. It yields the prefactor
$C_{sp'}^{2/p'}2^{s/2}\gamma^{1+4/r}(\gamma^{2/r}x_s)^{-1}
=A\gamma^{1+2/r}\le A\gamma^{1+4/r}$, since $\gamma\ge1$.

For the algorithm, the defects are pairwise nonadjacent, so for $i\le k$
the ratio $R_i=R(x_i|\varnothing)$ is a single-site quantity. For $i>k$,
any defect at distance greater than $\ell+1$ from $v_i$ is an isolated
active site of $(U_i\cap B_\ell(v_i))\cup X$ and cancels in
$R_i^{(\ell)}$. Hence $R_i^{(\ell)}$ depends only on the active sites in
$B_{\ell+1}(v_i)$ and costs $D^{O(\ell)}$.
\end{proof}

For instance, when $r$ divides $L$, the $N/r^2$ sites of the sublattice
$(r\mathbb Z)^2$ on the torus are $r$-separated; otherwise dropping the
last row and column leaves $\lfloor L/r\rfloor^2$ sites. Whenever the
criterion of Proposition~\ref{ext:prop:sparse} holds, the algorithm
approximates the Born probability of any fixed product outcome on all of
these sites simultaneously to relative accuracy. At $p=2$ the numerical search
finds feasible parameters for $r=17$ at every integer $40\le D\le10^4$
and on a geometric grid up to $10^7$
(\path{sparse_defects.py}); because monotonicity in $D$
is not proved, these checks do not establish the criterion for all
$D\ge40$.

\begin{table}[tbp]
\caption{Fitted per-step decay factor $\vartheta$ in $\E|\log Q_U(v,w)|\sim c\,\vartheta^d$
for $p=2$, $D=2$ on $W\times L_x$ strips (smaller $\vartheta$ means faster decay).
Defects of physical dimension one are placed at sites $(x,y)$ off the middle row
with $x\equiv0\bmod r$ (column period $r$, with two defects at $W=3$ and three
at $W=4$ per defect column), except in the last row, where $p=1$ at every site.
Each entry uses $400$ samples ($300$ for $p=1$, $W=4$)
(\texttt{decay.py} with argument $r$).}
\label{tab:numdefect}
\centering
\begin{tabular}{@{}cccc@{}}
\toprule
defects & density at $W=3$ & $W=3$ & $W=4$\\
\midrule
none & $0$ & $0.43$ & $0.41$\\
$r=4$ & $1/6$ & $0.48$ & $0.45$\\
$r=2$ & $1/3$ & $0.52$ & $0.51$\\
$r=1$ & $2/3$ & $0.67$ & $0.70$\\
all ($p=1$) & $1$ & $0.89$ & $0.90$\\
\bottomrule
\end{tabular}
\end{table}

\subsection{Sampling sparse sublattice marginals}
Proposition~\ref{ext:prop:sparse} estimates the Born probability of a
single fixed outcome. A sampler, however, queries outcomes drawn from the
instance itself, so its error must be controlled under the Born-tilted
law rather than under $\Prob$. Localizing this tilt turns the estimator
into a sequential sampler~\cite{sm:ferrisvidal} on sparse sets.

\paragraph{Setting.}
Let $X=\{x_1,\dots,x_k\}$ be $r$-separated with $r\ge2$, measured in the
computational basis. For $y\in[p]^X$, write
$P_A(y)=\langle\psi|P_y|\psi\rangle/\langle\psi|\psi\rangle$ for the
Born marginal on $X$. Given a set $Y$ of measured sites with labels
$(y_x)_{x\in Y}$ and an active set $U$, let $F^{y}(U)$ be the normalized
network in which each active $x\in Y$ carries the defect
$b_xb_x^\dagger$ (with $b_x$ the row of $A_x$ selected by $y_x$), all
other active sites carry $E_x/p$, and inactive sites carry $I$. Then
$P_A(y_{<j})=p^{-(j-1)}F^{y_{<j}}(V)/F(V)$.

\paragraph{The sampler.}
For $j=1,\dots,k$ and each $a\in[p]$, we approximate
$\log F^{y_{<j},a}(V)$ (with defects at $x_1,\dots,x_j$ and label $a$ at
$x_j$) using the algorithm of Proposition~\ref{ext:prop:sparse}: first
the defects via their exact single-site ratios, then the remaining sites
via ratios truncated to balls of radius $\ell$. Put
$\hat\pi_j(a)=\widehat F^{y_{<j},a}/\sum_{a'}\widehat F^{y_{<j},a'}$ and
draw $y_j\sim\hat\pi_j$. Since $\sum_ab_ab_a^\dagger=E_{x_j}$, the exact
conditional distribution is
$\pi_j(a)=F^{y_{<j},a}(V)/\sum_{a'}F^{y_{<j},a'}(V)$. Because measured
sites are always active, every cross-ratio in the error analysis has two
non-measured holes.

\begin{lemma}[Reduction to one outcome]
\label{ext:lem:tiltreduce}
Let $g(A,y_{<j})\ge0$ be computed equivariantly, so that permuting the
physical basis at a measured site permutes its label. Then, with
$\omega_j=F^{0_{<j}}(V)/F(V)$,
\[
 \E_A\sum_{y_{<j}}P_A(y_{<j})\,g(A,y_{<j})=\E_A\bigl[\omega_j\,g(A,0_{<j})\bigr],
 \qquad \E\,\omega_j=1 .
\]
\end{lemma}
\begin{proof}
The Gaussian law and $Z$ are invariant under permutations of the
physical basis at each measured site, and such a permutation maps
$Z^{y}$ to $Z^{\sigma y}$. Hence all $p^{j-1}$ outcomes contribute
equally, and $p^{j-1}P_A(0_{<j})=\omega_j$. Taking $g=1$ gives
$\E\omega_j=1$.
\end{proof}

Thus $\omega_j\,d\Prob$ is a probability measure, and the sampler is
controlled by mean bounds under it. A direct comparison with $\Prob$
costs a factor $p^{j-1}$. The next lemma isolates the part of
$\omega_j$ that depends on a given region.

\begin{lemma}[Localization of the tilt]
\label{ext:lem:tiltlocal}
Let $S\subseteq V$ and let $u_1,\dots,u_m$ be any ordering of the vertices of $S$. Then
\[
 \omega_j=W'_S\prod_{i=1}^m\frac{R^0_{u_i}}{R_{u_i}},\qquad
 W'_S=\frac{F^{0_{<j}}(V\setminus S)}{F(V\setminus S)},
\]
where $R^0_{u_i}$ and $R_{u_i}$ are the removal ratios of $u_i$, in the
given order, in the networks $F^{0_{<j}}$ and $F$. The factor $W'_S$
depends only on $(A_x)_{x\notin S}$, and $\E W'_S=1$.
\end{lemma}
\begin{proof}
Telescope $F^{0_{<j}}(V)/F^{0_{<j}}(V\setminus S)$ and
$F(V)/F(V\setminus S)$ along the ordering $u_1,\dots,u_m$. On
$V\setminus S$, the sites of $S$ are inactive, and each inactive site
closes its legs by a $\delta$. The network on $V\setminus S$ therefore
equals $\sum_c\|\psi_c\|^2$ over assignments $c$ of the legs at $S$---a
positive multiple of the trace of a positive operator $\rho_S$ on the
physical space of $V\setminus S$---while the defect network gives
$\Tr(P_0\rho_S)$ up to the same multiple and the factor
$p^{|X_{<j}\setminus S|}$. Applying the symmetry argument of
Lemma~\ref{ext:lem:tiltreduce} to $\rho_S$ yields $\E W'_S=1$.
\end{proof}

A measured site $y\in S$ enters through the ratio $R^0_y/R_y$ of its
defect and full insertion ratios. When its cavity has a maximally mixed
leg, every moment of $R^0_y/R_y$ needed below is $1+O(1/D)$, so measured
sites in $S$ incur no factor of $p$.

\paragraph{Constants.}
For $n\ge1$ and $t>-n$, let
$m_n(t)=\E\bar G_n^{\,t}=\Gamma(n+t)/(n^t\Gamma(n))$. For $0<s<1$,
$p'=2/(2-s)$, and $q=2sp'$, put
\[
 c=\min_{\frac1a+\frac1b+\frac1g=1}m_{pD}(-qa)^{\frac1a}m_{pD}(p'b)^{\frac1b}
 m_{pD}(-p'g)^{\frac1g},\qquad
 c'=\min_{\frac1b+\frac1g=1}m_{pD}(p'b)^{\frac1b}m_{pD}(-p'g)^{\frac1g},
\]
and let $c^{(1)}$ be the larger of the two minima obtained from $c$ by
replacing $m_{pD}$ with $m_D$ in the first factor and either keeping $m_{pD}$ or
replacing it with $m_D$ in the second. Set
\begin{gather*}
 x_s^{\mathrm B}=K_{D,p}^{s/2}p^{-s/2}c^{1/p'},\qquad
 \theta^{\mathrm B}=D^{-s/2}\max\{c,c'\}^{1/p'},\\
 \gamma^{\mathrm B}=\max\Bigl\{\frac{(K^{(1)}_D)^{s/2}(c^{(1)})^{1/p'}}{x_s^{\mathrm B}},\,
 \frac{\max\{c^{(1)},c'\}^{1/p'}}{\max\{c,c'\}^{1/p'}},\,1\Bigr\},
\end{gather*}
with $K_{D,p}$ from Section~\ref{ext:sec:physicaldimensionproof} and
$K^{(1)}_D$ from the proof of Proposition~\ref{ext:prop:obs}. The factors $c$, $c^{(1)}$ and $c'$ are
the costs of an ordinary site, a measured site, and a site outside the
active set.

\begin{proposition}[Cross-ratio decay under the Born tilt]
\label{ext:prop:tilted}
Let $G$ be a finite loopless graph, $p\ge2$, $s\in(0,1)$ and $t>1$, and let
$D$ be large enough that $c$, $c'$ and $c^{(1)}$ are finite.
Suppose that $X$ is $r$-separated and
$(\gamma^{\mathrm B})^{2/r}(x_s^{\mathrm B}+\theta^{\mathrm B})<1$, and choose $x'$ with
$(\gamma^{\mathrm B})^{2/r}x_s^{\mathrm B}<x'\le1-(\gamma^{\mathrm B})^{2/r}\theta^{\mathrm B}$. Let $Q$ be
the cross-ratio $Q_U(v,w)$ of the network with defects at
$x_1,\dots,x_j$, where $U$ contains these sites and
$v,w\notin U\cup\{x_1,\dots,x_j\}$. The holes may be later sites
$x_{j'}$, $j'>j$, which are ordinary sites of this network.
Then
\[
 \E_A\sum_{y_{<j}}P_A(y_{<j})\,|\log Q|\le C\,\vartheta^{d(v,w)},\qquad
 \vartheta=\bigl((\gamma^{\mathrm B})^{2/r}x_s^{\mathrm B}/x'\bigr)^{1-1/t},
\]
uniformly in $N$, $j$, $U$, $v$, $w$, and the label at $x_j$, with $C$
depending only on $p$, $D$, $s$, $t$, $r$, and $x'$.
\end{proposition}
\begin{proof}
By Lemma~\ref{ext:lem:tiltreduce}, the left side is
$\E[\omega_j|\log Q|]$. We first bound $\E[\omega_j|Q-1|^s]$. By
Proposition~\ref{fd:prop:identity} and subadditivity, it is at most
$\sum_\Gamma\E[\omega_j|T(\Gamma)|^s\Psi_\Gamma]$ over connecting
supports, with $\Psi_\Gamma=\bigl(F(W)^2/(F(U{+}v)F(U{+}w))\bigr)^s$ and
$W=U\setminus N[\hat\Gamma]$, all in the defect network.

\emph{Localization.} Apply Lemma~\ref{ext:lem:tiltlocal} with
$S=N[\hat\Gamma]$ and condition on $(A_x)_{x\notin S}$. Then $W'_S$ is
fixed and $\Theta=\prod_{y\in S}R^0_y/R_y$ is independent of the removal
order. H\"older's inequality with exponents $2/s$ and $p'$ over
$(A_x)_{x\in S}$ bounds the term by
$W'_S\,(\E_ST^2)^{s/2}\,\bigl(\E_S[\Psi_\Gamma^{p'}\Theta^{p'}]\bigr)^{1/p'}$.
Here $\E_ST^2=\E T^2$ because $T(\Gamma)$ depends only on
$(A_x)_{x\in\hat\Gamma}$ and $\hat\Gamma\subseteq S$; Lemma~\ref{fd:lem:A},
with the defect site weights from Proposition~\ref{ext:prop:obs} at
measured sites, bounds $\E T^2$.

\emph{Splitting the holes.} Write $\mathsf X=F(W)/F(U{+}v)$ and
$\mathsf Y=F(W)/F(U{+}w)$. By Cauchy--Schwarz,
\[
 \E_S\bigl[\Psi_\Gamma^{p'}\Theta^{p'}\bigr]
 \le\bigl(\E_S[\mathsf X^{q}\Theta^{p'}]\bigr)^{1/2}
    \bigl(\E_S[\mathsf Y^{q}\Theta^{p'}]\bigr)^{1/2}.
\]
In the first factor, $w$ is inactive. Let $\sigma_1$ be a breadth-first
ordering of $S$ from $w$ in $G[S]$. Telescope $\mathsf X$ along
$\sigma_1$ restricted to $(S\cap U)\cup\{v\}$ (which removes these sites
from $U+v$) and telescope $\Theta$ along $\sigma_1$. Integrate the
tensors of $S$ in the order $\sigma_1$, as in
Proposition~\ref{fd:prop:fm}. The tensor $A_y$ appears in its own ratios
and in those of earlier sites, whose cavities contain $y$, but not in the
ratios of later sites. Since the earlier ratios have already been
integrated with bounds uniform in their cavities, only the ratios of $y$
itself remain when its turn arrives. Every $y\ne w$ has a neighbor
preceding it in $\sigma_1$, which is inactive in all three networks at
the turn of $y$. By the argument of Lemma~\ref{fd:lem:bfs}(2), every
cavity of $y$---including those of the hole $v$---has a maximally mixed leg.
As in Lemma~\ref{fd:lem:bfs}(3), the expectation of a convex function of
each ratio (here $x^{-u}$ or $x^{u}$ with $u\ge1$) is then bounded by its
value for $\bar G_{pD}$, or $\bar G_D$ at a defect, and the three-factor
H\"older inequality yields the factors $c$, $c^{(1)}$, or $c'$. The only
cavity that may be pure is that of the first site $w$, which contributes
$\E[(R^0_w/R_w)^{p'}]\le m_p(p'b)^{1/b}m_p(-p'g)^{1/g}$ with
$1<g<p/p'$; this is finite because $p'<2\le p$. The second factor is
treated symmetrically using a breadth-first ordering $\sigma_2$ from $v$,
and the two square roots combine to give the same per-site constants.

\emph{Summation.} Each site of $\Gamma$ costs at most $x_s^{\mathrm B}$
relative to the second moment, each removed boundary site costs at most
$\theta^{\mathrm B}$, and each measured site in $S$ incurs at most an
additional factor $\gamma^{\mathrm B}$. By Lemma~\ref{ext:lem:steiner},
$S$ contains at most $1+2|S|/r$ measured sites. Integrating out the
conditioning and using $\E W'_S=1$, we bound the contribution of $\Gamma$
by
$C\,((\gamma^{\mathrm B})^{2/r}x_s^{\mathrm B})^{|\Gamma|}((\gamma^{\mathrm B})^{2/r}\theta^{\mathrm B})^{\beta}$;
the percolation argument of Theorem~\ref{fd:thm:main} then gives
$\E[\omega_j|Q-1|^s]\le C((\gamma^{\mathrm B})^{2/r}x_s^{\mathrm B}/x')^{d(v,w)}$.

\emph{Logarithm.} Under the probability measure $\omega_j\,d\Prob$, the
argument after~\eqref{fd:eq:logfromQ} applies verbatim once
$\E[\omega_j|\log Q|^t]$ is bounded. Since
$|\log Q|\le|\log R(v|U{+}w)|+|\log R(v|U)|$, it suffices to bound
$\E[\omega_j|\log R(v|U')|^t]$. Lemma~\ref{ext:lem:tiltlocal} with
$S=\{v\}$ gives $\omega_j=W'_{\{v\}}R^0_v/R_v$. Applying H\"older's
inequality over $A_v$, with exponent $g\in(1,p)$ on $R_v^{-1}$, bounds
$\E[|\log R(v|U')|^tR^0_vR_v^{-1}]$ uniformly over all cavities by a
constant depending only on $p$ and $t$.
\end{proof}

\begin{proof}[Proof of Theorem~\ref{ext:thm:sampler}]
By the chain rule for relative entropy and Pinsker's inequality,
\[
 2\,\mathrm{TV}(\mathcal S_A,P_A)^2\le\mathrm{KL}(P_A\|\mathcal S_A)
 =\sum_{j=1}^k\sum_{y_{<j}}P_A(y_{<j})\,\mathrm{KL}(\pi_j\|\hat\pi_j),
\]
and $\mathrm{KL}(\pi_j\|\hat\pi_j)\le2\max_a|\log\widehat F^{y_{<j},a}-\log
F^{y_{<j},a}|$. As in Proposition~\ref{fd:prop:reduction}, each
log-error is bounded by a sum---over the $N$ sites and the sites outside
each truncation ball---of $|\log Q|$ terms with non-measured holes in the
network with defects at $x_1,\dots,x_j$. Taking the expectation over the
instance, Proposition~\ref{ext:prop:tilted} and $|S_d(v)|\le4d$ give
\[
 \E_A\,\mathrm{KL}(P_A\|\mathcal S_A)\le8pkN\,C\sum_{d>\ell}d\,\vartheta^{d}.
\]
Choose $\ell$ so that the right side is at most $2\epsilon^2\eta$ and
apply Markov's inequality. Each of the $kp$ estimates contracts $N$
balls of radius $\ell+1$; if $\ell+1\ge L/2$, it contracts the torus
exactly instead. The exact single-site ratios of the measured sites
contribute no error.
\end{proof}

\begin{proposition}[Refinement on the square torus]
\label{ext:prop:samplingtorus}
On the $L\times L$ torus, Proposition~\ref{ext:prop:tilted} and
Theorem~\ref{ext:thm:sampler} hold with $x_s^{\mathrm B}$, $\theta^{\mathrm B}$ and
$\gamma^{\mathrm B}$ replaced by
\begin{gather*}
 x_s^{\mathrm B,\square}=(K_{D,p}^{2/3}K_{D^2,p})^{s/2}p^{-s/2}
 (\bar c_D^{\,2/3}\bar c_{D^2})^{1/p'},\qquad
 \theta^{\mathrm B,\square}=D^{-s/2}K_{D,p}^{s/12}\,\bar c_D^{\,7/(6p')}\bar c_{D^2}^{\,1/p'},\\
 \gamma^{\mathrm B,\square}=p^{s/2}\max_{E\in\{D,D^2\}}
 \Bigl(\frac{K^{(1)}_E}{K_{E,p}}\Bigr)^{s/2}\,
 \max_{E\in\{D,D^2\}}\max\Bigl\{\frac{c^{(1)}_E}{\bar c_E},1\Bigr\}^{1/p'},
\end{gather*}
where $\bar c=\max\{c,c'\}$ and a subscript $E$ means that $D$ is replaced
by $E$ in the definitions of $c$, $c'$, $c^{(1)}$, and $K$.
\end{proposition}
\begin{proof}
The tree estimate of Lemma~\ref{fd:lem:A} is refined by the edge count in
Section~\ref{fd:sec:torus}. On the cavity side, in either half of
the Cauchy--Schwarz split, let $k_y$ be the number of neighbors of $y$
removed before $y$ in the breadth-first ordering $\sigma_1$ (or
$\sigma_2$) of $S$. These neighbors are inactive in all three networks at
the turn of $y$; thus whenever $k_y\ge2$, every cavity of $y$ contains
$I_D^{\otimes2}$ and its ratios are dominated by $\bar G_{pD^2}$ (or
$\bar G_{D^2}$ at a defect). Every edge with an endpoint in $\Gamma$
joins two sites of $S$ and is counted exactly once, the seed has $k=0$,
and $|S|=|\Gamma|+2+\beta$. By the edge count of Section~\ref{fd:sec:torus}, at
most $(2|\Gamma|+4\beta+8-b/2)/3$ sites have $k_y=1$. The algebra of that
proof then applies with $C_{q,D}$ replaced by $\bar c_D$ and $C_{q,D^2}$
by $\bar c_{D^2}$; replacing the offset $4$ by $8$ changes only the
constant. A measured site changes the tree message by at most the first
maximum, removes the factor $p^{-s/2}$, and changes the cavity factor by
at most the second maximum.
\end{proof}

On the square torus at $p=2$, an uncertified numerical search
finds the torus-refined criterion (Proposition~\ref{ext:prop:samplingtorus})
satisfied at separation $r=4$ for every integer $161\le D\le1000$, while for
sufficiently large fixed $D$ the criterion holds analytically.

\begin{proposition}[Monotonicity of the original tilted criteria]
\label{ext:prop:tiltmonotone}
For each $p\ge2$, $0<s<1$ and $r\ge3$, the left sides of the sampling
criteria in Propositions~\ref{ext:prop:tilted} and
\ref{ext:prop:samplingtorus} are nonincreasing in $D\ge2$ wherever
their moment costs are finite. The feasible dimensions therefore form
an upper interval, also after optimizing in $s$. At $r=2$ neither
criterion is strictly less than one.
\end{proposition}

\begin{proof}
Write $\tau=2/r$. The Gamma moment $m_d(t)$ decreases with the real
shape $d$ for $t<0$ and for $t\ge1$ (assign infinity if the moment
diverges). For $d'<d$, condition a Gamma$(d')$ variable on its sum
with an independent Gamma$(d-d')$ variable. The conditional mean of
the first normalized variable is the normalized sum, so Jensen gives
the claim. All optimized costs $c,c',c^{(1)}$ are thus nonincreasing
on their finite domains, which grow with $D$. Also $c'\le c\le c^{(1)}$.
For the first inequality drop the inverse-moment factor of order $qa$
from the product defining $c$, and increase $1/b,1/g$ proportionally
until they sum to one. By log convexity and $m_d(0)=1$, each remaining
moment to its reciprocal H\"older power decreases. Replacing an
ordinary shape by the smaller measured shape gives the second
inequality. In particular $\bar c=c$. All costs are at least one.

Put $u=1/p$, and $z=1/m$. The largest ordinary spin row is the one
at a transposition for $m,p\ge2$, with
\[
 K_{m,p}=1+5uz+(3+6u^2)z^2+6uz^3.
\]
Indeed the centered four-copy expansion has $21$ allowed states.
Group its rows by the coefficients of $z^i u^j$. Substituting
$z=x/(2+2x)$ and $u=y/(2+2y)$ into the differences between the
displayed row and each of the other four row types gives a polynomial
with nonnegative coefficients after clearing denominators. The
integer enumeration is in \path{defect_spacing_monotonicity.py}.
For $\delta_m=-d\log K_{m,p}/d\log m$, this checker verifies
$\delta_2\le4/3$ and $\delta_4\le3/4$ for $0\le u\le1/2$ by the
same substitution in $u$. The log derivative of a polynomial with
positive coefficients is its mean degree under the normalized
monomial weights. Its derivative with respect to $\log z$ is the
variance, so $\delta_m$ decreases with $m$. Consequently
$D K_{D,p}^{\tau}$ and $D K_{D^2,p}^{\tau}$ are nondecreasing for
$0<\tau\le2/3$, since $\tau\delta_D\le8/9$ and
$2\tau\delta_{D^2}\le1$.

The maximum measured spin row $K^{(1)}_m$ decreases in $m$ and is at
least $K_{m,p}$ termwise before taking the maximum. For the general
graph criterion, $\gamma^{\mathrm B}$ thus equals
$p^{s/2}(K^{(1)}_D/K_{D,p})^{s/2}(c^{(1)}/c)^{1/p'}$. Multiplication
of $x_s^{\mathrm B}$ or $\theta^{\mathrm B}$ by its $\tau$ power leaves
the ordinary moment cost to power $(1-\tau)/p'$ in both terms.
The ordinary spin gives $K_{D,p}^{(1-\tau)s/2}$ in the area term;
in the boundary term its inverse combines with $D^{-s/2}$ to give
$(D K_{D,p}^{\tau})^{-s/2}$. All factors now decrease or stay constant.

For the square-torus criterion expand the two maxima in
$(\gamma^{\mathrm B,\square})^\tau$ as a maximum over two independent
choices of index $E\in\{D,D^2\}$. The ratio of moment costs subtracts
$\tau$ from an ordinary exponent, in units of $1/p'$. The two
available exponents are $2/3,1$ in the area term and $7/6,1$ in the
boundary term, so they remain nonnegative for every choice. The spin
ratio similarly subtracts $\tau$ from a spin exponent in units of
$s/2$. The area term has exponents $2/3,1$. In the boundary term
retain the ordinary factor $K_{D,p}^{s/12}$ and absorb the entire
inverse spin factor into $(D K_{E,p}^\tau)^{-s/2}$. Every product
and hence the maximum is nonincreasing. Finally at $\tau=1$ in
either criterion the area term alone, multiplied by $\gamma$, is at
least $p^{-s/2}p^{s/2}=1$.
\end{proof}

At $p=2$, a numerical search using the torus constants finds feasible
parameters for separation $r=4$ at every integer $161\le D\le1000$ and on
a geometric grid up to $10^6$ (\path{born_scan_r4.py}),
whereas none of the tested $s$ is feasible at $D=160$. Proposition~\ref{ext:prop:tiltmonotone} proves monotonicity;
the numerical search leaves the minimal feasible dimension undetermined. Whenever the criterion holds
with $r=4$ and $4$ divides $L$, the sampler draws in polynomial time from
a law within total variation $\epsilon$ of the Born marginal on the
sublattice $(4\mathbb Z)^2$. Near this threshold, the polynomial degree
is very large: with $x'$ at the midpoint of its interval,
$\log D/\log(1/\vartheta)$ times $(t-1)/t$ is about $5.6\times10^4$ at
$D=161$, $400$ at $D=200$, and $126$ at $D=500$, before accounting for
the strip-contraction constant and absorbing the prefactor. Absorbing the
prefactor is especially costly near the threshold: when $s$ is close to
$1$, the seed exponent satisfies $1<g<2-s$ at $p=2$, so the seed constant
$m_p(p'b)^{1/b}m_p(-p'g)^{1/g}$ involves a Gamma function at an argument
of order $1-s$, making $C_1$ astronomically large. Accordingly, we do not
report the absorbed degree for this criterion. The independent contour
bound of Corollary~\ref{ext:cor:defectspacing} applies at separation four for every $D\ge11$. In numerical experiments, by contrast,
the tilt does not slow the cross-ratio decay beyond statistical error
even at $D=2$ with dense defects, and the sampler's total-variation error
halves with each unit increase in radius (Section~\ref{app:checks}).

We now prove Corollary~\ref{ext:cor:samplerlarge}, which requires no
numerical thresholds.

\begin{corollary}[Sampling at large bond dimension; proved]
\label{ext:cor:samplerlarge}
Let $p\ge2$, $s\in(0,1)$ and $r\ge3$. There exists $D_*(p,s,r)$ such that
$(\gamma^{\mathrm B})^{2/r}(x_s^{\mathrm B}+\theta^{\mathrm B})<1$ for every
$D\ge D_*$. Consequently, Theorem~\ref{ext:thm:sampler} applies on every
$r$-separated subset for every fixed $D\ge D_*$, and in particular on the
sublattice $(r\mathbb Z)^2$ whenever $r$ divides $L$.
\end{corollary}
\begin{proof}[Proof of Corollary~\ref{ext:cor:samplerlarge}]
For fixed $t$, $m_n(t)=\Gamma(n+t)/(n^t\Gamma(n))\to1$ as $n\to\infty$,
and $m_n(t)\ge1$ for $t<0$ or $t>1$ by Jensen's inequality. Evaluating
the minima at $a=b=g=3$ in $c$ and $c^{(1)}$, and at $b=g=2$ in $c'$,
shows that $1\le c,c',c^{(1)}\le1+o(1)$ as $D\to\infty$. The tree
messages satisfy $1\le K_{D,p}\le K_D=1+O(1/D)$ (with the lower bound
from a transposition state) and $K^{(1)}_D\le1+20/D$. Hence
$x_s^{\mathrm B}\to p^{-s/2}$, $\theta^{\mathrm B}\to0$, and---using
$x_s^{\mathrm B}\ge p^{-s/2}$ in the first entry of the
maximum---$\gamma^{\mathrm B}\le p^{s/2}(1+o(1))$. Therefore
\[
 \limsup_{D\to\infty}(\gamma^{\mathrm B})^{2/r}(x_s^{\mathrm B}+\theta^{\mathrm B})
 \le p^{s/r-s/2}<1
\]
for $r\ge3$, and the criterion holds for all large $D$.
\end{proof}

\subsection{Dense measurement profiles and sampling}
\label{ext:sec:densebath}

The conclusions of Theorem~\ref{ext:thm:densebath} also hold for $D\ge29$ when $k=2$, for $D\ge21$ whenever $X$ is
an independent set, and for $D\ge20$ whenever its sites are at
pairwise graph distance at least three.

\begin{proof}[Proof of Theorem~\ref{ext:thm:densebath}]
Let $\mathcal B=V\setminus X$. For a connected support
$S=\Gamma\cup\{v,w\}$ define $n=|S|$, $b=|\partial S|$ and $W=N[S]$.
We shall use inequalities of the form
\[
  |S\cap\mathcal B|\ge a n-hb .
\]
When $L\ge k$, sum over all $L^2$ translated $k\times k$ squares.
Each square that meets $S$ either contains a bath site of $S$ or has
an internal edge of $\partial S$: connect a site of $S$ in the square
to a bath site in that same square. Each square contributes at most
$k^2$ sites of $S$. Each site occurs in $k^2$ squares, and each edge is
internal to at most $k^2$ squares. Thus $a=1/k^2$, $h=1$ suffice,
including when $k$ does not divide $L$. If $X$ is independent, its
sites in $S$ send $4|X\cap S|$ edges to bath sites, at most $b$ of
which leave $S$. Each bath site receives at most four, giving
$(a,h)=(1/2,1/8)$. If the sites of $X$ are at distance at least three,
each bath site receives at most one, giving $(a,h)=(4/5,1/5)$.
Replacing $X$ by any subset preserves all these inequalities.

\paragraph{Localizing the sampled outcomes.}
Fix any ordering of $X$. For step $j$ of the sampler, prescribe the
prefix outcomes and a candidate outcome at $x_j$. The target mixed
network $F^y$ projects these sites. Let $\omega$ be the density for
the sampled prefix alone from Lemma~\ref{ext:lem:tiltreduce}. Basis
invariance permits all local bases to be fixed to the computational
basis. The same analysis applies to an arbitrary prescribed mixed
network with $\omega=1$. The active set $U$ is arbitrary and either
hole can be a projected site, including a site in the sampled prefix.

For $0<s<1$, put $l=2/(2-s)$, $q=2sl$. Write
$A_v=F^y(U\setminus W)/F^y(U\cup\{v\})$ and define $A_w$ by
exchanging the holes. By Proposition~\ref{fd:prop:identity} the
absolute fractional contribution for $S$ to $\E[\omega|Q-1|^s]$ is
at most $\E[\omega |T(\Gamma)|^s(A_v A_w)^s]$. Apply
Lemma~\ref{ext:lem:tiltlocal} on $W$, so $\omega=\omega'\Theta$ with
$\omega'$ measurable outside $W$, $\E\omega'=1$, and $\Theta$ a
product of local ratios from the prefix and fully traced networks.
Condition on the exterior. H\"older with exponents $2/s,l$, followed
by Cauchy--Schwarz, gives the conditional bound
\[
 \omega'(\E T(\Gamma)^2)^{s/2}
 \bigl(\E_W[A_v^{q}\Theta^{l}]\,
       \E_W[A_w^{q}\Theta^{l}]\bigr)^{1/(2l)} .
\]
Here $T$ uses only tensors in $S$. We may use different deterministic
orders when estimating the two expectations.

For $A_v$ use a connected rooted order of $W$ starting at $w$, obtained
by the planar opening in Section~\ref{fd:sec:toruspeeling}. Telescope
$A_v$ along this order, skipping the sites outside $U\cup\{v\}$,
and telescope $\Theta$ in the same order on all of $W$.
At the root, $A_v$ has no factor. The tilt ratio there has denominator
from the fully traced model with $p\ge2$. Its negative moment of order
$lg$ is finite for any $1<g<p/l$; the numerator, even for a projected
row, has finite positive moment of conjugate order. This bounds the
root cost uniformly over the conditioned cavities. For $A_w$ use root
$v$. This assignment leaves the root outside the target denominator in
each expectation.

At each other site the earlier neighbors close virtual legs in all
three removal ratios. Sites skipped from the target were already
inactive there. Integrate in removal order, so later ratios are
independent of the tensor now integrated. At a site with at least
$i=1$ or $2$ closed legs, write $d=D^i$. The target inverse moment
is dominated by that of a normalized Gamma variable with shape $d$;
the numerator and denominator of the tilt are dominated for convex
probes by shapes $d$ and $2d$, respectively
(Lemma~\ref{fd:lem:bfs}). This remains valid when the same row occurs
in several ratios. Apply H\"older to the three local factors with
exponents $2,4,4$. For $d>8$, set
\[
 B(d)=\prod_{i=1}^{8}(1-i/d)^{-1},\quad
 P(d)=\prod_{i=0}^{7}(1+i/d),\qquad
 C(d)=B(d)^{s/4}\,[P(d)B(2d)]^{1/8}.
\]
After taking the $1/l$ power the site costs at most $C(d)$.
Indeed the moment orders are $-2q,4l,-4l$, all of magnitude at most
eight. Log convexity between zero and the signed integer endpoint
gives the three displayed powers. If a factor is absent, replace it
by one. All $C(d)$ decrease with $d$.

Put $\beta=|W\setminus S|\le b$. By~\eqref{fd:eq:seven-dilation} and
the rooted ordering of $W$, at most $b/2+4+12n/L$ nonroot sites have
only one earlier neighbor. Thus the cavity and tilt factors together
cost at most a constant times
\[
 C(D^2)^{n+b} C(D)^{b/2+4+12n/L}.
\]
All local bounds are uniform in the exterior; integrating $\omega'$
costs one.

\paragraph{Area and perimeter weights.}
In the four-copy sum of Lemma~\ref{fd:lem:A}, the weights at site $x$
are $p_x^{-|\tau|}$ where $p_x=p$ or $1$. Both holes are frozen
transpositions and every allowed interior permutation has
$|\tau|\ge1$. Factor out $2^{-|S\cap\mathcal B|}D^{-b}$, discard the
remaining site and exterior-edge weights by bounding each by one,
and use the rooted order on $S$ of Section~\ref{fd:sec:toruspeeling}.
When $i=1,2$ predecessor spins are fixed, the one-edge or two-edge
bound in Section~\ref{fd:sec:torus} costs at most
\[
 K(D^i)=\prod_{j=1}^{3}(1+j/D^i).
\]
Indeed one can enlarge a row sum to all of $S_4$, whose
transposition-length enumerator is $\prod_{j=1}^{3}(1+ju)$ by
successively inserting the new label into a cycle. For two edges use
the arithmetic mean of their squared weights. Since at most
$b/2+2n/L$ sites have one predecessor, the spin cost including the
discarded-sign bound for the two replica sums is at most
$8\,2^{-|S\cap\mathcal B|}D^{-b}K(D^2)^n K(D)^{b/2+2n/L}$.

Combining both estimates and the packing inequality, the weight of a
connecting support is bounded by $C_0H^{n/L}x^n t^b$, where
\[
 x=2^{-sa/2}K(D^2)^{s/2}C(D^2),\qquad
 t=2^{sh/2}D^{-s/2}K(D)^{s/4}C(D)^{1/2}C(D^2).
\]
Here $H=K(D)^s C(D)^{12}$ and $C_0$ absorbs both root constants,
$C(D)^4$, and $8^{s/2}$. For fixed $s,a,h$ both $x$ and $t$
are nonincreasing in $D$. By~\eqref{fd:eq:toruscontours}, including winding and
full-torus supports, the sufficient base condition is
\[
 x(1+G(z))\max(1,t/z)^2<1,\qquad 0<z<1.
 \tag{*}
\]

\paragraph{Explicit bond dimensions.}
For general $k$ take $h=1$, $a=1/k^2$,
$s=1-1/(16\lceil\log_2 D\rceil)$ and $z=7/(4\sqrt D)$.
For $d\ge64$, $\log K(d)\le6/d$, and
\[
 \log C(d)\le\frac9{d-8}+\frac{7}{2d}+\frac9{2(2d-8)}
          \le\frac{17}{d}.
\]
For $d\ge64^2$ the last numerator can be replaced by $15$.
These follow by summing $\log(1+x)\le x$ and
$-\log(1-x)\le x/(1-x)$. Thus $D^{1-s}\le2^{1/16}$ and
$t\sqrt D\le2^{17/32} e^{11/D}\le7/4$. For $z\le7/32$, counting
unoriented square polygons from their $2l$ rooted orientations yields
$g_4=1$, $g_6=2$ and $2l g_l\le4\cdot3^{l-2}$ for $l\ge8$.
Summing the even tail gives
\[
 G(z)\le z^4+2z^6+(729/4)z^8/(1-9z^2)\le2z^4 .
\]
Since $s\ge95/96$ and $\log2\ge2/3$, for
$D\ge\max\{64,11k\}$ the logarithm of the left side of (*) is at most
\[
 -\frac{95}{288k^2}+\frac{18+2(7/4)^4}{D^2}
 \ \le\ -\frac1{64k^2}.
\]
For the three smaller thresholds use $s=999/1000$,
$z=73/200$ and $G(z)<35020/10^6$ from
Section~\ref{fd:sec:toruscontours}. For $(a,h,D)=(1/4,1,29)$,
$(1/2,1/8,21)$ and $(4/5,1/5,20)$ the respective left sides of (*)
are below $.987$, $.934$, and $.989$. The certificate
\path{dense_bath_check.py} verifies all the comparisons by integer or
rational arithmetic. Monotonicity at fixed $s$ covers every larger $D$.

\paragraph{Finite tori and algorithms.}
Applying~\eqref{fd:eq:supporttail} with the base in (*) gives distance
decay of $\E[\omega|Q-1|^s]$. On bounded tori the per-support moments
above are finite without the packing inequality, including for $L<k$.

The log conversion~\eqref{fd:eq:logfromQ} applies under
$\omega\,d\Prob$. To bound the log moments uniformly, localize the
tilt to the hole whose insertion log is tested, using
Lemma~\ref{ext:lem:tiltlocal}. The unprojected denominator of the tilt
has a finite inverse moment of order $3/2$. Apply H\"older with
exponents $3/2,6,6$ to its inverse, the tilt numerator and the absolute
log moment of the target insertion. The latter has all log moments
even with one physical row, since the normalized Gamma variable of
shape one has finite positive moments and a finite inverse moment of
order $1/2$. Convex domination applies separately to these two power
probes. This proves the tilted absolute-log estimate and part (i).

For part (ii), telescope in any fixed site order, truncating every
insertion to a ball, as in Proposition~\ref{fd:prop:reduction}.
Part (i) includes measured holes, so no projected site needs to be
retained outside the ball. Apply this to $F^y$ and the fully traced
network, restoring their known mean normalizations. For the ratio,
split the log tolerance and failure probability between the two.
For part (iii), at each step approximate the $p$ candidate prefix
weights by these same ball products and normalize them. Apply the
chain rule for relative entropy under the true prefix distribution,
exactly as in Theorem~\ref{ext:thm:sampler}, now using the tilted
bound for all restored sites. With constants depending only on
$D,p,k$, the expected relative entropy is at most
$C p|X|N\sum_{d>\ell} d e^{-cd}$. A radius
$O_{D,p,k}(\log(N/(\epsilon\eta)))$ gives the stated high-probability
total variation guarantee by Pinsker and Markov. In both algorithms
each ball costs $D^{O(\ell)}$ arithmetic operations, with exact torus
contraction when $\ell+1\ge L/2$. This gives the uniform polynomial
costs claimed.
\end{proof}
\begin{corollary}[Measurement spacing from contour bounds]
\label{ext:cor:defectspacing}
In the square-torus model of Theorem~\ref{ext:thm:densebath}, let
$r$ be a lower bound on the pairwise graph distances in $X$.
Each pair $(D_0,r_0)$ below suffices for every $D\ge D_0$ and
$r\ge r_0$ in its column:
\[
\begin{array}{cc}
 \text{Prescribed outcomes} & \text{Born sampling}\\ \hline
 (6,145)&(9,25)\\
 (8,10)&(10,8)\\
 (9,6)&(11,4)\\
 (10,4)&(12,3)\\
 (11,3)&(17,2)\\
 (14,2)&
\end{array}
\]
The first column gives uniform original-law decay of the mean absolute
log cross-ratio and polynomial-time relative estimation of a prescribed
outcome. The second also gives the high-probability total-variation bound
for sequential sampling. The constants are uniform in $|X|$.
When every $2\times2$ square contains an unmeasured site,
$D\ge24$ suffices for all three conclusions.
\end{corollary}
\begin{proof}[Proof of Corollary~\ref{ext:cor:defectspacing}]
The pair $(6,145)$ in the first row follows from Proposition~\ref{ext:prop:sixoutcomes}.

We refine the conditional moment, packing and counting steps of
Section~\ref{ext:sec:densebath}. Fix $s=999/1000$ and put
$g=s/4$, $e=1-g$, $l=1/e$, $q=2sl$. Use the fourth moment of the
activity in the first H\"older step, followed by the same two
one-hole denominator bounds with the other hole as root. For
$d=D^i$, $i=1,2$, let $A_d(t)=\E\bar G_d^{-t}$, where $\bar G_d$
is a mean-one Gamma variable. At an ordinary site, with at least
$i$ closed legs, the target removal costs at most
$c_i=A_{2d}(q)^e$ in the absence of a tilt. A measured site costs
$u_i=A_d(q)^e$.

\paragraph{Three probes on the same Gaussian tensor.}
Under the prefix tilt the local factor before taking the $1/l$
power is $\E[H^l R^{-q} J^{-l}]$, with $R$ from the target,
$H$ from the prefix, and $J$ from the fully traced denominator.
Each is a quadratic form of the same standard complex Gaussian
tensor, with a positive trace-one coefficient matrix. In the Laplace
integrals for the inverse powers, multiplication by the two
exponentials changes the Gaussian covariance to
$(I+a M_R+b M_J)^{-1}\preceq I$. The ordered eigenvalues of the
resulting quadratic form for $H$ are bounded by their original
values, since $M_H^{1/2}(I+a M_R+b M_J)^{-1}M_H^{1/2}\preceq M_H$.
Its moment of order $l$ therefore decreases. Integrating gives
\[
 \E[H^l R^{-q} J^{-l}]\le(\E H^l)\E[R^{-q}J^{-l}].
\]
At a measured target site the eigenvalues of $M_R$ are at most $1/d$
and those of $M_J$ at most $1/(2d)$. Ky Fan's inequalities bound
the partial eigenvalue sums of $aM_R+bM_J$ by those obtained for
nested uniform subspaces of ranks $d$ and $2d$. The traces agree.
By concavity of $\log(1+x)$ the reciprocal Gaussian determinant is
largest for these nested subspaces, for every $a,b\ge0$. This bounds
the joint inverse moment by its value there. Write $T_1,T_2$ for
independent Gamma$(d,1)$ variables. In the nested case
$R=T_1/d$ and $J=(T_1+T_2)/(2d)$; $T_1/(T_1+T_2)$ is independent
of the sum and has the Beta$(d,d)$ law. At an ordinary target site
both ranks can instead be taken to be $2d$, giving $R=J$.
Interpolating the positive moment between orders one and two now gives
the tilted bounds
\[
 \begin{split}
 c_i&=(1+1/(2d))^g A_{2d}(q+l)^e,\\
 u_i&=(1+1/d)^g
    \left[A_{2d}(q+l)\,\frac{A_d(q)}{A_{2d}(q)}\right]^e .
 \end{split}
\]
If the target ratio is absent, the same bounds remain valid: the
tilt denominator alone is bounded by $A_{2d}(l)$, and increasing
its order to $q+l$ only increases this bound. For an absent tilt
numerator the positive-moment factor can be dropped. These comparisons
use $A_m(t)\ge1$ and its monotonicity in $t\ge0$ from log convexity.
In all profiles the seed estimate and log conversion are as in
Section~\ref{ext:sec:densebath}.

\paragraph{Marked sites in a lifted neighborhood.}
Write $I=|X\cap S|$, $J'=|X\cap W|$, $n=|S|$, $b=|\partial S|$,
$k=b-|\partial_V S|$. For $r\ge3$ set $j=\lfloor(r-1)/2\rfloor$.
When $r$ is odd put $A=1+2j(j+1)$, $a=j$. When $r$ is even put
$A=2(j+1)^2$, $a=j+1/4$. Up to additive $O_r(1+n/L)$ on the right,
\[
   A I\le n+ab-k,\qquad
   A J'\le n+(a+1)b-k .
\]
For large $L$ the radius-$j$ diamonds about the marks are disjoint.
For even $r$, use a diamond together with its translate by a unit
step in a common direction; this set has diameter $2j+1<r$ and size
$A$. The union of the shapes for marks in $S$ fits inside the same
enlargement of $S$. The first neighborhood has $n+b-k$ sites. Each
later enlargement by one diamond layer adds at most the current edge
perimeter. By~\eqref{fd:eq:seven-dilation}, at layer $i$ the perimeter
is at most $b+8i+O_r(n/L)$, since every layer has size at most
$(1+2i(i+1))n$. For the extra translate when $r$ is even, choose the
less costly coordinate direction; it adds at most one quarter of the
current edge perimeter, by averaging the two axes and their signs.
These observations give the first bound, and one additional layer
gives the bound for $W$. The two estimates may choose their directions
independently. Finitely many $L\le2r+2$ are handled separately.

\paragraph{Counting and certification.}
Use the same $148$-orbit gauge $f$ as in Section~\ref{fd:sec:torusseven}.
For one or two predecessors, let $h_i$ be the maximum of its ordinary
row sum, and $h_i'$ its maximum with weight $2^{2-|t|}$ replaced by
$4$ at a projected site. These weights have both factored out $4^{-n}$.
The estimate holds also for $p>2$, since at each ordinary site
$4p^{-|t|}\le2^{2-|t|}$. Either hole can be measured; its nine states
are a subset of the allowed row, and the root then costs at most $36$.
Define
\[
 M=\max(1,h_1'/h_1,h_2'/h_2)^g,\qquad
 J_0=\max(1,u_1/c_1,u_2/c_2).
\]
The bounds on one-predecessor sites in $S$ and $W$ from
Section~\ref{fd:sec:torusseven} give the following support weight
up to a constant and a factor $H^{n/L}$:
\[
   x^n t^b c_2^{-k} M^I J_0^{J'},\qquad
   x=(h_2/4)^g c_2,\qquad
   t=D^{-s/2}(h_1/h_2)^{g/2}(c_1c_2)^{1/2}.
\]
Here and below one may assign upper bounds to all row and cavity
charges before taking their ratios. For every dimension threshold
$D_0$, the certificate uses charges at $D_0$ for all $D\ge D_0$.
The Gaussian spectrum caps and the Gaussian determinant argument
then still use the two ranks $D_0^i$ and $2D_0^i$ as majorants,
and all spin edge factors decrease with $D$.

Put $B=b/n$, $K=k/n$. Insert the two packing bounds in this weight.
As in Section~\ref{fd:sec:sevencount}, interpolate the ordinary and
turn-weighted polygon counts with the row and column Markov count.
Use the same polygons, with upper series values $.035118$ and
$.047769$, and take stationary density $23/50$, stay probability
$29/50$ for the Markov count. The resulting per-site log bound is
affine in $B,K$, so the three vertices of
Section~\ref{fd:sec:toruscontours} suffice. For each listed $r_0\ge3$ the rational interpolation
weights and an upper bound strictly below $-1/10000$ at all three
vertices are verified in \path{defect_spacing_check.py}. This checker
generates both ordinary and measured orbit rows. For fractional Gamma
moments it shifts the shape to $1024$, uses adjacent integer moments
and log convexity on both sides, and encloses logarithms by the
geometric remainder of the inverse hyperbolic tangent series.

For the two $r_0=2$ bounds and for $k_{\rm box}=2$ use the four-copy
proof of Theorem~\ref{ext:thm:densebath} with the worst-case spin row
$1+6/d+10/d^2+4/d^3$ from Proposition~\ref{ext:prop:obs}. In the
unweighted estimate the removal charge is at most $A_d(4)^{s/2}$.
For sampling, the three-probe bound above applies with $l=2/(2-s)$.
In the nested subspaces the joint moment at orders $(4,2)$ is
$A_d(4)(2d)^2/[(2d-5)(2d-6)]$. Interpolating the joint logarithmic
moment at $(0,0),(0,2),(4,2)$ bounds the charge by
\[
 (1+1/d)^{1/2}
 \left[A_d(4)\frac{(2d)^2}{(2d-5)(2d-6)}\right]^{s/2}
 A_{2d}(2)^{(1-s)/2}.
\]
The checker inserts these rational powers into the ordinary polygon
bound with the corresponding bath packing inequality. The size
summation, small-$L$ bounds, and algorithms in
Section~\ref{ext:sec:densebath} complete the proof.
\end{proof}
\begin{proposition}[Prescribed measurements at bond dimension six]
\label{ext:prop:sixoutcomes}
On the original i.i.d.\ Gaussian square torus with $L\ge3$, fix
$D\ge6$ and $p\ge2$. Before drawing the tensors, prescribe a unit
vector at each site of a measurement set $X$ of size $k$. For every
$.991<\rho<1$, all active sets and distinct holes satisfy
\[
 \E|Q_U(v,w)-1|^{.999}+\E|\log Q_U(v,w)|
      \le C_\rho\,4^k\rho^{d(v,w)} ,
\]
including holes at measured sites. When the sites of $X$ have pairwise
graph distance at least $145$, the right-hand side improves to
$C\vartheta^{d(v,w)}$ for some $\vartheta<1$, uniformly in $k$.

For $\epsilon,\eta\in(0,1)$, a deterministic algorithm estimates the log probability of this joint
Born outcome to additive error $\epsilon$ with input probability at
least $1-\eta$. Its arithmetic cost is
\[
 e^{O_{D,p}(k)}N\bigl(N/(\epsilon\eta)\bigr)^{O_{D,p}(1)} .
\]
The cost is polynomial uniformly in $k$ at separation $145$.
For an arbitrary prescribed operator $O$ supported on $X$, the same
general cost suffices to estimate its expectation to additive error
$\epsilon\|O\|$.
\end{proposition}
\begin{proof}[Proof of Proposition~\ref{ext:prop:sixoutcomes}]
Use the notation of Section~\ref{fd:sec:sixfull}, and write $F$
for the mixed network. Condition on the exterior of the core
$W_0=W\setminus O_1$, where $O_1$ consists of the leaves. Put
\[
 B_z=F(U\setminus W_0)/F(U\cup\{z\}),\qquad z=v,w .
\]
The leaf product $F(U\setminus W)/F(U\setminus W_0)$ is measurable
under this conditioning and has exponent $2s$. In the core apply the
fourth-moment H\"older bound and then Cauchy--Schwarz, giving
$(\E |T|^4)^{s/4}(\E_{W_0} B_v^q\,\E_{W_0} B_w^q)^{e/2}$.
Estimate $B_v$ by starting the square ordering at the other hole $w$,
which is already inactive in $U\cup\{v\}$. Reverse the assignment
for $B_w$. Each of the remaining deletions in the initial square
has a closed leg, so it has a bounded $q$th inverse moment even for a
single projected row. Here $q<8/3<6$. All later ordinary singletons,
dimers and leaves use the charges in Section~\ref{fd:sec:sixfull}.

These charges continue to bound the costs at every $p\ge2$, $D\ge6$.
For the dimer readout $Z=\|GH\|_F^2/(aDb')$, its convex moments are
nonincreasing in each of the three integer dimensions $a,D,b'$.
For the two outer dimensions, condition on the opposite matrix and
apply convexity to the empirical average of row or column squared
norms, deleting a uniformly chosen row or column. For the shared
dimension, condition on $G$ and use
$GH/\sqrt D\stackrel{\rm law}= (GG^*/D)^{1/2}Y$, where $Y$ is an
independent $a\times b'$ standard Gaussian matrix. For each fixed $Y$
the readout is linear in the sample covariance $GG^*/D$; the same
leave-one-column argument applies. The singleton and spin comparisons
follow from Gamma convex order and the nonpositive exponents of the
physical and edge factors.

If an endpoint with $i$ closed legs is projected, its dimension in
the dimer comparison becomes $6^i$ at the base dimension. Relative
to the charges in~\eqref{fd:eq:sixdimer}, the cost of one projected
endpoint in a singleton or dimer is at most $1.087$. For two projected
endpoints in a dimer, delete the two sites separately in the cheaper
of the two orders. After the first deletion the second has one extra
closed leg. This gives a relative charge at most $1.47^2$.
At a projected leaf the old charge $1.31$ increases by at most
$1.375$, since $\E\bar G_6^{-2s}\le(36/(5\cdot4))^s$.

In the eight-copy spin sum the projected weight after extracting
$4^{-n}$ is $4$ in place of $2^{2-|t|}$. Using the same gauge and
the assigned $h_1,h_2$ at $D=6$, the ratio of either new row sum
to its assigned charge, raised to $s/4$, is at most $2.415$.
At a nonroot hole the nine allowed states form a subset of this
row. The root has at most nine terms of weight at most four each,
which changes only the absolute prefactor. The exact mixed rows and
all singleton, dimer and leaf comparisons are verified in
\path{six_observable_check.py}.

The additional cost is therefore at most $4^k$ on every support.
When $r\ge3$, dimers contain at most one measured site. Writing
$I=|X\cap S|$, $J_o=|X\cap(W\setminus S)|$, the extra factor is at
most $M^I m^{J_o}$ with $M=2.63$, $m=1.375$.
To bound it, take the connected planar lift of $S$ and add one
edge from that lift to each of the $J_o$ exterior marks, using any
one contact for each. The lifted marks are all distinct and are
separated by at least $r$ in the planar $\ell^1$ metric, since
projection can only shorten distances. A tree in this network has
length at most $n-1+J_o$. The
rectilinear Steiner-ratio theorem of Hwang~\cite{sm:hwang1976}
bounds the length of a minimum spanning tree on the marks by
$3(n-1+J_o)/2$. Each of its $I+J_o-1$ edges has length at least $r$.
Thus
\[
 I+(1-3/(2r))J_o\le1+3(n-1)/(2r).
\]
This is also immediate with zero or one mark. As $m^2\le M$,
the extra factor is at most $M^{1+3(n-1)/(2r)}$.
The local-to-global certificate in Section~\ref{fd:sec:sixfull}
actually gives $.99\exp(25\cdot10^{-6})<.990025$ per site before
the torus cut loss. At $r=145$ the exact comparison
$.990025^{290}M^3<1$ absorbs the marked-site cost. The same
inequality holds throughout the asserted range of separations.

Apply~\eqref{fd:eq:supporttail} with the bounded-torus estimates and
uniform log moments, including at rank-one holes, of
Section~\ref{ext:sec:densebath}. The ball algorithm
there applies directly to both the projected and the fully traced
weight. Its radius is $O_{D,p}(k+\log(N/(\epsilon\eta)))$ in the
general case and $O_{D,p}(\log(N/(\epsilon\eta)))$ in the separated
case. To obtain the observable assertion, expand the operator in
matrix units and use polarization on each site. This gives
$e^{O_p(k)}$ product projectors with total absolute coefficient at
most $e^{O_p(k)}\|O\|$; splitting the tolerance and failure probability
accordingly gives the stated cost.
\end{proof}
\begin{theorem}[Measurement spacing from paired Gaussian deletions]
\label{ext:thm:borndimers}
On the original i.i.d.\ Gaussian square torus with $L\ge3$ and fixed
$p\ge2$, prescribe the measured sites before the draw. Each column
below gives sufficient pairwise spacings for every $D\ge D_0$:
\[
\begin{array}{l|ccccc}
 D_0&7&8&9&10&11\\ \hline
 \text{Prescribed outcomes}&10&6&4&3&3\\
 \text{Born sampling}&38&8&5&4&3
\end{array}
\]
For a prescribed outcome, the mean absolute log cross-ratio decays
exponentially under the original law, including when either hole is
projected. The outcome admits the relative approximation in
Theorem~\ref{ext:thm:densebath}(ii). At the spacings in the sampling
row, the high-probability total-variation bound in part~(iii) holds as
well. All bounds are uniform in the number and locations of the
measurements.
\end{theorem}
\subsection{Born-weighted Gaussian dimers}
\label{ext:sec:borndimers}

\begin{proof}[Proof of Theorem~\ref{ext:thm:borndimers}]
Use the localized true-prefix density $\omega=\omega'\Theta$ from
Section~\ref{ext:sec:densebath}, with $W=N[S]$. Take $s=1$,
$g=1/4$, $e=3/4$, $l=4/3$, $q=8/3$. A prescribed-outcome estimate
uses $\omega=1$. In both cases remove the core $W_0$ before the leaves
as in Section~\ref{fd:sec:sixfull}. The core factors
$B_z=F(U\setminus W_0)/F(U\cup\{z\})$ use the projected target $F$.
After telescoping the tilt in the same order, its value on the core
is $\Theta_0$. Its remaining leaf factors and the target leaf product
are measurable outside the core. H\"older and Cauchy--Schwarz bound
the inner expectation by
\[
 (\E|T|^4)^{1/4}
 (\E_{W_0}B_v^q\Theta_0^l\;\E_{W_0}B_w^q\Theta_0^l)^{e/2}.
\]
The order in each expectation starts at the absent opposite hole, as
in Proposition~\ref{ext:prop:sixoutcomes}. The root's tilt denominator
has at least two physical rows and admits a negative moment of order
strictly greater than $l$. The other three seed sites have a closed
leg. Their tilt and target costs are bounded since $4< D$. Thus each
seed costs a constant uniform in the exterior, the prefix and its
outcomes. All subsequent blocks are the singletons and adjacent
pairs of the square ordering. Later removal ratios are independent
of the fresh tensors in the block.

\paragraph{Decoupling the positive prefix probe.}
For one block, write $H,R,J$ for the normalized positive readouts
of the prefix, target, and fully traced networks, respectively.
Each readout is a positive Gaussian quadratic form in any one
active tensor when the remaining tensors are held fixed. If a
tensor is inactive in that network the readout is constant in it.
For any independent block tensors and $u,v\ge0$, $t\ge1$,
\[
 \E H^t R^{-u}J^{-v}\ \le\ (\E H^t)\,\E[R^{-u}J^{-v}].
\]
In one variable, use the positive Laplace integrals of the inverse
powers. At fixed Laplace parameters $a,b$, the normalized tilted
Gaussian covariance is $(I+aM_R+bM_J)^{-1}\preceq I$. The ordered
eigenvalues of the quadratic form for $H$ under this covariance are
bounded by the original ones, since conjugating the covariance
inequality by $M_H^{1/2}$ preserves the order. Its positive moment
therefore decreases. Constants independent of that tensor simply
factor out. For a two-site block $(A,B)$, this estimate at fixed $B$
first replaces $H(A,B)$ by $H(A',B)$ with an independent Gaussian
$A'$. Now condition on $(A,A')$ and use the one-variable estimate
in $B$ to replace the positive probe by $H(A',B')$. Integrating proves
the displayed inequality. This proof allows different environments
in all three readouts and tensors inactive in any subset of them.

The remaining inverse probes satisfy H\"older's inequality at their
common total order $q+l=4$. Also $\E H^l\le(\E H^2)^{l-1}$ since
$\E H=1$. Consequently the tilted charge of a core block, after
taking the power $e$, is at most
\[
 (\E H^2)^{1/4}(\E R^{-4})^{1/2}(\E J^{-4})^{1/4}.
\]
For a prescribed outcome with no tilt the corresponding charge is at
most $(\E R^{-2})^{1/4}(\E R^{-3})^{1/2}$. A leaf is integrated
after the core, so the three exponents before decoupling are $1,2,1$
in the tilted case. Its charge is at most
$(\E R^{-3})^{2/3}(\E J^{-3})^{1/3}$, or $\E R^{-2}$ under the
original law without tilt.

\paragraph{Mixed block moments.}
Bound each single-probe moment by the same product exterior as in
Section~\ref{fd:sec:sixfull}. Both $z^2$ and $z^{-t}$ are convex.
The Gaussian covariance and Schmidt decomposition there applies to
either probe and inserting independent mean-identity tensors at
inactive sites preserves the upper bound by conditional Jensen.
For a singleton with $i$ closed legs its Gamma shape is $p_xD^i$.
For a dimer with $i,j$ closed legs put $a=p_xD^i$, $b'=p_yD^j$.
Its readout is $Z=\|GH\|_F^2/(aDb')$ with the two Gaussian
matrices of Section~\ref{fd:sec:sixfull}. Wick's formula gives
\[
 \E Z^2=1+(aD)^{-1}+(ab')^{-1}+(Db')^{-1}.
\]
The inverse moments of orders two, three and four use the same
tenth-order remainder and normalized Wishart moments as in that
section. The beta inverse moments in the remainder require
$\max(a,b')>8$ at order four, which holds since at most one dimer
endpoint can be measured. Monotonicity in $a,D,b'$ follows by the
leave-one-column argument of Proposition~\ref{ext:prop:sixoutcomes}.
It suffices throughout to take $D=D_0$ and $p_x=2$ or $1$.

For each row of the theorem the certificate assigns upper bounds
$KJ^{2-i}$ per ordinary singleton, $K^2J^{3-i-j}$ per ordinary
dimer, and $L_0$ per ordinary leaf. It bounds the increase of the
spin charge at any projected site in $S$ by enumerating its
eight-copy gauge row with constant weight four as in
Proposition~\ref{ext:prop:sixoutcomes}. The nine-state root and
the seed cost only fixed prefactors. Together the additional charges
are at most $M^I m^{J_o}$, with $I=|S\cap X|$,
$J_o=|(W\setminus S)\cap X|$. This uses one common core multiplier
for a singleton or a dimer with one projected endpoint and a separate
leaf comparison. Without a tilt the same charges as in the tilted
calculation also suffice by monotonicity of the inverse moment
(or by interpolating the target inverse between orders zero and four).

\paragraph{Size summation.}
Write $n=|S|$, $b=|\partial S|$, $\beta=|W\setminus S|$, $k=b-\beta$,
$e_O=|E(W\setminus S)|$, and $\ell$ for the number of leaves.
The ordinary support weight apart from $CH^{n/L}$ has logarithm
\[
 \tfrac n4\log(h_2/4)
  +b\bigl(\tfrac18\log(h_1/h_2)-\tfrac12\log D_0\bigr)
  +(n+\beta)\log K
  +\tfrac12(4\beta-b-2e_O)\log J
  +\ell\log(L_0/(KJ)).
\]
The two rows $(7,38)$ and $(8,8)$ use the lifted spanning-tree
bound of Proposition~\ref{ext:prop:sixoutcomes}, with
$m\le M^{1-3/(2r)}$. Their marked charge adds at most
$3n\log M/(2r)$ plus a constant. All other rows use the diamond
packing from Corollary~\ref{ext:cor:defectspacing}; with its area
$A$ and radius coefficient $a$, the log charge is at most
\[
 \frac{(n-k+ab)\log M+b\log m}{A}+O_r(1+n/L).
\]
Indeed $I\log(M/m)+(I+J_o)\log m$ uses the two packing inequalities.
The parameter $r$ can be held at its listed threshold for every
larger separation.

The finite shape computation uses the normalized hole-weighted polygon
and a normalized $2\times3$ tile law from
Section~\ref{fd:sec:sixfull}. Only the masses, interpolation weight
and translation potential change. Besides $4(\chi(S)+n_4)\le8$, the
certificate uses $b-2k-e_O\le4+2n/L$ from~\eqref{fd:eq:seven-dilation},
subtracting a nonnegative multiple of each expression in the local
test. The exact table in \path{born_dimer_data.py} specifies every
charge and multiplier. The prescribed spacing $3$ at $D_0=11$ is
already covered by $(D_0,r)=(10,3)$. For the four prescribed-outcome
and five Born-sampling cases,
\path{born_dimer_check.py} regenerates the spin, Gamma and Wishart
moments and checks all 261 ternary-window orbits. Each local
logarithmic remainder is at most $10^{-6}$ after charging
$\log\theta$ per occupied site, with
$\theta\exp(25\cdot10^{-6})<1$ in each row.
Equation~\eqref{fd:eq:supporttail} applied to the normalized shape
sums gives distance decay of $\E[\omega|Q-1|]$ uniformly in $L,U$
and the holes, using the same per-block moments on smaller tori. The tilted log conversion
and sequential relative-entropy argument of
Section~\ref{ext:sec:densebath} now give the claimed algorithms.
\end{proof}
\subsection{Comparing the full and truncated Born laws directly}
\label{ext:sec:directbornsix}
\begin{theorem}[Direct Born sampling at bond dimension six]
\label{ext:thm:directbornsix}
On the original i.i.d.\ Gaussian square torus, $L\ge3$, fix $p\ge2$,
a measured set $X$ and local measurement bases before drawing the input.
If the minimum distance in $X$ is $r$, any of the pairs
\[
 (D,r)\ \ge\ (6,139),\ (7,10),\ (8,6),\ (9,4),\ (10,3)
\]
in coordinatewise order suffices. At each step take the conditional
outcome distribution within a ball of radius
$O_{D,p,r}(\log(N/(\epsilon\eta)))$, using the previously sampled
projectors within that ball. With input probability at least $1-\eta$
the resulting distribution is within total variation $\epsilon$ of
the true Born law on $X$, uniformly in $|X|$ and its locations.
At fixed dimensions the arithmetic cost is polynomial in
$N,\epsilon^{-1},\eta^{-1}$.
\end{theorem}
\begin{proof}[Proof of Theorem~\ref{ext:thm:directbornsix}]
At the next measured site $v$ let $h$ be a fixed history of length $t$,
$a$ a candidate outcome, $V$ the whole torus and $B=B_R(v)$.
Write $F_h(A)$ for the contraction on the active set $A$, with the
prescribed projectors at its previously measured sites. Each measured
Gram matrix is normalized to mean identity, so that averaging its
$p$ possible values uniformly gives the fully traced tensor.
Thus $\Pr(h)=p^{-t}F_h(V)/F_\emptyset(V)$ on each input.
Multiplying the absolute conditional error by its history probability
gives the exact expression
\[
 \Pr(h)\,|\Pr(a\mid h)-\Pr_B(a\mid h)|
 =p^{-t-1}\frac{|F_{ha}(V)F_h(B)-F_h(V)F_{ha}(B)|}
                  {F_\emptyset(V)F_h(B)} .
\]
All required denominators are positive almost surely for these fixed
finite sets and bases. The absolute value here is taken after the
true prefix weight cancels.

\emph{The activity reaching the exterior.}
Write $M_x$ for the mean-identity Gram at $x$ in the prefix $h$.
Inside $B\setminus\{v\}$ expand $M_x\otimes M_x$ around $I\otimes I$.
Outside $B$ expand $M_x\otimes I$ around the same identity. At $v$
the insertion is $M_{v,a}\otimes M_v-M_v\otimes M_{v,a}$.
In this site expansion consider the connected component $S$ of $v$.
It vanishes under the replica swap if $S\subseteq B$.
All remaining components resum to the product
$F_h(V\setminus W)F_h(B\setminus W)$, where $W=N[S]$.
Thus each surviving term has $n=|S|\ge R+2$ and a scalar activity
$T_S$ involving only its own tensors. This reasoning compares two
different exteriors and imposes just one marked root.

The ordinary fourth-moment estimate of
Section~\ref{fd:sec:sixfull} still bounds $T_S$. Within $B$ the
usual eight-copy spin row applies. Outside, the defect is
$(M_x-I)\otimes I$, so only one specified label per pair is active,
a subset of the allowed spins. At the root expand the antisymmetric
insertion in its six terms in $M_v-I,M_{v,a}-I$ and $I$. Each term
has a centered Gram in at least one member of the pair.
Bound the fourth power of their sum by $6^3$ times the sum of their
fourth powers. Wick pairing for each centered Gram requires its
label to move. In a cycle containing ordinary and projected labels
the physical trace is at most one after the mean-identity
normalizations: ordinary labels contribute $I_p/p$ and measured
labels are the same rank-one projector. Each internal cycle has
nonnegative trace. Thus at the root one can allow all
$37577$ states with extracted weight at most four, paying only a
fixed factor by using $v$ as the root of the spin ordering. Other
projected sites pay the mixed-spin charge as before.

\emph{The two cavity denominators.}
Factor $F_h(V\setminus W)=\omega' F_\emptyset(V\setminus W)$.
The exterior density $\omega'$ uses only the tensors outside $W$
and the outcomes there. The remaining ratios are
\[
 \frac{F_\emptyset(V\setminus W)}{F_\emptyset(V)},\qquad
 \frac{F_h(B\setminus W)}{F_h(B)}.
\]
Set $s=1$, $e=3/4$, $q=8/3$. Remove the core of $W$ first.
Conditional H\"older on the activity at exponent four, then
Cauchy--Schwarz on the two inverse ratios, charges the core by
the geometric mean of their two $q$-moment bounds to power $e$.
For the subsequent leaves the order is two. One denominator is
fully traced and only the other can contain projections. These
bounds are conditional on every exterior. In particular, they
leave $\omega'$ unchanged.

To start the square ordering without an inactive root, take two
adjacent unmeasured sites in its initial square. Every such square
has at most one measured site when $r\ge3$, and the other three
contain an adjacent pair. With no previous closed legs the
two-site bound in Section~\ref{fd:sec:sixfull} is the normalized
product of a $p\times D$ and a $D\times p$ Gaussian matrix.
Its negative $q$th moment is finite, uniformly for $D\ge6,p\ge2$.
At $D=6,p=2$ the two-column formula in
\path{torus_six_local_check.py} bounds the integer moments two and
three; convex ordering gives the same bounds at larger dimensions.
Equivalently, conditional on the first matrix, its least squared
singular value has finite negative third moment at $p=2,D=6$, and
the squared norm of the normalized remaining $2\times2$ Gaussian
has finite negative third moment. Inactive sites may be filled by
mean-identity Gaussians by conditional Jensen. The two other sites
of the square then have a closed leg, hence finite uniform
$q$-moment even when projected. All subsequent singleton, dimer and
leaf deletions are those of Section~\ref{fd:sec:sixfull}.

At $D=6$ the same ordinary tariffs $K=1.0546$, $J=1.025$,
$L_0=1.31$ still hold at $s=1$. Interpolation uses
$(\E Z^{-2})^{1/4}(\E Z^{-3})^{1/2}$ in the core.
Each singleton or dimer with a projected endpoint costs at most
$1.087$ times its ordinary tariff for the affected denominator
alone, and the analogous leaf factor is $1.375$.
The fourth-root projected spin charge is at most $2.418$.
The ordinary activity factor only decreases from $s=.999$ to $s=1$
as $h_2/4<1$ and $(h_1/h_2)^{1/8}6^{-1/2}<1$.
Consequently the previous $.990025$ bound before the torus loss
applies, multiplied by at most $M^{|S\cap X|}m^{|(W\setminus S)\cap X|}$
with $M=2.53$, $m=1.18$. Here the extra deletion tariffs appear
under a square root. Since $m^2<M$ and
$.990025^{278}M^3<1$, the lifted Steiner-tree count in
Proposition~\ref{ext:prop:sixoutcomes} absorbs the marks for every
$r\ge139$. The finite comparisons, including the fully active
seed, are verified in \path{direct_born_six_check.py}.

At the four higher dimension and separation pairs in the statement,
the original-law rows of Theorem~\ref{ext:thm:borndimers} already
use $s=1$ and these two interpolating core moments. The mixed
denominator obeys the assigned tariffs there, the fully traced
denominator is cheaper by convex ordering, and the root enlargements
and fully active seed cost fixed constants. Those four shape
certificates therefore apply directly.

Finally, averaging $\omega'$ uniformly over all $p^t$ histories
gives one pointwise in the exterior, by summing the projectors
outside $W$. Outcomes inside $W$ and the candidate at $v$ cost
nothing in this average because all conditional bounds above are
uniform. Equation~\eqref{fd:eq:supporttail} with $n\ge R+2$ gives
$\E\sum_h\Pr(h)\operatorname{TV}(\Pr(\cdot\mid h),\Pr_B(\cdot\mid h))
\le C\vartheta^R$ for some $\vartheta<1$. Use exact contraction on
the finitely many small tori. If $R\ge L/2$, use the full torus, whose diameter is at most $L\le2R$. Sequential coupling bounds the expected joint
total variation by the sum of the one-step bounds along the true
history. The stated radius and Markov's inequality give the
input-probability guarantee, and each ball has width $O(R+1)$.
\end{proof}
\begin{corollary}[Independent measured sites]
\label{ext:cor:directbath}
The true-law sampling conclusion of Theorem~\ref{ext:thm:directbornsix}
holds for any independent set of measured sites (no adjacent pair) at $D\ge13$ and
$p\ge2$. When every $2\times2$ square contains an unmeasured site,
$D\ge21$, $p\ge2$ suffice.
\end{corollary}
\begin{proof}[Proof of Corollary~\ref{ext:cor:directbath}]
Use the full and ball comparison of Theorem~\ref{ext:thm:directbornsix}
with activity moment two. The four-copy spin argument of
Section~\ref{ext:sec:densebath} applies: the one-copy sites outside
the ball form a subset of the ordinary spins, while the six centered
root terms cost a fixed constant. For the ball denominator choose
the root of the deletion order at any vertex of $S$ outside $B$,
which is inactive there. For the fully traced denominator, group the
first three sites of its rooted order on $W$ into one seed, on tori
of side at least four. These connected sites form a path. The block
Schmidt comparison of Section~\ref{fd:sec:sixfull} works successively
at each of the three independent tensors; closed legs, if any, may
be made pure by convexity. The three vertices all have their full
physical dimension. Jensen on randomly chosen physical rows allows
$p=2$ at each site. The endpoint matrices then have shape $2\times D$.
Condition on them. The two independent central slices give two
$2\times2$ Gaussian outputs, each having covariance the tensor
product of the two endpoint Gram matrices, up to transpose and
the mean-one scalar normalization. The inverse fourth moment of
their total squared norm is finite: the residual standard Gaussian
has eight complex entries, and each endpoint's normalized Wishart
matrix has a least eigenvalue with finite inverse fourth moment
since $D-1>4$. The latter follows by integrating the two-eigenvalue
complex Wishart density at zero, or by the Schur complement.
This is a fixed initial cost. All subsequent removals have at least
one closed leg; the number with only one is unchanged up to a fixed
constant.

Set $A_j(4)=j^4/[(j-1)(j-2)(j-3)(j-4)]$. After Cauchy--Schwarz
on the activity and then the two ratios at $s=1$, a site with $i$
closed legs costs at most
$C(D^i)=[A_{D^i}(4)A_{2D^i}(4)]^{1/4}$: the fully traced
denominator has at least $2D^i$ independent rows and the mixed
one has at least $D^i$. As in Corollary~\ref{ext:cor:defectspacing},
put $K(d)=1+6/d+10/d^2+4/d^3$. When each support contains at
least $a n-hb$ unmeasured sites, the per-site polygon bound is
\[
 x(1.035118)\max\{1,t/.3695\}^2,\quad
 x=2^{-a/2}K(D^2)^{1/2}C(D^2),\quad
 t=2^{h/2}D^{-1/2}K(D)^{1/4}C(D)^{1/2}C(D^2).
\]
Using the two packing inequalities of Section~\ref{ext:sec:densebath},
this is below $.992$ for $(D,a,h)=(13,1/2,1/8)$ and below $.965$
for $(21,1/4,1)$. Clearing powers in
\path{direct_born_bath_check.py} verifies both comparisons.
The charges decrease with $D$, and the same finite-size treatment
and true-prefix averaging as in Theorem~\ref{ext:thm:directbornsix}
give the conclusion.
\end{proof}
\subsection{Four-replica rows for dense measurement profiles}
\label{ext:sec:directprofiles}
\begin{theorem}[Dense measurement profiles on the square torus]
\label{ext:thm:directprofiles}
On the original i.i.d.\ Gaussian square torus with $L\ge3$ and $p\ge2$,
fix the measured set $X$ and local measurement bases before the draw.
The following entries are sufficient lower bounds on $D$:
\[
\begin{array}{@{}lcc@{}}
 &\text{Sampling}&\text{Fixed outcome}\\ \hline
 X\text{ has no adjacent sites}&9&10\\
 \text{Traced site per }2\times2\text{ square}&11&12
\end{array}
\]
Sampling has the high-probability total-variation guarantee of
Theorem~\ref{ext:thm:directbornsix}. For a prescribed outcome, the mean
absolute log cross-ratio decays exponentially under the original law,
including at measured holes, and the relative approximation in
Proposition~\ref{ext:prop:sixoutcomes} applies. At fixed dimensions
both algorithms have polynomial cost uniformly in $|X|$.
\end{theorem}
\begin{proof}[Proof of Theorem~\ref{ext:thm:directprofiles}]
Use $s=1$, activity moment two, $e=1/2$ and inverse order $q=4$.
For sampling use the one-root full/ball determinant of
Theorem~\ref{ext:thm:directbornsix}; for prescribed outcomes use
the two-hole determinant with the same site expansion.
For a connected support $S$ put $n=|S|$, $W=N[S]$, $b=|\partial S|$,
$\beta=|W\setminus S|$, $e_O=|E(W\setminus S)|$ and let $\ell$
count the degree-one vertices of $W$.

\emph{Separate spin prices at measured and unmeasured sites.}
The $21$ four-replica permutations move at least one label in each
of the two pairs. For a rank-$p_x$ site the weights are
$p_x^{-|y|}$ as in Section~\ref{ext:sec:densebath}.
The restricted one-copy sites outside a ball use a subset of these
spins. The antisymmetric test at the root is bounded by treating
its six centered terms separately, as in
Theorem~\ref{ext:thm:directbornsix}. Use a rational gauge $g_j$ for
the transposition lengths $j=1,2,3$. At each base dimension $d$,
$g_1=1$ and $d^{1-j}\le g_j\le1$. For each row of the theorem the
certificate provides $h_1,h_2\ge1$ and $0<a<1$ such that
\[
 \sum_y p_x^{-|y|}g_{|y|}^{4-i}d^{-i|x^{-1}y|}
 \le h_i g_{|x|}^i
 \begin{cases}1,&p_x=1,\\ a^2,&p_x\ge2,\end{cases}
 \qquad i=1,2.
\]
For two different predecessor spins use Cauchy--Schwarz between
their edge factors. In the connected planar lift the number of
one-predecessor vertices is exactly $|\partial S_{\rm lift}|/2-2$,
and $|\partial S_{\rm lift}|=b+O(n/L)$.
This permits either sign of $\log(h_1/h_2)$. After summing the
spins in the rooted order, the square-root activity cost, up to
$CH^{n/L}$, is
\[
 h_2^{n/2} d^{-b/2}(h_1/h_2)^{b/4}\,a^{|S\setminus X|}.
\]

\emph{Paired inverse costs.} Remove the core before the leaves.
At a singleton or dimer write $U$ for its fourth inverse moment
bound with fully traced sites and $M$ for the bound with the
prescribed local ranks, determined by the scalar Gamma or Gaussian
matrix product of Section~\ref{fd:sec:sixfull}.
After taking powers a block costs $(UM)^{1/4}$ for sampling and
$M^{1/2}$ for a prescribed outcome. For sampling choose the initial
square at a vertex of $S\setminus B$, inactive in the ball denominator.
That denominator uses this root and then three singletons with at
least one closed leg. For the fully traced denominator use a path of
three fully active sites in the same square, as in
Corollary~\ref{ext:cor:directbath}, and then one singleton with
closed legs. The three-site inverse cost is finite already for $d=9$.
All later blocks use a common order. For prescribed outcomes use
the absent opposite hole as root in either denominator. The
geometric tariff below is independent of the two choices of order.

There are $K,J,L_0,f,o\ge1$, with $o\ge f$, such that the charges
of an ordinary singleton, dimer and leaf are bounded by
$KJ^{2-i}$, $K^2J^{3-i-j}$ and $L_0$, respectively. A block in the
core pays an additional $f$ per measured site; a measured leaf
pays $o$. The core comparison uses each allowed endpoint pair:
two measured endpoints cannot occur in an independent set, and
are explicitly included in the other case. At a leaf the inverse
order is two, giving $(U_2 M_2)^{1/2}$ and $M_2$, with the
corresponding second inverse moments. All bounds at the base
dimension apply up each quadrant by Gamma and Wishart convex
ordering. The two denominators' integrated charges are at most
\[
 C K^{n+\beta}J^{(4\beta-b-2e_O)/2}
 \left(\frac{L_0}{KJ}\right)^\ell
 f^{|W\cap X|}(o/f)^\ell .
\]

\emph{Packing and summation.}
For $A=S,W$ the independent-set edge count gives
$|A\setminus X|\ge |A|/2-|\partial A|/8$.
For the second profile let $c(A)$ be the number of elementary
squares contained in $A$. Each such square meets $A\setminus X$
and each vertex belongs to four squares, hence
$|A\setminus X|\ge c(A)/4$. Both $c(S)$ and $c(W)$ have
$2\times2$ local densities. Substitute these bounds in the activity
and inverse charges, using $|\partial W|=4\beta-b-2e_O$.
Multiply by the reciprocal of the hole-weighted polygon law with
$z=.3695$, a rational hole fugacity $v$ and $G(z)<.035118$
from Section~\ref{fd:sec:sixfull}. Use the Euler and exterior-edge
inequalities there, $b\le2n+2$, and an averaged translate
difference on $3\times2$ windows. Every multiplier and the
potential are in \path{direct_born_profiles_data.py}.

The exact checker \path{direct_born_profiles_check.py} verifies the
$21$ spin rows, all block tariffs including two marked endpoints
when permitted, and all $261$ admissible ternary windows. For the two
sampling rows its size bases before the window allowance are
$.976,.998$; for the two prescribed rows they are $.926,.997$.
Each window costs at most an extra $10^{-6}$ in the logarithm and
at most $25n$ windows contribute. All four products with
$\exp(25\cdot10^{-6})$ are strictly below one. The torus cut and
size tail are treated as in Section~\ref{fd:sec:sixfull}. The
true-prefix average and coupling for the sampler are those of
Theorem~\ref{ext:thm:directbornsix}; the original-law log conversion
and telescoping algorithm for prescribed outcomes are those of
Proposition~\ref{ext:prop:sixoutcomes}.
\end{proof}
\subsection{Keeping the checkerboard color in the support count}
\label{ext:sec:checkerboardeight}
\begin{theorem}[Born sampling on a checkerboard at bond dimension eight]
\label{ext:thm:checkerboardeight}
On the even $L\times L$ square torus, $L\ge4$, draw the tensors from the
original i.i.d.\ Gaussian law with fixed $D\ge8$ and $p\ge2$. Let $X$ be
any subset of either checkerboard color, with local orthonormal bases
fixed before the draw. A sequential sampler has output law
$\mathcal S_A$ satisfying
\[
 \Prob_A\{\operatorname{TV}(\mathcal S_A,P_A^X)>\epsilon\}\le\eta
\]
for all $0<\epsilon,\eta<1$. Its radius is
$O_{D,p}(\log(N/(\epsilon\eta)))$ and its arithmetic cost per
sample is polynomial in $N,\epsilon^{-1},\eta^{-1}$. The bounds are
uniform in $L$, $X$ and the bases. The same transcript guarantee
holds for preselected outcome-dependent protocols choosing new sites
within the fixed checkerboard color, as in
Corollary~\ref{ext:cor:adaptivebornprotocol}.

If $X$ lies in any translate of $(2\mathbb Z)^2$, the relative
prescribed-outcome algorithm and original-law mean absolute log
cross-ratio bound of Theorem~\ref{ext:thm:directprofiles} also hold
at $D\ge8$, including projected holes.
\end{theorem}

\paragraph{From support bounds to the two error guarantees.}
At a fixed root the sum of the positive interior bounds over size-$n$
supports is at most $\mathrm{poly}(n)H^{n/L}b_0^n$ with $b_0$ from
Table~\ref{tab:checkerboardbases}. For $b_0<\vartheta<1$,
\eqref{fd:eq:supporttail} bounds the tail from $n\ge k$ by
$C\vartheta^k$ on large tori.

\emph{Prescribed outcome.} Fix the projections before the Gaussian draw.
Both denominators in the two-hole determinant are mixed. Start the
deletions for $U\cup\{v\}$ at the absent hole $w$, and conversely for
$U\cup\{w\}$ (Proposition~\ref{ext:prop:sixoutcomes}). Each support joins
$v,w$, so the tail from $d(v,w)+1$ bounds $\E|Q_U(v,w)-1|$ under the
original law. Equation~\eqref{fd:eq:logfromQ} gives exponential decay of
$\E|\log Q_U(v,w)|$ even at projected holes, using the rank-one log
moments of Section~\ref{ext:sec:densebath}. Those moments cover bounded
$L$ as well. Telescoping the projected and traced contractions separately
bounds the mean absolute truncation error of each log by
$CN\sum_{d>R}d e^{-cd}$ (Proposition~\ref{fd:prop:reduction}).
Restoring the mean normalizations gives the unnormalized weight and its
ratio to the traced norm. With $R=O(\log(N/(\epsilon\eta)))$, Markov's
inequality makes the sum of the two absolute log errors at most
$\log(1+\epsilon)$ with probability at least $1-\eta$, giving relative
error $\epsilon$ for both quantities.

\emph{True Born history.} Multiplying the one-step error at prefix $h$
by its Born probability on the same input leaves the denominator
$F_\emptyset(V)F_h(B_R(v))$ (Section~\ref{ext:sec:directbornsix}).
Every surviving support $S$ reaches outside the ball, so $|S|\ge R+2$.
For fixed $v,S$ the deleted region $H(S)$ is fixed. By completeness of
the projectors, the uniform prefix average of
$F_h(V\setminus H(S))/F_\emptyset(V\setminus H(S))$ equals one.
The tail therefore bounds the true-history mean one-step
total variation. For adaptive protocols group by the next site at cost
at most $N$ (Corollary~\ref{ext:cor:adaptivebornprotocol}).
Sequential coupling over at most $N$ steps bounds the mean joint error
by $CN^2\vartheta^R$, and Markov's inequality gives the stated radius and
input failure probability. At fixed $p,D$ both algorithms have
polynomial cost since a ball has width $O(R+1)$. Use exact contraction
for bounded $L$ or $L\le2R$.

\begin{table}[tbp]
\caption{Certified size bases $b_0$ after rounding and before the torus cut.
A period-$k$ grid is a translate of $(k\mathbb Z)^2$ with $k\mid L$.
Verifier names complete \texttt{checkerboard\_}\emph{name}\texttt{\_check.py}
in column order. Section~\ref{fd:sec:checkersixstars} proves full-color
sampling at $D=6,p=2$ by a cavity estimate.}
\label{tab:checkerboardbases}
\centering
\begin{tabular}{@{}lcccl@{}}
\toprule
Allowed sites & $(D,p)$ & Sampling & Prescribed & Verifier \\
\midrule
One color & $(8,2)$ & $.995$ & $.999$ & \texttt{eight}, \texttt{fourth}\\
Period-$2$ grid & $(8,2)$ & & $.960$ & \texttt{eight}\\
Period-$2$ grid & $(7,2)$ & $.995$ & $.997$ & \texttt{quarter}, \texttt{quarter\_fixed}\\
One color & $(7,2)$ & $.9990$ & $e^{-.00022}$ & \texttt{seven}, \texttt{tree\_shape}\\
Period-$4$ grid & $(6,2)$ & $.998$ & $.998$ & \texttt{six\_profiles}\\
Separation $\ge7$ & $(6,2)$ & $.998$ & & \texttt{six\_profiles}\\
Separation $\ge8$ & $(6,2)$ & & $.999$ & \texttt{six\_profiles}\\
Separation $\ge5$ & $(6,2)$ & $.9965$ & $.9970$ & \texttt{symmetric\_gifts}\\
Period-$3$ grid & $(6,2)$ & $.9986$ & $.99995$ & \texttt{symmetric\_gifts}, \texttt{radial\_grid}\\
Period-$3$ grid & $(D\ge7,2)$ & & $.968$ & \texttt{radial\_grid}\\
One color & $(6,3)$ & $.9986$ & & \texttt{six\_three}\\
One color & $(6,4)$ & & $.9446$ & \texttt{six\_three}\\
\bottomrule
\end{tabular}
\end{table}

\begin{proof}[Proof of Theorem~\ref{ext:thm:checkerboardeight}]
Write $c=0$ at sites allowed to be measured and $c=1$ elsewhere.
Thus $1+c$ is a lower bound on the number of physical rows at a site.
Use the four-copy estimate of Section~\ref{ext:sec:directprofiles}
in the respective determinants above. Write $n=|S|$, $W=N[S]$ and
$b=|\partial S|$ for each surviving support.

\emph{Spin cost at a true boundary.}
Open $S$ to a connected planar lift with at most $2n/L$ missing
internal edges as in Section~\ref{fd:sec:toruspeeling}. Even $L$
preserves both period-two profiles. In a rooted order, each nonroot
vertex has $i=1$ or 2 earlier neighbors. Let $d$ be its induced
degree in the lift. For the activity moment $m=2$ used here, or $m=4$ below, the spin
$y$ moves at least one slot of each of $m$ replica pairs, so its
transposition length is $|y|\ge m/2$. Extract $8^{-m/2}$ per exterior
edge. Give the message arriving at color $c$ a gauge
$8^{m/2-|y|}\le g_c(y)\le1$, common to both colors on the quarter grid.
The row bound is
\[
 H_{cdi}^{(m)}=\max_x\frac{\sum_y(1+c)^{-|y|}g_c(y)^{d-i}
       8^{(m/2-|y|)(4-d)-i|x^{-1}y|}}{g_{1-c}(x)^i}.
\]
Cauchy--Schwarz bounds two different predecessor states by the
geometric mean of their rows. The $m$th root of the activity costs
$8^{-b/2}\prod (H_{cdi}^{(m)})^{1/m}$ on nonroot sites, up to
$CH^{n/L}$ for the root, antisymmetric insertions and cut edges as in
Section~\ref{ext:sec:directprofiles}. There are $21$ spins for $m=2$.
The number of one-predecessor sites is $b/2+O(1+n/L)$, and cutting
changes color and degree counts by $O(1+n/L)$.

\emph{Counting deletions.}
In the square growth of Section~\ref{fd:sec:sixfull}, a core singleton
has $i\ge2$ closed neighbors and a dimer has $i,j\ge1$ external closed
neighbors. Conditional Jensen fills inactive sites by mean-identity
tensors. Condition on the tensors outside the nonleaf core of $W$.
The leaf ratios are then measurable. At each deletion write $U_q,M_q$
for the fully traced and mixed inverse moments, with row counts
$2\cdot8^i$ and $(1+c)8^i$. Conditional H\"older on the activity and
Cauchy--Schwarz on the two
denominators give $e=1-1/m$, $q=2/e$, and sampling cost
$(U_qM_q)^{e/2}$ per core block. For a prescribed outcome bound each
order separately with cost $M_q^e$ and take their geometric mean.
A leaf costs $(U_2 M_2)^{1/2}$ or $M_2$, respectively.

For sampling, start at a square meeting $S$ outside the ball. Its
ball denominator starts at an inactive vertex; at $q=4$ the fully
traced denominator uses a three-site path, then a singleton
($8-1>4$, Corollary~\ref{ext:cor:directbath}). The remaining orders
agree. At $q=8/3$ a fully traced adjacent pair already has finite
inverse cost for $D\ge6$ (Section~\ref{ext:sec:directbornsix}).
For a prescribed outcome each order starts at its own absent opposite
hole, and the rest of the square has at least one closed leg per
deletion, enough even with one physical row. Gamma and matrix-product
convex ordering extend the prices at $p=2,D=8$ to larger dimensions.

The core operations exhaust each color's nonleaves up to the initial
square. Their closed-neighbor counts, plus one for each internal
dimer edge, sum to $|E(W)|$ minus the number of leaves, up to a
bounded initial error. An endpoint with $i$ closed neighbors in a
dimer has induced degree at least $i+1$ in $W$, and a singleton
has degree at least $i$. For each color, the number of endpoints
requiring degree at least $j$ is therefore at most the actual
number of vertices of that color with degree at least $j$, for
$j=3,4$. Every dimer crosses colors on the checkerboard. On the
quarter sublattice two ordinary endpoints are also possible.

\emph{Summing supports on the torus.}
Assign a ternary window its translation phase modulo two and label
sites of $S$, $W\setminus S$, and the complement of $W$ by $1,0,2$.
For each window the degree and color counts above are local. If
$\beta=|W\setminus S|$ and $e_O$ is the number of edges within
$W\setminus S$, then $|E(W)|=2n+b/2+e_O$. Use the exterior-edge bound
\eqref{fd:eq:seven-dilation}, the perimeter bound $b\le2n+2$ of
Section~\ref{fd:sec:toruscontours}, and the Euler bound of
Section~\ref{fd:sec:sixfull}. A translate difference of a
$3\times2$ or $2\times3$ strip potential sums to zero, with the
potential indexed by the strip's phase. Under rotation or reflection
the window and its phase transform together.

Interpolate the rooted hole-weighted polygon counts of that section
with independent vertex laws. A Bernoulli law with probabilities
$t_c$ for the two colors assigns the event that the root cluster is
$S$ probability exactly
\[
 \prod_{x\in S}t_{c(x)}
 \prod_{x\in W\setminus S}(1-t_{c(x)}).
\]
The events for distinct $S$ are disjoint. The polygon bounds, including
their $C H^{n/L}$ loss on winding supports, are unchanged; H\"older
interpolates the size counts with weights summing to one.

The verifier in Table~\ref{tab:checkerboardbases} checks the spin rows,
deletion costs, and each colored window inequality with nonnegative
geometric multipliers. At most $25n$ windows, $n$ spin charges, and
$5n$ core operations incur rounding allowances. The resulting two
size bases give the stated sampling and prescribed-outcome bounds.
\end{proof}
\subsection{Fourth activity moment for prescribed checkerboard outcomes}
\label{ext:sec:checkerboardfixed}
\begin{corollary}[Relative estimation on a checkerboard]
\label{ext:cor:checkerboardfixed}
Under the hypotheses of Theorem~\ref{ext:thm:checkerboardeight}, fix a
unit vector at each site of $X$ before drawing the input. The
prescribed-outcome guarantees of Theorem~\ref{ext:thm:densebath}(i)--(ii)
hold throughout either checkerboard color at $D\ge8$. This includes
the original-law bound on the mean absolute log cross-ratio for
arbitrary active sets and projected holes. The constants and the
polynomial running time at fixed dimensions are uniform in $L$ and
the number and locations of the measurements.
\end{corollary}
\begin{proof}[Proof of Corollary~\ref{ext:cor:checkerboardfixed}]
Use $m=4$ in the two-hole estimate of
Section~\ref{ext:sec:checkerboardeight}, with the antisymmetric
insertions of Proposition~\ref{ext:prop:sixoutcomes}. The $37577$
eight-slot spins form $148$ orbits under pair permutations and swaps
within each pair. Use orbit-constant gauges in $H_{cdi}^{(4)}$ and
the exact distance counts of Section~\ref{fd:sec:sixfull}.

Here $q=8/3$. Log-convexity gives
$M_{8/3}\le M_2^{1/3}M_3^{2/3}$ and likewise for $U$. Thus the
interpolated core prices are $(M_2M_3^2)^{1/4}$ for either prescribed
order and $(U_2U_3^2M_2M_3^2)^{1/8}$ for sampling below.

The spin rows, operation prices and $522$ colored window orbits of
Section~\ref{ext:sec:checkerboardeight} give the prescribed-outcome
base in Table~\ref{tab:checkerboardbases}.
\end{proof}
\subsection{A strip count for the quarter sublattice}
\label{ext:sec:checkerboardquarter}
\begin{corollary}[Sampling a quarter sublattice at bond dimension seven]
\label{ext:cor:checkerboardquarter}
On the even square torus with $L\ge4$, the original-law joint Born sampling
guarantee of Theorem~\ref{ext:thm:checkerboardeight} holds at every
$D\ge7$, $p\ge2$, when the measured sites belong to a fixed translate
of $(2\mathbb Z)^2$. The same radius and polynomial cost apply to
preselected protocols that choose the next site in this translate,
its basis and the stopping time from the outcomes observed so far.
\end{corollary}
\begin{proof}[Proof of Corollary~\ref{ext:cor:checkerboardquarter}]
Use the four activity copies of Section~\ref{ext:sec:checkerboardfixed}
and the two full/ball ratios of Section~\ref{ext:sec:directbornsix}.
A nonroot of color $c$ and support degree $d$, with $i$ predecessors,
uses the common period-two-profile gauge in the eight-replica row.
Here $c=0$ on the quarter sublattice, and $c=1$ at all other sites.
Use the sampling block and leaf prices of
Sections~\ref{ext:sec:checkerboardfixed} and~\ref{ext:sec:checkerboardeight}.
The three-site fully traced seed has finite inverse moment $8/3$ at $D=7$.

For the strip count below take $h=3$, normalize the rows of the positive
integer matrix in \path{checkerboard_quarter_data.py} to obtain
$P_0=P_1=P$, set $v_c(a,b,x)=\sum_{y\in b}P(x,y)$, and average over
all eight square symmetries. Interpolate it
with the colored Bernoulli and rooted polygon counts of
Section~\ref{ext:sec:checkerboardeight}. The $148$ spin orbits, block
costs, and $975$ colored windows give the sampling base in
Table~\ref{tab:checkerboardbases}. Convex ordering extends the inverse
bounds from $D=7,p=2$, and the spin weights decrease term by term.
\end{proof}
\paragraph{Strip laws with a positive end weight.}
Partition the rows of a torus fundamental square into independent open
strips of height $h$, starting each chain uniformly and filling leftover
rows with independent fair bits. Three consecutive observed columns
specify sets $a,b,t$ of compatible binary column states. Write $P_c(x,y)$
for the positive transition kernel and $v_c(a,b,x)>0$ for its end
weight at $x\in a$. For alternating kernels and weights, $L$ is even
and $c$ is the checkerboard color at the upper left of the window.
For phase-independent laws the same construction applies at any $L$.
Require $v_c=1$ whenever both observed columns are unconstrained. Put
\[
 L_c(a,b,t)=\min_{x\in a}
 \frac{\sum_{y\in b} P_c(x,y)v_{1-c}(b,t,y)}{v_c(a,b,x)} .
\]
For each $x\in a$ the restricted transition applied to the next
end weight dominates $L_c(a,b,t)v_c(a,b,x)$. Iterate this positive
inequality along the strip. If the first and last two observed
columns are unconstrained, the product of the $L_c$'s is at most
the probability of the joint column observations under the actual
Markov chain. General endpoints change the bound by a fixed factor:
there are finitely many states, all kernel entries and end weights
are positive, and observations exclude only incompatible states.
Three unconstrained columns give $L_c=1$.

Translate the partition and its axial cut uniformly. Corrections to the
ends and leftover rows have mean log cost $O(|S|/L)$: they affect a
bounded neighborhood of the cut, the log factors are bounded, and only
$O(|N[S]|)$ windows are constrained. Each interior window then contributes
$h^{-1}\log L_c$ up to this same total error. Average over the chosen
orientations. For each placement the events specifying distinct rooted
clusters are disjoint, so H\"older bounds the sum of geometric-mean
weights at size $n$ by $\exp(O(n/L))$. For the quarter-grid choice of
$v_c$, $L_c$ is the minimum over $x\in a$ of the conditional probability
of the third column observation given $x$ and the second observation.
For Sections~\ref{ext:sec:checkerboardseventree}
and~\ref{ext:sec:checkerboardsixthree}, the kernels and positive
end weights are given in
\path{checkerboard_seven_strips.py} and
\path{checkerboard_seven_strip_laws.json}.
\subsection{Removing the outer leaves from a prescribed comparison}
\label{ext:sec:checkerboardquarterfixed}
\begin{corollary}[Relative estimation on a quarter sublattice]
\label{ext:cor:checkerboardquarterfixed}
On the even square torus with $L\ge4$, let the prescribed sites belong
to a fixed translate of $(2\mathbb Z)^2$. At $D\ge7$, $p\ge2$ the
original-law mean absolute log cross-ratio bound and the relative
estimation algorithm of Theorem~\ref{ext:thm:densebath}(i)--(ii)
hold for arbitrary active sets and projected holes. The constants are
uniform in the side length and in the prescribed sites and unit vectors.
\end{corollary}
\begin{proof}[Proof of Corollary~\ref{ext:cor:checkerboardquarterfixed}]
Corollary~\ref{ext:cor:checkerboardfixed} covers $D\ge8$.
Fix $D=7$. Expand the two-hole determinant into the same active site
terms as in Section~\ref{ext:sec:checkerboardfixed}. Additionally
resolve each virtual bond in a Hermitian basis orthonormal for the
normalized trace, with the transposed basis at the other end. Label
the identity by zero. An inactive site forces its incident labels to
zero in both copies. Call a bond marked when either label is nonzero.

For $S\subseteq V$ put
\[
 H(S)=S\cup\{x\in N[S]\setminus S:\deg_{N[S]}x\ge2\}.
\]
This neighborhood is monotone under inclusion. Start at the first
hole, treated as active. Repeatedly add every active site in the
current neighborhood $H(S)$ and every active neighbor reached by a
marked bond. For each term this gives a least stable connected set
$S$. The event that a given $S$ is selected has three conditions.
Within $S$ the same iteration reaches all its vertices, the sites of
$H(S)\setminus S$ are inactive, and the bonds from $S$ to the complement
of $H(S)$ are unmarked. Monotonicity gives sufficiency by running the
restricted iteration. Swapping the two copies only on the root
cluster preserves all three conditions. Terms whose cluster misses
the other hole consequently cancel. For a cluster reaching both holes,
the exterior labels and active-site masks sum independently, giving
$F(U\setminus H(S))^2$ as in the two-hole identity. In particular,
the denominator deletes the old core, without removing its outer leaves.

\emph{The cost of fixing bond marks.}
Consider the fourth moment of the signed activity on $S$. All
coefficients of a realization in the Hermitian basis are real, so
this is an ordinary fourth power. Each of the four copies has two
replica slots. Fix on every internal edge the four indicators recording
whether either slot in the respective pair is nonzero. The restricted
cluster iteration uses only these indicators. In the site Wick expansion
a permutation fixing both slots of one pair contributes exactly the
subtracted identity term in that pair, including for zero incident
labels. Hence the same $37577$ permutations are sufficient. Use the
centered insertion expansion at both holes as in
Section~\ref{ext:sec:checkerboardfixed}.

For two endpoint permutations $x,y$ and a subset $J$ of the four
pairs, let $x_J,y_J$ be the permutations induced by deleting all slots
outside these pairs from their cycles. With identity labels on those
slots and arbitrary labels on the rest, the bond trace sum, before
its common factor $D^{-|x|-|y|}$, is
\[
 t_J=D^{|x_J|+|y_J|-|x_J^{-1}y_J|}.
\]
Indeed identity slots erase positions in the endpoint cycle traces.
For a full Hermitian basis $P_a$, completeness reads
$\sum_a(P_a)_{ij}(P_a)_{kl}=D\delta_{il}\delta_{jk}$.
Contracting the remaining slots counts the cycles of $x_J^{-1}y_J$;
a fully erased cycle has normalized trace one. The trace sum with
precisely the pairs in $I$ marked is therefore
$c_I=\sum_{J\subseteq I}(-1)^{|I|-|J|}t_J$. Dropping the restricted
iteration after taking absolute values bounds the positive edge kernel by
\[
 K(x,y)=D^{-|x|-|y|}\sum_{I\subseteq[4]} |c_I|.
\]
At a true boundary all labels are zero and give $D^{-|x|}$ at the occupied
endpoint. The spin row of Section~\ref{ext:sec:checkerboardfixed}
thus uses $K(x,y)^i$ in place of $D^{-i|x^{-1}y|}$, retaining the
same $D^{-b/2}$ fourth-root boundary price. On the torus cut
the finitely many edge and spin types have uniformly bounded prices
at this fixed $D$, giving the usual $H^{|S|/L}$ correction.

Use $s=1$, $e=3/4$ and $q=8/3$. Conditional on the exterior of $H(S)$,
the activity uses only tensors in $S$. In either denominator the
opposite hole is inactive. Every square incident to an edge of $S$
is contained in $H(S)$, and the core dimer ordering of
Section~\ref{ext:sec:checkerboardeight} deletes exactly this set.
Thus each order may use the mixed charge $(M_2M_3^2)^{1/4}$ per
operation, counting the two orders with equal weight. The old edge
and endpoint-degree identities for the core still apply. No leaf
ratio follows the core integration.

The integer kernel calculation in \path{checkerboard_mask_kernel.py}
groups the $16$ paired masks over all $37577$ states for each of the
$148$ parent representatives. With the three-row strip law of Section~\ref{ext:sec:checkerboardquarter},
the spin rows, both dimer types, and $975$ windows give the prescribed
base in Table~\ref{tab:checkerboardbases}. Increasing $p$ at $D=7$
decreases both the spin and the inverse-moment costs.
\end{proof}
\subsection{Period-four and separated profiles at bond dimension six}
\label{ext:sec:checkerboardsixprofiles}
\begin{theorem}[Period-four and separated measurements at bond dimension six]
\label{ext:thm:checkerboardsixprofiles}
On the square torus of side $L\ge3$ with fixed $D\ge6$, $p\ge2$, draw the tensors
from the original i.i.d.\ Gaussian law. For arbitrary measurement
locations, graph distance at least $7$ between sites suffices for
the true joint Born sampler of Theorem~\ref{ext:thm:directbornsix}.
Distance at least $8$ suffices for the original-law mean absolute
log cross-ratio bound and the relative prescribed-outcome algorithm
of Theorem~\ref{ext:thm:densebath}(i)--(ii), including projected holes.
The sampling guarantee extends to preselected outcome-dependent
protocols whose successive choices maintain the stated separation.

If $4\mid L$ and the sites belong to a fixed translate of
$(4\mathbb Z)^2$, both conclusions hold throughout that translate,
including outcome-dependent sampling protocols. The logarithmic radius
and polynomial cost are uniform in the side length and the number of
measurements at each fixed pair of dimensions.
\end{theorem}
\begin{proof}[Proof of Theorem~\ref{ext:thm:checkerboardsixprofiles}]
First set $D=6$. In the prefix-weighted full/ball determinant, root the
closure of Section~\ref{ext:sec:checkerboardquarterfixed} at the next
measurement. Swapping the two copies preserves the internal paired
bond flags and boundary constraints, so clusters inside the ball cancel.
For each surviving $S$ the activity uses only tensors in $S$ and the
exterior sums to $F_h(V\setminus H(S))F_h(B\setminus H(S))$.
Outside the ball a nonidentity bond label in an unused replica slot
has zero single-cycle trace. Allowing all eight-slot spins and paired
flags thus gives the same upper kernel $K(x,y)$ at the chosen $D$.
Here $H(S)$ is the nonleaf neighborhood of
Section~\ref{ext:sec:checkerboardquarterfixed}.

Use the interpolated core costs of Section~\ref{ext:sec:checkerboardfixed}.
For sampling choose a square on an edge of $S$ meeting the ball exterior,
with the fully traced two-site seed of Section~\ref{ext:sec:checkerboardeight}.
The prescribed orders start at their respective absent holes. The two possible dimer types are
ordinary--ordinary and marked--ordinary.
The full cone uses the closed-edge tally, the two color counts, and
the same degree inequalities as Section~\ref{ext:sec:checkerboardeight}.

Give each ternary window its center phase modulo four in each
coordinate, setting $c=0$ at phase $(0,0)$ and $c=1$ elsewhere.
Rotate or reflect the phase together with the window. A translate
difference of a phase-dependent $3\times2$ or $2\times3$ strip
potential sums to zero since $4\mid L$. The shape laws are the
polygon and independent Bernoulli counts of
Section~\ref{ext:sec:checkerboardeight}, the three-row Markov law of
Section~\ref{ext:sec:checkerboardquarter}, and, when charged, a
$3\times3$ tile law whose distribution depends on whether its center
has phase $(0,0)$. The latter is normalized by the independent tiling
argument of Section~\ref{fd:sec:sixfull}, keeping the center phase
in every placed tile. Leftover rows and columns cost $H^{|S|/L}$ as
there. The spin message is a fixed positive function on the $148$
eight-slot orbits. Any finite positive message suffices for the
rooted peeling bound at this fixed $D$; on the cut there are only
$O(1+|S|/L)$ modified sites and their possible row prices are finite.

For arbitrary sites with minimum distance $r$, keep the same core and
spin rows, but choose shape laws independent of the marks. Mark precisely
$X\cap N[S]$. Since $r\ge5$, a $3\times3$ window contains at most one
mark. Record its position as well as the ordinary ternary support
pattern. Neighboring windows agree on the mark in their common strip.
The checker enumerates the resulting $1742$ marked window orbits.
Here and below a mark may be a potential measurement already fixed
in the protocol; padding its price only enlarges the bound.

For the packing inequalities put $k=\lfloor(r-1)/2\rfloor$. The
radius-$k$ diamonds about the marks are disjoint. For even $r$ also
charge one quarter of the vertices in their next shell. A vertex in
an inner diamond cannot be in any other charged diamond. A vertex
in several outer shells is shared by at most four marks: relative
to that vertex, two marks at distance $r/2$ cannot have the same
strict coordinate sign in either direction, by the triangle
equality. Bounded tori may be treated separately. Hence the total
charged number of occupied sites is at most $n=|S|$.
For $n$ above a fixed function of $r$, the connected set $S$ reaches
beyond the charged shells from every mark. Since each mark is in
$N[S]$, every shell of positive radius up to this distance contains
at least one occupied site. For radii up to four one can additionally
count all occupied offsets with both coordinates of magnitude at most
two; at radius one or two these are the entire shell. The contribution
of an offset $(a,b)$ to the local tally is divided by
$(3-|a|)(3-|b|)$, the number of windows containing both endpoints.
Thus the zeroth and first shells are counted exactly. Each further
inner shell can be charged either its visible count or one, and an
even outer shell can always be charged $1/4$. These are the packing
inequalities in the checker. They hold for each admissible placement
before the unmarked shape laws are used. Consequently they remain
valid for a protocol with outcome-dependent locations, by grouping
by the next site and averaging the exterior prefix density as in
Corollary~\ref{ext:cor:adaptivebornprotocol}.

\emph{Dependence on bond dimension.}
For one permutation pair write $l=|x|+|y|$. Each exact mask sector
$c_I$ in Section~\ref{ext:sec:checkerboardquarterfixed} is an integer
polynomial in $D^2$ whose coefficients have absolute sum at most
$2^{|I|}\le16$. Its sign on $D\ge6$ is the sign of its leading
coefficient, since all lower monomials together have magnitude at
most $16/D^2$ times the leading power. After fixing these signs,
$D^l K(x,y)=\sum_j b_j D^{2j}$ with $|b_j|\le3^4=81$.
The checker evaluates the sector sum at $D^2=256$ and recovers
every $b_j$ uniquely as a balanced base-$256$ digit. Let $j_*$ be
the highest degree and $a=l-2j_*$. With $t=1/D$ the derivative of
$K$ equals $t^{a-1}\sum_j (a+2j)b_{j_*-j}t^{2j}$.
The checker finds $a\ge0$. After removing any initial zero
coefficients, the derivative polynomial is either zero or has a
positive constant. Keeping this constant, discarding subsequent
positive terms, and evaluating negative terms at $t^2=1/36$
gives a nonnegative rational lower bound in all $801$ distinct
cases. Hence the actual edge matrix decreases as $D$ increases.
The true boundary and physical factors also decrease, and the
cavity inverse costs obey the Gaussian convex ordering. The base
dimension prices therefore hold for all $D\ge6$, $p\ge2$.

The signed bond sectors, inverse prices, and phase-dependent window
inequalities give the period-four and separated-site bases in
Table~\ref{tab:checkerboardbases}. In both cases $H(S)$ is fixed by
the support before averaging the exterior history density.
\end{proof}
\subsection{Joint Born sampling on a complete checkerboard at bond dimension seven}
\label{ext:sec:checkerboardseven}
\begin{theorem}[Joint Born sampling on a complete checkerboard color]
\label{ext:thm:checkerboardseven}
On a square torus of even side $L\ge4$, fix $p\ge2$ and $D\ge7$. Under the original
independent Gaussian law, the joint Born distribution on any subset
of one checkerboard color admits the polynomial-time sampler of
Theorem~\ref{ext:thm:directbornsix}, with truncation radius logarithmic
in the size and the inverse error and failure probabilities.
For every $0<\epsilon,\eta<1$, the sampler has total variation error
at most $\epsilon$ with input probability at least $1-\eta$, uniformly
in the torus size, measured subset and preselected bases. The measured
sites may fill the entire color. The guarantee includes
the outcome-dependent choices of sites, bases and stopping times
in Corollary~\ref{ext:cor:adaptivebornprotocol}.
\end{theorem}
\begin{proof}[Proof of Theorem~\ref{ext:thm:checkerboardseven}]
Theorem~\ref{ext:thm:checkerboardeight} covers $D\ge8$.
Fix $D=7$ and color the possible measurement sites black.
The white sites are always traced. Use the fourth-moment sampling
estimate of Section~\ref{ext:sec:checkerboardeight} with $q=8/3$.

\emph{A connected set of squares.}
For a connected set $S$, select the square above each occupied
horizontal edge and the square to the right of each occupied vertical
edge. Also select any square with its top-left, top-right and
bottom-right corners occupied. Define $H(S)$ as $S$ together with the
vertices of the selected squares. This rule preserves inclusion and
$S\subset H(S)\subset N[S]$, with either containment allowing equality.
For $|S|\ge2$ the selected squares cover $S$ and are edge-connected.
Indeed, squares selected by two consecutive occupied edges meet along
a side or coincide, except when the occupied edges from their common
vertex point west and south. The extra square then shares a side
with each of the two. Each extra square itself borders the square
selected by its top edge.

With this monotone $H$, the swap and exterior summation of
Section~\ref{ext:sec:checkerboardsixprofiles} apply unchanged.
Use its paired-bond kernel at $D=7$ with one gauge per color and the
opposite-color gauge in the denominator of each spin row. The root
and the $O(1+|S|/L)$ cut bonds in the lift cost at most $CH_0^{|S|/L}$.

\emph{One retained direction from a white site.}
Grow the selected squares across shared edges. After the initial
square each singleton has $i\ge2$ previously removed neighbors,
and the two ends of a new dimer have $i,j\ge1$ previously removed
neighbors outside the dimer. Start at a square touching $S\setminus B$, with the
inactive ball and two-site fully traced seeds of
Section~\ref{ext:sec:checkerboardeight}. The remaining orders agree.

Condition on the exterior of $H(S)$ and purify its normalized boundary
state. Take its Schmidt decomposition across the cut separating one
vertex's exterior legs from the rest. Conditional on the other interior tensors, the Gaussian slices at
that vertex are independent, so the output covariance is the sum of the
Schmidt-term covariances weighted by the squared Schmidt coefficients.
Convexity of the inverse moment in this covariance
(Section~\ref{fd:sec:sixfull}) bounds it by the weighted inverse moments
for the product terms. At an inactive vertex the partial trace gives
the same mixture, to which scalar convexity applies. Repeat over all
boundary vertices to bound the inverse moment by an average over pure
product inputs. In this bound
integrate blocks in reverse. Each nonseed white site earmarks one of its $j\ge1$
previously removed edges to carry a density to the black site there.
Write $\rho_{m,k}=GG^*/\Tr(GG^*)$ for an $m\times k$ standard complex
Gaussian $G$. Each earmarked edge may deliver an independent
$\rho_{D,2}$ to its recipient, in the upper bound for the inverse
moment. Here independence includes the scalar costs through the
sending block and the other pending directions. To see the statement,
condition on the incoming directions, regard every remaining pure
input as fixed, and purify all physical and mixed indices. Separate
the block's squared norm from its unit output vector. The joint law,
also conditional on the squared norm, is unitary invariant on the
white physical factor together with all its outgoing legs. Keep the
physical factor and the earmarked leg. Split each of the other
outgoing legs against its fresh neighboring Gaussian by Schmidt
decomposition: the Gaussian slices are independent, their positive
covariances add, and convexity of the inverse moment allows a
single Schmidt direction drawn with its squared weight. Distinct
outgoing legs of this singleton or dimer meet distinct fresh sites
on the square lattice; addition of previously delivered inputs on
their other legs preserves the comparison. At the inactive seed
the partial trace gives the same convex combination. The Schmidt
choices can be made covariant, using Haar bases in degenerate
eigenspaces. The unitary group on the retained $pD$ directions acts
trivially on every split-off leg and preserves the squared norm.
After tracing remaining purifying indices, use a spectrally weighted
eigenvector on the $pD$ space by convexity. Its conditional law is
Haar, including after the split-off directions have been selected.
Its virtual marginal has law $\rho_{D,p}$. To reduce to two physical
rows, split a Gaussian purification into columns and choose a pair
with probability proportional to the sum of its two squared radii.
The normalized Gram of the pair has conditional average equal to the
original density, and its direction is independent of the pair
radius. Jensen therefore permits $\rho_{D,2}$. The unprocessed
Gaussians retain their law. This proves the claimed sequential
comparison, including when gifts from several blocks arrive at one
site. Gifts incident to the finitely many seed sites may be dropped
by convexity. Fully traced physical row counts elsewhere may also
be lowered to two by the usual Gaussian convex ordering.

\emph{Keeping the spectrum on the internal bond.}
Let $h$ independent directions arrive at the black end of a dimer.
The effective black row count is $a=p_A D^i$, and the white column
count is $b=p_B D^j$, with $p_B=2$ and $p_A=1$ or $2$ after the
above reductions. The dimer with no gifts has Gaussian matrices
of sizes $a\times D$ and $D\times b$. Conditional on the white
matrix, diagonalize its virtual Gram, and diagonalize each of the
$h$ incoming directions on its own leg. The Gaussian slices at
the black endpoint in the product eigenbasis are independent.
The two nonzero eigenvalues of an incoming direction have the
spectrum of $\rho_{2,D}$. Consequently set
\[
 m=D2^h,\qquad
 \Theta=\rho_{D,b}\otimes\rho_{2,D}^{(1)}\otimes\cdots\otimes\rho_{2,D}^{(h)}.
\]
All factors are independent. With $R_k$ denoting a mean-one Gamma
variable of shape $k$, the scalar readout has distribution
$R_{Db}Y$, where, given the eigenvalues $\theta_i$ of $\Theta$,
$Y=\sum_{i=1}^m\theta_i R_a^{(i)}$ with i.i.d.\ slices independent
of the white radius. Also $Y=R_{am}X$, where $R_{am}$ is independent
of $X=m\Tr(\rho_{m,a}\Theta)$. For a singleton take $m=2^h$,
omit $\rho_{D,b}$ and the white radius, and use its own row count $a$.
Only black sites receive gifts.

Here are the finite-moment details of the certificate. For a partition
$\mu$ put $p_\mu(\rho)=\prod_{j\in\mu}\Tr(\rho^j)$ and
$z_\mu=\prod_{j\ge1} j^{n_j}n_j!$, where $n_j$ is the multiplicity
of $j$. The conditional Gamma cumulants and independence of the
factors give
\[
 \E(Y-1)^u=\sum_{\substack{\mu\vdash u\\n_1=0}}
 \frac{u!}{z_\mu}a^{\ell(\mu)-u}
 \E p_\mu(\rho_{D,b})\,[\E p_\mu(\rho_{2,D})]^h .
\]
Omit the first trace moment for a singleton. For $s=|\mu|$,
Schur--Weyl duality and Gaussian Wick pairing give
\[
 \E p_\mu(\rho_{m,k})=
 \frac1{(mk)_s}\sum_{\lambda\vdash s}\chi^\lambda(\mu)
 \prod_{z\in\lambda}\frac{(m+c(z))(k+c(z))}{h(z)},
\]
where $(x)_s$ is rising, $c(z)$ is a cell content and $h(z)$ its
hook length. Indeed the unnormalized Gaussian tensor moment is the
permutation sum with weight $k^{\#\mathrm{cycles}}$. Its scalar on
the $\lambda$ isotypic component is $\prod_z(k+c(z))$; the unitary
multiplicity is the hook-content dimension at $m$. Dividing by the
independent radial moment gives the display. Thus ordinary binomial
translation and division of each $j$th raw moment by $\E R_{am}^j$
give all central moments of $X$ through order sixteen.

The checker expands $x^{-q}$ through degree seven at $1$.
On $0<x\le m$ its eighth-order integral remainder is bounded
by $m^{3-q}$ times the remainder for $x^{-3}$, since the absolute
eighth derivatives obey this bound throughout the integration
interval. The latter remainder is
$(1-x)^8\sum_{j=0}^2\binom{7+j}{j}x^{j-3}$.
Each remainder term is bounded in expectation by Cauchy--Schwarz,
using $\E(1-X)^{16}$ and a negative moment of order at most six.
For any fixed trace-one $\Theta$, splitting into pure directions
gives $\E X^{-k}\le\E\big[(m\,\mathrm{Beta}(a,(m-1)a))^{-k}\big]$
(with the constant angular factor at $m=1$). Alternatively,
for a dimer split every donated density into pure directions
and retain the internal Wishart spectrum. Exchanging Gaussian ends,
the resulting $Y$ is a shape-$aD$ radius times the overlap of
$\rho_{D,b}$ with a trace-one state. Therefore another bound is
\[
 \frac{\E R_{aD}^{-k}}{\E R_{am}^{-k}}\,
 \E\big[(D\,\mathrm{Beta}(b,(D-1)b))^{-k}\big].
\]
The required moments are finite at $D=7$, including $a=7$.
For the radial $q$th inverse moment the verifier uses the Gamma
recurrence from shape $n$ to $\max(n,2048)$ and logarithmic
convexity between integer moments two and three there.

\emph{Counting the joint costs.}
Each white nonseed vertex sends one direction. A black endpoint
with $i$ previously removed external neighbors and $e\in\{0,1\}$
internal dimer edges can receive at most $\deg_{H}(x)-i-e$.
Use $\deg_{N[S]}(x)$ as a local upper bound. The sum of the
external counts $i$ plus one per dimer is $|E(H)|+O(1)$, which is
at least the number of distinct sides of selected squares up to the
seed error. These constraints and the two color counts of the
vertices of $H$ are shared by the two denominator estimates. Interpolate
the polygon counts with the strip laws of
Section~\ref{ext:sec:checkerboardquarter}, alternating kernels with
the checkerboard phase on two- or three-row strips and taking
$v_c(a,b,x)=\sum_{y\in b}P_c(x,y)$. Average over the
identity and anti-diagonal reflection, which preserve the selected
squares. Oriented translate differences of strip potentials sum to
zero. The $14$ spin rows on $148$ orbits, $27$ singleton or dimer
charges, and $1636$ oriented windows give the full-color sampling
base of Table~\ref{tab:checkerboardbases}.
\end{proof}
\subsection{Averaging the two choices of sending color}
\label{ext:sec:symmetricgifts}
\begin{corollary}[Denser measurement sets at bond dimension six]
\label{ext:cor:symmetricgifts}
Fix $p\ge2$, $D\ge6$ on the square torus of side $L\ge3$ under the original independent
Gaussian law. Pairwise graph distance at least $5$ suffices for the
true joint Born sampler of Theorem~\ref{ext:thm:directbornsix}.
The same separation suffices for the mean absolute log cross-ratio
bound and relative prescribed-outcome approximation of
Theorem~\ref{ext:thm:checkerboardsixprofiles}, including projected holes.
If $3\mid L$, both conclusions hold on a full translate of
$(3\mathbb Z)^2$. The sampling guarantees extend to preselected protocols
choosing sites, bases and a stopping time from previous outcomes
while maintaining the stated geometry.
\end{corollary}
\begin{proof}[Proof of Corollary~\ref{ext:cor:symmetricgifts}]
Consider the support $S$, its nonleaf neighborhood $H$, and the
square-growth order in Section~\ref{ext:sec:checkerboardsixprofiles}.
Keep its eight-slot kernel, seeds and separate mixed orders for
prescribed outcomes. We refine the inverse costs at $q=8/3$.
The ranks in this proof distinguish the potential measurement sites
from the sites guaranteed to be traced. They need not correspond
to the two graph colors.

First choose one parity of the square lattice to send density
matrices and the other to receive them, as in
Section~\ref{ext:sec:checkerboardseven}. Each guaranteed traced
vertex of the sending parity sends one independent $\rho_{D,2}$
to an earlier vertex. Ignore any potential measurement site on
the sending parity, including in the fully traced denominator.
For a given block with its receiving endpoint first, use the
joint spectral cost of that section. Its row count is
$a=p_A D^i$, and a dimer has column count $b=p_BD^j$ at the
other endpoint. In the mixed denominator take $p_A,p_B$ equal
to one at a possible measurement and two elsewhere; in the
fully traced denominator both equal two. For a singleton of the
sending parity the number of incoming densities is zero.

The inverse moment of either complete cavity has a conditional
upper bound for each choice of sending parity. Take the geometric
mean of these two bounds. Fix one geometric orientation of each
dimer throughout this comparison, putting the potential measurement
site first if there is one. For each operation type, exactly half
its total weight has the first end on the receiving parity and
half on the sending parity. This statement also distinguishes the
two ends of a dimer with both sites traced. The weight at incoming
count $h$ is allowed to differ in the two choices. The sum of all
incoming counts is one half the number of guaranteed traced
vertices in $H$, up to the initial square. For any given local
rank and $k=2,3,4$, the number of receiving vertices requiring
$i+e+h\ge k$ is at most half the number of that rank in $H$
with $N[S]$-degree at least $k$, with $e$ the internal dimer-edge
indicator. These relations hold separately in either cavity. They
follow by counting the two choices of parity on the very same
geometric order.

For odd $L$ choose a horizontal and a vertical cut across the torus,
with $O(|H|/L)$ edges incident to $H$ across them, by averaging
the cut positions. Checkerboard parity is consistent away from these
edges. Omit gifts crossing a cut and treat the blocks touching a cut
edge by bounded unrefined prices. At most $O(|S|/L)$ endpoint,
orientation and gift counts are then exceptional. This contributes
the same allowed factor $C_0^{|S|/L}$ as the spin lift. The initial
square accounts for $O(1)$ exceptions in all cases.

The cost checked at $D=6$, $p=2$ bounds every larger integer
dimension. For each donated direction use its equivalent independent
qubit density $\rho_{2,D}$ inside the Gaussian readout. As a
function of one such density, with the Gaussian purification and
all other factors fixed, the scalar readout is positive and linear.
For $D\ge6$, select six of its Gaussian columns with probability
proportional to their total squared radius. The resulting normalized
Gram has conditional mean the original density and marginal law
$\rho_{2,6}$. Thus conditional Jensen lowers each shape $D$ to
six in an upper bound for an inverse moment. The black and white
counts $a,b$ can be lowered separately, since the readout is an
average of i.i.d.\ Gaussian row or column contributions conditionally
on the opposite tensor. Finally, conditional on the internal
$D\times b$ matrix $K$, the Gaussian output vectors at the
receiving site have covariance $K^*K/D$ after normalization.
The readout is linear in this covariance at fixed new standard
Gaussian vectors and donated densities. The covariance is an
average of $D$ i.i.d.\ positive rank-one matrices, which gives the
same decreasing inverse-moment comparison in the internal dimension.
The monotone eight-slot kernel is the one verified in
Section~\ref{ext:sec:checkerboardsixprofiles}.

For arbitrary separated sets use the marked windows and the
uncolored shape laws of that section. The radius-two diamonds
centered on the relevant marks are disjoint at spacing five. Hence
their total intersection with $N[S]\setminus S$ is at most
$|N[S]\setminus S|$. The marked window counts each such pair of
relative offset $(a,b)$ in $(3-|a|)(3-|b|)$ placements, giving a
local expression for this additional constraint. For the period-three
translate use the actual phase modulo three in the window
translate identities and in the shape laws. The $90$ oriented block
charges and $1742$ marked or $1897$ phase windows give the entries
in Table~\ref{tab:checkerboardbases}. For a fixed $S$ the normalized
shape weights are independent of the realized marks or use only the
preselected grid, and the two coloring cuts may also be chosen from
$S$ alone. The exterior history average therefore applies.
\end{proof}
\subsection{Prescribed outcomes on a period-three grid}
\label{ext:sec:radialgrid}
\begin{proof}[Proof of the period-three prescribed bound in Corollary~\ref{ext:cor:symmetricgifts}]
At every ordinary site of a fixed prescribed comparison, divide its
Gaussian Gram by its normalized virtual trace. The resulting positive
matrix $V$ on $\mathbb C^{D^4}$ has normalized trace one. If its
physical rank is $p_x$, the removed scalar $R$ is independent of $V$
and has the mean-one Gamma law of shape $m=p_xD^4$. The mixed
cross ratio is invariant under these separate site scalings. For a
prescribed outcome probability the ratios of the removed scalars
are known from the input and can be restored exactly. Work first at
$D=6$, with the support $S$ and its nonleaf neighborhood $H$ from
Section~\ref{ext:sec:symmetricgifts}.

At each ordinary site, the coefficient of $V\otimes V-I\otimes I$
with all incident labels zero vanishes. Hence in each of the four
copies of a nonzero support term at least one of its paired labels
at each site in $S$ is nonzero. With these flags fixed the tensor
identity has zero coefficient there. The uncentered eight-slot
spherical moment now supplies, relative to its Gaussian Wick sum,
exactly
\[
 a_8(m)=\frac{m^8}{m(m+1)\cdots(m+7)}.
\]
This factor is common to the entire constrained sum, before taking
absolute values. A permutation fixing both slots of any one pair
has a vanishing single-cycle trace, so the earlier positive bond
kernel still bounds the sum after the constraints are dropped.
The two hole tensors have bounded costs. Thus each nonhole site
in $S$ contributes an extra $\tfrac14\log a_8(m)$ to the logarithmic
price. For fixed surviving spin $s$ the physical factor is
$p_x^{-|s|}a_8(p_xD^4)$. Its logarithmic derivative with respect
to $p_x$ has sign given by
$-|s|+\sum_{j=0}^7j/(p_xD^4+j)<0$, since $|s|\ge2$ and $D=6$.
Consequently take $p_x=1$ on the potential measurement grid and
$p_x=2$ elsewhere for this bound.

For each cavity condition on its exterior. Pad inactive sites of $H$
by independent spherical mean-identity Grams using conditional Jensen.
The absent seed at the opposite hole may instead be left absent at
bounded cost. The inverse power of the resulting scalar is separately
convex in each Gram. If $p_x$ exceeds its required value, choose a
subset of the physical rows of the desired cardinality, weighting
each such subset by its squared radius. The normalized sub-Gram
has conditional mean $V$ and has the usual normalized Wishart law
of the smaller rank, since its direction and radius are independent.
This gives the same comparison to ranks one and two for each
inverse factor. Restore independent mean-one Gamma radii of shapes
$m=p_xD^4$ to the reduced Grams. With $q=8/3$, the Gaussian inverse
moment equals the spherical inverse moment times
$\prod_{x\in H}C_q(m_x)$, up to the bounded seed constants, where
$C_q(m)=m^q\Gamma(m-q)/\Gamma(m)$. Thus the existing Gaussian
cavity estimate gives the additional log price
$-\tfrac34\sum_{x\in H}\log C_q(m_x)$ for the two prescribed
cavities together, even when their deletion orders differ.

For $m>q$ and $\psi=(\log\Gamma)'$, Taylor's integral formula gives
\[
 \log C_q(m)=q(\log m-\psi(m))+
 \int_0^q(q-t)\psi'(m-t)\,dt\ \ge\ \frac{q(q+1)}{2m}.
\]
Indeed $1/x-\log(1+1/x)\ge1/[2x(x+1)]$ and the digamma series
then gives $\log m-\psi(m)\ge1/(2m)$ by telescoping.
The series for $\psi'(m-t)$ dominates the integral of
$(m-t+x)^{-2}$ on $x\ge0$, hence is at least $1/m$.

The two displayed radial factors are applied to the same $1897$
periodic window types and $90$ oriented Gaussian block charges as
in Section~\ref{ext:sec:symmetricgifts}. For $D\ge7$ use the Gaussian block and spin estimates at six
from that section with the stronger boundary price $7^{-b/2}$.
The two period-three prescribed bases appear in
Table~\ref{tab:checkerboardbases}.
\end{proof}
\subsection{A local bound for the checkerboard cavity at seven}
\label{ext:sec:checkerboardsevenrouting}
\begin{lemma}[Cavity charge after averaging the donated directions]
\label{ext:lem:checkerboardsevenrouting}
Take $D=7$, $p\ge2$ and either mixed Gaussian cavity from the
prescribed-outcome comparison on one checkerboard color. Use its
connected support $S$ and selected square faces from
Section~\ref{ext:sec:checkerboardseven}; $H$ is the union of
their sites. Write $B,W$ for the numbers of black and white sites
in $H$, with all possible measurements on black. Let $e$ be the
number of distinct edges of the selected faces, and $n_j$ the
number of black sites incident to at least $j$ of these edges.
In the fourth-activity-moment estimate, the Gaussian inverse
charge for the two mixed cavities together has log upper bound
\[
 \frac{1153850B+319560W-77970e-114444n_3-81650n_4}{10^7}
       +O(1+|S|/L).
\]
The constants are uniform in the fixed prescribed outcome, including
when both holes are measured. The spherical radial charges of
Section~\ref{ext:sec:radialgrid} may be applied in addition.
\end{lemma}

\begin{proof}
Use the order growing $H$ from its seed square, starting each cavity
at its own absent opposite hole. A white site with $j$ earlier black
neighbors outside its own block can send its independent normalized
Wishart direction to any one of them by the conditional Gaussian
comparison of Section~\ref{ext:sec:checkerboardseven}. For each
white site choose its recipient independently and uniformly from
these $j$ neighbors. Every deterministic choice already bounds the
same conditional inverse moment. Thus the mean of their log bounds
also bounds its logarithm. This averaging requires no independence
between the resulting charges at different recipients.

At a black site let $m_j$ count later white neighbors offering it
as one of $j$ possible recipients. Conditional on the growth order,
the probability of receiving $h$ directions is the coefficient of
$z^h$ in $\prod_{j=1}^4(1-1/j+z/j)^{m_j}$. The $m_j$ count
distinct white sites. In the sum over all black sites, $\sum m_j$
equals $j$ times the number of white sites with that many possible
recipients. A black site with $i$ earlier neighbors outside its
block has actual degree in $H$ equal to $i+\ell+\sum_jm_j$,
where $\ell$ is one in a dimer and zero in a singleton. Summing
$i$ over both colors and adding one per dimer counts every edge
of the induced graph $H$ once, so this sum is at least $e$.
Seed sites and the $O(1+|S|/L)$ cut incidences can be discarded
at fixed cost as in that section.

For an operation with receiving rank class $c\in\{0,1\}$ and
$i$ earlier external neighbors, put $a=(1+c)7^i$. Its white
partner in a dimer supplies $b=2\cdot 7^j$; a singleton has
$b=0$. Conditional on $h$ directions, use the Gaussian inverse
moment at $q=8/3$ in Section~\ref{ext:sec:checkerboardseven},
with one refinement to its angular estimate. In the notation there
replace $X$ by $X/t$, for a rational center $t$ with $0<t\le M$,
and use the even Taylor order $12$. Its central moments follow by
expanding $(X-1+1-t)^k/t^k$. The even inverse moments of $X/t$
are those of $X$ multiplied by $t^k$, its upper endpoint is $M/t$,
and its final inverse estimate is multiplied by $t^{-q}$. The same
integral remainder comparison and Cauchy--Schwarz therefore apply.

For the Gaussian radii use the exact Gamma recurrence from a shape
$N\ge8192$. In the integral formula of Section~\ref{ext:sec:radialgrid},
$1/x-\log(1+1/x)\le1/(2x^2)$ and
$\psi'(x)\le1/x+1/x^2$ yield
\[
 \log C_q(N)\le u=\tfrac q2(N^{-1}+N^{-2})+
   \tfrac{q^2}{2}\big[(N-q)^{-1}+(N-q)^{-2}\big].
\]
Here $u<1$, and $e^u\le1+u+u^2/[2(1-u/3)]$ by the exponential
series. This gives a rational upper endpoint for the recurrence.

The integer verifier \path{checkerboard_seven_routing_check.py}
checks all $87$ block and offer types with the probabilities above.
For each it bounds $3/4$ times the mean log Gaussian inverse charge
by the stated vertex and edge charges, using the actual black degree
for the two threshold counts. Four auxiliary coefficients multiply
$m_j-j$ times the corresponding white source contribution, meaning
that a black site contributes $m_j$ and a white source contributes
$-j$. These coefficients are $(-265692,-107332,-38148,0)/10^7$;
the aggregate of each auxiliary charge vanishes by the offer count.
Replacing the actual degree by the degree from the selected faces
in the two subtracted terms preserves the bound. Each of the two
cavities appears with exponent $3/8$, so averaging the two estimates
at exponent $3/4$ gives the displayed charge, regardless of the
two deletion orders.
\end{proof}
\subsection{Prescribed outcomes across the complete checkerboard at seven}
\label{ext:sec:checkerboardseventree}
\begin{corollary}[Prescribed outcomes on a complete checkerboard at bond dimension seven]
\label{ext:cor:checkerboardsevenfixed}
Let $L\ge4$ be even, $p\ge2$ and $D\ge7$ fixed. For any subset of either
checkerboard color and any unit directions fixed before the Gaussian draw,
the prescribed-outcome guarantees of Theorem~\ref{ext:thm:densebath}(i)--(ii)
hold. In particular, the original-law mean absolute log cross-ratio decays
exponentially with the distance between the holes, including projected
holes. The constants are uniform in the torus, the active set and the
prescribed directions.
\end{corollary}
\begin{proof}[Proof of Corollary~\ref{ext:cor:checkerboardsevenfixed}]
Corollary~\ref{ext:cor:checkerboardfixed} covers $D\ge8$. Fix $D=7$.
Use the two-hole determinant and its fourth activity moment as in
Section~\ref{ext:sec:checkerboardfixed}. Both cavity ratios carry
inverse moment $8/3$ and each has H\"older weight $3/8$.
For a connecting support $S$ of size $n$, use the selected-face
neighborhood $H$ of Section~\ref{ext:sec:checkerboardseven}.
Let $c=0$ on the color that may be measured and $c=1$ on the traced color.
The local cavity bound is Lemma~\ref{ext:lem:checkerboardsevenrouting}.
Apply the spherical reduction of Section~\ref{ext:sec:radialgrid},
with $m_x=(1+c_x)7^4$. It gives the extra log costs
$\tfrac14\log a_8(m_x)$ on $S$ and
$-\tfrac34(8/3)(11/3)/(2m_x)$ on $H$. Its physical-row reduction
holds here since $\sum_{j=0}^7 j/(m_x+j)<2$.
The exceptional hole tensors cost a size-independent factor.

\paragraph{Spin sum on a spanning tree.}
Use the paired-bond kernel $K(x,y)$ of
Section~\ref{ext:sec:checkerboardquarterfixed} at $D=7$, on all $37577$
spins before grouping by pair symmetries. Extract $7^{-b/2}$ from the
fourth root, where $b$ is the number of boundary edges.
At a site $v$ of degree $d_v$ the remaining vertex weight is
$h_v(y)=(1+c_v)^{-|y|}7^{(2-|y|)(4-d_v)}$.
Open the support to its connected planar lift as in
Section~\ref{fd:sec:toruspeeling}.

Choose a uniform spanning tree of the lift, orient it away from a
fixed root, and write $a_{uv}$ for the probability that $u$ is the
parent of $v$. Put $t_e=1/(a_{uv}+a_{vu})$ on $e=uv$.
For a positive gauge $g_v$ depending on color and degree, define
\[
 C_{uv}(t)=\frac14\max_x
 \log\frac{\sum_y h_v(y) K(x,y)^t g_v(y)^{d_v-t}}{g_u(x)^t}.
\]
The log fourth-root spin sum is at most a bounded root term plus
$\sum_{u\to v}a_{uv}C_{uv}(t_e)$. Indeed, for the spin Gibbs law,
its joint entropy is at most the root entropy plus the sum of the
child entropies conditional on their parents in each tree.
Average over the tree. The energy of an edge splits between its
orientations with coefficients $a_{uv}t_e$ and $a_{vu}t_e$, which
sum to one. The Gibbs variational inequality on each conditional
law gives the displayed row. The gauges cancel at each nonroot
vertex by $\sum_u a_{uv}=1$ and
$\sum_u(a_{uv}+a_{vu})t_{uv}=d_v$. At the root the remaining
term is $\tfrac14\log\sum_x h_r(x)g_r(x)^{d_r}$.
This reasoning also holds for zero kernel entries by continuity.
The certificate takes a convex combination of the bounds from two
positive gauges, each valid for the same spin sum.

The tree edge probability is the effective resistance across $e$
for unit-conductance bonds, by the matrix-tree determinant.
Thus $t_e$ is the effective conductance. A finite planar square
subgraph has $1\le t_e\le2$: embed it in growing square tori and
apply Rayleigh monotonicity, using the equal edge inclusion
probabilities $(N-1)/(2N)$ there. Take the $3\times4$ rectangle
centered on $e$, transposed for a vertical edge. The occupied
component inside the rectangle gives a lower conductance.
For an upper bound allow all sites outside the rectangle and wire
together all vertices outside a fixed larger box. The energy of
any voltage equal to one and zero at the two ends is an upper bound
on this conductance. The verifier solves the small interior problem
over the rationals and evaluates an integer trial voltage for the
wired problem. A visible leaf gives $t_e=1$. These bounds give
endpoints in $\{16,\ldots,32\}/16$ enclosing $t_e$.
Convexity of $C_{uv}$ permits linear interpolation at those
endpoints. The two resulting masses preserve both $a_{uv}$ and
$a_{uv}t_e$. At most $O(1+n/L)$ roots and neighborhoods of missing
lift edges have to be priced separately. Away from these, every
path inside the rectangle connected to $e$ lifts, and absent sites
in the torus window are absent in the lift. These two facts suffice
for the lower and upper conductance estimates, respectively.

\paragraph{Summation over connected supports.}
Use the polygon and strip laws of Section~\ref{ext:sec:checkerboardseven}
with the positive end weights of Section~\ref{ext:sec:checkerboardquarter}. Their geometric mean with the
fixed rational coefficients in the certificate has total weight
bounded by a polynomial in $n$ times $\exp(O(1+n/L))$ for the
rooted supports of size $n$. This follows by H\"older from the
individual shape-counting bounds. The directed $3\times3$ windows
price the two cavity ratios, the radial factors, the boundary and
these shape laws. For the tree calculation average the measures
of the horizontal and vertical rectangles over reflections.
Their $3\times3$ end marginals, after square symmetries, agree
with the corresponding site counts. Translated differences of
window marginals sum to zero. The rotated marginal of the left
square equals its unrotated one after orientation and reflection
averaging. Each unoriented edge contributes one unit of the
interpolated $a_{uv}t_e$ masses, and each nonroot vertex one unit
of the incoming masses.

The verifier \path{checkerboard_tree_shape_check.py} tests a
rational linear inequality on every directed site window, rectangle
and oriented endpoint power. In the sum of these inequalities,
the marginal differences and the two tree constraints just
described cancel. The geometric inequalities for perimeter,
exterior neighbors and Euler characteristic are those of
Section~\ref{ext:sec:checkerboardseven}; their multipliers
are nonnegative. The area multiplier is $-0.00024$.
The residual in each column is at most $10^{-7}$. Nontrivial
site and rectangle centers lie within the respective windows
enlarged by one lattice step from $S$, giving at most $25n$ and
$30n$ occurrences. The interpolated incoming masses sum to
$n-1$ on the lift. After the root and cut corrections, the
ratio of the support cost to the shape-counting weight is at
most $\exp[-0.00022 n+O(1+n/L)]$.
The rectangle enumeration assumes $n\ge3$. For $n=2$ the holes are
adjacent and the fixed-size seed bound is absorbed in the prefactor.
The checker enumerates $1636$ site windows, $6596$ rectangles,
and $2632$ oriented transition columns over $148$ spin orbits.
All powers and logarithms used in the inequalities have rational
one-sided enclosures.

This yields the prescribed-outcome base in Table~\ref{tab:checkerboardbases}.
\end{proof}
\subsection{Single-site comparison at a measurement prefix}
\label{fd:sec:checker6local}
On the square torus with $L\ge3$, $p,D\ge2$ and independent standard
complex Gaussian tensors, fix the measurement sites, their order and
orthonormal bases before the tensor draw. At the next site $v$
compare the full conditional distribution with that on its radius-$r$
ball, using the same prefix outcomes inside the ball.
Each imposed outcome carries $p$ times its single-slice Gram.  Write
$F_h(H)$ for the full contraction with prefix $h$ and inactive sites
$H$, and $F_0(H)$ for its completely traced counterpart.  Then
$\omega_H=F_h(H)/F_0(H)$ has uniform-prefix average one for every
sample, even if $H$ contains some prefix sites.  With $Q$ a set of
exposed virtual legs, write $\rho_Q,\rho'_Q$ for the normalized
full and ball marginals when $H$ is inactive. All other cut legs are
traced separately. Set
\[
 e(H,Q)=\mathbb E_{h,G}\,\omega_H
       \|\Pi_Q(\rho_Q-\rho'_Q)\|_2^2,\qquad e(H,\varnothing)=0 ,
\]
where $\Pi_Q$ is the product of the fine-leg traceless projections.
Here $h$ is uniform and independent of the original Gaussian tensors.
For a prescribed outcome use the same squared error with fixed $h$ and
weight one. In both cases the deleted sites are chosen using only the
selected legs and geometry.

\paragraph{The common prefix weight.}
Choose an interior endpoint $x$. Its $o\ge1$ selected legs form $O$,
its $c$ other cut legs are traced, and $P$ consists of its
$i=4-o-c$ remaining input legs. Set $R=Q\setminus O$ and
$H'=H\cup\{x\}$.  In the two networks with $H'$ inactive the
normalized states on $P\cup R$ are denoted by $T,T'$, and the fully
traced full network supplies its own normalized input $U$ on $P$.
Conditional on the remaining tensors and fixed $h$, these three
states are independent of the fresh tensor at $x$. Let $p_t$ be one
at a projected site and $p$ at an unmeasured one. Put
\[
 a=p_tD^c,\qquad k=p_tD^{o+c},\qquad k_0=pD^{o+c}.
\]
On the $k$ retained rows the map is
$W(M)=G M G^*/k$ (tensored by identity on $R$), followed by a
partial trace over the $a$ output bath coordinates to form $X(M)$.
The full map $X_0$ uses $k_0$ rows of the same Gaussian, normalized
by $k_0$. Write $\Delta=T-T'$, $z=\Tr X(T)$,
$z'=\Tr X(T')$, $z_0=\Tr X_0(U)$ and $z_\Delta=\Tr X(\Delta)$.
Contraction on the cut gives $\omega_H=\omega_{H'}z/z_0$, hence
\begin{equation}
 e(H,Q)=\mathbb E_{h,G}\frac{\omega_{H'}}{zz_0}
 \left\|\Pi_Q X(\Delta)-z_\Delta\,\Pi_Q X(T')/z'\right\|_2^2 .
 \label{fd:eq:checker6delete}
\end{equation}
For a prescribed outcome subtract $X(T')/z'$ from $X(T)/z$ directly.
The squared difference has the same numerator as~\eqref{fd:eq:checker6delete}
with factor $1/z^2$.
The two squared input errors used below are
\begin{align}
 V&=\mathbb E\,\omega_{H'}\|\Pi_R\Delta\|_2^2
   =\sum_{J\subseteq P}D^{-|P\setminus J|}e(H',R\cup J),\nonumber\\
 U_1&=\mathbb E\,\omega_{H'}\|\Delta_P\|_2^2
   =\sum_{J\subseteq P}D^{-|P\setminus J|}e(H',J).
 \label{fd:eq:checker6children}
\end{align}
Here $\Delta_P=\Tr_R\Delta$.  Each identity is Hilbert--Schmidt
orthogonality of the fine-leg trace and traceless projections.
The omitted legs truly are traced in the remaining network with $x$
already deleted. Both sums use $\omega_{H'}$ for sampling and weight one
for a fixed outcome.
The next chosen site may meet an earlier unselected portion of the cut.

\paragraph{Endpoint Haar averages and squared prices.}
At $x$ an independent row rotation on the retained $k$ rows preserves
$z,z',z_0,z_\Delta$. At a projected site it acts by identity on the
unused physical slices. Its two-copy twirl gives the squared factor
\[
 f_x=\frac{a(D^2-1)^o}{k^2-1}
\]
from the full-row traceless component after tracing the bath and
projecting every selected virtual leg. Indeed each of the
$(D^2-1)^o$ unit Hilbert--Schmidt probes lifts as $M\otimes I_a$ of
squared norm $a$. At a spectator endpoint $y$ with $s_y$ selected
and $c_y$ previously traced legs use the analogous $f_y$ on those
legs and its retained physical rows, and put $h_R=\prod_y f_y$.
The rotation excludes every leg pointing to $x$, including when $y$
is also an input neighbor. Thus $\omega_{H'}$ and the three scalar
readouts are invariant under these rotations. In the ball, an
inactive endpoint supplies identity on its selected legs and makes
its projected term vanish. For a positive joint state of trace $b$,
the spectator twirls bound its mean squared projected norm by
$h_R b^2$, by using the contraction of each full traceless projection.
In particular $e(H,Q)\le4\prod_y f_y$ (the product here is over all
selected endpoints), by the two state bounds and
$\mathbb E_h\omega_H=1$.

For $i>0$ and $k>2$, put $C_j=j^2/[(j-1)(j-2)]$ and
\begin{align}
 A&=f_x(1-k^{-2})\sqrt{C_kC_{k_0}},\nonumber\\
 B&=\frac{f_x}{k}
       \sqrt{C_k C_{k_0}(1+2/k)(1+2/k_0)} .
 \label{fd:eq:checker6AB}
\end{align}
The two squares on the right of~\eqref{fd:eq:checker6delete} are bounded
by $AV$ and $B h_R U_1$. For the prescribed-outcome factor $1/z^2$,
use $k_0=k$ in these coefficients. For $1/(zz_0)$ apply
Cauchy--Schwarz to the two denominators. Separately for $z^{-2}$ and $z_0^{-2}$,
the Laplace tilt has a common covariance at most identity on each
participating row. A traceless row probe eliminates the tilted mean.
Its Wick variance on each Hermitian spectator coordinate costs at
most its unweighted variance, which before multiplication by $f_x$
is $(1-k^{-2})\|\Pi_R\Delta\|_2^2$ after summing all probes. Each
inverse-square mass is at most $C_j$ by gamma convexity. For the
second bound, the scalar $z_\Delta$ has centered Gaussian
coefficient of squared Hilbert--Schmidt norm $\|\Delta_P\|_2^2/k$.
In the inverse-square tilt of a $j$-row trace use the centered
quadratic estimate~\eqref{fd:eq:branchscalar}, with factor
$C_j(1+2/j)$. For $z_0$ the unused slice coefficients in
$z_\Delta$ are zero, so the same Gram bound restricts to the
participating coordinates. Combine the denominators by Cauchy--Schwarz
and use the just established Haar bounds on the normalized positive output.
If $i=0$, the local normalized state is a common tensor factor. The
Born weight gains the ratio of the retained to the full normalized row
masses, of mean one by exchangeability and independent of the retained
Haar direction. For either weighting the price is at most
$f_x(1-1/k)e(H',R)$ and vanishes for $R=\varnothing$.

\paragraph{The signed cross term.}
For the Born-weighted comparison with $i>0$ and $k>2$, the
checkerboard proof uses the sharper bound
\begin{equation}
 \begin{aligned}
 e(H,Q)&\le AV+B h_R U_1+2g\sqrt{Vh_R U_1},\\
 g&=\min\{\sqrt{AB},\,373A/(100k)\}.
 \end{aligned}
 \label{fd:eq:checker6signed}
\end{equation}
We give the signed calculation because bounding the two terms by
Minkowski alone loses the second choice in the minimum. Use the
positive Laplace integrals for $(zz_0z')^{-1}$ in the inner product
from~\eqref{fd:eq:checker6delete}. At fixed tilt the selected rows
have common covariance $C\preceq I$. Expand $\Pi_R\Delta,\Pi_RT'$
in Hermitian orthonormal spectator coordinates, with corresponding
coefficients $\Delta_j,T'_j$ on the input. Write
$A_j=C^{1/2}\Delta_j C^{1/2}$, $B_j=C^{1/2}T'_j C^{1/2}$,
$A_0=C^{1/2}\Delta_P C^{1/2}$ and $Q_k$ for the single full-row
traceless projection. With standard Gaussian rows after whitening,
Wick's formula gives
\[
 \begin{aligned}
 M_j&=\mathbb E\big[(\Tr W(A_0))\langle Q_kW(A_j),Q_kW(B_j)\rangle\big],\\
 M_j&=(1-k^{-2})\Tr(A_j L_j),\\
 L_j&=(\Tr A_0)B_j+(A_0B_j+B_jA_0)/k ,
 \end{aligned}
\]
where the trace covers the input indices.
For example, the two-copy expectation is
$(1-k^{-2})\Tr(A_j B_j)$. Differentiating its unnormalized
Gaussian tilt by $\exp(s\Tr W(A_0))$ at $s=0$ gives the
$\Tr A_0$ term from the mass and the two ordered products from the
derivative of the common covariance $(I-sA_0/k)^{-1}$.

Set $D_t=I-C$. The operator $B_j\mapsto L_j$ on Hilbert--Schmidt matrices
has norm at most $\|(\Tr A_0)I+2A_0/k\|_{\rm op}$ since each of its
eigenvalues is the average of two eigenvalues of the latter matrix.
For a unit vector $u$, use $\Tr\Delta_P=0$ and
\[
 \left\|-D_t+(2/k)C^{1/2}|u\rangle\langle u|C^{1/2}\right\|_2^2
 \le \Tr D_t^2+4/k^2.
\]
The cross product has the displayed favorable sign. Along a ray of
the three Laplace variables let $t$ be their sum, $\Lambda$ their
combined Gaussian coefficient on all coordinates,
$Z(t)=\det(I+t\Lambda)^{-1}$, and
$S(t)=-tZ'(t)/Z(t)$. The $k$ identical participating rows imply
$S(t)\ge k\Tr D_t$. Thus the bracket operator norm costs at most
$k^{-1}\sqrt{S(t)^2+4}\|\Delta_P\|_2$. The squared coefficients
$A_j$ sum to at most $\|\Pi_R\Delta\|_2^2$. Before spectator projection
the positive whitened $T'$ has trace $b(t)=\Tr(C T'_P)$.
Cauchy--Schwarz in the spectator rotations bounds the other squared
factor by $h_R b(t)^2$ while retaining the actual mean squared
projection of $\Delta$.  For $R=\varnothing$ there is a single spectator coefficient and the squared norm of the positive matrix is at most $b(t)^2$, giving the same bound with $h_R=1$. The reduced states on $P$, the Laplace
mass, and $b(t)$ are invariant under these rotations.

For a fixed ray let $Y$ be its Gaussian readout, so
$Z(t)=\mathbb E e^{-tY}$. Under the positive joint measure
$t^2 e^{-tY}b(t)\,dt\,d\mathbb P(Y)$ we have
$S(t)=\mathbb E[tY\mid t]$. Conditional on $Y$, $tY$ is a
unit-scale shape-three gamma variate tilted by the decreasing function
$b(t)$. Jensen and opposite monotonicity therefore bound the mean
of $\sqrt{S(t)^2+4}$ by
$\mathbb E_{\Gamma(3,1)}\sqrt{G^2+4}<373/100$.
For an elementary upper sum integrate the gamma survival
$e^{-u}(1+u+u^2/2)$ against $d\sqrt{u^2+4}$ from zero to $12$
with step $1/256$ and the left survival value, adding $2$ and the
tail bound $99e^{-12}$. The companion integer checker evaluates this sum.
The mass times $b(t)$ integrates exactly to
$\mathbb E[(zz_0)^{-1}]$, because $b(t)$ is the tilted expectation
of $z'$. Thus the inner product contributes at most
$373 f_x(1-k^{-2})/(100k)$ times the mixed inverse mass and the
product of the two input norms with $\sqrt{h_R}$.
Cauchy--Schwarz in the exterior tensors and prefix completes
\eqref{fd:eq:checker6signed}. In particular a sharper $A$ is valid
in its signed term provided its inverse-mass bound holds for both
squared inputs with their respective orthogonal expansions in
\eqref{fd:eq:checker6children}.

\paragraph{Conversion to the true conditional probability.}
Start at $H=\{v\}$ and reconstruct the squared input difference from
the at most fifteen nonempty subsets on its four cut legs. At the
root use all physical rows for $z(T),z(T')$ and let $x_b(T)$ denote
the positive unit-mean contraction on the slice for the next
outcome $b$. Writing $\Pr_r$ for the ball conditional gives
\[
 \omega_\varnothing|\Pr(b\mid h)-\Pr_r(b\mid h)|
 =\frac{\omega_{\{v\}}}{p z_0}
 \left|x_b(\Delta)-z(\Delta)\frac{x_b(T')}{z(T')}\right|.
\]
Here $x_b(T')/z(T')\le p$ pointwise. The inverse $3/2$ moment of
$z_0$ is bounded by gamma convexity since the root has $p\ge2$
ordinary rows. The third absolute moments of the two linear
readouts on $\Delta$ are bounded by $C\|\Delta\|_1^3$ in fixed
dimension. Conditional H\"older and $\|\Delta\|_1\le D^2\|\Delta\|_2$
therefore bound the mean by $C\mathbb E\omega_{\{v\}}\|\Delta\|_2$.
The latter is bounded by the square root of the corresponding
weighted second moment because $\mathbb E_h\omega_{\{v\}}=1$.
Thus exponential decay of the starting cavity squares gives exponential
decay of the true-history mean one-step total variation.
\subsection{Local moment bounds for the qubit checkerboard}
\label{fd:sec:checker6moments}

We give the coefficients needed in the two finite recursions below.
All norms in this subsection are Hilbert--Schmidt unless indicated.
The active and fully traced row counts are $k$ and $k_0$,
and $f$ is the active endpoint Haar factor defined above.
Three ordinary input neighbors suffice to improve both squares
in~\eqref{fd:eq:checker6delete}.

\paragraph{Purity with the squared error as its weight.}
Suppose a possibly measured black endpoint has one selected leg,
no other cut leg, and three ordinary white input neighbors.
Let $S$ be the normalized marginal on these three legs in either
compared profile or in the fully traced profile. Write $H=\Tr S^2$.
Let $X$ be one orthogonal component of either squared input error
in~\eqref{fd:eq:checker6children}, including its spectator projection
where applicable. With the common exterior prefix measure,
\begin{equation}
 \E[HX]\le .276\,\E X,\qquad
 \E[H^2X]\le .113\,\E X .
 \label{fd:eq:checker6purity}
\end{equation}
The same bounds hold for the purity of any fixed convex mixture
of these marginals, by convexity of the squared norm and its square.

To verify this, insert a Haar rotation on the physical space and
the leg toward the deleted site at each of the three incident white
sites. The unrotated joint input is arbitrary. Tracing these two
coordinates preserves the prefix density and each normalization.
Rotations of this $12$-dimensional space leave the other legs at that
site as side information. Put $d=6$, $a=2$, $f_1=a(d^2-1)/[(ad)^2-1]$.
For $H^l X$ use $2l$ density copies and two signal copies on a leg
selected by the orthogonal component. On the $d$-dimensional leg
the permutation observable swaps the $l$ consecutive density pairs
and multiplies this by $V((2l+1,2l+2))-I/d$ on the signal pair. The physical factor carries the identity. At an unselected leg only
the density copies participate. The signal there has already been traced.

The Haar projection onto the permutation commutant has Gram matrix
$(ad)^{\cyc(\pi^{-1}\sigma)}$. The right-hand side for each term
$V_d(\tau)\otimes I_a$ has entry
$d^{\cyc(\pi^{-1}\tau)}a^{\cyc(\pi)}$.
At a selected leg the incoming signal can first be projected onto the
traceless subspace of all $ad$ coordinates because the output projection
annihilates its local identity. A permutation fixing either signal
copy at that leg consequently gives zero. In a remaining term take the
partial trace on each density copy at all its fixed local coordinates.
Every such marginal still has trace one and squared norm at most one.
Every uncontracted index then occurs on two distinct tensor factors.
The graph form of Cauchy--Schwarz bounds their contraction by the
product of their Hilbert--Schmidt norms. This bound follows by
summing each pairwise index with Cauchy--Schwarz. Once all indices of
a factor have been summed, its bound is the square root of the sum of its
squared entries. Apply the argument to each Hermitian coefficient on
the spectator space and sum. It leaves precisely the squared norm of
the two unrotated signal copies. The two-copy twirl gives $\E X$
as $f_1^j$ times this squared norm, where $j$ is the number of
selected fresh legs.

The sums of absolute Haar coefficients after this division are
\[
\begin{array}{c|cc}
 l&\text{unselected leg}&\text{selected leg}\\ \hline
 1&8/13&109/168\\
 2&512/1287&20876959/45945900 .
\end{array}
\]
They follow by the preceding Gram equation on $S_2,S_4,S_6$.
\path{checkerboard_mixed_purity_check.py} performs the exact
convolutions. Multiply the three appropriate entries in each row.
The products are less than $.274,.094$, respectively, which imply
\eqref{fd:eq:checker6purity}. A common inactive child supplies
$I/d$, with a vanishing signal if selected and a purity factor
$d^{-l}$ otherwise.

\paragraph{The joint inverse moment.}
For a standard complex Gaussian vector $g$, let $Y=g^*\Lambda g$
where $\Lambda\ge0$, $\Tr\Lambda=1$, and each positive eigenvalue
occurs at least $m$ times. With $\rank\Lambda>2$, $P=\Tr\Lambda^2$,
and any traceless Hermitian $D_1$, one has
\begin{equation}
 \E\frac{|g^*D_1g|^2}{Y^2}
 \le \E Y^{-2}
 \left(1+\frac{2(1+1/m)P}{1+P}\right)\|D_1\|^2 .
 \label{fd:eq:checker6jointgram}
\end{equation}
In the eigenbasis of $\Lambda$ put $Z(t)=\det(I+t\Lambda)^{-1}$,
$d_i=t\lambda_i/(1+t\lambda_i)$ and $S_t=\sum_i d_i$.
Off-diagonal probes have at most their unweighted variance under
each Gaussian tilt. Under the mixing measure $d\mu\propto tZ(t)dt$,
the centered diagonal probes have Gram matrix
$\E_\mu[\operatorname{diag}((1-d_i)^2)+dd^{\mathsf T}]$.
Use $dd^{\mathsf T}\preceq\operatorname{diag}(S_t d_i)$ on two
thirds of its last term. Integration of $(t^2d_i Z)'$ gives
$\E_\mu S_t d_i=3\E_\mu d_i-\E_\mu d_i^2$. The Gram norm is
therefore at most $1+\E_\mu(\|d\|^2+\max_i d_i^2)/3$.
The ratios $(d_i/S_t)/\lambda_i$ decrease with positive $\lambda_i$,
so $\|d\|^2\le P S_t^2$ by majorization. Also
$\max d_i^2\le\|d\|^2/m$. Integrating $(t^2 Z)'$ and $(t^2S_t Z)'$
gives $\E_\mu S_t=2$, $\E_\mu S_t^2=6-\E_\mu\|d\|^2$.
All boundary terms vanish by the rank assumption. This proves the claim.
For $P<1/2$, Jensen applied to the convex function
$x\mapsto\log(1+tx)/x$ with weights $\lambda_i$ gives
$\E Y^{-2}\le F_2(P)=[(1-P)(1-2P)]^{-1}$.

Combine $1/(zz_0)$ by integrating
$[\theta z+(1-\theta)z_0]^{-2}$ over $0\le\theta\le1$.
Let $T,U$ be the measured and fully traced input marginals. At
$k=6,k_0=12$ the coefficient in the six chosen rows of the combined
quadratic is $\theta T/6+(1-\theta)U/12$ and in the other six rows
it is $(1-\theta)U/12$. Its total purity satisfies
\[
 \begin{aligned}
 P&\le \zeta P_*,\qquad \zeta=(1+\theta^2)/12,\\
 P_*&=\frac{(\theta+\theta^2)\Tr T^2+(1-\theta)\Tr U^2}
                 {1+\theta^2}.
 \end{aligned}
\]
This follows from $2\Tr(TU)\le\Tr T^2+\Tr U^2$ and also bounds
the unmeasured twelve-row case. The tilted matrix charge is bounded
by $(35/36)F_2(P)$. Equation~\eqref{fd:eq:checker6jointgram}
bounds the scalar charge by $F_2(P)[1+(7/3)P/(1+P)]/6$ before the
spectator factors. Both functions have nonnegative Taylor coefficients,
as $F_2(P)/(1+P)=[(1-P^2)(1-2P)]^{-1}$. For either function with
the row prefactor removed, put $b=f'(0)$, $f(0)=1$.
Equation~\eqref{fd:eq:checker6purity} bounds each $\theta$ integrand
by $1+b\zeta(.276)+[f(\zeta)-1-b\zeta](.113)$.
A rational upper sum over 1000 equal intervals then gives
\begin{equation}
 A<1.0753,\qquad B<.1979
 \label{fd:eq:checker6hardblack}
\end{equation}
for the measured singleton with spectators. The larger full row count
when unmeasured admits the same purity majorants and smaller protected
row variances.
The arithmetic is in \path{checkerboard_joint_ward_check.py}.

\paragraph{A normalized output without spectator legs.}
Write $W(S)=GSG^*/k$, $r(S)=\Tr W(S)$ and $Q_k$ for projection onto
traceless full-row matrices. For a fixed ordinary input $U$ consider
\[
 \Phi(S)=\E\frac{\|Q_k W(S)\|^2}{r(S)z_0(U)} .
\]
The Bregman divergence of $(a,x)\mapsto\|x\|^2/a$ at $(a,x),(b,y)$
equals $a\|x/a-y/b\|^2$. Since $z_0(U)$ is independent of the
interpolation parameter on each sample, the local weighted square
on the full rows is exactly
\[
 \int_0^1 (1-s)\Phi''(S_s)[\Delta,\Delta]\,ds,
\]
where $S_s=(1-s)T'+sT$ and $\Delta=T-T'$.
The output Haar factor $f$ then gives the fine-leg projection.

First consider $\phi$ obtained by omitting $1/z_0(U)$.
With input eigenvalues $\lambda_i$, write the independent Gaussian
columns as $\sqrt{k\ell_i}\,u_i$, with uniform unit vectors $u_i$
and independent mean-one shape-$k$ gamma radii $\ell_i$.
Put $r=\sum_i\lambda_i\ell_i$, $v_i=\lambda_i\ell_i/r$,
$P_v=\sum v_i^2$. Averaging the directions gives
$\phi(S)=(1-1/k)\E[\sum_i\lambda_i^2\ell_i^2/r]$.
For traceless Hermitian $\Delta$ and $k\ge3$ its half Hessian is bounded by
\begin{equation}
 \frac{\phi''(S)[\Delta,\Delta]}{2}
 \le \E\frac{1-k^{-2}+(k-1)P_v/k^2}{r}\,\|\Delta\|^2 .
 \label{fd:eq:checker6spectral}
\end{equation}
Here are details for both diagonal and off-diagonal modes. For
$d_i=\Delta_{ii}$, put $h=\sum v_i d_i$, $e_i=d_i-h$ and
$V=\sum v_i e_i^2$. The half Hessian divided by $1-1/k$ is
$\E r^{-1}\sum_i(\ell_i d_i-v_i\sum_j\ell_jd_j)^2$.
After the same division the difference of the right and left sides
of~\eqref{fd:eq:checker6spectral} is the expectation of
\begin{align*}
 \frac{1}{k^2 r}\big[&
 2(k+1-P_v)h^2-16h\textstyle\sum_i v_i^2 e_i\\
 &+6(k+1+P_v)V-20\textstyle\sum_i v_i^2 e_i^2\big].
\end{align*}
For example, expand the square as
$\sum_{ij}\ell_i\ell_jd_i d_j(\delta_{ij}-v_i-v_j+P_v)$
and integrate twice with
$\E[(\ell_i-1)H]=\E[\ell_i\partial_i H]/k$, using $\sum d_i=0$.
Explicitly, if $s_2=\sum d_i^2$, $u=\sum v_i d_i^2$,
$b=\sum v_i^2 d_i$, and $q=\sum v_i^2 d_i^2$, the coefficients
inside $r^{-1}$ in successive powers of $1/k$ are
$s_2$, $(1+P_v)s_2-6u+4h^2$ and
$-6(1+P_v)u+20q-24hb+(4+12P_v)h^2$.
Since the variable $v_i$ under weights $v_i$ has variance at most
$1/4$, the displayed numerator is at least
$2k h^2-8|h|\sqrt V+(6k-14)V\ge0$.

Independent column phases separate all unordered off-diagonal pairs
and the diagonal sector. The half-Hessian coefficient of the squared
norm on pair $i,j$ is
\[
 \E\frac{\ell_i\ell_j}{r}
 \left[1-k^{-2}+\frac{k-1}{k^2}
 \left(P_v-2v_i-2v_j+\frac{2v_iv_j}{k+1}\right)\right].
\]
Indeed, expand the squared norm of
$u_i u_j^*-\langle u_j,u_i\rangle\sum_l v_l u_lu_l^*$.
The second and fourth moments of a pairwise overlap are $1/k$
and $2/[k(k+1)]$. Two distinct unordered squared overlaps have product
mean $1/k^2$ even if they share an index. The last parentheses are
at most $\sum_{l\ne i,j}v_l^2$. Under each scalar Laplace tilt for
$1/r$ or $1/r^3$, the factors $\ell_i,\ell_j$ have tilted means at
most one, independently of every remaining numerator $\ell_l^2$.
This proves~\eqref{fd:eq:checker6spectral}.

Let $P=\Tr S^2$. The gamma Laplace transform and the same convexity
of $\log(1+tx)/x$ give $\E r^{-1}\le(1-P/k)^{-1}$.
Under a positive tilt the weighted gammas have means
$w_i=\lambda_i/(1+t\lambda_i/k)$ and variances $w_i^2/k$.
The normalized $w_i$ are majorized by the $\lambda_i$.
Comparing $\sum_i(\lambda_i\ell_i)^2$ with $r^2$ in the common
Laplace integral for $r^{-3}$ gives
$\E(P_v/r)\le[(k+1)P/(k+P)]\E r^{-1}$.
Thus the coefficient in~\eqref{fd:eq:checker6spectral} is at most
\[
 R_k(P)=(1-k^{-2})\frac{1+2P/k}{1-P^2/k^2},\qquad R_k(1)=1+2/k .
\]

Now restore the second denominator. At its Laplace coordinate $t$
the mass is $Z(t)=\det(I+aU)^{-k_0}$ with $a=t/k_0$. The common input
covariance on the chosen rows is $C=(I+aU)^{-1}$. Put
$b=\Tr(CS)$, $\sigma=C^{1/2}SC^{1/2}/b$, $D_1=C^{1/2}\Delta C^{1/2}$.
Homogeneity of $\phi$ gives the half Hessian at this tilt by applying
the trace-one bound at $\sigma$ to $D_1-\sigma\Tr D_1$ and dividing
by $b$. Set $E_1=\|\Delta\|^2-\|D_1\|^2$. In the eigenbasis of $C$,
\[
 |\Tr D_1|^2\le E_1\sum_i\frac{1-c_i}{1+c_i}\le a E_1/2 .
\]
Indeed $\Tr\Delta=0$, and the energy difference contains
$\sum_i(1-c_i^2)|\Delta_{ii}|^2$. Cauchy--Schwarz bounds
$\|D_1-\sigma\Tr D_1\|^2$ by $(1+a\Tr\sigma^2/2)\|\Delta\|^2$.
Write $P=\Tr S^2$, $P_0=\Tr U^2$, $v=1+a\sqrt{P P_0}$.
Jensen in the spectral distribution of $U$ against $S$ gives
$b^{-1}\le1+a\Tr(SU)\le v$. Also $\Tr\sigma^2\le\min(1,v^2P)$.

The coarse bound $Z(t)\le(1+a)^{-k_0}$ now gives the total square
coefficient
\begin{equation}
 f(1+2/k)\frac{k_0}{k_0-2}
   \left(1+\frac{1}{2(k_0-3)}\right).
 \label{fd:eq:checker6emptysite}
\end{equation}
For a white untraced singleton this equals $931/1287<.72339$.
For each of the ten non-detached rows of the two colors with
$(o,c)\ne(1,0)$, the finite certificates use the larger value
$C_*=A(1+3/(k+1))+(1-1/k)B$. Direct rational substitution in
\eqref{fd:eq:checker6emptysite} verifies all ten comparisons in
\path{checkerboard_spectral_curvature_check.py}.
The use of a Hessian for boundary density matrices follows by
mixing both inputs with the same full-rank state and taking a limit.
The constants are uniform and the normalized outputs on each sample
are bounded. The reference readout has an integrable inverse.

At a measured black singleton use~\eqref{fd:eq:checker6purity}.
Set $r_0=1-k^{-2}$, $r_1=1+2/k$, $r_2=r_1/k^2$.
The nonnegative series for $R_k$ bounds the integrand
$b^{-1}R_k(\Tr\sigma^2)(1+a\Tr\sigma^2/2)$ by
\begin{multline*}
 r_0 v+r_0(2/k+a/2)v^3P\\
 {}+[r_2+(r_1-r_0)a/2]v^5P^2 .
\end{multline*}
For a term $a^n$ its $Z(t)dt$ integral is
$n!\,k_0^{-n}\E z_0^{-n-1}$, bounded by $n!\,k_0^{-n}$
times $\prod_{j=1}^{n+1}(1-jP_0/k_0)^{-1}$. This follows from
the same gamma Laplace transform, since $n+1\le7<k_0=12$.
Upper bound this last product by its constant, its linear term, and
the sum of its higher coefficients times $P_0^2$.
For each monomial $P^\alpha P_0^\beta$ the total degree in the
resulting expansion is an integer. Weighted H\"older in each squared
input component gives $1,.276,.113$ at degrees zero, one and at
least two, respectively, since the purities are at most one.
At $k=6$ the sum is exactly $5025311/4320000<1.164$. The unmeasured black case uses~\eqref{fd:eq:checker6emptysite}
with twelve rows. The two rates are squared coefficients on the whole
input difference before its orthogonal expansion. The verifier
\path{checkerboard_spectral_curvature_check.py} gives their
rational evaluations.
\begin{proposition}[One generation of the ordinary checkerboard sites]
\label{fd:prop:checkerwhitegeneration}
On the even square torus take $D=6,p=2$ and measure a preselected subset of
one black sublattice. Use the true-prefix squared Hilbert--Schmidt error of
the full and truncated cavity states. At a white-only selection $Q$ use the
product $W(Q)=\prod_{v}w(s_v,t_v)$, where $s_v$ and $t_v$ are the selected
and separately traced cut legs at $v$. The entries in this array are
$10^7w(s,t)$.
\[
\begin{array}{c|rrrr}
 s\backslash t&0&1&2&3\\ \hline
 1&7466411&999720&152175&23164\\
 2&5831699&887687&135122&\\
 3&5178173&788209&&\\
 4&4597884&&&
\end{array}
\]
Put $w(0,t)=1$. A scalar branch at a deleted vertex exposes $j=1,2,3$
legs of the opposite color. Suppose its squared error is at most
$M\gamma w_q^j$ for a common terminal bound $M$, with
$w_{\rm white}=.7466411$ and $w_{\rm black}=.8778281$. The two rows give
$20000\gamma$ according to the color of the exposed endpoints.
\[
\begin{array}{c|rrrr}
 \text{white}&771&1072&1214&806\\
 \text{black}&424&1402&1424&1460
\end{array}
\]
The columns correspond, from left to right, to one
leg, two opposite legs, two adjacent legs and three legs. These hypotheses
apply in the actual residual network, including previous deletions.

Suppose the other white-only children below have squared error at most
$M W$. There is a choice of white endpoint $x$ for which deleting $x$
and then all black neighbors selected by its matrix term costs at most
$.9999 M W(Q)$. A branch uses at most four single-site updates. A
white-only terminal lies at most two fine edges beyond the old selection.
The estimate holds wherever the required local tensors agree in both
profiles, for instance at distance at least four from the changed
region. It holds for all even $L\ge100$. Smaller tori have bounded size.
\end{proposition}

\begin{proof}
At the beginning of a generation every selected site is white. If a
selected white site has no surviving input, its common normalized output
factors off, at price $\beta_0(s,t)(1-1/[2D^{s+t}])$. Otherwise choose
$x$ as described below. After $x$ is removed only the selected subset
$J$ of its at most three black neighbors becomes black endpoints. They
are distinct, have one selected leg each, and have no mutual bonds.
Remove them in a fixed geometric order. At a scalar branch the earlier
spectators are traced out. Each remaining ordinary matrix branch ends
with white sites only. This accounts for all actual children.

Here $\beta_q(s,t)=a(D^2-1)^s/[(aD^s)^2-1]$ with
$a=(2-q)D^t$, $q=0$ for white and $q=1$ for a possibly projected
black site, and $\beta_q(0,t)=1$. Denote the protected matrix and scalar
squared prices by $A_q,B_q$. The scalar price includes the local
$\beta_q$ and the remaining spectator factors are multiplied separately.
Use the true-prefix two-denominator prices at all sites, including
$A_1(1,0)\le1.076$, $B_1(1,0)\le.210$ when the three inputs of the
black site remain ordinary. Use the complete centered singleton price
$C_q$ when there is no spectator. At $(s,t)=(1,0)$ one can take
$C_0=.72339$, $C_1=1.164$. At other non-detached types use
$C_q=A_q[1+3/(k+1)]+(1-1/k)B_q$, $k=(2-q)D^{s+t}$.
When spectators are present at the initial white site, the absolute
cross coefficient before its factor two is bounded by
$\min\{\sqrt{A_0B_0},3.73A_0/k\}$. The ordinary triangle bound suffices
at every intermediate black site. All these estimates compare the
two normalized states and the fully traced reference on the same sample.
Taking the traced black-site case can only reduce the tariffs used here.

The neighbors of $x$ outside the old deletion set form an arm set $I$.
Each other white neighbor $v$ of these arms is either already deleted,
a spectator, or an unselected surviving site. There are at most seven
such white sites. At a surviving $v$, let $s,t$ describe its cut
before deleting $x$. If it is adjacent to $b_v$ arms and to $h_v$
of the remaining axial black neighbors of $x$, then
$h_v\le s+t\le4-b_v$. The value $s$ is positive exactly at the old
spectators. Each arm $b$ has $t_b$ other white neighbors already deleted.
Thus a selected $b$ has type $(1,t_b)$, independently of the order.

For a fixed $J\subseteq I$ the white update supplies weight
$D^{|J|-|I|}$. After $d$ incident black arms have been removed, summing
over which of their $d$ exposed legs are kept gives the factor
\[
  L_g(s,t,d)=
 \sum_{j=0}^d \binom{d}{j}D^{j-d}g(s+j,t+d-j).
\]
For the complete matrix continuation use $g=w$ and multiply by
$\prod_{b\in J}A_1(1,t_b)$. At a detached arm use its common-output
price instead. Divide each $L_w$ by the old $w(s,t)$.
This treats two arrivals at a shared white corner as two legs of the
same site. A terminal with no selected leg has zero error.

For a scalar exit at the next black arm $b$ use $g=\beta_0$ on white
spectators, with $d$ now counting only the earlier removed arms, and
multiply by $\beta_1(1,t_a)$ at every later selected black arm $a$.
Each far white spectator costs at most $.889$ relative to its old
weight, as follows immediately from the six displayed values for
non-detached white types. For a nonempty set $K$ of inputs kept at $b$,
there is a new white-only terminal. It can use either the stated
source hypothesis or the general white terminal bound. In the latter,
each $v\in K$ contributes $w(1,s+t+d)$, since every previous cut leg
there is now separately traced. Both alternatives use
$D^{|K|-i_b}$, $i_b=3-t_b$. Taking the smaller of the two summed
upper bounds is valid. Every coefficient still uses the actual exterior
prefix weight in the new graph.

When the old white selection consisted just of $x$, the last black
arm has no spectator if every earlier choice omitted all newly exposed
white legs. That occurrence has explicit factor
$D^{-\sum_v d_v}$. It contributes zero to the scalar exit. In the
matrix continuation its local price is $C_1$ in place of $A_1$ and
the completely empty terminal is again omitted. For this case
$s=0$ at every outer vertex. All nonempty local contributions decrease
as $t$ increases, so the removal of the empty choice may be carried out
at the same lower endpoint $t=h_v$ used for their upper bounds.
The initial white singleton likewise uses $C_0$ without a scalar exit.

For each $J$ let $M_J$ denote the complete matrix coefficient and
$S_{J,l}$ the total scalar coefficient at the $l$th black removal,
all relative to the old spectator product. Repeated Minkowski in the
finite Hilbert-space sums over the intervening choices bounds its
squared cost by $(\sqrt{M_J}+\sum_l\sqrt{S_{J,l}})^2$.
Sum these terms with weights $D^{|J|-|I|}$ to obtain the white matrix
input. For its scalar input use the black source bound directly for
each nonempty $J$, multiplying the old spectator factors.
The local white tariffs above then give the complete squared price.

For clarity, the finite geometry in the certificate uses integer
coordinates $((u+v)/2,(u-v)/2)$ for white sites $ (u,v)$ relative
to the current white component. The possible outer white positions
are among the eight neighbors of the king graph. For $m\le4$ white
endpoints, enumerate the king-connected components of at most four
sites. Every component translates to the plane. Take the best vertex
over all components, accounting for every partition of $m$.
For $5\le m\le21$ take a connected component and maximize a generic
linear functional on its planar lift. A lift exists since each king
edge moves at most two fine units and any cycle with winding has at
least $L/2$ edges. The occupied king neighbors of the extremal point
are in an open half-plane containing at most four of the eight offsets.
At fixed local mask the only dependence on extra endpoints is the
decreasing far-spectator charge, so $m=5$ bounds this whole interval.
For $m\ge22$ every local mask is allowed and $m=22$ gives the largest
price. This last check also covers winding selections.

The six upper bounds for $m=1,2,3,4,5$--$21$, and $m\ge22$
are $.230382,.550427,.553029,.971984,.997381,.968463$.
They can be regenerated using
\texttt{block\_checker\_white\_generation\_check.py}. It enumerates
the three states of the outer white sites, maximizes over the allowed
$s,t$ at each surviving site, and checks all axial orientations and
reflections. Rational sums and products specify the local coefficients.
The last square roots are rounded upwards on a grid of mesh $10^{-13}$.
\end{proof}
\subsection{The eight checkerboard stars and the true joint law}
\label{fd:sec:checkersixstars}
\begin{proof}[Proof of Theorem~\ref{ext:thm:checkerboardsixqubits}]
Theorems~\ref{ext:thm:checkerboardseven} and~\ref{ext:thm:checkerboardsixthree}
cover $D\ge7$ and $p\ge3,D\ge6$, respectively. It remains to prove
the case $p=2,D=6$.
Color the measured sublattice black. Work with the true-prefix-weighted
squared cavity error of Section~\ref{fd:sec:checker6local}. Write
$H$ for the set of deleted vertices and $Q$ for the selected oriented
cut edges. At a selected endpoint let $o$ count the selected legs and
$c$ count the other legs towards $H$. Let $q=0$ denote white and $q=1$
black. Use the white weights of Proposition~\ref{fd:prop:checkerwhitegeneration}.
The corresponding black weights, multiplied by $10^7$, are
\[
\begin{array}{c|rrrr}
 o\backslash c&0&1&2&3\\ \hline
 1&8778281&1528139&266021&46310\\
 2&8914147&1551792&270139&\\
 3&9052117&1575810&&\\
 4&9192224&&&
\end{array}
\]
Write $W(Q)=\prod_y w_q(o_y,c_y)$. We always remove a black endpoint
when one is present. All black endpoints on such a branch were born
at the last white deletion. There are at most three, each has one
selected leg pointing to that same deleted white vertex, and a black
deletion exposes only white sites. The initial readout has its hole at
a measured black vertex, so its at most four selected endpoints are white.

A star consists of $j=1,2,3$ edges from one deleted center, each going
to a different neighbor. Write $s_q(J)=\gamma_q(J)w_q(1,0)^j$, with
the eight coefficients $\gamma_q(J)$ of
Proposition~\ref{fd:prop:checkerwhitegeneration}. The joint induction uses the general charge $W(Q)$ on
all-white frontiers and the star charge $s_q(J)$ even when there
are previous deletions. For intermediate frontiers with $b$ black
endpoints use the general charge $K_bW(Q)$, where
\[
 (K_0,K_1,K_2,K_3)=(1,1.13,1.28,1.45).
\]

\paragraph{One deletion.}
Given $x$ with $i=4-o-c>0$ available inputs $P$, write $R$ for its
old spectators. For each $J\subseteq P$ let $V_J$ denote a charge for
the child on $R\cup J$ and $U_J$ a charge for the child on $J$ alone,
both with $x$ added to $H$. Put
\[
 V=\sum_{J\subseteq P}6^{|J|-i}V_J,\qquad
 U=\sum_{J\subseteq P}6^{|J|-i}U_J.
\]
Let $h_R=\prod_{y\in R}\beta_y$, using the selected-leg count at each
distinct spectator endpoint. The squared cost is bounded by
\[
 A V+B h_R U+G\sqrt{V h_R U}.
\]
The site prices in Sections~\ref{fd:sec:checker6local} and
\ref{fd:sec:checker6moments} permit
$G=\min\{2\sqrt{AB},7.5 A/k\}$, with $k=(2-q)6^{o+c}$.
Use $A=1.076,B=.210$ in the black three-input row, where the first
alternative for $G$ is smaller. At $R=\varnothing$ one may also use
$C_*V$ with
$C_*=A(1+3/(k+1))+(1-1/k)B$. At $(o,c)=(1,0)$ the same-row
normalization estimates give $C_*=931/1287$ on white and $1.164$ on
black. The corresponding two-row prices are no larger than the black
tariffs when a black site is still unmeasured. A detached site factors
off with price $d_q=\beta_q(1-1/k)$, leaving just its spectators.
An empty selection has zero error.

\paragraph{Mixed frontiers.}
At a black site the linear matrix charge divided by its parent weight
is bounded by $A h^iK_{b-1}/w_1(1,c)$, where
\[
h=\max_{s+t\le3}\frac{w_0(s,t+1)/6+w_0(s+1,t)}{w_0(s,t)}.
\]
Each available leg either enters the child or is separately traced
at its white neighbor. For the scalar term let
$S_i=\sum_{\varnothing\ne J\subseteq P}6^{|J|-i}
\max_{|J'|=|J|}s_0(J')$ and
$r=\max_c\beta_1(1,c)/w_1(1,c)$. The white
spectators satisfy $\beta_0\le w_0$, so $h_R U/W(Q)$ is bounded by
$r^{b-1}S_i/w_1(1,c)$. Substitution in the preceding quadratic charge
for $1\le b\le3$ gives at most $.995 K_b$ after division by $W(Q)$.
For $i=0$ the corresponding comparison is
$d_1K_{b-1}\le .995 K_bw_1(1,c)$. These small rational inequalities are
included in the certificate. They give the intermediate stopping values
using just the white and star comparisons for the children.

\paragraph{Deletion history and the eight finite comparisons.}
For a finite continuation we can enlarge the charge by retaining fewer
previously deleted vertices, provided every deleted endpoint of a
specified cut edge is retained. To see the comparison, use the relaxed
problem's choice of site at each step. Suppose the relaxed site has
$c-e$ separately traced legs in place of $c$. Among the relaxed subsets
retain those omitting all $e$ extra input legs. Their factor is $6^{-e}$,
and the retained children have the same selected edges, with fewer
deletions. For each $X\in\{A,B,G,C_*\}$ in a non-detached row the
finite tariff table satisfies
\[
 X(q,o,c)\le 6^{-e}X(q,o,c-e).
\]
If the original site was detached, its charge is bounded by
$6^{-e}A(q,o,c-e)$ when $e>0$. In the spectator-free detached case the
error vanishes. Both endpoint weights and the spectator Haar factors
decrease with additional traced legs. The positivity of the displayed
costs now proves the comparison inductively for each of the available
stopping rules. This argument compares finite upper bounds on the
actual error. It uses no independence between two normalized cavity
states.

A scalar child with $J\ne\varnothing$ may therefore use the isolated
star charge after dropping all old deletions except $x$. It can also
continue the local estimate in its actual geometry and use the smaller
upper bound. To verify the general star charge itself, start with the
single deleted center and the appropriate star, and perform at most ten
deletions. Divide by $.995$ for each performed deletion. The following
rules specify the finite calculation.

\begin{enumerate}
\item At any site use the general stopping charge $K_bW(Q)$. After at
least one deletion an all-black frontier can also stop at its star
charge, since its selected edges all point to a common white parent.
At depth ten take the smaller applicable stopping charge.
\item At an expanded state retain all deletions within distance two of
a selected endpoint and forget the rest in the finite upper bound.
For the matrix child retain the old spectators. When they are absent
this child can also stop at $s_{1-q}(J)$. For the scalar child use its
star charge or a further local expansion. Permit two consecutive scalar
continuations before requiring the star charge. A matrix continuation
starts this allowance afresh. All choices use geometry and color only.
\item With one or two deletions remaining, minimize over the allowed
endpoints. With more remaining, a two-deletion lookahead chooses an
allowed endpoint and the certificate evaluates that choice at full
remaining depth. Minimize with the applicable stopping values.
\end{enumerate}

The verifier uses upper integer arithmetic with unit $10^{-10}$.
It checks each of the eight starting values against a downward-rounded
$s_q(J)$, forbidding a zero-step star stop at the initial state.
The two-deletion lookahead selects a permissible deletion and has no role
in certifying the resulting upper value. The proof uses only the
geometric identifications of the square, preserving colors. At fixed
depth the isolated-star calculation agrees with the planar square
lattice for all sufficiently large even $L$. In the general white
generation a king-connected component of $m$ selected white sites
lifts to the plane whenever $2m<L$, since every simple cycle has
length at most $m$ and a winding white king walk has length at least
$L/2$. Proposition~\ref{fd:prop:checkerwhitegeneration} uses the
unrestricted local estimate at large $m$.

\paragraph{Distance induction.}
Fix $\rho=.99999$, so that $\rho\ge .995$ and $\rho^4>.9999$.
Simultaneously prove each general or star charge times $C\rho^d$ for a
common neighborhood extending $d$ fine-lattice steps from the selection.
Reserve one layer for the fresh ordinary neighbors. The endpoint Haar
estimate gives the starting bound $4\prod_y\beta_y$ under the normalized
true-prefix score. There are at most three black endpoints, all white
weights dominate their Haar factors, and the eight star prices are
positive. These facts give one uniform $C$ at the finitely many starting
depths. At a general all-white frontier the white generation costs at
most $.9999$ times its charge and uses between one and four deletions.
At a mixed frontier use the one-deletion comparison. At a star use the
finite test above. Every invoked terminal after $j\ge1$ deletions may
be charged at depth $d-j$. The factor $(.995)^{-j}$ in the star verifier covers
$\rho^{-j}$. The initial general charge is strictly larger than the
target in each isolated-star test, so a passing test actually performs
a deletion before using an inductive hypothesis. These three cases
close the distance induction.

Apply it to the at most fifteen nonempty projections of the four
white neighbors of the measured root. Section~\ref{fd:sec:checker6local}
converts the exponentially small true-prefix-weighted cavity error into
a per-step total variation bound $C'\rho^{(r-O(1))/2}$ averaged
over the input tensors and the true history. The coupling and Markov
bounds in Section~\ref{ext:sec:checkerboardeight} give the joint guarantee.
Use exact contraction for $L<100$ or $L\le2r$. Otherwise each of the
$p$ ball contractions has width $O(r)$, at a cost per sample of
$O(Np\,\mathrm{poly}(1+r)D^{O(r)})$ along its realized prefix.

For an outcome-dependent protocol, fix a live history $h$ of length $t$.
Freeze its list of earlier sites and bases, the next site, and its basis.
For this frozen experiment let $P_A(a)$ be the probability of a label
string $a$ and let $\delta_A(a)$ be the next-step conditional total
variation error at that string. Unitary permutations of the physical
rows at the earlier sites preserve the input law. They exchange any
two label strings in the full and ball contractions simultaneously. The next site is distinct and the fully traced normalizations are
invariant. Thus
\[
 \E_A[P_A(h)\delta_A(h)]
 =2^{-t}\E_A\sum_{a\in\{1,2\}^t}P_A(a)\delta_A(a)
 \le 2^{-t}C'\rho^{(r-O(1))/2}.
\]
For this particular $h$ the frozen and adaptive probabilities and
conditional errors agree on each input. At depth $t$ there are at most
$2^t$ live histories. Couple the two protocols until the first
discrepancy and sum their errors over at most $N/2$ depths. Stopping
is determined by the matched history. The same Markov bound follows
for the complete transcript of the fixed protocol. Only the realized
branch is evaluated.
\end{proof}
\subsection{The full checkerboard with three or four physical rows}
\label{ext:sec:checkerboardsixthree}
\begin{theorem}[A complete checkerboard color at higher physical dimension]
\label{ext:thm:checkerboardsixthree}
Consider a square torus of even side $L\ge4$ under the original independent Gaussian
law, with fixed $D\ge6$. For $p\ge3$ the joint Born sampling guarantee
of Theorem~\ref{ext:thm:checkerboardseven} holds for every subset of
one checkerboard color, including its outcome-dependent protocols.
For $p\ge4$ the prescribed-outcome bounds of
Corollary~\ref{ext:cor:checkerboardsevenfixed} also hold on this color,
including at projected holes.
\end{theorem}
\begin{proof}[Proof of Theorem~\ref{ext:thm:checkerboardsixthree}]
Write $p_0=3$ for sampling and $p_0=4$ for a prescribed outcome.
Use the connected union of squares $H(S)$, the fourth activity
moment and the $q=8/3$ inverse moments of
Section~\ref{ext:sec:checkerboardseven}. The possible measurement
sites are black and every white tensor is traced. The eight-slot
site activity therefore has the bound $p_0^{-|\sigma|}$ on white
and $1$ on black. At a black site that has yet to be measured this
also bounds the traced activity.

For the scalar block cost retain $p_0$ ordinary rows. A white sender
can still donate a $\rho_{D,2}$ direction: conditional on its scalar
readout and other outgoing directions, its physical and earmarked
indices are jointly unitarily invariant. The radius-weighted choice
of two columns in Section~\ref{ext:sec:checkerboardseven} therefore
preserves the sender's paid scalar cost. By Gaussian convex ordering
the receiving end has $a=p_0D^i$ rows if traced and $a=D^i$ if projected,
allowing the latter charge at any potential measurement in a mixed
cavity. A white dimer partner has $b=p_0D^j$ columns. The shifted Taylor and radial estimates of
Section~\ref{ext:sec:checkerboardsevenrouting} bound the resulting
inverse moments. At $D=6$ a dimer with $a=6$ uses the bound obtained
by exchanging its two Gaussian ends for the sixth negative angular
moment, since $b\ge18$ and $aD\ge36$. Every nonseed singleton has
$a\ge36$.

Use the fourth-moment sampling and prescribed block costs of
Section~\ref{ext:sec:checkerboardeight}, with a fully traced
adjacent pair in the sampling seed and the respective absent holes
in the two prescribed orders.

At each $p_0$ the $14$ spin rows on $148$ orbits, $27$ inverse
charges, and $1636$ oriented windows use the polygon and strip laws
of Section~\ref{ext:sec:checkerboardseven}, with positive end weights
and vanishing translate differences. They yield the $D=6$ full-color
bases in Table~\ref{tab:checkerboardbases}. For $D\ge6$ the signed-sector
edge majorants and the external powers $D^{2-|\sigma|}$ decrease by
Section~\ref{ext:sec:checkerboardsixprofiles}. For the inverse costs,
the convex-order comparison of
Section~\ref{ext:sec:symmetricgifts} lowers the donated Wishart shape,
the exterior row and column counts, and the internal Gaussian dimension.
Thus the two estimates extend from $D=6,p=p_0$ to their respective
dimension ranges.
\end{proof}

\subsection{Measurements on periodically bridged strips}
\begin{corollary}[Joint Born sampling on the reconnected strips]
\label{ext:cor:densereconnectedborn}
Use the retained scaffold of Theorem~\ref{fd:thm:sparserelinks},
with identity Gram outside the scaffold. At every fixed $p,D\ge2$
and strip width $a$, a sufficiently large fixed bridge separation
$g+1$ permits measurement of every retained site. Fix a local
orthonormal basis at each site before drawing the tensors. On a
single original-law event of probability at least $1-\eta$, the
relative algorithm for any prescribed outcome has error at most
$\epsilon$, and the sequential sampler has total variation error
at most $\epsilon$ for the true joint Born law. This event applies
simultaneously to all retained subsets, choices of measured sites,
and outcomes in those bases. The same transcript guarantee holds
when previous outcomes determine which unmeasured site is queried
next or when to stop, using the preselected basis at that site.
A prescribed profile also has original-law mean absolute logarithmic
two-hole decay at fixed $a,p,D,g$.
The separation and side lengths in Corollary~\ref{fd:cor:densescaffold}
can be chosen to give these guarantees on scaffolds of occupied
fraction tending to one with a single polynomial arithmetic cost.
\end{corollary}
\begin{proof}
We construct a common good-block event for the identity, physical
trace and each single basis outcome at every site. The virtual
leg at the left edge of a strip in the gap meets an inactive site
and is traced separately. Its $D$ values can serve as Kraus
indices even when the entire physical output of the block is
prescribed. Set every physical slice in its specified basis equal
to the same target tensor.

One can act on an arbitrary vertical wire by moving it to the left
end, acting there, and moving it back. In a single row the two-site
controlled addition $|x,y\rangle\mapsto|x,y+x\bmod D\rangle$
has a product representation
$\sum_{h=0}^{D-1}|h\rangle\langle h|\otimes S^h$, with $S$
the cyclic shift. The shared horizontal index transmits $h$.
Fix every other horizontal index to zero and every untouched vertical
map to identity. The inverse addition and its opposite orientation
have the same construction. Three additions, successively
adding the first coordinate to the second, subtracting the second
from the first, and adding the first to the second, give
$(x,y)\mapsto(-y,x)$. A one-site sign inversion completes the
swap in at most four rows. At the left end use the two external-leg
values $0,1$ for the $I,V$ choices of the Vandermonde--shift
construction in the theorem, setting all other values to zero.
In successive groups of rows perform these $2(D-1)$ one-wire
operations for each wire, undoing its transport before moving the
next. At most $t=2a(D-1)+4a(a-1)$ rows suffice. The block
Kraus operators contain the tensor products of the full matrix
bases on the $a$ wires.

At the target, any prescribed basis outcome selects the same
tensor, and taking the physical trace gives a positive multiple of
the same Gram. The identity Gram also dominates a positive multiple
of this target Gram. Hence a common neighborhood ensures
$\alpha I\preceq J\preceq\beta I$ for all local choices at once,
as in the theorem. The neighborhood has probability $\delta>0$
uniform over the predetermined bases by Gaussian invariance. The
constants are computable by the same finite procedure in the
selected basis. Use these blocks in the doubled cut proof. At any
two marked sites the four partition functions may use any two
of the permitted choices at either mark, with the same choices
everywhere else. The disconnected-label equality still holds.

In particular, at a fixed tensor sample define $H_{vw}$ as one
capped at the sum over simple coarse paths between the two marks,
with each path paying $(1-(\alpha/\beta)^2)$ for each common-good
short block it traverses. Use $H_{vw}=1$ when the marked junctions
coincide. This quantity simultaneously dominates both connection
probabilities for all the local choices above. If $H_{vw}\le1/2$
all their absolute two-hole log differences are at most $4H_{vw}$.
The fixed-geometry mean log statement follows as before on the
exceptional event: every fixed one-site readout relative to its
all-identity value is a convex combination of normalized Gamma
variables with shape at least one, so its half inverse moment and
its squared log moment are uniformly finite. A comparison between
two nonidentity choices uses at most four such logarithms.

For the uniform sequence choose $g(a)$ large enough that
$3(1-\delta(\alpha/\beta)^2)^{\lfloor g/t\rfloor}\le e^{-2a}$,
and choose compatible $L\ge\max(e^a,(g+1)^2)$ as before.
The same path count, with just one path bound instead of the sum
of the two connection probabilities, gives
$\E H_{vw}\le14e^{8a-d_x}\le14 N^4e^{-d_x}$.
Thus for the horizontal slab radius
$R=\lceil\log(2048 N^6/(\epsilon\eta))\rceil$, Markov gives
\[
 \sum_{v,w:\ d_x(v,w)>R}H_{vw}\le\epsilon/64
\]
with probability at least $1-\eta$. At fixed width the finitely
many smaller compatible tori may be contracted exactly.

On this one event, telescope any target configuration of local
choices against identity, keeping just the earlier sites in the
full-height slab at each insertion. Erasing each omitted site
changes the log factor by a mixed log difference bounded by
$4H_{vw}$. This controls all target contractions simultaneously.
A prescribed probability is the ratio of its projected and traced
contractions, with the usual deterministic row normalizations
included, so its multiplicative error lies between
$e^{-\epsilon/8}$ and $e^{\epsilon/8}$.

For sampling, at the current site use its conditional Born vector
in the same slab, with all previous outcomes within the slab
and the other retained sites there traced. To compare one of its
entries with its full conditional probability, erase the far sites
one at a time in the ratio of the projected and traced readouts at
the current site. The conditional log error is bounded by
$4\sum_{w:\ d_x(v,w)>R}H_{vw}$ for every entry and every history.
Both conditional vectors are normalized by summation over the local
basis. Their total variation distance is at most
$8\sum_{w:\ d_x(v,w)>R}H_{vw}$. Sequential coupling sums this
bound over distinct queried sites even for the described protocols.
The slabs have at most $2R+1$ sites per row; contracting them costs
$\operatorname{poly}(N) D^{O(R)}$ at fixed local dimensions.
\end{proof}
\subsection{Separated measurements from the original-law frontier}
\label{ext:sec:fivesparsefrontier}
\begin{corollary}[Arbitrarily many separated measurements at bond dimension five]
\label{ext:cor:fivesparsefrontier}
At $D=5$ and fixed $p\ge2$, let $X$ be any set of sites on the
$L\times L$ square torus, $L\ge3$, with pairwise graph distances
at least $500$. For predetermined local bases on $X$, every fixed
joint outcome admits a polynomial-time relative estimate, and the
joint Born law admits a polynomial-time sampler within total
variation $\epsilon$, each with probability at least $1-\eta$ over the
original i.i.d.\ Gaussian tensors. The running times are polynomial in
$L,1/\epsilon,1/\eta$ at fixed $p$. All constants are uniform in
$X$, its cardinality, its prescribed outcomes and the bases.
\end{corollary}
\begin{proof}[Proof of Corollary~\ref{ext:cor:fivesparsefrontier}]
Fix an order on $X$ and mark the earlier sites at each prefix.
Use the deletion order and weights $w$ of Section~\ref{fd:sec:fivefull}.
The retained physical row count $p_t$ equals one at a mark and $p$
elsewhere. Compare the full and radius-$R$ ball cavities as in
Section~\ref{fd:sec:checker6local}. Their squared difference has the
fixed-outcome factor $1/z^2$ or the Born factor $\omega_{H'}/(zz_0)$
of~\eqref{fd:eq:checker6delete}.

Here $k=p_tD^{o+c}\ge5$ and $k_0=pD^{o+c}\ge k$. Thus $C_{k_0}\le C_k$
and $1+2/k_0\le1+2/k$ in~\eqref{fd:eq:checker6AB}. Since
$f_x(1-k^{-2})=(1-D^{-2})^o/a$, both comparisons admit the unweighted matrix and scalar bounds $A_t,B_t$ of
Section~\ref{fd:sec:fullfrontier} at $p_t$ rows, with the product of
the local Haar factors $f_{p_t}(s,c)$ over spectator endpoints in the
scalar term. With no input legs, the local bound is at most $f_{p_t}(o,c)$.

Multiply the boundary weight by a factor $M=33/16$ for every marked site
incident to at least one selected leg, writing
$\widehat W(H,Q)=W(H,Q)M^{m(Q)}$. Write $A_2,B_2,f_2$ for the prices
at two physical rows. Direct substitution for the ten endpoint types
gives
\[
 f_1(s,c)\le M f_2(s,c),\qquad
 A_1(o,c)\le3 A_2(o,c),\qquad B_1(o,c)\le J_0 B_2(o,c),\quad J_0=231/32.
\]
Prices for unmarked sites are bounded by those at two rows.
The endpoint rotations give the initial weighted squared difference
at most $4\widehat W$ after averaging over the uniform prefix
(or without a prefix average in the fixed-outcome estimate).

At a site $x$ at distance greater than one from every mark,
the matrix child $R'\cup J$ retains all marked spectator endpoints,
and the scalar child $J$ contains no marked sites. Here $R'$ denotes
the spectator legs, to distinguish them from the ball radius.
The product of the spectator prices in the scalar branch is at most
$M^{m(R')}$ times its original bound with $f_2$. Therefore the
original squared step price $\lambda=49/50$ in
Section~\ref{fd:sec:fivefull} applies unchanged.
At a marked $x$ no new input neighbor is marked, so
the only extra price is at most $J_0$ from the local tensor. At an
unmarked $x$ adjacent to a mark there is at most one such neighbor.
A matrix child can add at most one mark to its retained spectators
and a scalar child has at most one mark. After matching the marked
spectator factors with the parent weight, the only extra squared
price is at most $M$. This comparison is termwise on the
nonzero subsets in the exact orthogonal sums.
The same bound covers $i=0$ directly. At each step take the largest
normalized child bound over both expansions before applying Minkowski
to the matrix and the scalar terms. Induction bounds the normalized
error by four times the largest product of step prices along a single
branch of the prescribed recursion depth.

Start with $H=\{v\}$. Along each branch every added $x$ is adjacent
to the current $H$ and has not been deleted before. Thus $H$ remains
connected even for disconnected selections. After $t$ steps a
spanning-tree traversal of $H$ has length $2t$. For each mark within
distance one of $H$ choose one vertex of $H$ within distance one of
it. The chosen vertices have pairwise distances at least $498$.
Visiting them along the traversal bounds their number by
$1+2t/498$. Each mark can charge its own site once and its four
neighbors at most once each, giving total multiplier $K=J_0M^4$.
At all depths up to $R-1$ every treated endpoint is inside the
ball. The maximum product of squared prices at depth $t=R-1$
is therefore at most
\[
 K \big(\lambda K^{2/498}\big)^t ,
 \qquad \lambda K^{2/498}<1 .
\]
Branches with no remaining nonzero difference end at zero.
After summing the at most fifteen nonzero initial projections at
$v$, the mean squared Hilbert--Schmidt cavity difference is bounded
by $C e^{-cR}$ in either weighting, uniformly in the prefix length.
When the ball already contains the torus the difference is zero.

At the root, for a fixed prefix let $x_b(T)$ be the positive root
readout on the single physical row for outcome $b$, scaled to mean
one conditional on the cavity. The ordinary readout is $z(T)$ and
the conditional probability is $x_b(T)/(p z(T))$. For either readout
$u=x_b,z$, the inverse half moments
of $u(T),u(T')$ are uniformly bounded by gamma convexity, even for one
row. The root is independent of $T,T'$ and
$|u(\Delta)|\le\|M_u\|_\infty\|\Delta\|_1$ with bounded moments of the
root effect $M_u$. Using
$|\log a-\log b|\le4|a-b|^{1/4}(a^{-1/4}+b^{-1/4})$
and conditional Cauchy--Schwarz gives a mean log error at most
$C\mathbb E\|\Delta\|_1^{1/4}$, exponentially small by the
unweighted squared bound. Subtract the two log readouts to estimate
the log conditional probability, then sum along the prescribed outcome
and apply Markov's inequality.

For sampling, the root comparison of Section~\ref{fd:sec:checker6local}
bounds the true-history mean one-step total variation by a constant
times the square root of the Born-weighted cavity error just obtained.
Sequential coupling sums these errors, and Markov's inequality gives
the input failure guarantee. Both algorithms use radius
$O_p(1+\log(L^2/(\epsilon\eta)))$ and exact contractions of its balls.
\end{proof}
\subsection{Sparse-measurement bounds at higher physical dimension}
\label{ext:sec:sparsenormcascade}
\begin{theorem}[Sufficient spacing at higher physical dimension]
\label{ext:thm:sparsenormcascade}
Consider the original i.i.d.\ Gaussian square torus, $L\ge3$. Fix the
measurement sites and bases before drawing the input, and let $r$ be
a lower bound on their pairwise graph distances. Either of the
following conditions suffices:
\begin{itemize}[nosep,leftmargin=*]
\item $D=2$, with $p\ge9$ and $r\ge30000$, or with $p\ge10$ and $r\ge6000$.
\item $r\ge200000$, with $(D,p)$ coordinatewise at least one of
$(3,7)$, $(4,4)$ and $(5,3)$.
\end{itemize}
For any fixed outcome, the mean absolute log cross-ratio decays
exponentially under the original law, including at measured holes.
Both the relative approximation of this outcome in
Proposition~\ref{ext:prop:sixoutcomes} and the sequential Born
sampler of Theorem~\ref{ext:thm:directbornsix} run in polynomial
time at fixed dimensions, uniformly in the number and locations
of the measurements.
\end{theorem}
\begin{proof}[Proof of Theorem~\ref{ext:thm:sparsenormcascade}]
Use either the two-hole determinant for a prescribed history, or the
true-history-weighted full/ball determinant of
Theorem~\ref{ext:thm:directbornsix}. In the latter calculation the
two denominators are $F_\emptyset(V)$ and $F_h(B)$. In the former
they are the two mixed ratios' denominators. For the $D=2,3$ angular
expansions, divide by the unmeasured radius at every site for all
outcomes. The ordinary and projected matrices are $D^4 G^*G/\Tr G^*G$
and $pD^4 G^*P_aG/\Tr G^*G$. The former is bounded by $D^4 I$ and
equals the uniform average of the latter.

\emph{The connected bond expansion.}
Use the bond labels of Section~\ref{ext:sec:weylten}.
The zero-label coefficient of a projected matrix may differ from one.
A crossing bond with both labels zero nevertheless pins the two
independent indices to their identity basis elements. Removing a
vertex then means inserting identity matrices, with zero-label
coefficient one. The unrestricted sum on the other side of the cut
therefore gives exactly its original network with the removed vertices
inactive, retaining all projected zero-label coefficients there.
At a prescribed hole the antisymmetric coefficient vanishes on
two all-zero labels. The same holds at the test site of the
full/ball comparison because the two products coincide there.
The component $S$ of the first hole must reach the second, or in
the one-root comparison must reach outside the ball. The outside
factors are respectively $F_h(U\setminus S)^2$ and
$F_h(V\setminus S)F_h(B\setminus S)$. This identity uses neither
an unnormalized exterior nor a lower bound on a measured coefficient.

At each measured site retain all four Haar factors, including zero
virtual labels, using the identity observable for an inactive copy.
A physical cycle of length $j$ contributes at most $p^{j-1}$ times
its ordinary trace because each factor is the identity or $pP_a$ for the
same rank-one projector. A nonzero virtual label at a fixed point of
the permutation still has zero trace. Since both replica pairs touch
the site, the same $21$ spins and edge equations apply. Thus the
absolute site weight is at most $p^{|x|}(pD^4)^{-|x|}=(D^4)^{-|x|}$.
At the full/ball test root expand the two antisymmetric terms at
constant cost after their all-zero term has canceled.

\emph{Four-neighbor deletion for the angular expansions.}
For $D=2,3$ let $M$ bound the marked site weight divided by its
ordinary base weight, before the square root. Enlarge $S$ to $S'$
by adjoining the neighbors of its $I=|S\cap X|$ marks. At the
spacings used here these neighbors are ordinary. Each exterior
numerator costs at most $(D^4)^{4I}$ to delete the added sites,
since each ordinary angular matrix is at most $D^4$ times identity.
For sampling, write the first remaining factor as
$\omega' F_\emptyset(V\setminus S')$, where
$\omega'=F_h(V\setminus S')/F_\emptyset(V\setminus S')$ depends only
on the exterior. For any fixed deleted region $W$,
\begin{equation}
 p^{-t}\sum_{|h|=t}F_h(V\setminus W)=F_\emptyset(V\setminus W).
 \label{ext:eq:fixedregionaverage}
\end{equation}
Indeed, summing from the last symbol backwards, the projectors at a
site outside $W$ average to its unmeasured Gram at that node. A site
in $W$ or a dummy action contributes the identity. This also proves
the formula for bases and sites selected from earlier outcomes.
For fixed sites and bases take $W=S'$. The prescribed determinant
uses its two mixed denominators with the opposite holes inactive.

Condition on the exterior. After Cauchy--Schwarz on the activity and
then on the two inverse ratios, each ratio uses a fourth inverse
moment. Delete the ordinary neighbors first, each at cost $C_4(p)$
or less even with no closed leg ($p>4$). A center then has four
closed legs and costs at most $C_4(D^4)$ even if projected. These
Gaussian upper bounds also hold for angular sites after division by
the independent radial inverse moment $C_4(pD^4)\ge1$. Skip inactive
sites. In the residual denominator fill removed sites of $S$ with
independent ordinary mean-identity tensors, keeping any prescribed
root inactive (delete it first at fixed cost $C_4(p)$ if still
active). Conditional Jensen for the inverse readout restores the
ordinary estimates on the original graph $S$, with the all-identity
numerator fixed. Sites added outside $S$ stay inactive. The two
numerators and the fourth-root charges of the two inverse ratios
give the extra factor per mark
\begin{equation}
 (D^4)^8 C_4(p)^2\sqrt{C_4(D^4)M}.
 \label{ext:eq:angularstar}
\end{equation}
The tree walk of Lemma~\ref{ext:lem:steiner} bounds
$I\le1+2(n-1)/r$ for $n=|S|$.

For $D=2$, $p\ge10$, use $160^{-|x|}$ as the ordinary site bound. The ratio is
$M\le 10^3$ since $|x|\le3$. Both $C_4(p)\le C_4(10)<4$ and
$C_4(16)<4$, so~\eqref{ext:eq:angularstar} costs at most
$16^8\,4^{5/2}\sqrt{1000}<2^{42}$.
The base $.99$ in Proposition~\ref{ext:prop:weylten} absorbs this
at $r=6000$. For $p=9$ the measured four-factor Haar correction
$144^4/(144)_4$ is at most $144^k/(144)_k$ for $k$ moved labels.
Thus $M\le9^3$ and $C_4(9)<4$ give the same charge. Fill the root
as well for the fully populated common-priority sweep. Its $.998$
base suffices at $r=30000$.

\emph{Other positive-dimensional corners.}
For $(d,p_0)=(3,7),(4,4),(5,3)$ it suffices to consider $d\le D\le5$,
since Theorem~\ref{ext:thm:directbornsix} and
Proposition~\ref{ext:prop:sixoutcomes} cover larger $D$. Use the
Gaussian site expansion of Proposition~\ref{ext:prop:physicaldimers}
with its moment $m=2,2,4$ respectively, $e=1-1/m$, $q=2/e$.
Now $W=N[S]$, and write $I=|W\cap X|$. Enlarge $W$ by the full
$3\times3$ patch around each mark of $W$. The eight other sites of
each patch are ordinary, and the patches are disjoint when $r\ge5$.
The exterior switch gives two numerator readouts before this enlargement.
For this fixed summand one may divide the ordinary sites newly added
outside $W$ by their radii: they are outside the activity, and whenever
one is active its scalar occurs once in the corresponding exterior
numerator and once in its denominator. This normalization leaves the
summand unchanged. Their unit-direction matrices are bounded by
$D^4 I$. Replacing both numerator readouts by those with the enlarged
region deleted therefore costs at most $(5^4)^{16I}$. The full/ball
far-history factor with this region deleted averages to one as above.

Include all patches in the core conditioning, leaving the old leaves
outside the patches for the final order-two step. After H\"older on
the activity and Cauchy--Schwarz on the inverse ratios, delete each
ordinary ring before its projected center. At $(3,7)$ and $(5,3)$ the
zero-leg singleton cost is respectively $C_4(7)<8$ and
$C_{8/3}(3)<64$, using $\Gamma(1/3)<4$. At $(4,4)$ start with an
ordinary adjacent pair on the ring. Its zero-leg Gaussian dimer with
dimensions $4,4,4$ has fourth inverse moment below $2^{17}$. Indeed,
keep two disjoint $2\times2$ output blocks from disjoint endpoint
rows and columns. Their independent normalized squared norms $Z_i$
satisfy $Z\ge(Z_1+Z_2)/4\ge\sqrt{Z_1Z_2}/2$. For either $Z_i$,
condition on its $2\times4$ first matrix. With $W_2=GG^*/4$,
$\E Z_i^{-2}\le C_2(4)\E\lambda_{\min}(W_2)^{-2}\le (8/3)32$.
The last bound uses $(\Tr W_2^{-1})^2\le
2\sum_j[(W_2^{-1})_{jj}]^2$ and the Schur complement, which gives
$[(W_2^{-1})_{jj}]^{-1}\sim\mathrm{Gamma}(3,1)/4$.
Convex ordering extends the dimer bound to every larger dimension.
The remaining ordinary ring sites can be removed in connected order
with a closed leg; their costs are below $64$. Each center then
has all its legs closed, costing at most $C_4(D^4)<2$ even for a
single physical row. Normalizing newly added ordinary sites only
divides out radial inverse moments. Thus every patch costs at most
$2^{17}64^8=2^{65}$ even before weakening the powers to one.

With all marks removed, the remaining inverse ratios can use the
original core and leaf estimates. Fill previously removed core sites
in the denominator by fresh ordinary tensors by Jensen, while
keeping the leaves in the patches inactive. The original graph and
its dimer accounting thus apply. If a fully active initial seed is
needed, use the zero-leg singleton or dimer just bounded in the
initial square and complete that square with closed-leg deletions.
At each marked activity site the ordinary spin weight
$p_0^{-|x|}$ may be replaced by one, increasing its $m$th-root charge
by at most $p_0^{(2m-1)/m}<2^6$. The one-copy rows outside the ball
and the centered test root behave as in
Theorem~\ref{ext:thm:directbornsix}. The total added factor is at
most $2^{240I}$. Since $W$ is connected with at most $5n$ sites,
Lemma~\ref{ext:lem:steiner} gives $I\le1+10n/r$. The worst base among
these three rows of Proposition~\ref{ext:prop:physicaldimers} is
$.990$, and $r=200000$ suffices.

The exact scalar comparisons are in \path{sparse_norm_cascade_check.py}.
Sum over supports reaching the other hole or the ball exterior with the
same polynomial and $H^{n/L}$ losses as in the unmarked proof.
Finite tori can use exact contraction. For prescribed outcomes the
uniform log moments of single-site insertions, also with one physical
row, convert the first moment of $Q-1$ to exponential mean log decay
by taking a sufficiently high log moment. The relative algorithm then
follows from the standard telescoping reduction. For sampling sum
over true histories and use sequential coupling and Markov's inequality
as in Theorem~\ref{ext:thm:directbornsix}.
\end{proof}
\subsection{Causal measurement choices}
\label{ext:sec:adaptivebornprotocol}
\begin{corollary}[Outcome-dependent measurement protocols]
\label{ext:cor:adaptivebornprotocol}
Fix a protocol before drawing the Gaussian input. After each history
it may stop or use the previous outcomes to choose a new site and
a local orthonormal basis. Suppose every possible measurement path
obeys one of the geometries in Theorem~\ref{ext:thm:directbornsix}
or~\ref{ext:thm:directprofiles}, at a bond dimension sufficient for
sampling there. With input probability at least $1-\eta$, the
sampler's law on the complete transcript is within total variation
$\epsilon$ of its true Born law. At fixed geometric parameters the
radius is $O_{D,p}(\log(N/(\epsilon\eta)))$.

The same conclusion holds throughout
Theorem~\ref{ext:thm:sparsenormcascade} when the protocol selects
sites from a fixed allowed set having the stated separation. Without
a fixed allowed set, pairwise separation on each possible path
suffices at $r\ge45000$ for $D=2,p\ge9$ and at $r\ge8000$ for
$D=2,p\ge10$. The other three dimension quadrants in that theorem
retain $r\ge200000$. The sampler uses polynomially many arithmetic
operations in addition to executing the prescribed protocol.
\end{corollary}
\begin{proof}[Proof of Corollary~\ref{ext:cor:adaptivebornprotocol}]
Use a $p$-ary tree to describe the protocol. After a stop one may
pad the tree to depth $N$ with independent uniform dummy symbols;
the original stopped transcript is recovered by discarding these
symbols. Along any history $h$ of length $t$ its selected bases and
sites are deterministic. The probability of this history on the
input remains $p^{-t}F_h(V)/F_\emptyset(V)$, treating dummy actions
as an identity. The one-step determinant of
Theorem~\ref{ext:thm:directbornsix} therefore still applies at each
node with a real next site. It uses the Gaussian estimates for
fixed sites and bases after $h$ is fixed.

At a fixed step group histories by their next site $v$ and sum over
all size-$n$ supports $S$ reaching the ball exterior from $v$.
For the direct full/ball theorems the deletion region $W=N[S]$ is
fixed at this point. Their activity and cavity charges are uniform
on every history in the group by the assumed pathwise geometry,
including its next site. After integrating the interior, the only
history-dependent quantity left is the nonnegative density
$F_h(V\setminus W)/F_\emptyset(V\setminus W)$. Drop the indicator
selecting these histories and apply~\eqref{ext:eq:fixedregionaverage} at this fixed $W$. The extra
sum over $v$ costs at most $N$. There are at most $N$ real sampling
steps on a path. The expected total-variation bound is consequently
$C N^2\vartheta^R$, which gives the stated logarithmic radius and
high-probability assertion. Causal decisions coincide under the
sequential coupling until the first differing symbol.

For the enlarged cavities of
Theorem~\ref{ext:thm:sparsenormcascade}, a fixed allowed set lets
one place all its prescribed neighbor stars or square patches
before summing the histories. An unmeasured allowed site fits its
assigned upper cost. To remove this fixed-set requirement, write
$W_0=S$ in the Pauli proof and $W_0=N[S]$ in the Gaussian dimer
proof; let $w=|W_0|\le c n$ with $c=1,5$, respectively. Group once
more by the set $P$ of measured sites of $W_0$ up to and including
the chosen next site. The enlarged $W$ is fixed within this group.
All interior estimates there continue to use $P$ for the patches,
and after those estimates the group indicator can again be removed
in the nonnegative exterior sum. Distinct $P$ can now have distinct
deleted regions, so one pays for the number of groups.

Fix a permitted lower separation $r_0$. Lemma~\ref{ext:lem:steiner} on $W_0$ gives $|P|\le1+2w/r_0$. There are at most
\[
 r_0^{1+2w/r_0}(1+1/r_0)^w
\]
such subsets, by assigning the binomial sum fugacity $1/r_0$.
The previous charge $2^{b|P|}$ uses $b=42,240$ respectively.
For a base $\theta$ before these mark costs, the new geometric
factor is strictly below one whenever
\[
 \theta^{r_0}3^c r_0^{2c}2^{2bc}<1,
\]
using $(1+1/r_0)^{r_0}<3$. The rational checks in
\path{adaptive_born_protocol_check.py} verify this at
$(\theta,c,b,r_0)=(.998,1,42,45000),(.99,1,42,8000)$ and
$(.99,5,240,200000)$. The constant factors $r_0\,2^b$, the torus
opening loss, and the support-size polynomial are handled by the
same tail sum. None of these estimates selects a basis or an outcome
by looking at the Gaussian input. Independent private randomization
of a fixed protocol can also be averaged by conditioning on its seed.
\end{proof}
\subsection{Uniform postselection with large physical dimension}
\label{ext:sec:measuredislands}

\begin{theorem}[Uniform postselection on bounded measured components]
\label{ext:thm:measuredislands}
On the original Gaussian square torus with $D\ge2$ and $L\ge3$, fix
$X$ so that every nearest-neighbor component of $X$ has at most $m$
vertices. The conclusions below hold whenever
\[
                 p\ge512D^4\cdot 6^{m+1},
\]
and also at $D=2$, $p\ge25000$ for any independent set $X$.
At fixed $D,p,m$ there is a radius
$\ell=O_{D,p,m}(\log(N/(\epsilon\eta)))$ such that, with input
probability at least $1-\eta$, ball contractions on this same input
approximate the Born probability of \emph{every} choice of local
projectors on any subset of $X$ to relative error $\epsilon$.
The same event gives a sequential sampler within total variation
$\epsilon$ for every choice of local measurement bases on $X$.
The bases and projectors can be chosen after seeing the input.
The arithmetic cost per prescribed joint probability or per sample
is polynomial in $N,\epsilon^{-1},\eta^{-1}$.
\end{theorem}
\begin{proof}[Proof of Theorem~\ref{ext:thm:measuredislands}]
We prove a bound for arbitrary positive operators on the measured
sites. The two-network switching argument below also allows arbitrary
positive exterior tensors. Write $E_x$ for the full local Gram matrix
on the $M=D^4$ virtual states of a bath site $x\notin X$. If it is
active, use the positive split
\[
 E_x=\lambda_{\min}(E_x)I+
             (E_x-\lambda_{\min}(E_x)I).
\]
The second summand is called open. An inactive identity is always
closed; sites in $X$ and a designated test vertex $v$ are always
open. Degree-four identity tensors factor on their four virtual
legs. With unit-normalized maximally entangled bonds, two adjacent
closed sites give edge scalar one, and a closed neighbor presents
$I/D$ to an open component. Any local scalar normalization may be
included in both summands of the split.

\paragraph{Changing the exterior of a ball.}
Consider two positive networks with exterior conditions $a,b$ that
agree inside $B_\ell(v)$, except that we separately specify two
choices $U,V$ of the local operator at $v$. Denote their partition
functions by $Z_a(U),Z_b(U),Z_a(V),Z_b(V)$. Expand the two factors
of $Z_a(U)Z_b(V)$ independently in the bath splits inside the ball.
All configuration weights are nonnegative by positivity of the
environment at each open site. For a fixed configuration of other
splits, the conditional probability of opening $x$ in either copy is
at most $1-\lambda_{\min}(E_x)/\lambda_{\max}(E_x)$ by the operator
inequality $E_x-\lambda_{\min}(E_x)I\preceq
(1-\lambda_{\min}(E_x)/\lambda_{\max}(E_x))E_x$.
The conditional bound given previously exposed sites follows by
averaging, so a sequential coupling dominates the union by independent
open sites of probabilities
\[
 q_x=1-\bigl(\lambda_{\min}(E_x)/\lambda_{\max}(E_x)\bigr)^2 .
\]
All eigenvalues are positive almost surely in the stated ranges.
Let $T_{v,\ell}$ be the probability under this independent
percolation, conditional on the bath matrices, that $v$ connects to
the exterior when $X$ and $v$ are open. Declare the whole exterior open.

If the component of $v$ in the union misses the exterior, exchange
the two copies on this component, including $U,V$. Along its edge
boundary every neighboring site is closed in both copies. Component
factorization therefore preserves the product weight and gives an
involution onto the corresponding disconnected configurations for
$Z_a(V)Z_b(U)$. Both products have the same disconnected weight,
which is at least a $1-T_{v,\ell}$ fraction of either one. Thus, if
$T_{v,\ell}<1$, their ratio lies in
$[1-T_{v,\ell},(1-T_{v,\ell})^{-1}]$ whenever positive; if one
product vanishes, both vanish. This comparison is deterministic and
uniform over the local choices, the two exteriors, and all inactive
bath sites. It avoids inverse moments of a postselected outcome.

\paragraph{Paths through the bath.}
Put $q=\E q_x$. Since $X$ is fixed, averaging the conditional
percolation law over the bath gives independent common probabilities
$q$ at its eligible sites. An open connection has a shortest path,
with no edge between nonconsecutive vertices. Its first $\ell$ edges
form a chordless path on the torus. The interior of that segment has
at most $m$ consecutive measured vertices, so at least
$\ell/(m+1)-2$ of its vertices must be open bath sites. The segment
lifts to a chordless square-lattice path, since a planar chord or
repetition would project to one on the torus. For large balls covering
the torus use exact contraction.

The number of such paths of length $j$ from one vertex is at most
$C(119/50)^j$. To see this, retain the last eight steps, rotating their
first direction to the positive horizontal direction. There are $561$
chordless states. Extend one step only if this nine-step segment still
has distinct vertices and has no nonconsecutive neighbors. If $K$ is
the resulting transition matrix, the positive vector
$w=K^{40}\mathbf1$ obeys $Kw\le(119/50)w$ componentwise, as verified in
\path{dense_bath_islands_check.py}. Positivity bounds every later power,
and the finitely many shorter paths cost a constant. Consequently
$\E T_{v,\ell}\le C_m q^{-2}[(119/50)q^{1/(m+1)}]^\ell$.

\paragraph{Gaussian site probabilities.}
Write $C=E_x/p$. One has $q_x\le4\|C-I\|_\infty$, by comparing
the least and greatest eigenvalues to $1\mp\|C-I\|_\infty$ when
the norm is below one. For a $1/8$-net of the complex unit sphere
of size at most $17^{2M}$, the operator norm is at most $4/3$ times
the largest absolute quadratic form on the net; this follows by
approximating an extremal unit vector. For any one net vector the
quadratic form of $C$ is a normalized Gamma variable of shape $p$.
For either sign, its centered log moment generating function at
$0<\lambda<p$ is at most $\lambda^2/[2(p-\lambda)]$, by summing
the series for $-\log(1-\lambda/p)$. The log-sum-exp bound over both
signs, with $A=\log(2\cdot17^{2M})\le6M$, gives expected maximum
at most $\sqrt{2A/p}+A/p$ by taking
$\lambda=p\sqrt{2A/p}/(1+\sqrt{2A/p})$. Therefore
\[
 q\le\tfrac{16}{3}\bigl(\sqrt{12M/p}+6M/p\bigr)
          <6^{-(m+1)/2}\qquad(p\ge512M6^{m+1}).
\]
Since $(119/50)^2<6$, the path sum decays exponentially.

At $M=16$ use the trace-normalized Wishart matrix
$R=ME_x/\Tr E_x$, with eigenvalue spread $g$. As
$\lambda_{\max}(R)\ge1$, we have $q_x\le1-(1-g)_+^2$.
The latter function is concave. Moreover $g^8\le
2^7\Tr(R-I)^8$ by convexity of the eighth power applied to the
two extremal deviations. To compute the right side let $c_j$ be
the $j$-cycle. The normalized Gaussian direction is Haar on
$\mathbb C^M\otimes\mathbb C^p$; its permutation moment gives
\[
 \E\Tr R^j=\frac{M^j}{(Mp)_j}\sum_{\pi\in S_j}
         p^{\#\mathrm{cyc}(\pi)} M^{\#\mathrm{cyc}(c_j\pi)}
       \quad(j\ge1),\qquad \Tr R^0=M .
\]
The rising factorial comes from the Gaussian radial moment. At
$p=25000$ the exact binomial expansion through degree eight gives
$2^7\E\Tr(R-I)^8<(23/250)^8$.
This moment decreases with $p$: write the trace-one normalized
Wishart as a mixture of $p+1$ independent Haar projectors with
Dirichlet$(M,\ldots,M)$ weights $w_i$. It is the barycenter of the
normalized leave-one-out mixtures, with weights $(1-w_i)/p$.
Each remaining normalized mixture has the $p$-column law independently
of $w_i$. Jensen applies to the convex eighth power of the Schatten
eight-norm of $R-I$. Thus for all $p\ge25000$,
$q\le 2(23/250)-(23/250)^2$, with $(119/50)^2q<1$. This covers
$m=1$. All finite comparisons are in the same checker.

\paragraph{Simultaneous approximation.}
Choose a radius $O_{D,p,m}(\log(N/(\epsilon\eta)))$ so that
$\sum_v T_{v,\ell}\le\epsilon/16$ except on an input event of
probability at most $\eta$, by the path bound and Markov's inequality.
On this one event all comparisons above hold with log cost at most
$2T_{v,\ell}$ per site. Telescope the norm in any fixed order, computing
each insertion with the exterior replaced by identities. The accumulated
log error is at most $2\sum_v T_{v,\ell}$, also for the fully traced
normalization; combining the two gives the relative probability bound.
If a first exactly zero insertion occurs the comparison gives an exact
zero locally, and the algorithm returns zero. Earlier positive
denominators stay positive after deleting exterior positive operators,
by domination of each deleted operator by a scalar identity.

For a sampler, compute directly at the next measured site the
one-site law in the truncated ball, keeping the prefix operators
inside. Its denominator is the fully traced tensor at the test site
and equals the sum of its candidate numerators. Comparing each
candidate to the true law with this same local denominator gives
identical support and pointwise likelihood ratio between
$1-T_{v,\ell}$ and its reciprocal. The pathwise sum of log errors
over all measured sites is at most $2\sum_v T_{v,\ell}$; summing the
probabilities gives the claimed total-variation bound. This reasoning
holds for each history, including bases chosen as a function of prior
outcomes. Each ball costs $D^{O(\ell)}$ operations at fixed $p,D$,
with exact contraction once $\ell+1\ge L/2$.
\end{proof}

\begin{remark}[Fully measured sets]
\label{ext:rem:sampling}
Theorem~\ref{ext:thm:sampler} needs a fixed separation $r$, because
each measured site lacks the per-site gain $p^{-s/2}$ of the second
moment. When every site is measured, the network is the squared
amplitude, where $x_s\ge1$ and the method fails
(Section~\ref{sec:discussion}). Table~\ref{tab:numdefect} shows that the
decay of the cross-ratio indeed weakens as the defect density grows.
\end{remark}

\section{Cluster expansions at growing bond dimension}
\label{app:growingD}
This section establishes the two algorithms that work directly from
the support expansion, without cavities. A truncation controlled by
second moments works for $(864N/\eta)^{1/4}N^\delta\le D\le N^\beta$,
with fixed $\delta>0$ and $\beta<\infty$
(Theorem~\ref{ld:thm:perimeterpoly}), and a convergent cluster expansion
of $\log F$ works for $D\gtrsim\log(N/\eta)$
(Theorem~\ref{ld:thm:polylog}). At fixed $D$ the cluster expansion
diverges (Proposition~\ref{ld:prop:nogo}), which is why
Section~\ref{sec:strongbath} requires a different method. Throughout,
$p=2$, $G$ is the $L\times L$ torus with $L\ge4$, and we adopt the
normalization of Lemma~\ref{lem:support}: $F=Z/(2^ND^{2N})=Z/\E Z$,
$N_v=E_v-2I$, $Y_S=\Contr[N_v/2\ (v\in S);\ I\ (v\notin S)]/D^{2N}$,
and $\E|Y_S|^2=2^{-|S|}D^{-|\partial S|}$. Both theorems are proved for
the continuous Gaussian ensemble; we do not treat the bit model here.

\subsection{Contours and small cuts}

\begin{lemma}[Contour sum]
\label{ld:lem:contour}
Put $\mathcal Q_D=\sum_{S\subseteq V}D^{-|\partial S|}$. For every real
$D\ge6$,
\begin{equation}
 \mathcal Q_D\le 2\exp(27N/D^4).
 \label{ld:eq:perimeterQ}
\end{equation}
\end{lemma}
\begin{proof}
Every cut gives an even subgraph of the dual
square torus, with exactly two preimages $S$ and $V\setminus S$.
Decompose each even subgraph deterministically into edge-disjoint
simple cycles; the collection determines its edge union, so the map is
injective. Allowing all collections of simple cycles, including
overlapping and noncontractible ones, gives
\[
 \mathcal Q_D\le2\prod_\gamma(1+D^{-|\gamma|})
 \le2\exp\Big(\sum_\gamma D^{-|\gamma|}\Big).
\]
The dual graph has degree four and girth four. The number of
length-$\ell$ cycles is at most $N3^\ell/6$, by rooting, orienting, and
bounding nonbacktracking walks. Hence
\[
 \sum_\gamma D^{-|\gamma|}
 \le\frac N6\sum_{\ell\ge4}(3/D)^\ell
 =\frac{27N}{2D^4(1-3/D)}\le\frac{27N}{D^4}. \qedhere
\]
\end{proof}
In the language of random tensor networks~\cite{sm:hayden,sm:vasseur},
$\sum_S2^{-|S|}D^{-|\partial S|}$ is a domain-wall partition function
and~\eqref{ld:eq:perimeterQ} is a Peierls estimate.

\begin{lemma}[Small cuts and contraction of minority supports]
\label{ld:lem:minoritycut}
If $S\subseteq C_L\square C_L$ has $1\le k=|S|\le N/2$ and
$b=|\partial S|$, then $b\ge\min\{4\sqrt k,L\}$; in particular,
$k\le b^2$ and $b\ge4$.
The supports with $|\partial S|\le B$ can be enumerated from at most
$2\sum_{j\le B}\binom{2N}{j}$ candidates. For $1\le|S|\le N/2$, the
coefficient $Y_S$ can be computed in
$\operatorname{poly}(N)D^{O(\sqrt{|S|})}\le\operatorname{poly}(N)D^{O(|\partial S|)}$
arithmetic operations after $O(ND^8)$ preprocessing.
The whole torus can be contracted in
$\operatorname{poly}(N)D^{O(\sqrt N)}$ operations.
\end{lemma}
\begin{proof}
Let $r$ and $c$ be the numbers of occupied rows and columns. If
$r,c<L$, every occupied row and column is mixed, so
$b\ge2(r+c)\ge4\sqrt{rc}\ge4\sqrt k$.
If $r=L$, at most $k/L\le L/2$ rows can be full; each remaining row
contributes at least two horizontal boundary edges, giving
$b\ge L\ge\sqrt k$. The case $c=L$ is identical. This argument covers
disconnected supports and winding strips alike.

To enumerate the supports, iterate over all edge sets $H$ with
$|H|\le B$ and solve the binary constraints
$\sigma_u\oplus\sigma_v=\mathbf1_{uv\in H}$ by graph traversal.
Discard inconsistent systems; each consistent system has exactly two
solutions because $G$ is connected, yielding the two candidate supports
with cut $H$. Retain those of size at most $\lfloor N/2\rfloor$ (both
if they have equal size).

To compute $Y_S$, let $\mathcal E(S)$ be the edge set of $G[S]$ and
$e=|\mathcal E(S)|$. Closing a double leg means contracting its ket and
bra indices together. For each of the sixteen subsets $I$ of the four
legs at $v$, let $N_{v,I}$ denote $N_v$ with every double leg outside
$I$ closed. Letting $I_v$ be the legs of $v$ in $\mathcal E(S)$ and
eliminating the identity sites $v\notin S$ yields
\begin{equation}
 Y_S=2^{-k}D^{e-4k}\Contr_{G[S]}[N_{v,I_v}].
 \label{ld:eq:perimetermarginal}
\end{equation}

To contract $G[S]$, let $t=\lceil\sqrt k\rceil\le L$ and label the
rows $0,\ldots,L-1$. Among the $t$ residue classes of row labels modulo
$t$, choose one containing at most $k/t$ vertices of $S$. Fix all
double-edge indices incident on those vertices (at most $4k/t$ edges)
and sum over them in an outer loop. The remaining graph decomposes into
horizontal bands of height at most $2t$ (the factor of two accommodates
the periodic seam when $t\nmid L$). Each band is contracted by a column
sweep whose cut, including the column-periodic seam, contains $O(t)$
double edges. With double-bond dimension $D^2$, the total cost is
$\operatorname{poly}(N)D^{O(k/t+t)}=\operatorname{poly}(N)D^{O(\sqrt k)}$,
and $\sqrt k\le b$. The same construction with $k=N$ contracts the
torus.
\end{proof}

\subsection{A second-moment algorithm}
\label{ld:sec:perimeter}

This subsection and the next test how far the support expansion of
Section~\ref{sec:support} reaches as $D$ decreases, keeping $p=2$,
$L\ge4$, $N=L^2$, and $F=Z/(2^ND^{2N})=Z/\E Z$.
The simplest algorithm relies solely on the second moments of
Lemma~\ref{lem:support}: it truncates the support expansion of $F$ by
boundary length and contracts each retained term exactly. This works
for $D^4\ge864N^{1+4\delta}/\eta$ with fixed $\delta>0$---just inside
the regime $D^4\gtrsim N/\eta$ where $F$ concentrates around its
mean---and has the advantage of explicit constants and a short proof.

\begin{theorem}[Relative approximation at arbitrary precision]
\label{ld:thm:perimeterpoly}
Fix constants $\delta>0$ and $\beta<\infty$.
For $0<\epsilon,\eta\le1/2$, put
\[
 D_0=(864N/\eta)^{1/4}.
\]
Suppose the integer bond dimension satisfies
\begin{equation}
 D_0N^\delta\le D\le N^\beta.
 \label{ld:eq:perimeterregime}
\end{equation}
There is a deterministic algorithm with arithmetic cost polynomial in
$N,\epsilon^{-1},\eta^{-1}$ such that
\[
 \Prob_A\{ |\widehat Z-Z|\le\epsilon Z\}\ge1-\eta.
\]
The degree of the polynomial depends only on $\delta$ and $\beta$. The
two conditions in~\eqref{ld:eq:perimeterregime} force
$\eta\ge864N^{1+4\delta-4\beta}$, so the failure probability is at best
polynomially small and the dependence on $\eta^{-1}$ never exceeds a
polynomial in $N$.
\end{theorem}
\begin{proof}
Let $h=\lfloor N/2\rfloor$, $\theta=\eta\epsilon^2/64$, and
$\zeta=D_0/D<1$.
If $2^{-h}>\theta$, contract the network exactly using
Lemma~\ref{ld:lem:minoritycut}.
Otherwise choose the least integer $B\ge0$ with $\zeta^B\le\theta$ and set
\begin{equation}
 P=\sum_{\substack{|S|\le h\\ |\partial S|\le B}}Y_S,
 \qquad \widehat Z=2^ND^{2N}P.
 \label{ld:eq:perimeteralgorithm}
\end{equation}
These cutoffs depend only on the parameters, not on the tensors, and
$B$ can be found using fourth powers, $(864N/(\eta D^4))^B\le\theta^4$,
avoiding logarithms.

\emph{Accuracy.} Since $D_0\ge6$,
Lemma~\ref{ld:lem:contour} gives
\[
 \mathcal Q_D\le\mathcal Q_{D_0}
 \le2e^{\eta/32}\le3,\qquad
 \mathcal Q_D-2\le\eta/8.
\]
By orthogonality,
\begin{align*}
 \E|F-P|^2
 &\le\sum_{|S|>h}2^{-|S|}D^{-|\partial S|}
   +\sum_{|\partial S|>B}2^{-|S|}D^{-|\partial S|}\\
 &\le 3\cdot2^{-h}+\zeta^{B+1}\mathcal Q_{D_0}
 \le6\theta,
\end{align*}
where double-counting the overlap only weakens the bound. Separating
the full support from proper nonempty supports gives
\begin{equation}
 \E|F-1|^2
 \le2^{-N}+\tfrac12(\mathcal Q_D-2).
 \label{ld:eq:Fvariance}
\end{equation}
Chebyshev's inequality yields
\[
 \Prob\{F<1/2\}
 \le4\cdot2^{-N}+\eta/4
 \le\eta/64+\eta/4=17\eta/64,
\]
since $2^{-N}\le2^{-h}\le\theta$ and $\epsilon^2\le1/4$.
On $\{F\ge1/2\}$, an additive error of at most $\epsilon/2$ guarantees
relative error at most $\epsilon$, so the total failure probability is
at most
\[
 17\eta/64+4(6\theta)/\epsilon^2=41\eta/64<\eta.
\]

\emph{Cost of the truncation branch.} Here
\[
 B\le1+\frac{\log(64/(\eta\epsilon^2))}{\delta\log N},
\]
so Lemma~\ref{ld:lem:minoritycut} gives
\[
 T\le O(ND^8)+\operatorname{poly}(N)(2N)^{B+2}D^{O(B)}
  \le N^{O(1+\beta)}
    \left(\frac{64}{\eta\epsilon^2}\right)^{O((1+\beta)/\delta)}.
\]
(If $B>2N$, enumeration stops at all $2N$ edges.)

\emph{Cost of the exact branch.} Entering this branch implies
$\log(1/(\eta\epsilon^2))>h\log2-\log64$, hence
$N=O(1+\log(1/(\eta\epsilon^2)))$. Since $D\le N^\beta$ and
$\sqrt N\log N=O(N)$,
\[
 \operatorname{poly}(N)D^{O(\sqrt N)}
 \le\operatorname{poly}(N)(\eta\epsilon^2)^{-O(\beta)}.
\]
The exact branch also ensures that the full support---which has empty
boundary but variance $2^{-N}$---is not discarded when very high
precision is requested.
\end{proof}

\begin{proposition}[The trivial estimator at moderate precision]
\label{ld:prop:trivial}
Let $0<\eta\le1/2$, $D\ge D_0=(864N/\eta)^{1/4}$, and $\zeta=D_0/D$,
and assume $\zeta^2\le\epsilon\le1/2$ and $2^{-N}\le\eta\epsilon^2/8$.
Then the input-independent constant $\widehat Z_0=\E Z=2^ND^{2N}$
satisfies
\[
 \Prob_A\{|\widehat Z_0-Z|\le\epsilon Z\}\ge1-\eta.
\]
Under~\eqref{ld:eq:perimeterregime}, $\zeta^2\le N^{-2\delta}$; on the
other hand, $\E|F-1|^2\ge N/(2D^4)$.
\end{proposition}
\begin{proof}
Here $D\ge D_0\ge(864\cdot32)^{1/4}\ge6$ and
$x=27N/D^4=\eta\zeta^4/32\le1$, so Lemma~\ref{ld:lem:contour} gives
$\mathcal Q_D-2\le2(e^x-1)\le4x\le\eta\zeta^4/8$.
By~\eqref{ld:eq:Fvariance} and Chebyshev's inequality,
\[
 \Prob\{|F-1|>\epsilon/2\}
 \le\frac{4\cdot2^{-N}}{\epsilon^2}+\frac{\eta\zeta^4}{4\epsilon^2}
 \le\frac\eta2+\frac\eta4.
\]
On the complementary event, $|F-1|/F\le(\epsilon/2)/(1-\epsilon/2)\le\epsilon$.
The lower bound on $\E|F-1|^2$ follows by summing~\eqref{eq:supportmoment}
over the $N$ singletons, each of which has $|\partial S|=4$.
\end{proof}

Theorem~\ref{ld:thm:perimeterpoly} therefore goes beyond the constant
estimator only for $D^{-C\sqrt N}<\epsilon<(D_0/D)^2$: below
$D^{-C\sqrt N}$, exact contraction at cost
$\operatorname{poly}(N)D^{O(\sqrt N)}$ is already polynomial in
$\epsilon^{-1}$. Heuristically, $F-1$ has typical scale
$\sqrt{N/2}/D^2$---the standard deviation of the singleton sum---which
lies below $(D_0/D)^2$ by a factor of $\sqrt{1728/\eta}$. The constant
estimator should therefore remain accurate somewhat below $(D_0/D)^2$,
leaving $D^{-C\sqrt N}\ll\epsilon\ll\sqrt N/D^2$ as the regime where
the algorithm is genuinely needed (we do not prove the corresponding
anticoncentration).

\begin{remark}[When the strip order matters]
\label{ld:rem:strip}
If $\epsilon,\eta\ge N^{-c}$ for a constant $c$, then
$B\le1+(3c+3/2)/\delta$ is constant and every retained support
satisfies $|S|\le B^2$. Any contraction order then costs
$\operatorname{poly}(N)D^{O(B^2)}$, reducing the algorithm to a
fixed-order perturbative expansion. The $D^{O(\sqrt k)}$ strip order of
Lemma~\ref{ld:lem:minoritycut} is needed in
Theorem~\ref{ld:thm:perimeterpoly} only when
$\log(1/\epsilon)\gg\log N$ (since~\eqref{ld:eq:perimeterregime} forces
$\log(1/\eta)=O(\log N)$), where brute-force contraction of retained
supports would be quasi-polynomial.
\end{remark}

\subsection{Logarithmic bond dimension}
\label{ld:sec:polylog}

We now lower the bond-dimension requirement from polynomial to
logarithmic by expanding $\log F$ instead of $F$ and controlling all
moments of the random activities (Theorem~\ref{ld:thm:polylog}). In
contrast, the algorithm of Section~\ref{ld:sec:perimeter} truncates $F$
directly in $L^2$ and therefore needs $D^4\gtrsim N^{1+4\delta}/\eta$.
Section~\ref{ld:sec:nogo} then shows that this cluster expansion cannot
reach fixed $D$.
\begin{theorem}[Logarithmic threshold]
\label{ld:thm:polylog}
Let $L\ge4$ and $0<\eta<1$. If $N\ge648$, assume moreover
$\log(2N/\eta)\le e^{N/11-2}$ and
\begin{equation}
 D\ \ge\ \max\bigl\{3000,\ 40r\bigr\},\qquad
 r:=\max\{46,\lceil\tfrac12\log(2N/\eta)\rceil\}.
 \label{ld:eq:threshold}
\end{equation}
Then there exist an event $\mathcal G$ depending only on the
tensors---the whole space if $N<648$, and the event~\eqref{ld:eq:good}
otherwise---with $\Prob(\mathcal G)\ge1-\eta$, and a deterministic
algorithm $\mathcal A(A,\epsilon)$ such that on $\mathcal G$,
$|\widehat Z-Z|\le\epsilon Z$ for every $\epsilon\in(0,1]$. For an
absolute constant $c_{\rm pl}$, the algorithm uses at most
$(N/\epsilon)^{c_{\rm pl}}$ arithmetic operations when
$\epsilon\ge N e^{-N/100}$, and at most
$\operatorname{poly}(N)D^{c_{\rm pl}\sqrt N}$ operations otherwise
(which is still $(N/\epsilon)^{O(1)}$ when $\log D\le\sqrt N$).
\end{theorem}

The first cost regime is nonempty only when $Ne^{-N/100}\le1$, namely
for $N\ge648$ ($L\ge26$). For smaller $N$, exact contraction handles
every $\epsilon\in(0,1]$ without requiring the bounds on $\eta$ or $D$.
The condition on $\eta$ excludes only doubly exponentially small
failure probabilities: for $N\ge648$, it permits $\log(1/\eta)$ up to
about $5\times10^{24}$.

\emph{Given $D$.} The proof of Proposition~\ref{ld:prop:good} with
$D\ge3000$ and $r=\lfloor D/40\rfloor\ge75$ shows that, for
$N\ge\max\{648,11(1+\log(D/20))\}$, $\mathcal G$ fails with probability
at most
\[
 (N+1)e^{-2\lfloor D/40\rfloor}\le e^2(N+1)e^{-D/20}.
\]
For $D=c\log N$ (with $N\ge e^{3000/c}$ so that $D\ge3000$), this bound
is polynomially small once $c>20$, and superpolynomially small whenever
$D/\log N\to\infty$. At fixed $D$, however, the bound exceeds one once
$N\gtrsim e^{D/20}$. This barrier is inherent to the uniform event
$\mathcal G$, not an artifact of the moment method: because $Y_{\{v\}}$
is nearly a centered Gaussian of variance $1/(2D^4)$, a single site
violates $|Y_{\{v\}}|\le\frac34D^{-3/2}$ with probability about
$e^{-0.56D}$, and by independence across sites $\mathcal G$ fails with
high probability once $N\gg e^{0.56D}$. Any proof built on this
$\mathcal G$ therefore stops at $N=e^{\Theta(D)}$ (the moment bounds
lose only a constant in the exponent), and going further requires
modifying the good event or permitting rare bad sites. Whether the
cluster expansion itself diverges below the scale
$N\approx e^{\Theta(D^4)}$ of Proposition~\ref{ld:prop:nogo} remains
open.

\paragraph{Comparison with the second-moment theorem.}
Because Theorem~\ref{ld:thm:perimeterpoly} controls only $\E|F-P|^2$,
it requires $\operatorname{Var}F\asymp N/D^4$ to be small---a regime
where the constant estimator $\E Z$ is already accurate at moderate
precision and failure probabilities can be at best polynomially small.
Once $D^4\lesssim N$, the lower bound $\E|F-1|^2\ge N/(2D^4)$
from~\eqref{eq:supportmoment} renders this second-moment argument
unavailable. Expanding $\log F$ instead reduces the requirement to
$D\gtrsim\log(N/\eta)$. On $\mathcal G$, the leading term of the
cluster expansion is $\sum_vY_{\{v\}}$, a sum of $N$ independent,
nearly Gaussian variables of total variance $N/(2D^4)$. Heuristically,
$\log F$ then fluctuates on scale $\sqrt N/D^2$, so the constant
estimator $\E Z$ fails at every fixed precision when $D^4\ll N$ (we do
not formalize this anticoncentration).

For realistic system sizes, the threshold~\eqref{ld:eq:threshold}
reduces to $D\ge3000$, since $r\le75$ unless $2N/\eta>e^{150}$. At
$D=3000$, Proposition~\ref{ld:prop:trivial} already guarantees that
$\E Z$ is accurate for
$\epsilon\ge\sqrt{864N/\eta}/D^2\approx3.3\times10^{-6}\sqrt{N/\eta}$;
in this range, Theorem~\ref{ld:thm:polylog} adds high-precision
approximation and a single good event valid uniformly in $\epsilon$.

\begin{lemma}[Gaussian-like moments uniformly in the polymer]
\label{ld:lem:moment}
Let $C\ne V$ be connected with $|C|=k\ge1$ and $|\partial C|=b$. If
$r\ge1$ and $D\ge4r$, then
\begin{equation}
 \E\,Y_C^{2r}\le R_{r,D}\,(2r-1)!!\,e^{2r^2(k-1)/D}\,
 2^{-rk}D^{-rb},
 \qquad R_{r,D}=2.1\sqrt{2r}\,\exp\Bigl(\frac{2(2r)^{3/2}}{3\sqrt{2D}}\Bigr).
 \label{ld:eq:moment}
\end{equation}
\end{lemma}
\begin{proof}
For $\tau\in\Pi_{2r}$ put $s(\tau)=|\tau|-r\ge0$; this vanishes exactly
for involutions. Since $\cyc(\tau)=r-s(\tau)$, the site weight
in~\eqref{eq:replica} equals $2^{-r}D^{-r\out(v)}a_v(\tau)$ with
\[
 a_v(\tau)=(2D^{\out(v)})^{-s(\tau)}\le1.
\]
The prefactors multiply to $2^{-rk}D^{-rb}$. Choose a spanning tree of
$C$ rooted at a vertex $v_0$ with $\out(v_0)\ge1$, which exists because
$C\ne V$ and $G$ is connected. Dropping the non-tree edge factors only
increases the sum, and we sum the resulting tree model from the leaves
upward. At each non-root vertex with parent spin $\tau_p$, bounding
$a_v\le1$, extending the sum to all of $S_{2r}$, and applying the
identity $\sum_{\pi\in S_n}x^{|\pi|}=\prod_{i=0}^{n-1}(1+ix)$ gives the
message bound
\[
 \sum_{\tau\in\Pi_{2r}}a_v(\tau)D^{-|\tau_p^{-1}\tau|}
 \le\prod_{i=0}^{2r-1}\Bigl(1+\frac iD\Bigr)\le e^{r(2r-1)/D}\le e^{2r^2/D}.
\]
It remains to bound the root sum $\sum_{\tau\in\Pi_{2r}}(2D)^{-s(\tau)}$,
using $\out(v_0)\ge1$. The exponential generating function of
fixed-point-free permutations counted by cycles is
$\exp(y\,\Lambda(t))$ with $\Lambda(t)=-\log(1-t)-t$. Hence, with
$y=2D$ and $m=2r$,
\[
 \sum_{\tau\in\Pi_{m}}(2D)^{-s(\tau)}
 =y^{-m/2}\,m!\,[t^m]\,e^{y\Lambda(t)}
 \le y^{-m/2}\,m!\,e^{y\Lambda(\rho)}\rho^{-m}
\]
for every $\rho\in(0,1)$, because all series coefficients are
nonnegative. Setting $\rho=\sqrt{m/y}=\sqrt{r/D}\le1/2$ (since
$D\ge4r$) yields $\Lambda(\rho)\le\rho^2/2+2\rho^3/3$ and hence
$y\Lambda(\rho)\le m/2+(2/3)m^{3/2}y^{-1/2}$. Combining this with
$m!\le e\sqrt m(m/e)^m$ shows that the root sum is at most
\[
e\sqrt{2r}\,\exp\bigl(\tfrac23(2r)^{3/2}(2D)^{-1/2}\bigr)(2r/e)^r.
\]
By Stirling's bounds, $(2r-1)!!\ge(2\sqrt\pi/e)(2r/e)^r\ge1.3(2r/e)^r$,
and $e/1.3<2.1$.
\end{proof}

\begin{remark}
Lemma~\ref{ld:lem:moment} gives
$\|Y_C\|_{2r}\le(R_{r,D}(2r-1)!!)^{1/(2r)}e^{rk/D}\|Y_C\|_2$ for
$r\le D/4$. By contrast, generic hypercontractivity for a degree-$2k$
Gaussian chaos gives only $(2r-1)^{k}$, a factor too large for compact
polymers; this is what confined Section~\ref{ld:sec:perimeter} to
second moments. The gain comes from the domain-wall suppression
$D^{-|\pi_u^{-1}\pi_v|}$ on internal edges. For dominoes, $L$-shaped
trominoes, and the $2\times2$ square, the exact
formula~\eqref{eq:replica} agrees with Monte Carlo simulations: on the
$2\times2$ square it yields $\E Y^4/(\E Y^2)^2\to3$ as $D\to\infty$,
and even at the smallest admissible bond dimension $D=4r$, exact domino
moments are $3.10$ and $15.64$ times $(\E Y^2)^r$ for $r=2,3$, close to
the Gaussian values $3$ and $15$ (Section~\ref{app:checks}).
\end{remark}

\subsubsection{A good event for the activities}
\label{ld:sec:good}

Fix $\lambda=3/4$ and define the event
\begin{equation}
 \mathcal G=\Bigl\{|Y_C|\le\lambda^{|C|}D^{-3|\partial C|/8}
 \ \text{for every connected }C\ne V\Bigr\}\cap
 \Bigl\{|Y_V|\le(4/5)^N\Bigr\}.
 \label{ld:eq:good}
\end{equation}

\begin{proposition}
\label{ld:prop:good}
Under the hypotheses of Theorem~\ref{ld:thm:polylog} and $N\ge648$,
$\Prob(\mathcal G)\ge1-\eta$.
\end{proposition}
\begin{proof}
\emph{The polymer $V$.} The proof of Lemma~\ref{ld:lem:moment} applies to
$S=V$, with two changes: no leg is closed by an identity, so the site
factor is $a_v(\tau)=2^{-s(\tau)}\le1$, and the root sum is at most
$|\Pi_{2r}|\le(2r)!$. Rooting a spanning tree anywhere gives
$\E Y_V^{2r}\le(2r)!\,e^{2r^2(N-1)/D}2^{-rN}$. With $D\ge40r$, Markov's
inequality gives
\[
 \Prob\{|Y_V|>(4/5)^N\}\le(2r)!\bigl(\tfrac{25}{32}e^{1/20}\bigr)^{rN}
 \le(2r)^{2r}\,0.8214^{rN}\le e^{-2r},
\]
where the last step uses $N\ge11(1+\log2r)$. This inequality holds for
$N\ge648$, since $2r\le\max\{92,\log(2N/\eta)+2\}$ and the hypothesis
on $\eta$ implies $\log2r\le N/11-1$. Finally, $e^{-2r}\le\eta/(2N)$.

\emph{Polymers $C\ne V$.} Applying Markov's inequality to $Y_C^{2r}$
and invoking Lemma~\ref{ld:lem:moment} gives
\[
 \Prob\{|Y_C|>\lambda^kD^{-3b/8}\}
 \le R_{r,D}(2r-1)!!\,e^{2r^2(k-1)/D}(2\lambda^2)^{-rk}D^{-rb/4}.
\]
Using $b\ge4$, $(2r-1)!!\le(2r)^r$, and $D\ge40r$, we have
$(2r-1)!!D^{-rb/4}\le(2r/D)^r\le20^{-r}$,
$e^{2r^2(k-1)/D}\le e^{rk/20}$, and
$R_{r,D}\le2.1\sqrt{2r}\,e^{0.211r}$. The right-hand side is therefore
at most $2.1\sqrt{2r}\,e^{0.211r}20^{-r}x^k$, where
$x=e^{r/20}(8/9)^r$.

For $r\ge46$, we have $4ex\le1/2$, so Lemma~\ref{lem:count}(1) gives
$\sum_{C\ni v}x^{|C|}\le\sum_{k\ge1}(4ex)^k\le1$, and also
$2.1\sqrt{2r}\,e^{0.211r}20^{-r}\le e^{-2r}$. A union bound over $v$
yields failure probability at most $Ne^{-2r}\le\eta/2$ (since
$2r\ge\log(2N/\eta)$). Combining this with the bound for $V$ gives
total failure probability at most $(N+1)e^{-2r}\le\eta$. Note that the
$C\ne V$ bound uses only $D\ge40r$ and $r\ge46$, so any such $r$ is
admissible.
\end{proof}

\subsubsection{Convergence on the good event and the algorithm}
\label{ld:sec:algorithm}

We apply the Koteck\'y--Preiss criterion~\cite{sm:kp}. Suppose nonnegative
functions $\mathsf a$ and $\mathsf d$ satisfy
\[
\sum_{C'\not\sim C}|w(C')|e^{\mathsf a(C')+\mathsf d(C')}\le\mathsf a(C)
\]
for every polymer $C$. Then the cluster expansion
$\log\Xi=\sum_X\phi(X)w^X$ converges absolutely and obeys
\[
\sum_{X\not\sim C}|\phi(X)w^X|e^{\mathsf d(X)}\le\mathsf a(C)
\]
for every polymer $C$, where $X$ ranges over clusters, $\phi$ is the
Ursell function, and $\mathsf d(X)$ is the sum of $\mathsf d$ over the
polymers in $X$.

\begin{proposition}[Koteck\'y--Preiss holds on $\mathcal G$]
\label{ld:prop:kp}
Let $a=1/40$, $\mathsf a(C)=a|C|$, and
$\mathsf d(C)=a|C|+\frac{|\partial C|}{64}\log D$. Under the hypotheses
of Theorem~\ref{ld:thm:polylog} with $N\ge648$, the activities $Y_C$
of~\eqref{eq:polymer} satisfy the Koteck\'y--Preiss criterion on
$\mathcal G$. Consequently,
$\sum_{X\not\sim\{v\}}|\phi(X)Y^X|e^{\mathsf d(X)}\le a$ for every
vertex $v$.
\end{proposition}
\begin{proof}
A polymer incompatible with $C$ meets the closed neighborhood of $C$,
which has at most $5|C|$ vertices. It therefore suffices to show
$\sigma_v:=\sum_{C\ni v}|Y_C|e^{\mathsf a(C)+\mathsf d(C)}\le a/5$. On
$\mathcal G$, with $q=\lambda e^{2a}<0.789$,
\[
 |Y_C|e^{\mathsf a(C)+\mathsf d(C)}\le q^{|C|}D^{-23|\partial C|/64}.
\]

\emph{Polymers $C\ne V$.} Splitting $b=\frac9{20}b+\frac{11}{20}b$ and
using $b\ge4$ together with $b\ge\beta=|\partial_VC|$
(Lemma~\ref{lem:count}(3) for nonempty $C\ne V$) yields
$D^{-23b/64}\le D^{-207/320}D^{-253\beta/1280}$. Since
$D^{253/1280}\ge3000^{253/1280}>4.86>1/(1-q)$, Lemma~\ref{lem:count}(2)
bounds their contribution by $qD^{-207/320}<0.00445$.

\emph{The polymer $V$.} Its contribution is at most
$(0.8\,e^{2a})^N<10^{-48}$, since $N\ge648$.

Altogether, $\sigma_v<0.005=a/5$.

Replacing $Y$ by $tY$ for $t\in[0,1]$ preserves the criterion, so the
cluster series converges and $\Xi(tY)\ne0$ throughout $[0,1]$. It
therefore defines the continuous branch of $\log\Xi(tY)$ vanishing at
$t=0$; at $t=1$, it is real (since the activities and Ursell functions
are real) and equals $\log F$ because $F>0$.
\end{proof}

\begin{proof}[Proof of Theorem~\ref{ld:thm:polylog}]
Set $M=\log(8aN/\epsilon)$ and $K=M/a$, and truncate the activities to
$\widetilde Y_C=Y_C\mathbf 1[\mathsf d(C)<M]$, which still satisfy the
Koteck\'y--Preiss criterion. Any cluster containing a removed polymer
has $\mathsf d(X)\ge M$, as does any cluster of total size $\|X\|\ge K$
(since $\mathsf d(X)\ge a\|X\|$). Summing Proposition~\ref{ld:prop:kp}
over $v$ therefore gives
\[
 \Bigl|\log F-\sum_{X:\ \|X\|<K}\phi(X)\widetilde Y^X\Bigr|
 \le Na\,e^{-M}=\epsilon/8 .
\]
If $\epsilon<Ne^{-N/100}$, the algorithm contracts the torus exactly in
$\operatorname{poly}(N)D^{O(\sqrt N)}$ operations. This covers every
$\epsilon\in(0,1]$ when $N<648$, where $\mathcal G$ is taken to be the
whole space.

Assume now that $\epsilon\ge Ne^{-N/100}$, so $N\ge648$ and
Propositions~\ref{ld:prop:good} and~\ref{ld:prop:kp} apply. Then
$M\le N/100+\log(8a)<N/100$, so $40M<N/2$ and $\mathsf d(V)=N/40>M$,
which removes $V$. Every retained polymer satisfies $|C|<40M<N/2$ and
$4\le|\partial C|<64M/\log D$. When $\log D\ge16M$, no polymer is
retained and the algorithm outputs $\E Z=2^ND^{2N}$ without reading the
input. Otherwise $D^8<e^{128M}$, so the $O(ND^8)$ preprocessing for
strip contraction costs $(N/\epsilon)^{O(1)}$. Since $|C|<N/2$ implies
$|C|\le|\partial C|^2$, Lemma~\ref{ld:lem:minoritycut} evaluates each
retained $Y_C$ in
$\operatorname{poly}(N)D^{c\sqrt{|C|}}\le\operatorname{poly}(N)e^{64cM}$
operations. After precomputing these activities, we reuse the cluster
enumeration and Ursell-function evaluation
from~\cite[Theorem~2.2]{sm:hpr} (with this precomputation replacing its
activity-cost hypothesis): enumerate connected vertex sets of size less
than $K$ through each vertex as in~\cite{sm:patelregts}, form the clusters
of total size less than $K$ rooted at their smallest vertex to avoid
double counting, and evaluate their Ursell functions, in $N e^{O(K)}$
operations. Clip this truncated sum to $[-N/40,N/40]$ before exponentiating.
On $\mathcal G$ its absolute value is at most $Na=N/40$ by
Proposition~\ref{ld:prop:kp}, summed over vertices. Evaluating $\exp$
to relative accuracy $\epsilon/4$ via
range reduction and a truncated Taylor series in
$\operatorname{poly}(N,\log(1/\epsilon))$ operations and multiplying by
$2^ND^{2N}$ yields
$|\widehat Z/Z-1|\le(1+\epsilon/4)e^{\epsilon/4}-1\le\epsilon$, at
total cost $N e^{O(M)}=(N/\epsilon)^{O(1)}$. Since the algorithm never
inspects $\eta$ or $\mathcal G$, a single event serves all $\epsilon$.
\end{proof}

\subsubsection{The cluster expansion diverges at fixed \texorpdfstring{$D$}{D}}
\label{ld:sec:nogo}
At fixed $D$ and growing $N$, the cluster expansion of $\log F$ in
polymer activities---with or without site normalization---fails to
converge absolutely with probability tending to one as $N\to\infty$.
This result does not rule out multiscale expansions that resum bad
regions~\cite{sm:frohlichimbrie,sm:vdkp} or interpolation methods beyond the
disk of convergence~\cite{sm:barvinok}. Both the centered and
site-normalized gases expand each double tensor around a multiple of
the identity (that is, around identity bond messages), so
Proposition~\ref{ld:prop:nogo} does not cover expansions around
instance-dependent belief-propagation fixed
points~\cite{sm:midhazhang,sm:midhabp}: while part~(1) holds for any polymer
gas, we do not show that an activity of a belief-propagation expansion
reaches modulus one.

\begin{proposition}[The cluster expansion diverges at fixed $D$]
\label{ld:prop:nogo}
The following hold.
\begin{enumerate}
 \item If the cluster expansion of~\eqref{eq:polymer} converges
 absolutely ($\sum_X|\phi(X)Y^X|<\infty$), then $|Y_C|<1$ for every
 polymer $C$. This necessary condition holds for any polymer gas; in
 particular, the Koteck\'y--Preiss criterion~\cite{sm:kp} fails for every
 choice of weight functions as soon as any activity has modulus at
 least one.
 \item Fix $D\ge2$. The events $\{Y_{\{v\}}\ge1\}$ ($v\in V$) are
 independent, each with probability $p_D=e^{-\Theta(D^4)}>0$.
 Consequently, the cluster expansion of $\log F$ converges absolutely
 with probability at most $(1-p_D)^N\to0$.
 \item The same holds for the site-normalized gas
 $F'=Z/(D^{2N}\prod_v\mu_v)$ with $\mu_v=\Tr E_v/D^4$ and activities
 $Y'_C=\Contr[E_v/\mu_v-I\ (v\in C);\ I]/D^{2N}$, whose single-site
 activities all vanish. For $D\ge3$ and every edge $uv$,
 $p'_D=\Prob\{Y'_{\{u,v\}}>1\}>0$, so $L\lfloor L/2\rfloor$ disjoint
 horizontal edges bound the convergence probability by
 $(1-p'_D)^{L\lfloor L/2\rfloor}$. For $D=2$, every edge activity is
 strictly less than one almost surely, but for every elementary square
 $\square$ of the torus $p'_2=\Prob\{Y'_\square>1\}>0$, and
 $\lfloor L/2\rfloor^2$ disjoint squares bound the convergence
 probability by $(1-p'_2)^{\lfloor L/2\rfloor^2}$.
\end{enumerate}
\end{proposition}
\begin{proof}
(1) Clusters consisting of $n$ copies of a single polymer $C$
contribute $\sum_{n\ge1}(-1)^{n+1}Y_C^n/n$, the Taylor series of
$\log(1+Y_C)$ in $Y_C$. Its absolute convergence forces $|Y_C|<1$. The
Koteck\'y--Preiss criterion implies absolute convergence.
(2) We have $Y_{\{v\}}=(\|A_v\|^2-2D^4)/(2D^4)$ with
$\|A_v\|^2\sim\mathrm{Gamma}(2D^4,1)$, which exceeds $4D^4$ with
probability $e^{-\Theta(D^4)}$, independently across sites.
(3) Write $E_v/\mu_v=D^4U_vU_v^\dagger$, where $U_v$ is uniform on the
unit sphere of $\mathbb C^{D^4}\otimes\mathbb C^2$ (independent of
$\mu_v$) and the partial trace over the second factor is understood.
For an edge $uv$, closing the three outer legs of $E_v/\mu_v-I$ gives
$D^4\rho_v-D^3I_D$, where $\rho_v$ is the reduced density matrix of
$U_vU_v^\dagger$ on the shared leg. Contracting the two sites yields
\[
 Y'_{\{u,v\}}=D\Tr\bigl(\rho_u\rho_v^{\mathsf T}\bigr)-1 .
\]
Take $U_u=U_v=e_x\otimes e_1$ with $e_x=e_1^{\otimes4}$, the product
basis vector with all four leg indices equal. Its reduced state on
every leg is the real rank-one projector $P=e_1e_1^{\mathsf T}$, so
$\rho_u=\rho_v=P$ and $Y'_{\{u,v\}}=D-1$. For $D\ge3$ this exceeds one,
and by continuity $Y'_{\{u,v\}}>1$ on an open set of positive measure.
At $D=2$, $\rho_v$ is the reduced state of a Gaussian vector in
$\mathbb C^2\otimes\mathbb C^{16}$ and is therefore full rank almost
surely, giving
$\Tr(\rho_u\rho_v^{\mathsf T})\le\lambda_{\max}(\rho_u)<1$ and hence
$Y'_{\{u,v\}}<1$.

For an elementary square, place the same vector $e_x\otimes e_1$ at all
four sites. Closing the two outer legs at each site leaves
$D^4P\otimes P-D^2I$ on its two legs inside the square. Expanding the
product, a subset $S$ of sites choosing the first term contributes
$(-1)^{4-|S|}D^{8+2|S|}D^{e(S^c)}$, where $e(S^c)$ is the number of
square edges with both endpoints outside $S$. Summing over $S$ and
dividing by the factor $D^{12}$ from the twelve edges meeting the
square gives
\[
 Y'_\square=D^4-4D^2+4D-1,
\]
which equals $7$ at $D=2$. By continuity, $Y'_\square>1$ on an open set
of positive measure (\path{nogo_square.py}).
Activities on disjoint edges or disjoint squares are independent.
\end{proof}

In summary, the cluster expansion of~\eqref{eq:polymer} diverges with
probability tending to one beyond $N\approx e^{cD^4}$, whereas for
$D\ge3000$ Theorem~\ref{ld:thm:polylog} establishes convergence up to
$N\approx e^{D/20}$ (both statements are asymptotic in $N$; for
$D\ge27$, divergence sets in only at astronomically large $N$). Neither
convergence nor divergence is proved for
$e^{D/20}\lesssim N\lesssim e^{cD^4}$ when $D\ge3000$, or for
$N\lesssim e^{cD^4}$ when $D<3000$, and for the site-normalized gas we
do not quantify $p'_D$ or the resulting divergence scale. A
constant-$D$ result uniform in $N$ therefore requires a different
approach, which Section~\ref{sec:fixedD} supplies.

\section{Edge decoration and Gaussian bias}
\label{app:bias}
For $\mu\ne0$, multiplication by $\overline\mu/|\mu|$ takes the
tensor law to that with mean $|\mu|$ and leaves each double tensor
unchanged. The bias estimates below use $\kappa=|\mu|/\sigma$.

\subsection{Edge-decorated square torus at zero mean}
\label{small:sec:decorated}

\begin{theorem}[Decorated lattice at $p=D=2$; proved]
\label{small:thm:decorated}
For $L\ge3$, replace every edge $xy$ of the $L\times L$ square torus by a path
$x,c_1,\ldots,c_k,y$ containing $k$ inserted degree-two vertices. Assign
every vertex physical dimension $p=2$, every edge bond dimension $D=2$, and
independent $\CN(0,1)$ entries to all vertex tensors (including the inserted
ones). For every fixed $k\ge8$ and all $\epsilon,\eta\in(0,1)$, a
deterministic algorithm approximates $Z$ with
\[
 \Prob_A\{|\log\widehat Z-\log Z|>\epsilon\}\le\eta
\]
in $N(N/(\epsilon\eta))^{O(1)}$ arithmetic operations, where $N=(2k+1)L^2$ and
the implicit constants may depend on $k$.
\end{theorem}
In the proof (Sec.~\ref{app:decorated}), a positive decomposition of each
$k$-site bridge dominates two-hole virtual correlations by bond-percolation
connectivity on the base square lattice at bond density $\bar\pi(k)$
(Proposition~\ref{dec:prop:bridge}). A Gaussian qubit map contracts
squared tangent lengths by at most $2/5$ in expectation. Averaging over
the radial part of the next map improves this bound for a chain and gives
$\bar\pi(k)<.496$ for $k\ge8$ (Theorem~\ref{dec:thm:radialbridge}),
below the bond threshold $1/2$ on the infinite square lattice~\cite{sm:harriskesten}.
There the probability of an open path reaching distance $r$ decays
exponentially in $r$~\cite{sm:duminiltassion}. Applying this estimate inside
balls that embed in the torus gives decay uniform in the torus size, and
Corollary~\ref{ext:cor:graph} then yields the norm algorithm.

A fraction $2k/(2k+1)$ of all vertices ($16/17$ at $k=8$) have degree
two, and contraction along each subdivided edge controls the effective
coupling between its endpoints; Theorem~\ref{small:thm:decorated} therefore
applies to the decorated geometry. Monte Carlo estimates of an upper bound
on $\bar\pi(k)$ suggest that $\bar\pi(k)<1/2$ may already hold at $k=5$
(Remark~\ref{dec:rem:length}).

\subsection{Two sufficient conditions on the bias}
A nonzero entry mean $\mu$ introduces the small parameter $\sigma/|\mu|$ without
altering the $L\times L$ torus, supplying a deterministic product background
for the support expansion. As a warm-up, consider arbitrary deterministic
tensors close to a product: after applying a Hadamard gate to each virtual leg
and a suitable unitary to each physical leg, write each site tensor as
$\alpha_v(P_v+Q_v)$ with $P_v$ a rank-one product tensor and $\|Q_v\|_F=b_v$.
If $\max_vb_v\le b<0.09353$ on a simple graph of maximum degree four,
we approximate $Z$ deterministically in polynomial time using Barvinok's
Taylor-interpolation method~\cite{sm:barvinok} and the local coefficient
computation of Patel and Regts~\cite{sm:patelregts} (Theorem~\ref{bias:thm:deterministic}). For i.i.d.\
$\CN(\mu,\sigma^2)$ entries on the square torus, this condition holds with
probability at least $1-\eta$ once $|\mu|/\sigma\gtrsim\sqrt{\log(N/\eta)}$
(Theorem~\ref{bias:thm:gaussian}; Sec.~\ref{app:bias}). Whereas that
all-sites bound forces $|\mu|/\sigma$ to grow with $N$, cavity telescoping
requires only a fixed constant bias.

\subsection{Sufficient bias ratios at higher dimensions}
\label{bias:sec:dimensionmain}
Increasing the bond dimension gives each closed virtual-index cycle more
labels, but also reduces the variance of the noise relative to the product
background. Counting both effects extends the norm algorithm to the low
dimensions outside the zero-mean guarantee of Proposition~\ref{ext:prop:p}.

\begin{corollary}[Fixed-bias norm approximation across dimensions]
\label{bias:cor:dimensions}
On the full $L\times L$ square torus, $L\ge4$, take independent
$\CN(\mu,\sigma^2)$ entries with $\mu\in\mathbb C$ and $\sigma>0$.
Choose $(p_0,D_0,\kappa_0)$ from the four triples below.
\[
 \begin{array}{c|cccc}
 (p_0,D_0)&(2,2)&(2,3)&(2,4)&(3,2)\\ \hline
 \kappa_0&6&15/4&5/2&9/4
 \end{array}
\]
For any fixed $p\ge p_0$, $D\ge D_0$, it suffices that
\begin{equation}
 \frac{|\mu|}{\sigma}\ \ge\
 \kappa_0\frac{D_0^2}{D^2}\frac{D-1}{D_0-1}.
 \label{bias:eq:dimensionthreshold}
\end{equation}
Then for $0<\epsilon,\eta<1$ a deterministic algorithm estimates the
squared norm of the given PEPS to relative error $\epsilon$ with
probability at least $1-\eta$ over the tensors. Its arithmetic cost is
$N(N/(\epsilon\eta))^{O_{p,D}(1)}$, uniformly in the bias in this range.
\end{corollary}
Taking $p=p_0$ and $D=D_0$ gives the four sufficient ratios in the
table. In the proof, only closed cycles contribute free indices to a
Gaussian pairing. At $p=3$ the third physical component also bounds the
second inverse moment needed when a site is removed
(Sec.~\ref{bias:sec:dimensions}).

\subsection{The decorated lattice}
\begin{remark}[The decoration length]
\label{dec:rem:length}
Theorem~\ref{dec:thm:radialbridge} gives $\bar\pi(k)<.496$ from
$k=8$, below the square-lattice bond threshold. Counting self-avoiding
paths gives exponential decay when $\mu_{\rm SAW}\bar\pi(k)<1$:
a torus path lifts to the square lattice, where the number of $n$-step
paths is $O(\lambda^n)$ for every $\lambda>\mu_{\rm SAW}$.
At $k\ge9$ the bridge bound is $.374$, which suffices with either
Couronn\'e's upper bound $2.662343$~\cite{sm:couronnesaw} or Tomar's
$2.6586513$~\cite{sm:tomarsaw}. At $k\ge10$ the elementary bound of three
continuations per step already suffices.

Taking the marginals of the bridge operator $J_b$ as the product factors
$\sigma_b,\tau_b$ in~\eqref{dec:eq:sandwich} yields a random upper bound
on each bridge's contribution to $\bar\pi(k)$. The sample means of this
bound are $0.65$, $0.43$, $0.25$, and $0.14$ for $k=4,5,6,7$,
respectively (\path{bridge_density_mc.py}, floating point),
suggesting that $\bar\pi(5)<1/2$ and $3\bar\pi(6)<1$. The main losses in
the analytic bridge estimate come from bounding the largest Choi deviation by a mean-square norm and applying
the uniform tangent estimate along a finite chain.
\end{remark}

\subsection{A deterministic neighborhood of a product tensor}
\label{bias:sec:deterministic}

On a simple graph of maximum degree four, apply the normalized real
Hadamard matrix $H/\sqrt2$ (which is orthogonal and symmetric) to both
ends of each virtual edge; this leaves the contraction unchanged. View
the resulting tensor $\widetilde A_v$ at vertex $v$ as a
$2\times 2^{\deg(v)}$ matrix mapping virtual indices to physical
indices. Let $a_v\in\mathbb C^2$ be its all-zero virtual column and
$B_v$ the matrix of remaining columns. Assuming $a_v\ne0$, set
$\alpha_v=\|a_v\|_2$ and $b_v=\|B_v\|_F/\alpha_v$. Choosing a physical
unitary $U_v$ with $U_v a_v=\alpha_ve_0$ yields
\[
 \alpha_v^{-1}U_v\widetilde A_v=P_v+Q_v,\qquad
 P_v=e_0\otimes e_0^{\otimes\deg(v)},\quad
 Q_v(s,0,\ldots,0)=0,\quad \|Q_v\|_F=b_v.
\]
Physical unitaries preserve $Z$. Set $Z_0=\prod_v\alpha_v^2$.

\begin{theorem}[Deterministic strong-bias region]
\label{bias:thm:deterministic}
At $p=D=2$, set $b=\max_vb_v$. Take $\beta=0.09353$ on a simple graph of
maximum degree four, or $\beta=0.09458$ on an $L\times L$ square torus
with $L\ge15$. If $0<b<\beta$ and $\rho=\beta/b$, a deterministic
algorithm approximates $Z$ to relative error $\epsilon\in(0,1]$ in
\begin{equation}
 N\exp O\left(1+
 \frac{\log(N/\epsilon)+\log^+(1/(\rho-1))}{\log\rho}\right)
 \label{bias:eq:cost}
\end{equation}
arithmetic operations, where $\log^+x=\max\{0,\log x\}$.
In particular, the cost is polynomial for every fixed $b<\beta$.
If $b=0$, then $Z=Z_0$ exactly.
\end{theorem}

The algorithm uses Barvinok's interpolation~\cite{sm:barvinok}, with
coefficients computed locally as in~\cite{sm:patelregts}. Networks whose
tensors are entrywise close to the all-ones tensor (a multiple of
$e_0^{\otimes d}$ in the Hadamard basis) are already known to be
zero-free and efficiently approximable~\cite{sm:regts,sm:patelregts}. Because
our hypothesis is a Frobenius bound in the Hadamard basis and the
expansion also runs over the physical ket--bra contractions, this
setting is not of their entrywise form, so we derive the counting and
zero-free estimates explicitly.

The doubled graph is $\widehat G=G\mathbin\square K_2$, where each
vertex $u$ over $v=v(u)\in V$ has $\deg(v)\le4$ virtual slots and one
physical matching slot. By orthogonality, the bra tensor
$\overline{P_v}+\overline{Q_v}$ has Frobenius norm $\sqrt{1+b_v^2}$. At
any active vertex only $Q_v$ or $\overline{Q_v}$ contributes, with
Frobenius norm $b_v$ in either layer. For each nonzero edge
configuration, decompose the edges carrying index one into connected
components. Since $Q_v(s,0,\ldots,0)=0$, every active vertex has at
least one virtual neighbor. Let the activity $w(C)$ be the sum over
connected configurations with vertex support $C$ and all exterior
indices fixed to zero. Then
\begin{equation}
 Z/Z_0=P(1),\qquad
 P(z)=\sum_{\mathcal A\text{ vertex-disjoint}}
       \prod_{C\in\mathcal A}w(C)z^{|C|},\qquad
 |w(C)|\le\prod_{u\in C}b_{v(u)}.
 \label{bias:eq:gas}
\end{equation}
Vertex-disjoint supports are compatible even when adjacent in
$\widehat G$, because every edge between them carries index zero. The
activity bound follows by taking absolute values, dropping the
connectivity constraint, and bounding the resulting contraction by the
product of Frobenius norms---which holds by merging tensors one by one,
contracting all shared legs at each step, and applying
$\|AB\|_F\le\|A\|_F\|B\|_F$.

For rooted connected supports with no virtual isolates, a covering-tree
majorant is
\begin{equation}
 A=x(1+A)^3(1+B),\qquad B=x((1+A)^4-1),\qquad R=B(1+B).
 \label{bias:eq:count}
\end{equation}
Here $A$ corresponds to a virtual parent edge and $B$ to a physical
parent edge, which requires at least one virtual child. To encode a
support, choose a spanning tree in each virtual component (every virtual
component has at least two vertices), connect these components by
physical edges, and lift to the universal covering tree. A fixed choice
rule makes the encoding injective, so the rooted support counts $n_j(u)$
are bounded coefficientwise by $R$.

For positive rationals $a,x$, set $b_*=x((1+a)^4-1)$. Whenever
$x(1+a)^3(1+b_*)\le a$, monotone iteration bounds $R(x)$ by
$b_*(1+b_*)$. On the square lattice, the exact counts through order
seven are
\[
\begin{array}{c|rrrrrr}
 j&2&3&4&5&6&7\\\hline
 [x^j]R&4&18&120&815&5724&41426\\
 n_j&4&18&104&615&3516&19530
\end{array}
\]
allowing us to subtract $\Delta_7(x)=16x^4+200x^5+2208x^6+21896x^7$ from
the majorant. These counts are obtained by growing rooted connected sets
one neighbor at a time and discarding sets with a virtual isolate; for
$L\ge15$ none of these small supports wraps around the torus. The
following rational choices satisfy both $x(1+a)^3(1+b_*)<a$ and
$\beta(1+r_*)<x$:
\begin{center}
\begin{tabular}{lrrr}
\toprule
Geometry & $a$ & $x$ & $\beta$\\
\midrule
Maximum degree four & $0.23$ & $0.10844$ & $0.09353$\\
Square torus & $0.23347$ & $0.108833$ & $0.09458$\\
\bottomrule
\end{tabular}
\end{center}
Here $r_*=b_*(1+b_*)$ in the first row, and
$r_*=b_*(1+b_*)-\Delta_7(x)=0.150642542149\ldots$ in the second. Exact
rational checks and the independent finite enumeration are implemented
in \path{strong_bias.py} and \path{test_strong_bias.py}.

\begin{proof}[Proof of Theorem~\ref{bias:thm:deterministic}]
For $\Lambda\subseteq\widehat G$, let $P_\Lambda$ be the restriction of
the polymer gas to supports contained in $\Lambda$. Setting
$q=r_*/(1+r_*)$, induction on $|\Lambda|$ yields
\[
 \left|P_\Lambda(z)/P_{\Lambda\setminus\{u\}}(z)-1\right|\le q
 \qquad(|z|\le\rho).
\]
Indeed, isolate the polymer $C$ containing $u$ in the partition sum. By
induction, deleting its remaining vertices costs at most
$(1-q)^{-(|C|-1)}$, so the sum is bounded by
\[
 (1-q)\sum_{j\ge2} n_j(u)
       [|z|b/(1-q)]^j\le(1-q)r_*=q,
\]
because $|z|b(1+r_*)\le\beta(1+r_*)<x$. This establishes nonvanishing
and the ratio bound simultaneously. Telescoping the ratios yields an
analytic logarithm with $\log P(0)=0$ and
$|\log P(z)|\le M=2N\log(1+r_*)$ on the disk $|z|\le\rho$, so its
degree-$m$ Taylor tail at $z=1$ is at most $M\rho^{-m}/(\rho-1)$.

To compute the Taylor coefficients locally rather than enumerating $N^m$
sets, consider each connected subset $U\subseteq\widehat G$ of size at
most $m$. For every $S\subseteq U$, compute $P_S$ by enumerating its
internal edge configurations (at most $5|S|/2$ edges). Formal division
then gives the logarithm through order $m$, and inclusion--exclusion
isolates the terms with support exactly $U$. Disconnected supports
contribute nothing to the logarithm, and a degree-$j$ coefficient
involves at most $j$ vertices. By bounded degree, the total cost is
$N\exp(O(m))$. Choosing $m$ so that the Taylor tail is below
$\log(1+\epsilon)$ and outputting
$Z_0\exp(\operatorname{Re}\sum_{j=1}^m[z^j]\log P)$ achieves the claimed
relative error and cost, since for positive real $z$ the network is a
squared norm and the analytic logarithm at $z=1$ coincides with the real
$\log(Z/Z_0)$.
\end{proof}

\subsection{Gaussian probability of the deterministic condition}
\label{bias:sec:gaussian}

\begin{theorem}[Strong Gaussian bias on the original square torus]
\label{bias:thm:gaussian}
Let $L\ge15$, $N=L^2$, and $p=D=2$, with independent $\CN(\mu,\sigma^2)$
tensor entries for $\mu\in\mathbb C$ and $\sigma>0$ and $\kappa=|\mu|/\sigma$. Fix
$0<b<0.09458$, set $h=b^2$ and $\lambda=32\kappa^2$, and define
\begin{align}
 q_b(\kappa)&=\frac{e^{-\lambda h/(1+h)}}{(1+h)^2}
 \sum_{j=0}^{29}\left(\frac h{1+h}\right)^j
 L_j^{(1)}\left(-\frac\lambda{1+h}\right),
 \label{bias:eq:tail}\\
 L_j^{(1)}(-y)&=\sum_{r=0}^j\binom{j+1}{r+1}\frac{y^r}{r!}.
 \nonumber
\end{align}
If $Nq_b(\kappa)\le\eta$, then Theorem~\ref{bias:thm:deterministic}
applies on a single event of probability at least $1-\eta$ that serves
all $\epsilon$. In particular, a bias of order $\sqrt{\log(N/\eta)}$
suffices. For $15\le L\le1000$, $\eta=10^{-3}$, and $b=0.094$, the
explicit threshold $\kappa\ge16.355$ suffices. On this event
$\rho=\beta/\max_vb_v\ge\beta/b\approx1.0062$ (with $\beta=0.09458$).
Since~\eqref{bias:eq:cost} decreases in $\rho$, the polynomial degree is
at most an absolute constant times $1/\log(\beta/b)\approx160$, and the
term $\log^+(1/(\rho-1))/\log\rho\le830$ contributes at most a constant
factor $e^{O(830)}$.
\end{theorem}
\begin{proof}
The transformed vacuum column is $4\mu(1,1)^{\mathsf T}+\sigma z$ with
$z\sim\CN(0,I_2)$, while the other thirty complex entries are
independent $\CN(0,\sigma^2)$ variables independent of that column.
Consequently,
\begin{equation}
 b_v^2=S/W,\quad S\sim\operatorname{Gamma}(30,1),\quad
 W=\|\sqrt{32}\kappa e_0+z\|^2,\quad S\perp W.
 \label{bias:eq:ratio}
\end{equation}
The Laplace transform of $W$ is $(1+u)^{-2}\exp[-\lambda u/(1+u)]$.
Integrating the integer-shape Gamma tail (or differentiating this
transform) gives $\Prob(b_v>b)=q_b(\kappa)$, and a union bound yields
the first claim. For any $0<t<1$, one also has
\[
 q_b(\kappa)\le(1-t)^{-30}(1+b^2t)^{-2}
 \exp\left[-\frac{32\kappa^2b^2t}{1+b^2t}\right],
\]
which establishes the stated sufficient order. The numerical example is
certified in rational arithmetic by bounding $e^{-x}$ above by
$(\sum_{j=0}^{220}x^j/j!)^{-1}$ in the positive finite
sum~\eqref{bias:eq:tail}; at $\kappa=16.355$ and $b=0.094$ this yields
an upper bound below $10^{-9}$. Monotonicity of the tail in $\kappa$
follows from the Poisson--Gamma mixture representation of $W$.
\end{proof}

The condition is verified directly on the original sampled input,
without rejection sampling or a change of measure, and the required bias
grows with $N$. The arithmetic proof and its finite checks do not supply
a bit-model theorem for this strong-bias regime.

\subsection{Proof of Theorem~\ref{bias:thm:constant}}
\label{bias:sec:constantproof}
Apply the real Hadamard unitary to every leg. This preserves the
virtual contractions and the physical norm. Dividing each site tensor
by $\sqrt{32}\mu$ gives
\begin{equation}
 \mathcal A_v=P+\tau G_v,\qquad
 P=|0\rangle_{\rm phys}\otimes|0000\rangle_{\rm virt},\qquad
 t=\tau^2=(32\kappa^2)^{-1},
 \label{bias:eq:meanbackground}
\end{equation}
where $\tau>0$ and circular symmetry gives i.i.d.\ $\CN(0,1)$ entries in $G_v$. Write $M_v=\mathcal A_v^\dagger
\mathcal A_v$, $J=P^\dagger P$. The squared norm $F(U)$ uses $M_v$ on
$U$ and $J$ elsewhere, pinning every leg at an inactive site to zero.
Thus $F(\varnothing)=1$ and $Z=(32|\mu|^2)^NF(V)$. Each $F(U)>0$
almost surely since it is a polynomial equal to one at $G=0$.

For $\kappa\ge6$ we use an inverse moment for the unnormalized tensor, cancellation
on marked bonds, and a partial Wick expansion of the surviving activity.
The exact rational checks in this proof are performed by the companion
verification scripts cited below.

\begin{lemma}[Qubit inverse moments relative to the mean]
\label{bias:lem:meaninverse}
Take $q=1$ or $3/2$, with $c_1=1$ and $c_{3/2}=1.368$.
For independent $z_0,z_1\sim\CN(0,1)$,
\begin{equation}
 \sup_{a\ge0}\E\bigl(|1+\sqrt a\,z_0|^2+a|z_1|^2\bigr)^{-q}\le c_q .
 \label{bias:eq:scalarmeaninverse}
\end{equation}
For $W\subseteq T\subseteq V$ this gives
\begin{equation}
 \E\left[\left(\frac{F(W)}{F(T)}\right)^q
       \,\middle|\,\{\mathcal A_x:x\in W\}\right]\le c_q^{|T\setminus W|}.
 \label{bias:eq:meandeletion}
\end{equation}
\end{lemma}
\begin{proof}
Condition on all sites except $v$. The two physical components of the
state are $m+\xi_0,\xi_1$, where $m$ is the state with $v$ deleted.
The centered proper Gaussian vectors $\xi_0,\xi_1$ are independent with
the same covariance because the environment acts by the same linear map
on both rows. Project onto $m/\|m\|$ to obtain, for some $a\ge0$,
\begin{equation}
 \frac{F(T\setminus\{v\})}{F(T)}
 \le\bigl(|1+\sqrt a\,z_0|^2+a|z_1|^2\bigr)^{-1}.
 \label{bias:eq:pairedprojection}
\end{equation}
The denominator is one at $a=0$. At $a>0$ it has the law
$x^{-1}\operatorname{Gamma}(N_x+2,1)$, with $x=1/a$ and
$N_x\sim\operatorname{Poisson}(x)$. For $0<q<2$ its inverse moment is
\[
 f_q(x)=\Gamma(2-q)x^qe^{-x}S_q(x),\qquad
 S_q(x)=\sum_{n\ge0}\frac{(2-q)_n x^n}{n!(n+1)!}.
\]
In particular $f_1(x)=1-e^{-x}$. For $q>1$ the series equation gives
$xf_q''+(x+2-2q)f_q'+q(q-1)f_q/x=0$, so every stationary point
on $(0,\infty)$ is a strict maximum.

For $q=3/2$, set $l=2.9043$, $u=2.9044$. Bounding $S_q,S_q'$ by
their degree-64 sums and geometric remainders gives
$f_q'(l)>0>f_q'(u)$ and
$(22/7)u^3[e^{-l}S_q(u)]^2<1.368^2$
(\path{bias_connected_check.py}). This brackets the unique maximum
and bounds its square, since $\Gamma(1/2)^2=\pi<22/7$.
Applying~\eqref{bias:eq:scalarmeaninverse} conditionally
in~\eqref{bias:eq:pairedprojection} and integrating out the sites of
$T\setminus W$ one at a time proves~\eqref{bias:eq:meandeletion}.
\end{proof}

\paragraph{Connected marked bonds.}
For distinct holes $v,w\notin U$, write
$Q=F(U\cup\{v,w\})F(U)/[F(U\cup\{v\})F(U\cup\{w\})]$.
Contract two copies with $\mathcal H_x=M_x\otimes J-J\otimes M_x$
at the holes, $M_x^{\otimes2}$ on $U$ and $J^{\otimes2}$ elsewhere.
Expanding the two hole factors gives twice the difference on the left
of~\eqref{bias:eq:markedidentity}. Mark an edge if any of its virtual
bits is nonzero. A hole without an incident mark has zero coefficient.
Swapping the two copies on a whole marked component
preserves the ordinary factors and changes the sign at each of its
holes. Thus only terms in which one component contains both holes
survive. For its vertex set $K$, all crossing labels are zero.
Summing the exterior gives
\begin{equation}
 F(U\cup\{v,w\})F(U)-F(U\cup\{v\})F(U\cup\{w\})
 =\tfrac12\sum_K T_K F(U\setminus K)^2 .
 \label{bias:eq:markedidentity}
\end{equation}
Here $\{v,w\}\subseteq K\subseteq U\cup\{v,w\}$, and the marked edges
in $T_K$ span and connect $K$. At each ordinary site of $K$ one can
subtract $J^{\otimes2}$, whose coefficient on any marked leg is zero.
The exterior keeps its actual all-zero coefficients. The identity holds
after positive sitewise rescaling, which also preserves $Q$.

Let $a_K=(\E|T_K|^m)^{1/m}$, $n=|K|$, and let $C_q$ bound a
single conditional deletion at order $q$. For $m>1$ and $q>0$ with $1/m+2/q\ge1$, take
$s=qm/(2m+q)\le1$ and $e=1-s/m$, so $2s/e=q$. The contribution of
$K$ to either $\E|Q-1|^s$ or $\E|Q^{-1}-1|^s$ is bounded by
\begin{equation}
 2^{-s}a_K^s C_q^{e(n-1)}.
 \label{bias:eq:supportcost}
\end{equation}
Indeed, put $U'=U\setminus K$ and denote the denominator in either
direction by $F(A)F(B)$. Condition outside $K$ and apply H\"older
to $T_K$ at order $m$, then Cauchy--Schwarz to the two ratios
$F(U')/F(A)$ and $F(U')/F(B)$ at order $q$. The activity uses only
tensors of $K$, and the two deletion counts sum to $2(n-1)$.
Subadditivity sums~\eqref{bias:eq:supportcost} over $K$.
The two bounds control the log since
$s|\log Q|\le |Q-1|^s+|Q^{-1}-1|^s$.

\paragraph{From a support bound to log decay.}
Write $n=|K|$, $b=|\partial K|$, $k=b-|N[K]\setminus K|$ and
$(B,I)=(b/n,k/n)$. Suppose the fractional contribution of each
support to either direction of the cross-ratio is bounded by
$CH^{n/L}X^n Y^b Z^k$. Use the area, turn and Markov row counts of
Section~\ref{ext:sec:physicalcontours} with weights
$\lambda_1,\lambda_2,\lambda_3\ge0$ summing to one, $(z,y)=(.47,5/8)$ and
$(\alpha,a)=(2/5,21/40)$. Let $R_{\alpha,a}(B,I)$ denote the
per-site row factor given there. The interpolated count times the
support bound has exponential base
\begin{equation}
 \Phi(B,I)=XY^B Z^I\,4.526^{\lambda_1}
       (1.05\,z^{-B}y^{-2I})^{\lambda_2}R_{\alpha,a}(B,I)^{\lambda_3} .
 \label{bias:eq:contourcriterion}
\end{equation}
Since $\log\Phi$ is affine, it suffices to bound it at the three
vertices of Section~\ref{fd:sec:toruscontours}. If $\Phi\le r<1$ there,
the lift and seam corrections give a fixed cut factor $H_1^{n/L}$.
For bounded $L$ the deletion estimate and the local moments of the
original Grams at bounded $t$ bound each summand uniformly.
Equation~\eqref{fd:eq:supporttail} then bounds both fractional
moments at every rate $r<\rho<1$. The two-sided inequality following
\eqref{bias:eq:supportcost} gives $\E|\log Q|\le C_\rho\rho^{d(v,w)}$.
\begin{proposition}[Bias six on the square torus]
\label{bias:prop:partialsix}
For $p=D=2$, $L\ge3$ and $\kappa\ge6$, every $.99<\rho<1$ admits
$C_\rho$ independent of $\kappa,L,U,v,w$ such that
$\E|\log Q_U(v,w)|\le C_\rho\rho^{d(v,w)}$ under the original law.
\end{proposition}
\begin{proof}
In the Hadamard basis retain the original unnormalized tensor
$P+\sqrt t\,G$, where $P$ has only its all-zero entry nonzero, equal
to one, and $t=(32\kappa^2)^{-1}$. The inactive site is its deterministic
Gram matrix $J$. Apply the marked-bond
identity~\eqref{bias:eq:markedidentity} to these tensors.
For a fixed support $K$ of size $n$, the two-copy activity $T_K$ is real:
complex conjugation exchanges bra and ket throughout both copies and
preserves the nonzero-bond mask. Expand its square using four Gram
replicas, with pairs $\{1,2\}$ and $\{3,4\}$. In each of these pairs,
the bonds with any nonzero bit span and connect $K$. Their union $F$
therefore connects $K$.

At a site expand each amplitude and its conjugate into its mean and
noise. A Wick pairing of the noise factors is a partial bijection
$x$ from the four ket replicas to the four bra replicas. It contributes
$t^{l_x}$, where $l_x$ is the number of its matched pairs. Unmatched
entries have zero virtual bits and physical index zero by the form of
$P$. A match equates all four corresponding virtual bits and the
physical indices. Each replica identifies its own ket and bra physical
index in the Gram trace. Consequently the physical factor is
$2^{c_x}$, where $c_x$ counts the directed cycles of the partial map
$x$, including fixed points. All paths have a physical index fixed to
zero at an end. At a hole the inactive copy is represented by two
deterministic mean entries. A nonzero assignment in either original
pair uniquely specifies the active copy there, with a sign of absolute
value one. Dropping these signs and allowing all partial maps at the
holes gives an upper bound. At every site the domain and image taken
together must meet both replica pairs, since each of their connecting
bond sets touches that site. There are $196$ partial maps with this
property.

On a bond between spins $x,y$, draw their two partial matchings
on the same four ket and four bra indices. An alternating cycle,
including two parallel matched edges, carries one free bit. A path
or an isolated index has a pinned zero at an end. Thus if $r_{xy}$
is the number of alternating cycles, a marked bond has
$2^{r_{xy}}-1$ assignments and an unmarked bond has one. Discarding
the separate connectivity constraints after retaining a connected
union gives
\[
 \E T_K^2\le t^n\!
 \sum_{\substack{F\subseteq E(K)\\(K,F)\ {\rm connected}}}
 \sum_{x:K\to\mathcal S}\prod_{i\in K} A_{x_i}
               \prod_{ij\in F}(2^{r_{x_ix_j}}-1),\qquad
 A_x=2^{c_x}(1/1152)^{l_x-1}.
\]
Here $t\le1/1152$ and $l_x\ge1$; the eight length-one maps all cross
between the two original pairs.

Set $w_x=(2^{l_x}-1)^{1/2}$ and
$B_{xy}=(2^{r_{xy}}-1)/(w_xw_y)\le1$, since
$r_{xy}\le\min(l_x,l_y)$. Write $z_x$ for the number of matches
crossing between the replica pairs and
$w_x^+=10^{-9}\lceil10^9 w_x\rceil$.
Use the positive weights
\[
 g_x=\max\{1/2,(z_x+(l_x-1)/10)/w_x^+\}.
\]
At every spin $x$, degree $1\le d\le4$ and child count $0\le j<d$,
the exact script \path{bias_partial_wick_check.py} verifies
\[
 \sum_y B_{xy}A_y w_y^d g_y^j\le 1.056\,g_x .
\]
Keep the $B$ factors on a spanning tree of $F$ and bound all other
$B$ factors by one. Summing inward from its leaves applies this
inequality to each nonroot vertex, with $d$ its degree in $F$.
The root costs a fixed constant, hence the spin sum is at most
$C(1.056)^n$. Every connected $F$ has $|F|\ge n-1$, so
\[
 \#\{F\subseteq E(K):(K,F)\ {\rm connected}\}
 \le 4^{1-n}\sum_{F\subseteq E(K)}4^{|F|}
 =4^{1-n}5^{2n-b/2},\qquad b=|\partial K|.
\]

For $m=2$, $q=3/2$, \eqref{bias:eq:supportcost} gives $s=6/11$,
$e=8/11$ and no exterior deletions. The raw inverse charge is
$C_q=1.368$ by Lemma~\ref{bias:lem:meaninverse}. The activity bound
above therefore gives the shape factors in~\eqref{bias:eq:contourcriterion}
\[
 X=\left(\frac{25\cdot1.056}{4\cdot1152}\right)^{s/2}(1.368)^e,
 \qquad Y=5^{-s/4},\qquad Z=1.
\]
With $(\lambda_1,\lambda_2,\lambda_3)=(.671,.095,.234)$ the same exact certificate
bounds $\Phi$ by $.99$ at all three vertices. The contour sum proves
the claim.
\end{proof}

\begin{proof}[Proof of Theorem~\ref{bias:thm:constant}]
Order the sites $v_i$, let $U_i=\{v_1,\dots,v_{i-1}\}$ and
$R(v\mid U)=F(U\cup\{v\})/F(U)$. The radius-$\ell$ estimator is
\[
 \widehat Z=(32|\mu|^2)^N\prod_i R(v_i\mid U_i\cap B_\ell(v_i)).
\]
It needs neither distribution parameter. With the actual transformed
input on active sites and $cP$ elsewhere, each insertion ratio gains
the factor $32|\mu|^2/c^2$, so multiplying their product by $c^{2N}$
gives the same estimator. For $c=\sqrt{32}$ the inactive tensor is
the all-ones tensor in the original basis.

Take $\rho=499/500$ and an absolute integer $C_\star\ge C_\rho$ from
Proposition~\ref{bias:prop:partialsix}. Removing exterior sites
one at a time telescopes the log error into $\log Q$ terms. Since each
distance-$d$ sphere has at most $4d$ sites,
\[
 \E|\log\widehat Z-\log Z|\le
 4C_\star N\rho^\ell
 \left(\frac{\ell+1}{1-\rho}+\frac{\rho}{(1-\rho)^2}\right).
\]
Choose $\ell$ to make the right side at most $\epsilon\eta/2$.
Markov's inequality and $\epsilon/2\le\log(1+\epsilon)$ give relative
error at most $\epsilon$ with probability at least $1-\eta$.
This rational criterion gives $\ell=O(\log(N/(\epsilon\eta)))$.
The product background pins the ball boundary, so the two contractions
per site have width $O(\ell+1)$. For $\ell\ge L/4$ contract the torus
exactly at cost $2^{O(L)}=2^{O(\ell)}$. This proves the arithmetic
bound. Section~\ref{bias:sec:finitebit} gives the bit-model guarantee
for quantized inputs at $\kappa\ge9$.
\end{proof}

\subsection{Fixed bias at higher physical and bond dimensions}
\label{bias:sec:dimensions}

We prove Corollary~\ref{bias:cor:dimensions}. Let $p,D\ge2$ be fixed.
On each leg apply a real orthogonal matrix
that sends the normalized all-ones vector to the first basis vector.
Use the same matrix at the two ends of each bond, so the contracted
indices still pair by the identity. After dividing each tensor by
$\mu\sqrt{pD^4}$ it has the form $P+\sqrt t\,G$, where $P$ is the unit
product tensor supported on the all-zero entry,
$t=(pD^4\kappa^2)^{-1}$, and $G$ has independent standard complex
Gaussian entries. Define $F(U)$ with $P$ at inactive sites as before;
then $Z=(pD^4|\mu|^2)^N F(V)$.

\paragraph{Comparison between dimensions.}
In the marked-edge identity~\eqref{bias:eq:markedidentity}, square
the activity as in Proposition~\ref{bias:prop:partialsix}. For a fixed
support $K$ the upper bound on $\E T_K^2$ sums over connected spanning
edge sets $F$ and the same $196$ local partial matchings $x_i$, with summand
\[
 \prod_{i\in K}t^{l_i}p^{c_i}
 \prod_{ij\in F}(D^{r_{ij}}-1).
\]
Each closed physical-index cycle has $p$ choices. On an edge each
alternating cycle has $D$ choices and all paths are pinned to zero.
Marking excludes the single all-zero assignment. These counts also
bound the hole terms after dropping their signs as in the qubit case.

Take a reference triple $(p_0,D_0,\kappa_0)$ and assume $p\ge p_0$,
$D\ge D_0$. Write $t_0=(p_0D_0^4\kappa_0^2)^{-1}$ and
$h=(D-1)/(D_0-1)\ge1$. In the binomial expansion of
$D^r-1=(1+h(D_0-1))^r-1$, each power of $h$ is at most $h^r$,
so $D^r-1\le h^r(D_0^r-1)$, including $r=0$. Since
$r_{ij}\le\min(l_i,l_j)$ and every vertex has degree at most four,
$\sum_{ij\in F}r_{ij}\le2\sum_i l_i$. Also $c_i\le l_i$, hence
$(p/p_0)^{c_i}\le(p/p_0)^{l_i}$. The new summand is at most the reference
summand multiplied by
\[
 \left[\frac{t}{t_0}\frac p{p_0}h^2\right]^{\sum_i l_i}
 =\left[\frac{\kappa_0}{\kappa}\frac{D_0^2}{D^2}h\right]^{2\sum_i l_i}.
\]
Condition~\eqref{bias:eq:dimensionthreshold} therefore preserves the
reference second-moment bound for each support. To bound deletion costs, project the
physical rows onto the deleted environment state as in
Lemma~\ref{bias:lem:meaninverse}. Retain the mean-bearing row and
$p_0-1$ other rows. Conditional on the environment the denominator
is then bounded below by $|1+\sqrt u\,z_0|^2+
u\sum_{j=1}^{p_0-1}|z_j|^2$ in units of the deleted norm, with i.i.d.\
standard complex Gaussians $z_j$ and some $u\ge0$. Each reference
bound below is uniform in $u$. Hence both its deletion charge and its
shape-by-shape estimates transfer. For any $9999/10000<\rho<1$ this gives
\begin{equation}
 \E|\log Q_U(v,w)|\le C_\rho\,\rho^{d(v,w)} .
 \label{bias:eq:dimdecay}
\end{equation}
The constant is uniform in the lattice size, the holes, the retained
set and the bias satisfying~\eqref{bias:eq:dimensionthreshold}.

\paragraph{Estimates at the three additional parameter pairs.}
Let $n=|K|$, $b=|\partial K|$, and $t_*=1/(pD^4\kappa_0^2)$ at the
stated sufficient bias $\kappa_0$. The site factor obeys
$t^{l_x}p^{c_x}\le t_*\,A_x$ with $A_x=t_*^{l_x-1}p^{c_x}$ for
$\kappa\ge\kappa_0$. Extract one factor $D-1$ per marked edge and put
\[
 w_x=\sqrt{(D^{l_x}-1)/(D-1)},\qquad
 B_{xy}=\frac{D^{r_{xy}}-1}{(D-1)w_xw_y}\le1.
\]
For positive weights $g_x$ and a degree-dependent factor $\xi^{d-2}$,
the finite tree estimate is
\begin{equation}
 \sum_y B_{xy}A_y w_y^d g_y^j \le H \xi^{d-2} g_x
 \qquad (1\le d\le4,\quad 0\le j<d).
 \label{bias:eq:dimtree}
\end{equation}
To apply this estimate, discard the $B$ factors off a spanning tree of $F$ and sum
inward from its leaves. Here $d$ counts all incident edges in $F$,
and $j$ counts children in the tree. Its root costs a constant since
the state space and degree are bounded. Including its degree factor
in this constant gives an overall degree weight $\xi^{2|F|-2n}$.
For $a\ge\xi^2$ the remaining weighted count satisfies
\[
 \sum_F (D-1)^{|F|}\xi^{2|F|-2n}
 \le (a/\xi^2)\,a^{-n}(1+a(D-1))^{2n-b/2},
\]
by multiplying each summand by $(a/\xi^2)^{|F|-n+1}\ge1$ and then
summing over all edge sets. Here $|E(K)|=2n-b/2$ on the square torus.

For $p=2$ the unnormalized deletion bound in Lemma~\ref{bias:lem:meaninverse}
gives $C_q=1.368$ at $q=3/2$. For $p=3$ take $q=2$.
With $Y=|1+\sqrt u\,z_0|^2+u(|z_1|^2+|z_2|^2)$ from the projection
above, Gaussian integration gives
$\E e^{-vY}=(1+uv)^{-3}\exp[-v/(1+uv)]$. For $u>0$ the substitution
$x=v/(1+uv)$ yields
\[
 \E Y^{-2}=\int_0^\infty v\,\E e^{-vY}\,dv
           =\int_0^{1/u}x e^{-x}\,dx\le1.
\]
At $u=0$, $Y=1$, so the conditional deletion charge $C_2=1$
holds in every environment, and iteration covers multi-site deletions.

Set $s=2q/(4+q)$, $e=1-s/2$, and $M=1+a(D-1)$. The support
bound~\eqref{bias:eq:supportcost} at $m=2$ with no outer deletions
now bounds either fractional moment's contribution from $K$ by a
constant times
\begin{equation}
 \left[(t_*H M^2/a)^{s/2} C_q^e\right]^n M^{-sb/4}.
 \label{bias:eq:dimshape}
\end{equation}

Use $a=9/[2(D-1)]$, so $M=11/2$. For the first two rows of the
following table, take $g_x=\max\{1/2,(z_x+(l_x-1)/10)/w_x^+\}$
with $w_x^+=10^{-9}\lceil10^9w_x\rceil$ and $z_x$ the number of
matches crossing between replica pairs. For the third row $g_x=1$.
Here $\lambda_1,\lambda_2,\lambda_3$ weight the area, turn and row
counts in~\eqref{bias:eq:contourcriterion}.
\[
\begin{array}{c|c|cc|ccc}
(p,D)&\kappa_0&H&\xi&\lambda_1&\lambda_2&\lambda_3\\ \hline
(2,3)&15/4&1.018&1.012&.652&.100&.248\\
(2,4)& 5/2&1.017&1.013&.652&.100&.248\\
(3,2)& 9/4&1.394&1.109&.574&.123&.303
\end{array}
\]
All decimals are exact rationals. The script \path{bias_partial_wick_check.py}
checks~\eqref{bias:eq:dimtree} for every state, degree and child count.
Applying~\eqref{bias:eq:contourcriterion} to~\eqref{bias:eq:dimshape}
gives upper bounds $-0.017933$, $-0.000292$ and $-0.017266$ on the maximum
logarithm in the three rows, respectively. Each base is below $9999/10000$,
which proves~\eqref{bias:eq:dimdecay}.

The telescoping algorithm of Theorem~\ref{bias:thm:constant} applied
to~\eqref{bias:eq:dimdecay} with $\rho=19999/20000$ gives relative error $\epsilon$ with input
probability at least $1-\eta$. At fixed $p,D$, a radius-$\ell$ contraction
costs $D^{O(\ell)}$, including exact torus contraction when $\ell\ge L/4$.
Multiplying by $(pD^4|\mu|^2)^N$ restores the original squared norm.
As in the qubit case, using the input tensors with an all-ones inactive
tensor incorporates this normalization without knowing $\mu$ or $\sigma$.

\section{Proof of the decorated-lattice theorem}
\label{app:decorated}

This section proves Theorem~\ref{small:thm:decorated}, relying only on
the zero-mean machinery of Sections~\ref{sec:fixedD} and~\ref{sec:ext}.
Throughout, $p=D=2$ unless stated otherwise.

\subsection{Bridges and a positive decomposition}

Let $G_0$ be a finite graph of maximum degree $4$, and obtain $G_k$ by
replacing each edge $xy$ with a path $x,c_1,\dots,c_k,y$. Every edge of
$G_k$ carries bond dimension $D$, every vertex carries physical
dimension $p$, and all vertex tensors---including those at the inserted
vertices---have i.i.d.\ $\CN(0,1)$ entries. The interior
$\{c_1,\dots,c_k\}$ of each such path is a \emph{bridge}.

Fix $U$ and distinct holes $v,w\notin U$, and recall the reduced state
$\hat\rho_{vw}$ and the defect $\Delta_U(v,w)$ from
Section~\ref{ext:sec:cluster}. A bridge is \emph{special} if it
contains $v$ or $w$. For every other bridge $b$, contracting its double
tensors over the internal bonds yields a positive semidefinite operator
$J_b$ on $\mathbb C^D\otimes\mathbb C^D$ (the ket space of its two
terminal bonds), through which $b$ enters the norm network. Call
$\delta\in[0,1]$ \emph{admissible} for $J_b$ if there exist $c>0$ and
positive semidefinite operators $\sigma,\tau$ satisfying
\begin{equation}
 (1-\delta)\,c\,\sigma\otimes\tau\le J_b\le(1+\delta)\,c\,\sigma\otimes\tau .
 \label{dec:eq:sandwich}
\end{equation}
The value $\delta=1$ is always admissible; after normalizing
$c\sigma\otimes\tau$, the infimum $\delta_b$ of admissible values is
attained by compactness and depends measurably on the tensors of $b$.
Any admissible value suffices below. Set
$\pi_b=2\delta_b/(1+\delta_b)$. If any site of $b$ is inactive, $J_b$
is a product and $\delta_b=\pi_b=0$. In general,
\begin{equation}
 J_b=(1-\delta_b)c_b\,\sigma_b\otimes\tau_b+J_b',\qquad
 0\le J_b'\le2\delta_b\,c_b\,\sigma_b\otimes\tau_b .
 \label{dec:eq:split}
\end{equation}
For a bridge of $k$ active sites let
$\bar\pi(k)=\E\bigl[1-(1-\pi_b)^2\bigr]$, which depends only on $k$, $p$
and $D$.

\begin{proposition}[Positive bridge decomposition]
\label{dec:prop:bridge}
Let $p,D\ge1$ and $k\ge1$. For every $U$ and all distinct holes
$v,w\notin U$ of $G_k$,
\begin{equation}
 \E\|\Delta_U(v,w)\|_1\le2\,\Prob_{\bar\pi(k)}\bigl(\bar v\leftrightarrow\bar w\bigr).
 \label{dec:eq:decorated}
\end{equation}
Here $\Prob_{\bar\pi}$ denotes Bernoulli bond percolation on $G_0$ with
edge density $\bar\pi$ and the (at most two) special bridges declared
open; for a vertex $u$ of $G_k$, $\bar u$ is $u$ itself if $u$ is a
vertex of $G_0$, and the two endpoints of the bridge containing $u$
otherwise. Write $d_0$ for the distance in $G_0$ between the sets
$\bar v$ and $\bar w$. A shortest path between these sets lifts to
$(k+1)d_0$ edges of $G_k$, and reaching its endpoints from the holes
costs at most $2(k+1)$ additional edges, so
$d_0\ge d(v,w)/(k+1)-2$.
\begin{enumerate}
 \item If $3\bar\pi(k)<1$, then
 $\E\|\Delta_U(v,w)\|_2\le\frac{16}3(1-3\bar\pi)^{-1}(3\bar\pi)^{d_0}$.
 \item On the $L\times L$ square torus, if $\bar\pi(k)\le p_\star<1/2$,
 then $\E\|\Delta_U(v,w)\|_1\le C e^{-c d_0}$ with $C,c>0$ depending
 only on $p_\star$. For fixed $p\ge2$, $k$, and $D$, and all
 $\epsilon,\eta\in(0,1)$, a deterministic algorithm outputs $\widehat Z$
 satisfying $\Prob\{|\log\widehat Z-\log Z|>\epsilon\}\le\eta$ in
 $N(N/(\epsilon\eta))^{O(1)}$ arithmetic operations, where
 $N=(2k+1)L^2$ and the exponent may depend on $k,p,D,p_\star$.
 When $0<3\bar\pi(k)<1$, the bound from item~(1) gives the exponent
 $O(1+\log D/\log(1/(3\bar\pi)))$.
\end{enumerate}
\end{proposition}
\begin{proof}
\emph{Expansion.} Let $B$ be the set of non-special bridges.
Insert~\eqref{dec:eq:split} for every $b\in B$ and expand. With
$\omega(S)=\prod_{b\in B\setminus S}(1-\delta_b)c_b$,
\[
 \rho_{vw}=\sum_{S\subseteq B}\omega(S)\,\rho_{vw}(S),
\]
where $\rho_{vw}(S)$ is the network with $J_b'$ on $b\in S$,
$\sigma_b\otimes\tau_b$ on $b\in B\setminus S$, and the special bridges
unchanged. Because every $J_b'$ and $\sigma_b\otimes\tau_b$ is positive
semidefinite, each takes the form $\sum_m|\phi_m\rangle\langle\phi_m|$
with $\phi_m\in\mathbb C^D\otimes\mathbb C^D$. Consequently, every
$\rho_{vw}(S)$ is again the reduced state of a tensor network state
(with an extra physical index $m$ on each bridge in $B$) and is positive
semidefinite. Normalizing gives
$\hat\rho_{vw}=\sum_SP(S)\hat\rho_{vw}(S)$ with
$P(S)\propto\omega(S)\Tr\rho_{vw}(S)$, and the same weights yield
$\hat\rho_v=\sum_SP(S)\hat\rho_v(S)$ and the analogous identity for $w$.

\emph{Factorization.} Let $H(S)$ be the graph on the vertices of $G_0$
whose edges are the bridges in $S$ and the special bridges. Because
$\sigma_b\otimes\tau_b$ severs $b$, $\omega(S)\Tr\rho_{vw}(S)$
factorizes into $(1-\delta_b)c_b$ over $b\in B\setminus S$ times one
factor per connected component of $H(S)$. Each component factor depends
only on its vertex set, on which internal bridges lie in $S$, and on the
fixed operators $\sigma_b$ or $\tau_b$ from bridges outside $S$ incident
to it. In particular, $\hat\rho_v(S)$ depends only on the component of
$\bar v$, and if $\bar v$ and $\bar w$ lie in distinct components then
$\hat\rho_{vw}(S)=\hat\rho_v(S)\otimes\hat\rho_w(S)$.

\emph{Domination.} Fix $b\in B$ and the rest of $S$. The environment of
$b$ is a positive semidefinite operator $\mathcal E$, and
by~\eqref{dec:eq:split}
\[
 \frac{P(S\cup\{b\})}{P(S\setminus\{b\})}
 =\frac{\Tr(J_b'\mathcal E)}{(1-\delta_b)c_b\Tr(\sigma_b\otimes\tau_b\,\mathcal E)}
 \le\frac{2\delta_b}{1-\delta_b},
\]
so $P(b\in S\mid S\setminus\{b\})\le\pi_b$. Revealing the bridges one by
one, each bridge $b$ is open with conditional probability at most
$\pi_b$ given those already revealed, since this probability averages
the conditional probabilities given all remaining bridges. A sequential
coupling therefore places $S$ inside a Bernoulli configuration of
densities $(\pi_b)$.

\emph{Switching.} Let $S,S'$ be independent with law $P$, and let $K$ be
the component of $\bar v$ in $H(S\cup S')$. On the event $E$ that
$\bar w$ does not meet $K$, exchange the restrictions of $S$ and $S'$ to
the bridges with both ends in $K$. No bridge of $S$ or $S'$ has exactly
one endpoint in $K$, so factorization implies that the weight
$P(S)P(S')$ is preserved. Because the exchange fixes $S\cup S'$, it
preserves $K$ and $E$, making it an involution on $E$. It replaces
$\hat\rho_v(S)$ with $\hat\rho_v(S')$ while leaving $\hat\rho_w(S)$
fixed. Hence
$\E_{P\otimes P}[\hat\rho_v(S)\otimes\hat\rho_w(S);E]=\E_{P\otimes P}[\hat\rho_v(S')\otimes\hat\rho_w(S);E]$.
On $E$ we also have $\hat\rho_{vw}(S)=\hat\rho_v(S)\otimes\hat\rho_w(S)$.
Therefore
\[
 \Delta_U(v,w)=\E_{P\otimes P}\bigl[\hat\rho_{vw}(S)-\hat\rho_v(S')\otimes\hat\rho_w(S);\,E^c\bigr],
\]
and $\|\Delta_U(v,w)\|_1\le2(P\otimes P)(E^c)$.

\emph{Averaging.} Applying the domination bound independently to $S$ and
$S'$ places $S\cup S'$ inside a Bernoulli configuration of densities
$1-(1-\pi_b)^2$. Since $E^c$ is an increasing event, $(P\otimes P)(E^c)$
is bounded by its probability under this Bernoulli law. Each $\pi_b$
depends only on the tensors of $b$, which are independent across
bridges; averaging over the tensors therefore yields Bernoulli
percolation with densities $\E[1-(1-\pi_b)^2]\le\bar\pi(k)$. Raising
every density to $\bar\pi(k)$ by monotonicity
proves~\eqref{dec:eq:decorated}.

(1) A minimal open path from $\bar v$ to $\bar w$ uses no special
bridge, starts at one of at most two vertices, and has length at least
$d_0$. Because at most $4\cdot3^{n-1}$ self-avoiding paths of length
$n$ start at any given vertex,
$\Prob_{\bar\pi}(\bar v\leftrightarrow\bar w)\le\frac83\sum_{n\ge d_0}(3\bar\pi)^n$,
and $\|\Delta\|_2\le\|\Delta\|_1$.

(2) The critical density for bond percolation on $\mathbb Z^2$ is
$1/2$~\cite{sm:harriskesten}. For every fixed $p_\star<1/2$, the
probability that an open path from the origin reaches distance $r$ is at
most $C_\star e^{-c_\star r}$~\cite{sm:duminiltassion}. To apply this on
the torus, suppose $d_0\ge4$ and set $r=\lfloor d_0/4\rfloor$. Each
special edge lies entirely in $\bar v$ or in $\bar w$. Stop an open path
at its first visit to $\bar w$, then discard the portion before its last
visit to $\bar v$. The remaining path uses only ordinary open edges;
starting at one of at most two vertices of $\bar v$, it must reach
distance $r$ from that vertex. Up to its first visit to the sphere of
radius $r$, this path stays inside a ball isomorphic to the radius-$r$
ball of $\mathbb Z^2$, since $d_0\le2\lfloor L/2\rfloor\le L$ (this also
covers connections that subsequently wind around the torus).
Monotonicity and a union bound over the starting vertices give
$\Prob_{\bar\pi(k)}(\bar v\leftrightarrow\bar w)\le
2 C_\star e^{-c_\star r}$. Substituting this into~\eqref{dec:eq:decorated}
and enlarging $C$ to cover $d_0<4$ gives the claimed trace-norm bound.

For $0<s<1$, Jensen's inequality, $\|\Delta\|_2\le\|\Delta\|_1$, and
Proposition~\ref{ext:prop:cluster} give
\[
\E|Q_U(v,w)-1|^s=O(e^{-sc\,d(v,w)/(k+1)}).
\]
Equation~\eqref{fd:eq:logfromQ} converts this into exponential decay of
$\E|\log Q_U(v,w)|$, so the last sentence of
Corollary~\ref{ext:cor:graph} applies on $G_k$, which has maximum degree
four and linear growth of spheres. Every ball in $G_k$ of radius $\ell$
below a constant multiple of $(k+1)L$ is a subgraph of the subdivision
of a planar ball in $G_0$ of radius $\lceil\ell/(k+1)\rceil+1$; because
treewidth is monotone under subgraphs and invariant under subdivision,
it is planar with treewidth $O(\ell/(k+1)+1)$. Larger balls have
treewidth $O(L)$. For fixed parameters the required radius is
$O(\log(N/(\epsilon\eta)))$, yielding the polynomial cost. Under
$0<3\bar\pi(k)<1$, item~(1) supplies the explicit rate
$c=\log(1/(3\bar\pi))$ in the Hilbert--Schmidt bound used at this step.
\end{proof}

The proof of~\eqref{dec:eq:decorated} uses no moment bound and no
termwise sum. It relies on positivity twice: through the
order~\eqref{dec:eq:sandwich}, which turns the network into a
random-cluster measure, and through the switching of two independent
copies, which converts disconnection into clustering. It remains to
bound $\bar\pi(k)$.

\subsection{Contraction of Gaussian qubit maps}

At $p=D=2$, a bridge site with tensor $A^s_{lr}$ acts on the bond space
via the completely positive qubit map $Y\mapsto\sum_{s}K_s^\dagger YK_s$
with $(K_s)_{lr}=A^s_{lr}$, which has two independent Gaussian Kraus
matrices. Write $d_H$ for Hilbert's projective metric on the cone of
positive definite matrices.

\begin{lemma}[Mean Hilbert contraction of a Gaussian qubit map]
\label{dec:lem:qubithilbert}
Let $\Phi(Y)=\sum_{\alpha=1}^r K_\alpha^\dagger YK_\alpha$, where
the $K_\alpha$ are independent $2\times2$ matrices with i.i.d.\
$\CN(0,1)$ entries and $r\ge2$. Let $a,b$ be independent with density
proportional to $a^2(1-a^2)^{r-2}$ on $[0,1]$, set
$B=\sqrt{(1-a^2)(1-b^2)}$, and let $\eta_r=\E[(1-B)/(1+B)]$. For fixed
positive definite $X,Y$,
\begin{equation}
 \bigl(\E d_H(\Phi(X),\Phi(Y))^2\bigr)^{1/2}
 \le q_r d_H(X,Y),\qquad
 q_r^2=\max\Bigl\{\eta_r,\frac1r\Bigr\}<1.
 \label{dec:eq:qubitmean}
\end{equation}
For random inputs independent of the map, this holds conditionally on
the inputs. At $r=2$, $\eta_2<2583/5000$, so $q_2^2<2583/5000$.
\end{lemma}
\begin{proof}
Hilbert's projective metric is the length metric of the Finsler
seminorm~\cite{sm:lemmensnussbaum} whose value on a Hermitian tangent $H$
at $X\succ0$ is
\[
 |H|_X=\operatorname{osc}(X^{-1/2}HX^{-1/2}),\qquad
 \operatorname{osc}(M)=\lambda_{\max}(M)-\lambda_{\min}(M).
\]
We first show $\E|\Phi(H)|_{\Phi(X)}^2\le q_r^2|H|_X^2$. By unitary
invariance on the input and scaling, we may set
$X=\operatorname{diag}(t,1-t)$ with $0<t<1$. Since adding a scalar
multiple of $X$ to $H$ changes neither seminorm, centering and scaling
reduce the claim to $X^{-1/2}HX^{-1/2}=\boldsymbol v\cdot\boldsymbol\sigma$
with $|\boldsymbol v|=1$, for which the input seminorm is $2$.

Group the conjugated Kraus entries by their input index into
independent $2\times r$ Gaussian matrices
$(G_a)_{i\alpha}=\overline{(K_\alpha)_{ai}}$, and set
\[
 W_a=G_aG_a^\dagger,\quad
 V=tW_0+(1-t)W_1,\quad R=V^{-1/2},\quad P=tRW_0R.
\]
Then $0<P<I$ and $(1-t)RW_1R=I-P$. In the longitudinal direction
$\boldsymbol v\cdot\boldsymbol\sigma=\sigma_z$, the whitened output
tangent is $2P-I$, and the squared seminorm ratio is
$(\lambda_{\max}(P)-\lambda_{\min}(P))^2$. If $u_+\ge u_->0$ are the
generalized eigenvalues of $(W_0,W_1)$, the eigenvalues of $P$ are
$tu_\pm/(tu_\pm+1-t)$. Maximizing their difference over $t$ gives
\[
 (\lambda_{\max}(P)-\lambda_{\min}(P))^2
 \le \tanh^2\!\bigl(d_H(W_0,W_1)/4\bigr).
\]
Write the normalized $W_0,W_1$ as qubit states with Bloch vectors
$\boldsymbol a,\boldsymbol b$ of radii $a,b$. From their two
generalized eigenvalues,
\[
 \tanh^2\!\bigl(d_H(W_0,W_1)/4\bigr)
 =\frac{A-B}{A+B},\qquad
 A=1-\boldsymbol a\cdot\boldsymbol b,\quad
 B=\sqrt{(1-a^2)(1-b^2)}.
\]
Conditionally on the radii, the relative angle is uniform, so
$\E[A\mid a,b]=1$. Because $(A-B)/(A+B)$ is concave in $A$, its
conditional mean is at most $(1-B)/(1+B)$.

The radii are i.i.d.\ with the stated law: the eigenvalues $x_1,x_2$ of the
complex Wishart matrix $W=G_aG_a^\dagger$ have joint density
proportional to $(x_1-x_2)^2(x_1x_2)^{r-2}e^{-x_1-x_2}$. Setting
$S=x_1+x_2$ and $a=|x_1-x_2|/S$ (the Bloch radius of $W/\Tr W$), we
have $(x_1-x_2)^2=S^2a^2$, $x_1x_2=S^2(1-a^2)/4$, and
$dx_1\,dx_2=\frac S2\,dS\,da$, so the joint density factorizes and $a$
has density proportional to $a^2(1-a^2)^{r-2}$. Thus the longitudinal
squared ratio has mean at most $\eta_r$, with $\eta_r<1$ since $B>0$
almost surely.

In a transverse direction, say $\sigma_x$, set $C=G_0G_1^\dagger$. The
output tangent before whitening is $\sqrt{t(1-t)}(C+C^\dagger)$.
Conditionally on $W_0,W_1$, the independent right polar factors of
$G_0,G_1$ give
\[
 \E[C_{ab}\overline{C_{cd}}\mid W_0,W_1]
   =\frac1r(W_0)_{ac}(W_1)_{db},\qquad
 \E[C_{ab}C_{cd}\mid W_0,W_1]=0.
\]
Indeed, their relative factor is the upper $2\times2$ block of a Haar
unitary on $\mathbb C^r$, whose second moment is
$\E U_{ab}\overline{U_{cd}}=\delta_{ac}\delta_{bd}/r$; global phase
invariance yields the second identity. Since
$\operatorname{osc}(M)^2=2\Tr M^2-(\Tr M)^2$ for any Hermitian
$2\times2$ matrix, the conditional squared seminorm ratio equals
\[
 \frac1r\left\{\Tr P\,\Tr(I-P)-\tfrac12\Tr[P(I-P)]\right\}\le\frac1r .
\]
To check the inequality, write the eigenvalues of $P$ as $u\pm v$; the
expression in braces is $3u(1-u)+v^2\le1$, since $|v|\le\min(u,1-u)$.
Relative phase invariance of $G_0$ and $G_1$ eliminates mixed
longitudinal--transverse terms and makes the two transverse directions
equivalent. Because the squared seminorm is a quadratic form in
$\boldsymbol v$, every direction is bounded by
$\max(\eta_r,1/r)=q_r^2$.

Finally, join $X$ to $Y$ by the path
$X_u=X^{1/2}(X^{-1/2}YX^{-1/2})^uX^{1/2}$ ($0\le u\le1$), whose Hilbert
length is $\operatorname{osc}\log(X^{-1/2}YX^{-1/2})=d_H(X,Y)$. Since
$d_H(\Phi(X),\Phi(Y))$ is at most the length of the image path,
Minkowski's inequality combined with the infinitesimal bound
yields~\eqref{dec:eq:qubitmean}.

For the constant at $r=2$, note that for $0\le B\le1$ and every $n$,
$2B/(1+B)\ge2\sum_{j=1}^{2n}(-1)^{j+1}B^j$, as the difference is
$2B^{2n+1}/(1+B)\ge0$. Hence
$\eta_2\le1-2\sum_{j=1}^{2n}(-1)^{j+1}\bigl(\E(1-a^2)^{j/2}\bigr)^2$,
where Beta integrals give
\[
 \E(1-a^2)^{j/2}
 =\frac{\Gamma(r-1+\frac j2)\,\Gamma(r+\frac12)}
       {\Gamma(r-1)\,\Gamma(r+\frac12+\frac j2)},
\]
which is rational for even $j$ and a rational multiple of $\pi$ for odd
$j$. With $2n=128$ and $333/106<\pi<355/113$, exact rational arithmetic
gives $\eta_2<2583/5000$; numerically $\eta_2\approx0.51652$.
\end{proof}

Because Lemma~\ref{dec:lem:qubithilbert} holds pointwise in the inputs,
a bridge can be controlled using fixed probes. For a positive definite
operator $J$ on $\mathbb C^2\otimes\mathbb C^2$, define its
\emph{marginal sandwich parameter} as the smallest $\delta$ for
which~\eqref{dec:eq:sandwich} holds with
$\sigma\otimes\tau=\Tr_2J\otimes\Tr_1J$ and some $c>0$; being
admissible, it bounds $\delta_b$ from above.

\begin{lemma}[Six probes]
\label{dec:lem:sixprobes}
Let $\Phi=\mathcal T\circ\Phi_1$ be a composition of completely
positive qubit maps, where $\mathcal T(I)\succ0$ and the Choi operator
of $\Phi_1$ satisfies $aI_4\le J_1\le bI_4$ with $0<a\le b$. Set
$\chi=b/a$, let $\delta$ be the marginal sandwich parameter of the Choi
operator $J$ of $\Phi$, and put
\[
 t_i=d_H\bigl(\Phi(I+\sigma_i),\Phi(I-\sigma_i)\bigr),
 \qquad i=x,y,z.
\]
Then, pointwise, $\delta\le\frac{3\chi}{4}\sum_{i=x,y,z}t_i$.
\end{lemma}
\begin{proof}
The completely positive order on $\Phi_1$ passes through $\mathcal T$,
giving $aI\otimes\mathcal T(I)\le J\le bI\otimes\mathcal T(I)$. More
generally, any product sandwich $aP_1\otimes P_2\le J\le bP_1\otimes P_2$
implies that each marginal of $J$ lies between $a$ and $b$ times the
corresponding marginal of $P_1\otimes P_2$, so the condition number of
$J$ relative to the product of its own marginals is at most $(b/a)^3$.

Whiten the output by $Y_0=\Phi(I)$ to obtain the unital map
$\Psi(Y)=Y_0^{-1/2}\Phi(Y)Y_0^{-1/2}$. Since $Y_0\le2b\mathcal T(I)$,
its Choi operator satisfies $J_\Psi\ge I_4/(2\chi)$. Write
$Z_i=\Psi(\sigma_i)=z_iI+E_i$ with $z_i=\Tr Z_i/2$. The spectra of
$Z_i$ lie in $(-1,1)$, and
$t_i=\operatorname{osc}\log[(I+Z_i)(I-Z_i)^{-1}]$. Since the derivative
of $\log((1+z)/(1-z))$ is at least $2$,
$\|E_i\|_\infty=\operatorname{osc}(Z_i)/2\le t_i/4$. The Pauli
expansion of the Choi operator reads
\[
 J_\Psi=A\otimes I+E,\qquad
 A=\tfrac12\Bigl(I+\sum_i z_i\sigma_i^{\mathsf T}\Bigr)
   =\tfrac12\Tr_2J_\Psi,\qquad
 \|E\|_\infty\le\tfrac18\sum_i t_i.
\]
Here $A\ge I/(2\chi)$, so the relative error with respect to
$A\otimes I$ is at most $\epsilon=\chi\sum_it_i/4$. If $\epsilon<1$,
pulling this product sandwich back through conjugation by $Y_0^{1/2}$
and applying the factor-three comparison with the actual marginals gives
$\delta\le\tanh(3\operatorname{artanh}\epsilon)\le3\epsilon$. For
$\epsilon\ge1$, the bound is immediate from $\delta<1$.
\end{proof}

\subsection{The two-site condition number and the bridge bound}

\begin{lemma}[Inverse moments of a two-site Choi determinant]
\label{dec:lem:twositedet}
Let $A_0,A_1,B_0,B_1$ be independent $2\times2$ matrices with i.i.d.\
$\CN(0,1)$ entries, and let $J$ be the Choi operator of
$X\mapsto\sum_{s,t}B_tA_sXA_s^\dagger B_t^\dagger$. For $0<\gamma<1$,
\begin{equation}
 \E(\det J)^{-\gamma}\le4^{-2\gamma}\,\Gamma(1-\gamma)^5\,\Gamma(2-\gamma)^3 .
 \label{dec:eq:twositedet}
\end{equation}
In particular, $\E(\det J)^{-1/2}\le\pi^4/32$.
\end{lemma}
\begin{proof}
\emph{Two small-ball facts.} (i) If $g$ is a standard complex Gaussian
vector in $\mathbb C^m$ and $a\in\mathbb C^m$, then
$\E|a+g|^{-2\gamma}\le\E|g|^{-2\gamma}=\Gamma(m-\gamma)/\Gamma(m)$ for
$0<\gamma<m$. Since both the density of $g$ and $|z|^{-2\gamma}$ are
symmetric decreasing, this follows from the Hardy--Littlewood
rearrangement inequality. (ii) If $M$ is a $2\times2$ matrix with i.i.d.\
$\CN(0,1)$ entries, then
$\E|\det(C+M)|^{-2\gamma}\le\Gamma(1-\gamma)\Gamma(2-\gamma)$ for every
fixed $C$. Conditionally on the second column $y$ of $C+M$, the
determinant is a constant plus $|y|$ times a standard complex Gaussian;
applying (i) with $m=1$ gives the conditional bound
$|y|^{-2\gamma}\Gamma(1-\gamma)$, and (i) with $m=2$ bounds
$\E|y|^{-2\gamma}$ by $\Gamma(2-\gamma)$.

\emph{Factorization.} Write $J=MM^\dagger$, where the columns of the
$4\times4$ matrix $M$ are
$\operatorname{vec}(B_tA_s)=(A_s^{\mathsf T}\otimes I)\operatorname{vec}(B_t)$,
so that $\det J=|\det M|^2$. Condition on $A$; then
$b_t=\operatorname{vec}(B_t)$ ($t=0,1$) are independent standard
Gaussian vectors in $\mathbb C^2\otimes\mathbb C^2$. Almost surely $A_0$
is invertible and $R=(A_1A_0^{-1})^{\mathsf T}$ has distinct eigenvalues
$r_1,r_2$. Write $R=P\Lambda P^{-1}$ with
$\Lambda=\operatorname{diag}(r_1,r_2)$, normalized so that the rows
$q_1,q_2$ of $P^{-1}$ are unit vectors, and put $\rho=q_2q_1^\dagger$
and $\sigma=(1-|\rho|^2)^{1/2}=|\det P^{-1}|$. Then
\[
 M=(A_0^{\mathsf T}\otimes I)(P\otimes I)
   \bigl[\beta_0,\ (\Lambda\otimes I)\beta_0,\ \beta_1,\ (\Lambda\otimes I)\beta_1\bigr],
 \qquad \beta_t=(P^{-1}\otimes I)b_t .
\]
Split $\beta_t=(\beta_t^{(1)},\beta_t^{(2)})$ according to the first
tensor factor and put $N_j=[\beta_0^{(j)},\beta_1^{(j)}]$. After a
column permutation, the last matrix is
$\left(\begin{smallmatrix}N_1&r_1N_1\\N_2&r_2N_2\end{smallmatrix}\right)$,
whose determinant is $(r_2-r_1)^2\det N_1\det N_2$. The polynomial
$r\mapsto\det(A_1-rA_0)$ has leading coefficient $\det A_0$ and roots
$r_1,r_2$, so its discriminant $\Delta_A$ satisfies
$|\Delta_A|=|\det A_0|^2|r_1-r_2|^2$. Hence
$|\det M|=|\Delta_A|\,\sigma^{-2}\,|\det N_1|\,|\det N_2|$.
Given $A$, $N_1$ has i.i.d.\ $\CN(0,1)$ entries, and $N_2=\rho N_1+\sigma N'$
with $N'$ an independent copy of $N_1$. Applying (ii) to
$\det N_2=\sigma^2\det(\rho N_1/\sigma+N')$ conditionally on $N_1$, and
then to $N_1$, gives
\[
 \E\bigl[|\det N_1\det N_2|^{-2\gamma}\bigm|A\bigr]
 \le\sigma^{-4\gamma}\bigl[\Gamma(1-\gamma)\Gamma(2-\gamma)\bigr]^2 .
\]
The factor $\sigma^{-4\gamma}$ cancels against $\sigma^{4\gamma}$ in
$|\det M|^{-2\gamma}$, leaving
$\E[(\det J)^{-\gamma}\mid A]\le|\Delta_A|^{-2\gamma}[\Gamma(1-\gamma)\Gamma(2-\gamma)]^2$.

\emph{The discriminant.} The modulus $|\Delta_A|$ is invariant under
$A_s\mapsto UA_sV$ for unitary $U,V$. Take the singular value
decomposition $A_0=U\operatorname{diag}(s_1,s_2)V^\dagger$; then
$G=U^\dagger A_1V$ has i.i.d.\ $\CN(0,1)$ entries, is independent of
$s_1,s_2$, and satisfies
$\Delta_A=(s_2g_{11}-s_1g_{22})^2+4s_1s_2\,g_{12}g_{21}$ up to a
unimodular factor. Applying (i) to $g_{21}$ conditionally on the other
entries, and then to $g_{12}$, gives
$\E[|\Delta_A|^{-2\gamma}\mid s]\le(4s_1s_2)^{-2\gamma}\Gamma(1-\gamma)^2$.
By Gaussian Gram--Schmidt, $|\det A_0|^2=(s_1s_2)^2$ is the product of
independent $\operatorname{Gamma}(2,1)$ and $\operatorname{Gamma}(1,1)$
variables, so $\E(s_1s_2)^{-2\gamma}=\Gamma(2-\gamma)\Gamma(1-\gamma)$.
Multiplying the three bounds proves~\eqref{dec:eq:twositedet};
evaluating at $\gamma=1/2$ gives
$\frac14\pi^{5/2}(\sqrt\pi/2)^3=\pi^4/32$.
\end{proof}

\begin{theorem}[A moderate analytic decoration length]
\label{dec:thm:moderatebridge}
At $p=D=2$ and for every $k\ge2$,
\begin{equation}
 \bar\pi(k)\le C_{\rm br}\,q_2^{\frac{16}{43}(k-2)},\qquad
 C_{\rm br}=\Bigl(\frac{240}{e}\Bigr)^{16/43}
     64^{-2/5}\Bigl(\frac{10289}{1104246}\Bigr)^{1/5}
     \Bigl(\frac{441\pi^4}{8}\Bigr)^{4/5}<380,
 \label{dec:eq:moderatebridge}
\end{equation}
with $q_2$ from Lemma~\ref{dec:lem:qubithilbert}. In particular,
$\bar\pi(k)<499/1000$ for $k\ge56$ and $\bar\pi(k)<7/25$ for $k\ge61$.
\end{theorem}
\begin{proof}
Let $\Phi=\mathcal T\circ\Phi_1$ be the map of a fully active bridge,
where $\Phi_1$ consists of the first two sites $c_1,c_2$ and
$\mathcal T$ of the remaining $k-2$. If $K_s$ and $K_t'$ are the Kraus
matrices of $c_1$ and $c_2$, then
$\Phi_1(X)=\sum_{s,t}B_tA_sXA_s^\dagger B_t^\dagger$ with
$A_s=K_s^\dagger$ and $B_t=K_t'^\dagger$, which have the law of
Lemma~\ref{dec:lem:twositedet}. Each site map preserves positive
definiteness almost surely, so $\mathcal T(I)\succ0$ almost surely.
Up to swapping its two tensor factors and taking a transpose, $J_b$
coincides with the Choi operator of $\Phi$; since the marginal sandwich
parameter is invariant under both operations, we may compute it from the
Choi operator.

By Lemma~\ref{dec:lem:twositedet}, the Choi operator $J_1$ of $\Phi_1$
is positive definite almost surely; let
$\chi=\lambda_{\max}(J_1)/\lambda_{\min}(J_1)$ be its condition number.
Applying Lemma~\ref{dec:lem:sixprobes} with
$\lambda_{\min}(J_1)I_4\le J_1\le\lambda_{\max}(J_1)I_4$ gives
$\delta_b\le\frac{3\chi}4\sum_it_i$ pointwise. Since
$\lambda_{\min}(J_1)\Tr(X)I\le\Phi_1(X)\le\lambda_{\max}(J_1)\Tr(X)I$
for $X\ge0$, the images $\Phi_1(I\pm\sigma_i)$ of each probe pair lie
at Hilbert distance at most $2\log\chi$. Every site of $\mathcal T$ is
a fresh Gaussian qubit map with two Kraus matrices, independent of the
current pair of images, so $k-2$ conditional applications of
Lemma~\ref{dec:lem:qubithilbert} together with Cauchy--Schwarz give
$\E[t_i\mid\Phi_1]\le2q_2^{k-2}\log\chi$.

Since $1-(1-\pi_b)^2=4\delta_b/(1+\delta_b)^2\le\min\{1,4\delta_b\}$ and
$x\mapsto\min\{1,3\chi x\}$ is concave, conditional Jensen's inequality
gives
\[
 \E\bigl[1-(1-\pi_b)^2\bigm|\Phi_1\bigr]
 \le\min\{1,\,18q_2^{k-2}\chi\log\chi\}
 \le\Bigl(\frac{18}{e\xi}\Bigr)^{\beta}q_2^{\beta(k-2)}\chi^{\beta(1+\xi)}
\]
for $0<\beta\le1$ and $\xi>0$, by $\min\{1,x\}\le x^\beta$ and
$\log\chi\le\chi^\xi/(e\xi)$. Take $\xi=3/40$ and $\beta=16/43$, so
that $\beta(1+\xi)=2/5$ and $18/(e\xi)=240/e$.

It remains to bound $\E\chi^{2/5}$. With $\lambda_1\le\dots\le\lambda_4$
the eigenvalues of $J_1$, the arithmetic--geometric mean inequality
gives
\[
 \chi=\frac{\lambda_2\lambda_3\lambda_4^2}{\det J_1}
 \le\frac{(\Tr J_1)^4}{64\det J_1}.
\]
Both $t=\Tr J_1/(\|A\|_2^2\|B\|_2^2)$ and
$d=\det J_1/(\|A\|_2^8\|B\|_2^8)$ are invariant under separate scaling
of $A=(A_0,A_1)$ and $B=(B_0,B_1)$, so they are independent of the
Gaussian radii $\|A\|_2^2,\|B\|_2^2$, which have the
$\operatorname{Gamma}(8,1)$ law. H\"older's inequality with exponents
$5$ and $5/4$ gives
\[
 \E\chi^{2/5}\le64^{-2/5}\bigl(\E t^8\bigr)^{1/5}\bigl(\E d^{-1/2}\bigr)^{4/5},
 \qquad
 \E d^{-1/2}=\frac{\E(\det J_1)^{-1/2}}{(\E\|A\|_2^{-4})^2}
 \le\frac{\pi^4}{32}\cdot42^2=\frac{441\pi^4}8,
\]
by Lemma~\ref{dec:lem:twositedet} and
$\E\|A\|_2^{-4}=\Gamma(6)/\Gamma(8)=1/42$. For the trace,
$\Tr J_1=\sum_{s,t}\|B_tA_s\|_2^2=\Tr(W_BW_A)$, where
$W_A=\sum_sA_sA_s^\dagger$ and $W_B=\sum_tB_t^\dagger B_t$ are
independent $2\times2$ complex Wishart matrices with four samples each,
satisfying $\Tr W_A=\|A\|_2^2$ and $\Tr W_B=\|B\|_2^2$. As in the proof
of Lemma~\ref{dec:lem:qubithilbert}, the normalized matrices have
independent isotropic Bloch vectors whose radii $a,b$ have density
proportional to $a^2(1-a^2)^2$. Thus $t=(1+ab\cos\theta)/2$ with
$\cos\theta$ uniform on $[-1,1]$, and
\[
 \E t^8=2^{-8}\sum_{j\ \mathrm{even}}\binom8j\frac{(\E a^j)^2}{j+1}
 =\frac{10289}{1104246}.
\]
Averaging over $\Phi_1$ proves~\eqref{dec:eq:moderatebridge}.

For the constants, rational Taylor bounds for the exponential, namely
$\sum_{j\le n}x^j/j!<e^x<\sum_{j\le n}x^j/j!+\frac{x^{n+1}}{(n+1)!}\frac1{1-x/(n+2)}$
for $0<x<n+2$, give $\log C_{\rm br}<5.9397<\log380$.
Since $q_2^2<2583/5000$, the bound in~\eqref{dec:eq:moderatebridge}
is at most $u_k=380(2583/5000)^{8(k-2)/43}$, which decreases in $k$.
At $k=56$ the integer comparison
\[
 380000^{43}\,2583^{432}<499^{43}\,5000^{432}
\]
gives $u_{56}<499/1000<1/2$. The same comparison of rational powers
gives $u_{60}<1/3$ and $u_{61}<7/25$. The exact arithmetic and
determinant-factorization checks are recorded in
\path{test_moderate_bridge.py} and \path{test_qubit_hilbert.py}.
\end{proof}

\begin{theorem}[Ten Gaussian qubit sites suffice on each bridge]
\label{dec:thm:tangentbridge}
For $p=D=2$, the original-law bridge probability satisfies
$\bar\pi(k)<47/100$ for $k\ge10$, $\bar\pi(k)<37/100$ for $k\ge11$,
and $\bar\pi(k)<28/100$ for $k\ge12$.
\end{theorem}
\begin{proof}
\emph{Sharp mean-square tangent contraction.}
Use the qubit map and tangent normalization of Lemma~\ref{dec:lem:qubithilbert}.
For two Kraus matrices, the optimal squared contraction constant for a
fixed input and tangent, uniformly over both, is $2/5$.
To see this, let $u,v$ be the unordered eigenvalues of $P$ at $t=1/2$.
Each independent $W_a$ has density proportional to $e^{-\Tr W_a}$
on the positive Hermitian cone (the square complex Wishart law).
Writing $S=W_0+W_1$, $W_0=S^{1/2}PS^{1/2}$, the Jacobian at fixed $S$
is $(\det S)^2$, as is seen by diagonalizing $S$. Thus $P$ is uniform
on $0<P<I$. In Bloch coordinates its eigenvalues are the scalar
coordinate plus and minus the radius of the vector coordinate. The
radial volume element gives the joint density $6(u-v)^2$ on $(0,1)^2$.
At $h=\log(t/(1-t))$, the eigenvalues of $P$ are obtained by adding
$h$ to the logits $\log(u/(1-u)),\log(v/(1-v))$. This follows by
taking generalized eigenvalues of $(W_0,W_1)$.

Write these two original logits as $m+z,m-z$. At fixed $z$, the density
of $m$ is proportional to $(\cosh m+\cosh z)^{-4}$ by the change of
variables. Put $a=m+h$ and let $U\pm V$ be the shifted eigenvalues. Then
\[
 2U-1=\frac{\sinh a}{\cosh a+\cosh z},\qquad
 2V=\frac{\sinh z}{\cosh a+\cosh z}.
\]
The squared longitudinal and mean squared transverse ratios from the
proof of Lemma~\ref{dec:lem:qubithilbert} are $4V^2$ and
$[3U(1-U)+V^2]/2$, respectively. Both are even and decreasing in $|a|$.
Integrating each against the even, decreasing conditional density of
$m$ maximizes the answer at $h=0$: by layer-cake, the relevant
intervals have maximal overlap at zero shift. At $h=0$ input unitary
invariance makes all tangent directions equivalent, and the longitudinal
ratio has mean $6\int_0^1\int_0^1(u-v)^4\,du\,dv=2/5$.
Relative phase invariance removes all mixed terms as in the same lemma.
This proves the tangent claim, with equality at scalar input.

\emph{The centered Choi operator.}
Let $\Phi$ be the composition on $k$ bridge sites. Whiten its output by
$\Psi(X)=\Phi(I)^{-1/2}\Phi(X)\Phi(I)^{-1/2}$. Invertible local
congruence preserves the sandwich infimum in~\eqref{dec:eq:sandwich}.
Write $\Psi(\sigma_i)=a_i I+E_i$ with $\Tr E_i=0$, and let $J$ be
the Choi operator of $\Psi$ in input--output order. Then
\[
 J=A\otimes I+E,\qquad A=\tfrac12\Tr_2J,
 \qquad E=\tfrac12\sum_{i=1}^3\sigma_i^T\otimes E_i.
\]
The matrix $A$ has trace one. Both partial traces of $E$ vanish. The
iteration of the tangent bound starting at $I,\sigma_i$ is valid
conditionally at each fresh site. Since the squared terminal seminorm
is $4\|E_i\|_\infty^2$, Pauli orthogonality gives
\[
 b=\tfrac12\|E\|_{\rm HS},\qquad
 \E b^2=\tfrac14\sum_i\E\|E_i\|_\infty^2\le\tfrac34(2/5)^k.
\]
Put $x=\lambda_{\min}(A)$. We next show
\begin{equation}
 \big\|(A^{-1/2}\otimes I)E(A^{-1/2}\otimes I)\big\|_\infty
 \le b/[x(1-x)].\label{dec:eq:balancedchoibound}
\end{equation}
For a unit test vector $\psi$ let $\phi=(A^{-1/2}\otimes I)\psi$,
$T=\|\phi\|^2$ and $R=\Tr_2|\phi\rangle\langle\phi|$. The squared
Hilbert--Schmidt norm of the orthogonal projection of
$|\phi\rangle\langle\phi|$ onto the matrices with both partial traces
zero is $T^2/4+2\det R$. Indeed the two reduced matrices have the same
purity, and subtracting scalar and single-factor Pauli components
gives $5T^2/4-\Tr R^2$. In an eigenbasis of $A$, let $u$ be the
first diagonal element of the input reduction of $|\psi\rangle\langle\psi|$
and $t=x/(1-x)$. Then $xT=u+t(1-u)\le1$ and
$x^2\det R\le t u(1-u)\le t/4$. By Cauchy--Schwarz the left side of
\eqref{dec:eq:balancedchoibound} is at most $b\sqrt{1+2t}/x$.
The inequality $(1+2t)(1-x)^2=1-x^2\le1$ proves the claim.

\emph{The first-site input marginal.}
For the first site stack the two Kraus matrices into a $4\times2$
Gaussian matrix $G=VQ^{1/2}$ in polar form, where $V$ is a Haar
isometry independent of $Q=G^*G$. With $\mathcal T$ the remaining
sites, put $C=\mathcal T(Q)$ and
$\Theta(Y)=C^{-1/2}\mathcal T(Q^{1/2}YQ^{1/2})C^{-1/2}$.
Thus $\Psi(X)=\Theta(V^*(I\otimes X)V)$ and
$A^T=\Tr_1(V\tau V^*)$, where $\tau=\Theta^*(I/2)$ is a density
matrix independent of $V$. For any decreasing convex $F$ on $[0,1/2]$,
$A\mapsto F(\lambda_{\min}(A))$ is convex. Decompose $\tau$ into
pure states and apply Jensen for each fixed $V,\tau$. Each pure state
has Haar image after averaging $V$, conditionally on $\tau$. Hence
\[
 \E F(x)\le\int_0^{1/2} 6(1-2v)^2 F(v)\,dv .
\]
The density follows by normalizing a $2\times2$ complex Gaussian
matrix by its Frobenius norm: the smaller squared Schmidt coefficient
is $(1-a)/2$, with Bloch radius density $3a^2$ as in
Lemma~\ref{dec:lem:qubithilbert}. In particular $x>0$ almost surely.

\emph{A scalar certificate.}
For $y\ge0$ put $g(y)=1$ for $y\le1$ and $g(y)=4y/(1+y)^2$ otherwise.
A decreasing convex majorant $G_0$ equals $(32-4y)/27$ for $y\le2$
and $4y/(1+y)^2$ thereafter. The line is tangent at $2$ and dominates
on $[0,2]$ by direct differentiation. Taking $A\otimes I$ as the
product in the sandwich gives $4\delta_b/(1+\delta_b)^2\le
g(x(1-x)/b)$ by~\eqref{dec:eq:balancedchoibound}, with the limit
understood at $b=0$. For $m>0$ define
\[
 F_m(v)=\max\left\{0,\sup_{z>0}\{G_0(v(1-v)/z)-mz^2\}\right\}.
\]
This is decreasing and convex on $[0,1/2]$ since $v(1-v)$ is concave
and increasing there. The two moment bounds apply without any
independence between $b$ and $x$, giving
\[
 \bar\pi(k)\le\tfrac{3m}{4}(2/5)^k+
 \int_0^{1/2}6(1-2v)^2 F_m(v)\,dv.
\]
For $(k,m)=(10,1500),(11,3000),(12,6200)$, direct rational upper sums
are respectively below $.458,.362,.280$ in
\path{decoration_bridge_tangent_check.py}. The checker splits the
$v$-interval and the relevant $z$-interval into $100$ pieces each,
using the left endpoint for $v(1-v)$ and $mz^2$ and the right endpoint
for the denominator $z$. Values with $mz^2\ge32/27$ contribute zero.
Each choice of $m$ remains valid for every larger $k$.
\end{proof}
\begin{theorem}[Eight Gaussian qubit sites suffice on each bridge]
\label{dec:thm:radialbridge}
For $p=D=2$ under the original Gaussian law, one has $\bar\pi(k)<.496$
for $k\ge8$, $\bar\pi(k)<.374$ for $k\ge9$, and $\bar\pi(k)<.277$
for $k\ge10$.
\end{theorem}
\begin{proof}
We refine the two tangent estimates in Theorem~\ref{dec:thm:tangentbridge}.
Let $L(a),T(a)$ be the mean squared longitudinal and transverse
seminorm ratios at a positive input with Bloch radius $a$. The radius
is the difference of its eigenvalues divided by their sum. Write
$\varphi(a)=\max(L(a),T(a))$. Both means decrease with $a$: in the
layer-cake proof of Theorem~\ref{dec:thm:tangentbridge}, the overlap
of any two centered intervals decreases with the absolute shift
$\log((1+a)/(1-a))$.

\emph{A fresh radial factor at the preceding site.}
Stack a site's Kraus matrices as $G=VQ^{1/2}$ as before, and write
$B=V^*(I\otimes X)V$ for the compressed input. On this site $Q$ is a
complex Wishart with four columns, independent of the preceding
history and of $V$. For a given Hermitian incoming tangent $H$,
put $H'=V^*(I\otimes H)V$. Simultaneous congruence by $Q^{1/2}$
leaves the generalized eigenvalues of $(H',B)$ unchanged. Thus the
new tangent seminorm is fixed conditionally on the history and $V$.
The new input $Q^{1/2}B Q^{1/2}$ has the same eigenvalues as
$B^{1/2}QB^{1/2}$.

For every fixed $B\succ0$, the Bloch radius of $B^{1/2}QB^{1/2}$
stochastically dominates that of $Q$. Here is a direct proof. Normalize
a positive matrix to determinant one and write it
$x_0 I+\boldsymbol{x}\cdot\boldsymbol{\sigma}$, with
$x_0=(1+|\boldsymbol x|^2)^{1/2}$. Its Bloch radius is
$a=|\boldsymbol x|/x_0$. The measure $d^3x/x_0$ is invariant under
congruence by a determinant-one positive matrix. Indeed after a rotation
one such congruence has $x_0'=c x_0+s x_3$, $x_3'=s x_0+c x_3$,
$x_1'=x_1$, $x_2'=x_2$, $c^2-s^2=1$, and Jacobian $x_0'/x_0$.
For $Q$, the radius density is $(105/8)a^2(1-a^2)^2$ by the Wishart
calculation of Lemma~\ref{dec:lem:qubithilbert} with four columns.
The angular law is uniform. Writing $a=\tanh t$ shows that the law on
the determinant-one matrices has density proportional to $x_0^{-8}$
relative to $d^3x/x_0$. This density decreases radially. A ball about
the origin therefore has at least as much probability as any set of
the same invariant volume, by integrating its density superlevel sets.
The inverse image of the ball under congruence by the determinant-one
multiple of $B^{1/2}$ has just this volume. This proves the domination.

Consequently each site after the first has mean squared tangent
seminorm bounded by the preceding mean squared seminorm times
\[
 \eta=\int_0^1\frac{105}{8}a^2(1-a^2)^2\varphi(a)\,da<.339
\]
Indeed condition first on the complete incoming history
at that site to bound its squared ratio by $\varphi$ of its input
radius, then average over the preceding site's $Q$. Its incoming
seminorm in this last conditional average is independent of that $Q$.
The first site still uses $2/5$. In the Choi notation used above this
gives $\E b^2\le(3/4)(2/5)\eta^{k-1}$.

For clarity, the bound on $\eta$ is a scalar rational integral estimate.
Use the unshifted joint eigenvalue density $6(u-v)^2$ from
Theorem~\ref{dec:thm:tangentbridge} and put
$f(u)=(1+a)u/(1-a+2au)$. If $A_1=\E f(u)$, $A_2=\E f(u)^2$
and $A_{12}=\E f(u)f(v)$, then
\[
 L(a)=2(A_2-A_{12}),\qquad T(a)=(3A_1-A_2)/2-A_{12}.
\]
The script \path{decoration_bridge_radial_check.py} uses $200$ equally
spaced radius intervals and bounds $\varphi$ by its left endpoint. At each
endpoint it splits $u$ into $2000$ cells and bounds the increasing
$f$ by endpoint values. It integrates $A_1,A_2$ with marginal density
$6u^2-6u+2$. For $A_{12}$ it uses a lower step approximation $f_-$;
its joint expectation is $12(M_0M_2-M_1^2)$ for
$M_j=\int_0^1 u^j f_-(u)\,du$. This gives the displayed upper bound.

\emph{A sharper Choi test.}
In the proof of~\eqref{dec:eq:balancedchoibound}, retain both terms of
the test-vector estimate in the same scalar variable $u$. The relative
operator norm is at most $b/h(x)$, where
\[
 h(x)=\begin{cases}x,&0\le x\le1/6,\\
 \sqrt{(12x(1-x)-1)/24},&1/6\le x\le1/2.
 \end{cases}
\]
Indeed, for $t=x/(1-x)$ the squared bound has prefactor $b^2/x^2$
times the maximum of $(u+t(1-u))^2+8tu(1-u)$ over $0\le u\le1$.
This maximum is $1$ for $t\le1/5$ and
$24t^2/(10t-1-t^2)$ for $1/5\le t\le1$. The two pieces of $h$ meet
with derivative one and define a concave increasing function.
Thus the decreasing convex scalar majorant in
Theorem~\ref{dec:thm:tangentbridge} still applies with $h(x)$ in place
of $x(1-x)$. In its last inequality use multipliers $840,2000,4600$ at
$k=8,9,10$, respectively, and the new bound on $\E b^2$.
The same script uses $1000$ equal cells on each scalar axis with
outward rounding and verifies rational upper bounds $.496,.374,.277$.
They continue to hold at every greater length.
\end{proof}

\begin{proof}[Proof of Theorem~\ref{small:thm:decorated}]
For every fixed $k\ge8$, Theorem~\ref{dec:thm:radialbridge}
gives $\bar\pi(k)<.496$. Apply item~(2) of
Proposition~\ref{dec:prop:bridge} with $p_\star=.496$ and $p=D=2$.
\end{proof}

\section{The sign of the standard expansion}
\label{app:sign}
This section establishes the sign bounds of Section~\ref{sec:sign} and
the coexistence corollaries of Section~\ref{sec:coexistence}. We first
prove Theorem~\ref{thm:phase} from the reciprocal Gram moments of
Lemma~\ref{lem:gram}, record the comparisons behind
Remark~\ref{rem:mps}, and extend the bound to open squares, other
physical dimensions, real tensors and amplitudes
(Remark~\ref{rem:otherp}). We then establish the variance floor for
termwise sampling (Proposition~\ref{prop:sampling}), analyze conjugate
pairing (Propositions~\ref{prop:realphase} and~\ref{prop:idealhp}), and
prove the coexistence corollaries.

\subsection{Proof of Theorem~\ref{thm:phase}}
\begin{lemma}[Reciprocal Gram moments]
\label{lem:gram}
Let $p=2$. Then $\E|E_v(i,i)|^{-1}=1$, and $\E|E_v(i,j)|^{-1}=\pi/2$
for $i\ne j$.
\end{lemma}
\begin{proof}
For $i=j$, $E_v(i,i)$ has distribution $\operatorname{Gamma}(2,1)$, which
has reciprocal first moment~$1$. For $i\ne j$, write the two independent
physical vectors as $a,b\in\mathbb C^2$. Conditioned on $a$, $a^\dagger b$
has the distribution of $\norm a\,g$, where $g\sim\CN(0,1)$ is
independent of $\norm a$. Consequently,
\[
 \E|a^\dagger b|^{-1}
 =\frac{\Gamma(3/2)}{\Gamma(2)}\Gamma(1/2)=\frac\pi2. \qedhere
\]
\end{proof}

\begin{proof}[Proof of Theorem~\ref{thm:phase}]
There are $D^{2m}$ assignments $(x,y)$. Define the local geometric-mean
logarithm
\[
 \ell_v=\frac1{d_v^2}\sum_{i,j=1}^{d_v}\log|E_v(i,j)|.
\]
All terms are nonzero almost surely. Under a uniform global assignment,
the local pair of multi-indices at each vertex is marginally uniform,
even though pairs at adjacent vertices are dependent. The
arithmetic--geometric mean inequality over global assignments therefore
gives
\[
 Z_{\rm abs}\ge D^{2m}\exp\Big(\sum_v\ell_v\Big).
\]
Convexity of the exponential and Lemma~\ref{lem:gram} give
\[
 \E e^{-\ell_v}
 \le\frac1{d_v^2}\sum_{i,j}\E|E_v(i,j)|^{-1}
 =\frac1{d_v}+\left(1-\frac1{d_v}\right)\frac\pi2
 \le\frac\pi2.
\]
The $\ell_v$ are independent across vertices. Thus
\begin{equation}
 \E Z_{\rm abs}^{-1}\le D^{-2m}(\pi/2)^N.
 \label{eq:absinverse}
\end{equation}
The first Gaussian moment gives $\E Z=2^ND^m$: at each vertex
$\E E_v(i,j)=2\delta_{ij}$, leaving one factor of $D$ per edge.
Cauchy--Schwarz then yields
\[
 \E\sqrt{Z/Z_{\rm abs}}
 \le (\E Z)^{1/2}(\E Z_{\rm abs}^{-1})^{1/2}
 \le \pi^{N/2}D^{-m/2}.
\]
For $m=2N$ this equals $e^{-\gamma_D N/2}$. Applying Markov's inequality
to $\sqrt s$ at threshold $e^{-\gamma_D N/4}$ proves~\eqref{eq:phaseprob}.
\end{proof}

\subsection{The average sign on a ring}
\begin{remark}[Dimension-independence of the sign bound; proved]
\label{rem:mps}
Theorem~\ref{thm:phase} uses no two-dimensional geometry. On a ring $C_N$ (a
periodic MPS), $m=N$ and $\E\sqrt s\le(\pi/D)^{N/2}$, which decays
exponentially for $D\ge4$ even though $Z$ can be computed exactly in $O(ND^6)$
operations by multiplying $N$ transfer matrices of size $D^2\times D^2$.
The virtual-index expansion consists of $D^{2m}$ terms whose signed sum has
mean $2^ND^m$. Because a change of physical basis preserves the local Gram
matrices, every virtual-index weight $w(x,y)$ and the average sign $s$ are
invariant under physical basis changes; by contrast, grouping the contraction
by physical outcome gives $Z=\sum_\sigma|\psi(\sigma)|^2$, a sum of
nonnegative terms. Accordingly, the coexistence corollaries carry no
complexity-theoretic lower bound beyond the specified expansion and estimator
class. We compare this with one-dimensional channel
products~\cite{sm:movassagh}, separable double tensors at large $p$~\cite{sm:chen},
and average-case exact hardness~\cite{sm:haferkamp}.
\end{remark}
In one dimension, products of i.i.d.\ quantum channels forget their initial
state in the quenched sense under an irreducibility
condition~\cite{sm:movassagh}, providing a one-dimensional analogue of
cavity locality at fixed $D$. On the torus, however, the row-major
cavities are marginals of boundary states on a space of dimension
exponential in $L$ (Corollary~\ref{cor:boundary}), where that result
does not apply.

The basis dependence of the sign is also noted in~\cite{sm:chen}: for
$p\gg D^4$ the double tensors are close to the identity, and from $p$ of
order $D^6$ onward they are separable with high probability, allowing
the norm to be rewritten as a network with nonnegative terms. By
contrast, the coexistence inputs of Section~\ref{sec:coexistence} have
$p=2<D^4$. Haferkamp et al.\ study average-case hardness for exact
contraction at polynomially growing $D$~\cite{sm:haferkamp}.
At fixed $D$ in the ranges of Section~\ref{sec:coexistence}, we give a
polynomial-time relative norm approximation on typical inputs for which
the paired sign is exponentially small.

\subsection{Open squares, other physical dimensions and amplitudes}
\begin{remark}[Open squares and other physical dimensions]
\label{rem:otherp}
For an open $L\times L$ square, $m=2N-2\sqrt N$, so the bound becomes
$\E\sqrt s\le e^{-\gamma_D N/2+\sqrt N\log D}$. More generally, for
integer $p>1$, define
\[
 b_p=\max\left\{\frac1{p-1},\sqrt\pi\frac{\Gamma(p-1/2)}{\Gamma(p)}\right\}.
\]
The same proof yields $\E\sqrt s\le (p b_p)^{N/2}D^{-m/2}$, which decays
exponentially on tori whenever $p b_p<D^2$.

For real Gaussian tensors, this first-moment argument breaks down
because off-diagonal Gram entries have divergent reciprocal first
moments. The fractional-moment method of Proposition~\ref{prop:realphase}
does apply---without the phase factor, since the weights are already
real---because every Gram entry has finite moments of order $-t$ for all
$t<1$. For $0<a<1/2$ and $t=a/(1-a)$, it gives
$\E s^a\le(p^ac_t^{1-a})^ND^{-ma}$, where
$c_t=\max_{i,j}\E|E_v(i,j)|^{-t}$, so the average sign is again
exponentially small once $D^{m/N}$ exceeds a constant.

At $p=1$, for complex tensors with site vectors $a_v$, the weights
factor as $w(x,y)=\varphi(x)\overline{\varphi(y)}$ with
$\varphi(x)=\prod_va_v(x|_v)$, so $Z_{\rm abs}=(\sum_x|\varphi(x)|)^2$.
Applying the same arithmetic--geometric mean and H\"older steps to
$\sum_x|\varphi(x)|$, using $\E|a_v(i)|^{-2t}=\Gamma(1-t)$, gives
$\E s^a\le\Gamma(1-t)^{(1-a)N}D^{-ma}$ for $0<a<1/2$. On the torus,
setting $a=1/3$ gives $\E s^{1/3}\le(\pi/D^2)^{N/3}$, so the sign of the
amplitude expansion is also exponentially small for every $D\ge2$.
\end{remark}

\subsection{Termwise sampling}
\begin{proposition}[Optimal variance within independent termwise sampling]
\label{prop:sampling}
Fix an instance and a probability distribution $q$ that is positive on
every nonzero-weight configuration; $q$ may depend on the instance. For
independent samples $\omega_1,\ldots,\omega_M$ drawn from $q$, the
unbiased estimator $\widehat Z=M^{-1}\sum_k w(\omega_k)/q(\omega_k)$
obeys
\begin{equation}
 \frac{\E_{\rm MC}|\widehat Z-Z|^2}{Z^2}
 \ge\frac{s^{-2}-1}{M}.
 \label{eq:mcvariance}
\end{equation}
Equality holds for the ideal distribution $q=|w|/Z_{\rm abs}$.
\end{proposition}
\begin{proof}
A single sample has complex variance
$\sum_\omega|w(\omega)|^2/q(\omega)-Z^2$, whose first term is bounded
below by $(\sum_\omega|w(\omega)|)^2$ by Cauchy--Schwarz. Independence
divides the variance by $M$.
\end{proof}

Because $Z$ is real, $\operatorname{Re}\widehat Z$ is never worse than
$\widehat Z$. Its variance floor is governed by $s_{\mathbb R}\ge s$
(defined via conjugate pairing below), which is not controlled by a
bound on $s$ alone. The coexistence statements of
Section~\ref{sec:coexistence} are therefore formulated in terms of
$s_{\mathbb R}$, covering both estimators.

The same lower bound holds for independent non-identical proposals
$q_k$, for proposals chosen adaptively from earlier samples, and for
weighted averages $\sum_kc_kw(\omega_k)/q_k(\omega_k)$ with
deterministic weights satisfying $\sum_kc_k=1$: each conditional
variance is at least $Z_{\rm abs}^2-Z^2$, the increments are orthogonal,
and $\sum_kc_k^2\ge1/M$.

Achieving relative RMS accuracy $\epsilon_{\rm MC}$ therefore requires
$M\ge\epsilon_{\rm MC}^{-2}(s^{-2}-1)$. Because $q$ may depend on the
instance, an RMS lower bound does not in general imply
constant-probability failure: a proposal concentrated on a few
configurations can have enormous variance while still returning an
accurate estimate with high probability. For the ideal proposal---the
natural benchmark within this estimator class, although sampling from it
is itself a full contraction problem---a constant-probability failure
bound does hold; it is proved below for the conjugate-paired real
weights. Neither result is a mixing-time bound or a lower bound against
all randomized contraction algorithms.

\subsection{Conjugate pairing}
Since $w(y,x)=\overline{w(x,y)}$, conjugate configurations can be paired
at constant overhead so that only the real parts are sampled. Define
\[
 Z_{\rm abs}^{\mathbb R}=\sum_{x,y}|\operatorname{Re}w(x,y)|,
 \qquad s_{\mathbb R}=Z/Z_{\rm abs}^{\mathbb R}.
\]
The absolute sum of conjugate-paired real weights is exactly
$Z_{\rm abs}^{\mathbb R}$, and $s\le s_{\mathbb R}\le1$.
Proposition~\ref{prop:sampling} applies verbatim, with $s_{\mathbb R}$
in place of $s$, to termwise estimators of the real or conjugate-paired
weights.

\begin{proposition}[Exponential sign cancellation after real symmetrization]
\label{prop:realphase}
For $p=2$ and $0\le u<1$, let
\[
 C_u=\frac1{2\pi}\int_0^{2\pi}|\cos\phi|^{-u}\,d\phi
 =\frac{\Gamma((1-u)/2)}{\sqrt\pi\,\Gamma(1-u/2)}<\infty,
\]
so that $C_{1/2}=\Gamma(1/4)/(\sqrt\pi\,\Gamma(3/4))$. On any graph as in
Section~\ref{sec:model} and for every $0<a<1/3$, with $t=a/(1-a)$,
\begin{equation}
 \E s_{\mathbb R}^{a}
 \le C_{2t}^{(1-a)/2}\pi^{aN}D^{-ma};
 \qquad\text{in particular}\qquad
 \E s_{\mathbb R}^{1/5}
 \le C_{1/2}^{2/5}\pi^{N/5}D^{-m/5}.
 \label{eq:realphase}
\end{equation}
Consequently, on the square torus,
$\Prob\{s_{\mathbb R}>e^{-\gamma_DN/2}\}\le C_{2t}^{(1-a)/2}e^{-a\gamma_DN/2}$.
The corollaries of Section~\ref{sec:coexistence} use $a=1/5$, which gives
\[
 \Prob\{s_{\mathbb R}>e^{-\gamma_DN/2}\}
 \le C_{1/2}^{2/5}e^{-\gamma_DN/10};
\]
any $a<1/3$ may be used instead, with tail exponent up to $\gamma_DN/6$.
\end{proposition}
\begin{proof}
Write $w(\omega)=|w(\omega)|e^{i\phi_\omega}$ and set
$\kappa=D^{-2m}\sum_\omega\log|\cos\phi_\omega|$. The
arithmetic--geometric mean inequality gives
\[
 Z_{\rm abs}^{\mathbb R}\ge D^{2m}
 \exp\Big(\sum_v\ell_v+\kappa\Big).
\]
Whenever $x=y$, the weight is real and positive. For any other
configuration, at least one local pair of multi-indices is off-diagonal;
that local Gram entry has a circularly invariant complex distribution
independent of the tensors at other sites, so the phase of the full
weight is uniform. Since $2t<1$, convexity yields
\[
 \E e^{-2t\kappa}\le D^{-2m}\sum_\omega
 \E|\cos\phi_\omega|^{-2t}\le C_{2t}.
\]
Since $\kappa$ and the local magnitudes need not be independent, apply
Cauchy--Schwarz. The $\ell_v$ are independent, and Jensen's inequality
with $2t\le1$ gives $\E e^{-2t\ell_v}\le(\E e^{-\ell_v})^{2t}\le(\pi/2)^{2t}$.
Hence
\begin{align*}
 \E (Z_{\rm abs}^{\mathbb R})^{-t}
 &\le D^{-2mt}
   (\E e^{-2t\sum_v\ell_v})^{1/2}(\E e^{-2t\kappa})^{1/2}\\
 &\le D^{-2mt}(\pi/2)^{tN}C_{2t}^{1/2}.
\end{align*}
H\"older's inequality with exponents $1/a$ and $1/(1-a)$ yields
\[
 \E (Z/Z_{\rm abs}^{\mathbb R})^{a}
 \le (\E Z)^{a}
     (\E(Z_{\rm abs}^{\mathbb R})^{-t})^{1-a},
\]
and substituting $\E Z=2^ND^m$ and $t(1-a)=a$ gives~\eqref{eq:realphase}.
Applying Markov's inequality to $s_{\mathbb R}^a$ with $m=2N$ proves the
probability bound.
\end{proof}

\begin{proposition}[Constant failure probability for the ideal proposal]
\label{prop:idealhp}
Fix an instance with $s_{\mathbb R}\le1/10$, and sample the real weights
from the ideal proposal $q=|\operatorname{Re}w|/Z_{\rm abs}^{\mathbb R}$.
Let $0<\epsilon_{\rm MC}<1$. If
\[
 M<\frac{s_{\mathbb R}^{-2}-1}{2\epsilon_{\rm MC}^2},
\]
then $\Prob_{\rm MC}\{|\widehat Z-Z|>\epsilon_{\rm MC}Z\}\ge1/16$.
\end{proposition}
\begin{proof}
Write $s=s_{\mathbb R}$ and $\epsilon=\epsilon_{\rm MC}$. Each sample
takes the form $Z_{\rm abs}^{\mathbb R}\sigma_k$ for i.i.d.\ signs
$\sigma_k=\pm1$ of mean $s$, so $\widehat Z=Z_{\rm abs}^{\mathbb R}\hat\mu$
with $\hat\mu=M^{-1}\sum_k\sigma_k$, and success corresponds to
$|\hat\mu-s|\le\epsilon s$. Set $y_k=\sigma_k-s$ and
$v=\E y_k^2=1-s^2\ge0.99$.

If $Mv<4$, then $M\le4$. Because $\epsilon<1$, success requires
$\hat\mu\in(0,2s)\subseteq(0,1/5)$. Yet every positive value of
$\hat\mu$ is at least $1/M\ge1/4$, so success is impossible.

If $Mv\ge4$, set $W=(\hat\mu-s)^2$, which has mean $\E W=v/M$. Since
$|y_k|\le2$, we have $\E y_k^4\le4v$, and therefore
\[
 \E W^2=M^{-4}\Big(M\E y^4+3M(M-1)v^2\Big)
 \le M^{-4}(4Mv+3M^2v^2).
\]
Hence $(\E W)^2/\E W^2\ge Mv/(4+3Mv)\ge1/4$. The Paley--Zygmund
inequality gives $\Prob\{W>\E W/2\}\ge(1/2)^2/4=1/16$. The hypothesis
on $M$ is equivalent to $\epsilon^2s^2<v/(2M)=\E W/2$, so this event
implies failure.
\end{proof}

\subsection{Proofs of the coexistence corollaries}
\begin{proof}[Proof of Corollary~\ref{cor:fixedDseparation}]
Take the norm success event of
Proposition~\ref{ext:prop:p}(\ref{ext:item:fulltorus}) in its stated range, at relative accuracy $\epsilon$ and input failure probability $\eta$. For spatial
groups, intersect this event with the single event of
Theorem~\ref{thm:invertiblegrouping} and apply Corollary~\ref{cor:gaugeideal}
to the real paired weights on that input, conditionally on the past at
each sampling step. The two
failure probabilities add to at most $\eta+e^{-c'N}$. For individual
terms, intersecting the algorithm's
success event with the sign event of Proposition~\ref{prop:realphase}
via a union bound requires no independence between the two events. On
this intersection, both $s$ and $s_{\mathbb R}$ are at most
$e^{-\gamma_DN/2}$; applying Proposition~\ref{prop:sampling} pointwise
to the complex weights and to their real parts yields the stated RMS
lower bound, even when the sampler's proposal depends on the instance
(though without implying a general constant-failure-probability lower
bound for arbitrary proposals). For $D\ge3$ and $L\ge3$,
$s_{\mathbb R}\le(\pi/D^2)^{N/2}\le(\pi/9)^{9/2}<1/10$, so
Proposition~\ref{prop:idealhp} applies to the ideal paired proposal.
\end{proof}

\begin{corollary}[Coexistence at logarithmic bond dimension; proved]
\label{cor:polylogsep}
Under the hypotheses of Theorem~\ref{ld:thm:polylog} with $D\ge2$ and $(L,D)\ne(4,2)$,
there is a single input event of probability at least
$1-\eta-C_{1/2}^{2/5}(\pi/D^2)^{N/10}$ on which the cluster-expansion
algorithm succeeds simultaneously for all $\epsilon\in(0,1)$ while
$s_{\mathbb R}\le(\pi/D^2)^{N/2}$. On this event, termwise sampling obeys
Propositions~\ref{prop:sampling} and~\ref{prop:idealhp} with
$s_{\mathbb R}^{-2}\ge(D^2/\pi)^N$.
\end{corollary}

\begin{proof}[Proof of Corollary~\ref{cor:polylogsep}]
Intersect the sign event of Proposition~\ref{prop:realphase} with the
event $\mathcal G$ of Theorem~\ref{ld:thm:polylog}, and apply
Proposition~\ref{prop:sampling} on the intersection.
Proposition~\ref{prop:idealhp} also applies whenever
$e^{-\gamma_DN/2}=(\pi/D^2)^{N/2}\le1/10$ (which ensures
$s_{\mathbb R}\le1/10$ on the sign event); this holds for $D\ge3$---in
particular under~\eqref{ld:eq:threshold}---and for $D=2$ once $L\ge5$.
\end{proof}

\begin{corollary}[Coexistence on an explicit common input family; proved]
\label{cor:explicitseparation}
Let $L\ge6$, $N=L^2$, $p=2$, and $D=6L$.
For every $0<\epsilon\le1/2$, a deterministic algorithm achieves relative norm
error $\epsilon$ in $\operatorname{poly}(N,\epsilon^{-1})$ arithmetic
operations with probability at least $1-N^{-1/2}$ over the inputs. For each
such $\epsilon$, on an $\epsilon$-dependent set of inputs of probability at
least
\begin{equation}
 1-N^{-1/2}
 -C_{1/2}^{2/5}\left(\frac\pi{36N}\right)^{N/10},
 \label{eq:explicitcommonprob}
\end{equation}
that norm guarantee holds alongside $s_{\mathbb R}\le(\pi/(36N))^{N/2}$.
On those inputs, independent unbiased termwise sampling (including
conjugate-paired sampling under any proposal) requires
\[
 M\ge\epsilon_{\rm MC}^{-2}
 \left[\left(\frac{36N}{\pi}\right)^N-1\right]
\]
samples to attain relative RMS error $\epsilon_{\rm MC}$; under the ideal
conjugate-paired proposal with $0<\epsilon_{\rm MC}<1$, drawing fewer than
half this many samples fails with probability at least $1/16$.
\end{corollary}

\begin{proof}[Proof of Corollary~\ref{cor:explicitseparation}]
Apply Theorem~\ref{ld:thm:perimeterpoly} with $\eta=N^{-1/2}$,
$\delta=1/8$, and $\beta=1$; for $L\ge6$, the bond dimension satisfies
$D_0N^{1/8}=864^{1/4}\sqrt N\le6\sqrt N=D\le N$. The remaining
statements follow from Propositions~\ref{prop:realphase},
\ref{prop:sampling} and~\ref{prop:idealhp} together with a union bound.
\end{proof}

The accuracy events in Corollaries~\ref{cor:fixedDseparation}
and~\ref{cor:explicitseparation} depend on the target tolerance $\epsilon$,
whereas that of Corollary~\ref{cor:polylogsep} is uniform in $\epsilon$; for
Corollary~\ref{cor:fixedDseparation}, Remark~\ref{fd:rem:allepsilon}
constructs a single event valid for all $\epsilon$ at the cost of doubling
the exponent in $1/\epsilon$. In Corollary~\ref{cor:explicitseparation},
outputting the deterministic mean $\E Z$ already meets the accuracy guarantee
when $\epsilon\ge N^{-1/4}$ (Proposition~\ref{ld:prop:trivial}), so the
nontrivial algorithmic regime is $\epsilon<N^{-1/4}$, and the failure
probability $N^{-1/2}$ is only inverse-polynomial. As noted in
Remark~\ref{rem:mps}, the sampling lower bounds in all three corollaries are
specific to the chosen virtual-index expansion.

\subsection{Exact contraction inside adaptively chosen spatial blocks}
\label{app:adaptivegrouping}

\begin{theorem}[Adaptive spatial grouping]
\label{thm:adaptivegrouping}
Fix integers $p\ge1$, $D\ge2$, $B\ge1$ and the virtual basis. Let
$\mathfrak P_B$ consist of all site partitions for which each connected
component of every block has at most $B$ sites. On the square torus with
independent standard complex Gaussian tensors, there are $c,c'>0$ and
$L_0$, depending only on $p,D,B$, such that for $L\ge L_0$ and $N=L^2$,
\[
 \Prob_A\!\left\{\sup_{\mathcal P\in\mathfrak P_B}
                   s_{\mathcal P,\mathbb R}>e^{-cN}\right\}\le e^{-c'N}.
\]
\end{theorem}

Fix the virtual basis and a partition $\mathcal P$ of the sites.
For each assignment $(x,y)$ of ket and bra indices to the bonds between
blocks, contract every bond inside each block and trace its physical legs.
Denote the resulting weight by $W_{\mathcal P}(x,y)$. Exchanging $x$ and
$y$ conjugates the weight. Pairing the two assignments therefore gives
the real absolute sum and sign
\[
 Z_{\mathcal P,\mathbb R}=\sum_{x,y}|\operatorname{Re}W_{\mathcal P}(x,y)|,
 \qquad s_{\mathcal P,\mathbb R}=Z/Z_{\mathcal P,\mathbb R}.
\]
Each diagonal assignment occurs once in this expression. For $x\ne y$,
the two summands add to $|2\operatorname{Re}W_{\mathcal P}(x,y)|$.
The Gaussian inputs have $Z>0$ almost surely, since a physical amplitude
is a polynomial that is nonzero on the all-ones input.

\begin{proof}[Proof of Theorem~\ref{thm:adaptivegrouping}]
Splitting each block into its connected components leaves its crossing
bonds unchanged. At fixed crossing indices its Gram entry factors over
the components, since their physical and internal indices are disjoint.
Thus every $W_{\mathcal P}(x,y)$ is preserved. We work with connected
blocks of at most $B$ sites.

Orient the lattice bonds east and north, and set
$z_a=\exp(2\pi i a/(D+1))$, $0\le a<D$. In a reference site tensor
each outgoing leg of index $a$ supplies $z_a$, each incoming leg supplies
$1$, and their product is the entry for every physical index. Both
$|\sum_a z_a|$ and $|\sum_a z_a^2|$ equal $1$, by summing the respective
geometric series over all $D+1$ indices and omitting its last term.
Set
\[
 H=3B+1,\qquad m=\lfloor L/H\rfloor^2,\qquad
 u=(256BD^{8B})^{-1}.
\]
Tile part of the torus by $m$ disjoint $H\times H$ boxes. Call a box good
when each of its $pD^4H^2$ entries is within distance $u$ of its reference
value. Each such disk has Gaussian mass at least $u^2e^{-(1+u)^2}$.
Hence the probability of a good box is at least
$\pi_B=(u^2e^{-(1+u)^2})^{pD^4H^2}$. If $g$ is the number of good
boxes, independence and the Chernoff bound give
\[
 \Prob_A\{g<\pi_Bm/2\}\le e^{-\pi_Bm/8}.
\]

Fix the tensors and any admissible partition. In each good box take a
horizontal path of $B+1$ vertices, in row $B+1$ from column $B+1$ to
$2B+1$, with coordinates starting at $1$. This path contains a bond $e$
between distinct blocks. Each endpoint is at least $B$ steps from the
exterior, so the two connected blocks touching $e$ lie inside the box.
In particular the block pairs chosen in distinct boxes are disjoint.

Fix all crossing indices except the ket and bra indices $a,b$ on $e$.
Let $U_{ab}$ be the product of the Gram entries of its two blocks.
Write $n\le2B$ for their total number of sites and $h\le2n$ for their
total number of internal bonds. For the reference tensors each internal
bond sums to $|\sum_a z_a|^2=1$ in the double layer. Thus the reference
value is $U^0_{ab}=p^n e^{i\phi}z_a\bar z_b$, with $\phi$ independent
of $a,b$. The contraction has $p^nD^{2h}$ summands, each a product of
$2n$ entries or their conjugates. Expanding each product about its
unit-modulus reference factors gives, uniformly in the fixed indices,
\[
 |U_{ab}-U^0_{ab}|
 \le p^n D^{2h}\big[(1+u)^{2n}-1\big]\le \delta p^n,
 \qquad \delta=1/32.
\]
Indeed, $D^{2h}\le D^{8B}$ and $e^{4Bu}-1\le8Bu$. Consequently
\[
 \frac{|\sum_{a,b} U_{ab}|}{\sum_{a,b}|U_{ab}|}
 \le\frac{D^{-2}+\delta}{1-\delta}\le\frac9{31}<\frac12 .
\]
To control the real absolute sum, use $|\cos t|\ge\cos^2t$.
For every angle $\theta$, the average of
$|\operatorname{Re}(e^{i\theta}z_a\bar z_b)|$ over $a,b$ is at least
$(1-|\sum_a z_a^2|^2/D^2)/2\ge3/8$. The perturbation estimate then gives,
for every complex $\lambda$,
\[
 \sum_{a,b}|\operatorname{Re}(\lambda U_{ab})|
 \ge \frac{3/8-\delta}{1+\delta}\,|\lambda|\sum_{a,b}|U_{ab}|
 \ge \tfrac14|\lambda|\sum_{a,b}|U_{ab}|.
\]

With all other indices fixed, the sums on the $g$ selected bonds factor,
because their block pairs are disjoint. The first inequality on the bond
sums and the triangle inequality on the remaining indices yield
$Z\le2^{-g}\sum_{x,y}|W_{\mathcal P}(x,y)|$. For $g\ge1$, apply the real
inequality on just one selected bond, taking $\lambda$ to be the product
of all other block entries. Summing over the fixed indices gives
$Z_{\mathcal P,\mathbb R}\ge\frac14\sum_{x,y}|W_{\mathcal P}(x,y)|$.
Thus $s_{\mathcal P,\mathbb R}\le4\,2^{-g}$, also true for $g=0$ since
$s_{\mathcal P,\mathbb R}\le1$. The good boxes depend only on the input,
so the bound holds for all admissible partitions on the same event.
Using $m\ge N/(4H^2)$ for $L\ge2H$ proves the theorem, for example with
$c=\pi_B\log(2)/(16H^2)$ and $c'=\pi_B/(32H^2)$ once $cN\ge\log4$.
\end{proof}
\subsection{A sign witness for arbitrary virtual unitaries}
\label{app:gaugegrouping}
\begin{theorem}[Input-dependent virtual bases and spatial groups]
\label{thm:gaugegrouping}
Fix $p,D\ge2$ and a positive integer $B$. On the zero-mean i.i.d.\ complex
Gaussian square torus, let $\mathcal U=(U_e)_{e\in E}$ be a choice of
unitary basis on every virtual bond, with conjugate changes at its two
ends. Write $s_{\mathcal P,\mathcal U,\mathbb R}$ for the
conjugate-paired sign after contracting the blocks of $\mathcal P$ in
these bases. There are $c,c'>0$ such that for all sufficiently large $L$,
\[
 \Prob_A\!\left\{\sup_{\mathcal U,\,\mathcal P\in\mathfrak P_B}
 s_{\mathcal P,\mathcal U,\mathbb R}>e^{-cN}\right\}\le e^{-c'N}.
\]
For integer $B=B(N)=o(\log N/\log\log N)$, there is a deterministic
$g_N=N^{1-o(1)}$ such that the same supremum is at most $2^{-g_N}$
with probability at least $1-e^{-g_N/4}$.
\end{theorem}

The proof below uses two virtual paths
between endpoints that no allowed connected block can contain together.
A two-qubit singlet at one end has zero amplitude against either of two
symmetric product vectors at the other end. Measuring one bond on each
path in any two local bases gives a positive weight. This gap survives
perturbations of the Gaussian tensors simultaneously for every exterior
boundary state and every choice of virtual bases.

\begin{corollary}[Success probability of grouped importance sampling]
\label{cor:gaugeideal}
Fix the input, grouping and bases and let
$0<s=s_{\mathcal P,\mathcal U,\mathbb R}\le1/2$. For $0<\epsilon<1$,
the mean of $M$ independent samples from the minimum-variance
paired proposal has zero probability of relative error at most
$\epsilon$ if $(1+\epsilon)Ms<1$. For $0<\delta<2$ and
$M\le s^{-2+\delta}$ its success probability is at most
\[
 3\sqrt{s}+2s^{\delta/2}.
\]
In particular, on the fixed-$B$ event of Theorem~\ref{thm:gaugegrouping},
the success probability is exponentially small in $N$ whenever
$M\le\exp((2-\delta)cN)$.
For arbitrary full-support importance proposals, even when the
partition, bases and proposal at each step use the input and earlier
samples, the unbiased sample mean on the same event has conditional
relative mean-square error at least $(e^{2cN}-1)/M$.
\end{corollary}

\paragraph{Recording crossing bonds in a rectangle.}
For a bond gauge $G$, record $j$ in an extra physical register when
inserting $P_j=G|j\rangle\langle j|G^{-1}$ on a crossing bond.
These idempotents sum to identity. Unrecorded internal gauge pairs
cancel. A change of coordinates on open legs acts by the same
congruence on both boundary Gram matrices, preserving their order.
Tracing the registers equates the ket and bra indices on the recorded
bonds, so the squared norm of the enlarged physical state
$Z_{\rm rec}$ sums a conjugation-closed subset of the grouped terms.
Hence $Z_{\rm rec}\le\sum_{x,y}|\operatorname{Re}W_{\mathcal P,G}(x,y)|$.

Both constructions use an $h\times w$ rectangle with fixed height,
$w=B+O_{p,D}(1)$, and a central set of virtual wires. For $p\ge2$ set
$s=\lceil\log_p D\rceil$. Route every boundary leg straight inward
through $2s$ sites, on disjoint strips for opposite sides. At even
checkerboard sites of vertical routes and odd sites of horizontal routes
store the incoming label $a$ as physical digit $a\bmod p$ and pass
$\lfloor a/p\rfloor$ onward. Otherwise copy the label. At crossings,
including corners, the other wire copies its index independently.
After $s$ digits the residual label is zero. With unused legs fixed to
zero, the reference rectangle map is $E\otimes|\xi\rangle$, with $E$
an isometry into disjoint digit registers and $|\xi\rangle$ the output
of the central wires.

Sweep columns from left to right, keeping the top and bottom boundary
legs as inputs. For reference tensors of entry modulus at most one,
let $K\ge1$ bound the column norms and $Ku$ their changes when entries
move by at most $u\le1$. The two constructions below have at most $e$
exceptional columns. In every other column the horizontal wires copy
their inputs, possibly with a contraction on a crossing bond, unused
legs are fixed to zero, and the top and bottom legs are stored
isometrically. Its reference norm is thus at most one. Telescoping the
$w$ columns and closing the right boundary with a Bell functional of
norm $D^{h/2}$ bounds the change in the whole map by
\[
 D^{h/2} wKu(2K)^e(1+Ku)^w .
\]

Suppose a good rectangle (all entries within $u=c_{p,D}/w\le1$)
has coherent boundary Gram matrix dominated by half its recorded Gram
matrix for every allowed choice of crossings and gauges. Closing the
exterior is a positive linear functional, also with registers already
installed elsewhere. Applying the comparison on $g$ disjoint good
rectangles gives $Z\le2^{-g}Z_{\rm rec}$ simultaneously for every
input-dependent gauge and partition. Pack
$m=\lfloor L/h\rfloor\lfloor L/w\rfloor$ rectangles. Each entry disk
has Gaussian mass at least $u^2e^{-4}\ge u^2/100$, so the Chernoff bound for the independent rectangles gives
\[
 \pi_w=(u^2/100)^{pD^4hw},\qquad
 \Prob\{g<\pi_w m/2\}\le e^{-\pi_w m/8}.
\]
At fixed $B$, $\pi_wm$ is of order $N$. For
$B=o(\log N/\log\log N)$, $-\log\pi_w=O_{p,D}(w\log(w+1))$
and $m$ is of order $N/w$, giving $g_N=\pi_wm/2=N^{1-o(1)}$.

\begin{proof}[Proof of Theorem~\ref{thm:gaugegrouping}]
\emph{Two dephased qubit paths.}
Use the first two levels of each virtual leg and let
$|+\rangle=(|0\rangle+|1\rangle)/\sqrt2$. At one endpoint use
the physical rows $|00\rangle,|++\rangle$ on the two paths; at the
other endpoint use the normalized singlet $|\psi^-\rangle$ in one
physical row. All other physical rows at these endpoints are zero.
Identity wires along the paths give zero contraction because both
row vectors are orthogonal to the singlet. Dephasing one bond on
each path gives scalar squared norm at least
\begin{equation}
 \alpha_D=1/(32D^2)
 \label{gauge:eq:gap}
\end{equation}
in all bases of $\mathbb C^D$, independently for the two paths.

Indeed, compress each basis projector to the qubit subspace. The
nonzero compressions on the two paths are respectively
$c_i|u_i\rangle\langle u_i|$ and $d_j|v_j\rangle\langle v_j|$.
Each family sums to the qubit identity. In particular $\sum c_i=\sum
d_j=2$ and their Bloch vectors $n_i,m_j$ have mean zero under the
probabilities $c_i/2,d_j/2$. Complex conjugation of a wire basis
only changes the corresponding choice of frame. Write
\[
 h_{ij}=|\langle u_i v_j|\psi^-\rangle|^2
 \bigl(|\langle u_i v_j|00\rangle|^2+
       |\langle u_i v_j|++\rangle|^2\bigr).
\]
The dephased squared norm is $\sum_{ij}c_i^2 d_j^2 h_{ij}$.
Let $C=\E[n_i n_i^{\mathsf T}]$, $C'=\E[m_jm_j^{\mathsf T}]$
under the respective frame probabilities. Using the singlet
probability $(1-n_i\cdot m_j)/4$ and the local probabilities
$(1+n_{ia})/2$, $(1+m_{ja})/2$ for the $a=z,x$ states gives
\[
 \sum_{ij}c_i d_j h_{ij}=
 \tfrac14\left(2-\sum_{a=x,z}\sum_{b=x,y,z}C_{ab}C'_{ab}\right)
 \ge \tfrac14 .
\]
Both covariance matrices are positive with trace one, so their
Frobenius norms are at most one. Since there are at most $D^2$ terms
and $h_{ij}\le2$, Cauchy--Schwarz proves~\eqref{gauge:eq:gap}.

Take $h=4s+4$, $w=4s+B+4$, with endpoints $(2s+2,2s+2)$ and
$(2s+2+B,2s+2)$ in column-row coordinates starting at one. Use the
straight horizontal path and the detour one row above it. Each has at
least $B+1$ sites and hence a crossing in every admissible partition.
Both avoid the boundary strips. The coherent reference map is zero, and
recording one bond on each path gives least singular value at least
$\sqrt{\alpha_D}$ by the boundary isometry and~\eqref{gauge:eq:gap}.

Here $e=4s+2$ counts the side strips and the two endpoint columns.
A horizontal bond recording is an isometry between columns. For a
vertical recording, fixing a register label inserts a projector with
entries of modulus at most one. Each column entry has at most
$D^{h+1}$ summands ($h-1$ vertical bonds with at most two split);
each product changes by at most $h2^{h-1}u$. The square root of the
input and output dimensions' product is at most $p^hD^{h+2}$,
including the registers. Thus $K=h2^hp^hD^{4h+8}$ suffices in the
column estimate. Set $J=D^h(2K)^{4s+4}$ and $u=1/(64DJw)$.
Since $(1+Ku)^w\le e^{wKu}\le2$, the perturbation of either map is at
most $Jwu=1/(64D)$. The coherent norm is then at most $1/(64D)$ and
the recorded least singular value at least $\sqrt{\alpha_D}-1/(64D)$.
Their squares give the required factor of two in the rectangle comparison.
\end{proof}

\begin{proof}[Proof of Corollary~\ref{cor:gaugeideal}]
Write $T_M$ for the sum of the $M$ sampled signs under the ideal
proposal. Each sign takes values $\pm1$ with mean $s$. Success requires
$T_M\in[(1-\epsilon)Ms,(1+\epsilon)Ms]$. This interval lies strictly
between zero and one when $(1+\epsilon)Ms<1$. Otherwise, the spacing
of two in the support allows at most $1+\epsilon Ms$ values.
Fourier inversion bounds each point mass of $T_M$ by
\[
 \frac2\pi\int_0^{\pi/2}
     \big(1-(1-s^2)\sin^2t\big)^{M/2}\,dt
 \le\sqrt{\frac{\pi}{2M(1-s^2)}}<\frac2{\sqrt M}.
\]
Here $\sin t\ge2t/\pi$ on this interval and the Gaussian integral
can be extended to infinity. Multiplying by the number of admissible
values gives $2/\sqrt M+2\epsilon s\sqrt M$. In the case of nonempty
success support the first term is at most $2\sqrt{(1+\epsilon)s}$,
and $M\le s^{-2+\delta}$ bounds the second by $2s^{\delta/2}$.

For an adaptively chosen representation and proposal, the conditional
mean of each importance sample given the past is $Z$. Its conditional
variance is at least $Z^2(e^{2cN}-1)$ by Proposition~\ref{prop:sampling}
and the simultaneous sign bound. Orthogonality of the centered samples
gives the claimed variance after dividing their sum by $M$.
\end{proof}
\subsection{Three virtual paths and arbitrary invertible gauges}
\label{app:invertiblegrouping}
\begin{proof}[Proof of Theorem~\ref{thm:invertiblegrouping}]
\emph{Two complementary tests on three wires.}
Put $M=D^3$ and $d_0=\lfloor D/2\rfloor D^2$. There exists a subspace
$S\subset(\mathbb C^D)^{\otimes3}$ of dimension $d_0$ and a
number $\gamma>0$ such that every unit product vector $u$ obeys
\[
 \|\Pi_S u\|,\ \|\Pi_{S^\perp}u\|\ \ge\gamma .
\]
Indeed the product rays form a compact complex manifold of dimension
$3(D-1)$. In the Grassmannian of $d_0$-planes, the planes containing
one fixed ray form a Grassmannian of dimension
$(d_0-1)(M-d_0)$. The incidence space of a product ray and a plane
containing it is a smooth bundle over the product rays with those
fibers. Its dimension is strictly smaller than $d_0(M-d_0)$, since
$M-d_0>3(D-1)$. Its image therefore has measure zero, as follows
by covering the compact smooth incidence space with coordinate
charts and projecting. The same argument applies to $S^\perp$
since $d_0>3(D-1)$ (including $D=2$, where $4>3$).
Choose a plane outside both exceptional sets and use compactness of
the product rays to obtain $\gamma$.

Write $S=U^* S_0$ for the coordinate subspace $S_0$ selected by
the first wire taking a value below $\lfloor D/2\rfloor$. Use
the two endpoint maps $A=\Pi_{S_0}U$, $B=U^*\Pi_{S_0^\perp}$.
Their free coordinate indices are stored in physical output
registers (use the transposed tensor entries for the map coming
from the other end). The coherent endpoint matrix $AB$ vanishes.
If a rank-one matrix of operator norm one is inserted on each of
three identity wires, their tensor product is $|u\rangle\langle v|$
for unit product vectors $u,v$. The recorded output is the
vectorization of $A|u\rangle\langle v|B$, of norm
$\|\Pi_S u\|\,\|\Pi_{S^\perp}v\|\ge\gamma^2$.
This comparison is uniform in six independent directions, including
the limits of ill-conditioned gauges.

\emph{Square-lattice realization.} For fixed $D$, a unitary on three
qudits has a finite decomposition into one- and two-qudit gates
\cite{sm:brylinskiuniversality}. Swaps make every two-qudit gate act on
neighboring wires. A finite rectangular square grid realizes this circuit
at virtual dimension $D$, with physical output zero at each gate.
For a two-wire gate bring the two inputs to the west and south
legs of one vertex and route its north and east legs back to the
two output tracks. The input and output detours occupy separate
squares on opposite sides of the vertex; the third track passes
outside them. All other wire vertices copy the incoming index
to the outgoing leg, and all unused legs are fixed to zero.
Spacing the gates and tracks by vacant rows and columns costs a
finite amount depending only on $D$. The coordinate test is
a one-wire diagonal filter. Each free output qudit is encoded
isometrically in $\lceil\log_p D\rceil$ physical digits on a
separate short path by the digit encoding of Section~\ref{app:gaugegrouping}.
All reference entries have modulus at most one.

Join the two gadgets by three straight horizontal identity wires outside
the boundary strips, each with at least $B+1$ consecutive sites and hence
a crossing in every admissible partition. The height and the number $e$
of gadget and side-strip columns depend only on $p,D$, and
$w=B+O_{p,D}(1)$. Tensoring the endpoint output with the boundary
isometry gives coherent map zero and least singular value at least
$\gamma^2$ for one normalized rank-one insertion on each wire.

Apply the column estimate of Section~\ref{app:gaugegrouping} before
restoring the norms of the idempotents. The three normalized insertions
are contractions between columns. Each column has fixed dimension and
height, so multilinearity gives a common $K=K_{p,D}$ for the coherent
map and every normalized tuple. With $u=c_{p,D}/w$, choose $c_{p,D}>0$
so that $D^{h/2}Kc_{p,D}(2K)^e e^{Kc_{p,D}}\le\gamma^2/4$ and $u\le1$.
The coherent norm is then at most $\gamma^2/4$, while each normalized
tuple has least singular value at least $3\gamma^2/4$. Restoring
$P_j=G|j\rangle\langle j|G^{-1}$ multiplies this last map by a product
of three norms at least one, since each $P_j$ has eigenvalue one.
Summing its Gram matrix over the recorded labels gives at least twice
the coherent Gram matrix in the original boundary coordinates.
The rectangle comparison and probability estimate of
Section~\ref{app:gaugegrouping} give both sign bounds. The conditional
sampling argument of Corollary~\ref{cor:gaugeideal} applies on this event.
\end{proof}
\subsection{The success probability with unrestricted proposal construction}
\label{app:pairedproposalboundary}
\begin{proposition}[A concentrated full-support proposal on Gaussian inputs]
\label{prop:pairedproposalboundary}
Use the standard virtual basis and singleton blocks on the zero-mean
Gaussian square torus with $L\ge3$ and integers $p,D\ge2$. Put
$u_N=(35/36)^N$. Except on an input event of probability at most
$(20/21)^N+\tfrac32(24/25)^N$, every real conjugate-paired weight
$t_i$ satisfies $|t_i|\le2u_NZ$. Given any positive pilot value $z_*$
with $|z_*/Z-1|\le a\le1/2$, one can choose a full-support proposal
such that the unbiased estimate from a single importance sample has
relative error at most
\[
 \frac{a+3u_N}{1-u_N}
\]
with probability at least $1-u_N$ for all sufficiently large $N$.
The construction allows enumeration of the signed weights. With the
exact value of $Z$ a full-support proposal returns $Z$ exactly with one
sample with probability at least $1-2u_N$. A relative approximation
from the norm algorithm suffices for the pilot guarantee on its own
success event.
\end{proposition}
\begin{proof}
Let $J_v$ be the largest squared norm of a physical column of the
tensor at site $v$. The local Gram entries have modulus at most $J_v$,
so $|t_i|\le2\prod_v J_v$. We claim that $\E J_v/(pD^2)\le2/3$.
The normalized $J_v/p$ is the maximum coordinate of the average
of $p$ independent exponential vectors in dimension $D^4$.
Writing their average as the average of its leave-one-out means,
convexity of the maximum shows its expectation decreases with $p$.
Take $p=2$. If $D=2$, integrating the maximum of $16$ independent
Gamma$(2,1)$ variables gives
\[
 \E J_v=\sum_{j=1}^{16}(-1)^{j+1}\binom{16}{j}
             \sum_{l=0}^j\binom jl\,l!/j^{l+1}<16/3 .
\]
This uses the one-column survival function $(1+x)e^{-x}$.
If $D\ge3$, Jensen's inequality and $\E e^{G/2}=4$ for
$G\sim\mathrm{Gamma}(2,1)$ give
$\E J_v/(2D^2)\le\log(4D^4)/D^2$. The latter decreases for $D\ge3$
and is less than $2/3$ there, since $324<e^6$.
Independence and Markov's inequality bound
$\Prob\{\prod_v J_v>(7pD^2/10)^N\}$ by $(20/21)^N$.

Now reveal the Gaussian tensors in postorder along a spanning tree.
Except at the root the still-inactive parent supplies a maximally
mixed leg. For the standard normalized insertion ratio the conditional
first inverse moment is at most $pD/(pD-1)\le4/3$, by
Lemma~\ref{fd:lem:bfs} and its general-$p$ form in
Section~\ref{app:ext}. The root costs at most $p/(p-1)\le2$.
Their product is $F(V)=Z/(pD^2)^N$, so iterated expectation gives
$\E F(V)^{-1}\le2(4/3)^{N-1}$. Markov's inequality bounds
$\Prob\{F(V)<(18/25)^N\}$ by $\tfrac32(24/25)^N$.
Intersection of the two good events gives the stated maximum term bound.

Order all positive terms, and take the longest initial segment whose sum
$S$ is at most $z_*$. Their total is at least $Z$. If every positive term
was taken, $Z\le S\le z_*$. Otherwise $z_*-2u_NZ<S\le z_*$.
In either case $|S/Z-1|\le a+2u_N$ and $S>0$ for large $N$.
Allocate proposal mass $1-u_N$ to this segment in proportion to its terms,
and spread the remaining mass positively over its complement. On the
segment the returned weight is exactly $S/(1-u_N)$. If the complement
is empty, normalize the positive terms directly and return $Z$.
Full support gives exact unbiasedness on every input where this proposal
is used. An arbitrary full-support fallback handles an empty initial
segment. The bound for the single-sample error follows.

With the exact value of $Z$, take the positive terms strictly before
the first cumulative sum reaching or exceeding $Z$. Their sum $S$
satisfies $S<Z\le S+2u_N Z$. Set $q_i=t_i/Z$ on this prefix and
distribute the strictly positive residual mass over the complement.
The estimator then returns $Z$ when the sample comes from the prefix, an event
of probability $S/Z\ge1-2u_N$.
\end{proof}

The distinction between RMS and success probability occurs on these
Gaussian inputs themselves. In the standard basis, with exponentially
high input probability, each paired summand has magnitude at most
$2(35/36)^N Z$. Given a relative pilot estimate of $Z$, a proposal with
unrestricted preprocessing can enumerate positive terms up to that
estimate and return an accurate unbiased estimate from one sample with
high probability. Rare samples carry the large variance. With $Z$ itself as
the pilot, one sample can return it exactly with probability at least
$1-2(35/36)^N$ (Proposition~\ref{prop:pairedproposalboundary}).

\section{Amplitudes: proofs}
\label{app:amp}
This section gives the amplitude results of Section~\ref{sec:amplitudes} in detail, including the comparison with finitely many traced physical legs. It covers
Propositions~\ref{prop:pure} and~\ref{prop:nolipschitz}, the replica
identity and Proposition~\ref{prop:replicaorder}, the four-copy identity,
Theorem~\ref{qn:thm:quenched}, Corollary~\ref{qn:cor:dichotomy},
Proposition~\ref{qn:prop:barrier}, and Corollary~\ref{qn:cor:unitvec}.
Section~\ref{app:unitvec} proves the unit-vector estimate used in that
corollary (Proposition~\ref{qn:prop:unitvec}). The final subsection discusses what finite-cylinder data imply for contraction algorithms.

\subsection{Pure cavities and the probe}
\label{sec:pure}

\begin{proposition}[Purity of full two-hole amplitude cavities; proved]
\label{prop:pure}
Let $p=1$, let $v,w\in V$ be non-adjacent, and set $U=V\setminus\{v,w\}$. Then
$\hat\rho_{vw}[U]=\overline{|\psi_{vw}\rangle\langle\psi_{vw}|}$ for the unit
vector $\psi_{vw}=\Phi_U/\norm{\Phi_U}\in\Hs_v\otimes\Hs_w$. Writing
$P=\Tr\hat\rho_v^2$ for the purity of its single-hole marginal,
\[
 \begin{gathered}
  2(1-P)\le\norm{\Delta_U(v,w)}_1\le2\sqrt{2(1-P)}, \\
  \norm{\Delta_U(v,w)}_2\ge1-P .
 \end{gathered}
\]
In particular, $\Delta_U(v,w)=0$ if and only if $\psi_{vw}$ factors across
$v\,|\,w$.
\end{proposition}
\begin{proof}[Proof of Proposition~\ref{prop:pure}]
Here $U\cup H=V$ and $v,w$ are not adjacent, so no virtual leg leaves
$U\cup H$ and no bond joins the holes. The physical legs of $U$ have
dimension one, so the trace over $E_U$ is trivial, $c=\bar p_U=1$, and
Lemma~\ref{lem:purification} gives the first claim.
Write the cavity vector $\phi=\overline{\psi_{vw}}$ in Schmidt form
as $\phi=\sum_k\sqrt{\lambda_k}|k\rangle|k'\rangle$. Then
$\langle\phi|\hat\rho_v\otimes\hat\rho_w|\phi\rangle=\sum_k\lambda_k^3=:t$.
Testing with the projector onto $\phi$ gives $\frac12\norm{\Delta}_1\ge1-t$, and
since that projector has Hilbert--Schmidt norm one, $\norm{\Delta}_2\ge1-t$
as well. The Fuchs--van de Graaf inequality for a pure state~\cite{sm:fuchs}
gives $\frac12\norm{\Delta}_1\le\sqrt{1-t}$. Finally,
$\lambda_k^3\le\lambda_k^2$ yields $t\le P$, while the Cauchy--Schwarz
inequality $(\sum\lambda_k^2)^2\le\sum\lambda_k\sum\lambda_k^3$ yields
$t\ge P^2$. Hence $1-P\le1-t\le1-P^2\le2(1-P)$.
\end{proof}

\subsection{The Gaussian log-probe with a single physical row}
\label{sec:nolip}

\begin{proposition}[No linear log-probe bound at $p=1$; proved]
\label{prop:nolipschitz}
Let $p=1$ and $n\ge2$ in Lemma~\ref{lem:probe}, and take
$\rho=|0\rangle\langle0|$ and
$\sigma_t=(1-t)|0\rangle\langle0|+t|1\rangle\langle1|$ with $0<t\le1/4$.
Then $\norm{\rho-\sigma_t}_1=2t$, whereas
\[
 \begin{aligned}
  &\E\bigl|\log\Tr(\rho M)-\log\Tr(\sigma_tM)\bigr| \\
  &\quad\ge\log(1-t)+\frac t{1-2t}\log\frac{1-t}t \\
  &\quad\ge t\log\frac1t-2t .
 \end{aligned}
\]
\end{proposition}

\begin{proof}[Proof of Proposition~\ref{prop:nolipschitz}]
Write $\Tr(\rho M)=E_0$ and $\Tr(\sigma_tM)=(1-t)E_0+tE_1$, where
$E_0,E_1$ are independent $\mathrm{Exp}(1)$ random variables. The
absolute value of the difference is at least $\log(1-t+tY)$, where
$Y=E_1/E_0$ satisfies $\Prob(Y>y)=(1+y)^{-1}$. Writing
$1-t+tY=(1-t)(1+t'Y)$ with $t'=t/(1-t)$, we observe that for $0<u<1$,
\[
 \E\log(1+uY)=\int_0^\infty\Prob\bigl(Y>(e^z-1)/u\bigr)\,dz
 =\int_0^\infty\frac{u\,dz}{e^z-(1-u)}=\frac u{1-u}\log\frac1u .
\]
Setting $u=t'$ gives the first inequality. For the second, use
$\log(1-t)\ge-\frac43t$ and
$\frac t{1-2t}\log\frac{1-t}t\ge t\log\frac1t-\frac13t$, both valid for
$t\le1/4$.
\end{proof}

\subsection{Replica order}
\begin{lemma}[Replica identity; proved]
\label{lem:replicaidentity}
With $X$ and $Y$ as in Section~\ref{sec:replicaorder}, on any finite
graph $(V,E)$ without self-loops (multiple bonds allowed),
\[
 \E X=D^{2|E|}Z_{s,e},\qquad \E Y=D^{2|E|}Z_{e,e},\qquad
 Z_{\tau,\tau'}=\sum_{\substack{\sigma\in\{e,s\}^V\\\sigma_v=\tau,\ \sigma_w=\tau'}}
 \ \prod_{xy\in E}D^{-\mathbf 1[\sigma_x\ne\sigma_y]} .
\]
This is the zero-field Ising model at coupling $K=\tfrac12\ln D$ with
fixed spins at the two holes. Hence $\E X/\E Y=(1-m)/(1+m)$, where
$m=\langle\sigma_v\sigma_w\rangle$ is the two-point function of the same
Ising model without fixed spins (the periodic model on the torus).
\end{lemma}

\begin{proof}
The quantity
$X=\sum\Phi(a,b)\overline{\Phi(a',b)}\Phi(a',b')\overline{\Phi(a,b')}$
contains two copies of $\Phi$ and two of $\overline\Phi$. The $w$-indices
join each ket copy to its own bra copy (pairing $e$), and the $v$-indices
join them crosswise (pairing $s$); in $Y$, both holes carry $e$. Wick's
theorem at each site gives
$\E[a(i)\overline{a(i')}a(k)\overline{a(k')}]=\delta_{ii'}\delta_{kk'}+\delta_{ik'}\delta_{ki'}$,
a sum over $\sigma_x\in\{e,s\}$ with unit weight. A bond whose ends carry
the same pairing closes two index loops, giving $D^2$, and otherwise
closes one, giving $D$. Flipping all spins at zero field yields
$Z_{e,e}=Z_{s,s}$ and $Z_{s,e}=Z_{e,s}$, so
$m=(Z_{e,e}-Z_{s,e})/(Z_{e,e}+Z_{s,e})$.
\end{proof}

\begin{proposition}[Aspect-ratio extension of Proposition~\ref{prop:replicaorder}]
\label{amp:prop:rectangularreplica}
On a rectangular $L_1\times L_2$ torus, let $D\ge9$, $L_1,L_2\ge6$ and suppose
\begin{equation}
 (L_1+L_2)(3/D)^{\min(L_1,L_2)}\le1/60 ,
 \label{eq:aspect}
\end{equation}
holds. Then
\[
 \begin{gathered}
  \frac{\E X}{\E Y}\le\frac{\delta_D}{1-\delta_D}<\frac17, \\
  \begin{aligned}
   \delta_D={}&\frac43\sum_{\ell\ge4}\ell\,3^\ell D^{-\ell} \\
    &+\Bigl(\sum_{\ell\ge\min(L_1,L_2)}(L_1+L_2)\,3^\ell D^{-\ell}\Bigr)^2 ,
  \end{aligned}
 \end{gathered}
\]
where $\delta_D=O(D^{-4})$ on squares. The same purity upper bound $1/7$
and trace-correlation lower bound $12/7$ apply to all these rectangles.
\end{proposition}

\begin{proof}[Proof of Propositions~\ref{prop:replicaorder} and~\ref{amp:prop:rectangularreplica}]
By Lemma~\ref{lem:replicaidentity},
$\E X/\E Y=\Prob(\sigma_v\ne\sigma_w)/\Prob(\sigma_v=\sigma_w)$ in the
periodic Ising measure, which assigns weight $D^{-|\Gamma|}$ to the set
$\Gamma$ of dual edges crossing disagreeing bonds. Decompose $\Gamma$
into contours by the standard rule~\cite[Section~3.7]{sm:friedli}.

If $\sigma_v\ne\sigma_w$, any lattice path from $v$ to $w$ crosses
$\Gamma$ an odd number of times, so at least one contour crosses it an
odd number of times. If that contour is contractible, its interior
contains exactly one of $v$ and $w$. Otherwise it is non-contractible,
and a second non-contractible contour must also exist, because $\Gamma$
is a boundary and hence has zero homology modulo $2$.

Flipping the interior of a contractible contour gives
$\Prob(\gamma\subset\Gamma)\le D^{-|\gamma|}$~\cite{sm:peierls}, and
flipping the region between two non-contractible contours gives
$\Prob(\gamma_1,\gamma_2\subset\Gamma)\le D^{-|\gamma_1|-|\gamma_2|}$.
At most $\frac23\ell3^\ell$ contractible contours of length $\ell$
surround a given site. Every non-contractible contour has length at least
$\min(L_1,L_2)$; one winding in the first direction crosses one of the
$L_2$ bonds of a fixed cycle in the second direction, and symmetrically.
Rooted at that dual edge, such a contour is a closed non-backtracking
walk, so at most $2\cdot3^{\ell-1}\le3^\ell$ contours of length $\ell$
contain a given dual edge, and at most $(L_1+L_2)3^\ell$ non-contractible
contours have length $\ell$. Hence
$\Prob(\sigma_v\ne\sigma_w)\le\delta_D$.

With $q=3/D\le1/3$, we have
$\sum_{\ell\ge4}\ell q^\ell=q^4(4-3q)/(1-q)^2\le1/12$, so the
contractible term is at most $\frac43\cdot\frac1{12}=\frac19$.
By~\eqref{eq:aspect}, the non-contractible term is at most
$\bigl((L_1+L_2)q^{\min(L_1,L_2)}/(1-q)\bigr)^2\le(1/40)^2$. Thus
$\delta_D<0.112$ and the ratio lies below $0.126$.

\paragraph{All square tori at bond dimension three.}
We bound the probability that two marked spins disagree at $D=3$ on every
$L\times L$ torus, $L\ge6$. Each contour weight below decreases with $D$,
so the bound also holds for every $D\ge3$. Write $H$ for the dual edges
crossing disagreeing bonds.
The possible $H$ are precisely the even subgraphs of zero mod-two homology,
with probabilities proportional to $D^{-|H|}$. If $J$ is such a subgraph,
removing its edges from a configuration containing $J$ is injective and shows
$\Prob(J\subset H)\le D^{-|J|}$.

Decompose $H$ into edge-disjoint vertex-simple cycles by repeatedly removing a
simple cycle. A contractible cycle has a simple closed lift in the plane.
Cutting the torus along an essential simple cycle gives a cylinder. An arc
between the two copies of a point on the cut gives a closed curve crossing
the cycle once, so its mod-two class is nonzero. The possible classes are
$(1,0),(0,1),(1,1)$. If essential
cycles occur, zero total homology gives either two of the same class or one
of each class. The union of those two or three edge-disjoint cycles has zero
mod-two homology, even when they share vertices. If every cycle is
contractible and the spins disagree, at least one cycle separates the marked
sites, by intersection parity with a path joining them.

Let $C$ be the total $3^{-n}$ weight of contractible cycles of length $n$
surrounding either marked site, summed over $n$. Let $x$ bound the total
weight of each axial winding class, and $y$ that of the diagonal class. The
union bound over unordered pairs and the three distinct classes gives
\[
 \Prob(\sigma_v\ne\sigma_w)\le C+x^2+\tfrac12 y^2+x^2y .
\]
To count cycles of length at least six we count non-backtracking walks
without three consecutive left turns or three consecutive right turns,
including at the join of the last step to the first. Such a sequence of turns
closes a unit square in four edges and cannot occur on a longer simple
cycle. The state records the last heading and the final run of equal turns in
$\{0,L_1,L_2,R_1,R_2\}$. A straight step resets the run to $0$.

Starting with an eastward heading at the origin, let $r_n(z)$ be $3^{-n}$
times the number of $n$-step walks ending at $z$ in their initial state,
summed over the five initial run states. Every admissible cyclic simple
walk has a unique consistent initial run state, determined by its cyclic
turn sequence. Reflection in the horizontal axis gives equal contributions
from $L_i$ and $R_i$ to the origin and to the parity sums below. Thus the
three initial runs $0,L_1,L_2$ have multiplicities $1,2,2$.

A plane polygon with bounding rectangle of sides $a,b$ encloses at most
$ab\le n^2/16$ sites of the primal lattice, since $2(a+b)\le n$.
After translating a lift to surround a specified site, its planar translation
class therefore contributes at most $n^2/16$ choices. Each planar translation
class has $2n$ rooted orientations. The four initial headings give equal
origin counts. Thus for $n\ge8$ the two-site contribution to $C$ is at most
$n r_n(0)/4$, with only even $n$ contributing. At $n=4,6$,
Lemma~\ref{uv:lem:classify} gives one square and four dominoes per marked
site, for a total of at most $2\cdot3^{-4}+8\cdot3^{-6}$.

For each $L\le n$, sum $r_n((iL,jL))$ over integer $i,j$ with exactly one
odd coordinate to get $A_{n,L}$, and with both odd to get $B_{n,L}$.
Root a torus cycle in all $2n$ orientations. Summing the four headings at
all $L^2$ roots bounds its length-$n$ contribution to either axial class by
$L^2 A_{n,L}/n$ and to the diagonal class by $2L^2 B_{n,L}/n$. Indeed,
opposite headings agree after reversing both displacement coordinates, while
a quarter-turn exchanges the two axial parities. There are no winding cycles
with $n<L$.

Take $T=240$. The certificate \path{amplitude_square_contours.py} computes upper
bounds on the preceding walk counts up to $n=T$. It initializes the selected
state at the origin with $2^{52}$ units and assigns every state the sum of
its admissible predecessor counts divided by three, rounding upward to an
integer. After normalization by $2^{52}$ this bounds each exact weight
inductively. For each initial state the total integer mass increases by at
most $20(2T+1)^2$ per step, since each source has at most three successors.
Thus all counts, including the reflected sums, fit in signed 64-bit
integers. The finite sums and final comparisons use integer ceilings and rational arithmetic.

For the tail use weights $f=(1000,916,678)$ for run lengths $0,1,2$.
The three unnormalized successor sums are $2832,2594,1916$, respectively,
each at most $3q f_i$ for $q=189/200$. Given the first edge, the
$3^{-(n-1)}$-weighted number of turn-constrained continuations, summed
over all endpoints, is at most $h q^{n-1}$ with $h=1000/678$.
There are four possible first edges.
The area-and-root count above bounds the two-site contractible tail by
$hR_T/12$, where
\[
 R_T=\sum_{n>T} n q^{n-1}
     =q^T\frac{T+1-Tq}{(1-q)^2}.
\]
The winding tail in any class is at most $2hR_T/3$ since
$L^2/(2n)\le n/2$. These tails also cover $L>T$.
The rational comparisons in the checker give, rounded upward,
\[
 C\le .1069838,\quad
 x\le .1142408+.0058598,\quad
 y\le .0555996+.0058598 .
\]
Substitution using the unrounded bounds gives
$\Prob(\sigma_v\ne\sigma_w)\le .1241831<1/8$.
For $D\ge4$ the short contributions are at most $2D^{-4}+8D^{-6}$.
Every other witness in this positive bound has total length at least eight,
including pairs of winding cycles. Its weight at $D$ is at most $(3/D)^8$
times the corresponding weight at three. Keeping the assigned length-four
and length-six charges separate gives
\[
 \Prob(\sigma_v\ne\sigma_w)
 < 2D^{-4}+8D^{-6}
   +(3/D)^8(1/8-2\cdot3^{-4}-8\cdot3^{-6})<.019 .
\]

For the consequences, $\E_QP=\E[YP]/\E Y=\E X/\E Y$, and
Proposition~\ref{prop:pure} gives $\norm{\Delta}_1\ge2(1-P)$ pointwise.

At $D=2$ the Ising high-temperature edge weight is
$t=\tanh(\tfrac12\log 2)=1/3$. The numerator defining $m$ sums $t^{|H|}$
over edge sets $H$ with odd vertices $v,w$, and the denominator sums over
even edge sets. Removing a simple $v$--$w$ path from $H$ gives an even
remainder, so $m\le\sum_{\pi:v\to w}t^{|\pi|}$ over self-avoiding paths.
After the first step, at most $25$ of the $27$ non-backtracking
continuations of length three can occur: three consecutive left or right
turns revisit a vertex. Summing from length $d(v,w)$ gives
$m\le C(25/27)^{d(v,w)/3}$ uniformly in $L$.
For a pure two-hole state with marginal eigenvalues $\lambda_i$,
decomposing the product of the marginals into pure states and using
concavity of the square root gives
$\norm{\Delta}_1\le2\sqrt{1-\sum_i\lambda_i^3}$.
Since $\sum_i\lambda_i^3\ge P^2$ and $P=\sum_i\lambda_i^2$, we get
$\E_Q\norm{\Delta}_1\le 2\sqrt{2(1-\E_QP)}\le4\sqrt m$.
\end{proof}

Without a condition like~\eqref{eq:aspect}, the proposition fails: on a
$6\times L_2$ torus the periodic Ising model is effectively
one-dimensional, with a finite correlation length along the long
direction, so $\E X/\E Y\to1$ as $L_2\to\infty$ for holes at distance of
order $L_2$.

\begin{remark}
\label{rem:replicaorder}
(i) The explicit square-torus bound $D\ge3$ comes from contour counting. Onsager's
solution places the transition of the zero-field model at
$D=1+\sqrt2\approx2.41$~\cite{sm:onsager}, and the exact transfer matrices of
Section~\ref{app:numerics} show ordered behavior at $D=3,4,5$. At
$D=2$ the weighted two-hole correlations decay exponentially, while the
original-law cylinder data show a decay length growing with circumference
(Table~\ref{tab:xi}).
(ii) With traced sites, each site carries the extra weight
$p^{-\mathbf 1[\sigma_x=s]}$, a field $h=\tfrac12\ln p$
(Remark~\ref{rem:replica}). Heuristically, a nonzero field makes the
replica model non-critical, so the replica R\'enyi-2 mutual information
$\log(Z_{e,e}Z_{s,s}/(Z_{s,e}Z_{e,s}))$ should decay exponentially with
distance. We neither prove nor use this; for the quantity that matters at
$p\ge2$, see Proposition~\ref{prop:connecting}.
(iii) The proposition concerns the replica-weighted law $Q$, not
$\Prob$. Section~\ref{sec:quenched} transfers a weaker form of it to
$\Prob$ when $D^4\gtrsim N$ and, through unit site vectors, when
$D^6\gtrsim N$. The Gaussian second moment grows exponentially in $N/D^4$
(Proposition~\ref{qn:prop:barrier}). The unit-vector second moment is at
most $\exp(O(N/D^6))$ (Proposition~\ref{qn:prop:unitvec}).
On square tori, overlapping local corrections give an original-law
correlation lower bound for $N\le D^h$ at sufficiently large $D$ for
each fixed positive integer $h$ (Theorem~\ref{amp:thm:finitepowers}).
The original-law behavior at fixed $D$ remains open.
(iv) The weight $Y=\norm{\Phi}^4$ is the square of $\norm{\Phi}^2$, the
Born weight of the outcome on $U$ with the hole legs traced. For
Gaussian networks on the square lattice weighted by a single power of the
Born weight, McGinley, Ho and Malz~\cite{sm:mcginley} prove without replicas
that the mean entanglement between two boundary regions after the bulk is
measured is extensive once the bond dimension is at least $7$, and that
boundary-MPS contraction then fails with high probability. Their
observable concerns boundary regions of an open strip, not two holes on a
torus. Neither result covers the unweighted law $\Prob$ at fixed $D$.
\end{remark}

\subsection{Two-hole correlations with a finite set of traced sites}
\label{app:mixedreplica}

\begin{proposition}[Prescribed mixed profiles under replica weighting]
\label{prop:mixedreplica}
On an $L\times L$ square torus with $L\ge6$, take two nonadjacent holes
and keep every other site active. Trace the physical qubit at each of
$k$ prescribed sites and project every remaining physical leg onto a
prescribed unit vector. Let $K$ be the resulting unnormalized two-hole
state, $z=\Tr K$, $\rho=K/z$ and $\Delta=\rho-\rho_v\otimes\rho_w$.
Under $Q(dA)=z^2\,\Prob(dA)/\E z^2$, for every integer $D\ge3$,
\[
 \E_Q\norm{\Delta}_1>\frac{12}{7}(128 D^8)^{-k}.
\]
At $D=6$, with $q_6=1027/496637$, one also has
\[
 \E_Q\norm{\Delta}_1\ge 2(1-2^{k/2}q_6).
\]
The latter exceeds $1.994$ for $k=1$ and $.502$ for $k=17$,
uniformly in both the positions of the traced sites and the hole separation.
\end{proposition}

\begin{proof}
Use the convention $K=\sum_{a\in\{0,1\}^k}\Phi_a\Phi_a^*$, where $a$
indexes the physical rows at the traced sites. The deterministic scalar
and conjugation in Lemma~\ref{lem:purification} leave all the stated
quantities invariant. For the first bound set
\[
 T(K)=(\Tr K)K-(\Tr_w K)\otimes(\Tr_v K).
\]
Thus $\E_Q\norm{\Delta}_1=\E\norm{T(K)}_1/\E z^2$. At one traced site
multiply the second Gaussian row by $\sqrt{s}$, giving $K(s)=K_0+sK_1$.
Here $K_0$ and $K_1$ individually have the law with this site projected.
The matrix $T(K(s))$ is quadratic in $s$. Put $m=D^4$ and $h=1/(2m)$.
The Lagrange coefficients for evaluation at zero using $1,1-h,1-2h$
have absolute sum $8m^2-8m+1$. At each of these three nodes the Gaussian
density of the scaled row relative to the original density is at most
$s^{-m}\le(1-1/m)^{-m}\le4$. Hence
\[
 \E\norm{T(K_0)}_1\le32m^2\,\E\norm{T(K(1))}_1.
\]
Cauchy--Schwarz also gives
$\E(\Tr K(1))^2\le4\,\E(\Tr K_0)^2$ since the two branch traces have
equal second moments. Iterating from the fully projected network and
applying Proposition~\ref{prop:replicaorder} proves the first bound.

For the sharper estimate, apply the Wick expansion of
Lemma~\ref{lem:replicaidentity} to the marginal purity.
Write $Z^X_{\tau,\tau'}$ for its pinned partition functions, where $X$
is the set of traced sites. At each $x\in X$, the identity pairing has
two free physical indices and the swap has one. After dividing out their
common factor of four, the site weight is $2^{-\mathbf1[\sigma_x=s]}$.
Consequently $\E_Q\Tr\rho_v^2=Z^X_{s,e}/Z^X_{e,e}$, the odds of $s$ at
$v$ given $\sigma_w=e$. With $e$ ordered above $s$, each field favors
$e$. The ferromagnetic single-site conditional probability of $e$ is
increasing in the neighboring spins and in the fields. Coupling the
single-site updates with a common uniform variable and keeping $w$
pinned therefore bounds these odds above by their zero-field value.
Pinning $v$ instead gives the same upper bound for $\E_Q\Tr\rho_w^2$.
The square-torus contour estimate in the proof of
Proposition~\ref{prop:replicaorder} bounds the zero-field disagreement at
$D=6$ by
\[
 \delta_6=2\,6^{-4}+8\,6^{-6}
     +2^{-8}(1/8-2\,3^{-4}-8\,3^{-6})=1027/497664 .
\]
By spin-flip symmetry the zero-field odds are at most
$\delta_6/(1-\delta_6)=q_6$.

Let $\Pi$ project onto the support of $K$. Its rank is at most $2^k$,
so the two-outcome test $\{\Pi,I-\Pi\}$ gives
\[
 \tfrac12\norm{\Delta}_1\ge1-\Tr[\Pi(\rho_v\otimes\rho_w)]
 \ge1-2^{k/2}\sqrt{\Tr\rho_v^2\,\Tr\rho_w^2}.
\]
Taking expectations and applying Cauchy--Schwarz proves the claim.
\end{proof}
\subsection{One traced qubit under the original Gaussian law}

\begin{proposition}[Comparison with the fully measured cavity]
\label{prop:onetraceiid}
On a square torus with $L\ge3$ and $D\ge2$, take nonadjacent holes $v,w$
and retain every other site. Fix a site $z\ne v,w$. Project every retained
site onto a prescribed unit physical vector, except for $z$, where we
either trace the physical qubit or project it onto a prescribed unit
vector. Write $m_1$ and $m_0$, respectively, for the original i.i.d.\ Gaussian
means of $\norm{\hat\rho_{vw}-\hat\rho_v\otimes\hat\rho_w}_1$ in these two
profiles. Uniformly in $D,L,v,w,z$ and the prescribed vectors,
\[
 \frac{m_0^2}{24}\ \le\ m_1\ \le\ 6\sqrt{2}\,m_0^{1/4}.
\]
In particular, uniform exponential decay with hole separation in either
profile implies it in the other. The same holds for a uniform positive
lower bound.
\end{proposition}

\begin{proof}
Keep the qubit $E$ at $z$ open. By Lemma~\ref{lem:purification}, the
normalized single layer is a unit vector $\Phi$ on $A\otimes B\otimes E$,
where $A,B$ are the hole spaces. Entrywise conjugation preserves the trace
norms below. Set $\rho=\Tr_E|\Phi\rangle\langle\Phi|$ and write
$d(\omega)=\norm{\omega-\omega_A\otimes\omega_B}_1$ for a bipartite state.
For an independent Haar unit vector $u\in E$ let
$\phi_u=(I\otimes\langle u|)\Phi$, $p_u=\norm{\phi_u}^2$, and
$\omega_u=|\phi_u\rangle\langle\phi_u|/p_u$ when $p_u>0$, which holds
almost surely. Then $m_1=\E d(\rho)$ and $m_0=\E\E_u d(\omega_u)$.
Indeed, for each fixed $u$, projection at $z$ selects a standard Gaussian
linear combination of its two independent physical rows, independent of
all other tensors. The scalar used to normalize $\Phi$ cancels in
$\omega_u$.

For any bipartite state with largest $A$-marginal eigenvalue $\lambda$,
\[
 d(\omega)\le 2\sqrt{3(1-\lambda)}.
\]
To see this, purify $\omega$ and take the Schmidt cut between $A$ and the
rest. The overlap of the pure state with the product of its two marginals
is the sum of the cubes of its Schmidt probabilities, at least $\lambda^3$.
The fidelity bound on trace distance and contractivity under partial trace
give the inequality. It holds equally with $A$ and $B$ interchanged.

Put $t=1-\max\{\lambda_{\max}(\rho_A),\lambda_{\max}(\rho_B)\}$.
The sum of the two largest eigenvalues of $\rho_A\otimes\rho_B$ is at most
$1-t$: the two largest products of marginal eigenvalues may be chosen in
one row or one column. Since $\rho$ has rank at most two, testing its
support projection gives $t\le d(\rho)/2$. On the side attaining $1-t$,
the unnormalized weight of $\phi_u$ outside the leading eigenvector is at
most $t$, by $|u\rangle\langle u|\preceq I$. Thus
$d(\omega_u)\le 2\sqrt{3t/p_u}$. Writing $p_u=\langle u|\rho_E|u\rangle$,
convexity of $x^{-1/2}$ in the spectral decomposition of $\rho_E$ gives
$\E_u p_u^{-1/2}\le\int_0^1 x^{-1/2}\,dx=2$, since each squared qubit
coordinate is uniform on $[0,1]$. Averaging over $\Phi$ and using Jensen's
inequality gives $m_0\le2\sqrt{6m_1}$.

For the other direction, define $L_A=1-\Tr\rho_A^2$, $L_B=1-\Tr\rho_B^2$,
and $J=1+\Tr\rho^2-\Tr\rho_A^2-\Tr\rho_B^2$. Dephase $\rho$ in the
product of its marginal eigenbases to get a joint probability law $P$.
This preserves $L_A,L_B$ and decreases or preserves $J$. For four i.i.d.\
samples $(X_i,Y_i)$ from $P$, the event $X_1\ne X_2,\ Y_3\ne Y_4$ forces
some pair to differ in both coordinates. Indeed, if no pair does, two
points with different first coordinates have the same second coordinate,
and every other point must have that second coordinate as well. The
probability for a fixed pair to differ in both coordinates is $J(P)$ by
inclusion--exclusion. A union bound over the six pairs yields
$t^2\le L_A L_B\le 6J(P)\le 6J$.

The Haar qubit second moment $(I+F_E)/6$, with $F_E$ the two-copy swap,
gives
\[
 6\E_u p_u^2=1+\Tr\rho^2,\qquad
 6\E_u p_u^2\Tr(\omega_{u,A}^2)=\Tr\rho_A^2+\Tr\rho_B^2.
\]
For the second identity the two terms measure the purities of $A$ and
$AE$, with the latter equal to that of $B$ since $\Phi$ is pure. Testing
$\omega_u-\omega_{u,A}\otimes\omega_{u,B}$ against the pure projector
$\omega_u$ and using the trace-zero variational formula gives
$d(\omega_u)\ge2(1-\Tr(\omega_{u,A}^3))
\ge2(1-\Tr(\omega_{u,A}^2))$. Since $p_u\le1$, the two identities give
$J\le3\E_u d(\omega_u)$. Hence $d(\rho)\le2\sqrt{3t}
\le 6\sqrt{2}\,(\E_u d(\omega_u))^{1/4}$. Jensen's inequality completes
the proof.
\end{proof}

\begin{corollary}[One traced qubit under replica weighting]
\label{cor:onetraceweightedupper}
In the setting of Proposition~\ref{prop:onetraceiid}, weight each profile
by the fourth power of the norm of its unnormalized single-layer vector,
and denote its mean trace-norm correlation by $m_{1,Q}$ or $m_{0,Q}$.
Then
\[
 m_{1,Q}\le 2\sqrt{3}\,(6m_{0,Q})^{1/4}.
\]
At $D=2$ and $L\ge6$, Proposition~\ref{prop:replicaorder} therefore gives
$m_{1,Q}\le C' e^{-c d(v,w)/4}$, uniformly in the position of the traced
qubit, where $c$ is the fully measured decay rate in that proposition.
\end{corollary}

\begin{proof}
Write $Y_1$ for the weight before projection at $z$, $Y_0(u)=Y_1p_u^2$
for the weight after projection, and $\E_{Q_1}$ for expectation tilted by
$Y_1$. Proposition~\ref{prop:pure} gives
$d(\omega_u)\ge2(1-\Tr\omega_{u,A}^2)$, so the two Haar identities above
yield $J\le3\E_u[p_u^2 d(\omega_u)]$. For every prescribed $u$ the
projected Gaussian row has the fully measured law. Consequently,
\[
 \E_{Q_1}\E_u[p_u^2 d(\omega_u)]
  = m_{0,Q}\,\E_{Q_1}\E_u p_u^2\le m_{0,Q}/3,
\]
using $6\E_u p_u^2=1+\Tr\rho^2\le2$. Apply Jensen's inequality to the
pointwise bound $d(\rho)\le2\sqrt{3}\,(6J)^{1/4}$.
\end{proof}
\begin{proposition}[A growing traced bath at bond dimension two]
\label{amp:prop:mixedclustercut}
In the replica-weighted square-torus model of
Proposition~\ref{prop:mixedreplica}, let $D=2$, trace $k$ prescribed
physical qubits, and put $d=d(v,w)$. There are absolute $C,c>0$ such
that, uniformly in the torus size and all marked locations,
\[
 \E_Q\|\Delta\|_1\le \min\{2,\, C\exp[-c d/(k+2)]\}.
\]
The estimate applies to every $k$. The proof partitions the traced
qubits across a cut between the holes.
\end{proposition}

\begin{proof}[Proof of Proposition~\ref{amp:prop:mixedclustercut}]
Keep the $k$ traced qubits open. The two holes and these qubits form
a pure state. Write $M$ for their $k+2$ marked sites. Given any
partition $M=A\sqcup B$ with $v\in A$, $w\in B$, let $P_A$ be the
purity of the subsystem in $A$. In the replica calculation of
Section~\ref{app:mixedreplica} the two copies are swapped on exactly
this subsystem. At the hole in $A$ its fixed spin changes sign.
At each qubit in $A$ the swap interchanges the pairing with two free
physical indices and the pairing with one, reversing the soft field
of weights one and $1/2$. Normalizing by the second moment of the
actual mixed-profile norm gives $\E_Q P_A=Z_A/Z_+$, where $Z_+$
uses the positive signs at all marks and $Z_A$ changes the signs
at exactly the marks in $A$.

Use zero-field Ising spins $\sigma_x\in\{+1,-1\}$. The hard pin and
the soft field are proportional to $1+u_x\sigma_x$ with $u_x=1$
at the holes and $u_x=1/3$ at the qubits. For $S\subseteq M$ write
$u_S=\prod_{x\in S}u_x$, $\sigma_S=\prod_{x\in S}\sigma_x$ and
$g(S)=\langle\sigma_S\rangle$ in the periodic zero-field model.
Thus, up to a common constant,
\[
 Z_+=\sum_{S\subseteq M}u_Sg(S),\qquad
 Z_A=\sum_{S\subseteq M}(-1)^{|S\cap A|}u_Sg(S).
\]

When $|S\cap A|$ and $|S\cap B|$ are odd, the two-current expansion
gives
\[
 g(S)\le\sum_{x\in S\cap A,\ y\in S\cap B}
                g(\{x,y\})\,g(S\setminus\{x,y\}).
\]
Indeed, expanding each $\exp(J\sigma_i\sigma_j)$ into its power series
expresses $g(S)$ as the sum of $\prod_e J^{n_e}/n_e!$ over edge
multiplicities with odd-degree set $S$, divided by the corresponding
sum with empty odd-degree set. Introduce a second current with empty
odd-degree set. Every component of the sum of the two currents contains
an even number of sources. Therefore some component connects a source
$x\in A$ to one $y\in B$. For each such pair, keep their connectivity
indicator. Given the total edge multiplicities $N_e$, distinguish the
$N_e$ copies of each edge and color them red or blue for the two
currents. All colorings have common weight $\prod_e J^{N_e}/N_e!$.
Reversing colors on one fixed path from $x$ to $y$ in this multigraph
gives a bijection with colorings whose two odd-degree sets are
$S\setminus\{x,y\}$ and $\{x,y\}$. In the latter class the second
current already connects $x$ to $y$. Summing over the source pairs
proves the inequality. The same expansion gives $g(S)\ge0$ and
$g(S)=0$ for $|S|$ odd. Multiplying by $u_S$ and summing now gives
\[
 1-\E_QP_A\le2\sum_{x\in A,\,y\in B}u_xu_y\,g(\{x,y\}).
\]
Here the sum over the remaining $S\setminus\{x,y\}$ is bounded by
the same $Z_+$ as in the denominator.

To choose the partition put $m=k+2$, $d=d(v,w)$,
$r_x=d(v,x)$ and $a=d/(4m)$. Remove from $[0,d]$ the intervals of
radius $a$ about the $m$ numbers $r_x$. The remaining set $G$ has
length at least $d/2$. For each $t\in G$ let $A_t=\{x\in M:r_x<t\}$
and $B_t=M\setminus A_t$. If $x,y$ are separated by this cut, their
distance $j$ is at least $|r_x-r_y|\ge2a$. The set of thresholds
separating them has length at most $|r_x-r_y|\le j$.
At $D=2$, the path count in the proof of
Proposition~\ref{prop:replicaorder} gives $g(\{x,y\})\le C_0 e^{-c_0j}$
uniformly on the torus. Its distance-$j$ shell has at most $4j$ sites:
each has a lift of minimal length $j$ to the square lattice.
Averaging over $G$ therefore gives a deterministic cut for which
\[
 \sum_{x\in A_t,\,y\in B_t}u_xu_y\,g(\{x,y\})
 \le \frac{2m}{d}\sum_{j\ge2a}4C_0j^2e^{-c_0 j}
 \le C_1\frac{m}{d}e^{-c_1d/m}.
\]
For the pure bipartition its trace distance from the product of its
marginals is at most $2\sqrt{2(1-P_A)}$ by
Proposition~\ref{prop:pure}. Tracing out the qubits on their
respective sides sends that product to $\rho_v\otimes\rho_w$.
Contractivity and Jensen's inequality finish the proof when $m\le d$.
For $m>d$ increase the absolute constant and use $\|\Delta\|_1\le2$.
\end{proof}
\subsection{Product projections of a traced bath}
\label{app:productprojection}
\begin{proposition}[Linear comparison with full projection]
\label{prop:productprojection}
In the two-hole geometry of Proposition~\ref{prop:onetraceiid}, let $m_k$
be the original-law mean trace-norm correlation with $k$ prescribed qubits
traced, and let $m_{k,Q}$ use the fourth-power weight of the unnormalized
open vector in that profile. Uniformly in the bond dimension, torus size,
both holes, all traced positions and all prescribed vectors,
\[
 m_k\le16(12\sqrt2)^k m_0,\qquad
 m_{k,Q}\le16(16\sqrt2)^k m_{0,Q}.
\]
In particular either fully projected upper bound $Ce^{-c d(v,w)}$
transfers at the same rate for fixed $k$, and at any smaller positive
rate when $k=o(d(v,w))$.
\end{proposition}
\begin{proof}
Let $\Phi$ be an arbitrary unit vector on $A\otimes B\otimes E$ with
$E=(\mathbb C^2)^{\otimes k}$, $R=2^k$ and
$\rho=\Tr_E|\Phi\rangle\langle\Phi|$. For a bipartite state put
$d(\sigma)=\|\sigma-\sigma_A\otimes\sigma_B\|_1$.
Contract $E$ against a product unit vector $u$ and write $M_u$ for
the coefficient matrix on $A\otimes B$, $p_u=\|M_u\|_2^2$ for its
squared Hilbert--Schmidt norm, and $\omega_u$ for the normalized pure
branch when $p_u>0$. Define, under independent Haar qubit directions,
\[
 f(u)=p_u^2-\Tr[(M_u M_u^*)^2]
     =2\|\textstyle\bigwedge^2 M_u\|_2^2,\qquad J=\E_u f(u).
\]
Every two-by-two minor is a linear form in $u^{[2]}=\bigotimes_i
u_i^{\otimes2}$, up to conjugation. Thus $f(u)=\langle u^{[2]},C
u^{[2]}\rangle$ for a positive $C$ on the product of the symmetric
squares. The Haar resolution on each three-dimensional symmetric
square gives $\Tr C=3^kJ$. In particular $\sup f\le3^kJ$.
A sequential qubit measurement, choosing each orthonormal basis
as a function of previous outcomes, gives $R$ orthonormal product
vectors at its leaves: two distinct leaves are orthogonal on the
qubit of their first differing outcome. Their $u^{[2]}$ are again
orthonormal. Hence for every such measurement
$\sum_{\rm leaves} f(u)\le3^kJ$.

\emph{Preserving a local expectation.}
For Hermitian contractions $X$ on $A$ and $Y$ on $B$, choose
each measurement so that both outcomes preserve the current mean
$\mu$ of $X$. Indeed the Hermitian matrix on the next qubit
$\Tr_{\rm rest}[(X-\mu I)\sigma]$ for the current normalized
state $\sigma$ is traceless. In a basis unbiased to its eigenbasis
both diagonal entries vanish. Zero-probability outcomes contribute
zero. By iteration, the initial covariance of $X,Y$ is the
probability-weighted sum of their covariances in the final pure
branches: every conditional mean of $X$ still equals $\mu$.
By Proposition~\ref{prop:pure}, $p_u d(\omega_u)\le2\sqrt{2f(u)}$.
Cauchy--Schwarz on the leaves therefore gives
\[
 |\Tr[(X\otimes Y)(\rho-\rho_A\otimes\rho_B)]|
 \le 2\sqrt{2R3^kJ}.
\]

\emph{An effective hole space.}
Use another sequential product measurement, now taking each basis
unbiased to the conditional qubit marginal's eigenbasis. Every
leaf has probability $p_u=1/R$. In a leaf with squared singular
values $s_1\ge s_2\ge\cdots$, its best rank-one approximation has
squared error $p_u-s_1\le f(u)/p_u$, since $\sum_i s_i^2\le p_u s_1$.
Let $P$ project onto the span of the $R$ retained left singular vectors
in $A$. The lost mass $\xi=\Tr[(I-P)\rho_A]$ is at most the total
squared error, hence $\xi\le R3^kJ$. For either $\rho$ or
$\rho_A\otimes\rho_B$, projection on $P\otimes I$ changes the
unnormalized state in trace norm by at most $2\sqrt\xi$, by
purifying and applying the vector norm bound to the difference of
the two outer products. In the compressed part of any dual trace-norm
test $H$, expand the $A$ indices in matrix units: there are at most
$R^2$ terms $|i\rangle\langle j|\otimes H_{ij}$. Both factors
have operator norm at most one and each splits into real and imaginary
Hermitian contractions. Combining the preceding covariance estimate
with the two projection costs yields
\[
 d(\rho)\le(4+8\sqrt2 R^2)\sqrt{R3^kJ}
           \le16R^2\sqrt{R3^kJ}.
\]

\emph{Passing to the physical sampling laws.}
For a pure branch with Schmidt probabilities $\lambda_i$ and
$P_u=\sum_i\lambda_i^2$, its squared Hilbert--Schmidt correlation
equals $1-2\sum_i\lambda_i^3+P_u^2\ge1-P_u$, because
$P_u+P_u^2-2\sum_i\lambda_i^3\ge\sum_i\lambda_i^2(1-\lambda_i)^2$.
Thus $\sqrt{f(u)}\le p_u d(\omega_u)$.
Since $J\le\sqrt{3^kJ}\,\E_u\sqrt{f(u)}$, this gives
$\sqrt J\le3^{k/2}\E_u[p_u d(\omega_u)]$.

For the weighted version one extra factor of $p_u$ is needed.
Write $p_u=\langle u,\rho_E u\rangle$. The product Haar
third moment gives
\[
 \E_u[p_u f(u)]=4^{-k}\Tr[(C\otimes\rho_E)
                             \textstyle\bigotimes_i P_{\mathrm{sym},3}]
                \ge 4^{-k}J .
\]
For the inequality, between vectors symmetric on the first two
copies at each qubit the local symmetrizer is
$(I+F_{13}+F_{23})/3$ in quadratic forms, where $F$ denotes a swap.
Expanding their product, every term exchanges some qubits of
$\rho_E$ with their counterparts in $C$, one of its two copies at
each selected site. Its trace is the trace of the product of the
two positive reduced matrices, hence nonnegative. The identity term
has weight $3^{-k}\Tr C=J$. Using the supremum of $\sqrt{f}$ therefore
gives $\sqrt J\le(4\sqrt3)^k\E_u[p_u^2 d(\omega_u)]$.
The estimates include $J=0$ by continuity.

Finally let $\Phi$ be the normalized open Gaussian network. For every
fixed product $u$, projecting the unnormalized vector onto $u$
uses a prescribed unit linear combination of independent Gaussian
rows at each site and gives the fully projected law. Since
$p_u\le1$, the original-law bound follows. For the weighted bound,
write $Y_k$ for the fourth power of the open vector's norm. Then
$Y_kp_u^2=Y_0(u)$, the fully projected weight in this branch. The product second Haar
identity gives $\E_u p_u^2=3^{-k}\Tr[\rho_E^{\otimes2}\bigotimes_i
P_{\mathrm{sym},2}]\le3^{-k}$. Thus
$\E_{Q_k}\E_u[p_u^2d(\omega_u)]
=m_{0,Q}\E_{u,A}Y_0(u)/\E_A Y_k\le3^{-k}m_{0,Q}$.
This argument uses Haar directions independently of the tensors in
the ensemble average. The two sequential bases were used only for
the deterministic inequality.
\end{proof}
\begin{lemma}[Original-law lower comparison for a traced bath]
\label{amp:lem:mixedoriginalreverse}
Let $m_k$ denote the original-law mean trace-norm correlation after
tracing $k$ preselected qubits on the square torus with $L\ge3$, $D\ge2$ and all other nonhole sites projected,
and $m_0$ the fully projected value. Then
\[
 m_k\ \ge\ \frac{m_0^5}{512(2592D^8)^k}.
\]
\end{lemma}
\begin{proof}
Take the prescribed row as the first member of a physical orthonormal
basis at each traced site. Set $z_y=\|\Phi_y\|^2$ for the $2^k$
branches, $z=\sum_y z_y$ and $z_0=z_{(0,\ldots,0)}$.
For any fixed other branch $y$ condition on all tensors or rows
common to the two branches. If they differ at $j$ sites, their two
remaining sets of Gaussian rows are independent and identically
distributed with conditional mean squared contraction norm $\mu$.
Successively integrating a Gaussian row gives
$\E(z_0^{-1/2}\mid\text{common})\le(\sqrt\pi)^j\mu^{-1/2}$.
Indeed for a quadratic form $g^*Hg$ the inverse half moment is at
most $\sqrt\pi(\Tr H)^{-1/2}$ by convexity in the normalized
eigenvalues. The trace is a sum of squared multilinear forms in
the remaining independent rows, so the step can be repeated.
The conditional mean is positive almost surely. Jensen gives
$\E(z_y^{1/2}\mid\text{common})\le\mu^{1/2}$. Subadditivity
therefore yields
\[
 \E(z/z_0)^{1/2}\le (1+\sqrt\pi)^k\le3^k.
\]

For the unnormalized joint state $K$ write
$T(K)=(\Tr K)K-(\Tr_w K)\otimes(\Tr_v K)$. Independently rescale
the second row at each of the $k$ sites by $\sqrt{s_i}$. The resulting
$T(K(s))$ is quadratic in each $s_i$. Use the three interpolation
nodes of Proposition~\ref{prop:mixedreplica} in each variable,
so the value at the origin is $T(K_0)$ of the fully projected branch.
The product interpolation weights have absolute sum at most
$(8D^8)^k$. Every node has $\Tr K(s)\le z$. The density of its
scaled rows relative to the original rows is at most $4^k$, by the
same Gaussian calculation as in that proposition. On $z_0\ge\delta z$
we thus bound the mean norm of $T(K_0)/z_0^2$ by
$\delta^{-2}(32D^8)^k m_k$, first replacing the denominator by
$\delta^2(\Tr K(s))^2$ in each nonnegative summand and then dropping
the event. On the complement use the universal trace-distance
bound two and Markov's inequality above. Hence
\[
 m_0\le2\,3^k\sqrt\delta+\delta^{-2}(32D^8)^k m_k.
\]
For $m_0>0$ take $\delta=(m_0/(4\cdot3^k))^2$ and rearrange.
\end{proof}
\begin{corollary}[Correlations after tracing prescribed qubits]
\label{amp:cor:mixedcomparison}
Retain all sites other than two nonadjacent holes. Trace $k$ prescribed
qubits and project the other physical legs onto prescribed unit vectors.
Write $d$ for the hole separation, $m_k$ for the mean trace correlation
under the original Gaussian law, and $m_{k,Q}$ for the mean under the
replica weight of this measurement profile.
On square tori with $L\ge3$ and $D\ge2$,
\[
 \frac{m_0^5}{512(2592D^8)^k}\le m_k\le 16(12\sqrt2)^k m_0 .
\]
Thus for fixed $D,k$, uniform exponential decay holds for either profile
if and only if it holds for the other. The same equivalence holds for a
uniform positive lower bound.

At $D=2$ and $L\ge6$, the replica-weighted mean $m_{k,Q}$ decays
exponentially in $d$ if the number of traced qubits closer than $d$ to
the first hole is at most a sufficiently small universal multiple of $d$,
regardless of how many are traced at distance $d$ or greater
(Eq.~\eqref{amp:eq:nearbytraces}).
\end{corollary}

\begin{proof}[Proof of Corollary~\ref{amp:cor:mixedcomparison}]
Proposition~\ref{prop:productprojection} and
Lemma~\ref{amp:lem:mixedoriginalreverse} give the original-law inequalities.
For the replica-weighted law take $D=2$ and $L\ge6$. For each
$1\le r\le d$, let $s$ count the traced qubits at distance less than
$r$ from the first hole $v$. We prove, with absolute constants $c,C>0$,
\begin{equation}
 s\le r/244\quad\Longrightarrow\quad m_{k,Q}\le C e^{-c r}.
 \label{amp:eq:nearbytraces}
\end{equation}
This allows any number of traced qubits at distance at least $r$.
Taking $r=d$ gives exponential decay in the hole separation, in
particular whenever $k\le d/244$.
Let $F$ be the set of traced qubits at distance at least $r$. Keep the
qubits in $F$ open and regard them together with the second hole $w$
as one subsystem. Project the $s$ near qubits first. The resulting
bipartition $v:(w,F)$ is pure. The cut estimate in the proof of
Proposition~\ref{amp:prop:mixedclustercut} bounds its mean impurity by
\[
 1-\E_Q P_v \le 2\sum_{y\in\{w\}\cup F}g(\{v,y\})
       \le C_0(r+1)(25/27)^{r/3}.
\]
Indeed there are at most $4j$ sites at distance $j$ on the torus, and
the path count of Proposition~\ref{prop:replicaorder} bounds each
correlation by $C_1(25/27)^{j/3}$. Thus the weighted mean trace
correlation of this pure bipartition is at most
$C_2\sqrt{r+1}(25/27)^{r/6}$. Restoring the $s$ near qubits as
traces multiplies this upper bound by at most $16(16\sqrt2)^s$.
The deterministic estimate of Proposition~\ref{prop:productprojection}
allows arbitrary dimensions for the two subsystems. Its Gaussian
comparison projects only these $s$ sites, using the fourth power of
the whole open vector's norm for the weight in each profile.
Finally trace $F$ out of the second subsystem and apply trace-norm
contractivity. The integer inequality $512^3\,25^{244}<27^{244}$
gives a strictly negative exponential rate even after absorbing
$\sqrt{r+1}$.
\end{proof}

\subsection{Four-copy moments and finite-volume bounds under the original law}
\label{sec:quenched}

We now transfer a distance-independent lower bound on $\E(1-P)$ from the
replica-weighted law $Q$ to the unweighted Gaussian law $\Prob$ when $D$ grows
moderately with $N$: first for $D^4\gtrsim N$
(Theorem~\ref{qn:thm:quenched}), and then down to $D^6\gtrsim N$ by rescaling
site tensors to unit vectors (Corollary~\ref{qn:cor:unitvec}). Overlapping
local corrections reach every fixed power of $D$ (Theorem~\ref{amp:thm:finitepowers}).
In the following finite-volume statements (except in Corollary~\ref{qn:cor:dichotomy}(1)), we fix $p=1$, an
$L_1\times L_2$ torus with $L_1,L_2\ge6$ and $N=L_1L_2$
satisfying~\eqref{eq:aspect} (automatic whenever $N\le D^4$ and $D\ge160$),
non-adjacent holes $v,w$, and $U=V\setminus\{v,w\}$. By Wick's theorem,
$\E Y^2=D^{4|E|}Z^{(4)}$ (Lemma~\ref{qn:lem:fourcopy}), where $Z^{(4)}$ is the
partition function of $S_4$-valued spins $\sigma_x$ with $\sigma_v=\sigma_w=e$
and bond weight $D^{-|\sigma_x^{-1}\sigma_y|}$, with $|\tau|$ denoting four
minus the cycle count of $\tau\in S_4$. This cycle dependence is the
permutation-spin interaction of the replica model~\cite{sm:vasseur}.

\begin{theorem}[Quenched non-locality for $D^4\gtrsim N$; proved]
\label{qn:thm:quenched}
Let $D\ge160$ and suppose the torus satisfies~\eqref{eq:aspect} (automatic
when $N\le D^4$). For all non-adjacent $v,w$,
\[
 \E(1-P)\ \ge\ \frac{36}{49}\,\frac{Z_{e,e}^2}{Z^{(4)}}
 \ \ge\ \frac{36}{49}\exp\bigl(-7.9\times10^9\,N/D^4\bigr).
\]
In particular, if $D^4\ge7.9\times10^9N$, then $\E(1-P)>0.27$ and
$\E\norm{\Delta_U(v,w)}_1>0.54$, uniformly in $d(v,w)$ and in $L_1,L_2$.
\end{theorem}

By Cauchy--Schwarz, $(\E[Y-X])^2\le\E(1-P)\,\E Y^2$, while
$\E[Y-X]\ge\frac67\E Y$ by Proposition~\ref{amp:prop:rectangularreplica}. To bound
$Z^{(4)}/Z_{e,e}^2$, we use the weight bound $D^{-|H|}$ for each
configuration with disagreement set $H$ and the domain count
from the dual cycle space in~\eqref{qn:eq:domainrank}.

\begin{corollary}[Norm--amplitude cavity dichotomy at common bond dimension; proved]
\label{qn:cor:dichotomy}
Let $D\ge300N^{1/4}$. Fix $s=0.999$ (the weights in~\eqref{fd:eq:unconditioned-graph}
satisfy $x_s+\theta<1$ for all $D\ge31$ at $p=2$) and $0<t<s$. Under the original
i.i.d.\ Gaussian law at this $D$:
\begin{enumerate}
 \item for $p=2$, every $U\subseteq V$ and all distinct $v,w\notin U$,
 $\E\norm{\Delta_U(v,w)}_2^t\le C\vartheta^{d(v,w)}$ with $C<\infty$ and
 $\vartheta<1$ independent of $D$, $U$, and $N$;
 \item for $p=1$ and $U=V\setminus\{v,w\}$,
 $\E\norm{\Delta_U(v,w)}_2^t\ge\E(1-P)>0.27$ for all non-adjacent $v,w$.
\end{enumerate}
\end{corollary}

Part~(1) combines Theorem~\ref{fd:thm:main} (with $D$-uniform constants) and
Proposition~\ref{prop:cluster}; part~(2) combines Theorem~\ref{qn:thm:quenched}
with $\norm{\Delta_U(v,w)}_2\ge1-P$ (Sec.~\ref{app:amp}). This dichotomy
concerns cavity structure rather than computational hardness: at
$D\ge300N^{1/4}$, even the constant $\E Z$ approximates $Z$ to moderate
relative accuracy on the square torus (Proposition~\ref{ld:prop:trivial}).
Corollary~\ref{qn:cor:unitvec} below extends the same cavity dichotomy to
$D\ge200$, $D^6\ge9N$ under~\eqref{eq:aspect}, reaching well into the
$N\gg D^4$ regime; at fixed $D$, the evidence remains numerical. Applying the
second-moment bound directly to unnormalized Gaussian vectors cannot push past
$D^4\sim N$, for the following reason.

\begin{proposition}[Second-moment barrier at $D^4\sim N$ for unnormalized Gaussian tensors; proved]
\label{qn:prop:barrier}
Factor each site vector as $a_x=r_xu_x$ with $r_x=\norm{a_x}$, and let $Y'$
denote $Y$ evaluated on the unit vectors $u_x$. For every $D$ and every torus,
with $n=D^4$,
\[
 \begin{aligned}
  \frac{\E Y^2}{(\E Y)^2}&=\Bigl(\frac{(n+2)(n+3)}{n(n+1)}\Bigr)^{N-2}\frac{\E Y'^2}{(\E Y')^2} \\
  &\ge\bigl(1+4D^{-4}\bigr)^{N-2}.
 \end{aligned}
\]
\end{proposition}

Because $Y=\prod_{x\in U}r_x^4\,Y'$ with the radial factors $r_x$ independent
of the directions $u_x$, radial fluctuations alone cause the bound of
Theorem~\ref{qn:thm:quenched} to decay exponentially once $N\gg D^4$. Yet the
marginal purity $P=X'/Y'$ (with $X'$ likewise evaluated on $u_x$) is invariant
under site rescalings. Writing $c_k=1/(n(n+1)\cdots(n+k-1))$, Haar moments on
the unit sphere give $\E X'/\E Y'=Z_{s,e}/Z_{e,e}$ and
\[
 \frac{\E Y'^2}{(\E Y')^2}=\mathcal R:=\Bigl(\frac{c_4}{c_2^2}\Bigr)^{N-2}
 \frac{Z^{(4)}}{Z_{e,e}^2}
\]
(Sec.~\ref{app:amp}). Passing to unit vectors cancels the $O(D^{-4})$
single-site fluctuation in $\mathcal R$. The next proposition bounds the
remaining excess from above with $C(D)\to8$. Proposition~\ref{amp:prop:dominobarrier}
gives the matching bulk coefficient from below on square tori.

\begin{proposition}[Unit-vector second moment; proved]
\label{qn:prop:unitvec}
Let $D\ge10$. Under~\eqref{eq:aspect},
\[
 \mathcal R\le\exp\bigl(C(D)\,ND^{-6}+0.002\bigr),
\]
where $C(D)$ is the explicit nonincreasing function in~\eqref{uv:eq:CD},
satisfying $C(10)<9.1\times10^4$, $C(100)<14.5$, $C(200)<8.93$ and
$C(1000)<8.02$ (as $D\to\infty$, $D^2(C(D)-8)$ decreases slowly to $10007.5$,
taking values near $3.7\times10^4$ at $D=200$ and $1.8\times10^4$ at
$D=1000$). Dropping~\eqref{eq:aspect} while keeping $L_1,L_2\ge6$ replaces
$C(D)$ by $C(D)+\kappa/6\le C(D)+1.2$, with $\kappa=6+11D^{-1}+6D^{-2}$.
\end{proposition}

\begin{corollary}[Quenched non-locality for $D^6\gtrsim N$; proved]
\label{qn:cor:unitvec}
Let $D\ge10$, suppose the torus satisfies~\eqref{eq:aspect}, and let $v,w$ be
non-adjacent. Then
\[
 \E(1-P)\ \ge\ \frac{36}{49}\exp\bigl(-C(D)\,ND^{-6}-0.002\bigr).
\]
In particular, if $D\ge200$ and $D^6\ge9N$, then $\E(1-P)>0.2697$ and
$\E\norm{\Delta_U(v,w)}_1>0.539$, uniformly in $d(v,w)$. Because $P$ depends
solely on the i.i.d.\ Haar directions $u_x$, these bounds hold directly under the
original i.i.d.\ Gaussian law $\Prob$.
\end{corollary}

Corollary~\ref{qn:cor:unitvec} applies the Cauchy--Schwarz argument of
Theorem~\ref{qn:thm:quenched} to $X'$ and $Y'$ (Sec.~\ref{app:amp});
unlike the $D^4\gtrsim N$ regime, \eqref{eq:aspect} is no longer automatic
when $N\sim D^6$, though it always holds on square tori. To prove
Proposition~\ref{qn:prop:unitvec}, Sec.~\ref{app:unitvec} resums one- and
two-site spin flips exactly so that the $D^{-4}$ terms cancel.
On the two-hole square torus the per-site excess has sharp leading
coefficient eight: the liminf and limsup as $L\to\infty$ of
$D^6L^{-2}\log\mathcal R$ both tend to $8$ as $D\to\infty$
(Proposition~\ref{amp:prop:dominobarrier}). Even rescaling each of a
fixed partition of bounded blocks by its own positive, open-leg
basis-invariant scalar leaves a second-moment ratio of at least
$\exp(c_B N/D^6)$ for sufficiently large $N$, whenever the rescaled
block squared norms have finite fourth moments (Proposition~\ref{amp:prop:blockbarrier}).

\subsection{Proofs of the four-copy estimates}
Notation is as in Section~\ref{sec:quenched}. Condition~\eqref{eq:aspect}
holds for every square torus, and also for every torus with $N\le D^4$
when $D\ge160$: since $(L_1-6)(L_2-6)\ge0$, we have
$L_1+L_2\le N/6+6$ and $(3/D)^{\min(L_1,L_2)}\le(3/D)^6$, giving
$(N/6+6)(3/D)^6\le121.5D^{-2}+4374D^{-6}<1/60$.

\begin{lemma}[Four-copy identity; proved]
\label{qn:lem:fourcopy}
$\E Y^2=D^{4|E|}Z^{(4)}$, where
\[
 Z^{(4)}=\sum_{\substack{\sigma:V\to S_4\\\sigma_v=\sigma_w=e}}\
 \prod_{xy\in E}D^{-|\sigma_x^{-1}\sigma_y|}
\]
and $|\tau|$, the Cayley distance of $\tau$ from the identity, is four
minus the number of cycles of $\tau$.
\end{lemma}

\begin{proof}
Here $Y^2=(\Tr\Phi\Phi^*)^4$ contains four copies of $\Phi$ and four of
$\overline\Phi$, with each hole joining every ket copy to its own bra
copy. Wick's theorem for the complex Gaussian vector $a_x$ gives
$\E[(a_xa_x^*)^{\otimes4}]=\sum_{\pi\in S_4}P_\pi$ with unit weights,
where $P_\pi$ joins ket copy $j$ to bra copy $\pi(j)$. On a bond whose
ends carry $\sigma_x$ and $\sigma_y$, the four pairs of indices close
$4-|\sigma_x^{-1}\sigma_y|$ loops, each contributing a factor $D$.
\end{proof}

\begin{proof}[Proof of Theorem~\ref{qn:thm:quenched}]
(1) Since $0\le Y-X\le Y$ and $Y>0$ almost surely, the Cauchy--Schwarz
inequality gives
\[
 (\E[Y-X])^2
 =\Bigl(\E\Bigl[\sqrt{(Y-X)/Y}\,\sqrt{(Y-X)Y}\Bigr]\Bigr)^2
 \le\E(1-P)\,\E[(Y-X)Y]\le\E(1-P)\,\E Y^2 .
\]
By Lemma~\ref{lem:replicaidentity} and
Proposition~\ref{amp:prop:rectangularreplica},
$\E[Y-X]=D^{2|E|}(Z_{e,e}-Z_{s,e})\ge\frac67D^{2|E|}Z_{e,e}$, and
$\E Y^2=D^{4|E|}Z^{(4)}$ by Lemma~\ref{qn:lem:fourcopy}. This yields the
first inequality, and the all-$e$ configuration gives $Z_{e,e}\ge1$.

(2) It remains to bound $Z^{(4)}$. Since $|\tau|\ge1$ for $\tau\ne e$, a
configuration $\sigma$ has weight at most $D^{-|H(\sigma)|}$, where
$H(\sigma)$ is the set of bonds whose ends carry different permutations,
viewed as a set of dual edges. A plaquette cannot have exactly one such
bond, so every dual vertex has degree $0$, $2$, $3$, or $4$ in $H$.
Given $H$, the configuration is constant on each connected component of
$(V,E\setminus H)$ and equals $e$ on the component containing $v$. Thus
at most $24^{c(H)-1}$ configurations satisfy $H(\sigma)=H$, where $c(H)$
is the number of components.

(3) For any set $H$ of dual edges, call the components of the primal
graph with the crossed bonds removed its domains. The dual boundary
$\partial A$ of any set of sites is even, since membership changes an
even number of times around each plaquette. Over $\mathbb F_2$, the map
taking a union of domains to its boundary is therefore linear into the
cycle space of $H$. Only the empty and full unions have zero boundary,
by primal connectedness. Comparing dimensions gives
\begin{equation}
 c(H)-1\le\sum_{\gamma}r(\gamma),\qquad
 r(\gamma)=|\gamma|-|V(\gamma)|+1 ,
 \label{qn:eq:domainrank}
\end{equation}
where $\gamma$ ranges over the connected edge components of $H$.
For the disagreement set $H=H(\sigma)$, every vertex in $\gamma$ has
degree between $2$ and $4$, so
$1\le r(\gamma)\le|\gamma|/2+1$. Moreover, $\gamma$ contains a cycle, and
since $L_1,L_2\ge6$, every cycle of the dual torus has at least four
edges; thus $|\gamma|\ge4$.

(4) Since $|H|=\sum_\gamma|\gamma|$ and $H$ is determined by its set of
components,
\[
 Z^{(4)}\le\sum_H\prod_\gamma24^{r(\gamma)}D^{-|\gamma|}
 \le\prod_\gamma\bigl(1+24^{|\gamma|/2+1}D^{-|\gamma|}\bigr)
 \le\exp\Bigl(\sum_\gamma24^{|\gamma|/2+1}D^{-|\gamma|}\Bigr),
\]
the products and the last sum running over all connected sets $\gamma$ of
at least four dual edges. Connected edge sets are connected vertex sets of
the line graph of the dual lattice, which is simple and $6$-regular. The
argument of Lemma~\ref{lem:count}(1), with the $6$-ary tree, shows that at
most $\binom{6\ell}{\ell}/(5\ell+1)\le(6e)^\ell$ connected sets of $\ell$
dual edges contain a given dual edge, so at most $4(6e)^\ell$ contain a
given dual vertex. There are $N$ dual vertices. With
$q=6e\sqrt{24}/D<80/D\le1/2$,
\[
 \sum_\gamma24^{|\gamma|/2+1}D^{-|\gamma|}\le96N\sum_{\ell\ge4}q^\ell
 \le192Nq^4\le192\cdot80^4\,N/D^4<7.9\times10^9\,N/D^4 .
\]
(5) Proposition~\ref{prop:pure} gives
$\norm{\Delta_U(v,w)}_1\ge2(1-P)$.
\end{proof}

The second bound of Theorem~\ref{qn:thm:quenched} is informative only
when $D^4\gtrsim7.9\times10^9N$, which on the $6\times6$ torus means
$D\ge731$; the hypothesis $D\ge160$ serves only to ensure $q\le1/2$ in
step~(4) and~\eqref{eq:aspect} when $N\le D^4$. The constant
$7.9\times10^9$ is crude: the four-copy model has six single-site
excitations of weight $D^{-4}$, one for each transposition, and the
formal low-temperature expansion of both permutation models gives
$\log(Z^{(4)}/Z_{e,e}^2)=(4D^{-4}+8D^{-6}+O(D^{-8}))N$ up to boundary
terms. Exact transfer matrices on cylinders match this expansion once the
cylinder's column-tunneling term is subtracted
(Section~\ref{app:numerics}).

\begin{proof}[Proof of Corollary~\ref{qn:cor:dichotomy}]
(1) Since $D\ge300\cdot36^{1/4}>730\ge31$, Theorem~\ref{fd:thm:main}
applies on the $L_1\times L_2$ torus. Using the unconditioned weights
of~\eqref{fd:eq:unconditioned-graph} with $x'=1-\theta$ bounds
$\E|Q_U(v,w)-1|^s$ by $A(x_s/(1-\theta))^{d(v,w)}$, where
$A=C_{sp'}^{2/p'}2^{s/2}x_s^{-1}$. The constants are uniform in
$D\ge31$: $K_D$ decreases with $D$, and
$C_{q,D}=(2D)^q\Gamma(2D-q)/\Gamma(2D)$ is non-increasing, because the
derivative of its logarithm in $u=2D$ is
$q/u-(\psi(u)-\psi(u-q))\le0$ by the concavity of $\psi$ and
$\psi'(u)\ge1/u$. Hence $x_s$ and $\theta$ are non-increasing in $D$, so
$x_s/(1-\theta)$ is at most its value at $D=31$, which is strictly less
than one. Since $K_D,C_{q,D}\ge1$ (the latter by Jensen's inequality), we
have $x_s\ge2^{-s/2}$; moreover, $C_{sp'}$ in~\eqref{fd:eq:inverse} is
independent of $D$, so $A\le2^sC_{sp'}^{2/p'}$.
Proposition~\ref{prop:cluster}, whose constant depends only on $p=2$,
$s$, and $t$, converts this into the stated bound.
(2) Here $D>730\ge160$, $D^4\ge8.1\times10^9N$, and~\eqref{eq:aspect}
holds, so Theorem~\ref{qn:thm:quenched} applies. For the pure two-hole
state of Proposition~\ref{prop:pure}, with marginal purity $P$ and
Schmidt weights $\lambda_k$, we have
$\norm{\psi\psi^*-\hat\rho_v\otimes\hat\rho_w}_2^2=1-2\sum_k\lambda_k^3+P^2$.
Since $P^2\le\sum_k\lambda_k^3\le P$, this quantity lies between
$(1-P)^2$ and $1$, whence
$\norm{\Delta_U(v,w)}_2^t\ge\norm{\Delta_U(v,w)}_2\ge1-P$; conjugation
preserves the norm.
\end{proof}

The contrast lies in cavity structure, not in tractability. At this bond
dimension the norm also concentrates around its mean, so even the
constant $\E Z$ approximates it to moderate precision
(Proposition~\ref{ld:prop:trivial}, stated there for the square torus).
Replacing Theorem~\ref{qn:thm:quenched} by
Corollary~\ref{qn:cor:unitvec}, part~(2) holds with $0.2697$ in place of
$0.27$ whenever $D\ge200$, $D^6\ge9N$, and~\eqref{eq:aspect} hold, while
the unconditioned estimate above proves part~(1) for every $D\ge31$. That regime includes $N\gg D^4$, where
Proposition~\ref{ld:prop:trivial} does not apply. At fixed $D$, the
contrast remains numerical (Section~\ref{sec:ampnumerics}).

\begin{proof}[Proof of Proposition~\ref{qn:prop:barrier}]
Because $\Phi$ is linear in each $a_x$, we have
$Y=\prod_{x\in U}r_x^4\,Y'$. The norm $r_x$ is independent of the
direction $u_x$, and $r_x^2$ follows the $\mathrm{Gamma}(n)$ law, so
$\E r_x^4=n(n+1)$ and $\E r_x^8=n(n+1)(n+2)(n+3)$. This yields the
identity; combining $\E Y'^2\ge(\E Y')^2$ with
$(n+2)(n+3)\ge n(n+1)(1+4/n)$ gives the bound.
\end{proof}

Thus the lower bound of Theorem~\ref{qn:thm:quenched}, namely
$\frac{36}{49}(\E Y)^2/\E Y^2$, becomes exponentially small once
$N\gg D^4$. The obstruction in Proposition~\ref{qn:prop:barrier} stems
from fluctuations of the site norms, to which $P$ is blind. Since $\Phi$
is multilinear in the $a_x$, we have $X=\prod_{x\in U}r_x^4\,X'$ with
$X'$ built from the unit vectors $u_x$; hence $P=X'/Y'$, and step~(1) of
the proof of Theorem~\ref{qn:thm:quenched} applies verbatim to $X'$ and
$Y'$. For $u$ uniform on the unit sphere of $\mathbb C^n$,
$\E[(uu^*)^{\otimes k}]=c_k\sum_{\pi\in S_k}P_\pi$ with
$c_k=1/(n(n+1)\cdots(n+k-1))$, so the Wick computations of
Lemmas~\ref{lem:replicaidentity} and~\ref{qn:lem:fourcopy} pick up a
factor $c_k$ at each site of $U$. Consequently
$\E X'/\E Y'=Z_{s,e}/Z_{e,e}$ and
\[
 \frac{\E Y'^2}{(\E Y')^2}=\mathcal R:=\Bigl(\frac{c_4}{c_2^2}\Bigr)^{N-2}
 \frac{Z^{(4)}}{Z_{e,e}^2} .
\]
The single-site term cancels in $\mathcal R$, leaving a formal excess of
$8D^{-6}$ per site, consistent with the exact transfer matrices
(Table~\ref{tab:secondmoment}). Proposition~\ref{qn:prop:unitvec}
establishes the corresponding upper bound rigorously.

\begin{proof}[Proof of Corollary~\ref{qn:cor:unitvec}]
Applying step~(1) of the proof of Theorem~\ref{qn:thm:quenched} to $X'$
and $Y'$ gives $\E(1-P)\ge(1-Z_{s,e}/Z_{e,e})^2/\mathcal R$, and
$Z_{s,e}/Z_{e,e}=\E X/\E Y<1/7$ by Proposition~\ref{amp:prop:rectangularreplica}.
Proposition~\ref{qn:prop:unitvec} then gives the first claim. If
$D\ge200$ and $D^6\ge9N$, then $C(D)ND^{-6}\le C(200)/9<1$, so
$\frac{36}{49}e^{-1.002}>0.2697$. Finally, Proposition~\ref{prop:pure}
gives $\norm{\Delta_U(v,w)}_1\ge2(1-P)$.
\end{proof}

Unlike in Theorem~\ref{qn:thm:quenched}, condition~\eqref{eq:aspect} is
not automatic when $N$ is of order $D^6$; it holds on every square torus.

\subsection{Accuracy and contraction cost}
For exact contraction at growing bond dimension $D=\mathrm{poly}(N)$,
average-case \#P-hardness of the norm is established in~\cite{sm:haferkamp}
(building on the worst-case hardness of~\cite{sm:schuch}), including under
exponentially small additive error with stronger model assumptions, whereas
polynomial relative precision was left open. On the overlapping range
$N^{1/4+\delta}\lesssim D\le N^\beta$, Theorem~\ref{ld:thm:perimeterpoly}
gives a polynomial-time relative norm approximation (up to input
discretization, with inverse-polynomial failure probability), separating exact
evaluation from relative approximation on the same ensemble. For amplitudes,
the replica heuristic predicts an easy-to-hard transition~\cite{sm:gonzalez} near
$D\approx2$~\cite{sm:levyclark}; on the finite cylinders tested, the measured
gaps are consistent with critical scaling at $D=2$ and volume-law scaling at
$D=3,9,12$ (Sec.~\ref{app:numerics}).

Random stabilizer networks on the square lattice give a different ensemble
for comparison, with an area law at $D=2$ and a volume law at prime
$D\ge3$~\cite{sm:yangstab}.
Non-locality is not hardness. At a critical point, the entanglement of
the boundary state grows only logarithmically with its length, as Levy
and Clark observe at $D=2$~\cite{sm:levyclark}. If the R\'enyi entropies of
index below one also grow logarithmically, a matrix-product approximation
of fixed accuracy needs only polynomial bond
dimension~\cite{sm:verstraetecirac}, so boundary-MPS contraction of the
$D=2$ amplitude may well be efficient in practice. Whether it yields a
relative approximation remains open: truncation controls the boundary
state in norm, whereas the amplitude is a single overlap that can be
atypically small. In the volume-law phase, which our data place at
$D=3$~\cite{sm:vasseur,sm:levyclark}, the entanglement grows linearly with
length and the required bond dimension grows exponentially. That phase,
rather than $D=2$, is where no efficient method is known.

\section{Quenched non-locality with unit site vectors}
\label{app:unitvec}

This section proves Proposition~\ref{qn:prop:unitvec}. Throughout, $p=1$,
$D\ge10$, the torus is $L_1\times L_2$ with $L_1,L_2\ge6$, $N=L_1L_2$, and
$E$ is its set of $2N$ edges. The holes $v\ne w$ are fixed and
$U=V\setminus\{v,w\}$. The proof does not require $v$ and $w$ to be
non-adjacent; that assumption enters Corollary~\ref{qn:cor:unitvec} only
through Proposition~\ref{amp:prop:rectangularreplica}. Condition~\eqref{eq:aspect}
is used only for straight loops around the torus. As in
Section~\ref{sec:quenched}, $n=D^4$ and $c_k=1/(n(n+1)\cdots(n+k-1))$. Set
\[
 \kappa=6+11D^{-1}+6D^{-2},\quad
 q=3D^{-1}+3\kappa^{1/2}D^{-3/2}+\kappa D^{-2},\quad
 q_0=6D^{-1}+4\kappa^{1/2}D^{-3/2}+\kappa D^{-2},
\]
\[
 t_7=D^{-8}\bigl(30+60D^{-2}+72D^{-4}+182D^{-6}+72D^{-8}+60D^{-10}
 +30D^{-12}\bigr),
\]
and
\begin{equation}
 C(D)=8+D^6B(D),
 \label{uv:eq:CD}
\end{equation}
where
\[
 B(D)=34D^{-8}+64D^{-10}+150D^{-12}+12D^{-18}+2t_7+2\kappa^2D^{-8}
 +\frac{\kappa q_0q^7}{8(1-q)} .
\]
Notation is local to this section. In particular, $q$ and $q_0$ are not
the $q$ of step~(4) of the proof of Theorem~\ref{qn:thm:quenched}.

\subsection{Contours and domains}

Write $d(g,h)=|g^{-1}h|$ for the Cayley distance on $S_4$. It is left
invariant, $d(kg,kh)=d(g,h)$, and $d(g,h)\ge1$ for $g\ne h$. The group
$S_4$ has $6$, $11$ and $6$ elements of length $1$, $2$ and $3$, so
\[
 \mu_k:=\sum_{h\ne e}D^{-k|h|}=6D^{-k}+11D^{-2k}+6D^{-3k},
 \qquad\kappa=D\mu_1 .
\]
Let $\Sigma$ be the set of maps $\sigma:V\to S_4$ with $\sigma_v=\sigma_w=e$,
and set $\mathrm{wt}(\sigma)=\prod_{xy\in E}D^{-d(\sigma_x,\sigma_y)}$, so that
$Z^{(4)}=\sum_{\sigma\in\Sigma}\mathrm{wt}(\sigma)$.

On the dual square torus $T^*$, write $V(H)$ for the endpoints of $H$
and use the domains and cycle ranks of~\eqref{qn:eq:domainrank}.
Each primal site occupies one face of $T^*$ with four dual corners.
For $H(\sigma)=\{(xy)^*:\sigma_x\ne\sigma_y\}$ put
$L(H)=\sum_{\sigma\in\Sigma:\,H(\sigma)=H}\mathrm{wt}(\sigma)$, so that
$Z^{(4)}=\sum_HL(H)$. For $A\subseteq V$, let $\partial A$ be the set of
dual edges $(xy)^*$ with exactly one of $x,y$ in $A$.

\begin{lemma}[Boundaries are even]
\label{uv:lem:even}
For every $A\subseteq V$, every dual vertex has even degree in
$\partial A$, and $\partial A=\emptyset$ only if $A=\emptyset$ or $A=V$.
\end{lemma}

\begin{proof}
These are the plaquette parity and connectedness used in~\eqref{qn:eq:domainrank}.
\end{proof}

\begin{lemma}[No bridges; domain count]
\label{uv:lem:bridges}
(a) If $L(H)>0$, every component of $H$ is $2$-edge-connected and has all
vertex degrees in $\{2,3,4\}$.
(b) For every $H$, $c(H)-1\le\sum_\gamma r(\gamma)$, where the sum runs
over the components $\gamma$ of $H$.
\end{lemma}

\begin{proof}
(a) Let $H=H(\sigma)$ with $\sigma\in\Sigma$, let $\epsilon=(xy)^*\in H$,
and set $A=\{z\in V:\sigma_z=\sigma_x\}$. Every edge of $\partial A$ joins
sites with different labels, so $\partial A\subseteq H$, and
$\epsilon\in\partial A$ because $\sigma_y\ne\sigma_x$. In a graph where
every vertex has even degree, no edge is a bridge, since removing a bridge
would leave a component with a single vertex of odd degree. By
Lemma~\ref{uv:lem:even} this applies to $\partial A$, so $\epsilon$ lies on
a cycle of $\partial A\subseteq H$ and is not a bridge of $H$. An edge
incident to a vertex of degree~$1$ would be a bridge, and $T^*$ is
$4$-regular.

(b) This is~\eqref{qn:eq:domainrank}.
\end{proof}

\begin{lemma}[Domain-tree bound]
\label{uv:lem:tree}
For every $H$,
$L(H)\le\kappa^{c(H)-1}D^{-|H|}\le\prod_\gamma\kappa^{r(\gamma)}D^{-|\gamma|}$.
\end{lemma}

\begin{proof}
Assume $L(H)>0$ and write $c=c(H)$. A configuration $\sigma$ with
$H(\sigma)=H$ takes a constant value $g_f$ on each domain $f$, and for
every $(xy)^*\in H$ the sites $x$ and $y$ lie in different domains. Let
$\mathfrak D$ be the multigraph on the domains with one edge for each
$(xy)^*\in H$ joining the domains of $x$ and $y$; $\mathfrak D$ is
connected because the torus is. Fix a spanning tree of $\mathfrak D$
rooted at the domain $f_0$ of $v$, and write $p(f)$ for the parent of $f$.
Then $g_{f_0}=e$ and $g_f\ne g_{p(f)}$. Each of the $|H|-c+1$ edges of $H$
outside the tree has weight at most $D^{-1}$, so
\[
 \mathrm{wt}(\sigma)\le D^{-(|H|-c+1)}\prod_{f\ne f_0}D^{-d(g_{p(f)},g_f)} .
\]
Summing over all $(g_f)_{f\ne f_0}$ with $g_f\ne g_{p(f)}$ and dropping
every other constraint, including $\sigma_w=e$, we evaluate the sum from
the leaves inwards; by left invariance each factor contributes
$\sum_{g\ne g'}D^{-d(g',g)}=\mu_1$. Hence
$L(H)\le\mu_1^{c-1}D^{-|H|+c-1}=\kappa^{c-1}D^{-|H|}$. The second
inequality follows from Lemma~\ref{uv:lem:bridges}(b), $\kappa\ge1$ and
$|H|=\sum_\gamma|\gamma|$.
\end{proof}

The bound sums over all $24$ labels of every domain other than $f_0$. For
example, when the holes are non-adjacent, a background $\tau\ne e$ pinned
to $e$ only at $v$ and $w$ has contour $\square_v\cup\square_w$ (defined
below), and all such configurations together have weight at most
$\kappa^2D^{-8}$.

\subsection{Squares, domino cycles and thetas}

There are three kinds of special shapes:
\begin{itemize}
 \item for a site $x$, the square $\square_x$, formed by the four dual
 edges around $x$, with interior $I(\square_x)=\{x\}$;
 \item for an edge $xy$, the domino cycle $\boxminus_{xy}$, formed by the
 duals of the six edges with exactly one endpoint in $\{x,y\}$, with
 interior $I(\boxminus_{xy})=\{x,y\}$;
 \item the theta $\theta_{xy}=\boxminus_{xy}\cup\{(xy)^*\}$, with interior
 $I(\theta_{xy})=\{x,y\}$.
\end{itemize}
A special shape $\gamma$ is hole-free if $I(\gamma)\cap\{v,w\}=\emptyset$.
Its ring $R(\gamma)$ is the set of sites outside $I(\gamma)$ at
$\ell^\infty$-distance $1$ from $I(\gamma)$: $8$ sites for a square and
$10$ for a domino cycle or a theta. Since $L_1,L_2\ge6$, the neighborhood
of $I(\gamma)$ is identical to that in $\mathbb Z^2$, and one checks
directly:
\begin{itemize}
 \item[(R1)] $R(\gamma)$ is a cycle of the torus, every site of
 $I(\gamma)$ has all four corners in $V(\gamma)$, and every site of
 $R(\gamma)$ has a corner in $V(\gamma)$;
 \item[(R2)] the dual edges incident to $V(\gamma)$ are the edges of
 $\gamma$, the middle edge $(xy)^*$ for a domino cycle, and the duals of
 the $8$ or $10$ edges of the cycle $R(\gamma)$, each having exactly one
 endpoint in $V(\gamma)$;
 \item[(R3)] every neighbor of a site in $I(\gamma)$ lies in
 $I(\gamma)\cup R(\gamma)$, and the edges between $I(\gamma)$ and
 $R(\gamma)$ are dual to the edges of $\gamma$ other than $(xy)^*$.
\end{itemize}
The shapes carry the weights
\[
 \lambda(\square_x)=\mu_4,\qquad\lambda(\boxminus_{xy})=\mu_6,\qquad
 \lambda(\theta_{xy})=\sum_{\substack{g,h\ne e\\ g\ne h}}
 D^{-3|g|-3|h|-|g^{-1}h|}=t_7 .
\]
The last identity is an exact computation (\path{uv_constants.py}). Its
leading term $30D^{-8}$ comes from ordered pairs of distinct
transpositions, for which $g^{-1}h$ is even and nontrivial and hence
$|g^{-1}h|=2$.

\begin{lemma}[Fill-in]
\label{uv:lem:fillin}
For a set $H$ of dual edges, let $\mathcal S(H)$ be the set of components
of $H$ that are hole-free special shapes, and set
$H_1=H\setminus\bigcup\mathcal S(H)$. Then
\[
 L(H)=L(H_1)\prod_{\gamma\in\mathcal S(H)}\lambda(\gamma).
\]
Moreover, the map $H\mapsto(H_1,\mathcal S(H))$ is a bijection onto the
pairs $(H_1,\mathcal S)$ in which $H_1$ has no hole-free special component
and $\mathcal S$ is a family of pairwise vertex-disjoint hole-free special
shapes, each vertex-disjoint from $V(H_1)$.
\end{lemma}

\begin{proof}
The bijection follows because $H=H_1\cup\bigcup\mathcal S(H)$, and any
special shape vertex-disjoint from the rest of $H$ is a component of $H$.

Now suppose $H(\sigma)=H$ and $\gamma\in\mathcal S(H)$. Every edge of $H$
incident to $V(\gamma)$ belongs to $\gamma$, so by~(R2) no edge of the
cycle $R(\gamma)$ is dual to an edge of $H$; hence $\sigma$ takes a
constant value $\tau_\gamma$ on $R(\gamma)$. By~(R3), every site of
$I(\gamma)$ carries a label different from $\tau_\gamma$. For a domino
cycle the middle edge is absent from $H$, so $\sigma_x=\sigma_y$; for a
theta, $\sigma_x\ne\sigma_y$.

Define $\sigma'$ by setting $\sigma'=\tau_\gamma$ on $I(\gamma)$ for every
$\gamma\in\mathcal S(H)$. For distinct $\gamma,\gamma'\in\mathcal S(H)$ we
have $V(\gamma)\cap V(\gamma')=\emptyset$, so by~(R1) $I(\gamma)$ is
disjoint from $I(\gamma')\cup R(\gamma')$, and these changes do not
interfere. Because the shapes are hole-free, $\sigma'\in\Sigma$. By~(R3),
the edges whose endpoint agreement changes are precisely the duals of the
edges of the shapes in $\mathcal S(H)$, so $H(\sigma')=H_1$ and
\[
 \mathrm{wt}(\sigma)=\mathrm{wt}(\sigma')\prod_{\gamma\in\mathcal S(H)}
 \omega_\gamma ,
\]
where the local weight $\omega_\gamma$ is $D^{-4d(\tau_\gamma,g)}$ for a
square with interior label $g$, $D^{-6d(\tau_\gamma,g)}$ for a domino
cycle with common interior label $g$, and
$D^{-3d(\tau_\gamma,g_x)-3d(\tau_\gamma,g_y)-d(g_x,g_y)}$ for a theta with
interior labels $g_x,g_y$.

Conversely, given $\sigma'\in\Sigma$ with $H(\sigma')=H_1$, every
$\gamma\in\mathcal S(H)$ satisfies $V(\gamma)\cap V(H_1)=\emptyset$, so
by~(R2) and~(R3) $\sigma'$ is constant on $I(\gamma)\cup R(\gamma)$.
Inserting admissible interior labels (different from the ring label, equal
to each other on a domino cycle, and distinct on a theta) produces a
configuration $\sigma$ with $H(\sigma)=H$. Thus
$\sigma\mapsto(\sigma',(\sigma|_{I(\gamma)})_{\gamma\in\mathcal S(H)})$ is
a bijection onto the corresponding product set, and summing $\omega_\gamma$
over the admissible labels yields $\lambda(\gamma)$ by left invariance.
\end{proof}

\begin{lemma}[Product bound]
\label{uv:lem:product}
Let $\mathcal C$ be the set of nonempty dual edge sets $\gamma$ for which
$(V(\gamma),\gamma)$ is connected and $2$-edge-connected, let $\mathcal C_1$
be $\mathcal C$ with the hole-free special shapes removed, and set
$\rho(\gamma)=\kappa^{r(\gamma)}D^{-|\gamma|}$. Then
\[
 Z^{(4)}\le\prod_{\gamma\ \text{hole-free special}}\bigl(1+\lambda(\gamma)\bigr)
 \cdot\prod_{\gamma\in\mathcal C_1}\bigl(1+\rho(\gamma)\bigr).
\]
\end{lemma}

\begin{proof}
By Lemma~\ref{uv:lem:fillin},
$Z^{(4)}=\sum_{H_1}L(H_1)\sum_{\mathcal S}\prod_{\gamma\in\mathcal S}
\lambda(\gamma)$, where the inner sum runs over the families compatible
with $H_1$. Dropping the compatibility constraints bounds the inner sum by
the first product. If $L(H_1)>0$, the components of $H_1$ lie in
$\mathcal C_1$ by Lemma~\ref{uv:lem:bridges}(a), and $H_1$ is determined
by its set of components. By Lemma~\ref{uv:lem:tree},
\[
 \sum_{H_1}L(H_1)\le\sum_{\mathcal A\subseteq\mathcal C_1}
 \prod_{\gamma\in\mathcal A}\rho(\gamma)
 =\prod_{\gamma\in\mathcal C_1}\bigl(1+\rho(\gamma)\bigr).\qedhere
\]
\end{proof}

\subsection{Small contours}

\begin{lemma}[Classification]
\label{uv:lem:classify}
Every $\gamma\in\mathcal C$ with $m=|V(\gamma)|\le7$ is one of the
following:
\begin{itemize}
 \item[(a)] a square ($m=|\gamma|=4$, $r=1$);
 \item[(b)] a domino cycle ($m=|\gamma|=6$, $r=1$);
 \item[(c)] a theta ($m=6$, $|\gamma|=7$, $r=2$);
 \item[(d)] a figure-eight $\square_x\cup\square_{x'}$ with $x'$ a
 diagonal neighbor of $x$---two squares sharing one corner ($m=7$,
 $|\gamma|=8$, $r=2$);
 \item[(e)] a straight loop, that is, the dual edges along one row or one
 column of $T^*$, when its length $L_1$ or $L_2$ is $6$ or $7$
 ($m=|\gamma|$, $r=1$).
\end{itemize}
On the square lattice or on this torus, any nonempty site boundary
of at most six edges encloses a singleton or an adjacent pair,
up to taking the complement.
\end{lemma}

\begin{proof}
We use two facts about $T^*$.
\begin{itemize}
 \item[(F1)] A closed walk in $T^*$ lifts to a walk in $\mathbb Z^2$ from
 some $z$ to $z+(aL_1,bL_2)$ with integers $a,b$. Its length $\ell$
 satisfies $\ell\ge|a|L_1+|b|L_2$ and $\ell\equiv aL_1+bL_2\pmod2$. Thus a
 closed walk with $(a,b)=(0,0)$ has even length, and a cycle with
 $(a,b)=(0,0)$ lifts to a cycle in $\mathbb Z^2$. If $(a,b)\ne(0,0)$ and
 $\ell\le7$, then $L_1,L_2\ge6$ forces $(a,b)=(\pm1,0)$ or $(0,\pm1)$,
 parity forces $\ell=L_1$ or $\ell=L_2$, and a closed walk of $L_1$ steps
 with horizontal displacement $L_1$ is a straight loop (and likewise for
 $L_2$). In particular, every closed walk of odd length at most $7$ is a
 straight loop of length $7$, no closed walk has length $3$ or $5$, and
 every cycle has length at least $4$.
 \item[(F2)] A planar cycle of length $\ell$ in a bounding rectangle of
 sides $a,b$ has $2(a+b)\le\ell$. Thus the $4$-cycles are unit squares and
 the $6$-cycles are domino boundaries, whose vertex sets are $2\times3$ blocks.
 A vertex outside a unit square is adjacent to at most one of its corners,
 and a vertex outside a $2\times3$ block is adjacent to at most one of its
 vertices. Because $L_1,L_2\ge6$, any two vertices of such a square or
 block have the same distance and the same common neighbors in $T^*$ as in
 $\mathbb Z^2$, so these properties carry over to $T^*$.
\end{itemize}

A site boundary is even at every dual vertex and hence decomposes into
edge-disjoint simple cycles. At most six edges allow only one cycle.
On the torus it bounds a union of dual faces, so its mod-two homology is
zero, excluding the straight loops in~(F1). Now (F2) gives the asserted
singleton or adjacent pair, up to complementation.

Every $\gamma\in\mathcal C$ can be built from any of its cycles $C_0$ by
adding ears one at a time: paths whose internal vertices are new and whose
endpoints lie in the current graph, either distinct (open ears) or equal
(closed ears). Indeed, if the current subgraph $\gamma'$ is not all of
$\gamma$, connectedness gives an edge of $\gamma\setminus\gamma'$ with an
endpoint $u\in V(\gamma')$. Since this edge is not a bridge, it lies on a
cycle of $\gamma$; following that cycle from $u$ through the edge until it
first returns to $V(\gamma')$ produces an ear. An ear with $j$ internal
vertices increases $m$ by $j$; an open ear with $j=0$ is a chord, and a
closed ear with $j$ internal vertices is a cycle of length $j+1$, which
forces $j\ge3$ by~(F1).

By~(F1) and~(F2), $\gamma$ contains a cycle $C_0$ of length at most $7$
that is a square, a domino boundary, or a straight loop of length $6$ or
$7$.

\emph{$C_0$ a straight loop of length $7$.} Then $m=7$, so only chords can
be added, and a straight loop has none. This gives case~(e).

\emph{$C_0$ a straight loop of length $6$.} It has no chords, and a vertex
off its row or column has at most one neighbor on it, so there is no ear
with $j=1$. Ears with $j\ge2$ give $m\ge8$. This gives case~(e).

\emph{$C_0$ a domino boundary.} The only chord is the middle edge, which
gives the theta, and the $2\times3$ block spans no further edges. By~(F2)
there is no ear with $j=1$, and ears with $j\ge2$ give $m\ge8$. This gives
cases~(b) and~(c).

\emph{$C_0$ a square.} It has no chords, and by~(F2) there is no ear with
$j=1$. Let the first ear have endpoints $a$ and $b$.
\begin{itemize}
 \item An open ear with $j=2$ and adjacent endpoints forms, with the edge
 $ab$, a $4$-cycle, hence a square sharing $ab$ with $C_0$; their union is
 a theta. With opposite endpoints it forms, together with a path of length
 $2$ in $C_0$, a closed walk of length $5$, which is impossible.
 \item An open ear with $j=3$ and adjacent endpoints gives a closed walk of
 length $5$. With opposite endpoints it forms, together with a path $a,c,b$
 in $C_0$, a $6$-cycle that turns at $c$. This cycle is not a straight
 loop, so by~(F1) it lifts to $\mathbb Z^2$. Lifting $C_0$ to the unit
 square at the origin with $a=(0,0)$ and $b=(1,1)$, the ear becomes a
 four-step path from $a$ to $b$ avoiding $(1,0)$ and $(0,1)$. Its first
 step goes to $(-1,0)$ or $(0,-1)$; by symmetry, take $(-1,0)$. The
 remaining three steps consist of two steps right and one step up: stepping
 right first returns to $(0,0)$, while stepping up first visits $(-1,1)$
 and then $(0,1)$. Hence no such ear exists.
 \item A closed ear with $j=3$ is a $4$-cycle through one corner of $C_0$,
 hence a square sharing a single corner with $C_0$: the figure-eight, with
 $m=7$.
\end{itemize}
Neither the theta nor the figure-eight spans any further edges. By~(F2),
the theta admits no ear with $j=1$, and further ears with $j\ge2$ would
give $m\ge8$. This gives cases~(a), (c) and~(d).

Exhaustive enumeration with \path{classify.py} confirms this list on the
$6\times6$, $6\times7$, $6\times8$, $7\times7$, $7\times8$ and $9\times9$
tori. Because a connected set of at most seven dual vertices cannot wrap
around a direction of length at least $8$, these tori cover every case;
straight loops of both lengths occur on the $6\times7$ torus.
\end{proof}

\subsection{Large contours}

\begin{lemma}[Exploration bound]
\label{uv:lem:explore}
Let $\nu_0$ be a dual vertex and $m\ge1$. The sum of $\rho(\gamma)$ over
all connected sets $\gamma$ of dual edges with $\nu_0\in V(\gamma)$,
$|V(\gamma)|=m$ and all vertex degrees at least $2$ is at most
$\kappa q_0q^{m-1}$.
\end{lemma}

\begin{proof}
Since $\sum_{\nu\in V(\gamma)}(\deg_\gamma\nu-2)/2=|\gamma|-m
=r(\gamma)-1$,
\[
 \rho(\gamma)=\kappa\prod_{\nu\in V(\gamma)}f(\deg_\gamma\nu),\qquad
 f(2)=D^{-1},\quad f(3)=\kappa^{1/2}D^{-3/2},\quad f(4)=\kappa D^{-2}.
\]
Explore $\gamma$ breadth-first from $\nu_0$, using fixed orderings of the
dual vertices and of the edges incident to each vertex: remove the first
vertex $\nu$ from the queue, record the set $S_\nu$ of edges of $\gamma$
incident to $\nu$, and append the newly reached endpoints to the queue in
the fixed order. Because the queue can be reconstructed from
$(S_{\nu_1},\dots,S_{\nu_m})$, the record determines $\gamma$, and distinct
$\gamma$ yield distinct records. At the first step there are $\binom4k$
choices for $S_{\nu_1}$ with $|S_{\nu_1}|=k$. At each subsequent step, the
edges of $\gamma$ between $\nu$ and already removed vertices form a known
set $K$ with $|K|\ge1$, while all other edges from $\nu$ to removed
vertices are known to be absent; thus there are at most
$\binom{4-|K|}{k-|K|}\le\binom3{k-1}$ choices for $S_\nu$ with
$|S_\nu|=k$. Summing over records step by step yields at most
$\kappa q_0q^{m-1}$, since $q_0=\sum_k\binom4kf(k)$ and
$q=\sum_k\binom3{k-1}f(k)$ for $k\in\{2,3,4\}$.
\end{proof}

\subsection{Upper bound on \texorpdfstring{$Z^{(4)}$}{Z(4)}}

The first product in Lemma~\ref{uv:lem:product} runs over $N-2$ squares,
at most $2N$ domino cycles and at most $2N$ thetas. Using
$\log(1+x)\le x$, its logarithm is at most $(N-2)\mu_4+2N(\mu_6+t_7)$.

By Lemma~\ref{uv:lem:classify}, the contours in $\mathcal C_1$ with at
most seven dual vertices are:
\begin{itemize}
 \item the special shapes whose interior contains a hole---at most $2$
 squares, $8$ domino cycles and $8$ thetas---with total $\rho$ at most
 $2\kappa D^{-4}+8\kappa D^{-6}+8\kappa^2D^{-7}$;
 \item the $2N$ figure-eights, with total $\rho$ equal to
 $2N\kappa^2D^{-8}$;
 \item the straight loops, which exist only if $L=\min(L_1,L_2)\le7$, with
 total $\rho$ at most $\Lambda=(L_1+L_2)\kappa D^{-L}$.
\end{itemize}
Lemma~\ref{uv:lem:explore} applies directly on $T^*$ and therefore covers
all contours with $m\ge8$, winding ones included. Counting each contour
once from each of its $m$ vertices gives
\[
 \sum_{\gamma\in\mathcal C_1,\ m\ge8}\rho(\gamma)
 \le\sum_{m\ge8}\frac1m\sum_{\nu_0}
 \sum_{\substack{\gamma\ni\nu_0\\|V(\gamma)|=m}}\rho(\gamma)
 \le N\sum_{m\ge8}\frac{\kappa q_0q^{m-1}}m
 \le N\frac{\kappa q_0q^7}{8(1-q)} .
\]
Here $q<1$, since $q$ decreases with $D$ and $q(10)<0.626$.
Under~\eqref{eq:aspect}, $(L_1+L_2)D^{-L}\le3^{-L}/60\le3^{-6}/60$, so
$\Lambda\le\kappa/43740<1.7\times10^{-4}$. Without~\eqref{eq:aspect},
$(L_1-6)(L_2-6)\ge0$ gives $L_1+L_2\le N/6+6$, so
$\Lambda\le\frac\kappa6ND^{-6}+6\kappa D^{-6}$. Applying
$\log(1+x)\le x$ yields
\begin{equation}
 \log Z^{(4)}\le(N-2)\mu_4+2N(\mu_6+t_7)+2\kappa D^{-4}+8\kappa D^{-6}
 +8\kappa^2D^{-7}+2N\kappa^2D^{-8}+\Lambda+N\frac{\kappa q_0q^7}{8(1-q)} .
 \label{uv:eq:upper}
\end{equation}

\subsection{Lower bound on \texorpdfstring{$Z_{e,e}$}{Z(e,e)}}

\begin{lemma}[Hard-core lower bound]
\label{uv:lem:hardcore}
\[
 \log Z_{e,e}\ge(N-2)\bigl(D^{-4}-4.5D^{-8}-16D^{-10}\bigr)
 +(2N-8)\bigl(D^{-6}-8D^{-10}-24.5D^{-12}\bigr).
\]
\end{lemma}

\begin{proof}
Give monomers and nearest-neighbor dimers in $U$ respective activities
$a,b\ge0$, with compatibility at graph distance at least two. Let
$\Xi(t)$ be their partition function with each activity $z_Q$ scaled by
$t\in[0,1]$. Differentiating the sum over families $I$ gives
$\frac{d}{dt}\log\Xi(t)=\sum_Q z_Q\Pr_t(I\cap N[Q]=\varnothing)$,
where $N[Q]$ includes $Q$ and all polymers incompatible with it.
Removing an occupied polymer $P$ gives $\Pr_t(P\in I)\le t z_P$.
Before removing the pins, $N[Q]$ contains five sites and 16 incident edges
for a monomer, eight sites and 23 incident edges for a dimer. Integrating
the union bound with $\tfrac12\sum_{P\in N[Q]}z_P\le4a+16b$ gives
\begin{equation}
 \log\Xi(1)\ge \bigl[(N-2)a+M_U b\bigr](1-4a-16b),
 \label{uv:eq:monomerdimerlower}
\end{equation}
where $M_U=2N-8$ for nonadjacent pins and $2N-7$ for adjacent pins.

Take $a=D^{-4}$ and $b=D^{-6}$. Each compatible family gives a distinct
configuration of Lemma~\ref{lem:replicaidentity}, equal to $s$ on its
union and $e$ elsewhere. Its disjoint boundaries give the product of the
activities, so $Z_{e,e}\ge\Xi(1)$. For $D\ge10$, $1-4a-16b>0$.
Using $M_U\ge2N-8$ and expanding~\eqref{uv:eq:monomerdimerlower}
implies the stated coefficients.
\end{proof}

\subsection{Proof of Proposition~\ref{qn:prop:unitvec}}

Write $\log\mathcal R=(N-2)\log(c_4/c_2^2)+\log Z^{(4)}-2\log Z_{e,e}$.

\emph{Single sites.} Since $c_4/c_2^2=n(n+1)/((n+2)(n+3))
=1-2(2n+3)/((n+2)(n+3))$,
\[
 \log\frac{c_4}{c_2^2}\le-\frac{2(2n+3)}{(n+2)(n+3)}
 =-\frac4n+\frac{2(7n+12)}{n(n+2)(n+3)}
 \le-\frac4n+\frac{14}{n^2}+\frac{24}{n^3}.
\]
With $\mu_4=6/n+11/n^2+6/n^3$ from~\eqref{uv:eq:upper} and the monomer
term of Lemma~\ref{uv:lem:hardcore}, the coefficient of $N-2$ in
$\log\mathcal R$ is at most
\[
 \Bigl(-\frac4n+\frac{14}{n^2}+\frac{24}{n^3}\Bigr)
 +\Bigl(\frac6n+\frac{11}{n^2}+\frac6{n^3}\Bigr)
 -2\Bigl(\frac1n-\frac{4.5}{n^2}-16D^{-10}\Bigr)
 =34D^{-8}+32D^{-10}+30D^{-12}.
\]
The $D^{-4}$ terms cancel exactly ($-4+6-2=0$). The coefficient is
positive, so $N-2$ may be replaced by $N$.

\emph{Domino cycles and thetas.} Using
$(2N-8)(8D^{-10}+24.5D^{-12})\le2N(8D^{-10}+24.5D^{-12})$,
\begin{multline*}
 2N(\mu_6+t_7)-2(2N-8)\bigl(D^{-6}-8D^{-10}-24.5D^{-12}\bigr)\\
 \le8ND^{-6}+N\bigl(32D^{-10}+120D^{-12}+12D^{-18}+2t_7\bigr)+16D^{-6}.
\end{multline*}
The coefficient of $D^{-6}$ is $12-4=8$.

\emph{Total.} Adding the remaining terms of~\eqref{uv:eq:upper},
\[
 \log\mathcal R\le8ND^{-6}+NB(D)+b(D)+\Lambda,\qquad
 b(D)=2\kappa D^{-4}+8\kappa D^{-6}+8\kappa^2D^{-7}+16D^{-6},
\]
with $B(D)$ as in~\eqref{uv:eq:CD}. The function $b$ decreases with $D$ and
satisfies $b(10)<1.55\times10^{-3}$, so under~\eqref{eq:aspect} we have
$b+\Lambda<1.72\times10^{-3}<0.002$, proving the bound with
$C(D)=8+D^6B(D)$. Without~\eqref{eq:aspect},
$b+6\kappa D^{-6}<1.59\times10^{-3}$, and the term $\frac\kappa6ND^{-6}$
adds $\kappa/6\le1.2$ to $C(D)$.

\emph{Properties of $C(D)$.} Every term of $D^6B(D)$ is nonincreasing in
$D$: $\kappa$, $Dq$, $Dq_0$ and $q$ all decrease, $D^6\kappa q_0q^7
=\kappa(Dq_0)(Dq)^5q^2$, and $D^6t_7$ is a polynomial in $D^{-1}$ with
positive coefficients; hence $C$ is nonincreasing. Likewise, every term of
$D^2(C(D)-8)=D^8B(D)$ is nonincreasing, and as $D\to\infty$ we have
$\kappa\to6$, $Dq\to3$ and $Dq_0\to6$, so
\[
 D^2\bigl(C(D)-8\bigr)\to34+60+72+\frac{6\cdot6\cdot3^7}8=10007.5 .
\]
Convergence is slow because $Dq=3+3\kappa^{1/2}D^{-1/2}+\kappa D^{-1}$
approaches $3$ at rate $D^{-1/2}$. Substitution in~\eqref{uv:eq:CD}
gives the finite-$D$ bounds in Proposition~\ref{qn:prop:unitvec}.

\paragraph{Finite checks for unit site vectors.}\leavevmode\label{app:unitvecchecks}
The full $S_4$ column transfer has at least $24^6$ states for
$L_1,L_2\ge6$. The companion verification scripts therefore
test the ingredients of Proposition~\ref{qn:prop:unitvec}.
\path{uv_constants.py} checks the $S_4$ length counts, $\mu_k$, $\kappa$,
$t_7$, left invariance and the identities for $c_4/c_2^2$ in exact
arithmetic. At 120-digit precision, \path{uv_final.py} evaluates
$C(D)$, $b(D)$ and the bounds on $\Lambda$, giving the values in
Proposition~\ref{qn:prop:unitvec}, $C(20)<1982$, $C(50)<65.4$ and
$D^2(C(D)-8)\approx1.02\times10^4$ at $D=10^6$.
\path{verify_consts.py} independently checks the
counts, $t_7$ and the numerical constants, and tests monotonicity of $C$
on a grid.

\path{classify.py} and \path{verify_enum.py} enumerate the contours in
Lemma~\ref{uv:lem:classify}. Using the exact counts for $m=8,9$ on the
$12\times12$ torus in \path{classify_12x12_m9.txt}, \path{uv_checks.py}
finds that the exploration bound for these terms exceeds the exact sums
by factors of about $4\times10^2$ to $9\times10^4$ at $D=10,30,100,1000$.
The exploration contribution exceeds $98\%$ of $C(D)-8$ for $D\ge10$
and $99\%$ for $10\le D\le1000$. The $m=8,9$ terms alone account for
about $61\%$ at $D=10$ and over $90\%$ for $D\ge20$.
The same script compares
the lower bound of Lemma~\ref{uv:lem:hardcore} and the $S_2$ analogue of
the upper bound~\eqref{uv:eq:upper} with the transfer-matrix value of
$\log Z_{e,e}$ on $6\times6$, $8\times6$ and $7\times7$ tori.
\path{verify_ising_torus.py} checks the lower bound on further tori and
hole positions.

On infinite cylinders of circumference $6$, \path{verify_bulk6.py}
computes the two- and four-copy free energies by column transfer.
At $D=100,200$, the excess per site is $8.67D^{-6}$ to three digits,
consistent with the bulk coefficient $8$ and the column-tunneling
correction $2/3$.
The corresponding bounds $C(D)+\kappa/6$ on the coefficient are $15.5$
and $9.94$. The numerical transfer comparisons use floating point.

\begin{proposition}[Last-site truncation in the amplitude network]
\label{amp:prop:lastprefix}
Let $p=1$, let $v=v_N$ be the last site on the square torus, and set
$U=V\setminus\{v\}$ and $S=B_r(v)\setminus\{v\}$ for every integer
$1\le r<L/4$. Write $\sigma=\hat\rho_v[S]$,
$P_r=\Tr\sigma^2$, and $G_r=\|\hat\rho_v[U]-\sigma\|_1$.
For the single-layer tensor $\Phi_S$ with the center and exterior legs
open, put $z=\|\Phi_S\|^2$ and $dQ_r=z^2\,d\Prob/\E z^2$.
For all integers $D\ge3$,
\[
 \E_{Q_r} P_r<1/7,\qquad
 \E_{Q_r}G_r>2(1-1/\sqrt7).
\]
Under the original i.i.d.\ Gaussian law, for all $D\ge10$ and
$m=\max\{6,2r+2\}$,
\begin{equation}
 \E G_r\ \ge\ \E(1-P_r)\
 \ge\frac{36}{49}\exp[-3 C(D)m^2/D^6-0.006],
 \label{amp:eq:lastorig}
\end{equation}
where $C(D)$ is given in~\eqref{uv:eq:CD}. Thus
$\E G_r>12/49$ whenever $D\ge200$ and $r\le D^3/12$.
For either law $\nu=\Prob,Q_r$, the signed error of the final insertion
satisfies
\begin{equation}
 \E_\nu[\log R(v\mid S)-\log R(v\mid U)]
 \ \ge\ \tfrac14\E_\nu(1-P_r).
 \label{amp:eq:lastprobe}
\end{equation}
\end{proposition}

\subsection{The last actual prefix for amplitudes}
\label{app:amplast}

\begin{proof}[Proof of Proposition~\ref{amp:prop:lastprefix}]
Lemma~\ref{lem:purification} makes $\hat\rho_v[U]$ a pure state, as
there are no physical or exterior legs to trace. The same lemma gives
$\sigma$ by tracing the exterior legs of $\Phi_S$ and normalizing,
up to entrywise conjugation. Testing against the projector onto the
full pure state gives $G_r\ge2(1-\|\sigma\|_\infty)
\ge2(1-\sqrt{P_r})\ge1-P_r$ for every sample.

The diamond contains $2r(r+1)$ active sites. Embed it in an auxiliary
$m\times m$ torus with its center at $v$. No bond between diamond
sites wraps in the embedding, and at least one vertex $w$ lies outside
the diamond at distance at least two from $v$. For its two-copy Wick
expansion, extend the exterior of the diamond by pinning every
exterior spin to the identity $e$. Each open boundary leg is traced
within each copy, giving exactly the bond weight to that pinned spin.
Up to canceling deterministic factors, the denominator $\E z^2$ has
the center pinned to $e$, and $\E[z^2P_r]$ has it pinned to $s$.
The ratio is therefore the Ising odds of $s$ at $v$ given all exterior
spins $e$. Keep $w$ pinned to $e$ and release the remaining pins. By
ferromagnetic monotonicity this can only increase these odds, as in
Proposition~\ref{prop:mixedreplica}. On the auxiliary torus
Proposition~\ref{prop:replicaorder} bounds the resulting odds by $1/7$.
Jensen's inequality gives the asserted weighted bound on $G_r$.

For the original-law estimate replace each active tensor by its unit
direction. Its independent radial factor cancels in $P_r$, and its
fourth moment cancels in $\E[z^2P_r]/\E z^2$. Write $z_B$ for the
ball squared norm after this replacement, and $z_T$ for the squared
norm of the unit-direction two-hole tensor on the auxiliary torus
with holes $v,w$. Conditional on the directions in $S$, integrating
each exterior active tensor replaces its doubled site operator by
$I/D^4$. The open legs at $w$ are traced in $z_T$. The remaining
contraction is exactly the ball trace times a deterministic scalar.
Consequently
\[
 \frac{z_B}{\E z_B}
   =\E\!\left[\frac{z_T}{\E z_T}\,\middle|\,(u_x)_{x\in S}\right].
\]
Let $\mathcal R_B=\E z_B^4/(\E z_B^2)^2$ and define $\mathcal R_T$
in the same way. Conditional Jensen gives
$\mathcal R_B\le\E z_T^4/(\E z_T)^4$.
H\"older's inequality $(\E z_T^2)^3\le(\E z_T)^2\E z_T^4$ bounds the
last expression by $\mathcal R_T^3$. The auxiliary square satisfies
\eqref{eq:aspect} at $D\ge10$: $2m(3/D)^m\le12(3/10)^6<1/60$.
Proposition~\ref{qn:prop:unitvec} now bounds
$\mathcal R_B\le\exp[3 C(D)m^2D^{-6}+0.006]$.
Since $0\le1-P_r\le1$, Cauchy--Schwarz gives
\[
 \E(1-P_r)\ge
 \frac{(\E[z_B^2(1-P_r)])^2}{\E z_B^4}>
 \frac{36}{49\mathcal R_B}.
\]
For $D\ge200$ the coefficient $C(D)<9$ by~\eqref{uv:eq:CD}.
If $r\le D^3/12$, then $m\le3D^3/16$. The exponent cost is less
than $27(3/16)^2+0.006<1$, and $e<3$ gives the stated number.

Finally condition on every tensor except the one at $v$. Its law stays
standard complex Gaussian under both measures because $z$ involves
only $S$. The logarithm of the full insertion has the mean of
$\log E_1$ for $E_1$ standard exponential. The truncated insertion has
the law of $\sum_i\lambda_i E_i$, for independent standard exponentials
and the eigenvalues $\lambda_i$ of $\sigma$. These are statements
about the separate conditional means, so both insertions may use the
same tensor at $v$. The integral formula for the difference of the
mean logarithms has integrand
\[
 \frac1t\left[\frac{1}{1+t}
       -\frac{1}{\prod_i(1+t\lambda_i)}\right].
\]
It follows by integrating the Laplace transforms on finite intervals
and passing to the limit; both logarithms are integrable and the
truncated log kernel is bounded by the absolute log of its argument
when referenced to one. The product is at least
$1+t+(1-P_r)t^2/2$. Substituting this lower bound and using
$1+t+(1-P_r)t^2/2\le(1+t)^2$ bounds the integrand below by
$(1-P_r)t/[2(1+t)^3]$. Its integral is $(1-P_r)/4$.
\end{proof}

In particular, for fixed $a,b>0$, if $D^3\ge a\log N$, all
$1\le r\le b\log N$ in the admissible range have original-law mean
error bounded below by a positive constant depending only on $a,b$
for sufficiently large $N$. No pair of constants $C,\beta$ in
Definition~\ref{def:apl} can serve uniformly along this family.
At a single fixed $D\ge200$ the result supplies a radius window of
order $D^3$. The definition allows $C,\beta$ to depend on $D$, so a
fixed-$D$ original-law obstruction would require arbitrarily large
radii at that same $D$. The signed bound~\eqref{amp:eq:lastprobe}
concerns the final insertion alone.
\subsection{The second-moment cost after unit-vector normalization}
\label{app:ampdominobarrier}

\begin{proposition}[Domino fluctuations of unit site vectors]
\label{amp:prop:dominobarrier}
For i.i.d.\ Haar unit site vectors at $p=1$, write $z$ for the squared
norm of the single layer with all its open legs traced, and put
$\mathcal R=\E z^4/(\E z^2)^2$. If the active sites contain $b$ edges
whose endpoints induce precisely these $b$ edges, then
\begin{equation}
 \mathcal R\ge
 \left(1+\frac{D^2-1}{(D^4+1)^2}\right)^b .
 \label{amp:eq:induceddimer}
\end{equation}
On an $L\times L$ square torus with two nonadjacent holes, $L\ge6$,
one may take $b\ge(2L^2-8)/25$. On the punctured radius-$r$ diamond
of Proposition~\ref{amp:prop:lastprefix} one may take
$b\ge(4r^2-4)/25$. Moreover on the two-hole torus, for $N=L^2$ and
$D\ge6$,
\begin{multline}
 \log\mathcal R\ge 8ND^{-6}-2400ND^{-8}\\
 {}-4D^{-4}-48D^{-6}
      -4L D^{-L}\mathbf 1_{\{L\le7\}} .
 \label{amp:eq:dominoeight}
\end{multline}
Together with Proposition~\ref{qn:prop:unitvec} this gives
\[
 \lim_{D\to\infty}\liminf_{L\to\infty}\frac{D^6}{L^2}\log\mathcal R
 =\lim_{D\to\infty}\limsup_{L\to\infty}\frac{D^6}{L^2}\log\mathcal R=8
\]
for any sequence of choices of the two nonadjacent holes.
\end{proposition}

\begin{proof}
Let $B$ be the set of $b$ chosen edges and $E_{\rm act}$ the set of
all bonds between active sites. On each bond choose a Hermitian
operator basis orthonormal for $D^{-1}\Tr(AB)$, with identity as its
first element, and use the transposed basis at the opposite end.
In the expansion of $\bar z=z/\E z$, the common label on each
internal bond is summed, and each traced leg carries the identity.
The all-identity term is one. Group terms by the set
$F\subseteq E_{\rm act}$ of bonds with nonidentity labels.

At a site with Haar unit vector $u$, the coefficient of a local
product-basis operator $T$ is $\langle u|T|u\rangle$.
For traceless basis operators $T,T'$, the Haar second moment gives
$\E[\langle u|T|u\rangle\langle u|T'|u\rangle]
=\mathbf1_{T=T'}/(D^4+1)$, and each such coefficient has mean zero.
Independence across sites therefore makes distinct global label
assignments orthogonal. For a given $F$ there are $(D^2-1)^{|F|}$
assignments, and each endpoint in $V(F)$ contributes one factor
$(D^4+1)^{-1}$. This count also applies to bonds crossing a periodic
seam. Thus, using $|V(F)|\le2|F|$,
\[
 \begin{aligned}
 \E\bar z^2
 &=\sum_{F\subseteq E_{\rm act}}
     \frac{(D^2-1)^{|F|}}{(D^4+1)^{|V(F)|}}\\
 &\ge\sum_{F\subseteq B}
     \left(\frac{D^2-1}{(D^4+1)^2}\right)^{|F|}
 =\left(1+\frac{D^2-1}{(D^4+1)^2}\right)^b .
 \end{aligned}
\]
H\"older's inequality $(\E z^2)^3\le(\E z)^2\E z^4$ gives
$\mathcal R\ge\E\bar z^2$, proving~\eqref{amp:eq:induceddimer}.
In particular one may take $B=E_{\rm act}$. The two nonadjacent
torus holes remove eight of the $2L^2$ bonds. The unpunctured
diamond has $2r^2$ horizontal bonds and as many vertical bonds,
and removing the center leaves $4r^2-4$ active bonds.

To obtain the bulk coefficient use the exact identity
\[
 \mathcal R=(c_4/c_2^2)^{N-2}\,Z^{(4)}/Z_{e,e}^2
\]
from Section~\ref{app:unitvec}. For the lower bound on $Z^{(4)}$
retain configurations in which the nonidentity regions are single
sites or adjacent pairs, each carrying a transposition. Any two
regions must have graph distance at least two. The respective
activities are $a=6D^{-4}$ and $b_2=6D^{-6}$; distinct compatible
families and transposition choices give distinct configurations.
Equation~\eqref{uv:eq:monomerdimerlower} at these activities, with
$M_U=2N-8$ for the two nonadjacent holes, gives
\[
 \log Z^{(4)}\ge (N-2)a+(2N-8)b_2
          -N(a+2b_2)(4a+16b_2).
\]

For the upper bound on $Z_{e,e}$ each admissible disagreement
subgraph determines its Ising spins uniquely because a spin is
pinned. Its edges decompose into distinct vertex-simple dual
cycles; choosing one decomposition per subgraph yields an injection
into sets of cycles. Dropping compatibility gives
$\log Z_{e,e}\le\sum_\gamma D^{-|\gamma|}$. By
Lemma~\ref{uv:lem:classify}, cycles shorter than eight comprise $N$
squares, $2N$ domino boundaries, and, when $L=6,7$, the $2L$ straight
winding cycles. Rooting at a vertex
and orienting gives at most $4N\,3^{j-1}/(2j)$ simple cycles of
length $j$. Therefore
\[
 \log Z_{e,e}\le ND^{-4}+2ND^{-6}
 +2L D^{-L}\mathbf 1_{\{L\le7\}}
 +\frac{3^8 ND^{-8}}{12(1-3/D)}.
\]
Finally, writing $n=D^4$,
$\log(c_4/c_2^2)=-\log(1+2/n)-\log(1+2/(n+1))\ge-4/n$.
In the sum of the three log bounds the $ND^{-4}$ terms cancel.
The $ND^{-6}$ coefficient is $12-4=8$. For $D\ge6$ the coefficient
of the remaining extensive cost at order $D^{-8}$ is at most
\[
 (6+12/6^2)(24+96/6^2)+\frac{2\cdot3^8}{12(1-3/6)}<2400 .
\]
This proves~\eqref{amp:eq:dominoeight}; the stated limits use
$C(D)\to8$ in~\eqref{uv:eq:CD}.
\end{proof}

In particular, the unit-direction second moment in the unweighted
purity transfer grows exponentially in $N/D^6$ on the torus and in
$r^2/D^6$ on the punctured diamond when the respective ratios diverge.
The resulting bound $(1-\E_Q P)^2/\mathcal R$ then tends to zero.
These second moments control the transfer estimate; the original-law
purity itself can have different asymptotics.

\begin{proposition}[Disjoint block normalizers]
\label{amp:prop:blockbarrier}
In the same $p=1$ model partition the active sites in advance into blocks
of at most $B$ sites. In each block contract the internal bonds and
multiply the resulting single-layer vector by any positive scalar function
of its tensors invariant under independent unitaries on the block's open
legs. This includes normalizing each block vector to unit norm. Let
$z_*$ be the squared norm after contracting the rescaled blocks and
assume the resulting block squared norms have finite fourth moments.
If the simple graph of blocks joined by active bonds has an induced
matching of size $b_*$, then for $D\ge2$
\[
 \frac{\E z_*^4}{(\E z_*^2)^2}\ \ge\
       (1+D^{-6}/64)^{b_*}.
\]
For unit-norm blocks one can replace $D^{-6}/64$ by
$(D-1)D^{-6}/(D+1)$. On the torus of side $L\ge3$ with two nonadjacent holes, or the punctured diamond
at $r\ge2$, the graph admits
\[
 b_* \ge
 \frac{n_{\rm act}/B-1}{1+8B(4B-1)}
\]
where $n_{\rm act}$ counts active sites. In particular, disjoint
dimer or plaquette normalizers of this kind retain an extensive
second-moment cost of order at least $n_{\rm act}/D^6$ for fixed $B$.
\end{proposition}

\begin{proof}
The normalized block vectors and their scalar norms are independent
across blocks. Write $m_i$ for the rescaled squared norm of block
$i$ divided by its mean. By separate unitary invariance on each open
leg, the mean rescaled doubled block tensor is proportional to the
identity. The following lower bound on a normalized block marginal
$\rho_i$ at one external leg is uniform in the block geometry:
\[
 \E H_i\ge(1-D^{-1})D^{-3},\qquad H_i=\Tr\rho_i^2-D^{-1}.
\]
Indeed, fix every tensor in the block except the endpoint of this leg.
Its Gaussian matrix $G$ has $D$ rows and $D^3$ columns. Tracing the
other open indices gives $\rho_i=GMG^*/\Tr(GMG^*)$ for some fixed
positive semidefinite $M$. Scalar normalizations at sites or blocks
cancel in this expression. Diagonalizing $M$ writes $\rho_i$ as a
mixture of at most $D^3$ i.i.d.\ Haar column directions with weights
independent of those directions. Given the weights $w_j$, its mean
purity equals $1/D+(1-1/D)\sum_j w_j^2$. This proves the bound.

For each matched pair $i,j$, select one shared edge. Condition on the
$m_i$ and normalized one-leg marginals on those selected edges.
Integrating the other blocks inserts identities. On every remaining
shared edge of a matched pair, Haar averaging the basis on one end
inserts a normalized identity and preserves the conditioning variables.
Thus the conditional mean of $z_*/\E z_*$ is the product of independent
variables
$V_{ij}=m_i m_j D\,\Tr(\rho_i^{\mathsf T}\rho_j)$, each of mean one.

Unitary averaging on the selected edge gives
\[
 \E V_{ij}^2=
  (\E m_i^2)(\E m_j^2)
  +\frac{D^2}{D^2-1}\,(\E m_i^2 H_i)(\E m_j^2 H_j).
\]
Indeed, write $\rho_i=I/D+X_i$ with $\Tr X_i=0$. The two-copy Haar
average of $X_i^{\otimes2}$ is
$H_i(F-I/D)/(D^2-1)$, as follows by tracing against $I$ and $F$.
The linear term vanishes, and the quadratic term gives the formula.
For unit-norm blocks the purity bound proves the sharper claim.
Otherwise, if either $m_i$ or $m_j$ has variance at least $D^{-6}/64$,
the first term suffices. If both variances are smaller, use
$0\le H_i\le1$ and $(1-m_i^2)_+\le2|1-m_i|$ to get
$\E m_i^2H_i\ge(1-D^{-1})D^{-3}-2\sqrt{\operatorname{Var}m_i}
\ge D^{-3}/4$, and likewise for $j$. This gives the required bound
on the second moment of each pair. Conditional Jensen gives
$\E(z_*/\E z_*)^2\ge\prod_{ij}\E V_{ij}^2$ over the matched pairs.
H\"older's inequality $(\E z_*^2)^3\le(\E z_*)^2\E z_*^4$ then gives
the asserted lower bound on the fourth-moment ratio.

The active graph of the punctured diamond is connected for $r\ge2$:
each site has a radial path to a neighbor of the center, and the four
neighbors connect through the diagonals. On the punctured torus choose
a row free of holes. From every remaining site its column, or one of
the two adjacent columns, is free of holes, so that the row is
reachable. The quotient graph is therefore connected, has at least
$n_{\rm act}/B-1$ edges and maximum degree at most $4B$. With maximum
degree $\Delta$, a greedy induced matching discards at most
$1+2(\Delta-1)+2(\Delta-1)^2$ simple edges per choice. Substituting
$\Delta=4B$ proves the last assertion.
\end{proof}

This result allows the scalar at each block to depend on its internal
random data. Counterterms shared between overlapping blocks would
couple the matched pairs and require a different analysis.
\subsection{Overlapping edge normalization in the amplitude ensemble}
\label{amp:sec:edgecorrect}

\begin{theorem}[Original-law amplitude obstruction on the $D^8$ volume scale]
\label{amp:thm:edgecorrect}
There are absolute constants $C,c>0$ and a finite $D_*$ with the following
properties for $p=1$ and $D\ge D_*$. Take either the punctured diamond of
Proposition~\ref{amp:prop:lastprefix}, with $n=2r(r+1)$, or an $L\times L$
square torus, $L\ge6$, with two nonadjacent holes and $n=L^2-2$. Let
$P$ be the purity at one hole, tracing all the other open edges. Then
\[
 \E_{\Prob}(1-P)\ge c\exp(-CnD^{-8}).
\]
In particular the original-law final-prefix trace error and its signed
log-insertion gap are bounded below by absolute positive constants for
$1\le r<L/4$, $r\le cD^4$. On the square two-hole torus the same holds
for $\E\|\Delta_U(v,w)\|_1$ whenever $L^2\le cD^8$.
\end{theorem}

\begin{proof}
Replace each tensor by its Haar unit direction, which preserves the normalized
conditional state. Write $z$ for the squared single-layer norm divided by its
mean. Only bonds $e=ij$ between active sites enter our correction. With
$\rho_{i,e}$ the one-leg reduced state of the unit tensor at $i$, put
\[
 d_e=D\Tr(\rho_{i,e}^T\rho_{j,e})-1,\quad f(y)=1-y+y^2,\qquad
 \tilde z=z\prod_e f(d_e).
\]
The same correction is used in the purity numerator. It is strictly positive.
Set $t=1/D$. We first show the uniform estimates, for $m=2,4$,
\begin{equation}
 |\log\E\tilde z^m|\le Cn t^8,\qquad
 \E[\tilde z^2 P]/\E\tilde z^2\le C t^{1/2}.
 \label{amp:eq:correctedmom}
\end{equation}
All constants in the proof can depend on $m\in\{2,4\}$.

\emph{A finite local replica model.} Write
$(3-3x+x^2)^m=\sum_{j=0}^{2m}c_jx^j$; $\sum_j c_j=1$. On each
corrected edge choose $j_e$ and give it weight $c_{j_e}$. The observable
$x_e=1+d_e$ is exactly the normalized two-site squared norm with all
legs other than the shared edge traced. Thus the new copies bearing
labels $(e,1),\ldots,(e,j_e)$ appear only at the endpoints of $e$ and
are connected only across $e$. There are also $m$ main copies at each
active site. For a vertex $i$ let $a_i=m+\sum_{e\ni i} j_e\le9m$.
Haar integration gives the onsite scalar
$\alpha_{a_i}(t)=\prod_{j=0}^{a_i-1}(1+jt^4)^{-1}$ and a sum over
permutations $\pi_i$ of its $a_i$ labels. Extend all permutations by
the identity on unavailable labels. Each bond $ij$, including a bond
to a pin, contributes $t^{|\pi_i^{-1}\pi_j|}$, where length is the
minimum number of transpositions. Indeed each available common copy
is contracted across the bond, and each unshared copy is traced at its
own endpoint, precisely the contraction with the identity on missing
labels. The all-identity loops supply the mean normalization of each
individual squared norm. At a hole there is no onsite scalar and its
permutation is the prescribed main permutation. Pinning everything
to $e$ gives $\E\tilde z^m$; at $m=2$ replacing the indicated center
pin or the second torus pin by the transposition gives $\E\tilde z^2P$.

\emph{Local polymerization.} Temporarily release main spins at the
holes. On the plane keep all sites outside the filled diamond fixed to
$e$ and include them by identity extension. On the torus fix the first
hole's main spin to $e$ as origin. All holes still have only main labels,
with onsite scalar one. For each site decompose $\pi_i=s_i b_i$ where
$s_i\in S_m$ permutes the main labels and $b_i$ is a fixed representative
of the left coset $S_m\pi_i$, chosen as follows. Delete all auxiliary
labels from the cycles of $\pi$ to obtain the first-return permutation
$r(\pi)$ on the main labels. Starting from a main label, left
multiplication by $\sigma\in S_m$ changes only the first main target,
so $r(\sigma\pi)=\sigma r(\pi)$. Take $s_i=r(\pi_i)$ and
$b_i=s_i^{-1}\pi_i$. This rule gives one representative per coset with
$r(b_i)=e$, preserves availability, and commutes with relabeling or
extension of the auxiliary labels. In particular it respects lattice
translations. Orient the bonds and set $g_{ij}=s_i^{-1}s_j$,
using inverses in the opposite orientation. The bond exponent is
$|b_i^{-1}g_{ij}b_j|$. The ordered product of $g$ around each plaquette
must be $e$. Conversely these local conditions, together on the torus
with trivial holonomy around both generating cycles, reconstruct the
main spins uniquely. In the planar case set $g=e$ on all bonds of the
connected exterior and reconstruct from infinity. On the torus use the
fixed first hole as origin.

Expand $\alpha_{a_i}=1+(\alpha_{a_i}-1)$ with a mark on $i$ for the
second term. The elementary defects are sites with marks, sites with
$b_i\ne e$, and bonds with $g\ne e$. Give each a lattice anchor (for a
bond use its starting point in the positive coordinate orientation).
Join defects whose anchors have maximum-norm distance at most four,
using torus distance on the torus. A polymer is a nonempty connected
set of these defects, keeping their types and labels. Distinct polymers
are compatible when their anchors have mutual distance greater than
four. For the moment impose only the plaquette conditions, with no
extra hole pin or winding condition. This partition function is an
ordinary hard-core polymer sum. Indeed every local flatness test,
every nontrivial bond factor and every label-availability test lies
within one component. Only edges incident to a marked site or to a
nontrivial $b_i$ need retain their $j_e$ values. Other $j_e$ sum to
one. All factors and sums involving the retained edges belong to a
unique component. This defines its signed weight $w_\gamma(t)$,
analytic near zero. The empty configuration has weight one.

There are constants $A,B$ independent of the domain such that the
number of labeled size-$k$ polymers through a given anchor is at most
$A^k$, and $|w_\gamma(t)|\le B^k |t|^{k/2}$ on a fixed complex disk
about zero. Size is the number of elementary defects. For the count,
traverse a rooted spanning tree in at most $2k$ steps on the
bounded-degree range-four graph, and choose from finitely many labels
per anchor (at most $9m$ copy labels at a site). For the weight, each
nonidentity gradient costs at least one disagreement: equality of the
bond permutations would imply $b_i=g_{ij}b_j$, hence $b_i=b_j$ by the
coset convention and then $g_{ij}=e$. Each nontrivial $b_i$ moves an
auxiliary label supported on just two neighboring sites. At least three
incident bonds therefore disagree. An edge has two ends, so with $a$
nontrivial representatives and $b$ nonidentity gradients the total
bond exponent is at least $\max(3a/2,b)\ge(a+b)/2$. Each mark costs
$O_m(|t|^4)$ uniformly in $a_i$. Finally at most four retained edge
variables per marked or nontrivial site cost at most
$\sum_j|c_j|$ each in absolute sum. These bounds establish both claims.

\emph{Uniform analytic bound and recovery of the pins.}
Here are explicit details for using the signed gas. On a sufficiently
small disk $|t|\le t_0$ the bounds above imply
$2\sum_{\eta\not\sim\gamma}|w_\eta|e^{|\eta|}\le|\gamma|$
and $|w_\gamma|e^{|\gamma|}<1/2$. For every subfamily of the polymer
list its partition function $Z$ is zero-free there, and deleting any
single polymer $\gamma$ changes $\log Z$ by at most
$2|w_\gamma|e^{|\gamma|}$. To prove this, induct on the list size.
The ratio to the sum with $\gamma$ deleted is one plus $w_\gamma$
times the ratio obtained by also deleting its incompatible polymers.
Telescoping the latter ratio using the induction hypothesis bounds it
by $e^{|\gamma|}$. Now use $|\log(1+y)|\le2|y|$ for $|y|<1/2$.
The branch of the logarithm vanishes at zero. Summing over the list
bounds $|\log Z|$ by $Cn$ uniformly.

Designate the polymers that could affect a pin or a winding condition.
On the plane, include those meeting the center or whose gradient bonds
disconnect it from infinity when those bonds are deleted from the
lattice. Such a polymer has an anchor within distance $4k+4$ of the
center if it has size $k$, since its anchors lie in a box of this
radius and the exterior of a box is connected. On the torus designate
all polymers of size at least $L/40$. For the remaining ones take any
connected lift of their anchors into a box of side at most $8k+4$;
include those whose box contains either hole, enlarging the box by
one site to include bond ends. For $L$ larger than an absolute constant
these boxes have side less than $L/2$. The finitely many smaller $L$
may instead designate all polymers, at a bounded multiplicative cost
in the next estimate. The size bounds imply in both geometries
\[
 D_0(t):=\sum_{\gamma\ \mathrm{designated}}|w_\gamma|e^{|\gamma|}
 \le C|t|^{1/2}.
\]
Indeed at size $k$ there are $O((k+1)^2)$ eligible anchors near a hole.
For a designated large torus polymer $L^2\le(40k)^2$, so the same
count covers the entire torus.

The required indicators depend only on the designated polymers.
Removing a single undesignated polymer leaves flatness intact because
all gradients meeting any given plaquette belong to one component.
On the plane a path from the center to infinity avoiding its gradient
bonds keeps the same ordered product along that path. On the torus a
path between the two holes and loops representing the two generators
based at the first hole can be chosen outside this polymer's box: its
complement is a punctured torus containing both holes. Removing the
polymer therefore preserves triviality of holonomy and, in that sector,
the relative spin at the second hole. Repeating proves the assertion.
With no designated polymers present all the desired identity constraints
hold, and the transposition constraint fails.

For completeness, for any bounded indicator of the designated set
which vanishes on the empty set, its unnormalized signed sum has modulus
at most $|Z|$ times
$e^{2D_0(t)}(e^{D_0(t)}-1)$. Indeed fix a nonempty compatible selected
family of designated polymers. Sum everything else by deleting all
designated polymers and all polymers incompatible with the selected
ones. The preceding logarithmic ratio bound gives a factor at most
$\exp(2D_0+\sum_{\rm selected}|\gamma|)$ times $|Z|$. Summing over
nonempty selected families gives the claim. Thus the all-identity
pinned partition $Z_{m,e}$ differs from $Z$ by relative modulus
$O(|t|^{1/2})$, and the switched sum has relative modulus
$O(|t|^{1/2})$. In particular $\log Z_{m,e}$ is analytic on a smaller
absolute disk and has modulus at most $Cn$ there. This proves the
second estimate of~\eqref{amp:eq:correctedmom} for real positive $t$.

\emph{Cancellation through degree seven.} We can now compute the first
Taylor coefficients at each fixed finite domain; their uniform remainder
will follow from analyticity. In the uncorrected two-copy model,
\[
 \E z^2=(1+t^4)^{-n}\sum_{A\subseteq\mathrm{active}}t^{|\partial A|}
        =1+M t^6+O_{\Lambda}(t^8),
\]
where $M$ counts the active bonds. Boundaries have even length since
each site has degree four. By Lemma~\ref{uv:lem:classify}, a nonempty
boundary of length at most six isolates a singleton or a domino. Its
complement cannot be the active set $A$: the planar exterior is fixed,
and on the torus ($L\ge6$) the two nonadjacent pins cannot both lie in
the isolated set. Thus the $n$ singleton terms cancel the site
denominators, and $M$ domino terms remain.

Conditional expectation of $z$ on the two site vectors of an active
bond is $1+d_e$, by integrating the other sites to identity. Distinct
$d_e$ are orthogonal, including when they have one shared endpoint,
because each has zero mean after integrating its other endpoint.
The Haar two-copy formula gives
$\E d_e^2=(D^2-1)/(D^4+1)^2=t^6+O(t^8)$. Thus
\[
 z=1+\sum_{e} d_e+R,\qquad
 \E R=0,\quad \E R d_e=0,\quad \|R\|_2=O_\Lambda(t^4).
\]
At fixed domain the same bounds hold in each fixed finite $L^p$ norm
for $R$ and $d_e$. One way to see this dimension-independently is to
homogenize each term to bidegree $(1,1)$ in every site by using that
its norm is one. Replacing directions by Gaussian vectors gives a
polynomial of degree $2n$. Gaussian polynomial hypercontractivity gives
$\|P\|_p\le(p-1)^n\|P\|_2$ for $p\ge2$. The radial factors separate
and their $L^p$ norms are at least their $L^2$ norms, giving the same
comparison on the spheres. No bound uniform in $n$ is needed here.

Put $B=\sum_e d_e$ and $B_2=\sum_e d_e^2+\sum_{e<f}d_ed_f$.
At fixed domain the correcting product is $1-B+B_2+O_{L^p}(t^9)$
for every fixed $p$, by H\"older. Consequently
$\tilde z-1=O_{L^p}(t^4)$, and
$\E\tilde z=1+O_{\Lambda}(t^9)$: indeed
$\E zB=\E B_2=\sum_e\E d_e^2$ and $\E(z-1)B_2=O(t^9)$.
Expanding the fixed powers gives $\E\tilde z^m=1+O_{\Lambda,m}(t^8)$.
Although probabilistic here only at $t=1/D$, those values accumulate
at zero. Thus all seven nonconstant coefficients of $\log Z_{m,e}$
through degree seven vanish. Its uniform analytic bound on a fixed disk
and the Cauchy estimates now yield $|\log Z_{m,e}|\le Cn t^8$ on half
that disk. This establishes~\eqref{amp:eq:correctedmom}.

Finally Cauchy--Schwarz and $0\le1-P\le1$ give
$\E(1-P)\ge (\E[\tilde z^2(1-P)])^2/\E\tilde z^4$.
Increase $D_*$ to make the switched ratio at most $1/2$ and apply
\eqref{amp:eq:correctedmom}. The norm and log consequences follow
from Proposition~\ref{amp:prop:lastprefix} and the two-hole pure-state
inequality in Theorem~\ref{qn:thm:quenched}.
\end{proof}
\begin{proof}[Proof of Theorem~\ref{amp:thm:finitepowers}]
We construct a bounded-range positive scalar correction. Its range and
replica count are allowed to depend on $h$. We first work on a fixed
finite set $\Lambda\subset\mathbb Z^2$ of active sites with all its
open legs traced, including any hole legs. For $A\subseteq\Lambda$
let $z_A$ be the mean-normalized squared norm in the induced subgraph
on $A$. In particular $z_\varnothing=1$ and $z_\Lambda=z$. Define
\[
 H_A=\sum_{B\subseteq A}(-1)^{|A|-|B|}z_B,\qquad
 z=\sum_{A\subseteq\Lambda}H_A.
\]
For nonempty $A$, $H_A$ factors over its connected components; this
follows by distributing the sum and factoring each $z_B$ over the
same components. For a singleton $H_A=0$.

\emph{Sizes of the random coefficients.} Choose a Hermitian basis for
one bond with identity as element zero and normalized trace inner
product. Use the transposed basis at the other end. Expanding the
squared norm in this product basis gives $z=\sum_F Z_F$, over sets of
active bonds. For each $F$ all its bonds carry nonidentity labels and
all others carry zero. At a site incident to $F$ the coefficient of
a multi-index is the unit-vector quadratic form of the corresponding
traceless tensor-product basis matrix. The Haar two-copy identity
makes different indices orthogonal and gives variance $1/(D^4+1)$.
The identity coefficient is one. Contracting and summing the labels
therefore gives the exact relations
\[
 \E Z_F Z_{F'}=\mathbf1_{F=F'}(D^2-1)^{|F|}(D^4+1)^{-|V(F)|},
 \qquad H_A=\sum_{V(F)=A}Z_F.
\]
Here $Z_\varnothing=1$. Since $2|E(A)|=4|A|-|\partial A|$,
$\|H_A\|_2=O_\Lambda(t^{|\partial A|/2})$ for $A\ne\varnothing$,
$t=D^{-1}$. The fixed-domain hypercontractive comparison in
Theorem~\ref{amp:thm:edgecorrect} gives the same order in each fixed
finite $L^p$. The integer $w(A)=|\partial A|/2$ is positive on
nonempty finite planar sets.

\emph{Local correction of a prescribed order.} Introduce an auxiliary
formal variable $y$ and form the hard-core polynomial
\[
 Z(y)=\sum_{\mathcal A}\prod_{A\in\mathcal A}y^{w(A)}H_A,
\]
where the members of a family are non-singleton connected vertex sets
with pairwise graph distance greater than one. The empty family
contributes one. The connected-component decomposition shows $Z(1)=z$.
In the formal logarithm $\log Z(y)$ each surviving monomial uses a
connected collection in the incompatibility graph (repetitions are
allowed). Indeed, after setting all other variables to zero, a
disconnected collection gives a product of independent partition
polynomials, and its logarithm has no mixed coefficient. The rational
coefficient of a given monomial therefore depends only on that
collection and can be read from the finite expansion of $\log(1+x)$.

Retain the nonzero monomials $u_\alpha$ in this logarithm of total
$y$-degree $w_\alpha<h$, suppressing $y$ in their values. Their
supports have bounded diameter depending only on $h$. For a connected
set its bounding rectangle has side lengths summing to at most
$w(A)$, since each occupied row and column contributes two boundary
edges in one direction. The members of a surviving collection touch,
overlap, or are repeated, and their total bounding side lengths and
number are bounded in terms of $h$. Consequently there are only
finitely many possible translated templates through each site. For
an even integer $j\ge h$ put $E_j(x)=\sum_{k=0}^j x^k/k!$ and use
\[
 W_h=\prod_{\alpha} E_j(-u_\alpha),\qquad \tilde z=z W_h .
\]
Every factor is strictly positive for real arguments, by the Taylor
remainder for the exponential on negative arguments and the positive
coefficients on nonnegative arguments. It is a polynomial in a fixed
finite list of induced-patch norms $z_B$ within the template. When
all of these equal one it has value one. The rule includes a template
only when all its constituent sets are active. Use the same translated
planar rule on large square tori, where all these bounded patches lift
without identifications.

On each fixed planar domain, $Z(y)\prod_\alpha E_j(-y^{w_\alpha}
u_\alpha)$ is identically $1$ through degree $h-1$ as a formal
series in $y$: the retained terms cancel its formal logarithm to that
order. All remaining terms are finite polynomial monomials of total
weight at least $h$. Evaluating at $y=1$ and using the fixed-domain
$L^p$ bounds just proved yields $\tilde z=1+O_{L^p,\Lambda,h}(t^h)$
for every fixed $p$. In particular the first $h-1$ nonconstant Taylor
coefficients of the logarithm of its $m$th moment vanish, $m=2,4$,
whenever it has an analytic continuation about zero.

\emph{Uniform continuation.} The polymer construction in
Theorem~\ref{amp:thm:edgecorrect} applies to these bounded-range
polynomials with the following modifications. Expand each local factor
of $W_h^m$ in monomials of the $z_B$. Its signed coefficients sum to
one. Each auxiliary copy has a unique label and is present precisely
on its bounded set $B$, with a shared edge if both ends are in $B$
(the induced-patch convention). Missing copies are again traced. There
is a uniform bound $b_h$ on the size of $B$, the number of labels at
one site, and the number and radii of templates touching one site,
after enlarging $b_h$ if needed. The first-return coset section commutes with all translations of these
auxiliary labels. The gradient and onsite-mark construction is unchanged, increasing the anchor interaction range to
an $h$-dependent constant to contain each retained template variable.
Such a variable sums to one unless its template meets a mark or a
nontrivial coset site. The number of retained variables is therefore
at most a constant times the polymer size.

To verify the activity bound, a connected set of sites with a common
nonidentity coset representative is contained in the support of any
auxiliary label that it moves. Its cardinality is at most $b_h$.
On the plane it has an edge to a different representative; on a torus
of size greater than $b_h$ the same holds. This edge disagrees, and
can be shared by at most two such components. Consequently the bond
exponent is at least the number of nonidentity coset sites divided by
$2b_h$. It is also at least the number of nontrivial gradient edges.
The mark still costs $O_h(t^4)$. Thus a size-$k$ polymer has weight
at most $A_h^k |t|^{\delta_h k}$ for some $\delta_h>0$. The number
through an anchor is at most $B_h^k$. The preceding induction gives
zero-freeness and $|\log Z|\le C_h n$ for the unconstrained gas on
a fixed disk of radius depending only on $h$. Designating polymers
near the hole(s) or of size at least $L/C_h$ gives the same relative
$O_h(|t|^{\delta_h})$ estimates for changes of pin and holonomy as
before. Finite tori whose sides are below an $h$-dependent constant
may be treated by Theorem~\ref{amp:thm:edgecorrect}, increasing $D_h$
if necessary. For the diamond the fixed-domain Taylor cancellation
and Cauchy's coefficient bound now give
$|\log\E\tilde z^m|\le C_h n t^h$.

\emph{Bulk coefficients on the torus.} In the unrestricted gradient
gas, each Taylor coefficient of $\log Z$ of any degree $j<h$ is a
sum of bounded-range translated contributions. In detail, the formal
logarithm of the hard-core gas contains connected collections of
incompatible polymers by the same factorization argument used for
$Z(y)$. An activity vanishes at zero to order at least
$\delta_h |\gamma|$. A term at order $j$ therefore involves total
size at most $j/\delta_h$ and its anchors lie in a box of bounded
side $R_h$. Its coefficient is determined only by the lattice,
weights and local restrictions in a bounded enlargement of that box.
For the homogeneous lattice assign each term equally to its anchors
using multiplicity, obtaining a constant per-site value $a_j$.
On a planar square with side $l$ and every site active, the exterior
is pinned and no interior pin or holonomy test remains. Thus the
$O_h(l)$ sites within constant distance of the boundary are the only
ones whose contribution may differ; all local contributions are
uniformly bounded since there are finitely many templates. Its
coefficient is $l^2a_j+O_h(l)$, and vanishes for every $l$ by the
fixed-domain cancellation. Hence $a_j=0$.

In a large two-hole torus the same per-site coefficients apply away
from a bounded neighborhood of the two holes, including when those
neighborhoods overlap, since the unrestricted gradient gas uses only
local tests. Its coefficients through degree $h-1$ are thus $O_h(1)$,
independent of $L$. The uniform analytic bound and Cauchy's estimates
on a smaller disk give $|\log Z|\le C_h(t+n t^h)$, since its constant
coefficient is zero. Imposing the
identity pins and trivial holonomy changes this by $O_h(|t|^{\delta_h})$.
The switched ratio in either geometry is $O_h(|t|^{\delta_h})$.
Applying the weighted Cauchy--Schwarz argument of
Theorem~\ref{amp:thm:edgecorrect} gives the claimed exponential lower
bound. For the limit at $n\le D^h$ use order $h+1$: the two identity
log moments and the switched ratio all tend uniformly to zero. The
finitely many excluded small tori also have this limit by
\eqref{amp:eq:correctedmom}. Thus $\E(1-P)\to1$, whence the two-hole
trace bound $2(1-P)$ and the last-prefix bound $2(1-\sqrt P)$ both
tend to two in mean. Finally the truncated insertion $V$ conditional
on the cavity spectrum is $\sum_i\lambda_i E_i$ for independent
standard exponentials. Its unconditional mean is one and variance
$\E P\to0$. Conditional Jensen gives $\E V^2\le2$ and
$\E V^{-1/2}\le\Gamma(1/2)$, hence the logarithms have uniformly
bounded second moments and $\E\log V\to0$. A standard exponential
has mean logarithm equal to minus Euler's constant, which gives the
last assertion.
\end{proof}
\begin{theorem}[Original-law purity with a small traced bath]
\label{amp:thm:mixedpurity}
In either geometry of Theorem~\ref{amp:thm:finitepowers}, let
$n\le D^h$ for fixed positive integer $h$. With all active physical
legs projected, let $P$ be the purity of the reduced state on the
four legs of the central hole (either hole on the torus). Uniformly
in the geometry, as $D\to\infty$ under the original Gaussian law,
\[
 \E P=\nu D^{-4}+4\nu D^{-6}+O_h(D^{-8}),
\]
where $\nu=2$ for the two-hole torus and $\nu=1$ for the punctured
diamond. In the diamond the normalized cavity tends to $I/D^4$ in mean trace
norm, with mean error at most $2D^{-1}+O_h(D^{-3})$.

Now trace $k$ prescribed physical qubits, project the other physical
legs in input-independent unit directions, and put $R=2^k$. For any fixed $\delta>0$, the two-hole mean trace correlation tends to
two whenever $R\le D^{8-\delta}$. For the final row-major prefix the
mean trace distance between the full and truncated cavity states tends
to two whenever $R\le D^{4-\delta}$ and
$1\le r<L/4$, $n=2r(r+1)\le D^h$. The convergence is uniform over
the positions of the traced sites, selected before the draw. In the
prefix assertion $k$ counts all traced sites of the full prefix.
\end{theorem}

\subsection{Leading original-law purity and traced physical qubits}
\label{amp:sec:mixedpurity}
\begin{proof}[Proof of Theorem~\ref{amp:thm:mixedpurity}]
Use the positive correction of order $H=h+8$ in
Theorem~\ref{amp:thm:finitepowers}, and put $t=1/D$, $W=\tilde z^2$.
For fixed $m$ let $Z_{m,e}=\E\tilde z^m$ denote the partition function
with equal identity pins. At $m=2a$ set
$\tau_a=(1\,2)(3\,4)\cdots(2a-1\,2a)$, and let $S_a$ be the
partition function with the indicated pin switched to $\tau_a$,
divided by $Z_{2a,e}$. The replica contractions give
$Z_{2a,e} S_a=\E[W^a P^a]$, since each transposed pair traces the
square of the reduced state.

The finite-power construction gives the following analytic bounds,
with constants depending on $H$ and the fixed replica count $m$.
Its proof applies verbatim to any such $m$: the number of main and
auxiliary labels per site grows only by a constant depending on $m,H$,
and the fixed-domain cancellation holds in every finite $L^m$.
The logarithm of the unrestricted gradient partition function is
$O_{H,m}(n)$ on a fixed disk. Each of its coefficients of degree
less than $H$ is $O_{H,m}(1)$ on the torus, by the bulk-coefficient
cancellation. The ratio imposing the identity pins and trivial
holonomy is within $1/2$ of one on a smaller disk by the
designated-polymer estimate in Section~\ref{amp:sec:edgecorrect}.
The same estimate bounds every switched ratio $S_a$ in modulus
independently of $n$: the switch indicator vanishes on the empty
designated set for each $\tau_a\ne e$. Hence the low coefficients of
$\log Z_{m,e}$ are uniformly bounded and the tail from order $H$ is
$O_{H,m}(n|t|^H)$ by Cauchy's estimates. In the diamond all
coefficients of this logarithm before $H$ vanish by the fixed-domain
identity. For the finitely many tori too small for the templates, use
the positive edge correction of Section~\ref{amp:sec:edgecorrect}.
Their sizes and analytic bounds are bounded in terms of $H,m$.

We compute the low coefficients in the pinned spin model with trivial
holonomy, using single-valued permutations $\pi_i$ extended by the
identity on all unavailable labels. In the diamond extend all exterior
sites by the identity. The total bond cost is even: modulo two each
$|\pi_i^{-1}\pi_j|$ is the sum of the two permutation parities and
each lattice site has degree four. The onsite factors are analytic in
$t^4$, so every pinned partition function, and each ratio above, is even.

For a nonconstant configuration, consider the connected components after
deleting all edges on which the spins disagree. Each component has
boundary at least four, and each disagreeing edge contributes twice to
the sum of these perimeters. By Lemma~\ref{uv:lem:classify}, on the
plane or a torus of side $L\ge6$ a perimeter of four or six isolates a
singleton or an adjacent pair, respectively. If the total cost is at
most six, three components would each have boundary four,
so each would be a singleton or the complement of a singleton, which
cannot partition this lattice into three nonempty parts. More
components already require at least eight edges. With two components
all disagreeing edges separate the same two permutations, so their
common length must be one. Thus cost four isolates a single vertex
and cost six isolates a domino, with the two spin values differing
by a transposition.

For equal pins the larger component is fixed to the identity: the two
distinct nonadjacent torus pins cannot both lie in a singleton or a
domino, and the planar exterior is fixed. At a singleton active site
with $a_i$ available labels there are $\binom{a_i}{2}$ transpositions.
For each fixed auxiliary assignment this cancels its onsite
$\alpha_{a_i}=1-\binom{a_i}{2}t^4+O_{H,m}(t^8)$ to order four.
Holes have neither a variable spin nor an onsite normalization.
At order six there is no contribution involving an onsite mark.
For an active domino with edge $e$ and $c_e$ common labels at its
ends, its contribution is $\binom{c_e}{2}$ before taking the signed
sum over auxiliary assignments.

To evaluate that sum, replace each induced norm $z_B$ in the
counterterms by $x$ if $B$ contains both endpoints of $e$, and by one
otherwise. Multiply the resulting correction raised to the $m$th power
by $x^m$ for the main copies. This polynomial is the signed generating
function for $c_e$: each auxiliary copy is shared on that bond exactly
when its induced patch contains both endpoints. Under the substitution
every nonempty M\"obius difference $H_A$ vanishes except the one
indexed by the two endpoints, which becomes $x-1$. Its formal
weight is three. The only surviving logarithm is
$\log(1+y^3(x-1))$. The scalar correction retains its terms of
weights three and six, and its exponential polynomials agree with
the exponential through quadratic order. It follows that the generating
polynomial is $1+O((x-1)^3)$ at $x=1$. On small tori the same
polynomial is $x^m[1-(x-1)+(x-1)^2]^m$, with the same expansion.
Its second derivative at one is consequently zero, proving cancellation
of the degree-six coefficient for each active domino. Parity and the
analytic bounds now give, for $n\le D^h$,
\[
 |\log Z_{m,e}|\le C_{h,m}(t^8+nt^{h+8})\le C'_{h,m}t^8 .
\]

For $S_1$ the two components must separate the pins. Their prescribed
permutations fix all auxiliary labels, so the auxiliary assignments
sum to one for every eligible singleton or domino. At order four one
may isolate either torus pin, or only the central diamond pin. At
order six any of the four neighbors of an isolated pin completes the
domino, since the torus holes are nonadjacent and $r\ge1$ in the
diamond. The denominator has constant term one and no lower correction.
Uniform boundedness and evenness on a smaller disk therefore give
\[
 S_1=\nu t^4+4\nu t^6+O_h(t^8).
\]
More generally there are four edge-disjoint paths joining the torus
pins by the minimum cut of four and the edge version of Menger's
theorem. In the diamond take four straight rays from the central
hole to the fixed exterior. Along each path the total bond cost is at
least $|\tau_a|=a$ by the triangle inequality on extended permutations.
Every configuration for $S_a$ thus has cost at least $4a$.
Its uniform analytic bound yields
\begin{equation}
 \E[W^aP^a]=O_{h,a}(t^{4a}),\qquad
 \E(W-1)^2=O_h(t^8).
 \label{amp:eq:mixedweightedpowers}
\end{equation}
The second bound follows from $Z_{4,e}-2Z_{2,e}+1$. Splitting at
$W=1/2$ gives $\E P^2\le4\E[W^2P^2]+4\E(W-1)^2=O_h(t^8)$.
Cauchy--Schwarz now gives $|\E(1-W)P|=O_h(t^8)$. As
$\E WP=Z_{2,e}S_1$, this proves the two-term purity formula.
For the diamond use $d=D^4$ and
$\|\rho-I/d\|_1^2\le d(\Tr\rho^2-1/d)$, followed by Jensen.

For a traced bath expand the $k$ physical traces in an arbitrary
fixed product basis, obtaining at most $R$ branches. Each prescribed
branch has the all-projected original Gaussian law, by independence
of the sites and Gaussian unitary invariance at each site. The
normalized marginal is a convex combination of normalized branch
marginals with input-dependent weights. Its purity is at most their
maximum, by convexity of squared Hilbert--Schmidt norm. On the
two-hole torus each branch is pure across the joint system, so its
two marginals have the same purity $P_j$. The joint mixed state has
rank at most $R$. Let $\Pi$ project onto its support. A binary
measurement of $\Pi$, followed by Cauchy--Schwarz, gives
\[
 \tfrac12\|\Delta_U(v,w)\|_1
 \ge1-\Tr[\Pi(\rho_v\otimes\rho_w)]
 \ge1-\sqrt R\,\max_j P_j.
\]
In the final prefix the full state on the hole has rank at most $R$;
the ball state has purity bounded by the maximum over its at most
$R$ branches. Testing on the full state's support gives the lower
bound $1-\sqrt{R\max_jP_j}$ for half the distance, even though the
states share the ball tensors.

For each branch use its own positive correction $W_j$. The event
that any $W_j<1/2$ has probability at most $C_h R D^{-8}$ by
\eqref{amp:eq:mixedweightedpowers}. On its complement $G$, for each
fixed integer $a\ge1$,
\[
 \E[\mathbf1_G\max_j P_j]\le
 \left(\sum_j\E[\mathbf1_{W_j\ge1/2}P_j^a]\right)^{1/a}
 \le C_{h,a}R^{1/a}D^{-4}.
\]
Only the individual branch laws are used. The shortfall of the
mean half-distance from one is bounded on $G^c$ by its probability.
On $G$ its expectation is at most $C_{h,a}R^{1/2+1/a}D^{-4}$
for two holes and $C_{h,a}R^{1/2+1/(2a)}D^{-2}$ for the final
prefix, by Cauchy--Schwarz in the latter case. Given $\delta>0$,
choose $a$ sufficiently large to make both claimed exponents
strictly negative.
\end{proof}
\begin{corollary}[Two corrections to the signed final insertion]
\label{amp:cor:insertionexpansion}
In the fully projected final prefix of Proposition~\ref{amp:prop:lastprefix},
fix $h\ge1$ and assume $n=2r(r+1)\le D^h$. Under the original Gaussian
law, uniformly for $1\le r<L/4$,
\[
 \E[\log R(v\mid S)-\log R(v\mid U)]
 =\gamma_{\rm E}-\frac{1}{2D^4}-\frac{2}{D^6}+O_h(D^{-8}),
\]
where $\gamma_{\rm E}$ is Euler's constant.
\end{corollary}
\begin{proof}
Use $t=D^{-1}$, the ball marginal $\sigma$, $P=\Tr\sigma^2$, and the
correction $W=\tilde z^2$ of Theorem~\ref{amp:thm:mixedpurity}.
In the three-replica moment switch the center pin by the cycle
$(1\,2\,3)$; its numerator is $\E[W^{3/2}\Tr\sigma^3]$.
The four edge-disjoint paths from the center to the fixed exterior
each cost at least two, the transposition length of the cycle.
The uniformly bounded analytic switched ratio and bounded identity
moment in the proof of Theorem~\ref{amp:thm:mixedpurity} therefore
give $\E[W^{3/2}\Tr\sigma^3]=O_h(t^8)$.
Since $\Tr\sigma^3\le1$ and $\Prob(W<1/2)\le4\E(W-1)^2=O_h(t^8)$,
the same bound holds for $\E\Tr\sigma^3$.

Conditional on the cavity, the truncated insertion is
$V=\sum_i\lambda_i E_i$ for the eigenvalues of $\sigma$ and
independent standard exponentials, up to the common deterministic
normalization in~\eqref{amp:eq:lastprobe}. Set $X=V-1$.
Its first three centered moments are $0,P,2\Tr\sigma^3$.
In addition $\E[X^{2j}\mid\sigma]\le C_j P^j$ for $j=2,4$:
the centered cumulants of orders $l\ge2$ are
$(l-1)!\sum_i\lambda_i^l\le(l-1)!P^{l/2}$, and the moment
expansion contains only partitions without singleton blocks.
The cubic expansion of $\log(1+X)$ has error at most $4|X|^4$
on $X\ge-1/2$. The complementary conditional probability is at
most $2^8 C_4 P^4$. On this lower tail the cubic polynomial is
bounded, and $\E[(\log V)^2\mid\sigma]\le C$ uniformly:
$\E[V^2\mid\sigma]\le2$ and convexity gives
$\E[V^{-1/2}\mid\sigma]\le\Gamma(1/2)$. Cauchy--Schwarz on
that tail now yields
\[
 \E[\log V\mid\sigma]
 =-P/2+\tfrac23\Tr\sigma^3+O(P^2).
\]
The full insertion has mean logarithm $-\gamma_{\rm E}$ with
the same normalization. Insert the ball purity expansion and
$\E P^2=O_h(t^8)$ of Theorem~\ref{amp:thm:mixedpurity}.
\end{proof}

\section{The frontier \texorpdfstring{$p=D=2$}{p=D=2}: details}
\label{app:frontier}
This section supplies the proofs and extended analysis for
Section~\ref{sec:frontier}. Section~\ref{sec:initialstrip} proves the
initial-row forgetting bound (Theorem~\ref{thm:prefixstrip}). The next
subsection proves the strip log-norm estimator (Theorem~\ref{thm:striplog}).
The fixed-width strip bound and constant-radius ratio brackets follow
(Proposition~\ref{prop:deepstrip} and Theorem~\ref{thm:radiusfloor})
together with the spatial-average theorems of Section~\ref{sec:meanprefix}
(Theorems~\ref{thm:meanorder} and~\ref{thm:bornmean}). Next,
Sections~\ref{app:separatorrisk}--\ref{app:signedlocalproducts} give a
translation-averaging bound and prove the local-product lower bound of
Section~\ref{sec:separatorcancel}.
Section~\ref{app:frontierbenchmarks} gives the small-torus benchmarks.
Sections~\ref{sec:barriers} and~\ref{sec:mustuse} treat the limits of the
support expansion and site-percolation estimates. Proposition~\ref{prop:seamresampling}
closes the section with a two-site resampling test.

\subsection{Two-column contraction at growing row depth}
\label{sec:initialstrip}

\begin{theorem}[Actual prefixes in the initial rows; proved]
\label{thm:prefixstrip}
Take $p=D=2$ at zero mean. Let $v_i=(q,c)$ in zero-based row-major
coordinates and write $e_i(r)$ for the trace-norm error in~\eqref{eq:apl}.
There is a constant $2^{-16}<a<1$, specified in~\eqref{eq:striprowgain},
such that for $0\le q<r<L/4$ and every column $c$,
\[
 \begin{gathered}
  \E e_i(r)\le 2(1-a^{2(q+1)})^{m(q,r)}, \\
  m(q,r)=\max\!\left\{0,\left\lfloor\frac{r-q-1}{2}\right\rfloor-2\right\}.
 \end{gathered}
\]
In each fixed row $q$, the decay in $r$ is exponential, uniformly in $L$ and
$c$. More generally, for $q+1\le b\log r$ with $0<b<1/(2\log(1/a))$, the
mean error is at most $\exp[-c_b r^{1-2b\log(1/a)}]$ for some $c_b>0$
and all sufficiently large $r$, uniformly over those rows. In particular,
$q+1\le(\log_2 r)/64$ gives $\exp[-\Omega(\sqrt r)]$.
\end{theorem}

\begin{proof}[Proof of Theorem~\ref{thm:prefixstrip}]
Consider two consecutive columns of constant height $h$ in one arm of a prefix
strip. Tracing the upper and lower vertical legs yields a horizontal transfer
that is a completely positive (CP) map on $h$ qubits; scalar site
normalizations cancel in the ratio comparison below. For each of the two sites
in a given row, fix the internal horizontal bond index $d=0,1$ and reshape the
resulting slice as a $4\times4$ matrix from (upper leg, outer horizontal leg)
to (lower leg, physical leg). Denoting these two families of slices by $A_d$
and $B_d$, set
\begin{equation}
 G=A_0\otimes B_0+A_1\otimes B_1,\qquad
 g(G)=s_{\min}(G)^2/s_{\max}(G)^2,\qquad a=\E g(G).
 \label{eq:striprowgain}
\end{equation}
The choice $A_0=B_0=I_4$, $A_1=B_1=0$ gives $G=I_{16}$, so its determinant is a
nonzero polynomial and $g>0$ almost surely. Because $G$ also has strictly
unequal singular values on open sets, $a<1$.

With both outer horizontal legs of each row treated as inputs, composing
$G_1,\ldots,G_h$ vertically (with identities on the untouched factors) yields a
square matrix $W$ from the top pair and all horizontal legs to the bottom pair
and all physical legs. Hence
\[
 \prod_{j=1}^h s_{\min}(G_j)^2\,I
 \ \preceq\ W^\dagger W\ \preceq\
 \prod_{j=1}^h s_{\max}(G_j)^2\,I .
\]
Up to a full transpose and a permutation of the horizontal legs, the Choi
matrix of the horizontal transfer is the partial trace of $W^\dagger W$ over
the top pair: its entries are Gram products summed over top, bottom, and
physical indices, leaving both horizontal strings open. Taking this partial
trace multiplies both ends of the inequality by four. The resulting CP map
$\Phi$ is therefore bounded above and below in CP order by multiples of
$X\mapsto\Tr(X)I$, with the ratio of the lower multiple to the upper one at
least $\prod_j g(G_j)$. A reflected left arm has the same law. Tensoring the
Choi inequalities for a simultaneous pair of arms yields a ratio of at least
$u=\prod_{j=1}^{h_-+h_+}g(G_j)$, even for correlated boundary inputs, with an
empty arm contributing a factor of one.

To see what this bound controls, insert a Hermitian observable $P$ with
$\|P\|_\infty\le1$ at the root of the central piece, and write $K$ and $\tau$
for the boundary operators with insertions $P$ and $I$. Positivity gives
$-\tau\preceq K\preceq\tau$. On the support of $\tau$, measure the width of
the smallest order interval $l\tau\preceq K\preceq u'\tau$ by $u'-l$. Every
positive transfer preserves such an interval; if
$m\Tr(X)I\preceq\Phi(X)\preceq M\Tr(X)I$ for $X\succeq0$, then the new
interval width is at most $(1-m/M)(u'-l)$. Indeed, normalize $\Tr\tau=1$ and
set $Y=\Phi(\tau)$. The unital map on its support
\[
 A\longmapsto Y^{-1/2}\Phi(\tau^{1/2}A\tau^{1/2})Y^{-1/2}
\]
dominates $(m/M)\Tr(\tau A)I$ on positive $A$, and its remainder is positive
and maps the identity to $(1-m/M)I$. Restricting the input to the support of
$\tau$ establishes the width estimate for singular $\tau$ as well.

We now specify the geometry of the simultaneous transfers. Put $k=r-q$ and
start with the three columns at horizontal displacements $-1,0,1$, retaining
every prefix site in them; all active neighbors of the root are then present,
and these columns lie inside the ball. For $|t|\le k$, every prefix site of
column $c+t$ lies in the ball, and on the left and right arms at distance
$j=1,\ldots,k$ their counts are
\[
 h_-(j)=q+\mathbf1_{\{j\le c\}},\qquad
 h_+(j)=q+\mathbf1_{\{j\ge L-c\}} .
\]
Column indices are taken modulo $L$. Since $q<r<L/4$, no vertical wrap occurs
and the top edge of the strip faces an inactive row. Process the paired
columns $(2,3),(4,5),\ldots$ outwards on both arms, applying the two-column
bound whenever the preceding column and both columns of the block have the
same height on each arm. Every input leg then enters the block and the two
cuts form its entire live boundary; any leg without an outward neighbor can
be traced after the bound is applied. Because each arm changes height at most
once, at least $m(q,r)$ pairs are eligible, while the remaining columns are
still processed by their positive transfers.

Stop at the end of this common central strip. Completing it either to the ball
or to the full prefix amounts to contracting against a positive boundary
effect $F$ (possibly joining the two arms). For either completion, the root
expectation $\Tr(KF)/\Tr(\tau F)$ lies in the final order interval almost
surely, so the difference between the two expectations is bounded by the
interval width. Since the initial width is at most two for every $P$,
trace-norm duality bounds $e_i(r)$ pointwise by twice the product of $1-u$
over the eligible pairs. These pairs involve disjoint Gaussian arrays and
satisfy $\E u=a^{h_-+h_+}\ge a^{2(q+1)}$, yielding the stated mean bound. The
growing-depth assertion follows from $1-x\le e^{-x}$, $m(q,r)=\Omega(r)$, and
$a^{2(q+1)}\ge r^{-2b\log(1/a)}$, with the explicit constant supplied by
Lemma~\ref{lem:striprowconstant}.
\end{proof}

Requiring an entire strip transfer to lie in a small neighborhood of a reset
map succeeds only with probability $\exp[-\Theta(h^2)]$; the row factors
in~\eqref{eq:striprowgain} instead yield an average gain exponential in $h$.

\begin{lemma}[An explicit two-site row gain]
\label{lem:striprowconstant}
For the independent standard complex Gaussian slices in~\eqref{eq:striprowgain},
$a\ge(8192\pi\sqrt3)^{-1}>2^{-16}$.
\end{lemma}
\begin{proof}
All matrix norms below are operator norms. Almost surely, $A_1$ is invertible
and $A_1^{-1}A_0$ has four simple eigenvalues $\lambda_i$ with spectral
projections $P_i$, because conditional on $A_1$ this matrix has a density and
its discriminant is a nonzero polynomial. Set $U_i=P_iA_1^{-1}$ and
$d_i=\|U_i\|/\sqrt{1+|\lambda_i|^2}$. Factoring out $A_1$ and expanding in the
spectral projections gives
\[
 (z_0A_0+z_1A_1)^{-1}=\sum_i\frac{U_i}{z_0\lambda_i+z_1},\qquad
 G^{-1}=\sum_i U_i\otimes(\lambda_i B_0+B_1)^{-1}.
\]
Draw $z$ independently and uniformly on the complex projective line, using
unit representatives. The first inverse has a pole at each
$z_i=(1,-\lambda_i)/\sqrt{1+|\lambda_i|^2}$. In the local coordinate
$z=(z_i+t z_i^\perp)/\sqrt{1+|t|^2}$ with
$z_i^\perp=(\overline{\lambda_i},1)/\sqrt{1+|\lambda_i|^2}$, its norm is
$d_i/|t|+O(1)$, while the uniform measure has density $1/[\pi(1+|t|^2)^2]$
with respect to planar area (as seen from the ratio of two independent complex
Gaussians). Away from the four poles, the inverse norm is bounded.
Consequently, for fixed such $A_0,A_1$,
\[
 \lim_{\delta\downarrow0}\delta^{-2}
 \Prob_z\{s_{\min}(z_0A_0+z_1A_1)\le\delta\}=\sum_i d_i^2 .
\]
For each fixed $z$, the pencil is a standard $4\times4$ complex Gaussian
matrix $B$. Its smallest squared singular value has survival probability
$e^{-4x}$ for $x\ge0$, since translating all four eigenvalues by $x$ in the
square complex Wishart density leaves the Vandermonde factor unchanged and
multiplies the exponential by $e^{-4x}$~\cite{sm:edelman}. Fatou's lemma thus
gives $\E\sum_i d_i^2\le4$, and hence $\E\sum_i d_i\le4$. The same law yields
$\E\|B^{-1}\|=2\sqrt{\pi}$. Conditional on $A_0,A_1$, each
$(\lambda_i B_0+B_1)/\sqrt{1+|\lambda_i|^2}$ has the law of $B$, so the
second inverse identity and the triangle inequality give
$\E\|G^{-1}\|\le8\sqrt{\pi}$.

For the forward norm, use $\E\|G\|\le(\E\Tr[(G^\dagger G)^2])^{1/4}$. By
Wick's rule,
$\E\Tr(A_i^\dagger A_j A_k^\dagger A_l)
=64(\delta_{ij}\delta_{kl}+\delta_{il}\delta_{jk})$.
The independent $B$ slices contribute the same factor, and summing their
product over $i,j,k,l\in\{0,1\}$ yields $64^2(4+4+4)=49152$. Applying H\"older's
inequality to $1=g^{1/5}\|G\|^{2/5}\|G^{-1}\|^{2/5}$ then gives
$a\ge(\E\|G\|\,\E\|G^{-1}\|)^{-2}\ge(8192\pi\sqrt3)^{-1}$.
\end{proof}

\begin{theorem}[Two separate cuts in an actual prefix]
\label{thm:prefixseparatearms}
Under the hypotheses of Theorem~\ref{thm:prefixstrip}, set
$h=q+1$, $a=\E g(G)$ as in~\eqref{eq:striprowgain}, and
$k=\max\{0,\lfloor(r-q-1)/4\rfloor-3\}$. Then
\[
 \E e_i(r)\le \min\{2,\ 32\,22^h\exp(-ka^h/4)\}.
\]
For every $0<b<1/\log(1/a)$ and every $h\le b\log r$ this gives
$\E e_i(r)\le\exp[-c_b r^{1-b\log(1/a)}]$ for some $c_b>0$ and all
sufficiently large $r$, uniformly in $L$ and the root column.
In particular $h\le(\log_2 r)/30$ gives $\exp[-\Omega(\sqrt r)]$.
\end{theorem}

\subsection{Comparing the two prefix arms in complete-positive order}
\label{app:prefixseparatearms}
\begin{lemma}[Residues of a Gaussian pencil]
\label{lem:prefixpalm}
With the notation of Lemma~\ref{lem:striprowconstant},
$\E\sum_{i=1}^4 d_i=2\sqrt\pi$ and $a>2^{-15}$.
\end{lemma}
\begin{proof}
At a unit representative of a simple projective zero, complete its
coefficient vector to a unitary basis. Write $X$ for the pencil there,
$Y$ for the orthogonal combination, and $u,v$ for unit left and
right null vectors of $X$. The first-order inverse pole of $X+tY$
has residue $vu^*/(u^*Yv)$, as follows by taking the Schur complement
on the three nonsingular directions. Thus $d_i=1/|u^*Yv|$ in the
unit tangent coordinates of Lemma~\ref{lem:striprowconstant}.

We verify the law at the zeros. In the affine chart let
$M(z)=A_0+zA_1$ and $F(z)=\det M(z)$. For any nonnegative mark $h$,
the expectation of the sum of $h$ over the zeros is the integral
over the $z$-plane of
\[
 \int \delta^{(2)}(F(z))\,|F'(z)|^2 h\,d\mathbb P(A_0,A_1).
\]
Here the delta integral means solving the single complex affine
equation $F(z)=0$ for $(A_0)_{11}$ and dividing by the squared modulus
of its coefficient, the $11$ cofactor of $M(z)$. Indeed, conditional
on the other entries the solution for $(A_0)_{11}$ is a rational
function of $z$. Changing variables on its inverse branches gives
the displayed formula, since its derivative is $-F'(z)$ divided
by that cofactor. Exceptional critical values have zero area.
Almost surely the polynomial has four simple finite zeros with
nonzero $11$ cofactor at each: the discriminant and the requisite
resultant are nonzero polynomials, as witnessed by a diagonal pencil
with distinct roots conjugated by the four-dimensional Fourier matrix.

For fixed $z$, the unitary Gaussian change of variables is
$X=M(z)/\sqrt{1+|z|^2}$ and
$Y=(-\bar z A_0+A_1)/\sqrt{1+|z|^2}$. Since $F(z)$ is a
deterministic multiple of $\det X$, the delta integral in these
coordinates restricts $X$ alone, leaving $Y$ independent standard
Gaussian. This change of coordinates follows equally by inserting
an approximate planar delta on any compact chart with nonzero cofactor,
changing variables there, and exhausting the regular points.
On this fiber $F'(z)=c(z,X)u^*Yv$: the component of $A_1$ along $X$
has zero derivative of the determinant, and $\operatorname{adj}X$ is
a multiple of $vu^*$. Thus the ratio of the integrand with the mark
$h=|u^*Yv|^{-1}$ to its unmarked value, after integrating $Y$, is
$\E|Z|/\E|Z|^2=\sqrt\pi/2$ for a standard complex Gaussian $Z$.
Multiplication by the unmarked count four proves the residue identity.
Unbounded nonnegative marks follow by monotone convergence.

The inverse expansion of Lemma~\ref{lem:striprowconstant} now gives
$\E\|G^{-1}\|\le4\pi$. For $W=G^*G$, Cauchy--Schwarz on the
other fifteen eigenvalues bounds its largest eigenvalue by
\[
 \frac{\Tr W}{16}
 +\sqrt{\frac{15}{16}\left(\Tr W^2-\frac{(\Tr W)^2}{16}\right)}.
\]
Here $\E\Tr W=512$ and $\E\Tr W^2=49152$ by the Gaussian contractions
in that lemma. Jensen twice yields
$(\E\|G\|)^2\le32+\sqrt{30720}$. Therefore
$a^{-1}\le16\pi^2(32+\sqrt{30720})<32768$.
\end{proof}

\begin{proof}[Proof of Theorem~\ref{thm:prefixseparatearms}]
Consider a block of $m\ge1$ consecutive column pairs on one
constant-height arm of height $j\ge1$, with $d=2^j$ horizontal
states. Let $\Phi$ be their composed completely positive transfer,
oriented away from the root. The $b$th pair has, in completely
positive order, lower and upper multiples of the trace-to-identity
map with ratio $u_b=\prod_{i=1}^j g(G_{b,i})$. These tensors are
independent over $i,b$. Write $Y=\Phi(I)\succ0$ and
$\Psi(X)=Y^{-1/2}\Phi(X)Y^{-1/2}$. For every Hermitian $H$ of
operator norm at most one, the spectral width of $\Psi(H)$ is at most
$2\delta$, with $\delta=\prod_{b=2}^m(1-u_b)$. Indeed start with
$-I\preceq H\preceq I$. The first positive transfer preserves this
interval relative to its transferred reference, and each subsequent
pair contracts its width by $1-u_b$ as proved in
Theorem~\ref{thm:prefixstrip}.

In input--output order let $J'$ be the Choi matrix of $\Psi$ and put
$A=d^{-1}\Tr_{\rm out}J'$, which has trace one. In the unnormalized
Pauli-string basis $\{P\}$ the Choi expansion is
$J'=d^{-1}\sum_P P^T\otimes\Psi(P)$. Each $P$ has operator norm one
and $\Psi(I)=I$, so the width bound gives
\[
 \|J'-A\otimes I\|_\infty\le2(d^2-1)\delta/d\le2d\delta .
\]
The first pair also gives a lower bound on $A$. For every unit-trace
positive $X$, its output dominates $u_1/d$ times its output on $I$
by the two trace-to-identity comparisons. All later maps are positive,
so $\Psi(X)\succeq(u_1/d)I$. Taking the normalized output trace
gives $\Tr(AX^T)\ge u_1/d$ and $A\succeq(u_1/d)I$.
After undoing the whitening, the Choi matrix of $\Phi$ therefore
satisfies
\[
 (1-\Delta) A\otimes Y\preceq J_\Phi\preceq(1+\Delta) A\otimes Y,
 \qquad \Delta=2d^2\delta/u_1 .
\]
The product $A\otimes Y$ is the Choi matrix of a positive
measure-and-prepare map with fixed output. The comparison applies
inside an arbitrary positive network, including one in which the
two arms are joined through the far boundary.

On each arm take columns $2,\ldots,r-q$ by outward displacement.
These are common to both completions. Their heights change at most
once on each arm by the formulas in Theorem~\ref{thm:prefixstrip}.
The longest run has at least $\lceil(r-q-1)/2\rceil$ columns.
Reserve one column at each end and partition the rest into consecutive
pairs, dropping a last odd column. When $k>0$ there are at least
$k+1$ pairs on each arm, with both cuts at fixed height. Runs can
be selected at different displacements on the two sides. A
zero-height run is already a cut and carries $\Delta=0$.
Replacing the two selected Choi matrices by their products separates
the root interval from the whole exterior: between the two cuts the
prefix and the ball contain exactly the same active sites, and the
vertical boundaries there are inactive. Thus the normalized root state
after replacement is identical for both completions.

For each completion the unnormalized root matrix lies between
$\alpha$ and $\beta$ times its replaced version when the two
$\Delta$'s sum to $s_0\le1/4$, where
$\alpha=\prod(1-\Delta)$ and $\beta=\prod(1+\Delta)$.
Both replaced matrices are nonzero almost surely: the factors on
the cuts are strictly positive and the original root trace is positive.
Normalizing a positive matrix within this interval changes it in
trace norm by at most $2(\beta-\alpha)/\alpha$, by subtracting the
lower matrix before normalizing. Here $\beta-\alpha=2s_0$ and
$\alpha\ge3/4$. The triangle inequality for the two completions and
the trivial distance bound two for $s_0>1/4$ therefore give
$e_i(r)\le12\sum_{\pm}\min(1,\Delta_\pm)$.

Take the one-quarter moment of each $\Delta$ separately.
Lemma~\ref{lem:striprowconstant} proves
$\E\|G\|\,\E\|G^{-1}\|\le(8192\pi\sqrt3)^{1/2}$.
Cauchy--Schwarz then gives
$\E g^{-1/4}\le(8192\pi\sqrt3)^{1/4}<15$.
The first pair is independent of the others, and concavity yields
$\E(1-u_b)^{1/4}\le1-a^j/4$.
Consequently
\[
 \E\min(1,\Delta)\le
 2^{1/4}(15\sqrt2)^j\exp[-(m-1)a^j/4].
\]
Using $j\le h$, $m-1\ge k$ and the distance bound two when $k=0$
proves the displayed estimate. For $h\le b\log r$ the factor $22^h$
is polynomial in $r$, while $ka^h=\Omega(r^{1-b\log(1/a)})$.
Finally $a>2^{-15}$ from Lemma~\ref{lem:prefixpalm} gives the stated
explicit depth.
\end{proof}

\subsection{A strip estimator for the log norm}

\begin{proposition}[Finite-width strip bound]
\label{frontier:prop:stripwidth}
At zero mean and $p=D=2$, let $1\le w<L$, $L\ge3$, and $0<\eta<1$.
There is a deterministic estimator $\widehat\ell_w$ for $\log Z$ using
$N\,2^{O(w)}$ arithmetic operations. Put $s=\lceil L/(w+1)\rceil$ and
\[
 K_w=\left[\frac{31}{28}\left(\frac{31}{24}\right)^{L-2}
                   \frac{31}{16}\right]^s .
\]
Then
\[
 \Prob\!\left\{\left|\widehat\ell_w-\log Z\right|>
          \tfrac12\log K_w+\log(2/\eta)\right\}\le\eta .
\]
In particular, choosing $w=\min\{L-1,\lceil\log N\rceil\}$ yields polynomial
arithmetic cost and additive error $O(1/\log N+N^{-1}\log(2/\eta))$ for the
intensive log norm $N^{-1}\log Z$.
\end{proposition}

\begin{proof}[Proof of Proposition~\ref{frontier:prop:stripwidth} and Theorem~\ref{thm:striplog}]
Let $S$ consist of rows $j(w+1)$, $0\le j<s$, in zero-based coordinates, so
that every cyclic gap contains at most $w$ unremoved rows. Write
$b_v=\Tr(M_v)/16$ and set
\[
 H=2^{3N}F(V\setminus S)\prod_{v\in S}b_v,\qquad
 \widehat\ell_w=\log H-\tfrac12\log K_w .
\]
Because the inactive identity factors over its four legs, evaluating
$F(V\setminus S)$ separates into cylindrical strips with traced vertical ends
(including the known scalar factors from inactive bonds). Sweeping each strip
around the horizontal cycle keeps at most $2w$ double bonds across the two
cuts, at a total cost of $N\,2^{O(w)}$.

Condition on the tensors outside $S$ and on the radii of all tensors in $S$;
the remaining site directions are then independent and uniform on the unit
sphere of $\mathbb C^{32}$. Restore the deleted rows one at a time, and within
each row restore the sites consecutively around the cycle. By
Lemma~\ref{lem:telescope}, $T=Z/H$ is the product of the restored ratios
$R'_v=\Tr(\hat\rho_v M_v)/b_v$, each with conditional mean $\E R'_v=1$ given
the past. At a site with $d$ horizontal neighbors still inactive,
Lemma~\ref{lem:purification} gives
$\hat\rho_v=(I_\ell/\ell)\otimes\sigma$ with $\ell=2^d$. By convexity of the
reciprocal in $\sigma$, it suffices to bound the conditional inverse mean for
pure $\sigma$. Then $R'_v=(16/\ell)B$ with $B\sim{\rm Beta}(2\ell,32-2\ell)$,
since $B$ is the mass of a uniform unit vector on a $2\ell$-dimensional
subspace. Hence
\[
 \E[(R'_v)^{-1}\mid\text{past}]\le
       \frac{\ell}{16}\frac{31}{2\ell-1}.
\]
In each row, the first, intermediate, and last restorations have $\ell=4,2,1$,
respectively. Iterating the conditional expectations gives $\E T=1$ and
$\E T^{-1}\le K_w$, still conditional on the initial data. Applying Markov's
inequality to $T$ and $T^{-1}$ places $Z$ in $[H\eta/(2K_w),\,2H/\eta]$ with
conditional probability at least $1-\eta$. The log midpoint of this interval is
$\widehat\ell_w$, and since $sL=O(N/(w+1)+L)$, the asserted error per site
follows.
\end{proof}

An implementation returning $\log H$, $\widehat\ell_w$, and the error radius
is provided in \path{strip_log_norm.py}, which rescales each column
transfer during its floating-point contraction.

\subsection{Bulk prefix bounds and instance-wise certificates}
\label{sec:bulkcert}

We next bracket individual cavity ratios with local patches, turn to
site-averaged truncation errors, and then examine whether signed logarithmic
errors cancel when we multiply truncated ratios to estimate the full squared
norm $Z$.
Fixed-width vertical strips exhibit exponential vertical forgetting at all row
depths (Proposition~\ref{prop:deepstrip}), while lateral influence remains
open. For the full prefix $U_i$, the local radius-$r$ patch with open cut bonds
brackets the true ratio over positive exterior completions.

At $L\ge 9$, the lower bound is strictly positive almost surely at every root
by radius $3$, whereas radius $2$ gives a zero lower bound at the final root
(Theorem~\ref{thm:radiusfloor}). At $L\ge 10$ and radius $4$, every completion
at a given root and realization shares an almost surely positive maximally
mixed component (Corollary~\ref{cor:jointfloor}).
Multiplying these exterior-completion bounds gives a per-instance certificate
$A\le Z\le B$ whose relative accuracy depends on $B/A$, whereas
Section~\ref{sec:meanprefix} controls the spatial average of the actual site-wise
truncation errors.

\subsection{The vertical strip at every row depth}

To probe arbitrary row depths $q$, fix a root $v_i=(q,c)$ and first restrict
its prefix $U_i$ to the vertical strip $S_w$ of columns within cyclic
horizontal distance $w$ of $c$, retaining the full vertical history inside
those $2w+1$ columns. Write $C_t$ for the band of rows within cyclic vertical
distance $t$ of $q$.

\begin{proposition}[Vertical forgetting inside a strip; proved]\label{prop:deepstrip}
For every root $v_i=(q,c)$ and integers $1\le t<L/4$ and $w\ge1$ with
$2w+1<L$, set $d=2w+1$ and $m_t=\max\{0,\lfloor(t-1)/2\rfloor-2\}$. Then
\[
 \E\|\hat\rho_{v_i}[U_i\cap S_w]-
       \hat\rho_{v_i}[U_i\cap S_w\cap C_t]\|_1
 \le 2(1-a^{2d})^{m_t},
\]
improving to $2(1-a^d)^{m_t}$ when $t\le q<L-t$, with $a$
from~\eqref{eq:striprowgain}. Thus fixed-width strips forget vertically at an
exponential rate independent of row depth; what remains open is bounding the
lateral truncation from $U_i$ to $U_i\cap S_w$.
\end{proposition}

\begin{proof}[Proof of Proposition~\ref{prop:deepstrip}]
With the vertical strip $S_w$ and row band $C_t$ around $v_i=(q,c)$ as in
Proposition~\ref{prop:deepstrip}, cut the horizontal sides of $S_w$ at the
outset in both networks. Start with the three rows at displacements $0,\pm1$
from the root, which contain all its retained neighbors. For $1\le j\le t$,
the arms at displacements $-j,+j$ have widths
\[
 d\,\mathbf1_{\{j\le q\}},\qquad d\,\mathbf1_{\{j\ge L-q\}},
 \qquad d=2w+1 .
\]
Indeed, every row of the original prefix other than the root's is either
fully present or absent, so each width changes at most once. Transfer
outwards in paired rows $(2,3),(4,5),\ldots$ on both arms, calling a pair
eligible when its widths match the preceding row on each arm. There are at
least $m_t$ disjoint eligible pairs, and their horizontal ends are traced
out by the strip restriction. Rotating the two-column calculation in the
proof of Theorem~\ref{thm:prefixstrip} shows that each eligible pair removes
at least a fraction $\prod_{j=1}^{h_-+h_+}g(G_j)$ of the order-interval
width, where $h_\pm\in\{0,d\}$, and this bound applies to the joint effect
on both ends. Width transitions and leftover rows preserve order intervals,
so independence of the pairs yields the first estimate. In the stated bulk
range the lower arm is empty and the upper arm has width $d$ throughout.
\end{proof}

The full-height strip ratio can be evaluated exactly by a vertical sweep
that retains $O(w)$ double bonds, including any crossing a periodic seam.
A sufficient spatial input for the norm-approximation guarantee of
Corollary~\ref{cor:M} is therefore
\[
 \frac1N\sum_i\E\|\hat\rho_{v_i}[U_i]-\hat\rho_{v_i}[U_i\cap S_w]\|_1
 \le CL^b e^{-\beta w}
\]
for fixed $C,b,\beta>0$ and $w<L/4$. By Lemma~\ref{lem:probe}, the expected
absolute log error of the strip product is at most twice the unnormalized
sum on the left. Choosing $w$ logarithmic and applying Markov's inequality
proves the claim as in Theorem~\ref{thm:A}, at cost $NL\,2^{O(w)}$ for
separate strip sweeps; when $w\ge L/4$, exact torus contraction applies.
This isolates the lateral truncation still needed once the vertical history
is included.

\subsection{Local intervals for the actual prefix ratios}

Returning to the full prefix $U_i$, we can bracket each true cavity ratio
$R(v_i\mid U_i)$ deterministically using only tensors in $B_r(v_i)$. Contract
$(U_i\cup\{v_i\})\cap B_r(v_i)$ twice, tracing all internal physical legs and
inactive bonds while leaving open the cut bonds to $U_i\setminus B_r(v_i)$:
inserting $I$ at $v_i$ gives a positive cut operator $T_{i,r}$, and inserting
the realized $M_{v_i}$ (under the same scalar normalization) gives $K_{i,r}$.
Let $l_{i,r}\le u_{i,r}$ be the extreme generalized eigenvalues of the pair
$(K_{i,r},T_{i,r})$ on $\operatorname{supp}T_{i,r}$.

\begin{theorem}[A sharp local radius for positive ratio bounds; proved]
\label{thm:radiusfloor}
On the zero-mean $p=D=2$ torus with $L\ge9$, the intervals $[l_{i,r},u_{i,r}]$
are nested in $r$, contain $R(v_i\mid U_i)$, and have sharp endpoints over all
positive exterior cut effects with nonzero denominator. Almost surely,
$l_{i,3}>0$ at every root (including the final root $v_N$), whereas
$l_{N,2}=0$. Moreover, with $b_i=\Tr(M_{v_i})/16$, there exist absolute
constants $s>0$ and $C<\infty$ such that
\[
 \sup_{L\ge9,\,1\le i\le N}\E\big[(l_{i,3}/b_i)^{-s}\big]\le C.
\]
\end{theorem}

\begin{proof}[Proof of Theorem~\ref{thm:radiusfloor}]
Suppress the subscripts $i,r$. Absorbing the full transpose of the exterior
Gram matrix into the positive effect $E$, we write the completed ratio as
$\Tr(KE)/\Tr(TE)$, where positivity gives
$0\preceq K\preceq\|M_{v_i}\|_\infty T$. On the support of $T$, the extrema
over $E$ are the extreme eigenvalues of $T^{-1/2}KT^{-1/2}$, each attained
by a rank-one test after whitening. Enlarging the window pulls every outer
effect back to a positive effect on the earlier cut, proving both inclusion
of the true ratio and nesting, even when $T$ is singular.

Consider first a fully active radius-three diamond with all exterior bonds
open, comprising 25 sites and 28 cut legs. View the single-layer contraction
as a matrix from the cut to the physical outputs; its Gram matrix is $K$,
or $T$ when the root instead copies its four legs to a 16-dimensional output
to implement $I$. In either case the rank is at most $2^{24}$: replacing the
three open legs at each of the four axis tips by its single inward leg and
its physical leg removes four binary indices from the separating cut.

For the matching lower bound on the rank of $K$, use root-centered
coordinates $(x,y)$ and consider the six noncentral sites in the sector
$x\ge1,\ y\ge0,\ x+y\le3$ together with its three rotations
(Figure~\ref{fig:bulkroutes}, left). Route the physical bit of $(1,0)$ to
$(2,0)$, where it and the physical bit of $(2,0)$ are sent on to $(3,0)$
and $(2,1)$; route the physical bit of $(1,1)$ to $(1,2)$. Each of the three
outer sites $(3,0),(2,1),(1,2)$ then sends its arriving bit and its own
physical bit out along its $+x$ and $+y$ bonds. Rotating this construction
yields 24 edge-disjoint routes, one from each noncentral site. Choosing
local tensors that identify the two indices along each route at every site,
and pinning all unused indices---including those at the root---to zero,
produces a $2^{24}$-dimensional identity minor of the single-layer matrix
when the routed cut bits are read out. Because this minor is a nonzero
polynomial in the original tensors, the Gaussian rank achieves this lower
bound almost surely. Since $K\preceq\|M_{v_i}\|_\infty T$, the two Gram
matrices share the same support almost surely.

This support equality extends to every prefix pattern. Conditionally on the
retained tensors, averaging each missing site's $M_x$ to $I$ by independence
and multilinearity preserves equality of the two kernels, because for any
random positive matrix $X$, $\ker\E X$ consists precisely of the vectors
annihilated by $X$ almost surely. Tracing out external legs that face
inactive sites also preserves support equality, since two positive matrices
with the same support dominate positive multiples of one another. Any
identity factors left on the cut by inactive inner sites cancel from the
pencil. This recovers the stated $K,T$ and yields $l_{i,3}>0$.

At the last root, every other site is retained. At radius two there are 12
noncentral sites, so inserting the actual root gives rank at most $2^{13}$.
With $I$ at the root there are four extra source bits. In the positive
sector, send the root's $+x$ bit and the physical bit of $(1,0)$ to $(2,0)$
and $(1,1)$, and at each of these two sites route the arriving bit and its
own physical bit out along $+x$ and $+y$. Rotating through all four sectors
gives 16 independent routes and hence rank at least $2^{16}$ for $T$ almost
surely by the same minor argument. Thus $K$ has a null direction on the
support of $T$. All diamonds used here embed in the asserted tori.

For the quantitative tail, fix the local pattern and let $k$ be the almost
sure rank of $K$ at radius three, which is constant because its minors are
polynomials. The $k$th elementary symmetric function $P$ of the eigenvalues
of $K$ is a nonzero real polynomial that agrees almost surely with the
product of its positive eigenvalues. In terms of the raw Gaussian tensors
and fixed deterministic bond normalizations, $P$ has degree at most $50k$.
On the common support,
\[
 \frac{l_{i,3}}{b_i}\ \ge\
 \frac{P}{b_i\,\|T\|_\infty\,\|K\|_\infty^{\,k-1}} .
\]
The denominator has finite moments of every positive order. Integrating the
Carbery--Wright small-ball bound at zero gives $\E |P|^{-u}<\infty$ for
$u<1/D$ for any nonzero Gaussian polynomial of degree
$D$~\cite{sm:carberywright}, while a constant polynomial poses no restriction.
Since $k\le2^{28}$, Cauchy--Schwarz permits, for example,
$s=(200\cdot2^{28})^{-1}$. Because only finitely many active-site and
cut-leg patterns occur in this fixed diamond, taking the maximum of their
moment bounds gives a constant $C$ independent of $L$ and $i$.
\end{proof}

Multiplying the local endpoints across all $i$ with the prefactor $8^N$ gives
instance-specific bounds $A\le Z\le B$. Whenever $A>0$, the harmonic midpoint
$2AB/(A+B)$ achieves certified relative error at most $(B-A)/(B+A)$, and one
may adaptively enlarge $r$ at roots with wide intervals without invalidating
the certificate. Theorem~\ref{thm:radiusfloor} guarantees $A>0$ already at
$r=3$.

\begin{corollary}[Bulk roots with small boundary dependence]\label{cor:bulksites}
For every $\delta>0$, there exist $c_\delta,c_\delta'>0$, independent of all
sufficiently large $L$, such that with probability at least
$1-e^{-c_\delta' N}$ at least $c_\delta N$ roots with $L/4\le q\le3L/4$
satisfy $e_i(r)\le\delta$ for every $r\ge3$.
\end{corollary}
\begin{proof}
Write $K(H)$ for the cut Gram matrix with root insertion $H$, and insert
the fixed projector $P_0=|0000\rangle\langle0000|$ at the root. Because the
24 routes in the preceding proof avoid the root, that rank witness also
applies to $K(P_0)$, and the same conditional averaging and partial traces
show that $K(P_0)$ and $T$ generically share the same support for each local
mask. Choose tensors for which both attain the maximal rank $k$ of $T$, and
at every active neighbor of the root set the index-one slice on its root
leg to zero. This leaves $K(P_0)$ unchanged, so $T$ retains rank $k$. For
these tensors, every admissible exterior produces the same normalized root
state $\rho_*$, with each active root leg pinned to zero and each inactive
leg carrying $I/2$.

In an open neighborhood of this witness, the $k$th eigenvalue of $T$
remains bounded away from zero and the rank of $T$ cannot increase. For
every root Pauli $H$, the operator $K(H)-\Tr(\rho_*H)T$ vanishes at the
witness and is always supported on $T$, since $-T\preceq K(H)\preceq T$;
its whitened operator norm therefore tends to zero at the witness. Since
the finitely many Pauli coefficients control the trace norm on the
four-qubit root, we can shrink the neighborhood so that the diameter of
all normalized root states achievable by varying the exterior is at most
$\delta$. Full Gaussian support assigns this event a positive probability
bounded below by a common $p_\delta>0$ across the finite set of masks. Both
the full prefix and every radius-$r$ completion for $r\ge3$ belong to this
family. Selecting $\Omega(N)$ roots in the central rows on a grid of
spacing seven away from the periodic seam yields disjoint radius-three
diamonds and hence independent events; a binomial lower-tail bound completes
the proof.
\end{proof}

To quantify what remains, set $W_{i,r}=(u_{i,r}-l_{i,r})/b_i$. A sufficient
condition for the polynomial-time relative algorithm is
$N^{-1}\sum_i\E W_{i,r}\le C_1 L^b e^{-\beta r}$ for $3\le r<L/4$, with
fixed $b,\beta,C_1$. Indeed, taking $t=\min\{1,(\eta/(2CN))^{1/s}\}$ from
the preceding theorem ensures that, except with probability $\eta/2$, all
normalized lower endpoints are at least $t$ simultaneously for all $r\ge3$.
Choose $r$ so that $\E\sum_i W_{i,r}\le\eta\epsilon t/4$; except with a
further probability $\eta/2$, the sum $\sum_i W_{i,r}$ is at most
$\epsilon t/2$. Bounds on the endpoints to mesh $\epsilon t/(8N)$ after
division by $b_i$ then suffice: the rounded lower endpoints are at least
$7t/8$ and the rounded widths sum to at most $3\epsilon t/4$, so the global
lower and upper products $A\le Z\le B$ described after
Theorem~\ref{thm:radiusfloor} satisfy $\log(B/A)\le\epsilon$. There are
$O(r)$ cut legs, and a row sweep computes both patch Gram matrices in
$2^{O(r)}$ arithmetic operations. Bisection on $[0,16]$ uses
positive-semidefinite tests on $K-x b_i T$ and $x b_i T-K$, requiring
$O(\log(N/(\eta\epsilon)))$ steps to reach the target mesh. Under the decay
hypothesis $r$ is logarithmic in $N/(\eta\epsilon)$, while exact contraction
handles $L<9$ or $r\ge L/4$. This proves the conditional reduction; note
that the width hypothesis ranges over all positive boundary effects and can
be stronger than actual-prefix locality.

\paragraph{Computing the intervals.}
The script \path{prefix_ratio_certificate.py} implements the pencil and,
for binary inputs, certifies outward-rounded endpoints via exact Hermitian
elimination (a coarse grid can round a strictly positive lower endpoint down
to zero); its floating-point mode estimates spectra on the numerically
resolved support. The bulk diagnostic shrinks the cut by removing any site
with three exterior bonds and one interior bond. Almost surely, its map from
the three exterior legs to the interior and physical legs is a surjective
$4\times8$ Gaussian matrix, so any positive effect on the interior leg and
the remaining cut can be realized on the earlier cut by lifting its tensor
product with a normalized physical identity through a right inverse. This
preserves the extremal interval, and dropping the site always yields a valid
outer interval even if surjectivity fails.

\subsection{A lower bound on bulk truncation errors}
\begin{proposition}[Influence of one omitted bulk tensor]
\label{prop:bulkresampling}
On the zero-mean $p=D=2$ torus, let $v=(q,c)$ with $1\le r<L/4$, $n=r+1$,
and $q\ge n$. Put $w=(q-n,c)$ and let $\rho$ be the normalized one-hole
state of the actual row-major prefix at $v$. For every estimator $S$
depending only on the tensors other than $A_w$ (or any subset of them),
\[
  \E\|\rho-S\|_1\ \ge\ 2^{-26n}.
\]
This bound holds conditionally on the tensors off the $n$-site vertical
segment from the northern neighbor of $v$ to $w$, for almost every such
exterior. For the true ratio $R=\Tr(\rho M_v)$, any scalar predictor $g$
with the same information (including access to $M_v$) satisfies, after
averaging over the root probe as well,
\[
  \E|\log R-g|\ \ge\ (24\sqrt6)^{-1}2^{-26n}.
\]
In particular, for the radius-$r$ prefix algorithm, the sum of mean
absolute sitewise log errors is at least
$(24\sqrt6)^{-1}L(L-r-1)2^{-26(r+1)}$, so keeping this sum bounded requires
$r=\Omega(\log N)$.
\end{proposition}
\begin{proof}
Fix the tensors off the segment and resample only $A_w$, obtaining a state
$\rho'$ paired with the same estimate $S$. Since $(\rho,S)$ and $(\rho',S)$
have the same conditional law, the triangle inequality gives
$\E\|\rho-S\|_1\ge\tfrac12\E\|\rho-\rho'\|_1$ conditionally on the
exterior. Measure Pauli $Z$ on the northern leg of $v$ and place the
identity on the other three legs, which traces them out separately.
Removing the segment leaves a positive exterior effect $F$ on its two
horizontal legs per site and the northern leg of $w$, while the southern
leg at the first site is the measured qubit. Because $n<L-1$ and the
columns are periodic with $L\ge5$, the segment is an induced path even when
$q=n$ or $q=L-1$, with all remaining wraparound connections absorbed into
$F$. Almost surely, we may absorb a full transpose into $F$ and normalize
$\Tr F=1$.

Normalize each segment tensor by its Frobenius norm; the resulting
directions are independent Haar-distributed unit vectors in
$\mathbb C^{32}$, and both the removed norms and the factors $1/2$ per
physical trace cancel in each normalized state. For the two samples
($j=0,1$), let $z_j$ and $t_j$ be the raw trace and raw $Z$ insertion built
from these unit tensors, with the common normalizations suppressed.
Successive matrix contractions show that the single-layer path tensor has
Frobenius norm at most the product of the site norms, and since
$\|F\|_\infty\le1$, both $z_j$ are at most one. With $P=t_0z_1-t_1z_0$, the
difference between the normalized $Z$ expectations therefore has magnitude
$|P|/(z_0z_1)\ge|P|$ almost surely.

Choose a computational basis string $b$ with $F_{bb}\ge2^{-(2n+1)}$. At
each common site, pin the horizontal indices to their bits in $b$, set the
physical index to zero, and put $\delta_{\rm north,south}/\sqrt2$ on the
vertical legs. At $w$, pin the three exterior legs to $b$, the physical leg
to zero, and the southern leg to $j$ in sample $j$. Every tensor in this
tuple is a unit vector; both traces equal $2^{-(n-1)}F_{bb}\ge2^{-3n}$, and
the Pauli readings have opposite signs, giving $|P|\ge 2^{1-6n}$.

On the unit sphere in $\mathbb C^{32}$, the space of restrictions of
polynomials homogeneous of degree $k$ in a vector and degree $k$ in its
conjugate has dimension at most $D_k=\binom{32+k-1}{k}^2$. By unitary
invariance, its $L^2$ reproducing kernel has constant diagonal, which
integration identifies with the dimension. Cauchy--Schwarz bounds every
kernel entry by $D_k$, so evaluation at any unit vector is at most $D_k$
times the Haar $L^1$ norm. Applying this bound successively to $P$---with
$k=2$ at each of the $n-1$ common sites and $k=1$ for each of the two
independent endpoint copies---yields a conditional risk of at least
\[
  \tfrac12\E|P|\ \ge\
  \frac{2^{-6n}}{(528^2)^{\,n-1}32^4}\ \ge\ 2^{-26n}.
\]

For the scalar bound, average over the fresh root probe as well. For a
fixed pair of states $\rho,\rho'$, set $X=\Tr(\rho M_v)$,
$Y=\Tr(\rho'M_v)$, $T=X-Y$, and $V=\|\rho-\rho'\|_2^2/2$. In an eigenbasis
of $\rho-\rho'$, $T$ is a trace-zero linear combination of independent
$\operatorname{Gamma}(2,1)/2$ variables, whose second and fourth cumulants
give $\E T^2=V$ and $\E T^4=3V^2+\tfrac34\Tr[(\rho-\rho')^4]\le6V^2$.
Interpolation yields $\E|T|\ge\sqrt{V/6}$, while
$\E\max(X,Y)^2\le\E(X^2+Y^2)\le3$. For $V>0$, two applications of
Cauchy--Schwarz give
\[
  \E|\log X-\log Y|
  \ge \E\frac{|T|}{\max(X,Y)}
  \ge \frac{(\E|T|)^2}{\E[|T|\max(X,Y)]}
  \ge \frac{\sqrt V}{6\sqrt3}
  \ge \frac{\|\rho-\rho'\|_1}{24\sqrt6}.
\]
The last step uses the root dimension 16, and the case $V=0$ is immediate.
Passing to the common predictor $g$ again costs a factor of two by the
triangle inequality. Since there are $L(L-n)$ eligible roots and $w$ lies
outside their radius-$r$ balls, summing gives the final bound. Note that
this bound addresses the absolute-error argument of Theorem~\ref{thm:A};
signed errors from different ratios can cancel.
\end{proof}

\subsection{A radius-four lower bound for the joint root and cut state}

\begin{figure}[htbp]
\centering
\begin{tikzpicture}[x=0.83cm,y=0.83cm,>=stealth,
  wire/.style={->,semithick,shorten <=1.3pt,shorten >=1.3pt},
  site/.style={circle,fill=black,inner sep=1.5pt}]
 \begin{scope}
  \foreach \x/\y/\u/\v in {1/0/2/0,2/0/3/0,2/0/2/1,1/1/1/2}
   \draw[wire] (\x,\y)--(\u,\v);
  \foreach \x/\y in {3/0,2/1,1/2}{
   \draw[wire] (\x,\y)--++(.55,0);
   \draw[wire] (\x,\y)--++(0,.55);
  }
  \foreach \x/\y in {1/0,2/0,3/0,1/1,2/1,1/2}
   \node[site] at (\x,\y) {};
  \node[font=\small] at (2.2,-.65) {Radius three};
 \end{scope}
 \begin{scope}[xshift=5.3cm]
  \node[draw,inner sep=2pt,font=\scriptsize] (root) at (0,0) {root};
  \draw[wire] (root)--(1,0);
  \foreach \x/\y/\u/\v in {4/0/3/0,3/1/2/1,2/2/1/2,1/3/1/2,1/2/1/1}
   \draw[wire] (\x,\y)--(\u,\v);
  \foreach \x/\y in {4/0,3/1,2/2,1/3}{
   \draw[wire] (\x+.55,\y)--(\x,\y);
   \draw[wire] (\x,\y+.55)--(\x,\y);
  }
  \foreach \x/\y in {1/0,4/0,3/1,2/2,1/3,3/0,2/1,1/2,1/1}
   \node[site] at (\x,\y) {};
  \node[font=\small] at (2.2,-.65) {Radius four};
 \end{scope}
\end{tikzpicture}
\caption{One of the four rotated sectors in each rank witness, showing only
used bonds; each arrow carries one bit on a virtual bond. At radius three,
each dot supplies one physical input and six bits leave the patch. At radius
four, eight exterior bits and one root bit enter, and each dot absorbs one
bit at a distinct physical output.}
\label{fig:bulkroutes}
\end{figure}
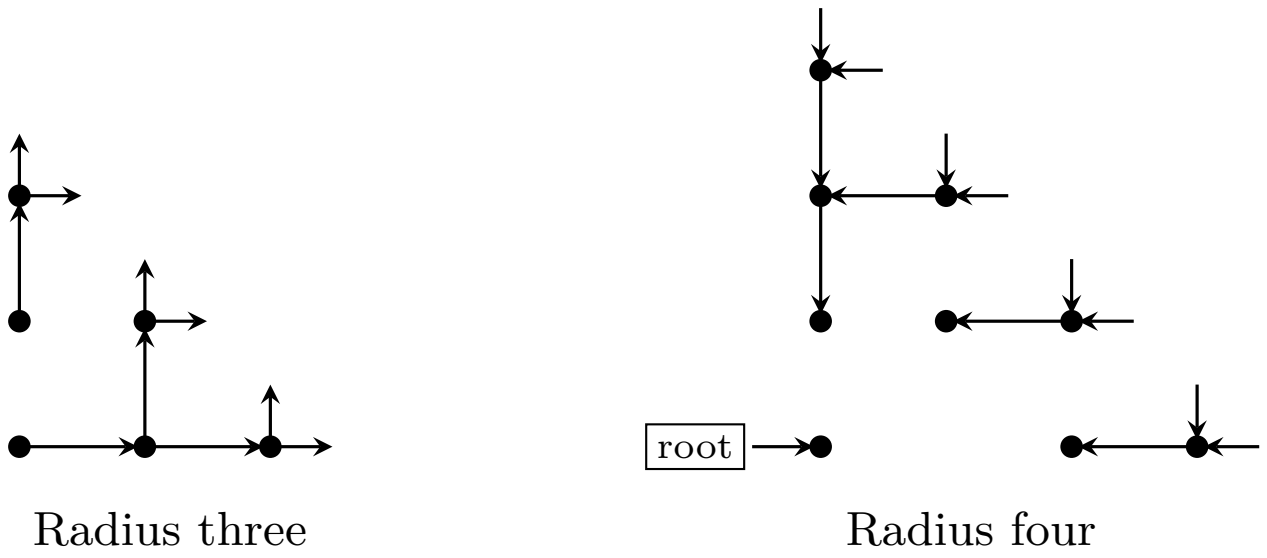

\begin{corollary}[A common mixed component at every row depth]
\label{cor:jointfloor}
Let $L\ge10$ and $p=D=2$ in the original zero-mean ensemble. In the
radius-four prefix patch, leave both the four virtual legs $A$ of the root
and the exterior cut $B$ open, and write $\Omega_{AB}$ for the resulting
positive operator and $T_B=\Tr_A\Omega_{AB}$. Almost surely, there exists a
patch-dependent constant $0<c_i\le1$ such that
\[
 \Omega_{AB}\succeq c_i\,\frac{I_A}{16}\otimes T_B .
\]
There exist absolute constants $s,C>0$ with $\E c_i^{-s}\le C$, uniformly
in $L$ and the root. For any two positive exterior effects $F,F'$ with
nonzero denominators, the corresponding normalized root states satisfy
\[
 \|\rho_A^F-\rho_A^{F'}\|_1\le2(1-c_i).
\]
In particular, $\E e_i(r)\le 2(1-C^{-1/s})<2$ uniformly for $r\ge4$. At the
last root, a radius-three exterior effect can almost surely produce a
singular root state, so radius four is sharp even for the root-state lower
bound. The joint operator inequality also remains valid after tensoring
with the identity on an auxiliary space.
\end{corollary}
\begin{proof}
Consider first the full radius-four diamond, with every noncentral site
active and all exterior bonds open; it has 40 noncentral sites and 36
exterior legs. At each of the four axial tips, the three exterior legs
connect to one interior leg and one physical leg, so shifting the cut
across all four tips yields $\rank T_B\le2^{32}$. Regard the single layer
as a matrix from the four root legs and 36 exterior legs to the 40 physical
legs; its Gram matrix is $\Omega_{AB}$ up to complex conjugation. Positivity
implies $\operatorname{supp}\Omega_{AB}\subseteq\mathcal H_A\otimes
\operatorname{supp}T_B$, and hence $\rank\Omega_{AB}\le2^{36}$.

To achieve equality, route nine bits in the sector $x\ge1$, $y\ge0$,
$x+y\le4$ and rotate the construction into the other three sectors
(Figure~\ref{fig:bulkroutes}, right). Send the root's $+x$ bit to the
physical leg at $(1,0)$. At each of the four outer sites
$(4,0),(3,1),(2,2),(1,3)$, take the exterior $+x,+y$ legs as inputs: send
the first bit to that site's physical leg and the second inwards to
$(3,0),(2,1),(1,2),(1,2)$, respectively. The first three arriving bits exit
at their respective physical legs, while the fourth continues from $(1,2)$
to the physical leg of $(1,1)$. All 36 routes use distinct edges and
distinct physical outputs. Pairing consecutive indices along each route
with Kronecker deltas at its sites and pinning all unused indices to zero
produces an identity minor of size $2^{36}$. Its determinant is a nonzero
polynomial, so the upper bound is attained almost surely; consequently
$\rank T_B=2^{32}$ and the support inclusion is an equality.

Equivalently, $\Omega_{AB}$ and $I_A\otimes T_B$ share the same kernel.
Conditionally on the retained tensors, averaging out the missing tensors
preserves kernel equality by the positive-matrix kernel argument in the
proof of Theorem~\ref{thm:radiusfloor}. Tracing out exterior legs that face
inactive sites preserves the common support on both operators, and identity
factors from inactive cut sites cancel from both sides. Support equality
therefore holds for the actual prefix patch as well, including roots with
inactive neighbors.

Let $c_i$ be the largest constant satisfying the displayed operator
inequality. Common support gives $c_i>0$, and tracing out the root gives
$c_i\le1$. For an explicit integrability exponent, let $k$ be the almost
sure rank of $\Omega_{AB}$ for a fixed local mask, and let $P$ be the $k$th
elementary symmetric function of its eigenvalues. Since the raw Gram
matrices involve at most 40 Gaussian tensors, $P$ is a nonzero polynomial
of degree at most $80k$, with $k\le 16\cdot2^{36}$ and
\[
 c_i\ge \frac{16P}{\|T_B\|_\infty\,\|\Omega_{AB}\|_\infty^{k-1}} .
\]
Every positive moment of the denominator is finite, so the same
Carbery--Wright and Cauchy--Schwarz argument as in
Theorem~\ref{thm:radiusfloor} yields $s=(320\cdot2^{40})^{-1}$ and a finite
maximum $C$ over the local masks.

Applying any exterior effect and normalizing leaves a common $c_i I_A/16$
component in both root states; their remaining positive parts each have
trace $1-c_i$, which gives the trace-norm bound. Both the full prefix and
every larger truncation are completions of this form, and Jensen's
inequality gives $\E c_i\ge C^{-1/s}$. For sharpness at radius three for
the last root, the preceding routing proof gives $\rank T_B=2^{24}$ almost
surely, whereas $\Omega_{AB}$ has only 24 physical output qubits and
therefore rank at most $2^{24}$, far short of the rank $16\cdot2^{24}$ of
the proposed lower operator. More directly, set $d=2^{24}$ and restrict the
cut to the $d$-dimensional support of $T_B$. Contracting the four root
indices of the single layer with a vector $a$ produces a square map $V(a)$
from this cut support to the $d$ physical outputs whose entries are linear
in the contracted coordinates of $a$. On any complex two-dimensional
subspace, $\det V(a)$ is either identically zero or a homogeneous binary
form of positive degree, and in either case vanishes for some $a\ne0$.
Choosing $b\ne0$ in $\ker V(a)$ yields a rank-one exterior test with
positive denominator (since $b\in\operatorname{supp}T_B$) whose root state
has zero expectation in the corresponding root direction. By nesting, no
smaller radius can provide a strictly positive common lower bound for all
exterior root states either.
\end{proof}

The joint inequality bounds the diameter of the root states over all
exterior choices at this fixed radius; iterating it across separated shells
would require controlling the entire evolving cut, whose dimension grows
with the radius.

\begin{corollary}[Products of traceless probes at separated holes]
\label{cor:separatedprobes}
In the ensemble of Corollary~\ref{cor:jointfloor}, fix $m$ holes with
disjoint radius-four diamonds and a deterministic retained-site pattern.
Complete their cuts with any joint exterior CP map, possibly leaving an
auxiliary system $R$. Normalize the output to obtain $\rho$ whenever
its trace is positive, and set $\rho=0$ otherwise. For traceless root
observables $P_j$ and an observable $O_R$, all of operator norm at most one,
\[
 \left|\Tr\!\left[\rho\left(\bigotimes_{j=1}^m P_j\otimes O_R\right)\right]\right|
 \le\prod_{j=1}^m(1-c_j),\qquad
 \E\left|\Tr\!\left[\rho\left(\bigotimes_{j=1}^m P_j\otimes O_R\right)\right]\right|
 \le(1-C^{-1/s})^m .
\]
\end{corollary}
\begin{proof}
By the mask argument in Corollary~\ref{cor:jointfloor},
$\Omega_j=c_j(I_{A_j}/16)\otimes T_j+(1-c_j)D_j$ with $D_j\succeq0$ and
$\Tr_{A_j}D_j=T_j$ (setting $D_j=(I_{A_j}/16)\otimes T_j$ when $c_j=1$).
Expand the product across the $m$ holes before applying the exterior map
$\Lambda$ to all cuts. Since both terms at every hole share the same cut
marginal $T_j$, every branch has unweighted trace
$\Tr\Lambda(\bigotimes_j T_j)$, and normalization preserves the product
weights. Any branch that selects the first term at some hole $j$ carries an
independent $I_{A_j}/16$ factor and therefore contributes zero to the
expectation. The sole surviving branch has weight $\prod_j(1-c_j)$, proving
the first bound. Because the patch constants $c_j$ are independent on
disjoint diamonds and satisfy $\E c_j\ge C^{-1/s}$, taking expectations
gives the mean bound. Here the exponent counts the number of probed holes
rather than bounding a two-hole correlation in terms of separation.
\end{proof}

\subsection{Spatially averaged cavity locality on the full torus}
\label{sec:meanprefix}

Here, $P$ ($\E_P$) denotes the original i.i.d.\ Gaussian law on the $p=D=2$
torus. In deterministic order $\pi$, write $e_i^\pi(r)$ for the cavity error,
$R_i$ and $R_{i,r}$ for exact and radius-$r$ ratios, and
$\widehat Z_r=8^N\prod_{i=1}^N R_{i,r}$ alongside order-independent
$Z=8^N\prod_{i=1}^N R_i$.

\begin{theorem}[Mean locality in the original ensemble; proved]\label{thm:meanorder}
Let $p=D=2$, $L\ge3$, and $1\le r\le L$ be an integer. There is a single
deterministic insertion order $\pi$, independent of $r$ and of the input $A$,
with the following property: setting $d=2^{\lfloor\log_2(1+r/2)\rfloor}$ and
$f_r=\min\{1,2/d+2/L\}$, all but at most $Nf_r$ roots satisfy $e_i^\pi(r)=0$
whenever the cavity states are defined, so $N^{-1}\sum_i e_i^\pi(r)\le 2f_r$
pointwise. Moreover,
\[
 \begin{gathered}
  \frac1N\sum_{i=1}^N\E_P\left|\frac{R_{i,r}}{R_i}-1\right|\le3f_r, \\
  \E_P\!\left[\exp\!\left(\frac{|\log(\widehat Z_r/Z)|}{N}\right)-1\right]\le 4^{f_r}-1 .
 \end{gathered}
\]
Both bounds are $O(1/r)$, and computing $\widehat Z_r$ takes $N\,2^{O(r)}$
arithmetic operations. Conversely, for $L\ge4r+2$, every deterministic
insertion order leaves at least $N/(2r+2)$ roots with $e_i^\pi(r)>0$ almost
surely.
\end{theorem}

At the scale used in the proof, the inactive dyadic grid partitions the lattice
into cells of diameter at most $r$. This geometric condition makes every
radius-$r$ interior cavity step exact, leaving at most $O(N/r)$ steps that can
incur error from the separators. For $r=\lceil\log N\rceil$, the resulting
polynomial-time estimate of $Z^{1/N}$ attains mean relative error $O(1/\log N)$
under $P$ (Sec.~\ref{app:meanorder}).

\begin{theorem}[Mean locality for norm-weighted inputs; proved]\label{thm:bornmean}
On the $p=D=2$ square torus of side $L\ge3$, take the row-major order
under the norm-weighted law $dQ=(Z/8^N)\,dP$ and
partition the torus into rectangles of graph diameter at most $r$ with $B$
bonds crossing between rectangles. Then
\[
 \begin{gathered}
  \frac1N\sum_{i=1}^N\E_Q e_i(r)^2\le \frac{384B\log2}{N}, \\
  \frac1N\E_Q|\log(\widehat Z_r/Z)|\le\frac{B\log2+2/e}{N}.
 \end{gathered}
\]
Choosing coordinate intervals of length $\lfloor r/2\rfloor+1$ (plus a
remainder) gives $B/N=O(1/r)$ for $1\le r\le L$, so $N^{-1}\sum_i\E_Q e_i(r)$
is $O(r^{-1/2})$ and $N^{-1}\sum_i\E_Q|R_{i,r}/R_i-1|\le\sqrt{2B\log2/N}$.
\end{theorem}

Here $R_i$, $R_{i,r}$, and $\widehat Z_r$ are defined in row-major order, where
the norm-weighted law $Q$ can be viewed as the measurement law on entangled
bond pairs, costing at most $\log 2$ nats of relative entropy per cut bond.
Under the unweighted Gaussian law $P$, spatial decay in row-major order remains
open, in contrast to the dyadic multiscale average under $P$. For the full norm
$Z$, any polynomial-time estimator $\widehat Z$ obeying
$\E_P|\widehat Z/Z-1|\le\delta$ yields Corollary~\ref{cor:M} by Markov's
inequality, $P(|\widehat Z/Z-1|\ge\epsilon)\le\delta/\epsilon$, at
$\delta=\epsilon\eta$.

\subsection{Mean prefix locality under a deterministic insertion order}
\label{app:meanorder}

\begin{proof}[Proof of Theorem~\ref{thm:meanorder}]
For a prefix $U$ and its next root $v$, let $C(v;U)$ be the connected
component of $v$ in the nearest-neighbor graph induced by
$U\cup\{v\}$. Because an inactive site carries the product of four
identities, every component disjoint from $v$ contributes only a scalar
factor to the root operator. Whenever $C(v;U)\subseteq B_r(v)$,
restricting the prefix to $U\cap B_r(v)$ retains the entire root
component, so the two normalized root states coincide whenever their
traces are positive.

Write $\nu_2(j)$ for the largest $k$ with $2^k\mid j$ when $j>0$, and
set $\nu_2(0)=+\infty$. Insert the sites $(y,x)\in\{0,\ldots,L-1\}^2$
(row $y$, column $x$) in nondecreasing order of
$\max(\nu_2(y),\nu_2(x))$, breaking ties in row-major order. For every
power of two $d$, all sites outside
\[
 S_d=\{(y,x):d\mid y\ \text{or}\ d\mid x\}
\]
are inserted before the first site in $S_d$. Because row $0$ and column
$0$ always lie in $S_d$---even when $d$ does not divide $L$---the
complement of $S_d$ splits into non-wrapping rectangular blocks of at
most $d-1$ sites on each side. The complement is empty for $d=1$, while
for $d\ge2$ each block has graph diameter at most $2(d-2)$. Choosing
$d=2^{\lfloor\log_2(1+r/2)\rfloor}$ keeps this diameter at most $r$, so
the component of every root outside $S_d$ remains inside its own block.
Since $S_d$ consists of $\lceil L/d\rceil$ separating rows and as many
separating columns, at most
\[
 |S_d|\le N\min\{1,\,2/d+2/L\}
\]
roots can have nonzero error. Since the trace-norm distance between two
states is at most two, this also yields the stated spatial mean bound.
The same insertion order works for all radii.

For the ratio estimates, set $X_i=R_{i,r}/R_i$. Conditional on the past,
both cavity states are fixed and the root tensor is fresh. The proof of
Lemma~\ref{lem:probe} gives $\E_P[M/\Tr(\tau M)]\preceq2I$ for any
fixed density matrix $\tau$. Pairing this operator inequality with the
other cavity state in both orders yields
$\E_P[X_i\mid A_{U_i}]\le2$ and $\E_P[X_i^{-1}\mid A_{U_i}]\le2$.
Outside $S_d$, $X_i=1$ exactly; on $S_d$, the conditional means of
$|X_i-1|$ and $\max(X_i,X_i^{-1})$ are at most three and four,
respectively. The first bound gives the asserted mean relative error
per ratio, while iterating the second bound conditionally gives
\[
 \E_P\exp\!\left(\sum_i|\log X_i|\right)\le4^{|S_d|}.
\]
Since $\widehat Z_r/Z=\prod_iX_i$, concavity of the $N$th root yields
the displayed intensive bound, controlling the relative error in
$Z^{1/N}$ in both directions. A row sweep of each radius-$r$ patch
crosses $O(r)$ double bonds, including at the seam, which gives the
stated arithmetic cost.

To see why no insertion order can improve the scaling of the
exceptional fraction for \emph{exact} agreement, fix any $U$, $v$, and
$r$. If $C(v;U)$ extends outside $B_r(v)$, take a shortest retained
path from $v$ to the complement of the ball and let $w$ be its final
site; every intermediate site lies inside $B_r(v)$. At each
intermediate site, choose a single-layer tensor whose physical index
and unused virtual indices are pinned to zero, with a Kronecker delta
connecting the two path indices. Pin every index to zero at $w$ and at
every active site off the path, leaving the four root legs open. In the
full prefix, this path pins the root's first path leg to zero. Deleting
the sites outside $B_r(v)$ replaces the far end at $w$ with an
identity, so the path instead produces the maximally mixed state on
that leg. Both traces are positive, and the two normalized Pauli $Z$
expectations on that leg differ at this configuration. Clearing the two
traces yields a nonzero real polynomial in the real and imaginary parts
of the retained Gaussian tensors, whose zero set has probability zero.
Moreover, setting each active tensor to one at its all-zero entry and
zero elsewhere produces positive traces, so both traces are positive
almost surely. Since there are finitely many prefixes and distinct
truncations on each torus, exact agreement is almost surely equivalent
to $C(v;U)\subseteq B_r(v)$ at every step and every radius.

Now fix any insertion order and let $G$ be the set of roots satisfying
this component containment at radius $r$. For each connected component
$C$ of the subgraph induced by $G$, let $v$ be the last vertex of $C$
to be inserted. Then $C\subseteq C(v;U)\subseteq B_r(v)$, so $C$ has
diameter at most $2r$ in the torus metric. When $L\ge4r+2$, any
horizontal run of $2r+2$ consecutive sites in $G$ would lie in a single
such component $C$, yet its endpoints have torus distance $2r+1$. Hence
no entire row lies in $G$, and along each cyclic row every site outside
$G$ is followed by at most $2r+1$ sites of $G$ before the next site
outside $G$. Each row therefore contains at least $L/(2r+2)$ sites
outside $G$, giving at least $N/(2r+2)$ overall. Combined with the
upper bound, this fixes the optimal fraction of nonzero errors at order
$1/r$ in this regime, though it implies no lower bound of that order on
their magnitudes.
\end{proof}

By comparison, in row-major order every root after the first row is
connected through earlier sites to the entire first row. For
$r<\lfloor L/2\rfloor$, that component extends beyond the ball, so at
least $N-L$ row-major errors are strictly positive almost surely. Their
possible decay as $r$ grows remains consistent with this exact-agreement
criterion.

For example, on the $64\times64$ torus at $r=16$, enumerating root
components gives $3361$ exactly local roots in the multiscale order
versus $17$ in row-major order, out of $4096$; these deterministic
geometric counts are checked by direct enumeration.
\subsection{Mean row-major locality under the norm-weighted law}
\begin{proof}[Proof of Theorem~\ref{thm:bornmean}]
Let $P=\bigotimes_xP_x$ be the original Gaussian law and
$dQ=F(V)\,dP=(Z/8^N)\,dP$. For every $S\subseteq V$, integrating out the
tensors outside $S$ replaces each of their $M_x$ by $I$, so the
$Q$-marginal on $S$ has density $F(S)$ relative to $P_S$. Hence, for
$v_i\notin S$, the conditional density of $A_{v_i}$ given $A_S$ relative
to $P_{v_i}$ is
\[
 h_{i,S}(a)=R(v_i\mid S)=\Tr\bigl(\hat\rho_{v_i}[S]M_{v_i}(a)\bigr).
\]
These densities integrate to one and are positive almost everywhere.
Set $S_i=U_i\cap B_r(v_i)$. Integrating successively in reverse order
shows that $\prod_i h_{i,S_i}$ is the density of a probability law
$\widehat Q_r$ relative to $P$, and Lemma~\ref{lem:telescope} gives
$dQ/d\widehat Q_r=Z/\widehat Z_r$.

Partition the torus into rectangular blocks of graph diameter at most
$r$, with $B$ bonds joining different blocks, and let $Q_{\rm blocks}$
be the product of the $Q$-marginals on the blocks. To compare $Q$ and
$Q_{\rm blocks}$, place the normalized vector
$|\phi\rangle=2^{-1/2}(|00\rangle+|11\rangle)$ on each bond. Pairing the
product of these bond projectors with $\bigotimes_x M_x$ yields $F(V)$,
because the computational-basis indices agree across every bond and each
bond contributes a factor $1/2$. Replacing a crossing projector by
$(I/2)\otimes(I/2)$ produces the two reduced states at its endpoints, so
replacing all crossing projectors gives the density of $Q_{\rm blocks}$.
Contracting all internal bonds of block $b$ leaves a positive effect
$K_b$ on its $k_b$ cut legs, with marginal density $2^{-k_b}\Tr K_b$.
With $\sigma_b=K_b/\Tr K_b$ on the positive-density event, the
joint-to-product density ratio is
\[
 2^{2B}\Tr\!\left[\left(\bigotimes_b\sigma_b\right)
                   (|\phi\rangle\langle\phi|)^{\otimes B}\right]
 \le 2^B .
\]
To verify this inequality, multilinearity reduces the problem to pure
states $\sigma_b$. The overlap amplitude is then $2^{-B/2}$ times the
contraction of one unit vector per block along the cut bonds. This
unnormalized contraction has magnitude at most one: merging two adjacent
blocks along all their shared indices forms a matrix product whose
Frobenius norm is at most the product of their Frobenius norms, and
iterating this step (then multiplying across disjoint components) yields
the bound. Consequently, the relative entropy (in nats) satisfies
$D(Q\Vert Q_{\rm blocks})\le B\log2$.

Let $W_i$ be the sites of $U_i$ lying in the block of $v_i$, so that
$W_i\subseteq S_i\subseteq U_i$. Under $Q_{\rm blocks}$, the conditional
density of $A_{v_i}$ given $A_{U_i}$ is $h_{i,W_i}$, and the chain rule
gives
\[
 \begin{aligned}
 D(Q\Vert Q_{\rm blocks})
 &=\sum_i \E_Q D(h_{i,U_i}\Vert h_{i,W_i})\\
 &=\sum_i \E_Q D(h_{i,U_i}\Vert h_{i,S_i})
    +\sum_i \E_Q D(h_{i,S_i}\Vert h_{i,W_i}) .
 \end{aligned}
\]
Here $D(h\Vert g)=\int h\log(h/g)\,dP_{v_i}$ at fixed history. The
second equality follows by conditioning $\log(h_{i,S_i}/h_{i,W_i})$ on
$A_{S_i}$ and integrating $A_{v_i}$ against $h_{i,S_i}$ (justified since
the negative part of $h\log(h/g)$ integrates to at most $1/e$ for
probability densities and the sums of nonnegative relative entropies
above are finitely bounded). The first sum on the second line equals
$D(Q\Vert\widehat Q_r)$, proving the entropy estimate.

Conditional on the full past, $\E_Q|R_{i,r}/R_i-1|$ equals the integral
of $|h_{i,S_i}-h_{i,U_i}|$ against $P_{v_i}$. Applying Pinsker's
inequality and Cauchy--Schwarz over sites and histories yields the
stated $\sqrt{2B\log2/N}$ bound.

For fixed past data, set $\Delta=\hat\rho_{v_i}[U_i]-\hat\rho_{v_i}[S_i]$.
The Gaussian probe bound from the proof of
Proposition~\ref{prop:bulkresampling} gives
\[
 \int |h_{i,U_i}-h_{i,S_i}|\,dP_{v_i}
 =\E_{P_{v_i}}|\Tr(M_{v_i}\Delta)|
 \ge \frac{\|\Delta\|_2}{\sqrt{12}}
 \ge \frac{\|\Delta\|_1}{8\sqrt3},
\]
using the root dimension $16$. Pinsker's inequality then yields
$e_i(r)^2\le384\,D(h_{i,U_i}\Vert h_{i,S_i})$ pointwise in the past;
taking $Q$-expectations and summing over $i$ gives
$\sum_i\E_Q e_i(r)^2\le384 B\log2$. Choosing blocks from coordinate
intervals of length at most $\lfloor r/2\rfloor+1$ ensures graph
diameter at most $r$ with at most
$2L\lceil L/(\lfloor r/2\rfloor+1)\rceil$ crossing bonds.

Finally, set $X=\widehat Z_r/Z=d\widehat Q_r/dQ$. Both laws are
equivalent to $P$, so $\E_Q X=1$, and the negative-part bound for the
log-likelihood ratio gives $\E_Q(\log X)_+\le1/e$. Thus
\[
 \E_Q|\log X|=D(Q\Vert\widehat Q_r)+2\E_Q(\log X)_+
\le B\log2+2/e .
\]
Moreover, $(X^{1/N}-1)_+\le(X-1)_+/N$ and
$(1-X^{1/N})_+\le(-\log X)_+/N$. Consequently,
$\E_Q|X^{1/N}-1|\le(B\log2+1+1/e)/N$.
\end{proof}
\paragraph{Translation averaging and restricted products.}
A small error averaged over $N$ sites suffices to estimate $Z^{1/N}$. In the
raw multiscale estimate of full $Z$, signed logarithmic errors add without the
$1/N$ factor, so cancellations matter and occasional large overestimates can
dominate the risk $\mathcal R(T)=\E_P|T/Z-1|$.
Let $\overline Z_r$ be the arithmetic average of the full multiscale estimator
$\widehat Z_r$ over all $N$ lattice translations. Under $P$, $\mathcal
R(\overline Z_r)\le\mathcal R(\widehat Z_r)$, with strict inequality whenever
$r\ge1$ and $L\ge2^{1+\lceil\log_2(r+2)\rceil}$
(Theorem~\ref{thm:translationrisk}).
At $r=o(\log N/\log\log N)$, the full raw product risk has
$\liminf$ at least one (Theorem~\ref{thm:separatorwire}).
The same mean lower bound holds for polynomially many nonnegative
local products (Corollary~\ref{cor:mixturebarrier}).
At $r=\Theta(\log N)$, the
full-product question remains open.

\subsection{Signed separator errors in the original input law}
\label{app:separatorrisk}

We first prove the risk comparison of Theorem~\ref{thm:translationrisk} for
$\mathcal R(T)=\E_P|T/Z-1|$.

\begin{theorem}[Translation averaging reduces the full relative risk; proved]
\label{thm:translationrisk}
For $\widehat Z_r$ defined in the multiscale order of
Theorem~\ref{thm:meanorder} at radius $r$, set
\[
 \overline Z_r(A)=\frac1N\sum_{g\ {\rm translation}}\widehat Z_r(gA).
\]
Under the original i.i.d.\ Gaussian law $P$,
$\mathcal R(\overline Z_r)\le\mathcal R(\widehat Z_r)$, with strict inequality
whenever $r\ge1$ and $L\ge2^{1+\lceil\log_2(r+2)\rceil}$. Evaluating
$\overline Z_r$ takes $N^2 2^{O(r)}$ arithmetic operations.
\end{theorem}

For a torus translation $g$, set $Y_g=\widehat Z_r(gA)/Z(A)$ and let
$\langle\cdot\rangle_g$ denote the uniform average over translations.
Since the i.i.d.\ law is translation-invariant and $Z(gA)=Z(A)$, we have
\[
 \mathcal R(\widehat Z_r)-\mathcal R(\overline Z_r)
 =2\E_P\min\{\langle(Y_g-1)_+\rangle_g,\,
                  \langle(1-Y_g)_+\rangle_g\}.
\]
This identity follows by subtracting the absolute value of the mean from
the mean of the absolute values; both risks are finite by conditional
iteration of the fresh-probe bound in Theorem~\ref{thm:meanorder}.
Translation averaging preserves $\E_P(\widehat Z_r/Z-1)$, leaving any
common signed relative bias intact, and running the single-order
algorithm $N$ times gives the claimed cost.

To show strict improvement, we exhibit an input whose translates yield
estimates on both sides of $Z$. Let $d$ be the smallest power of two
with $d\ge r+2$, take $L\ge 2d$, and choose $y_0\in\{1,2\}$ such that
$d\nmid L-y_0$. In rows $0$ and $y_0$, mark the horizontal paths
spanning columns $d-1,\ldots,d+r$. We use diagonal site Grams:
encoding each computational bond bit $i_e\in\{0,1\}$ as
$s_e=(-1)^{i_e}\in\{\pm1\}$ expresses the normalized network $F$ as an
expectation over independent uniform signs on all edges. Pin every leg
outside the two paths to sign $+1$. Along each path, assign weight
$1+s_{\rm left}s_{\rm right}$ to every intermediate site, and weights
$1+b s$ and $1+c s$ to its two endpoints for their respective path
edges, setting $b=1/2$ on both paths and $c=1/2,-1/2$ on rows $0$ and
$y_0$, respectively. Once the unused legs are pinned, each weight is
nonnegative and has at most two nonzero diagonal entries, so it is a
valid Gram $G^\dagger G/2$.

For any active set $U$, a pinned bond contributes a factor of $1/2$ if
either incident site is active and $1$ otherwise; its log increment upon
insertion depends only on its two endpoints and is therefore captured
exactly for $r\ge1$. Expanding the product of active sign weights along
a path, a nonconstant term survives averaging precisely when every edge
sign appears twice---that is, when it includes both endpoint fields and
every intervening site. Hence each path contributes a factor of $1$
until all of its sites are active, at which point it contributes $1+bc$.
The truncated product captures this factor if and only if the ball
around the last inserted site of the path covers the entire path.

In row $0$, the last site on the path is the right endpoint, which lies
at distance $r+1$ from the left endpoint and therefore misses the path
factor. In row $y_0$, the last site is column $d$---the unique multiple of
$d$ on the path---whose ball contains the entire path. Because
$d\nmid L-y_0$, translating the two rows by $-y_0$ reverses these roles.
The two translates therefore give relative estimates $4/5$ and $4/3$.
Since every relevant network is strictly positive at this witness, both
strict signs persist on an open set of positive Gaussian probability,
and the minimum in the risk identity has strictly positive expectation.

\paragraph{A signed criterion for the full relative risk.}
For a fixed origin, let $\mathcal F_i$ be the history through step $i$,
and set $Y_i=\log(R_{i,r}/R_i)$, $\mu_i=\E_P[Y_i\mid\mathcal F_{i-1}]$,
and $A=\sum_i\mu_i$. Conditioned on the past,
$\mu_i=h(\sigma_i)-h(\rho_i)$, where $h(\tau)=\E_M\log\Tr(\tau M)$,
$\sigma_i$ is the truncated cavity, and $\rho_i$ is the full cavity.
Writing $t_i=\|\sigma_i-\rho_i\|_1/2$, define
\[
 V=\sum_i w_i,\qquad
 w_i=\begin{cases}
 t_i^2\log(e/t_i), & \text{if the root has no later neighbor},\\
 t_i^2, & \text{otherwise},
 \end{cases}
\]
with the convention $w_i=0$ when $t_i=0$. In the ordering of
Theorem~\ref{thm:meanorder}, only $(0,L-1)$ and $(L-1,0)$ lack a later
neighbor: at any finite dyadic level, fixing a coordinate that attains
that level and incrementing the other coordinate by one produces a
neighbor that either has at least the same level and follows in
row-major order, or wraps onto the later zero seam. The same argument
applies along row $0$ and column $0$ up to their respective final sites.

There exists an absolute constant $C$ such that, with all expectations
taken under $P$,
\[
 H=\E_P[e^{C V}\cosh(3A)-1],\qquad
 \mathcal R(\widehat Z_r)\le
   \sqrt{\tfrac23 H(2+\tfrac23 H)} .
\]
Thus $H\le\delta^2/2$ suffices for full mean relative accuracy
$0<\delta\le1$, with the drift entering through its signed sum and the
random fluctuations through squared state differences. By
Theorem~\ref{thm:translationrisk}, the same criterion applies after
translation averaging; whether its premise holds at logarithmic radius
remains open.

To prove the bound, factor out the common radial probe factor
$b=\Tr M/16$ and set $B_\tau=\Tr(\tau M)/b$. Since
$0\le M/b\le16I$, we have $|B_{\sigma_i}-B_{\rho_i}|\le16t_i$. When the
root has no later neighbor, every state $\tau$ has an eigenvalue at
least $1/16$; in its eigenbasis, the mass of the angular Gaussian vector
in the two corresponding physical coordinates has law
$\operatorname{Beta}(2,30)$, and $B_\tau$ dominates that mass. When a
later neighbor exists, Lemma~\ref{lem:purification} implies that both
states share an $I_2/2$ tensor factor on that inactive leg; an
eigendirection of the remaining three legs with eigenvalue at least
$1/8$ then contributes four physical and virtual coordinates, yielding
the lower comparison $\operatorname{Beta}(4,28)$. In either case,
$P(B_\tau<u\mid\mathcal F_{i-1})\le C_k u^k$, with $k=2$ when there is
no later neighbor and $k=4$ otherwise. Whenever $|Y_i|>y$, the smaller
of $B_{\sigma_i}$ and $B_{\rho_i}$ lies below $16t_i/(e^y-1)$, so the
conditional tail satisfies
$P(|Y_i|>y\mid\mathcal F_{i-1})\le\min\{1,2C_k(16t_i/(e^y-1))^k\}$.
For $s=3/2$, integrating the derivative of $y^2 e^{sy}$ against this
tail bound over $[0,t_i]$, $[t_i,1]$, and $[1,\infty)$ yields
$\E_P[Y_i^2 e^{s|Y_i|}\mid\mathcal F_{i-1}]\le C' w_i$, where the middle
interval contributes $O(t_i^2\log(e/t_i))$ for $k=2$ and $O(t_i^2)$ for
$k=4$. The same tail bound also gives a uniform bound on the exponential
moment of $s|Y_i|$.

The two inverse-ratio bounds yield $|\mu_i|\le\log2$, while
$\mu_i^2\le\E_P[Y_i^2\mid\mathcal F_{i-1}]$. Centering the preceding
exponential moment and applying $e^x\le1+x+x^2e^{|x|}/2$ gives
$\E_P[e^{\pm s(Y_i-\mu_i)}\mid\mathcal F_{i-1}]\le e^{K w_i}$
for an absolute constant $K$. Setting $M_*=\sum_i(Y_i-\mu_i)$ and
iterating conditionally gives $\E_P e^{\pm s M_*-K V}\le1$. For
$X=\widehat Z_r/Z=e^{M_*+A}$, applying H\"older's inequality with
exponents $3/2$ and $3$ yields
\[
 \E_P X^{\pm1}\le(\E_P e^{\pm3A+2K V})^{1/3}.
\]
The tangent bound $u^{1/3}\le1+(u-1)/3$ now yields
$\E_P(X+X^{-1}-2)\le 2H/3$ with $C=2K$.
Finally, since $(X-1)^2=X(X+X^{-1}-2)$ and $\E_P X\le2+2H/3$,
Cauchy--Schwarz gives the stated bound.

Even at a single exceptional root, the predictable drift need not
vanish. Along a shortest retained path from the root to the first
exterior site, place the copying tensors from the proof of
Theorem~\ref{thm:meanorder}. Fixing the exterior endpoint to zero makes
the corresponding root leg pure in the full cavity and maximally mixed
in the truncated cavity, while the other three legs have identical
states in both cavities. Then $h(\sigma_i)>h(\rho_i)$ because $h$ is
unitarily invariant and strictly concave on distinct density matrices:
by the Gaussian second moment, the two probe readings differ with
positive probability, so strict concavity of the logarithm applies. To
obtain the opposite sign, insert the diagonal filter
$\operatorname{diag}(\sqrt2,1)$ at the first intermediate site and copy
the far-endpoint bit to its physical index with the inverse filter
$\operatorname{diag}(1/\sqrt2,1)$. Now the truncated leg has
probabilities $(2/3,1/3)$ while the full leg is maximally mixed, and
every trace remains positive. By continuity (Lemma~\ref{lem:probe}),
both signs occur on sets of histories of positive probability for the
same geometry.
\subsection{Residual error after a predictable correction}
\label{app:terminalcancellation}

\begin{proposition}[A terminal error that past factors cannot cancel]
\label{prop:terminalcancellation}
Consider the insertion order of Theorem~\ref{thm:meanorder} in the i.i.d.\
zero-mean $p=D=2$ ensemble. Let $v$ be the final root, with full cavity
$\rho$ and radius-$r$ cavity $\sigma$. For every finite nonnegative
scalar $k$ measurable with respect to all tensors except $A_v$, and
every integer $1\le r<L/4$,
\[
 \E_P\left|k\,\frac{\Tr(\sigma M_v)}{\Tr(\rho M_v)}-1\right|
 \ \ge\ \frac{2^{-26(r+1)}}{256\sqrt3}.
\]
In particular, this bounds $\E_P|\widehat Z_r/Z-1|$ from below for
the unmodified truncated product, with all signs of its earlier log
errors retained.
\end{proposition}
\begin{proof}
Fix any two root densities $\rho,\sigma$ and any $k\ge0$, independent
of a fresh Gaussian probe $M$. Set $b=\Tr M/16$; the angular part
$M/b$ is independent of $b$, and $\E b=1$. Writing $H=k\sigma-\rho$
yields
\[
 \E\left|k\frac{\Tr(\sigma M)}{\Tr(\rho M)}-1\right|
 \ge \frac{\E|\Tr(HM/b)|}{16}
 =\frac{\E|\Tr(HM)|}{16}.
\]
By Jensen's inequality, the numerator on the right is at least $|k-1|$.
It is also at least $\|\sigma-\rho\|_1/(8\sqrt3)-|k-1|$, by the
traceless probe estimate in the proof of
Proposition~\ref{prop:bulkresampling} applied to $\sigma-\rho$ together
with $\E\Tr(\sigma M)=1$. The larger of these two bounds is at least
$\|\sigma-\rho\|_1/(16\sqrt3)$.

In zero-based row and column coordinates, the final root is
$v=(L-1,0)$, since row~$0$ and column~$0$ tie at the last level and are
inserted in row-major order; all other sites are active. Put $n=r+1$.
The $n$ sites immediately north of $v$, ending at $(L-1-n,0)$, form an
induced path whose far endpoint lies at torus distance $n$ from $v$, so
the truncated state is independent of that endpoint tensor. The path
argument of Proposition~\ref{prop:bulkresampling} applies directly to
this full punctured torus: tracing out the other three root legs leaves
an arbitrary positive exterior effect---incorporating all connections
across the seam---on the two horizontal legs of each path site and on
the northern leg of its endpoint, yielding
$\E_P\|\sigma-\rho\|_1\ge2^{-26n}$. Applying the fresh-probe inequality
conditionally on the past and averaging yields the stated bound; the
product of all earlier truncated-to-true ratios is an admissible choice
of $k$.
\end{proof}

\begin{proposition}[Fluctuations after exact conditional centering]
\label{prop:centeredseparatornoise}
Set $X_i=R_{i,r}/R_i$, let $\mathcal F_i$ be the tensors seen through
step $i$, and define
\[
 \mu_i=\E_P[\log X_i\mid\mathcal F_{i-1}],\qquad
 D_i=\log X_i-\mu_i,\qquad S=\sum_i D_i .
\]
Set $n=r+1$, let $d$ be the smallest power of two strictly greater
than $n$, and assume $r\ge1$, $L\ge4d$. There are absolute constants
$c_1,c_2>0$ such that
\[
 \E_P S^2\ge c_1 (N/n)2^{-52n},\qquad
 \E_P|e^S-1|\ge c_2\sqrt{N/n}\,2^{-78n}.
\]
Here $e^S$ is the ratio obtained after an oracle subtracts the true
conditional mean of each log error; the unmodified log ratio
additionally contains the predictable sum $\sum_i\mu_i$.
\end{proposition}
\begin{proof}
By the two inverse-ratio estimates in the proof of
Theorem~\ref{thm:meanorder}, $\E_P[X_i^{\pm1}\mid\mathcal F_{i-1}]
\le2$, and hence $|\mu_i|\le\log2$. Fix the past and set
$k=e^{-\mu_i}$. Applying $|\log a-\log b|\ge|a-b|/\max(a,b)$ to
$a=k\Tr(\sigma M)$ and $b=\Tr(\rho M)$ gives
\[
 \E_P[|D_i|\mid\mathcal F_{i-1}]\ge
 \frac{\E_M|\Tr[(k\sigma-\rho)M]|}{32}
 \ge \frac{\|\sigma-\rho\|_1}{512\sqrt3}.
\]
The first inequality uses $k\le2$ and the independence of the root's
angular and radial variables, as in
Proposition~\ref{prop:terminalcancellation}.

Consider rows $y=(2a+1)d$ with $a\ge0$ and $y<L$, together with columns
$x$ not divisible by $d$. Since $L\ge4d$, there are at least $L/(4d)$
such rows and at least $L/2$ such columns, selecting at least
$N/(8d)\ge N/(16n)$ roots without assuming $d\mid L$. At each selected
root, all $n$ consecutive sites due north have neither coordinate
divisible by $d$ and were therefore inserted earlier; this path stays
within the coordinate interval, and its endpoint lies outside $B_r$.
Once the other root legs are traced out, all remaining retained sites
again act as a single positive exterior effect on this path (with
inactive legs already traced), so the resampling proof of
Proposition~\ref{prop:bulkresampling} gives
$\E_P\|\sigma-\rho\|_1\ge2^{-26n}$ regardless of the other retained
sites. Jensen's inequality and orthogonality of the martingale
differences then yield the variance bound, for example with
$c_1=1/[16(512\sqrt3)^2]$.

By the deterministic grid bound of Theorem~\ref{thm:meanorder}, at most
$m\le10N/n$ differences can be nonzero. Since
$e^{|\log X_i|}\le X_i+X_i^{-1}$, we have
$\E_P[e^{|D_i|}\mid\mathcal F_{i-1}]\le8$. Omitting the
deterministically exact positions, the partial sums $S_j$ therefore
satisfy $\E_P S_j^2\le Cj$. Conditionally expanding
$(S_{j-1}+D_j)^4$, the term cubic in $S_{j-1}$ vanishes, and the
bounded conditional moments of $D_j$ yield
$\E_P S_j^4-\E_P S_{j-1}^4\le C(1+\E_P S_{j-1}^2+\E_P|S_{j-1}|)$.
Summing over $j$ gives $\E_P S^4\le Cm^2$, and interpolation yields
$\E_P|S|\ge(\E_P S^2)^{3/2}/(\E_P S^4)^{1/2}$. Finally, since
$\E_P S=0$ and $|e^S-1|\ge S_+$, the relative loss is at least
$\E_P|S|/2$.
\end{proof}
\subsection{A lower bound on the relative error of local products}
\label{app:separatortubes}

\begin{theorem}[A separated pair that survives multiplication]
\label{thm:separatorwire}
Let $P$ be the original i.i.d.\ Gaussian law at $p=D=2$. For an integer
$r\ge1$, put $n=2r+6$, assume $L\ge2n$, and set
$m=\lfloor L/5\rfloor\lfloor L/n\rfloor$. Consider any positive
estimator given by an input-independent constant times a finite
product of measurable functions, each depending only on the tensors
in a single radius-$r$ ball (in particular, the truncated product in
Theorem~\ref{thm:meanorder}). There is an absolute constant $C>0$
such that
\[
 P\!\left(\left|\widehat Z/Z-1\right|\ge\tfrac18\right)
 \ \ge\ \tfrac14\left[1-\exp\{-m\exp[-Cn\log(n+1)]\}\right].
\]
If $r=o(\log N/\log\log N)$, then for every fixed $0<\kappa<1$,
\[
 P\!\left(\left|\widehat Z/Z-1\right|\ge\kappa\right)\longrightarrow1,
 \qquad \liminf_{N\to\infty}\E_P\left|\widehat Z/Z-1\right|\ge1 .
\]
These bounds hold even when positive and negative individual log
errors cancel in their sum.
\end{theorem}

\paragraph{The tube construction.}
Use the $n$ of the theorem and coordinates $(x,y)$ with $1\le x\le n$,
$1\le y\le5$ in a rectangle on the torus. Reserve $a=(3,3)$ and
$b=(n-2,3)$. Since $L\ge2n$, their torus distance is $2r+1$.

We construct a reference array on the rectangle whose single-layer
contraction $V$ maps the $2n+10$ open binary bond indices into the
$5n$ physical indices. Each top and bottom boundary bit is routed
directly to the physical index at its incident site. On the left
boundary, the bits in rows 2, 3, and 4 go directly to the physical
indices at $(1,2),(1,3),(1,4)$, while the two corner bits are routed
from $(1,1)$ through $(2,1)$ to the physical index at $(2,2)$ and
from $(1,5)$ through $(2,5)$ to the physical index at $(2,4)$.
Reflecting these five routes handles the right boundary. All routes
use distinct bonds and physical outputs; where two routes pass
through the same site, each route's indices are paired by its own
Kronecker delta.

Next, pass one internal binary index $s$ along row 3 from $a$ to
$b$. At each endpoint, copy $s$ to the physical index and multiply
by $u_i(s)$, choosing either $u_0=(1,1/2)$ or $u_1=(1/2,1)$. Pin
every unused index to zero. These rules define ordinary five-leg
site tensors whose two endpoint outputs are distinct from all
boundary outputs. For endpoint choices $i,j$, the resulting map
$V^0_{ij}$ copies each boundary string into distinct physical
indices while appending the same vector
$\sum_s u_i(s)u_j(s)|ss\rangle$ and fixed zeros. Hence
\[
 (V^0_{ij})^\dagger V^0_{ij}=z_{ij} I,\qquad
 z_{00}=z_{11}=17/16,\qquad z_{01}=z_{10}=1/2.
\]

To make this comparison uniform in $n$ and in the exterior, group
the first two columns into a left cap, the last two into a right
cap, and keep single columns between them. Sweep from left to right,
taking the top and bottom exterior bits as inputs and each physical
bit as an output. The left cap sends its nine exterior bits to nine
separate physical indices and fixes its right frontier to zero; the
right cap annihilates nonzero strings on its left frontier and
copies its nine exterior bits to separate physical outputs. Both cap
maps have operator norm one even though the routes in the right cap
run leftwards. Each ordinary reference column copies its top and
bottom bits, propagates the middle bit across when present, and
fixes unused indices, so its norm is one. The two endpoint columns
have norms at most two.

Each column or cap contains at most ten tensors of fixed dimensions.
Because there are only finitely many reference column types,
multilinearity on a bounded set gives an absolute constant $K$ such
that moving each tensor by Frobenius distance at most $t\le1$ from
its reference perturbs the cap or column operator by at most $K t$.
Now take every nonendpoint tensor within $\gamma/n$ of its
reference, and each endpoint tensor within $\gamma$ of its chosen
template. The operator perturbations along the sweep sum to
$O(\gamma)$. Padding each factor with identities on unused boundary
inputs and previously emitted outputs, submultiplicativity bounds
every partial product in norm by $4\exp[O(\gamma)]$. Telescoping
the product therefore bounds $\|V_{ij}-V^0_{ij}\|_\infty$ by
$O(\gamma)\exp[O(\gamma)]$. For any $0<\eta\le1/8$, take
$\gamma=c\eta$ with an absolute $c>0$ small enough that the endpoint
balls are disjoint and, since $\min z_{ij}=1/2$, all four Grams satisfy
\[
 (1-\eta)z_{ij} I\preceq V_{ij}^\dagger V_{ij}
                          \preceq(1+\eta)z_{ij} I .
\]
Call a tube good when all its nonendpoint tensors meet their bounds and
each endpoint lies in the union of its two template balls. The Gaussian
density in the 64 real coordinates is bounded below near every template.
Multiplying the small-ball probabilities at the $5n$ sites gives
\[
 P(\text{tube good})\ge p_{n,\eta}
 :=\exp[-C n\log((n+1)/\eta)]
\]
with absolute $C$. Goodness is independent across site-disjoint tubes.

Select any $k$ good tubes using only their goodness indicators. Given
the indicators and all tensors except the selected endpoints, the
remaining arrays are independent Gaussians conditioned on their template
unions. At each endpoint the two balls have equal mass by equality of
the template norms. Draw independent representatives from the two
conditional ball laws and choose between them by an independent fair sign.
With the representatives fixed, let $s_j,t_j$ be the endpoint labels.
Pairing the tensor product of the Gram bounds with the common positive
exterior (transposed if required by the index convention) gives
\[
 (1-\eta)^k Z_0\le Z\le(1+\eta)^k Z_0,\qquad
 Z_0=c_{\rm ext}\prod_{j=1}^k z_{s_jt_j},
\]
where $c_{\rm ext}$ is the trace of that exterior, positive almost
surely and independent of the signs.

For simultaneous comparisons, place one tube at the same offset in
each of $M=\lfloor L/(2n)\rfloor^2$ disjoint $2n$-by-$2n$ squares.
Tubes in different rows have vertical endpoint separation at least
$2n$, and those in different squares of one row have horizontal
separation at least $2n-(n-5)$, including across the periodic seam.
Thus every radius-$r$ ball sees at most one of all these endpoints.

\begin{proof}[Proof of Theorem~\ref{thm:separatorwire}]
For the finite bound, pack the $m$ disjoint $5$-by-$n$ rectangles in
the statement. With $\eta=1/32$ the Gram error is less than $1/16$,
and each tube is good with probability at least
$q_n=\exp[-C' n\log(n+1)]$. Select the first good tube, which exists
with probability at least $1-\exp(-mq_n)$. Conditional on its endpoint
representatives as above, the four norms satisfy
$Z_{00}Z_{11}/(Z_{01}Z_{10})\ge(16/9)^2$. The estimator factors as
$f(A_a)g(A_b)$ and has cross ratio one. Accuracy within $1/8$ on
all four pairs would bound the true cross ratio by $(9/7)^2$.
The independent fair labels therefore give failure probability at least
$1/4$ on this event.

For the asymptotic bounds apply Theorem~\ref{thm:signedlocalproducts}
with $K=1$, absorbing the input-independent constant into one local
factor. Its additional condition $r+1=o(\log N)$ follows from the
stated radius hypothesis.
\end{proof}
\begin{corollary}[Mixtures of local products]\label{cor:mixturebarrier}
Under the assumptions of Theorem~\ref{thm:separatorwire}, let $\widehat Z$
be a sum of $K\ge1$ products of finite nonnegative local factors, each
supported in a radius-$r$ ball; deterministic nonnegative weights may be
absorbed into the products. Set $n=2r+6$, $M=\lfloor L/(2n)\rfloor^2$,
and $\chi=(144/145)(1001/999)<1$. There is an absolute constant $C$ such
that
\[
 \E_P|\widehat Z/Z-1|\ \ge\
 1-K\exp\!\left[-(1-\chi)M e^{-Cn\log(n+1)}\right].
\]
In particular, for polynomially many terms and $r=o(\log N/\log\log N)$,
the limit inferior of the mean relative error is at least one; this
includes the arithmetic mean over all translations of the truncated
product. Explicitly, achieving mean relative error $\delta\in(0,1)$
requires
\[
 Cn\log(n+1)\ \ge\
 \log\!\left(\frac{(1-\chi)M}{\log(K/(1-\delta))}\right).
\]
For $K\le N^b$ with fixed $b$ and $\delta\le 1/2$, this forces
$r=\Omega(\log N/\log\log N)$.
\end{corollary}
\begin{proof}
Use the separated packing of Section~\ref{app:separatortubes} with
$\eta=1/1000$. Each of its $M$ tubes is good independently with
probability at least $p_n=\exp[-Cn\log(n+1)]$. Select all $m$ good
tubes and use the conditional sign law and the comparison
$(1-\eta)^mZ_0\le Z\le(1+\eta)^mZ_0$ proved there. Expectations in
the next two paragraphs are over those signs.

For a nonnegative table $B_{st}=\sqrt{u_sv_t/z_{st}}$ on one uniform pair, we
have $17 B_{00}B_{11}=8 B_{01}B_{10}$. Set $b=\E B$. If $b>0$, then
$17(5/6)^2>8(7/6)^2$ forces at least one entry to differ from $b$ by at
least $b/6$, so $\operatorname{Var}(B)\ge b^2/144$ and hence
$(\E B)^2\le(144/145)\E B^2$; the same inequality holds at $b=0$. For any
single product $H$ in the estimator, $H/Z_0$ factors up to a constant
over the $m$ good tubes into terms $u_{s_j}v_{t_j}/z_{s_jt_j}$. By
independence and the one-pair bound,
$(\E\sqrt{H/Z_0})^2\le(144/145)^m\E(H/Z_0)$, and the two-sided comparison
for $Z$ then yields $(\E\sqrt{H/Z})^2\le\chi^m\E(H/Z)$.

Set $R=\widehat Z/Z$. By subadditivity of the square root over the $K$
terms and Cauchy--Schwarz, $\E\sqrt R\le\sqrt{K\chi^m\,\E R}$. Using
$|R-1|=1+R-2\min(R,1)$ and $\min(R,1)\le\sqrt R$, completing the square
in $\sqrt{\E R}$ gives $\E|R-1|\ge1-K\chi^m$. Averaging over the
independent tube events yields $\E_P\chi^m\le[1-p_n(1-\chi)]^M$ and
proves the first bound. In the stated radius regime, $Mp_n=N^{1-o(1)}$,
which dominates $\log K$ for polynomial $K$. Rearranging the first bound
gives the explicit necessary inequality. Since $M\ge N/(16n^2)$ whenever
$L\ge2n$, this yields $Cn\log(n+1)+2\log n\ge
\log N-\log\log(2N)-O_b(1)$ at the stated accuracy.
\end{proof}

\subsection{Relative error of sums of signed local products}
\label{app:signedlocalproducts}
Reference~\cite{sm:openaieuclidean}, Sec.~6.1, studies the ranks needed to
write two independent wires as a sum of tensors on different cuts.
This motivates keeping all the tube endpoints as indices. In our
setting every summand has low rank across the same cut, and the
Gaussian endpoint law lets us test relative accuracy on random minors.

\begin{proof}[Proof of Theorem~\ref{thm:signedlocalproducts}]
\emph{A table of exact norms.}
Use the separated packing of Section~\ref{app:separatortubes} with
$n=2r+6$. For any integer $t\ge1$, taking $\eta=1/(10t)$ in its
small-ball estimate gives each candidate probability at least
$\exp[-Cn\log((n+1)(t+1))]$ of being good, with absolute $C\ge1$.
Choose $t=\lfloor N^{1/(16Cn)}\rfloor$. The radius hypothesis gives
$n\log(2(n+1))=o(\log N)$, so the tube probability is at least
$N^{-1/8}$ for all large $N$. Since $M\ge N/(16n^2)$, the expected
number of good tubes is much larger than $t$ and a binomial lower-tail
bound gives at least $t$ good tubes with probability tending to one.
Also $\log t\sim(\log N)/(16Cn)$.

For the first $t$ good tubes, use the independent uniform endpoint
signs $x,y\in\{-1,1\}^t$ of Section~\ref{app:separatortubes}. Since
$z_{++}=z_{--}=17/16$ and $z_{+-}=z_{-+}=1/2$, its Gram comparison gives
\[
 Z(x,y)=C_*\exp\{h\langle x,y\rangle+e(x,y)\},\qquad
 h=\tfrac12\log(17/8),\qquad |e(x,y)|\le1 ,
\]
where $C_*>0$ is independent of the signs and the error bound follows
from $(1-\eta)^t\le Z/Z_0\le(1+\eta)^t$. Each local factor sees at most
one endpoint, so each product factors as $f(x)g(y)$. The estimator
table thus has complex matrix rank at most $K$.

\emph{Random minors.}
Let $q=K+1$ and let $A(x,y)$ indicate that the relative error is
less than $\epsilon$. Write $s=\E_{x,y}A(x,y)$ under the conditional
sign law. Sample $q$ rows $x_i$ and $q$ columns $y_j$ independently
with replacement. Two applications of Jensen's inequality give
\begin{align*}
 \Pr(\text{all }q^2\text{ entries accurate})
 &=\E_{y_1,\ldots,y_q}
   \left(\E_x\prod_{j=1}^q A(x,y_j)\right)^q\\
 &\ge \left[\E_x\bigl(\E_y A(x,y)\bigr)^q\right]^q
 \ge s^{q^2}.
\end{align*}
For each permutation $\pi$ of the columns put
$S_\pi=\sum_{i=1}^q\langle x_i,y_{\pi(i)}\rangle$.
On an accurate minor the modulus of each estimator entry lies
between $a C_*e^{h\langle x_i,y_j\rangle}$ and
$b C_*e^{h\langle x_i,y_j\rangle}$, with
$a=(1-\epsilon)e^{-1}$ and $b=(1+\epsilon)e$. Set
\[
 B=h^{-1}\bigl(\log(q!)+q\log(b/a)\bigr).
\]
If the largest score exceeds the second largest by more than $B$,
the corresponding determinant term has modulus greater than the
sum of the moduli of the other $q!-1$ terms. This would make the
minor nonsingular, although its rank is at most $K=q-1$. Accuracy
of the entire minor therefore requires $|S_\pi-S_\sigma|\le B$
for at least one pair $\pi\ne\sigma$.

Choose a row $i$ with $\pi(i)\ne\sigma(i)$. Given the columns and
all other rows, the score difference is a constant plus twice a sum
of $m$ independent fair signs, where $m$ counts the coordinates on
which $y_{\pi(i)}$ and $y_{\sigma(i)}$ differ. The largest atom of
this sum is at most $C'/\sqrt{m+1}$ by the central binomial bound.
An interval of length $2B$ contains $O(1+B)$ lattice values.
Averaging over $m\sim\mathrm{Bin}(t,1/2)$, splitting at $m=t/4$,
bounds the close-pair probability by $O((1+B)/\sqrt t)$.
A union bound over the permutation pairs now gives
\[
 s^{q^2}\le C_\epsilon(q!)^2\,\frac{1+q\log q}{\sqrt t}.
\]
Since $q^2=o(\log t)$, the logarithm of the right side divided by
$q^2$ tends to $-\infty$. This controls $s$ uniformly in the
conditioned data and in the local factors. Averaging over the data
and adding the probability of fewer than $t$ good tubes proves the
success-probability limit. The mean relative error is at least
$\epsilon P(|\widehat Z/Z-1|\ge\epsilon)$, so letting $\epsilon\uparrow1$
gives the stated lower bound.
\end{proof}

\subsection{Structural barriers for standard expansions}
\label{sec:barriers}

Existing proof techniques fall short of $p=D=2$ for sharp structural reasons,
none contradicting Conjecture~\ref{conj:M}. The following two estimates exhibit separate obstructions.

\begin{proposition}[Divergence of the centered cluster expansion at fixed $D$; proved in Sec.~\ref{app:growingD}]
\label{prop:nogo}
Fix $D\ge2$ and $p=2$. Each single-site activity satisfies
$\Prob\{Y_{\{v\}}\ge1\}=e^{-\Theta(D^4)}$ independently across $v\in V$, so
the cluster expansion of $\log F(V)$ in the centered activities of
Lemma~\ref{lem:support} converges absolutely with probability at most
$(1-e^{-\Theta(D^4)})^N\to0$. Even after normalizing each site tensor,
absolute convergence holds with probability at most $(1-p'_D)^{cN}\to0$ for
some $p'_D>0$ and absolute $c>0$ (using edge activities for $D\ge3$ and
elementary-plaquette activities at $D=2$).
\end{proposition}

Proposition~\ref{prop:nogo} rules out mean-centered expansions, leaving open
expansions around instance-dependent belief-propagation fixed
points~\cite{sm:midhazhang,sm:midhabp}.

\begin{proposition}[Annealed connecting weights; proved in Sec.~\ref{app:barriers}]
\label{prop:connecting}
Define
$\Xi_p(v,w)=\sum_{S\ni v,w\ \text{connected}}p^{-|S|}D^{-|\partial S|}$.
There exist absolute constants $C,c>0$ such that
$\Xi_p(v,w)\le Ce^{-c(d(v,w)-1)}$ for all $p,D\ge2$ and
$2\le d(v,w)\le L/2$, whereas at $p=1$ one has $\Xi_1(v,w)\ge(N-2)D^{-4}$.
\end{proposition}

Proposition~\ref{prop:connecting} is a warning: the annealed connecting sum
decays exponentially for $p\ge2$ while diverging at $p=1$, yet drops the
random cavity denominators of Proposition~\ref{fd:prop:identity} that break
Lemma~\ref{lem:support} orthogonality.

\subsection{Limits of the fixed-\texorpdfstring{$D$}{D} route}
\label{sec:mustuse}

The fractional-moment method of
Section~\ref{sec:strongbath} cannot reach $p=D=2$ for two reasons: its
termwise majorant is not summable there, and the site-percolation
criterion alone requires $D$ near $12$ even with ideal local constants.

\begin{proposition}[Termwise second-moment majorant; proved in Section~\ref{app:barriers}]
\label{prop:termwise}
Assign each support $S$ the termwise weight
$2^{-|S|/2}2^{-|\partial S|/2}$; at $p=D=2$, the fractional-moment method of
Section~\ref{sec:strongbath} assigns at least this weight in the limit
$s\to1$, even with all its constants set to one. Let $W_n$ be the total weight
of the $n$-site lattice animals, counted up to translation. Then
$W_{m+n}\ge2W_mW_n$ and $W_{10}=30009/32768$, so
$W_{10j}\ge\frac12(30009/16384)^j$. Consequently, the majorant cannot be
summed uniformly in the volume, even over supports containing two fixed sites.
\end{proposition}

Laslier and Lubetzky~\cite{sm:laslierlubetzky} integrate out the
interiors of connected regions before expanding in their boundaries: for a
nearest-neighbor Gibbs measure on a simply connected region of $\mathbb Z^2$,
their expansion allows perturbations on radius-$r$ balls with
$\|g_{x,r}\|_\infty\le e^{-C_\star(r+1)}$ for sufficiently large $C_\star$.
Applying this construction here would require a Gibbs representation and a
bound on the resulting boundary weights after the random cavity denominators
are included.

\begin{remark}[Limit of the fixed-$D$ route]
\label{rem:fixedDlimit}
The unconditioned weights~\eqref{fd:eq:unconditioned-graph} close the
site-percolation sum when $x_s+\theta<1$. Since $K_D\ge1$ and, by
Jensen's inequality, $C_{q,D}\ge1$, even ideal constants give
$x_s\ge2^{-s/2}$ and $\theta\ge D^{-s/2}$, forcing
$D\ge(1-2^{-s/2})^{-2/s}$---about $12$ as $s\to1$. With the actual factors
$K_D$ and $C_{q,D}$, the proved sufficient threshold is $31$, which drops to
$27$ for the unconditioned edge count~\eqref{fd:eq:unconditioned-regular}
on the torus. The fully traced estimates of Theorem~\ref{fd:thm:main}
give $30$ and $26$, respectively. Combining the full edge-boundary sum with site percolation gives a
different criterion. Tile counts and joint Gaussian deletions reach $D=6$ (Theorem~\ref{fd:thm:toruscontours}). The bound on $x_s+\theta$
above rules out reaching $D=2$ with these unconditioned weights.
\end{remark}

\subsection{A priori decoupling across a cut}
\begin{remark}[A priori decoupling across a cut]
\label{rem:fd10}
A finite-size criterion in the spirit of fractional-moment
methods~\cite{sm:asfh} cuts a box and decouples the inside from the outside. The
glue ratio across the cut telescopes one fresh site at a time
(Section~\ref{app:barriers}). By Lemma~\ref{bar:lem:Ct}, a site-wise a priori
bound on its inverse moments of order $t$ costs at least $0.048\,t$ per
boundary site even when each cavity that includes the outside has two
maximally mixed legs, and $0.25\,t$ in general; mixedness of the cavity
without the outside (which holds automatically on its legs toward the outside)
does not reduce this cost below $0.25\,t$. A criterion of order $s$ pays this
cost three times---twice for the glue ratios in its normalized denominator and
once on the numerator side---and after its H\"older step each payment costs at
least $0.048\,s$ per boundary site, or $0.144\,s$ in total.

In floating-point diagnostics on finite strips and boxes, the log glue ratio
has mean about $-0.002$ and variance about $0.0045$ per cut bond,
while cavity influence decays empirically by a factor of about $0.43$ per layer.
Because a box gains eight cut
bonds and eight boundary sites per layer, this leaves a first-order budget of
only about $0.105\,s$ per boundary site (or cut bond), below the $0.144\,s$
required by three a priori payments. Decoupling via the Carbery--Wright
small-ball inequality~\cite{sm:carberywright} avoids worst-case cavities, but
loses a constant that grows with the polynomial degree and hence with the
block size. Since the actual first-order cost lies far below the budget, a
usable criterion must take the typical mixedness of cavities near the cut as
input.
\end{remark}

\subsection{A two-site resampling test for the first common edge}

Let $d\ge4$ be a power of two, $L=2d$, $b=d-1$ and $r=b-1$.
Use coordinates $(i,k)$ modulo $L$. Activate the $b\times b$ cells
between the rows and columns at multiples of $d$, with identities at inactive
sites. The first grid roots in the order of Section~\ref{app:meanorder}
are the common edge $e=\{(j,d):1\le j\le b\}$ in increasing $j$.
For $v=(j,d)$, only the two cells in rows $1,\ldots,b$ adjacent to $e$
and the earlier edge sites $(i,d)$, $1\le i<j$, contribute to the
normalized root reading. Denote their union by $U_v$, and put
$T_v=U_v\cap B_r(v)$ using torus graph distance. The signed log error
on the edge is $S_e=\sum_{v\in e}\log[R(v\mid T_v)/R(v\mid U_v)]$.

Starting at $T_v$, restore $U_v\setminus T_v$ in increasing distance
from $v$, breaking ties in row-major order. All earlier edge sites
already lie in $T_v$. Just before restoring $w$, fix all tensors
except those at $v,w$. Let $\tau$ be their trace-one cavity state on
this prefix, with inactive legs factored out.
For probe effects $P,Q$ at $v,w$ put
$g(P,Q)=\log\Tr[\tau(P\otimes Q)]$. The actual increase in the root log
reading is
\[
 \ell_{vw}=g(P,Q)-g(P,I)-g(I,Q)+g(I,I).
\]
Draw two independent original probes at each site, denoted by $P_0,P_1$
and $Q_0,Q_1$, and take $P=P_0,\ Q=Q_0$. Tracing $h$ inactive legs
gives a probe $G^*G/f$ with $f=2^{h+1}$ Gaussian rows and $m=32/f$
columns. Write $\E_*$ for their
conditional expectation at the fixed exterior. Define the interaction
energy by using the four pairings of the same probe samples,
\[
 \Delta_{vw}=\sum_{i,j=0}^1(-1)^{i+j}g(P_i,Q_j),
 \qquad \mathcal I_{vw}=\tfrac14\E_*\Delta_{vw}^2 .
\]
The common exterior normalization cancels, so the four log squared
norms of the restored prefix give the same difference.

\begin{proposition}[Two-site resampling on the first edge]
\label{prop:seamresampling}
Under the original Gaussian law at $p=D=2$, at every allowed size
and for almost every exterior,
\[
 \mathcal I_{vw}\ \le\ \E_* \ell_{vw}^2\
       \le\ \tfrac{160}{121}\mathcal I_{vw}.
\]
Let $\mathcal P_e$ be the set of all such restoration steps on the edge
and $M=|\mathcal P_e|$. Each step uses its own prefix. Then
\[
 \E_P S_e^2\ \le\ \tfrac{160}{121}M
      \sum_{(v,w)\in\mathcal P_e}\E_P\mathcal I_{vw}.
\]
In particular an upper bound $C r^a e^{-cr}$ on the average of
$\E_P\mathcal I_{vw}$ over the steps implies
$\E_P S_e^2\le C' b^6 r^a e^{-cr}$.
\end{proposition}

\begin{proof}
We first bound the bias of one fresh probe. For an $f$-by-$m$ standard
complex Gaussian $G$, $f\ge2$, and trace-one states $\rho,\sigma$, set
$A=\Tr(G\rho G^*)/f$, $B=\Tr(G\sigma G^*)/f$, and $Y=\log(A/B)$.
Both readings have mean one. Their logarithms have uniformly bounded
second moments at fixed $f,m$. The largest state eigenvalue is at least
$1/m$, its single-column reading is $\operatorname{Gamma}(f,1)/f$,
and the full reading is at most $\|G\|_F^2/f$.
We claim that
\[
 \E Y^2\le a_{f,m}\operatorname{Var}Y,\qquad
 a_{f,m}=\frac{m(f+1)}{fm+1}.
\]

Let $L=\int_0^1 A^tB^{1-t}\,dt$ be the logarithmic mean, so
$LY=A-B$. For $a,b>0$ it satisfies
\[
 0\le \tfrac12(a+b)-L(a,b)
   \le \tfrac1{12}(a-b)(\log a-\log b).
\]
The upper bound reduces, with $x=\tfrac12|\log(a/b)|$, to
$x\cosh x\le(1+x^2/3)\sinh x$. The difference on the right has
derivative $x(x\cosh x-\sinh x)/3\ge0$ and vanishes at zero.
For pure $\rho,\sigma$ write $u=\Tr(\rho\sigma)$. Conditioning one
Gaussian column on the other gives $\E[A\mid B]=1-u+uB$ and the
same formula with $A,B$ interchanged. Each marginal is
$\operatorname{Gamma}(f,1)/f$, so $\operatorname{Cov}(B,\log B)=1/f$
by integration by parts. Thus
$\E[(A-B)(\log A-\log B)]=2(1-u)/f$.
The weighted geometric means defining $L$ are jointly concave.
Taking spectral mixtures of the two states extends the resulting
bound $\E L\ge1-(1-u)/(6f)$ to arbitrary $\rho,\sigma$, still with
$u=\Tr(\rho\sigma)$. The arithmetic mean bounds $L$ from above,
giving
\[
 \E L^2\le1+\frac{\Tr[(\rho+\sigma)^2]}{4f}
 \le 1+\frac{1+u}{2f}
 \le (1+1/f)(\E L)^2 .
\]
The last inequality follows by squaring $1-(1-u)/(6f)$ and using
$f\ge2$.

The radial variable $U=\|G\|_F^2/(fm)$ is independent of the angular
pair $(L/U,Y)$, with $\E U=1$ and $\E U^2=1+1/(fm)$.
For $K=L/U$ this gives $\E(KY)=0$ and
$\E K^2/(\E K)^2\le a_{f,m}$. Cauchy--Schwarz applied to
$\operatorname{Cov}(K,Y)=-(\E K)(\E Y)$ proves the claim.

Now fix $Q$. As a function of $P$, $\ell_{vw}$ is the log ratio of
two trace-one readings, obtained by inserting $Q$ or $I$ at $w$.
The one-probe bound and the independent-copy formula for variance
bound its conditional second moment by $a_{f_v,m_v}/2$ times the
mean squared difference over $P_0,P_1$. With
$P_0,P_1$ fixed, this difference is again a log ratio of two
trace-one readings, now in $Q$. A second application gives
$\E_*\ell_{vw}^2\le a_{f_v,m_v}a_{f_w,m_w}\mathcal I_{vw}$.
The next site down the grid line from $v$ is inactive. In each
coordinate, $w$ has a neighbor farther from $v$ or on an inactive grid
line. Thus $f_v\ge4$, $f_w\ge8$ and the two factors are at
most $40/33$ and $12/11$.

For the lower bound, $g(P,Q)$ is square integrable. It is $g(I,Q)$
plus the log reading of $P$ in the trace-one state conditioned on $Q$,
and the preceding one-probe integrability bound is uniform in that state.
Let $E_v,E_w$ average just their respective probes.
The orthogonal projection $(I-E_v)(I-E_w)$ maps $\ell_{vw}$
to $h=(I-E_v)(I-E_w)g$. Replacing $g$ by $h$ leaves $\Delta_{vw}$
unchanged. Its four terms are pairwise orthogonal because $h$ has
zero mean in each coordinate, so $\mathcal I_{vw}=\E_*h^2$.

Finally $S_e=-\sum_{\mathcal P_e}\ell_{vw}$ on the same network.
Cauchy--Schwarz gives the asserted bound on its uncentered second
moment. For a root in row $j$, each half-cell has $|i-j|+1$ sites
in row $i$ outside radius $r=b-1$. Thus
$M=2b^2+2b(b^2-1)/3$. Cancellation between steps can reduce the
whole-edge second moment.
\end{proof}

\section{Proofs of the barriers}
\label{app:barriers}
This section proves Proposition~\ref{prop:connecting} of
Section~\ref{sec:barriers}, Proposition~\ref{prop:termwise} of
Section~\ref{app:frontier}, and the lemma behind Remark~\ref{rem:fd10}.
Proposition~\ref{prop:nogo} is Proposition~\ref{ld:prop:nogo}
(Section~\ref{app:growingD}).

\subsection{Termwise majorant and connecting weights}

\begin{proof}[Proof of Proposition~\ref{prop:termwise}]
Even with $K_D=C_{q,D}=1$, the unconditioned termwise majorant in
Section~\ref{fd:sec:main} at $p=D=2$ assigns each support $S$ weight at
least $2^{-s|S|/2}2^{-s|\partial S|/2}$; for
$S=\hat\Gamma=\Gamma\cup\{v,w\}$, the actual term is larger by the factor
$2^{3s/2}C_{sp'}^{2/p'}\ge1$, since $|\Gamma|=|S|-2$. Let $W_n$ be the sum
of these weights at $s=1$ over all $n$-site animals in $\mathbb Z^2$,
modulo translations but with rotations and reflections distinguished.
Order $\mathbb Z^2$ lexicographically, with the horizontal coordinate
first. Given an $m$-site animal and an $n$-site animal, translate the
second so that its first site lies immediately to the right of the last
site of the first. The two animals are then disjoint, their union is
connected, and its first $m$ sites uniquely recover the first animal.
This concatenation is therefore injective, and the edge joining them
removes at least two boundary edges, giving $W_{m+n}\ge2W_mW_n$.
A finite enumeration at $n=10$ gives $22202,10724,3008,482,30$ animals
with $9,10,11,12,13$ internal edges, respectively
(Section~\ref{app:checks}). Since $|\partial S|=40-2|\mathcal E(S)|$,
this yields $W_{10}=30009/32768$. Concatenating these ten-site animals
gives $W_{10j}\ge\tfrac12(30009/16384)^j$.
Each animal can also be joined to a fixed straight arm ending at its
first site, at a weight cost depending only on the arm length.
Thus the majorant cannot be summed uniformly in the volume even for
supports containing two fixed sites. Every individual weight is at most
one, so lowering $s$ only increases the majorant.
\end{proof}

This rules out the termwise second-moment majorant, not spatial decay of
the actual cross-ratio or bounds that retain cancellations.

\begin{proof}[Proof of Proposition~\ref{prop:connecting}]
By Lemma~\ref{lem:support} with $p_x\equiv p$, $\Xi_p(v,w)$ is the sum of
$\E|Y_S|^2$ over connected supports containing $v$ and $w$. For
$p,D\ge2$, the inequality $|\partial S|\ge|\partial_VS|$ bounds each term
by $2^{-|S|}2^{-|\partial_VS|}$, which is the probability that the cluster
of $v$ in density-$1/2$ site percolation on the torus is exactly $S$.
Summing over $S$ bounds $\Xi_p(v,w)$ by the probability that $v$ is
connected to $w$, and hence to the boundary of the ball $B_{d-1}(v)$.
This event is determined inside that ball, which is isomorphic to the
corresponding ball of $\mathbb Z^2$. Site percolation at density $1/2$ on
the square lattice is strictly subcritical~\cite{sm:vdbe}, and subcritical
sharpness gives the exponential bound~\cite{sm:menshikov,sm:aizenmanbarsky}.
For $p=1$, the $N-2$ sets $V\setminus\{x\}$ with $x\notin\{v,w\}$ are
connected and each has boundary four.
\end{proof}

\subsection{The site-wise a priori constant}

Cut the $p=D=2$ network into an inner set $I$ and an outer set $O$, and
let $\partial\subseteq I$ contain every site of $I$ adjacent to $O$. With
$F$ normalized as in Section~\ref{sec:model}, the glue ratio
$\Gamma=F(I\cup O)/(F(I)F(O))$ telescopes along any ordering
$u_1,\dots,u_k$ of $\partial$, as in Lemma~\ref{lem:telescope}:
\[
 \Gamma=\prod_{j=1}^k\frac{R(u_j\,|\,V_j\cup O)}{R(u_j\,|\,V_j)},
 \qquad V_j=(I\setminus\partial)\cup\{u_i:i<j\},
\]
because $I\setminus\partial$ and $O$ are not adjacent, so
$F((I\setminus\partial)\cup O)=F(I\setminus\partial)F(O)$. Each factor
takes the form $\Tr(M\omega')/\Tr(M\omega)$ for a fresh double tensor $M$,
where $\omega'$ and $\omega$ are the normalized cavities of $V_j\cup O$
and $V_j$ at $u_j$, respectively, independent of $M$. Integrating site by
site gives $\E\Gamma^{-t}\le C_t^{|\partial|}$ with
\[
 C_t=\sup_{\omega,\omega'}\E\Bigl[\Bigl(\frac{\Tr M\omega}{\Tr M\omega'}\Bigr)^t\Bigr],
 \qquad M=G^*G/2,
\]
where $G$ is a $2\times16$ complex Gaussian matrix and the supremum runs
over pairs of states on $\mathbb C^{16}$.

\begin{lemma}[The a priori constant is first order in $t$]
\label{bar:lem:Ct}
For $0<t<2$,
\[
 C_t\ge\exp\bigl(t\,[\psi(32)-\ln32-\psi(2)+\ln2]\bigr)\ge\exp(0.2546\,t).
\]
If the supremum is restricted to $\omega'=(I/2^k)\otimes\omega''$, so
that the denominator cavity (that of $V_j\cup O$) has at least $k$
maximally mixed legs, the exponent is still at least $0.1144\,t$,
$0.0480\,t$, and $0.0158\,t$ for $k=1,2,3$, respectively. Restricting
$\omega$ instead does not lower the bound $0.2546\,t$.
\end{lemma}

\begin{proof}
Take $\omega=I/16$ and $\omega'=(I/2^k)\otimes|\varphi\rangle\langle\varphi|$;
the choice $\omega=I/16$ satisfies any restriction of this form on $\omega$.
The sixteen columns of $G$ are independent with
$\|Ge_j\|^2\sim\mathrm{Gamma}(2)$, so $\Tr M\omega\sim\mathrm{Gamma}(32)/32$
and $\Tr M\omega'\sim\mathrm{Gamma}(2^{k+1})/2^{k+1}$; the latter has
finite moments of order $-t$ for $t<2$. Applying Jensen's inequality to
the convex function $x\mapsto e^{tx}$ and using
$\E\log(\mathrm{Gamma}(n)/n)=\psi(n)-\ln n$ yields the exponent
$t[(\psi(32)-\ln32)-(\psi(2^{k+1})-\ln2^{k+1})]$, which is at least
$0.2546\,t$ for $k=0$ and at least $0.1144\,t$, $0.0480\,t$, and
$0.0158\,t$ for $k=1,2,3$, respectively.
\end{proof}

\section{Imperfect binary readout}
\label{app:readout}

For the measurement in Sec.~\ref{sec:readout-locality} of the main text,
we give bounds on cavity states at prescribed and Born-distributed
histories, an initial-row estimate and the one-step conditional error
used in Corollary~\ref{cor:readout-sampler}.

\subsection{Cavity locality with imperfect binary readout}
\label{sec:readout-cavity-bound}
\label{app:readout-cavity-bound}

\begin{proposition}[Uniform bound at a prescribed readout history]
\label{prop:readout-cavity-bound}
On a square torus of side $L\ge3$, let the site tensors be independent
standard complex Gaussians with two physical rows. Fix any mask, bases
and recorded outcomes independently of the tensors. On a readout site
use a trace-one physical effect with eigenvalues $1-q,q$,
$0<q\le1/2$, and on every other site use $I_2/2$. In the eigenbasis
of its effect a site inserts $M_x=\sum_s w_{x,s}|a_{x,s}\rangle
\langle a_{x,s}|$. Put
\[
 \nu_q=(1-q)^2+q^2,\qquad \lambda_q=-\log\nu_q .
\]
If $D\ge64$ and $D^2\lambda_q\ge80$, then for every deterministic
$U\subseteq V$, $v\notin U$ and $r\ge0$,
\[
 \mathbb E_A\big\|\hat\rho_v[U]-\hat\rho_v[U\cap B_r(v)]\big\|_1
 \le C(D,q)(r+1)e^{-\lambda_q r/8}.
\]
At $D\ge13$, $q\ge1/4$, the bound is $C(D,q,\theta)(r+1)\theta^r$
for each $.985<\theta<1$. At $D\ge16$, $q\ge2/25$, the same bound
holds for each $.987<\theta<1$.
The constant is uniform in the torus, mask, record, bases and retained
set. The expectation uses the original input law for each prescribed
record. The truncated cavity traces each exposed bond separately,
as in Definition~\ref{def:cavity}.
\end{proposition}

For each fixed $q>0$, a sufficiently large fixed $D$ satisfies the
criterion. Within this regime the certified decay length $8/\lambda_q$
decreases with $q$ and is asymptotic to $4/q$ as $q\downarrow0$
along admissible pairs $(D,q)$. At $D=64$ the
criterion already applies throughout $0.01\le q\le1/2$, where increasing $q$
from $0.01$ to $0.10$ and then to $0.25$ lowers the certified length from
about $400$ to $40$ and then to $17$ lattice spacings.
In the proof an auxiliary
rank-one Gaussian test at $v$ turns single-site cavity differences into
connecting-support cross-ratios. Each non-hole site contributes a factor
of at most $\nu_q$ to the four-copy bound on the activity's second moment.
A Haar second-moment comparison converts
the resulting cross-ratio decay into trace-norm decay.

\begin{proof}[Proof of Proposition~\ref{prop:readout-cavity-bound}]
Fix an additional site $w\notin U\cup\{v\}$. We first estimate the
cross-ratio for adding $w$ with its prescribed physical effect.
At $v$ use an independent, auxiliary rank-one Gaussian probe
$M_v=|g\rangle\langle g|$ on its $D^4$ virtual coordinates.
It changes neither of the cavity states at $v$. In particular the
two hole insertions may have different spectra.

For a connecting support $S=\Gamma\cup\{v,w\}$ write $n=|S|$,
$b=|\partial S|$ and $W=N[S]$. The connecting identity of
Proposition~\ref{fd:prop:identity} uses only multilinearity.
At an occupied site in the four-copy Wick sum of
Lemma~\ref{fd:lem:A}, a permutation $\pi$ contributes
$\prod_c\sum_s w_{x,s}^{|c|}$ over its nontrivial cycles.
This follows by summing the common row index along each cycle.
Centering $M_x-I$ removes fixed points on the occupied copies.
Every ordinary site has a nontrivial cycle, so its factor is at
most $\nu_q$. Both hole factors are at most one. The signs can be
discarded by the same $4(\mathbb E P_+^2+\mathbb E P_-^2)$ bound
as in that lemma, where $P_\pm$ denote the two unsigned sums.
Every edge leaving $S$ contributes at most $D^{-1}$. Write
$K(d)=\prod_{j=1}^3(1+j/d)$. The rooted ordering of $S$ from
Section~\ref{fd:sec:toruspeeling} has at most $b/2+2n/L$ sites
with only one predecessor in its planar lift. At each site sum the
permutation against one or two predecessor weights, bounding the
row sums by $K(D)$ or $K(D^2)$ respectively (enlarge to all of
$S_4$ and use Cauchy--Schwarz for two edges). This gives
\[
 \mathbb E T(\Gamma)^2\le
 8\nu_q^{n-2}D^{-b}K(D^2)^n K(D)^{b/2+2n/L}.
\]

For the denominators put
$A_v=F(U\setminus W)/F(U\cup\{v\})$ and interchange the holes
to define $A_w$. The mean absolute contribution of this support to
$Q-1$ is bounded by
\[
 \tfrac12(\mathbb E T^2)^{1/2}
  (\mathbb E A_v^4\,\mathbb E A_w^4)^{1/4}.
\]
For $A_v$, order $W$ from the inactive root $w$, and for $A_w$
start at $v$. Telescope the ratios in removal order, skipping
inactive sites. An earlier neighbor supplies a separately traced
leg even when it was already inactive. With $i$ closed legs,
the local insertion, conditional on its normalized cavity, is a
convex combination of mean-one Gamma variables of shape $D^i$.
The weights are products of the remaining cavity eigenvalues and the
physical row weights. Jensen's inequality bounds its inverse fourth moment by
$J(d)^2=\prod_{j=1}^4(1-j/d)^{-1}$, $d=D^i$. These bounds hold
with all tensors outside $W$ fixed and with either choice of
hole probe. The root has no insertion. The rooted order and
neighborhood bound~\eqref{fd:eq:seven-dilation} give at most
$b/2+4+12n/L$ sites with only one closed leg, as in
Section~\ref{ext:sec:densebath}. Since $|W|\le n+b$, the product
of the two fourth-moment bounds to power $1/4$ is at most
\[
 J(D^2)^{n+b}J(D)^{b/2+4+12n/L}.
\]
In particular no inverse moment for a rank-one probe on a pure
cavity is needed.

Combining these inequalities bounds the contribution by
$C_0 H^{n/L}x^n t^b$, where
\[
 \begin{aligned}
 x&=\sqrt{\nu_q K(D^2)}J(D^2), & H&=K(D)J(D)^{12},\\
 t&=D^{-1/2}K(D)^{1/4}J(D)^{1/2}J(D^2).
 \end{aligned}
\]
For $d\ge64$, $\log K(d)\le6/d$ and
$\log J(d)\le5/(d-4)\le6/d$. Thus
$t\sqrt D\le\exp(9/(2D)+6/D^2)<3/2$.
Set $z=3/(2\sqrt D)\le3/16$. The polygon estimate in
Section~\ref{ext:sec:densebath} gives $G(z)\le2z^4$, whence
\[
 \log[x(1+G(z))]\le-\lambda_q/2+(9+81/8)/D^2\le-\lambda_q/4 .
\]
Here $t\le z$, and $(Hz^{-4})^{n/L}\le e^{\lambda_q n/16}$
for sufficiently large $L$ at fixed $D,q$. Equation~\eqref{fd:eq:supporttail}
gives $\mathbb E|Q-1|\le C(D,q)e^{-\lambda_q d(v,w)/8}$, using the
uniform per-support moments on smaller tori.

For the finite-$D$ regimes choose $z=.3695$, so $1+G(z)<1.035118$
(Section~\ref{fd:sec:sixfull}). The size base before the torus
correction is at most $\Lambda=1.035118\,x\max(1,t/z)^2$.
Both $x$ and $t$ decrease with $D$, and $x$ decreases with $q$.
Writing $a_d=J(d)^2$, the rational fourth powers are
\[
 \begin{aligned}
 x^4&=\nu_q^2K(D^2)^2a_{D^2}^2,\\
 t^4&=D^{-2}K(D)a_D a_{D^2}^2 .
 \end{aligned}
\]
Substitution gives $\Lambda^4<(.985)^4$ at $(D,q)=(13,1/4)$ and
$\Lambda^4<(.987)^4$ at $(16,2/25)$. Equation~\eqref{fd:eq:supporttail}
gives each stated rate $\theta>\Lambda$.

Finally put $\sigma=\hat\rho_v[U\cup\{w\}]$,
$\tau=\hat\rho_v[U]$ and $\Delta=\sigma-\tau$. Conditional on the
other tensors, $u=g/\|g\|$ is Haar in dimension $m=D^4$, and
$|Q-1|=|u^*\Delta u|/(u^*\tau u)\ge|u^*\Delta u|$ almost surely.
The Haar second moment is
$\mathbb E_u|u^*\Delta u|^2=\|\Delta\|_2^2/[m(m+1)]$.
Using $|u^*\Delta u|\le\|\Delta\|_1$ and
$\|\Delta\|_1^2\le m\|\Delta\|_2^2$ gives
$\|\Delta\|_1\le m^2(m+1)\mathbb E_u|Q-1|$, including
$\Delta=0$. Restore the sites of $U\setminus B_r(v)$ in any
deterministic order and sum the one-site bounds. At most $4j$
sites have torus distance $j\ge1$, yielding the stated tail.
\end{proof}

\subsection{Cavity trace distance along a Born record}
\label{sec:readout-tilted-cavity}
\label{app:readout-tilted-cavity}

\begin{theorem}[Cavity truncation under true noisy histories]
\label{thm:readout-tilted-cavity}
In the qubit model of Proposition~\ref{prop:readout-cavity-bound},
fix the sites and bases for a record $h$ and draw the record from its
noisy Born law $P_A$. Let $\hat\rho_v^h[U]$ use the reported effects
at the recorded sites of $U$ and $I_2/2$ at its other sites. For
$D\ge64$, $D^2\lambda_q\ge96$, every deterministic $U$, $v\notin U$
and $r\ge0$ satisfy
\[
 \begin{split}
 \mathbb E_A\sum_h P_A(h)
 \big\|\hat\rho_v^h[U]-\hat\rho_v^h[U\cap B_r(v)]\big\|_1\\
 {}\le C(D,q)(r+1)e^{-\lambda_q r/8}.
 \end{split}
\]
The constant is uniform in the side length, sampling step, recorded
sites, bases and retained set.
\end{theorem}

For the next unread site $v$, take $U=V\setminus\{v\}$. This choice
keeps the unreported future active and traces its physical legs, as
required by the measurement experiment. At $D=64$ the theorem
applies already at $q=0.02$, where $8/\lambda_q$ is about $200$ lattice
spacings, and at $q=0.10$ the corresponding bound is about $40$.
The proof weights each
connecting-support fractional moment by the true history factor
$2^{|h|}P_A(h)$, factors out the exterior tilt of unit mean by Gaussian
row-exchange symmetry and effect completeness, and converts the tilted cross-ratio bound to trace norm
through the same auxiliary Haar probe.

\begin{proof}[Proof of Theorem~\ref{thm:readout-tilted-cavity}]
For a fixed record let $\omega=2^{|h|}P_A(h)=F_h(V)/F_\emptyset(V)$.
Here $F_h$ uses its prescribed effects and $F_\emptyset$ traces every
physical leg. Use the two holes $v,w$ and the independent Gaussian
test at $v$ from Proposition~\ref{prop:readout-cavity-bound}. The
original tensor at $v$ is retained in $\omega$. For a connecting
support $S$ put $W=N[S]$, $n=|S|$, $b=|\partial S|$. Factor
$\omega=\omega'\Theta$, where
$\omega'=F_h(V\setminus W)/F_\emptyset(V\setminus W)$ and $\Theta$
is the product of the local insertion ratios for the two profiles
on $W$. For fixed $h$, $\mathbb E\omega'=1$ by invariance under
swapping the two physical rows and completeness of the effects.

Set $s=1-1/(16\lceil\log_2D\rceil)$ and $l=2/(2-s)$.
Condition on the exterior of $W$ and apply the localized fractional
moment estimate of Section~\ref{ext:sec:densebath} to
$\omega |Q-1|^s$. Its activity factor is
$(\mathbb E T(\Gamma)^2)^{s/2}$ with the $\nu_q^{n-2}$ area weight of
Proposition~\ref{prop:readout-cavity-bound}.
For the denominator ending at $v$, start the removal at the
inactive $w$, interchanging them for the other denominator.
The root incurs only the tilt charge, finite because $l<2$ and
its fully traced ratio has inverse moments of every order below two.
At a site with $i$ closed legs, put $d=D^i$. The three local
moments, for the target inverse, history numerator and fully traced
inverse, are dominated for convex powers by normalized Gamma laws
of shapes $d,d,2d$, respectively. This follows by convexity in the
physical row weights and the eigenvalues of the remaining cavity.
The same bounds apply with an independent test in the target and
the original tensor in the tilt. The local H\"older estimate with
exponents $2,4,4$ from that section therefore gives the same charge
\[
 C(d)=
 \left[\prod_{j=1}^8(1-j/d)^{-1}\right]^{s/4}
 \left[\frac{\prod_{j=0}^7(1+j/d)}
 {\prod_{j=1}^8(1-j/(2d))}\right]^{1/8}.
\]
Integrating the exterior factor costs one. With
$K(d)=\prod_{j=1}^3(1+j/d)$ the resulting support bound is
$C_0 H^{n/L}x^nt^b$, where
\[
 \begin{aligned}
 x&=[\nu_q K(D^2)]^{s/2}C(D^2),\\
 t&=D^{-s/2}K(D)^{s/4} C(D)^{1/2} C(D^2),\\
 H&=K(D)^s C(D)^{12}.
 \end{aligned}
\]
The estimates in Section~\ref{ext:sec:densebath} give
$\log C(D)\le17/D$, $\log C(D^2)\le15/D^2$ and
$\log K(d)\le6/d$. Thus $t\sqrt D\le
2^{1/32}\exp(10/D+15/D^2)<5/4$.
With $z=5/(4\sqrt D)$, $G(z)\le2z^4$ and $s\ge95/96$,
\[
 \log[x(1+G(z))]\le-s\lambda_q/2+23/D^2\le-\lambda_q/4 .
\]
With $t\le z$ and the uniform tilted per-support bounds,
\eqref{fd:eq:supporttail} gives
$\mathbb E[\omega |Q-1|^s]\le C(D,q)e^{-\lambda_q d(v,w)/8}$.

For the one-site cavity difference $\Delta$, fix the record and
all original tensors. The normalized auxiliary test $u$ is still
Haar under the tilt. Since both states are normalized,
$|u^*\Delta u|\le1$, and the probe formula gives
$|Q-1|^s\ge|u^*\Delta u|$. The Haar second-moment bound of
Proposition~\ref{prop:readout-cavity-bound} converts this to the
mean one-site trace-norm bound with the same rate. Restore the sites
outside $B_r(v)$ and average the fixed-record estimates uniformly
over $h$, using $2^{-|h|}\omega=P_A(h)$.
\end{proof}

\subsection{Binary readout in the initial prefix rows}
\label{sec:readout-strip}
\label{app:readout-strip}

The paired-column transfer from Theorem~\ref{thm:prefixstrip} also
gives a bound at $p=D=2$ for roots in the initial rows. Sites outside
the active prefix carry the identity as in Definition~\ref{def:apl}.

\begin{proposition}[Initial-row locality uniform in the readout]
\label{prop:readoutstrip}
Let $p=D=2$ with independent standard complex Gaussian tensors on the
square torus, and let $0<q\le1/2$. At a site $v_i=(d,c)$ in zero-based
row-major order let $e_i(r;y)$ denote the trace-norm distance between
the normalized cavities of $U_i$ and $U_i\cap B_r(v_i)$, using the
same report pattern and bits $y$ on their common sites. Write
\[
 \begin{gathered}
 a_q=\left(\frac{q}{1-q}\right)^2 a,\qquad a=\mathbb E g(G)>2^{-15},\\
 m(d,r)=\max\left\{0,\left\lfloor\frac{r-d-1}{2}\right\rfloor-2\right\},
 \end{gathered}
\]
with $g$ from~\eqref{eq:striprowgain} and the bound on $a$ from
Lemma~\ref{lem:prefixpalm}. For $0\le d<r<L/4$,
\[
 \mathbb E_A\sup_y e_i(r;y)
 \ \le\ 2\bigl(1-a_q^{\,2(d+1)}\bigr)^{m(d,r)} .
\]
In particular the bound decays exponentially in $r$ in each fixed
row, uniformly in the column, system size, and readout.
\end{proposition}

For each row matrix $G$ of a two-column transfer, inserting the readout
effects gives a squared singular-value ratio of at least
$(q/(1-q))^2 g(G)$ for every report. Multiplying these bounds over the
rows of both arms gives the simultaneous-block bound uniformly in $y$.
The estimate applies to these prefix cavities even if reports are
chosen from a tensor-dependent distribution after the i.i.d.\ tensors
are drawn. A physical Born conditional also contracts the unreported
future sites with traced-site tensors; controlling that completion in
the full two-dimensional bulk requires an additional argument.

\begin{proof}[Proof of Proposition~\ref{prop:readoutstrip}]
For each row of a two-column transfer, the matrix in
\eqref{eq:striprowgain} becomes $WG$, where $W$ applies the square
root of the corresponding readout effect to each of the two physical
output bits and the identity to the other outputs. The eigenvalues
of each effect lie in $[q,1-q]$, including the unreported effect
$I/2$. Thus $q^2 I\preceq W^\dagger W\preceq(1-q)^2 I$ and the
squared singular-value ratio of $WG$ is at least
$(q/(1-q))^2 g(G)$ for every choice of reports.

Use the eligible simultaneous two-column blocks in the proof of
Theorem~\ref{thm:prefixstrip}. They lie inside the common part of
the two completions. They use disjoint Gaussian sites, both between
blocks and between the two arms of each block since $r<L/4$. Their
number is at least $m(d,r)$. For each block $b$, its ratio of lower
to upper Choi bounds is at least
\[
 u_b=\prod_{j=1}^{h_-+h_+}
            \left[\left(\frac{q}{1-q}\right)^2g(G_{b,j})\right],
 \qquad h_\pm\le d+1,
\]
where $h_\pm$ are the two arm heights for that block. The positive
transfer comparison in that proof gives
$e_i(r;y)\le2\prod_b(1-u_b)$ for every completion. The right side
depends on the Gaussian arrays alone. Taking the supremum over
reports first, then using independence and
$\mathbb E u_b=a_q^{h_-+h_+}\ge a_q^{2(d+1)}$, proves the claim.
\end{proof}

\subsection{Local conditionals for a complete noisy Born record}
\label{sec:readout-born-bound}
\label{app:readout-born-bound}

For the binary effects of Sec.~\ref{sec:readout-locality}, let $h$ be
the reports up to a given step of a fixed ordering, and $v$ the next
site. Write $P_A(\cdot\mid h)$ for the
true conditional law on input $A$. Its radius-$R$ approximation
$P_{A,R}(\cdot\mid h)$ uses the measurement effects from $h$ inside
$B_R(v)$, traces the other physical legs in the ball and traces its
exposed virtual bonds separately. Define the one-step error
\[
 \delta_R=\mathbb E_A\sum_h P_A(h)\,
    \operatorname{TV}\big(P_A(\cdot\mid h),P_{A,R}(\cdot\mid h)\big).
\]

\begin{theorem}[True-history locality of binary readout]
\label{thm:readout-born-locality}
Put $\nu_q=(1-q)^2+q^2$ and $\lambda_q=-\log\nu_q$. If $D\ge64$ and
$D^2\lambda_q\ge48$, then, uniformly in the torus, step and ordering,
\[
 \delta_R\le C(D,q)(1-2q)e^{-\lambda_q R/8}.
\]
Each row below also guarantees $\delta_R\le C(1-2q)\vartheta^R$
for every $\vartheta$ strictly between the indicated bound and one.
\[
\begin{array}{c|c|c}
 D\text{ at least}&q\text{ at least}&\text{size bound}\\ \hline
 6&499/1000&.99998\\
 12&23/100&.99972\\
 13&2/25&.99756\\
 16&1/16&.99858
\end{array}
\]
Here $C$ may also depend on $\vartheta$. At $q=1/2$ the conditional
is exactly uniform for all $D$ and $R$.
\end{theorem}

The proof applies the one-root
connected expansion directly to the weighted conditional difference
$P_A(h)|P_A(a\mid h)-P_{A,R}(a\mid h)|$. Because
$E_a-I_2/2=(1-2q)(|a\rangle\langle a|-I_2/2)$, the root contributes an
exact factor $1-2q$. In the four-copy estimate, each nonroot site on a
surviving support contributes a factor of at most $\nu_q^{1/2}$. The
$D\ge6$ row uses a separate eight-copy comparison with fully traced sites.
Uniformly averaging the exterior factor over report strings gives one
pointwise by completeness $E_0+E_1=I_2$.
Exact rational checks for the four finite-$D$ rows are
recorded in Sec.~\ref{app:checks}.

\begin{proof}[Proof of Theorem~\ref{thm:readout-born-locality}]
At a reported site use its mean-identity Gaussian Gram with physical
weights $E_a$ and at an unreported site use $I_2/2$. Let $F_h(U)$ be
the resulting contraction with identity outside $U$. Completeness
$E_0+E_1=I_2$ gives $P_A(h)=2^{-|h|}F_h(V)/F_\emptyset(V)$ and,
with $B=B_R(v)$, the exact identity
\[
 \begin{aligned}
 &P_A(h)|P_A(a\mid h)-P_{A,R}(a\mid h)|\\[-2pt]
 &\quad=2^{-|h|-1}
 \frac{|F_{ha}(V)F_h(B)-F_h(V)F_{ha}(B)|}{F_\emptyset(V)F_h(B)}.
 \end{aligned}
\]
Use the one-root connected expansion of Section~\ref{ext:sec:directbornsix}.
Swapping replicas on the root component cancels each support contained
in $B$. Every surviving connected support $S$ has size $n\ge R+2$.
At the root $E_a-I_2/2=(1-2q)(|a\rangle\langle a|-I_2/2)$, so the
antisymmetric insertion has an exact factor $1-2q$ before taking
absolute values. The remaining root insertion is the antisymmetrized
sharp readout and trace, whose activity costs a fixed constant.

At a nonroot site of $S$ the four-copy activity uses one common
trace-one physical weight $W_x$, either $E_{h_x}$ or $I_2/2$. In the
Wick sum a permutation $\pi$ gives $\prod_c\operatorname{Tr}(W_x^{|c|})$
over its cycles. Indeed the physical row index is constant on each
cycle in the eigenbasis of $W_x$. Centering forces a moved label, so
some cycle has length $k\ge2$. Its trace is at most
$\operatorname{Tr}(W_x^2)\le \nu_q$, and all other traces are at most one.
This includes the one-copy defect outside $B$, which restricts the
allowed permutations further. The square root of the activity's
second moment thus gains $\nu_q^{(n-1)/2}$. The loss of one site in this
exponent costs at most $\sqrt2$.

For clarity, the remaining constants are those of
Corollary~\ref{ext:cor:directbath}. Write
\[
 \begin{gathered}
 K(d)=1+6/d+10/d^2+4/d^3,\\
 A_j=\prod_{i=1}^4(1-i/j)^{-1},\qquad C(d)=(A_d A_{2d})^{1/4}.
 \end{gathered}
\]
With $v$ first in the rooted order, every nonroot spin moves at
least one label in each of the two replica pairs. The resulting
$21$-state row has maximum $K(D)$ by the enumeration in the
proof of Proposition~\ref{ext:prop:obs}. For two predecessor edges,
Cauchy--Schwarz applied to their weights gives $K(D^2)$.
For $i$ previously deleted neighbors, set $d=D^i$. The inverse
fourth moment for a mixed site is at most $A_d$ by conditioning on
the cavity and applying convexity to the weighted Gaussian rows.
The fully traced
denominator costs $A_{2d}$. Taking the activity at moment two and
Cauchy--Schwarz on the two remaining ratios yields the per-site
cost $C(d)$. For the ball denominator begin at a vertex of $S$ outside $B$.
For $L\ge4$, start the fully traced denominator with the three-site path
in the proof of Corollary~\ref{ext:cor:directbath}.
Its fourth inverse moment is finite for $D>5$, and every subsequent
site has a closed leg. These bounds hold for every fixed exterior and
record. For $W=N[S]$ the remaining exterior factor is
$F_h(V\setminus W)/F_\emptyset(V\setminus W)$, whose uniform
average over $h$ equals one pointwise by completeness. Thus the
bound applies after averaging over the true histories in $\delta_R$.

With $b=|\partial S|$, the rooted deletion and spin orders of
Section~\ref{ext:sec:densebath} now give a support bound
$C_0(1-2q)H^{n/L}x^n t^b$, where
\[
 \begin{gathered}
 x=\sqrt{\nu_q K(D^2)}C(D^2),\qquad H=K(D)C(D)^{12},\\
 t=D^{-1/2}K(D)^{1/4}C(D)^{1/2}C(D^2).
 \end{gathered}
\]
Indeed the spin order has at most $b/2+2n/L$ one-predecessor sites,
while the denominator orders have at most $b/2+4+12n/L$ after the seed,
and $|W|\le n+b$. Both $x$ and $t$ decrease with $D$, and $x$
decreases with $q$ on $[0,1/2]$.

For $0<z<1$ with finite $G(z)$ put $\Lambda=x(1+G(z))\max(1,t/z)^2$.
By~\eqref{fd:eq:supporttail}, summing from $n\ge R+2$ gives
$C(1-2q)\vartheta^R$ for $\Lambda<\vartheta<1$. For bounded $L$ the
binary flip bounds the distance of the full and ball conditional vectors
by $1-2q$, and for $R\ge L$ the ball is the whole torus.

For the last three rows use $z=.3695$ and $G(z)<.035118$ from
Section~\ref{fd:sec:sixfull}. For an exact rational comparison set
$c_d=A_dA_{2d}$ and substitute
\[
 \begin{aligned}
 x^8&=\nu_q^4K(D^2)^4c_{D^2}^2,\\
 t^8&=D^{-4}K(D)^2c_D c_{D^2}^2
 \end{aligned}
\]
into $x^8(1.035118)^8\max(1,t^8/z^8)^2$. At the lower corner
of each of these rows the result is below the eighth power of its bound.

For the first row put $\alpha=1-2q$. The eight-copy direct Born
estimate in Section~\ref{ext:sec:directbornsix} has fully traced size
base $.990025$ at $s=1$ for $D\ge6$, including its fully active
two-site seed. Since $2E_a\preceq(1+\alpha)I$, the product of the
physical cycle traces at a site costs at most $(1+\alpha)^8$ relative
to the traced row, hence $(1+\alpha)^2$ after the fourth root.
For the other comparison $2E_a\succeq(1-\alpha)I$. A block insertion
with $k$ readout effects is positive and multilinear in them, so at
fixed exterior it is at least $(1-\alpha)^k$ times the insertion with
those $k$ sites traced. Only the ball denominator changes. Its core
inverse moment has order $8/3$ and exponent $3/8$, and the leaf orders
are $2$ and $1/2$. Each block therefore costs at most
$(1-\alpha)^{-k}$ above its traced bound, including the initial seed.
Since $|W|\le n+b\le3n+2$, the size base is at most
\[
 \Phi(\alpha)=.990025\,(1+\alpha)^2/(1-\alpha)^3.
\]
The prefactor in~\eqref{fd:eq:supporttail} gains $(1-\alpha)^{-2}$.
Since $\Phi$ decreases with $q$, its value
$9939890601/9940119920<.99998$ at $\alpha=1/500$ suffices.
The exact comparisons here and in Proposition~\ref{prop:readout-cavity-bound}
are reproduced by \path{readout_locality_check.py}.

Finally for $d\ge64$, $\log K(d)\le6/d$ by comparison to
$\prod_{i=1}^3(1+i/d)$, and
$\log C(d)\le [10/(d-4)+10/(2d-4)]/4\le4/d$.
Take $z=5/(4\sqrt D)$. Then $t\sqrt D\le
\exp(7/(2D)+4/D^2)<5/4$ and $z\le5/32$. The elementary polygon
bound $G(z)\le2z^4$ of Section~\ref{ext:sec:densebath} yields
$\log\Lambda\le-\lambda_q/2+(7+2(5/4)^4)/D^2\le-\lambda_q/2+12/D^2$.
When $D^2\lambda_q\ge48$, this is at most $-\lambda_q/4$, so
$\vartheta=e^{-\lambda_q/8}$ is admissible.
\end{proof}

\subsection{Readout bounds and fixed-record diagnostics}
\label{app:readout-diagnostics}

\paragraph{Dependence on the record.}
The length $8/\lambda_q$ is a guaranteed upper bound in the stated large-$D$
regime. An individual truncation error can move in the other direction
as $q$ increases. For example, take $D=2$, $L\ge5$, and the first three
sites $z,x,v$ in the first row, with root $v$ and radius one. At $x$
choose the two physical slices on its left and right bonds to be
$|00\rangle$ and $|11\rangle$, with identical unit factors on the
vertical legs. At $z$ choose both slices to put $|0\rangle$ on the
bond towards $x$ and fixed unit factors on the other legs. Record zero
at $z,x$. The full prefix pins the active leg at $v$ to $|0\rangle$.
Tracing the bond towards $z$ gives the truncated state
$\operatorname{diag}(1-q,q)$ there. The spectator legs agree, so the
trace-norm error is $2q$. For any two prescribed $q_1<q_2$ the strict
increase persists on an open neighborhood of these tensors, of positive
Gaussian probability, by continuity. The optimal disorder-averaged
decay length and the existence of a nonzero critical readout noise
in the two-dimensional bulk remain open at $D=2$.

\begin{figure*}[t]
\centering
\begingroup
\definecolor{readInk}{HTML}{223746}
\definecolor{readSlate}{HTML}{455D6B}
\definecolor{readTeal}{HTML}{007874}
\definecolor{readGrid}{HTML}{DCE3E5}
\begin{tikzpicture}[x=1mm,y=1mm,
  read head/.style={anchor=west,inner sep=0pt,text=readInk,
    font=\sffamily\bfseries\fontsize{9.5}{11}\selectfont},
  read sub/.style={anchor=west,inner sep=0pt,text=readSlate,
    font=\sffamily\fontsize{7.6}{9}\selectfont},
  read note/.style={inner sep=1pt,text=readInk,
    font=\sffamily\fontsize{7.2}{8.2}\selectfont}]
\pgfplotsset{
  read axis/.style={scale only axis,anchor=south west,width=66mm,height=38mm,
    xmin=-2,xmax=52,xtick={0,10,20,30,40,50},
    axis lines*=left,axis line style={readSlate!75,line width=.4pt},
    tick align=outside,major tick length=1.6pt,
    tick style={readSlate!80},tick label style={font=\sffamily\fontsize{7.3}{9}\selectfont,text=readInk},
    label style={font=\sffamily\fontsize{7.5}{9}\selectfont,text=readInk},
    ymajorgrids,grid style={readGrid,line width=.35pt},scaled ticks=false}}

\node[read head] at (0,50) {(a)\enspace Cavity decay length bound};
\node[read sub] at (0,44) {$D=64$\enspace Averaged over true readout histories};
\begin{semilogyaxis}[read axis,at={(13mm,0mm)},
  ymin=9,ymax=405,ytick={10,20,40,100,200,400},
  yticklabels={10,20,40,100,200,400},minor y tick num=0,
  ylabel={Lattice spacings}]
\addplot[readTeal,very thick,no marks,domain=1.171984223:50,samples=141]
  {8/(-ln((1-x/100)^2+(x/100)^2))};
\addplot[only marks,mark=*,mark size=1.7pt,readTeal]
  coordinates {(2,200.055) (10,40.312) (25,17.021)};
\node[read note,anchor=west] at (axis cs:3.6,226) {$200$};
\node[read note,anchor=south west] at (axis cs:10.4,43) {$40$};
\node[read note,anchor=south west] at (axis cs:25.4,18) {$17$};
\end{semilogyaxis}

\node[read head] at (88,50) {(b)\enspace Sampling all reported bits};
\node[read sub] at (88,44) {Sufficient noise ranges for polynomial time};
\begin{axis}[read axis,at={(101mm,0mm)},ymin=.45,ymax=5.8,
  ytick={1,2,3,4,5},yticklabels={$64$,$16$,$13$,$12$,$6$},
  ylabel={Bond dimension $D$}]
\foreach \start/\row in {0.58595103/1,6.25/2,8/3,23/4,49.9/5}{
  \edef\drawRange{\noexpand\addplot[readTeal,line width=1.6pt,no marks]
    coordinates {(\start,\row) (50,\row)};
    \noexpand\addplot[only marks,readTeal,mark=*,mark size=1.7pt]
    coordinates {(\start,\row)};}
  \drawRange}
\node[read note,anchor=south west] at (axis cs:.58595103,1.02) {$\approx0.59\%$};
\node[read note,anchor=south west] at (axis cs:6.25,2.02) {$6.25\%$};
\node[read note,anchor=south west] at (axis cs:8,3.02) {$8\%$};
\node[read note,anchor=south west] at (axis cs:23,4.02) {$23\%$};
\node[read note,anchor=east] at (axis cs:48.4,5) {$49.9\%$};
\end{axis}
\node[text=readInk,font=\sffamily\fontsize{8.5}{10}\selectfont]
  at (84,-10) {Bit-flip probability $q$ (\%)};
\end{tikzpicture}
\endgroup
\caption{Cavity locality and classical sampling with independent readout errors.
(a) Upper bound $8/\lambda_q$ on the exponential decay length for true
histories, shown where Theorem~\ref{thm:readout-tilted-cavity} applies at
$D=64$ ($q\ge1.172\%$, rounded). (b) Each bar shows a sufficient interval
of bit-flip probabilities for polynomial-time sampling of all reported bits
at the indicated $D$ (Theorem~\ref{thm:readout-born-locality} and
Corollary~\ref{cor:readout-sampler}). The $D=64$ interval uses
$D^2\lambda_q\ge48$. At $q=50\%$ independent fair bits are exact at every $D$.}
\label{fig:readout-locality}
\end{figure*}
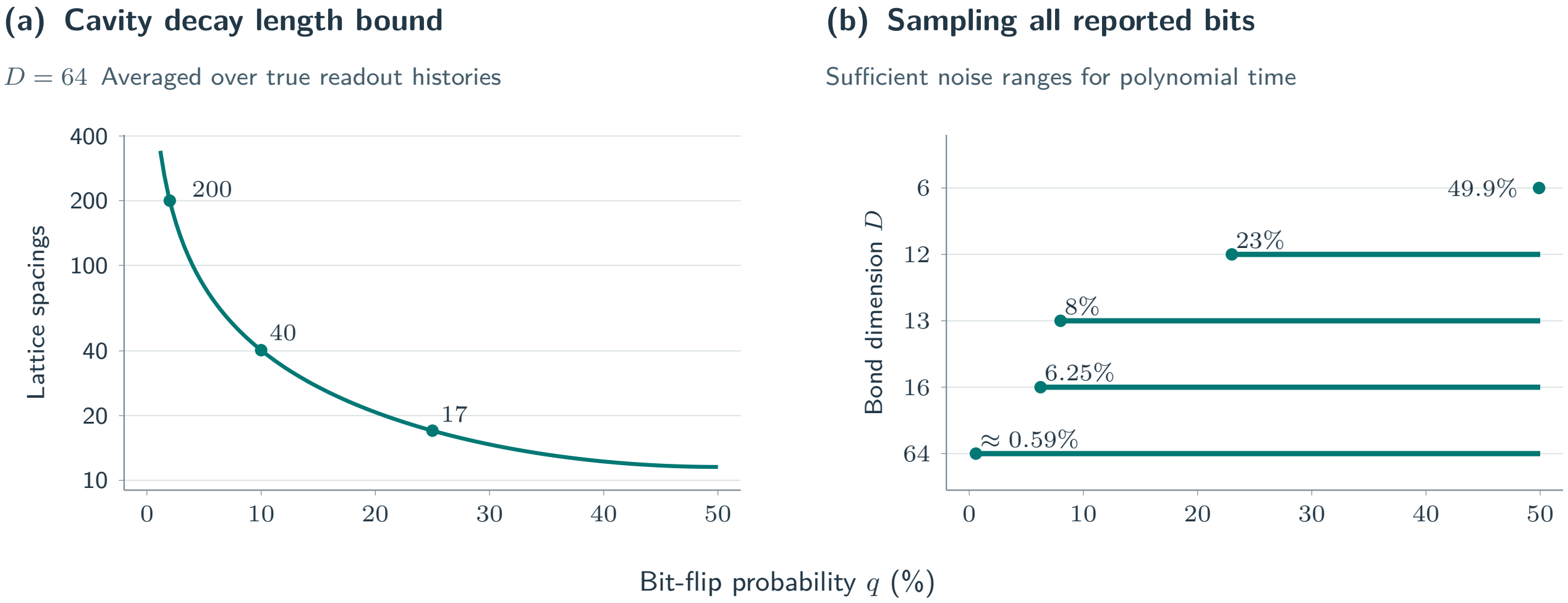

Figure~\ref{fig:readout-locality} shows how the guaranteed decay length
and the sufficient conditions for sampling depend on the bit-flip probability.

\paragraph{Radius dependence at four cylinder widths.}
To distinguish a smaller error at the first shell from faster decay across
successive shells, we compare the same tensor realization at every radius
and readout noise. On a $W\times W$ cylinder with $p=D=2$, periodic along each row with
separately traced top and bottom legs (as in the paired $6\times6$
pilot of Sec.~\ref{app:readoutpilot}), place the root at $(W/2,W/2)$
and let $U$ be its row-major prefix. Prescribe zero at every site of $U$ and
trace each exposed virtual bond separately. For a sample $A$ we compute
the full trace norm
\[
 e_A(q,r)=\left\|\hat\rho_v[U]-\hat\rho_v[U\cap B_r(v)]\right\|_1
\]
by exact contraction, with the effect $E_0(q)$ at every retained site.
Each nonwrapping ball uses the cylinder graph distance and satisfies
$2r+2\le W$. We take independent groups of Gaussian tensors at each
width, with fresh samples for the $6\times6$ group as well.
The two Gaussian physical rows are exchangeable, so any prescribed bit
pattern has the same disorder-averaged error as the all-zero pattern.
Sampling the history from the Born law of each tensor realization
would weight these realizations differently.

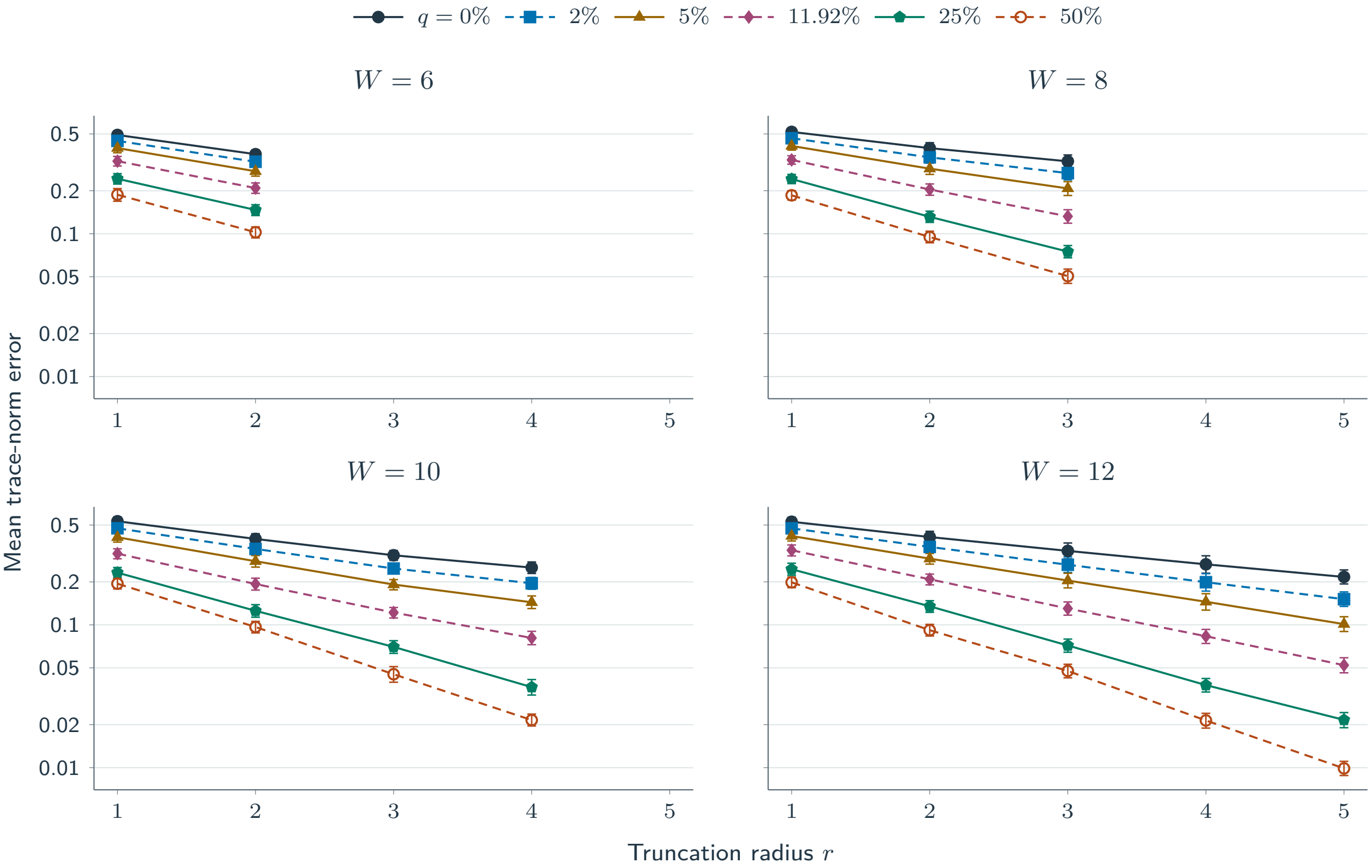
\begin{figure*}[t]
\centering
\begingroup
\pgfplotstableread{
width q_index r mean lower upper
6 0 1 0.4917238020 0.4582741581 0.5255714478
6 0 2 0.3608138347 0.3371104213 0.3860126492
6 1 1 0.4470654248 0.4154260282 0.4793234053
6 1 2 0.3192896804 0.2969180677 0.3432895947
6 2 1 0.3980927320 0.3691893635 0.4281879701
6 2 2 0.2739730514 0.2532152146 0.2958132661
6 3 1 0.3224135252 0.2982657657 0.3479994903
6 3 2 0.2089551536 0.1919774004 0.2268829217
6 4 1 0.2428306285 0.2228217958 0.2634753801
6 4 2 0.1467910405 0.1341395171 0.1596736103
6 5 1 0.1877071249 0.1690326376 0.2070850632
6 5 2 0.1024548373 0.0935203660 0.1118000534
8 0 1 0.5167546778 0.4822575520 0.5518922156
8 0 2 0.3975896022 0.3643141548 0.4342130214
8 0 3 0.3215874313 0.2890881619 0.3562596485
8 1 1 0.4664910919 0.4350722183 0.4981095456
8 1 2 0.3428686979 0.3126646759 0.3755380118
8 1 3 0.2659093647 0.2382955546 0.2955762349
8 2 1 0.4119811528 0.3853866611 0.4392622441
8 2 2 0.2856072629 0.2603191188 0.3133169272
8 2 3 0.2077365109 0.1853861995 0.2316863162
8 3 1 0.3289662301 0.3070460847 0.3516047938
8 3 2 0.2041567537 0.1860741992 0.2232566359
8 3 3 0.1323964238 0.1185651516 0.1473173006
8 4 1 0.2417723914 0.2243630118 0.2603308157
8 4 2 0.1314165689 0.1200996829 0.1439126793
8 4 3 0.0749971763 0.0678956155 0.0827022252
8 5 1 0.1859028928 0.1723282299 0.2003136320
8 5 2 0.0948899857 0.0864593117 0.1042181020
8 5 3 0.0505241129 0.0449317347 0.0566067971
10 0 1 0.5313639935 0.4942884378 0.5694660429
10 0 2 0.3997331029 0.3658947185 0.4347310681
10 0 3 0.3070522732 0.2828796061 0.3318024273
10 0 4 0.2517302955 0.2290079771 0.2756757614
10 1 1 0.4743824767 0.4403082575 0.5092290911
10 1 2 0.3403036037 0.3102976531 0.3717338142
10 1 3 0.2480223374 0.2279021023 0.2684188195
10 1 4 0.1955834003 0.1776212663 0.2149909029
10 2 1 0.4105124548 0.3797699292 0.4416287950
10 2 2 0.2789295800 0.2537474839 0.3057270612
10 2 3 0.1915997132 0.1758867219 0.2074230816
10 2 4 0.1439141304 0.1300643580 0.1593939561
10 3 1 0.3153677928 0.2902809259 0.3408825015
10 3 2 0.1932005546 0.1752120469 0.2121286830
10 3 3 0.1219589076 0.1116946997 0.1322700480
10 3 4 0.0809409686 0.0726689352 0.0900990901
10 4 1 0.2320836038 0.2127998143 0.2521218906
10 4 2 0.1254265339 0.1131233927 0.1384208364
10 4 3 0.0701094829 0.0631507286 0.0774748230
10 4 4 0.0366467622 0.0322599817 0.0414010389
10 5 1 0.1943681606 0.1783452566 0.2107804432
10 5 2 0.0965912614 0.0878437441 0.1057609119
10 5 3 0.0451090714 0.0396624089 0.0510146041
10 5 4 0.0215392737 0.0195885854 0.0237141355
12 0 1 0.5272016784 0.4887883312 0.5663275393
12 0 2 0.4120394254 0.3732195025 0.4519264487
12 0 3 0.3295954777 0.2894356381 0.3744205202
12 0 4 0.2654414221 0.2300257454 0.3044339136
12 0 5 0.2165503673 0.1934306228 0.2424546949
12 1 1 0.4741163619 0.4388670879 0.5096653645
12 1 2 0.3514337953 0.3200292615 0.3835352505
12 1 3 0.2635897977 0.2325481303 0.2987730972
12 1 4 0.1989593481 0.1723186765 0.2283464911
12 1 5 0.1512881287 0.1346209175 0.1701110115
12 2 1 0.4189197989 0.3865492761 0.4514369952
12 2 2 0.2908824110 0.2662677168 0.3161091988
12 2 3 0.2042192590 0.1814253249 0.2296556746
12 2 4 0.1451326766 0.1268153091 0.1652270165
12 2 5 0.1012205286 0.0898602266 0.1140084941
12 3 1 0.3330428637 0.3039796512 0.3626072906
12 3 2 0.2084976018 0.1906886727 0.2267116103
12 3 3 0.1301825928 0.1169534242 0.1446956388
12 3 4 0.0832419640 0.0741170701 0.0929084940
12 3 5 0.0522077305 0.0461729997 0.0588426495
12 4 1 0.2452921555 0.2222002352 0.2702127398
12 4 2 0.1348713226 0.1223462911 0.1476361110
12 4 3 0.0717109040 0.0643158825 0.0795339729
12 4 4 0.0378641187 0.0338658155 0.0420967463
12 4 5 0.0216096608 0.0190457138 0.0243078008
12 5 1 0.1985553153 0.1821340275 0.2158831698
12 5 2 0.0917792979 0.0835872370 0.1007819447
12 5 3 0.0475498450 0.0425832814 0.0529722491
12 5 4 0.0214131847 0.0189300680 0.0240177649
12 5 5 0.0098900185 0.0088133830 0.0110782005
}\readoutradiusdata
\begin{tikzpicture}
\definecolor{radiusInk}{HTML}{223746}
\definecolor{radiusGrid}{HTML}{DCE3E5}
\definecolor{radiusBlue}{HTML}{0072B2}
\definecolor{radiusOchre}{HTML}{986500}
\definecolor{radiusMagenta}{HTML}{A24677}
\definecolor{radiusGreen}{HTML}{007F64}
\definecolor{radiusOrange}{HTML}{B44917}
\pgfplotsset{
  radius series 0/.style={radiusInk,mark=*},
  radius series 1/.style={radiusBlue,mark=square*,densely dashed},
  radius series 2/.style={radiusOchre,mark=triangle*},
  radius series 3/.style={radiusMagenta,mark=diamond*,densely dashed},
  radius series 4/.style={radiusGreen,mark=pentagon*},
  radius series 5/.style={radiusOrange,mark=o,densely dashed},
  radius traces/.style={line width=.7pt,mark size=1.8pt,
    mark options={solid},filter discard warning=false,unbounded coords=discard,
    error bars/y dir=both,error bars/y explicit,
    error bars/error bar style={solid,line width=.5pt},
    error bars/error mark options={rotate=90,mark size=1.5pt,line width=.5pt}}}

\newcommand{\radiuscurve}[2]{%
  \addplot[radius traces,radius series #2]
    table[x expr={(\thisrow{width}==#1 && \thisrow{q_index}==#2)
                     ? \thisrow{r} : nan},y=mean,
          y error minus expr=\thisrow{mean}-\thisrow{lower},
          y error plus expr=\thisrow{upper}-\thisrow{mean}]{\readoutradiusdata};}
\newcommand{\radiustraces}[1]{%
  \radiuscurve{#1}{0}\radiuscurve{#1}{1}\radiuscurve{#1}{2}%
  \radiuscurve{#1}{3}\radiuscurve{#1}{4}\radiuscurve{#1}{5}}
\begin{groupplot}[
  group style={columns=2,rows=2,horizontal sep=9mm,
    vertical sep=13mm,y descriptions at=edge left,x descriptions at=all},
  width=72mm,height=34mm,scale only axis,ymode=log,
  xmin=.83,xmax=5.17,xtick={1,2,3,4,5},ymin=.007,ymax=.67,
  ytick={.01,.02,.05,.1,.2,.5},
  yticklabels={0.01,0.02,0.05,0.1,0.2,0.5},minor y tick num=0,
  axis lines*=left,axis line style={radiusInk!75,line width=.4pt},
  tick align=outside,major tick length=1.6pt,tick style={radiusInk!75},
  ticklabel style={font=\sffamily\fontsize{7.4}{9}\selectfont,text=radiusInk},
  label style={font=\sffamily\fontsize{8.2}{10}\selectfont,text=radiusInk},
  title style={font=\sffamily\bfseries\fontsize{9.2}{11}\selectfont,text=radiusInk},
  ymajorgrids,grid style={radiusGrid,line width=.35pt}]
  \nextgroupplot[title={$W=6$}]
  \radiustraces{6}
  \nextgroupplot[title={$W=8$},
    legend columns=6,legend style={at={(-.063,1.29)},anchor=south,
      draw=none,fill=none,inner sep=0pt,column sep=2.5pt,
      font=\sffamily\fontsize{7.5}{9}\selectfont,text=radiusInk},
    legend entries={$q=0\%$,$2\%$,$5\%$,$11.92\%$,$25\%$,$50\%$}]
  \radiustraces{8}
  \nextgroupplot[title={$W=10$}]
  \radiustraces{10}
  \nextgroupplot[title={$W=12$}]
  \radiustraces{12}
\end{groupplot}
\tikzset{radius label/.style={font=\sffamily\fontsize{8.2}{10}\selectfont,text=radiusInk}}
\path (group c1r2.south west) -- (group c2r2.south east)
  node[midway,yshift=-7.5mm,radius label]{Truncation radius $r$};
\path (group c1r1.north west) -- (group c1r2.south west)
  node[midway,xshift=-9.8mm,rotate=90,radius label]{Mean trace-norm error};
\end{tikzpicture}
\endgroup
\caption{Mean cavity error versus truncation radius for a prescribed
readout prefix at $D=2$. The panels give the cylinder widths $W$.
Points are sample means from $64$ independent tensor realizations
at each of $W=6,8,10,12$. The six curves show the
single-bit flip probabilities in the legend, with $11.92\%$ denoting
$1/(1+e^2)$ rounded. Error bars are pointwise $95\%$ percentile
intervals from $10\,000$ bootstrap resamples of complete tensor
realizations, paired across all $q$ and $r$ within each width.
All panels use the same logarithmic vertical scale. Lines join measured
radii.}
\label{fig:readout-radius}
\end{figure*}

Figure~\ref{fig:readout-radius} shows that the mean error falls as shells
are added. To compare slopes while allowing the errors at $r=1$ to
differ, write $\bar e_W$ for the sample mean and define the measured
per-step multiplier over $r=1,\ldots,R$, with $R=W/2-1$, as
\[
 m_W(q)=\left[\bar e_W(q,R)/\bar e_W(q,1)\right]^{1/(R-1)}.
\]
At each width this multiplier decreases across the six sampled $q$ values.
On the $12\times12$ cylinder the mean error falls from $.527$ to $.217$
at $q=0$ and from $.199$ to $.00989$ at $q=1/2$. The corresponding
multipliers are $.801$ and $.472$, with paired difference $.328$
($95\%$ bootstrap interval $[.298,.358]$). The same ordering holds on
the common window from $r=1$ to $r=2$ at all four widths.
These finite-radius ratios quantify the observed steepening. The
asymptotic bulk decay length at $D=2$ remains undetermined.

\section{Bit complexity}
\label{app:bits}

This section presents bit-model versions of two algorithms from
Section~\ref{sec:strongbath}: the fixed-$D$ algorithm for the $p=2$ norm
on the square torus, and the fixed-bias norm algorithm. We begin with
the general tools.

\subsection{Tools}
\label{sec:finitebit}

\begin{lemma}[Global lower tail at polynomial precision]
\label{lem:bitnormfloor}
For the continuous ensemble at $p=2$, with
$F=Z/(2^ND^{2N})$,
\begin{equation}
 \E F^{-1}\le2^N,\qquad
 \Prob(F<f)\le2^N f\quad(f>0).
 \label{eq:bitnormfloor}
\end{equation}
\end{lemma}
\begin{proof}
Insert the sites in a fixed order, starting with every double tensor
equal to its mean $2I$, and write the successive normalized norms as
$F_i$, with $F_0=1$. Conditional on earlier tensors, the ratio
$F_i/F_{i-1}$ equals $Q=\frac12\sum_{a=1}^2 g_a^\dagger\rho g_a$ for a
density matrix $\rho$ independent of the fresh Gaussian vectors $g_a$:
the environment Gram matrix is positive, and replacing the current
tensor by $2I$ divides out twice its trace. Diagonalizing $\rho$ gives
$Q=\sum_j\lambda_jX_j/2$, where the $X_j$ are i.i.d.\ Gamma$(2,1)$.
Convexity yields
$\E(Q^{-1}\mid\text{earlier sites})\le\sum_j\lambda_j\E(2/X_j)=2$.
Successive conditioning proves the first inequality, and Markov's
inequality gives the second.
\end{proof}

\begin{lemma}[Perturbation of the support algorithm and the absolute sum]
\label{lem:bitperturbation}
Suppose two arrays $A,\widetilde A$ have entry magnitudes at most
$U\ge1$ and entrywise distance at most $\Delta$.
Let $P_{\mathcal T}=\sum_{S\in\mathcal T}Y_S$ for any fixed collection
$\mathcal T$ of supports, and let $\Sigma_{\mathbb R}=Z_{\rm abs}^{\mathbb R}/(2^ND^{2N})$.
With
\begin{equation}
 \Lambda=4NU(4U^2D^2)^N,
 \label{eq:bitlipschitz}
\end{equation}
each of $F$, $P_{\mathcal T}$, and $\Sigma_{\mathbb R}$ changes by at most
$\Lambda\Delta$.
\end{lemma}
\begin{proof}
Write $Y_S=\Contr[E_v-2I\ (v\in S);\ 2I\ (v\notin S)]/(2^ND^{2N})$.
Every entry of $E_v$, $E_v-2I$, or $2I$ has magnitude at most $4U^2$
and changes by at most $4U\Delta$ (with $2I$ unchanged).
By a telescoping expansion, any product of $N$ local entries changes
by at most $4NU\Delta(4U^2)^{N-1}$. Summing over the $D^{4N}$ double
virtual assignments and dividing by $2^ND^{2N}$ bounds the perturbation
of a single support $Y_S$; summing over at most $2^N$ supports stays
within~\eqref{eq:bitlipschitz}. The same product expansion bounds $F$,
and $\big||\operatorname{Re}w|-|\operatorname{Re}\widetilde w|\big|
\le|w-\widetilde w|$ gives the bound for $\Sigma_{\mathbb R}$.
No Gaussian moment formula is used for the quantized entries.
\end{proof}

\paragraph{Preparing a quantized law with finitely many random bits.}
Consider a quantized ensemble obtained by rounding each of the
$2n_{\rm in}$ real coordinates of $n_{\rm in}$ complex entries into
finitely many bins on $[-R,R]$ at precision $2^{-b}$.
Independently of the deterministic contraction algorithm, this law can
be sampled to any prescribed total variation error $\xi>0$ in bounded
polynomial time. Each real coordinate has $K=2R\cdot2^b+1$ ordered bins,
with internal cumulative thresholds
\[
 \mathcal F(x)=\frac12+\frac1{\sqrt\pi}\int_0^x e^{-t^2}\,dt,
 \qquad |x|\le R .
\]
With per-coordinate budget $\nu=\xi/(2n_{\rm in})$, choose
$J_{\rm bit}=\lceil\log_2(16K/\nu)\rceil$, draw $J_{\rm bit}$ uniform
bits, and locate the bin by binary search, evaluating each threshold to
absolute error $2^{-J_{\rm bit}}$.
Couple this dyadic uniform variable to a continuous uniform variable.
Every comparison succeeds whenever the continuous variable lies farther
than $2^{1-J_{\rm bit}}$ from all $K-1$ thresholds. A union bound over
all $K-1$ thresholds---not merely those queried adaptively---bounds the
failure probability by $4K2^{-J_{\rm bit}}\le\nu/4$.

The thresholds can be evaluated in rational arithmetic. Integrating the
Taylor series of $e^{-t^2}$ up to degree $2(n-1)$ leaves an integral
remainder of at most $R^{2n+1}/[n!(2n+1)]$, for which
$n\ge6R^2+J_{\rm bit}+\lceil\log_2(R+1)\rceil+10$ suffices. For the
prefactor, evaluate $\pi$ to absolute error $2^{-J_{\rm bit}-4}$ via
Machin's formula $\pi=16\arctan(1/5)-4\arctan(1/239)$, whose alternating
series have explicit geometric remainders, and then compute $1/\sqrt\pi$
by rational bisection on $[1/2,1]$. Since $x\mapsto x^{-1/2}$ is
$1$-Lipschitz on $[3,4]$, the error transfers without loss. All term
counts, search depths, and intermediate bit lengths are polynomial in
$b,R,\log(n_{\rm in}/\xi)$. Together, the independent coordinate
samplers achieve total variation error at most $\xi$, so the probability
of any event depending only on the prepared input changes by at most
$\xi$.

\paragraph{Rounding a product of local norm ratios.}
Fix a site order $v_1,\ldots,v_N$, let $U_i=\{v_1,\ldots,v_{i-1}\}$,
and put $W_{i,\ell}=U_i\cap B_\ell(v_i)$. The full set $V$ and the
pairs $W_{i,\ell},W_{i,\ell}\cup\{v_i\}$ for $0\le\ell\le L$ form a
family $\mathcal S$ of at most $4N^2$ sets. Suppose
$\E F(W)^{-1}\le M$ for each of them. With $f_*=\eta/(64N^2M)$,
Markov's inequality and a union bound give
$\Pr\{\min_{W\in\mathcal S}F(W)<f_*\}\le\eta/16$.
Suppose also that except with probability $\eta/16$ there is no
saturation and $|\widetilde F(W)-F(W)|\le\Lambda 2^{-b}$ for all $W$.
If $\Lambda 2^{-b}\le f_*\theta$, then on the intersection
\begin{equation}
 |\widetilde F(W)/F(W)-1|\le\theta,\qquad
 |\log\widetilde F(W)-\log F(W)|\le2\theta,\qquad
 \theta=2^{-N}/(256N).
 \label{bias:eq:bitlocalpert}
\end{equation}

For $\epsilon<2^{-N}$ contract the rounded torus exactly. Otherwise
search for the first radius whose bound on the continuous mean absolute
log error is at most $\epsilon\eta/16$, switching to exact contraction
if the search reaches $L/4$. In the local branch return
\[
 \prod_{i=1}^N
 \frac{\widetilde F(W_{i,\ell}\cup\{v_i\})}{\widetilde F(W_{i,\ell})}
\]
times the known normalization of the norm. Return zero if a denominator
vanishes. On the event above all denominators are positive. Markov's
inequality bounds the continuous product's absolute log error by
$\epsilon/4$ except with probability $\eta/4$. Rounding shifts its log
by at most $4N\theta$ and the target log by at most $2\theta$.
Thus either target has log error at most $\epsilon/4+(4N+2)\theta
\le\epsilon/2$, giving relative error at most $e^{\epsilon/2}-1\le\epsilon$.
Exact contraction gives zero rounded-target error and continuous-target
relative error at most $\theta$ by~\eqref{bias:eq:bitlocalpert} at $V$.
The failure probability is at most $3\eta/8$ under the rounding coupling,
and at most $7\eta/16$ for the rounded target if the input law is
prepared to total variation error $\eta/16$.

Both radius tests below use integer powers of a fixed rational $0<\rho<1$
and give $\ell=O(\log(N/(\epsilon\eta)))$ by geometric decay.
Integer comparisons suffice for the radius and precision budgets.
A ball contraction of width $O(\ell+1)$ costs $\operatorname{poly}(N)D^{O(\ell+1)}$. A
full contraction costs $\operatorname{poly}(N)D^{O(L)}$, polynomial in
the same parameters at fixed $D$ when $L\le4\ell$ or $\epsilon<2^{-N}$.
In each contraction the intermediate products combine disjoint site sets.
A fixed common denominator per site, at most $2^{2b+1}$, and a sum of
at most $D^{4N}$ terms of magnitude $(O(R^2))^N$ give operand lengths
$O(N[b+\log R+\log D+1])$, including the fixed normalization.
The numerator and denominator of the product of $N$ ratios have
$O(N^2[b+\log R+\log D+1])$ bits even without cancellation. Thus all contractions and products
can be evaluated in exact rational arithmetic in polynomial bit time.

\subsection{Finite-bit version of the zero-mean fixed-\texorpdfstring{$D$}{D} algorithm}
\label{fd:sec:finitebit}

The fixed-$D$ torus algorithm applies to a prescribed quantized Gaussian
ensemble for every $D\ge3$, with the identity as its inactive background.
The input law is independent of the requested accuracy.
The bounds in Sections~\ref{fd:sec:toruscontours}, \ref{fd:sec:sixfull},
\ref{fd:sec:fivefull} and~\ref{fd:sec:lowcorner} supply a common rational decay rate and prefactor throughout this range. For $D\ge27$, the
site-percolation criterion gives a second certificate for the same constants.

\begin{lemma}[Rational site-percolation certificate]
\label{fd:lem:bitdecay}
On the $L\times L$ torus with $L\ge3$ and $p=2$, for every integer
$D\ge27$, every retained set $U$, and all distinct $v,w\notin U$, the
continuous zero-mean ensemble satisfies
\[
 \E|\log Q_U(v,w)|\le C_*\rho_*^{d(v,w)},\qquad
 C_*=20000000,\quad \rho_*=\frac{99991}{100000}.
\]
\end{lemma}
\begin{proof}
Take $s=999/1000$, $p'=2000/1001$, $q=4s/(2-s)$, and put
\[
 B_D=\frac{(2D)^4}{(2D-1)(2D-2)(2D-3)(2D-4)}.
\]
Since $q<4$, Lyapunov's inequality gives $C_{q,D}\le B_D^{q/4}$, and
hence $C_{q,D}^{1/p'}\le B_D^{s/2}$. The unconditioned weights
in~\eqref{fd:eq:unconditioned-regular} therefore satisfy
\[
 \tilde x_s\le
 \left[\frac{(K_DB_D)^{2/3}K_{D^2}B_{D^2}}2\right]^{s/2},
 \qquad
 \tilde\theta\le
 \left[\frac{K_D^{1/6}B_D^{7/6}B_{D^2}}D\right]^{s/2}.
\]
All factors decrease with $D\ge27$. At $D=27$, the rational choices
$\bar x=3909/5000$ and $\bar\theta=2179/10000$ are certified by
\begin{align*}
 \bar x^{6000}
 &>\left[(K_{27}B_{27})^2(K_{729}B_{729})^3/8\right]^{999},\\
 \bar\theta^{12000}
 &>\left[K_{27}B_{27}^{7}B_{729}^{6}/27^6\right]^{999}.
\end{align*}
Choose $x'=15639/20000$. Then
$\bar x<x'\le1-\bar\theta$ and
$\bar x/x'=5212/5213<\rho_*^2$.
These comparisons use integers only.

For the prefactor in~\eqref{fd:eq:fmdecay}, including the multiplier
from~\eqref{fd:eq:unconditioned-regular}, note that $sp'=1998/1001$ and
\[
 \Gamma(4/1001)
 \le\int_0^1t^{4/1001-1}\,dt+\int_1^\infty e^{-t}\,dt
 <1001/4+1.
\]
Thus $C_{sp'}<1005$. In addition, $B_{27}<2$,
$\tilde x_s\ge2^{-s/2}$, and $C_{q,D}^{4/(3p')}<3$, so the
fractional-moment prefactor is at most $A_*=6\cdot1005^2$.
Taking $r=2$ in the log conversion and using
$\E\log^2 Q\le6.4<3^2$ from Lemma~\ref{fd:lem:logmoments} gives a log-cross-ratio prefactor
of at most $2A_*+3\sqrt{2A_*}<C_*$, and the decay rate is at most
$\sqrt{\bar x/x'}<\rho_*$. All rational comparisons are verified in
\path{fixed_d_finite_bit.py}.
\end{proof}

\begin{theorem}[Fixed bond dimension in the bit model]
\label{fd:thm:finitebit}
Fix an integer $D\ge3$. Let $L\ge4$, $N=L^2$, $p=2$, and let
$0<\eta\le1/2$ be rational. Define
\begin{align}
 n_{\rm in}&=2ND^4,&
 R&=\left\lceil\log_2(16n_{\rm in}/\eta)\right\rceil,& U&=2R,\nonumber\\
 f_*&=\frac{\eta}{64N^2\,2^N},&
 \Lambda&=4NU(4U^2D^2)^N,&
 b&=N+\left\lceil\log_2\frac{256N\Lambda}{f_*}\right\rceil.
 \label{fd:eq:bitbudget}
\end{align}
Round each real and imaginary coordinate of the original i.i.d.\
$\CN(0,1)$ tensors to the nearest multiple of $2^{-b}$, saturating to
$[-R,R]$ with a fixed tie convention, and denote the resulting input
by $\widetilde A$. Its law depends on $N,D,\eta$, not on $\epsilon$.
For every rational $0<\epsilon\le1/2$, a deterministic algorithm
outputs a nonnegative rational $\widehat Z$ that, on a common event of
probability at least $1-\eta$, satisfies both
\[
 |\widehat Z-Z(\widetilde A)|\le\epsilon Z(\widetilde A),
 \qquad
 |\widehat Z-Z(A)|\le\max\{\epsilon,2^{-N}\}Z(A).
\]
Its bit cost is polynomial in $N,\epsilon^{-1},\eta^{-1}$, and the
bit lengths of the rational parameters, with a degree depending on
the fixed $D$. With $\rho_*=99991/100000$, the radius chosen below is
about $1.1\times10^4\log(N/(\epsilon\eta))+4.9\times10^5$, so the
polynomial degree is of order $10^4\log D$ times the strip-contraction
constant, and the additive term contributes a constant factor
$D^{O(5\times10^5)}$. The radius falls below $L/4$ only for
$L\gtrsim3.3\times10^6$ ($N\gtrsim10^{13}$); for smaller lattices the
algorithm defaults to exact contraction. The precision is
\[
 b=O\!\left(N[1+\log D+\log\log(ND/\eta)]
                    +\log(N/\eta)\right)
\]
bits per real component, plus $O(\log R)$ integer bits.
The rounded law can be prepared to total variation error $\eta/16$
with finitely many random bits in bounded polynomial time, retaining
the $1-\eta$ guarantee for the rounded target.
\end{theorem}
\begin{proof}
Restricting the insertion proof of Lemma~\ref{lem:bitnormfloor} to a
deterministic $W$ gives $\E F(W)^{-1}\le2^{|W|}\le2^N$.
The entry bound $\max_j|A_j|\le R$ holds except with probability
$n_{\rm in}e^{-R^2}\le n_{\rm in}2^{-R}\le\eta/16$. Under this bound,
rounding changes each complex entry by at most
$2^{-b}$ and both arrays have magnitudes at most $U$. Since
$F(W)=\sum_{S\subseteq W}Y_S$, Lemma~\ref{lem:bitperturbation} applies
to every $W$ with the $\Lambda$ of~\eqref{fd:eq:bitbudget}.
This gives~\eqref{bias:eq:bitlocalpert} with $M=2^N$.

Use the local product of Section~\ref{sec:finitebit} with normalization
$2^ND^{2N}$ and radius test
\begin{equation}
 4C_*N\rho_*^{\ell+1}
 \left(\frac{\ell+1}{1-\rho_*}
                  +\frac{\rho_*}{(1-\rho_*)^2}\right)
 \le\epsilon\eta/16.
 \label{fd:eq:bitradius}
\end{equation}
The left side is $4C_*N\sum_{d>\ell}d\rho_*^d$. It bounds the
continuous mean absolute log error by Proposition~\ref{fd:prop:reduction},
using~\eqref{fd:eq:contouruniform} for $D\ge6$,
Section~\ref{fd:sec:fivefull} for $D=5$ and Theorem~\ref{fd:thm:lowcorner}
for $D=3,4$ since $49/50<\rho_*^2$ and $200<C_*$.
Each active double tensor $E_v/2$ has denominator dividing $2^{2b+1}$,
and the inactive tensors are identities. The rounding and cost bounds of
Section~\ref{sec:finitebit} now apply. Its finite inverse-CDF construction
on the $2n_{\rm in}$ real coordinates prepares the input to total
variation error $\eta/16$.
\end{proof}

The rational certificates, all-radius stability budget, radius search,
and independent tiny-network amplitude contractions with the identity
background are verified in \path{test_fixed_d_finite_bit.py}. The
explicit decay constants above are far weaker than the $D$-dependent
constants of Section~\ref{sec:fixedD}; they serve to establish a
bit-model algorithm rather than practical contraction.

\subsection{Bit complexity of the logarithmic-dimension cluster algorithm}
\label{ld:sec:clusterbits}

\begin{theorem}
\label{ld:thm:clusterbits}
Under the hypotheses of Theorem~\ref{ld:thm:polylog}, fix a clipping
failure allowance $0<\xi<1$. Round the real and imaginary parts of
each Gaussian entry to a nearest multiple of $2^{-b}$ in $[-R,R]$, where
\begin{gather*}
 R=2+\lceil\log_2(4ND^4/\xi)\rceil,\qquad
 H=16D^4(R+1)^2,\\
 b_0=\lceil\log_2(10^5 N)\rceil+
      N\lceil\log_2(32DH)\rceil .
\end{gather*}
For $b\ge b_0$, one event of probability at least $1-\eta-\xi$
suffices for $|\widehat Z-Z_{\rm rounded}|\le\epsilon Z_{\rm rounded}$ at every
$0<\epsilon\le1$. For a fixed $\epsilon$, taking
$b\ge b_0+\lceil\log_2(8/(\epsilon\xi))\rceil$ gives an approximation
to the underlying continuous norm under the rounding coupling with
probability at least $1-\eta-2\xi$.

Let $P$ denote a fixed polynomial in $N,b,\log D,\log(R+1)$ and the
binary encoding length of $\epsilon$. Given the rounded entries, the
deterministic bit-operation bound is $P(N/\epsilon)^{O(1)}$ when
$\epsilon\ge Ne^{-N/100}$, and $P D^{O(\sqrt N)}$ otherwise.
The common output scale $2^ND^{2N}$ is included explicitly. Preparing
all $2ND^4$ quantized entries is a separate operation; the finite
random-bit preparation in Section~\ref{app:bits} applies with any
additional total-variation allowance.
\end{theorem}

\begin{proof}
Write $F=Z/(2^ND^{2N})$. With probability at least $1-\xi$ every
original coordinate lies in $[-R,R]$, by the complex Gaussian modulus
tail and the choice of $R$. On this event a rounded complex entry
differs by at most $2\,2^{-b}$. Each entry of a local normalized Gram
matrix or its centered version has absolute value at most
$16(R+1)^2$, and its change is at most $16(R+1)^2 2^{-b}$ by
expanding the product of the two complex coordinates. In the
double-layer contraction there are at most $D^{4N}$ summation terms
after the physical rows have been contracted. Telescoping the $N$
local factors, for every polymer activity and also for the full $F$,
bounds the absolute perturbation by
\[
 \Delta=NH^N2^{-b}\le 10^{-5}(32D)^{-N}.
\]
Here identity tensors are unchanged and the normalizing factor
$D^{-2N}$ only decreases the estimate.

For $N\ge648$ intersect this event with $\mathcal G$ of
Theorem~\ref{ld:thm:polylog}. The proof of Proposition~\ref{ld:prop:kp}
bounds the sum per vertex in the Koteck\'y--Preiss test by
$.00445+10^{-48}$. Since there are at most $2^N$ supports and
$|\partial C|\le4N$, its increase is at most
$\Delta 2^N e^{N/20}D^{N/16}<10^{-5}$. The rounded activities
therefore satisfy the same test with threshold $.005$. The
cluster truncation proof applies to them at every accuracy. When
$N<648$, exact contraction computes the rounded norm.

We give details of a rational implementation. An exact contraction
through a width-$O(\sqrt N)$ separator is always available. At large
$N$ also attempt the cluster algorithm. Put $M=\log(N/(5\epsilon))$
and compute a rational $m$ with $M\le m\le M+1/8$. Attempt this
branch only if $m\le N/100$. Retain all clusters of total size at most
$\lceil40m\rceil$. In the individual polymer cutoff use a rational
lower bound on $\log D$ with error at most $1/(4N)$, dropping a
polymer only if its surrogate $\mathsf d(C)\ge m$. Every discarded
term consequently has true $\mathsf d(X)\ge M$, so the tail in
$\log F$ is at most $\epsilon/8$. Every retained polymer satisfies
$|C|<40m<N/2$ and $|\partial C|\log D<64m+N(1/N)$, using
$|\partial C|\le4N$. The full torus is excluded. If the lower
bound on $\log D$ is at least $16m$, no polymer is retained and
there is no tensor access. Otherwise $D^8\le\exp(O(m))$.
The separator and enumeration bounds in Theorem~\ref{ld:thm:polylog}
remain $N\exp(O(m))$. To obtain both running-time bounds at a
precision near the branch boundary, one may interleave the exact and
the eligible cluster algorithm and return the first result. For
$\epsilon\ge Ne^{-N/100}$ the cluster branch is eligible because
$M\le N/100-\log5$. Rational logarithm intervals of the indicated
width follow by binary range reduction and the $\operatorname{arctanh}$
series on $[1,2]$.

To bound operand lengths, set
$T=(2^{2b+1}D^2)^N$. Every activity belongs to $T^{-1}\mathbb Z$.
Indeed each local entry of $A^*A/2-I$ is a Gaussian integer divided
by $2^{2b+1}$, and the full contraction is divided by $D^{2N}$.
Hermiticity makes its output real. Contractions may accumulate
integer partial sums before dividing by these known scales. Each
intermediate partial contraction is a sum of at most $D^{4N}$ terms
of degree at most $2N$ in raw entries, with the Gram-entry bound above;
its bit length is polynomial in $N,b,\log(R+1),\log D$. This also
bounds separator contractions by first summing the identity indices or
retaining their powers of $D$.

For a multiset of $j$ polymers with multiplicities $m_C$, the
coefficient is the signed sum of connected spanning subgraphs of its
labeled incompatibility graph, divided by $\prod_C m_C!$.
This numerator has at most $1+\binom j2$ magnitude bits.
For completeness, on an induced vertex set $A$ put
$z(A)=\mathbf 1[\,A\text{ spans no edges}\,]$ and $z(\varnothing)=1$.
This is the total signed subgraph sum. If $a\in A$, the connected
sum is
\[
 z_c(A)=z(A)-\sum_{a\in B\subsetneq A}z_c(B)z(A\setminus B),
\]
by partitioning according to the component of $a$. Subset dynamic
programming thus uses $O(3^j\operatorname{poly}(j))$ operations on
polynomial-length integers. With $k=\lceil40m\rceil$ all cluster
terms share denominator $T^k k!$. The sum has polynomial bit length,
since each activity uses polynomially many bits, $k\le N$ and there
are $N e^{O(k)}$ terms. This bounds intermediate cancellation as
well as the final value.

Clip the real truncated sum to $[-N,N]$ before exponentiating.
The Koteck\'y--Preiss estimate bounds its absolute value by $N/40$
on the rounded good event, so clipping leaves it unchanged there.
Off that event clipping ensures the same deterministic time and
output-length bounds. Evaluate the exponential to relative error
$\epsilon/8$ by Taylor series after range reduction, and return the
result times the exact integer $2^ND^{2N}$. The rounded-target
relative error is at most $(1+\epsilon/8)e^{\epsilon/8}-1<\epsilon/2$.

For the continuous-target claim, in a successive removal of all sites
the conditional inverse first moment of each insertion is at most
$2$ by the two-row pure-cavity bound~\eqref{fd:eq:inverse}. Hence
$\E F^{-1}\le2^N$ and, except with probability $\xi$,
$F\ge\xi 2^{-N}$. With the stated extra bits,
$|\widetilde F-F|\le\epsilon\xi 2^{-N}/8$. Combining this relative
perturbation with the previous $\epsilon/2$ bound proves the assertion.
\end{proof}

\subsection{Finite-bit version of the fixed-bias algorithm}
\label{bias:sec:finitebit}

This subsection treats the mean-background model
$\mathcal A_v=P+\tau G_v$ of~\eqref{bias:eq:meanbackground}, where
$F(U)$ again denotes the norm with mean tensors at inactive sites, so
$F(\varnothing)=1$. We first quantize this normalized model and then
relate it back to the original Gaussian input.

\begin{lemma}[Lower tails and deterministic perturbations]
\label{bias:lem:bitstability}
For every deterministic $U\subseteq V$ and every $f>0$,
\[
 \E F(U)^{-1}\le1,\qquad \Prob\{F(U)<f\}\le f.
\]
For the all-radius family $\mathcal S$ of Section~\ref{sec:finitebit},
\begin{equation}
 \Prob\{\min_{U\in\mathcal S}F(U)<f\}\le4N^2f.
 \label{bias:eq:localfloor}
\end{equation}
If two tensor arrays have entry magnitudes at most $2R$, where $R\ge1$,
and entrywise distance at most $\Delta$, then for every $U$,
\begin{equation}
 |F(U)-\widetilde F(U)|\le\Lambda\Delta,
 \qquad B_F=12R,\quad\Lambda=12NB_F^{2N}.
 \label{bias:eq:bitlipschitz}
\end{equation}
Inactive tensors are fixed at $P$ in both arrays.
\end{lemma}
\begin{proof}
The exponent-one case of Lemma~\ref{bias:lem:meaninverse} with
$W=\varnothing$ gives the inverse-moment bound, and Markov's inequality
with a union bound yields~\eqref{bias:eq:localfloor} (the torus diameter
is at most $L$).
For the perturbation bound, every local tensor has Frobenius norm at
most $B_F$, and the difference of two active tensors has Frobenius norm
at most $\sqrt{32}\Delta<6\Delta$. Telescoping the single-layer state
and applying the Frobenius contraction inequality gives
$\|\psi_U-\widetilde\psi_U\|\le6N\Delta B_F^{N-1}$ and
$\|\psi_U\|,\|\widetilde\psi_U\|\le B_F^N$, so their squared norms
differ by at most $12N\Delta B_F^{2N-1}\le\Lambda\Delta$.
\end{proof}

\begin{theorem}[Fixed-bias approximation in the bit model]
\label{bias:thm:finitebit}
Let $p=D=2$, $L\ge4$, $N=L^2$, and let $\tau^2$ be a positive rational satisfying
$\tau^2\le1/(32\cdot9^2)$. For rational $0<\eta\le1/2$, put
\begin{align}
 R&=1+\left\lceil\log_2(512N/\eta)\right\rceil,&
 f_*&=\eta/(64N^2),\nonumber\\
 B_F&=12R,&\Lambda&=12NB_F^{2N},\nonumber\\
 b&=N+\left\lceil\log_2(256N\Lambda/f_*)\right\rceil.
 &&\label{bias:eq:bitbudget}
\end{align}
Round the real and imaginary parts of every entry of $P+\tau G_v$
to the nearest multiple of $2^{-b}$, saturating to $[-R,R]$ with a
fixed tie convention, and denote this dyadic input by
$\widetilde{\mathcal A}$. Its law depends on $N,\eta,\tau^2$, not on
$\epsilon$. For every rational $0<\epsilon\le1/2$, a deterministic
algorithm outputs a nonnegative rational $\widehat F$ such that, with
probability at least $1-\eta$,
\begin{align}
 |\widehat F-F(\widetilde{\mathcal A})|
   &\le\epsilon F(\widetilde{\mathcal A}),\label{bias:eq:bitaccuracy}\\
 |\widehat F-F(\mathcal A)|
   &\le\max\{\epsilon,2^{-N}\}F(\mathcal A).
   \label{bias:eq:continuousaccuracy}
\end{align}
Its bit cost is polynomial in $N,\epsilon^{-1},\eta^{-1}$ and the
bit lengths of the rational parameters. The input precision is
\[
 b=O\bigl(N[1+\log\log(N/\eta)]+\log(N/\eta)\bigr)
\]
bits per real component, plus $O(\log R)$ integer bits. The rounded
ensemble can also be prepared to total variation error $\eta/16$ in
bounded polynomial time using finitely many random bits, retaining the
same success guarantee for~\eqref{bias:eq:bitaccuracy}.
\end{theorem}
\begin{proof}
Since $\tau\le1$, all entries of $\mathcal A$ have magnitude at most
$R$ when the $32N$ Gaussian entries have magnitude at most $R-1$.
The failure probability is at most
$32Ne^{-(R-1)^2}\le32N2^{-(R-1)}\le\eta/16$. On this event the
rounding error per complex entry is at most $2^{-b}$ and both arrays
are bounded by $2R$. Lemma~\ref{bias:lem:bitstability} supplies $M=1$
and the perturbation constant~\eqref{bias:eq:bitlipschitz};
the budget~\eqref{bias:eq:bitbudget} thus gives~\eqref{bias:eq:bitlocalpert}.

Use the local product of Section~\ref{sec:finitebit} with normalization
one and radius test
\begin{equation}
 4C_\star N\rho^\ell
 \left(\frac{\ell+1}{1-\rho}+\frac\rho{(1-\rho)^2}\right)
 \le\epsilon\eta/16,\qquad\rho=499/500.
 \label{bias:eq:bitradius}
\end{equation}
Telescoping the continuous log error as in Theorem~\ref{bias:thm:constant}
bounds its mean absolute value by the left side. Its absolute
integer $C_\star$ can be fixed from the rational count bounds,
finite cutoff in $L$, and geometric tails of
Proposition~\ref{bias:prop:partialsix}, whose range $\kappa\ge6$ includes
the present $\kappa\ge9$. The inactive tensor $P$ is
integral and a contraction over at most $N$ sites has denominator
dividing $2^{2bN}$. The shared accuracy and bit-cost bounds therefore
give~\eqref{bias:eq:bitaccuracy} and~\eqref{bias:eq:continuousaccuracy}.

\emph{Preparing the law.} Apply the inverse-CDF construction of
Section~\ref{sec:finitebit} to the $64N$ real coordinates, each with
known mean zero or one and variance $\tau^2/2$, using $2R\cdot2^b+1$
bins. Standardizing a bin threshold gives $y=(x-c)/\tau$.
To evaluate the Gaussian CDF to accuracy $2^{-J_{\rm bit}}$ without
incurring a cost polynomial in $1/\tau$, truncate the standardized
argument at $|y|=J_{\rm bit}+2$ and apply the Gaussian tail bound
outside this interval. Inside the interval, rational square-root
bisection and the Taylor construction above have cost polynomial in
$J_{\rm bit},b,\log R$, and the bit length of $\tau^2$. Allocate total
variation error $\eta/16$ across the coordinates---that is,
$\nu=(\eta/16)/(64N)$ per coordinate---and choose Taylor degree
$n\ge6(J_{\rm bit}+2)^2+J_{\rm bit}+\lceil\log_2(J_{\rm bit}+3)\rceil+10$,
replacing $R$ by the truncation point $J_{\rm bit}+2$. This adds at
most $\eta/16$ to the failure probability, keeping the total below
$\eta$. Bound~\eqref{bias:eq:continuousaccuracy} refers to the exact
rounding coupling, while the rounded-target
guarantee~\eqref{bias:eq:bitaccuracy} transfers directly to the finite
sampler.
\end{proof}

For original parameters $\mu\in\mathbb Q+i\mathbb Q$, $\mu\ne0$, and positive rational $\sigma$, the ratio
$\tau^2=\sigma^2/(32|\mu|^2)$ is rational. The inverse change of basis
is $A_v=\mu W\mathcal A_v$, where
$W=H^{\otimes5}=\sqrt{32}\,(H/\sqrt2)^{\otimes5}$ is the unnormalized
$32\times32$ Sylvester--Hadamard matrix,
$H=\bigl(\begin{smallmatrix}1&1\\1&-1\end{smallmatrix}\bigr)$, with one
factor for the physical leg and one for each virtual leg in
tensor-product order. Consequently, the reconstructed rounded input
$\widetilde A_v=\mu W\widetilde{\mathcal A}_v$ has rational real and imaginary parts, and
multiplying the output by $(32|\mu|^2)^N$ transfers the same
relative-error guarantees to its physical norm and to the coupled
original norm. This specifies the rounded ensemble in the original
basis, whose reconstructed entries are not i.i.d.\ Gaussian.

If precision may depend on $\epsilon$, choose
$b=\lceil\log_2(256N\Lambda/(\epsilon f_*))\rceil$ instead, replace
$2^{-N}$ by $\epsilon$ in~\eqref{bias:eq:bitlocalpert}, and run the
local algorithm at every accuracy. The same proof then achieves
relative error $\epsilon$ for both the continuous and rounded targets,
with $b=O(N[1+\log\log(N/\eta)]+\log(N/(\epsilon\eta)))$.
By contrast, the fixed-law theorem above supports arbitrarily accurate
contraction of a single prescribed finite input ensemble.

\section{Finite checks}
\label{app:checks}

This section lists the scripts that verify the finite identities,
constants and certificates used in the proofs. Exact rational
certificates are part of the proofs; floating-point contractions and
Monte Carlo comparisons are diagnostics only.
The checks for the unit-vector bound accompany its proof on
p.~\pageref{app:unitvecchecks}.

\subsection{Logarithmic bond dimension (Section~\ref{ld:sec:polylog})}
The four main verification scripts for Section~\ref{ld:sec:polylog} are
\path{oldcenter.py}, \path{lemmaM_linear.py},
\path{rootcheck.py} and \path{logfloor.py}, accompanied by independent
small-torus checks (\path{t3.py}, \path{t4.py}).
\begin{enumerate}
 \item Lemma~\ref{lem:site}: holds exactly against brute-force
 inclusion--exclusion for $2r\le6$.
 \item Polymer representation~\eqref{eq:polymer}: on a $3\times3$ torus
 with $D=2$, exact contraction agrees with the sum over compatible
 collections of the $397$ connected polymers, and $Y_{S\cup T}=Y_SY_T$
 holds for all nonadjacent pairs, both to $10^{-13}$; winding rows on a
 $4\times4$ torus factorize as well (\path{t3.py}, \path{t4.py}).
 \item Lemma~\ref{lem:replica}: Monte Carlo checks at $D=2$ agree
 within $1\sigma$ for $\E Y^2$ and $\E Y^4$ on the domino
 ($2\times10^5$ samples), and likewise on the $L$-tromino and the
 $2\times2$ square ($4\times10^6$ samples for the square);
 $\E Y^2\cdot2^kD^b=1$ holds exactly.
 \item Lemma~\ref{ld:lem:moment}: \path{lemmaM_linear.py}
 evaluates~\eqref{eq:replica} exactly at the smallest admissible
 $D=4r$ for single sites and dominoes ($2r\le6$) and three-site paths
 ($2r\le4$). The ratios $\E Y^{2r}/(2^{-rk}D^{-rb})$ are
 \begin{itemize}
  \item $1$, $3.00$ and $15.00$ for single sites;
  \item $1$, $3.10$ and $15.64$ for dominoes;
  \item $1$ and $3.20$ for paths.
 \end{itemize}
 All lie well below the bound. The same script verifies
 $\sum_{\pi\in S_n}x^{|\pi|}=\prod_{i<n}(1+ix)$ for $n\le6$ at three
 values of $x$. In \path{rootcheck.py}, the root sum is compared with
 $(2r-1)!!\,R_{r,D}$ at $D=4r$ for every $r\le100$, giving a ratio of at
 most $0.173$. The constants of Proposition~\ref{ld:prop:kp}, the
 floors $3000$ and $1840$, and the tail bound for $Y_V$ in
 Proposition~\ref{ld:prop:good} are checked by \path{logfloor.py}.
 On the $2\times2$ square,
 $\E Y^4/(\E Y^2)^2$ equals $3.91$, $3.006$ and $3.0000$ at $D=3$, $10$
 and $100$.
\end{enumerate}

\subsection{Fixed bond dimension (Section~\ref{sec:fixedD})}
The script \path{test_fixed_d_finite_bit.py} checks the rational decay
certificate and precision budget of Section~\ref{fd:sec:finitebit},
including independent exact amplitude contractions with the identity
inactive background.
The script \path{site_percolation_certificate.py}
verifies the two graph bounds in Table~\ref{fd:tab:constants} by integer
comparisons. For the unconditioned weights, floating-point grid searches
are implemented in \path{D0.py} (general graphs),
\path{D0_torus.py} (square torus) and
\path{general_p.py} (physical dimension).
\begin{enumerate}
 \item \emph{Connecting-support identity}
 (Proposition~\ref{fd:prop:identity}). On the $3\times3$ torus with
 $D=2$, \path{doubled.py} checks the expansion before vacuum
 resummation, verifying that $\tfrac12\sum_ST(S)$ equals the connected
 correlation and that every term with $v$ and $w$ in different
 components vanishes (relative size $7\times10^{-16}$). Because the
 vacuum ratio is nearly trivial in that geometry, the full
 formula~\eqref{fd:eq:identity}, including the squared vacuum ratio, is
 checked independently by \path{identity_check2.py} via
 M\"obius inversion over supports, on the $3\times3$ torus with
 $U=V\setminus\{v,w\}$ or one further site removed and on the
 $4\times4$ torus with random $U$ of size $9$ and holes at distance
 $1$--$4$. Both~\eqref{fd:eq:identity} and $Q-1=\kappa/(R_vR_w)$ hold
 to relative accuracy $3\times10^{-13}$.
 \item \emph{Doubled activities} (Lemma~\ref{fd:lem:A}). The script
 \path{hypA.py} evaluates the four-copy sums exactly for
 $|\Gamma|\le2$, and a Monte Carlo estimate of $\E[(2(P-M))^2]$ for a
 three-site path at $D=2$ ($4\times10^4$ samples, \path{mcT.py})
 agrees within $0.6\sigma$. Both scripts use the decomposition of
 Step~1 of the proof. That decomposition is checked independently by
 \path{indep_exact.py} and
 \path{mc_direct.py}, which start from
 the doubled operators $\Delta_x$ and $\mathsf H_v,\mathsf H_w$ and
 evaluate a signed Wick sum over all of $S_4$. They verify
 $T=2(P-M)$ sample by sample to relative accuracy $10^{-11}$, reproduce
 the exact values of \path{hypA.py}, and agree with Monte Carlo within
 $2\sigma$ on four further configurations ($2\times10^4$ samples per
 configuration, $z$ between $-1.9$ and $1.4$).
 \item \emph{Breadth-first cavities} (Lemma~\ref{fd:lem:bfs}). On the
 $3\times3$ torus at $D=2$, \path{cm_check.py} confirms that the cavity
 of a site with one inactive neighbor factorizes exactly as
 $I_D\otimes\rho'$. Removing the eight sites of $U=V\setminus\{v\}$ in
 breadth-first order from $v$ ($300$ samples) gives per-site inverse
 moments $1.007$, $1.038$ and $1.081$ for $q=0.25$, $1$ and $1.6$, all
 below the bounds $C_{q,2}=1.0425$, $1.333$ and $1.903$.
\end{enumerate}

\subsection{Born sampling (Section~\ref{ext:sec:sampling})}
Table~\ref{ext:tab:sampling} is computed by \path{born_threshold_v2.py}
(general graph) and \path{born_threshold_torus.py} (torus), which
minimize the convex H\"older objectives numerically and search a finite
$s$ grid reaching $1-10^{-12}$; they produce numerically feasible
parameters, not certified global minima.

\begin{table}[tbp]
\caption{Numerical search values of $D$ satisfying
$x_s^{\mathrm B}+\theta^{\mathrm B}<1$ for the general-graph constants
(Proposition~\ref{ext:prop:tilted}) and torus constants
(Proposition~\ref{ext:prop:samplingtorus}), together with general-graph
separations $r$ satisfying
$(\gamma^{\mathrm B})^{2/r}(x_s^{\mathrm B}+\theta^{\mathrm B})<1$ at
multiples of the general-graph value $D_0$. The convex H\"older
objectives are minimized numerically in floating-point arithmetic, with
$s$ searched on a finite grid up to $1-10^{-12}$
(\texttt{born\_threshold\_v2.py} and
\texttt{born\_threshold\_torus.py}); global minimality in $D$ or $r$ is
not certified. Near $D_0$ the best grid values lie close to $s=1$,
which is where the entry $3570$ arises. At $p=2$, feasible grid points
are found for every integer $D_0\le D\le1000$ and on a geometric grid
up to $10^6$ (\texttt{born\_scan\_r4.py} with $r=0$). Proposition~\ref{ext:prop:tiltmonotone}
proves monotonicity for $r\ge3$; the tabulated endpoints come from
floating-point searches. Without the tilt, the unconditioned
weights~\eqref{fd:eq:unconditioned-graph} and~\eqref{fd:eq:unconditioned-regular}
at $p=2$ suffice from $31$ and $27$, respectively.
The contour and tile estimates give $6$ for the unweighted torus norm.
The normalized cavity bound reaches $5$ (Theorem~\ref{fd:thm:fivefull}).}
\label{ext:tab:sampling}
\centering
\begin{tabular}{@{}ccccccc@{}}
\toprule
 & \multicolumn{2}{c}{numerical $D_0$} & \multicolumn{4}{c}{numerical $r$, general graph}\\
\cmidrule(lr){2-3}\cmidrule(l){4-7}
$p$ & graph & torus & $D_0$ & $2D_0$ & $4D_0$ & $10D_0$\\
\midrule
$2$ & $56$ & $48$ & $3570$ & $7$ & $4$ & $3$\\
$3$ & $26$ & $23$ & $221$ & $8$ & $4$ & $3$\\
$4$ & $17$ & $16$ & $211$ & $8$ & $5$ & $3$\\
$8$ & $8$ & $8$ & $134$ & $11$ & $6$ & $4$\\
\bottomrule
\end{tabular}
\end{table}

Using exact transfer-matrix contraction on open $W\times L_x$ strips,
\path{tilted_decay.py} compares the defect-network cross-ratio for a
fixed outcome against one drawn exactly from the instance's Born
marginal ($400$ independent instances each, distances $1$--$7$). As in
Table~\ref{tab:numdefect}, defects occupy every site off the middle row
in every $r$-th column, which is denser than the $r$-separated sets of
Theorem~\ref{ext:thm:sampler}. The first table below uses seed $1$
and reports the fitted per-step decay factor $\vartheta$ in
$\E|\log Q_U|\sim c\,\vartheta^d$. Other seeds shift these factors within
statistical error (for instance, $0.524$ and $0.520$ in the first row
with seed $0$). The second table is produced by \path{sampler_check.py},
which truncates the sampler to column windows of radius $\ell$ and
computes the total-variation distance to the exact Born marginal by
enumeration.
\begin{center}
\begin{tabular}{@{}cccccc@{}}
\toprule
$D$ & $W$ & $p$ & $r$ & $\vartheta$, fixed outcome & $\vartheta$, Born outcome\\
\midrule
$2$ & $3$ & $2$ & $2$ & $0.533$ & $0.528$\\
$2$ & $3$ & $2$ & $1$ & $0.675$ & $0.629$\\
$2$ & $3$ & $2$ & $4$ & $0.476$ & $0.480$\\
$2$ & $4$ & $2$ & $2$ & $0.504$ & $0.500$\\
$3$ & $3$ & $2$ & $2$ & $0.587$ & $0.573$\\
$2$ & $3$ & $3$ & $2$ & $0.411$ & $0.414$\\
\bottomrule
\end{tabular}

\medskip
{\small\setlength{\tabcolsep}{4pt}
\begin{tabular}{@{}lccccccc@{}}
\toprule
mean TV at $\ell=$ & $0$ & $1$ & $2$ & $3$ & $4$ & $5$ & $6$\\
\midrule
$D=2$, $W=3$, $K=5$, $r=2$ & $0.131$ & $0.063$ & $0.030$ & $0.013$ & $6.4\cdot10^{-3}$ & $3.0\cdot10^{-3}$ & $1.5\cdot10^{-3}$\\
$D=2$, $W=3$, $K=6$, $r=1$ & $0.158$ & $0.082$ & $0.041$ & $0.021$ & $9.5\cdot10^{-3}$ & $4.6\cdot10^{-3}$ & $2.0\cdot10^{-3}$\\
$D=3$, $W=3$, $K=5$, $r=2$ & $0.046$ & $0.021$ & $9.3\cdot10^{-3}$ & $4.5\cdot10^{-3}$ & $2.0\cdot10^{-3}$ & $8.8\cdot10^{-4}$ & $4.2\cdot10^{-4}$\\
\bottomrule
\end{tabular}}
\end{center}
In the first table, the two means agree within $2.0$ standard errors at
every distance except in the densest case $r=1$, where the Born-outcome
mean is smaller by $2.9$ and $3.4$ standard errors at $d=6$ and $7$
(faster decay); apart from $r=1$, the fitted decay factors agree within
statistical error. In the second table, $K$ sites on the middle row are
sampled ($100$ instances for $D=2$, $60$ for $D=3$), and the error
halves with each unit of radius.

\subsection{Small bond dimension (Section~\ref{sec:smallD})}

Running \path{animals.py} with argument
\texttt{10} reproduces the ten-site animal counts in the proof of
Proposition~\ref{prop:termwise}; grouping its exact integer counts by
internal edge number yields $W_{10}=30009/32768$. This is a finite
certificate for failure of the stated termwise majorant, not a
numerical test of cavity locality.

The script \path{test_strong_bias.py} checks the deterministic
zero-free constants, connected-support counts, Gaussian tails and
direct contractions. The tests in \path{test_biased_finite_bit.py} check the precision
budgets and failure allocations of Theorem~\ref{bias:thm:finitebit},
together with an independent Gaussian-integer contraction and exact
telescoping ratios. The radius test checks the rational search in
\eqref{bias:eq:bitradius} with prefactor $2000000$, obtained by summing
the stronger-bias estimate $500000\rho^{d-1}$ over $d>\ell$ at $\kappa\ge57$.
For the full range $\kappa\ge9$, the proof of Theorem~\ref{bias:thm:finitebit}
supplies $C_\star$.

For Section~\ref{app:decorated}, \path{test_moderate_bridge.py}
checks the certificates $\eta_2$, $\E t^8$, $C_{\rm br}$, the threshold
and the determinant factorization. Finally,
\path{test_qubit_hilbert.py} checks the infinitesimal Hilbert
metric, the transverse covariance and the six-probe bound, including
its envelope checks at $r=8$.

\subsection{Imperfect binary readout (Section~\ref{app:readout})}

The script \path{readout_locality_check.py} reproduces the exact rational
comparisons for the finite-$D$ thresholds in
Proposition~\ref{prop:readout-cavity-bound} and
Theorem~\ref{thm:readout-born-locality}.

\section{Numerical methods}
\label{app:numerics}
\begin{sloppypar}
This section documents the cylinder numerics of Sections~\ref{sec:amplitudes}
and~\ref{sec:frontier} and Figure~\ref{fig:xi}, together with the
small-torus benchmarks in Subsection~\ref{app:frontierbenchmarks} (Section~\ref{app:frontier} supplies
the mathematical analysis). Except for the exact-arithmetic certificate on one
torus in Subsection~\ref{app:frontierbenchmarks}, all computations here are
floating-point diagnostics on finite systems; none enters a proof. Code, job
lists, fixed random seeds and summaries for the cylinder experiments,
supplemental $D=3, W=9$ chains and numerical feasibility checks are archived
with the companion code bundle.
\end{sloppypar}

\subsection{Geometries, convergence gates and validation}

\paragraph{Cross-ratios on cylinders (Table~\ref{tab:rates}).}
We use a $W\times L_x$ cylinder, periodic in the circumference $W$, with
$L_x=14$ columns whose end legs have bond dimension one. Hole $v$ sits in
column $2$ and hole $w$ in column $2+d$ on the same row, for
$d=1,\dots,10$. Exact column-by-column transfer computes $|\log Q_U(v,w)|$,
with $U$ the set of all other sites, using a wrap index to carry the
periodic vertical bond through each column. Decay rates are least-squares
slopes of $\log\E|\log Q|$ over $d=2,\dots,10$, with bootstrap errors from
400 resamples. Each entry uses 300--600 instances, except 40 at $D=3$,
$W=5$.

\paragraph{Actual-prefix cavities (Table~\ref{tab:prefix}).}
We use cylinders periodic in the row direction, of circumference
$W\in\{6,8,10\}$ and respective height $H\in\{24,24,10\}$, with traced top
and bottom legs. A single row-major sweep produces every exact prefix
cavity. Truncated cavities $\hat\rho_{v_i}[U_i\cap B_r(v_i)]$ are computed
by direct contraction of the truncated region using optimized einsum paths,
for $r\le(W-2)/2$ so that balls do not wrap. The reported error is the full
trace norm of the difference between the normalized $16\times16$ cavity
matrices. Bulk averages span all columns in rows $r_{\max}+1,\dots,H-2$;
we average first within each instance and compute standard errors from the
spread over 400, 200 and 50 instances, respectively. The algorithm error
sums $\log R_{i,r}-\log R_i$ over all sites of the cylinder.

\paragraph{Measured fraction.}
On cylinders of circumference $W=4$ and $6$, every site other than $v,w$ is
measured independently with probability $f$. Each instance uses a single
distance $d\in\{1,\dots,8\}$ to avoid creating a channel of unmeasured
sites between the holes. Table~\ref{tab:fraction} gives the resulting
cross-ratio decay rates. For $f\le0.75$ the rate is larger at $W=6$ than at
$W=4$, the trend of a local phase; at $f=0.9$ and $f=1$ the order reverses.
At $f=0.9$ the difference lies within the bootstrap errors, and the decay
lengths of Table~\ref{tab:fill} peak near $W=4$--$5$ before decreasing.

\begin{table}[tbp]
\caption{Decay rate per site of $\E|\log Q_U(v,w)|$ at $D=2$ when each site
other than the holes is measured with probability $f$. Fits over
$d=2,\dots,8$; 400 ($W=4$) and 200 ($W=6$) instances per distance; bootstrap
errors $0.010$--$0.019$.}
\label{tab:fraction}
\centering
\small
\begin{tabular}{@{}lccccccc@{}}
\toprule
$f$ & $0$ & $0.1$ & $0.25$ & $0.5$ & $0.75$ & $0.9$ & $1$\\
\midrule
$W=4$ & 1.030 & 0.944 & 0.792 & 0.569 & 0.309 & 0.175 & 0.079\\
$W=6$ & 1.055 & 1.004 & 0.935 & 0.678 & 0.345 & 0.164 & 0.058\\
\bottomrule
\end{tabular}
\end{table}

\paragraph{Cylinder decay lengths (Table~\ref{tab:fill}).}
Two runs measured the transfer-matrix gap $\Delta(W)$, computed as for
Table~\ref{tab:xi} below, across three families. In the first two ($D=2$
and $D=3$), each site in a column is measured independently with
probability $f$ and traced otherwise ($f=0$ is the norm). The third is the
single-layer amplitude at $D=9$ and $D=12$. The primary statistic is
$g=\log_2(\xi(2W_0)/\xi(W_0))$, with $W_0=4$ at $D=2$ and $W_0=2$
otherwise, classified as for Table~\ref{tab:xi}.

The first run failed one
pre-registered validity gate: the shift between $30\%$ and $50\%$ burn-in
exceeded two standard errors at one of the $28$ cells checked ($D=2$,
$W=8$, $f=0.85$, at $2.6$ standard errors; the five further registered
cells at $W=10$ were not checked because their chains were canceled for
cost). By its own rule, that run counts as failed. A confirmatory run
therefore repeated
every primary statistic with fresh seeds, $50\%$ burn-in, ten chains per
cell and longer chains ($4000$ to $16000$ steps, and $600$ to $2000$ for
the $D=4$ norm; $1500$, as in the first run, at $D=2$, $W=9$ and at $D=3$,
$W=5$). It covered $D=2$ at $W=2,4,6,8,9$, $D=3$ at $W=2,\dots,5$, the
amplitude at $W=2,3,4$, and the $D=4$ norm at $W=2,3,4$.

The confirmatory decision rule was committed before launch. Each of the
four groups in the cylinder study counts as
confirmed if every statistic in it falls in its expected class (the first
run's class, or local for the $D=4$ norm, which the first run left
unclassified) with its $90\%$ bootstrap interval inside that class. Two
items were explicitly revised after seeing the first run. First, the
burn-in gate became three conditions: every primary parameter cell shifts
by less than three standard errors or $1\%$ of $\Delta$ between $50\%$ and
$70\%$ burn-in; at most three of the $30$ primary parameter cells shift by
two standard errors or more; and no class changes between $30\%$, $50\%$
and $70\%$ burn-in. Although the old gate fails by chance with some
probability even for stationary chains, ten fresh chains of $4000$ steps at
the flagged parameter cell showed a real drift of less than $1\%$ of
$\Delta$, shifting $g$ by at most $0.03$; this motivated the $1\%$ clause.
Second, the first run's rule for the $D=4$ norm ($\xi(W)<1$ at every $W$)
was replaced by the main rule, because it fails for every norm at $W=2$,
including $D=2$ and $D=3$. The norm control at $f=0$, $D=2$ gave
$\Delta(4)=1.0084\pm0.0009$, against $1.0076\pm0.0012$ in the run of
Table~\ref{tab:xi}. All gates passed: the largest shift was $2.6$ standard
errors, in one parameter cell, and the first run's gate, recomputed, flags
no parameter cell. The repeat confirmed the reported classifications, and
Table~\ref{tab:fill} reports the confirmatory
run.

At $D=2$, every $f\le0.95$ is local, with $g$ between $-0.27$ and $0.10$
and $90\%$ intervals below $0.14$. For $f\le0.5$, $\xi(W)$ decreases with
$W$ and levels off; for $f\ge0.75$, it first grows and then levels off or
decreases. The plateau rises from $0.97$ at $f=0$ to about $6.4$ at
$f=0.95$, whereas at $f=1$, $g=1.08$. At $D=3$, every $f\le0.9$ is local,
with $g\le0.07$ and intervals below $0.10$, against $g=2.24$ at $f=1$. The
$D=4$ norm has $\xi=1.43$, $0.97$ and $0.73$ at $W=2,3,4$, giving
$g=-0.97$. The amplitudes at $D=9$ and $D=12$ follow a volume law, with
$g=5.3$ and $5.4$ and intervals $[4.9,5.9]$ and $[4.7,6.0]$; their gaps at
$W=4$ lie $4.7$ and $2.8$ standard errors from zero. The
Ginibre-normalized gap $\rho(W)=2(D^W-1)\Delta(W)$, which equals $1$ for
products of i.i.d.\ Ginibre matrices of size $D^W$, is $0.98$ and $1.18$ at
$D=9$, $W=2,3$, and $1.03$ at $D=12$, $W=2$; at $D=9$, $W=4$ it is
$2.0\pm0.4$, while at $D=12$, $W=3,4$ the gaps are within three standard
errors of zero, too close to fix $\rho$. The first run gave the same
classes throughout. At the large bond dimensions tested for amplitudes,
$D=9,12$, the norm and partially measured double layers were beyond the
simulation budget. Already at $D=9$, one periodic double-layer column at
$W=2$ costs about $10^{11}$ operations.

\begin{table}[tbp]
\caption{Decay lengths $\xi(W)=1/\Delta(W)$ on cylinders of circumference
$W$ when each site is measured with probability $f$, from the confirmatory
run with $50\%$ burn-in ($f=0$: norm; $f=1$: amplitude, from the run of
Table~\ref{tab:xi}). The statistic is $g=\log_2(\xi(8)/\xi(4))$ at $D=2$
and $\log_2(\xi(4)/\xi(2))$ at $D=3$, with bootstrap intervals over chains;
local means $g\le0.25$. Standard errors of $\xi$ are below $2\%$ for $f<1$
and below $10\%$ at $f=1$.}
\label{tab:fill}
\centering
\small
\begin{tabular}{@{}lcccccl@{}}
\toprule
$D=2$, $f$ & $\xi(2)$ & $\xi(4)$ & $\xi(6)$ & $\xi(8)$ & $\xi(9)$ & $g$ [90\% interval]\\
\midrule
0 & 1.26 & 0.99 & 0.97 & 0.97 & 0.98 & $-0.03$ $[-0.03,-0.02]$\\
0.25 & 1.51 & 1.22 & 1.15 & 1.16 & 1.16 & $-0.07$ $[-0.08,-0.07]$\\
0.5 & 1.89 & 1.63 & 1.48 & 1.46 & 1.46 & $-0.17$ $[-0.17,-0.16]$\\
0.75 & 2.56 & 2.63 & 2.36 & 2.19 & 2.15 & $-0.27$ $[-0.28,-0.25]$\\
0.8 & 2.75 & 3.03 & 2.76 & 2.55 & 2.51 & $-0.25$ $[-0.27,-0.23]$\\
0.85 & 3.05 & 3.61 & 3.39 & 3.13 & 2.98 & $-0.21$ $[-0.23,-0.19]$\\
0.9 & 3.36 & 4.43 & 4.32 & 4.09 & 3.99 & $-0.12$ $[-0.13,-0.10]$\\
0.95 & 3.88 & 5.95 & 6.39 & 6.37 & 6.14 & $+0.10$ $[+0.07,+0.13]$\\
1 & 4.81 & 10.1 & 15.2 & 21.3 & 23.8 & $+1.08$\\
\midrule
$D=3$, $f$ & $\xi(2)$ & $\xi(3)$ & $\xi(4)$ & $\xi(5)$ & & \\
\midrule
0 & 1.41 & 1.00 & 0.79 & 0.73 & & $-0.84$ $[-0.85,-0.84]$\\
0.5 & 2.54 & 1.97 & 1.51 & 1.23 & & $-0.75$ $[-0.76,-0.74]$\\
0.75 & 4.10 & 3.71 & 2.97 & 2.40 & & $-0.47$ $[-0.48,-0.45]$\\
0.9 & 6.65 & 7.68 & 6.98 & 6.04 & & $+0.07$ $[+0.04,+0.10]$\\
1 & 13.5 & 36.7 & 63.8 & 133 & & $+2.24$\\
\bottomrule
\end{tabular}
\end{table}

\begin{figure}[tbp]
\centering
\begin{tikzpicture}
\pgfplotstableread{
x y minus plus
0.40000000 2.15656466 0.11626720 0.12084564
0.50000000 2.00390897 0.06365003 0.06636214
0.60000000 1.97493794 0.07692717 0.08296372
0.80000000 1.64385441 0.09175299 0.10684666
0.90000000 1.50717660 0.06235235 0.06849326
1.00000000 1.42947266 0.12315716 0.12656446
}\bathSeriesA
\pgfplotstableread{
x y minus plus
0.56568542 1.93008961 0.06813426 0.06691326
0.70710678 1.75378840 0.04600637 0.04837373
0.84852814 1.45875134 0.06988829 0.06646414
1.13137085 1.30273315 0.03279849 0.03410706
1.27279221 1.15196596 0.02497402 0.02895561
1.41421356 1.06741778 0.04965399 0.05507530
}\bathSeriesB
\pgfplotstableread{
x y minus plus
0.80000000 1.58564266 0.01906593 0.01973022
1.00000000 1.39388966 0.02968092 0.03034587
1.20000000 1.19753417 0.01893227 0.01794362
}\bathSeriesC
\pgfplotstableread{
x y minus plus
0.89442719 1.47158392 0.03025871 0.03265653
1.34164079 1.09426995 0.02785631 0.02985970
1.78885438 0.77389852 0.02068979 0.01853062
}\bathSeriesD
\pgfplotstableread{
x y minus plus
1.13137085 1.22993699 0.01394957 0.01432901
1.41421356 1.01785772 0.01277149 0.01373149
1.69705627 0.83437623 0.00757494 0.00838042
}\bathSeriesE
\pgfplotstableread{
x p0 p1 p2 p3 p4 p5 p6 p7 p8 p9 p10 p11 p12 p13 p14 p15 pooled
0 14.04227415 11.59858930 9.72326875 9.17407492 10.17824223 10.59739421 8.74174207 10.55525874 10.31442065 10.46126224 10.59005163 10.85599505 12.66657348 10.23099685 9.68605951 10.42338541 10.48506768
1 14.53178860 12.18494262 9.79611852 9.78160084 11.32360136 11.81728780 9.20327888 11.11095485 10.74065567 10.57729482 10.71583720 11.75905566 13.25948164 10.74810976 11.07071329 11.39979066 11.11650018
}\bathPairs
\pgfplotstableread{
width gain minus plus
6 3.99964968 3.84522784 4.76691188
8 11.25771917 4.57463774 5.31893388
10 8.98077687 4.42199659 4.46383169
}\bathWidthGain
\definecolor{bathTwo}{HTML}{007775}
\begin{groupplot}[
 group style={group size=2 by 1,horizontal sep=1.75cm},
 scale only axis,width=0.33\textwidth,height=0.215\textwidth,
 tick label style={font=\footnotesize},label style={font=\footnotesize},
 title style={font=\footnotesize,yshift=-2pt},axis line style={black!65},
 ymajorgrids,grid style={black!12,line width=0.3pt},scaled y ticks=false,
 bathpair/.style={color=black!35,line width=0.5pt,mark=*,mark size=1.1pt}]
\nextgroupplot[title={(a) Clustering at $\rho_b=2\%$},xlabel={Circumference $W$},
 ylabel={Increase in $\xi$ (\%)},xmin=5.2,xmax=10.85,ymin=-1.5,ymax=18.5,
 xtick={6,8,10},ytick={0,5,10,15}]
\draw[black!65,densely dashed,line width=0.5pt] (axis cs:5.2,0) -- (axis cs:10.85,0);
\addplot[only marks,color=bathTwo!65!black,mark=*,mark size=2.2pt,
 point meta=y,nodes near coords={\pgfmathprintnumber[fixed,fixed zerofill,precision=1]{\pgfplotspointmeta}},
 every node near coord/.append style={anchor=west,inner sep=0pt,xshift=3.5pt,font=\scriptsize},
 error bars/y dir=both,error bars/y explicit,error bars/error bar style={line width=0.85pt},
 error bars/error mark options={rotate=90,mark size=2.6pt,line width=0.7pt}]
 table[x=width,y=gain,y error minus=minus,y error plus=plus] {\bathWidthGain};
\nextgroupplot[title={(b) Paired samples ($W=8$)},ylabel={$\xi$ (lattice spacings)},
 xmin=-0.22,xmax=1.22,ymin=8.1,ymax=14.9,
 ytick={9,10,11,12,13,14},xtick={0,1},xticklabels={Dispersed,$2\times2$ clusters}]
\pgfplotsinvokeforeach{0,...,15}{\addplot[bathpair] table[x=x,y=p#1] {\bathPairs};}
\addplot[color=bathTwo!65!black,mark=*,line width=1.4pt,mark size=2.1pt] table[x=x,y=pooled] {\bathPairs};
\end{groupplot}
\end{tikzpicture}
\caption{Comparison of $2\times2$ clustered and dispersed baths at nominal
$\rho_b=2\%$ on identical Gaussian tensors with matched per-strip bath counts. (a)
Percentage gain $100(\xi_{\mathrm{clustered}}/\xi_{\mathrm{dispersed}}-1)$ versus
$W=6,8,10$ from $16$ matched pairs of $1024$-column chains per width, with pointwise
$95\%$ paired whole-chain bootstrap intervals. (b) Independent longer $W=8$ sample of
$16$ matched pairs of $2048$-column chains. Thin lines connect each pair's dispersed
and clustered lengths, and the heavy line joins the aggregate estimates defined as
reciprocal ensemble-mean gaps.}
\label{fig:bathgeometry}
\end{figure}
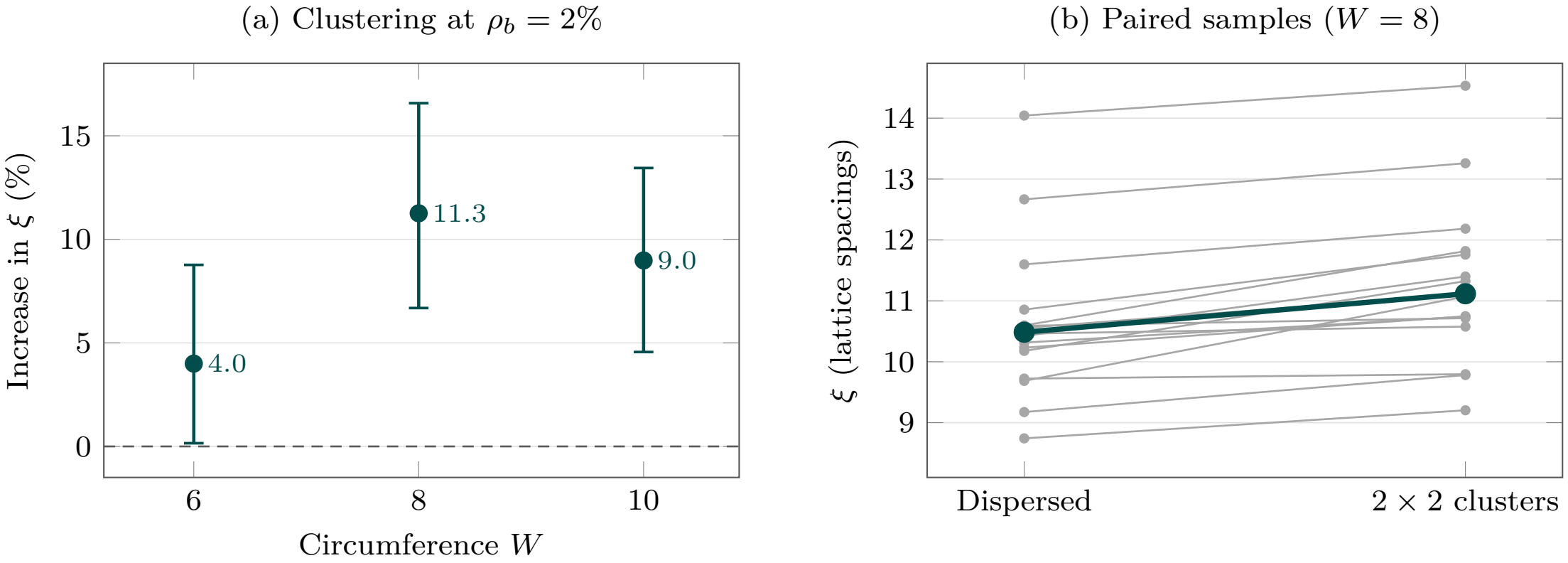

\paragraph{Paired bath geometries.}
For the paired comparison at $W=8$ and nominal $\rho_b=2\%$
[Fig.~\ref{fig:bathgeometry}(b)], we generate each of the $16$ clustered masks
by randomly translating the origin of a nonoverlapping $2\times2$ square
tiling and independently activating each tile with probability $0.02$, tracing
all four sites of every active tile.
To form each dispersed partner, we uniformly permute the traced sites across
all sites within each $128$-column axial strip while reusing the same bulk
tensors and initial probes, a count-constrained protocol distinct from
independent single-site tracing.
Each chain has $2048$ columns, and discarding the first half leaves an
identical pooled realized bath density of $1.942\%$ on the retained $1024$
columns in both geometries.
We estimate $\xi$ as the reciprocal of the ensemble mean chain gap and compute
the $95\%$ paired percentile bootstrap interval from $20\,000$ resamples of
the $16$ tensor realizations.
Clustering increases $\xi(W)$ in all $16$ pairs, lifting the aggregate
correlation length from $10.49$ to $11.12$ (ratio $1.060$, $95\%$ paired
interval $1.042$--$1.080$).
Annealed fixed-support suppression weakens when a support overlaps multiple
sites in one cluster [Eq.~\eqref{eq:supportmoment}].

A separate paired sweep applies the same $128$-column strip count matching
and identical tensors within each pair.
Each $(W,\rho_b)$ setting uses $16$ fresh pairs, independent across settings,
with $1024$-column chains (last $512$ columns retained) and $20\,000$ paired
percentile resamples.
Figure~\ref{fig:bathgeometry}(a) plots the nominal $\rho_b=2\%$ width slice at
$W=6,8,10$, where the shorter-chain $W=8$ sample yields an $11.3\%$ increase.
At $W=10$, the increase is $9.0\%$ (paired $95\%$ interval
$4.6\%$--$13.4\%$).
The same sweep includes two additional $W=8$ densities.
Clustering increases $\xi$ by $6.2\%$ (pointwise $95\%$ interval
$1.7\%$--$10.8\%$) at nominal $\rho_b=1\%$ and by $8.8\%$
($6.1\%$--$11.6\%$) at nominal $\rho_b=4\%$.

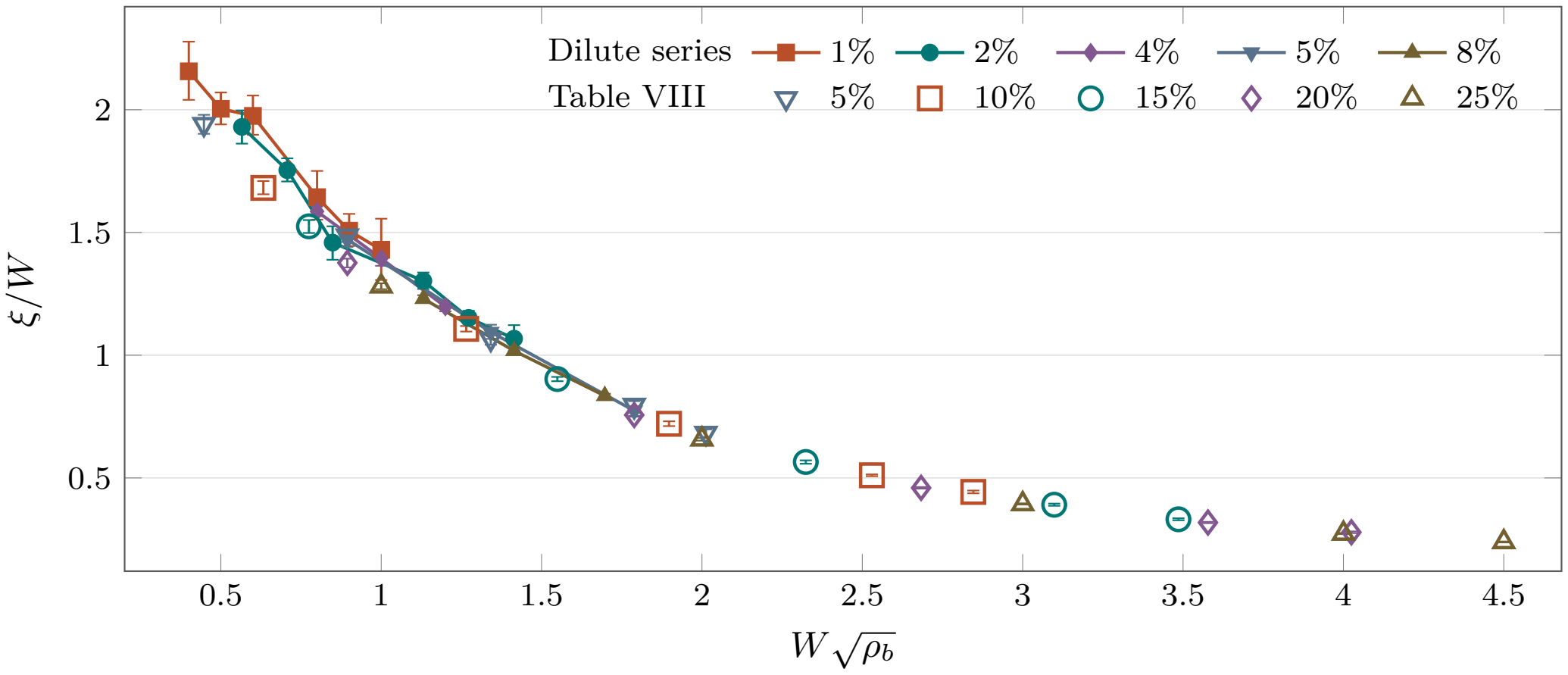
\begin{figure}[tbp]
\centering
\begin{tikzpicture}
\pgfplotstableread{
x y minus plus
0.40000000 2.15656466 0.11626720 0.12084564
0.50000000 2.00390897 0.06365003 0.06636214
0.60000000 1.97493794 0.07692717 0.08296372
0.80000000 1.64385441 0.09175299 0.10684666
0.90000000 1.50717660 0.06235235 0.06849326
1.00000000 1.42947266 0.12315716 0.12656446
}\bathSeriesA
\pgfplotstableread{
x y minus plus
0.56568542 1.93008961 0.06813426 0.06691326
0.70710678 1.75378840 0.04600637 0.04837373
0.84852814 1.45875134 0.06988829 0.06646414
1.13137085 1.30273315 0.03279849 0.03410706
1.27279221 1.15196596 0.02497402 0.02895561
1.41421356 1.06741778 0.04965399 0.05507530
}\bathSeriesB
\pgfplotstableread{
x y minus plus
0.80000000 1.58564266 0.01906593 0.01973022
1.00000000 1.39388966 0.02968092 0.03034587
1.20000000 1.19753417 0.01893227 0.01794362
}\bathSeriesC
\pgfplotstableread{
x y minus plus
0.89442719 1.47158392 0.03025871 0.03265653
1.34164079 1.09426995 0.02785631 0.02985970
1.78885438 0.77389852 0.02068979 0.01853062
}\bathSeriesD
\pgfplotstableread{
x y minus plus
1.13137085 1.22993699 0.01394957 0.01432901
1.41421356 1.01785772 0.01277149 0.01373149
1.69705627 0.83437623 0.00757494 0.00838042
}\bathSeriesE
\pgfplotstableread{
x p0 p1 p2 p3 p4 p5 p6 p7 p8 p9 p10 p11 p12 p13 p14 p15 pooled
0 14.04227415 11.59858930 9.72326875 9.17407492 10.17824223 10.59739421 8.74174207 10.55525874 10.31442065 10.46126224 10.59005163 10.85599505 12.66657348 10.23099685 9.68605951 10.42338541 10.48506768
1 14.53178860 12.18494262 9.79611852 9.78160084 11.32360136 11.81728780 9.20327888 11.11095485 10.74065567 10.57729482 10.71583720 11.75905566 13.25948164 10.74810976 11.07071329 11.39979066 11.11650018
}\bathPairs
\pgfplotstableread{
width gain minus plus
6 3.99964968 3.84522784 4.76691188
8 11.25771917 4.57463774 5.31893388
10 8.98077687 4.42199659 4.46383169
}\bathWidthGain
\pgfplotstableread{
x y minus plus
0.44721360 1.94084823 0.03897289 0.03846838
0.89442719 1.48680713 0.02519047 0.02708763
1.34164079 1.06560481 0.02323227 0.02331737
1.78885438 0.79687079 0.01632885 0.01585179
2.01246118 0.68254637 0.01561035 0.01515281
}\bathConfirmA
\pgfplotstableread{
x y minus plus
0.63245553 1.68165554 0.02605157 0.02769311
1.26491106 1.10738204 0.01098153 0.01148117
1.89736660 0.72051933 0.00938767 0.01014042
2.52982213 0.51073040 0.00367074 0.00359245
2.84604989 0.44299025 0.00580861 0.00560720
}\bathConfirmB
\pgfplotstableread{
x y minus plus
0.77459667 1.52496424 0.02709897 0.02561262
1.54919334 0.90284556 0.00880555 0.00863144
2.32379001 0.56491616 0.00718546 0.00667518
3.09838668 0.39074792 0.00428782 0.00467157
3.48568501 0.33140289 0.00393542 0.00402006
}\bathConfirmC
\pgfplotstableread{
x y minus plus
0.89442719 1.37627639 0.01856888 0.01704756
1.78885438 0.75640874 0.00718127 0.00829061
2.68328157 0.45955931 0.00323200 0.00323062
3.57770876 0.31818753 0.00261178 0.00286925
4.02492236 0.27856357 0.00345237 0.00354255
}\bathConfirmD
\pgfplotstableread{
x y minus plus
1.00000000 1.28066104 0.01180544 0.01233763
2.00000000 0.65719354 0.00532115 0.00547308
3.00000000 0.39378052 0.00240613 0.00265264
4.00000000 0.27342914 0.00232773 0.00240855
4.50000000 0.23904806 0.00197093 0.00199935
}\bathConfirmE
\definecolor{bathOne}{HTML}{B94F28}
\definecolor{bathTwo}{HTML}{007775}
\definecolor{bathFour}{HTML}{825790}
\definecolor{bathFive}{HTML}{57718A}
\definecolor{bathEight}{HTML}{736030}
\begin{axis}[
 scale only axis,width=0.70\textwidth,height=0.275\textwidth,
 xlabel={$W\sqrt{\rho_b}$},ylabel={$\xi/W$},
 xmin=0.20,xmax=4.68,ymin=0.12,ymax=2.42,
 xtick={0.5,1,1.5,2,2.5,3,3.5,4,4.5},ytick={0.5,1,1.5,2},
 tick label style={font=\footnotesize},label style={font=\small},
 scaled ticks=false,axis line style={black!65},
 ymajorgrids,grid style={black!12,line width=0.3pt},
 legend columns=6,legend cell align=left,
 legend style={font=\footnotesize,draw=none,fill=none,at={(0.985,0.975)},anchor=north east,
    /tikz/every even column/.append style={column sep=2.5pt}},
 uncertainty/.style={error bars/y dir=both,error bars/y explicit,
    error bars/error bar style={line width=0.55pt},
    error bars/error mark options={rotate=90,mark size=1.5pt}},
 dilute/.style={uncertainty,line width=0.8pt,mark size=1.8pt},
 archive/.style={uncertainty,only marks,mark size=2.8pt,line width=0.85pt}]
\addlegendimage{empty legend}
\addlegendentry{Dilute series}
\addplot[dilute,bathOne,mark=square*] table[x=x,y=y,y error minus=minus,y error plus=plus] {\bathSeriesA};
\addlegendentry{$1\%$}
\addplot[dilute,bathTwo,mark=*] table[x=x,y=y,y error minus=minus,y error plus=plus] {\bathSeriesB};
\addlegendentry{$2\%$}
\addplot[dilute,bathFour,mark=diamond*] table[x=x,y=y,y error minus=minus,y error plus=plus] {\bathSeriesC};
\addlegendentry{$4\%$}
\addplot[dilute,bathFive,mark=triangle*,mark options={rotate=180}] table[x=x,y=y,y error minus=minus,y error plus=plus] {\bathSeriesD};
\addlegendentry{$5\%$}
\addplot[dilute,bathEight,mark=triangle*] table[x=x,y=y,y error minus=minus,y error plus=plus] {\bathSeriesE};
\addlegendentry{$8\%$}
\addlegendimage{empty legend}
\addlegendentry{Table~\ref{tab:fill}}
\addplot[archive,bathFive,mark=triangle,mark options={rotate=180}] table[x=x,y=y,y error minus=minus,y error plus=plus] {\bathConfirmA};
\addlegendentry{$5\%$}
\addplot[archive,bathOne,mark=square] table[x=x,y=y,y error minus=minus,y error plus=plus] {\bathConfirmB};
\addlegendentry{$10\%$}
\addplot[archive,bathTwo,mark=o] table[x=x,y=y,y error minus=minus,y error plus=plus] {\bathConfirmC};
\addlegendentry{$15\%$}
\addplot[archive,bathFour,mark=diamond] table[x=x,y=y,y error minus=minus,y error plus=plus] {\bathConfirmD};
\addlegendentry{$20\%$}
\addplot[archive,bathEight,mark=triangle] table[x=x,y=y,y error minus=minus,y error plus=plus] {\bathConfirmE};
\addlegendentry{$25\%$}
\end{axis}
\end{tikzpicture}
\caption{Axial decay length $\xi(W)=1/\Delta(W)$ plotted as $\xi/W$ versus
$W\sqrt{\rho_b}$ for $p=D=2$ i.i.d.\ zero-mean complex Gaussian tensors on cylinders with
independently traced sites at bath fraction $\rho_b=1-f$. Filled markers connected by
lines show the dilute series ($\rho_b=1\%$--$8\%$), while open markers show the
Table~\ref{tab:fill} data ($\rho_b=5\%$--$25\%$), with $\rho_b=5\%$ sampled
independently in both. Error bars show pointwise $95\%$ percentile bootstrap intervals
from resampling whole independent chains.}
\label{fig:dilutebath}
\end{figure}

\paragraph{Independent dilute baths.}
Two separate studies with independently traced single-site baths appear in
Fig.~\ref{fig:dilutebath}. The dilute series covers $\rho_b=1\%,2\%,4\%,5\%,8\%$.
Cells at $W=4,5,6$ with $\rho_b=4\%,8\%$ and at $W=5$ with $\rho_b=1\%,2\%$ each use
$16$ chains of $4096$ columns. All other dilute cells use $8$ chains of $2048$ columns
through $W=9$ and of $1024$ columns at $W=10$. The confirmatory study spans
$\rho_b=5\%,10\%,15\%,20\%,25\%$, with $\rho_b=5\%$ sampled independently
(Table~\ref{tab:fill}). Each of those points uses $10$ chains, with lengths of $6000$
columns at $W=2,4,6$, $4000$ columns at $W=8$, and $1500$ columns at $W=9$. Both
studies discard the first half of every chain and estimate $\xi$ as the reciprocal of
the ensemble-mean gap. Pointwise $95\%$ intervals come from $20\,000$ whole-chain
bootstrap resamples per cell.
The dilute measurements of $\xi/W$ approximately follow a common curve in
$W\sqrt{\rho_b}$. The confirmatory series shows deviations on the narrowest
cylinders.
Across four independently specified doubling comparisons
$\xi(2W,\rho_b)/[2\xi(W,4\rho_b)]$, the ratios span $1.026$--$1.059$, with the
$W=4$ ($\rho_b=8\%$) to $W=8$ ($\rho_b=2\%$) comparison giving $1.059$ and a
Bonferroni-adjusted $95\%$ simultaneous interval $[1.022,1.099]$ from
$20\,000$ whole-chain bootstrap resamples.

\paragraph{QR-frame swap decomposition.}
A direct repeat of the $W=8$ design uses $32$ independent pairs ($64$
trajectories, $2048$ columns each, last $1024$ retained) and gives a length
ratio of $1.069$ (paired $95\%$ interval $[1.049, 1.088]$).
In the Hilbert--Schmidt QR frame, $a\in\{d,c\}$ indexes the current transfer
column $T_a$ for dispersed ($d$) and clustered ($c$) layouts, and
$b\in\{d,c\}$ indexes the incoming orthonormal pair $U_b$ from its own past.
Factoring $T_a U_b$ gives $\phi_{ab}=\log|R_{11}/R_{22}|$.
In the symmetric convention, $[(\phi_{dd}-\phi_{cd})+(\phi_{dc}-\phi_{cc})]/2$
measures the single-column contribution at fixed incoming directions, and
$[(\phi_{dd}-\phi_{dc})+(\phi_{cd}-\phi_{cc})]/2$ measures the complementary
fixed-column incoming-direction contribution.
The two terms sum identically to $\phi_{dd}-\phi_{cc}$ per column.
Their per-column means are $-0.00095$ and $+0.00730$ (sum $+0.00635$).
Under this frame-dependent decomposition, the larger dispersed gap stems
predominantly from incoming directions.
\looseness=-1

\paragraph{Count-reweighted finite-window prediction.}
We predict the $\rho_b=2\%$ finite-window effect using independent windows
simulated at $\rho_b=1\%$ and $3\%$.
In an $L$-column window, the active $2\times2$ tile count $N$ follows
$\mathrm{Bin}(K,\rho_b)$ with $K=WL/4$.
Given $N$, the uniform tile set, within-strip shuffle, and Gaussian tensors
have $\rho_b$-independent laws.
Weighting each quenched gap estimate by
\[
w(N) = \frac{b_{0.02}(N)}{[b_{0.01}(N)+b_{0.03}(N)]/2}
\]
(with $b_p$ the $\mathrm{Bin}(K,p)$ mass) yields an exact finite-window
expectation identity at $\rho_b=0.02$ from the quenched log-growth response.
At each length, we split $1024$ independent windows equally between $1\%$ and
$3\%$ proposals and discard each window's first half.
The ratio of weighted mean gaps (numerator dispersed, denominator clustered,
equal to $\xi_c/\xi_d$) gives $1.048$ ($95\%$ interval $[1.025, 1.070]$) at
$L=128$ and $1.071$ ($95\%$ interval $[1.053, 1.090]$) at $L=256$.
Within-stratum whole-window bootstrapping sets both intervals, and both
predictions match the observed effect.

\paragraph{Two-hole purity (Table~\ref{tab:purity}).}
At $p=1$, a single-layer sweep with the hole legs left open computes the
two-hole vector $\Phi$. We use the same cylinder geometry with
$L_x=d_{\max}+4$, where $d_{\max}=12$ at $D=2$ and $10$ otherwise. The
widths are $2$--$14$ at $D=2$, $2$--$7$ at $D=3$, $2$--$4$ at $D=4$ and $2$
at $D=5$, with 150--4000 instances. A $2^W$-state transfer matrix computes
the annealed ratio $Z_{s,e}/Z_{e,e}$ exactly for $D\in\{2,3,4,5,9\}$ and
$W\le12$.

\paragraph{Decay lengths (Table~\ref{tab:xi}, Figure~\ref{fig:xi}).}
A column transfer matrix maps the virtual legs on one side of a cylinder
column to those on the other, using a wrap index for the periodic bond. It
has dimension $D^W$ for the amplitude and $D^{2W}$ for the norm, where it
acts on the double layer. Products of i.i.d.\ copies act on $k=3$ vectors
($k=2$ for the norm), reorthonormalized by a QR decomposition at every
step; the logarithms of the diagonal entries of the triangular factor yield
the top Lyapunov exponents. Each chain discards its first $30\%$ of steps.
The gap $\Delta$ is the mean across chains of each chain's mean
$\gamma_1-\gamma_2$, and its standard error is the spread of the chain
means. For the $D=2$ amplitude we use $10$ chains of $5000$ steps for
$W\le13$, $40$ chains of $1500$ to $700$ steps for $W=14$--$20$, and $32$
chains of $500$ and $450$ steps at $W=21$ and $22$, where $\xi=65\pm5$ and
$58\pm6$. Real entries use $10$ or $20$ chains of $5000$ or $1000$ steps,
while the norm and $D=3$ use $10$ or $20$ chains of $400$--$3000$ steps,
except at $D=3$, $W=9$, where $70$ supplemental $3000$-step chains were
combined with the $10$ initial chains ($n=80$ total), giving
$\Delta(9)=(9.63\pm0.88)\times10^{-4}$ ($\xi\approx1038$) in
Fig.~\ref{fig:xi}(a).
Discarding $50\%$ of each chain instead of $30\%$ moves no gap at $W\ge14$
by more than $1.4$ standard errors.

The analysis plan was fixed before the run. The primary statistic is
$g=\log_2(\xi(20)/\xi(10))$ for the amplitude at $D=2$, with a bootstrap
interval over chains, classified as local ($g\le0.25$), crossover
($0.25<g<0.6$), critical ($0.6\le g\le1.4$) or volume law ($g>1.4$). Two
validity gates were set: the norm at $D=2$ had to give
$\log_2(\xi(8)/\xi(4))\le0.25$, and the burn-in shift above had to stay
below two standard errors. Both passed, with the norm giving $-0.03$.
The primary amplitude statistic gives $g=1.06$ with a $90\%$ bootstrap
interval $[0.92,1.21]$. Over $4\le W\le20$ the complex amplitude fit is
$\Delta\propto W^{-1.03\pm0.01}$, and for real Gaussian entries
$W\Delta\approx0.44$. A
robustness statistic fixed at the same time, $\log_2(\xi(22)/\xi(11))$,
gives $1.02$ with interval $[0.80,1.27]$, also critical. Long-range
cross-ratios use the cylinder code above with $L_x=104$ and $d=1,\dots,100$
(400 instances per width; 200 at $W=18$), with rates fitted over
$d=20,\dots,100$.

Before production, the transfer code passed six tests:
\begin{itemize}
 \item a column with and without a hole matches a dense contraction to
 $10^{-16}$;
 \item $|\log Q|$ and $P$ agree sample by sample with the cylinder and
 purity codes above to $10^{-13}$;
 \item products of complex Ginibre matrices of size $n=16$ reproduce the
 exact exponents $\gamma_k=\psi(n-k+1)/2$~\cite{sm:abk} within one standard error;
 \item at $p=1$ the double-layer exponents are the sums
 $\gamma_i+\gamma_j$ of the single-layer ones, so both codes give the same
 first gap and the double layer gives a vanishing second gap;
 \item for the norm at $D=2$ the gap agrees with the cross-ratio rates of
 Table~\ref{tab:rates} to $1\%$ at $W=3,4$;
 \item $|\log Q|$ and $P$ are invariant under random gauges on internal
 bonds, including the wrap bond.
\end{itemize}
The production run (1034 jobs) executed on a remote compute node after
these checks; the execution record and source hashes are stored with the
code.

\paragraph{Replica second moments (Section~\ref{sec:quenched}).}
The two-copy and four-copy permutation models of
Lemmas~\ref{lem:replicaidentity} and~\ref{qn:lem:fourcopy} are evaluated
exactly by column transfer on cylinders of circumference $W$, with $2^W$
and $24^W$ column states and no sampling. Before production, the code
passed four tests:
\begin{itemize}
 \item on a six-site ring with two holes, Monte Carlo sampling over one
 tensor per chain with the other integrated exactly matches the replica
 sums for $\E Y$, $\E Y^2$ and $\E X$ ($|z|\le0.52$);
 \item column transfer agrees with brute-force summation on a
 $3\times2$ cylinder to $10^{-11}$;
 \item at $W=5$, after subtracting the single-site terms $D^{-4}$ and
 $6D^{-4}$, a two-point fit at $D=100,200$ recovers the cylinder
 column-tunneling terms $0.200$ and $1.199$ (expected $1/5$, $6/5$) and
 pair coefficients $2.07$ and $12.4$ (expected $2$, $12$, up to $O(D^{-7})$
 corrections);
 \item unit vectors in $\mathbb C^n$ reproduce the moments used for
 $c_2$ and $c_4$.
\end{itemize}
Table~\ref{tab:secondmoment} lists the bulk excess free energy per site at
$W=5$ and, on $4\times(N/4)$ cylinders with two holes, the lower bound of
Theorem~\ref{qn:thm:quenched}. On these cylinders $\log(\E Y^2/(\E Y)^2)$
grows linearly in $N$ with slope approaching the $W=4$ excess free energy
($0.100$ at $D=3$ and $0.0094$ at $D=5$). At $N=256$ the lower bound is
$0.78$ at $D=9$ and $3.5\times10^{-12}$ at $D=3$.
On a $4\times14$ cylinder at $D=3$ and $d=10$, the measured $\E(1-P)$
is about $0.68$ (Table~\ref{tab:purity}). Because $P$ depends only on the site
directions, the unit-vector lower bounds also apply to the Gaussian
ensemble. Proposition~\ref{qn:prop:unitvec} proves a torus version of this
unit-vector second-moment bound, with excess $C(D)D^{-6}$ per site and
$C(D)\to8$.

\begin{table}[tbp]
\caption{Replica second moments at $p=1$. The excess free energy is
compared with $4D^{-4}+8D^{-6}$ (Gaussian) and $8D^{-6}$ (unit vectors),
plus the column-tunneling term $0.8D^{-5}$ of a cylinder with $W=5$; at
$D=10$ these predict $4.16\times10^{-4}$ and $1.60\times10^{-5}$, and at
$D=20$ they predict $2.54\times10^{-5}$ and $3.75\times10^{-7}$; the
residuals are $O(D^{-7})$ cylinder corrections. The lower
bound is $(1-\E X/\E Y)^2(\E Y)^2/\E Y^2$ from the proof of
Theorem~\ref{qn:thm:quenched}, on $4\times(N/4)$ cylinders with two holes
at distance four.}
\label{tab:secondmoment}
\centering
\small
\begin{tabular}{@{}lcccc@{}}
\toprule
 & $D=3$ & $5$ & $10$ & $20$\\
\midrule
excess $f_4-2f_2$ per site, $W=5$ & 0.0823 & 0.00746 & $4.18\times10^{-4}$ & $2.54\times10^{-5}$\\
\quad unit site vectors & 0.0338 & 0.00108 & $1.79\times10^{-5}$ & $3.88\times10^{-7}$\\
\midrule
 & $D=3$ & $5$ & $9$ & \\
\midrule
lower bound on $\E(1-P)$, $N=64$ & $7.6\times10^{-4}$ & 0.43 & 0.91 & \\
\quad $N=256$ & $3.5\times10^{-12}$ & 0.071 & 0.78 & \\
\quad $N=256$, unit site vectors & $1.6\times10^{-6}$ & 0.44 & 0.95 & \\
\bottomrule
\end{tabular}
\end{table}

\paragraph{Validation.}
Before production, the cylinder codes passed six tests:
\begin{itemize}
 \item periodic transfer matches a dense einsum contraction;
 \item open-boundary mode reproduces an independent earlier code bit for
 bit;
 \item the prefix sweep satisfies the telescoping identity of
 Lemma~\ref{lem:telescope};
 \item swept cavities match an independent contraction with a hole and are
 Hermitian and positive semidefinite;
 \item $\log F(V)$ is invariant under a random gauge on internal bonds;
 \item a truncation ball covering the whole prefix returns the exact cavity.
\end{itemize}
The purity code was checked against a dense contraction (to $10^{-15}$),
and the transfer matrix against brute-force enumeration. The replica
identity of Lemma~\ref{lem:replicaidentity} was verified by comparing the
$Y$-weighted sample mean of $P$ with the exact ratio: $0.2803\pm0.0008$
against $0.2805$ at $D=3$, $W=2$. The cylinder runs used a 12-core
workstation; the purity runs (153 jobs) ran on a remote compute node after
validation, with the execution record and source hashes stored with the
code.

\subsection{Small-torus and cylinder frontier benchmarks}
\label{app:frontierbenchmarks}
\label{sec:frontiernumerics}
The small-torus experiments compare cavity truncation, plaquette GBP and worst-case exterior certificates on matched inputs.

For a fixed instance and an arbitrary partition $\mathcal B$ of its
virtual-index configurations, define the group weights
$W_B=\sum_{\omega\in B}w(\omega)$ and the grouped sign
$s_{\mathcal B}=Z/\sum_{B\in\mathcal B}|W_B|$. By the triangle inequality,
$s\le s_{\mathcal B}\le1$, and coarsening the partition can only increase
$s_{\mathcal B}$. Applying Proposition~\ref{prop:sampling} to the group
weights $W_B$ gives an optimal relative mean-square error of
$(s_{\mathcal B}^{-2}-1)/M$ for $M$ independent samples of whole groups,
achieved by $q(B)\propto|W_B|$ assuming exact evaluation of $W_B$. An
exponentially small $s$ can therefore coexist with a much larger grouped sign.
Suchsland et al.~\cite{sm:suchslandinterference} exploit a related grouping in
random unitary circuits; for their gate ensembles, contributions with distinct
interference supports are orthogonal in the circuit-averaged second moment.

Table~\ref{tab:groupedsign} compares five nested partitions across the same
$32$ i.i.d.\ complex Gaussian $3\times3$ square tori at $p=D=2$, with $Z$ checked
independently by summing the squared moduli of the physical amplitudes.
Combining two rows raises the median grouped sign $s_{\mathcal B}$ to $0.216$
at a cost of $507{,}904$ complex multiplications to build the two block
tables, after which evaluating a specified group weight costs a single
multiplication.

\begin{table*}[tbp]
\caption{Grouped complex signs on a $3\times3$ torus. Each cut bond retains
both virtual indices. The last two columns count complex multiplications per
input for a fixed dense, row-wise contraction starting from the site double
tensors; sampling a group from $q(B)\propto|W_B|$ would incur an additional
cost. Medians are computed from untruncated floating-point sums.}
\label{tab:groupedsign}
\centering\small
\begin{tabular}{@{}lrrrr@{}}
\toprule
Spatial blocks & Cut bonds & Median $s_{\mathcal B}$ &
\shortstack[r]{Products to\\build tables} & \shortstack[r]{Products\\per $W_B$}\\
\midrule
Individual sites                   &18& $0.000259$ & $0$        & 8\\
One dimer and one site per row      &15& $0.00141$  & $49{,}152$  & 5\\
Three complete rows                & 9& $0.0446$   & $245{,}760$ & 2\\
Two rows together, one row separate& 6& $0.216$    & $507{,}904$ & 1\\
Whole torus                        & 0& $1$        & $512{,}000$ & 0\\
\bottomrule
\end{tabular}
\end{table*}

The grouped-sign medians for Table~\ref{tab:groupedsign} are computed by
\path{grouped_sign_torus.py}, and \path{algorithmic_cavity.py}
implements the multiscale estimator in Theorem~\ref{thm:meanorder}.

\paragraph{Prefix decay and cross-ratios on cylinders.}
Conjecture~\ref{conj:M} can be tested directly by exact contraction on
cylinders of circumference $W\le10$ with traced top virtual legs
(Table~\ref{tab:prefix} in Section~\ref{app:numerics}). At $W=10$, the mean
trace-norm error in~\eqref{eq:apl} is $0.195,0.095,0.046,0.022$ at
$r=1,2,3,4$, a factor of about $0.48$ per unit radius ($\beta\approx0.73$).
At shared radii, the tabulated values for $W=6,8,10$ differ by at most
$0.001$. For the $p=1$ amplitude at $W=10$, the same trace-norm error falls
only from $0.52$ to $0.27$. On a $100$-site cylinder, the mean absolute log
error $\E|\log\widehat Z_r-\log Z|$ of the row-major norm algorithm drops from
$0.33$ at $r=1$ to $0.036$ at $r=4$. Table~\ref{tab:rates} measures
cross-ratios with both holes on the same row and all other sites active; for
this choice of $U$, the decay rate of $\E|\log Q_U|$ at $p=D=2$ is near
$1.07$ per site for $5\le W\le8$ (a correlation length below one lattice
spacing).

\paragraph{Plaquette belief propagation on matched tori.}
Tindall, Sommers and Kappen~\cite[Fig.~6 and App.~D]{sm:tindallgbp} tested
plaquette generalized belief propagation (GBP) on open $10\times10$ norm
networks with $p=2$, $D=3$ and real entries uniform on $[-\alpha,1-\alpha]$.
At each sampled $\alpha$ in $[0.34,0.66]$, including the zero-mean case, none
of their $100$ inputs met the convergence criterion.

We tested the same star and plaquette regions (R1) on $16$ zero-mean complex
Gaussian $4\times4$ tori with $p=D=2$, taking one input from the
exact-arithmetic test below and the first $15$ from the $L=4$ translation
experiment. We initialized messages uniformly, used principal complex roots,
and applied synchronous updates with weight $0.35$ on each new message. After
$3{,}000$ sweeps, the largest $\ell^1$ discrepancy between normalized complex
parent and child marginals ranged from $0.225$ to $2.36$ across the inputs.
Thus $0/16$ met the $10^{-7}$ tolerance, leaving no converged GBP estimate for
a paired norm-error comparison. As a control, a torus with a single
interacting plaquette met the same tolerance in $135$ sweeps, and its $\log Z$
agreed with direct summation of the squared physical amplitudes to within
$3\times10^{-14}$.

On those same $16$ Gaussian inputs, the row-major cavity estimator had mean
full-norm relative errors $|\widehat Z_r/Z-1|$ of $7.26\%$ and $2.03\%$ at
$r=2$ and $3$, while the dyadic order with a fixed origin gave $6.28\%$ and
$1.67\%$. On every input, the single-layer and double-layer reference
contractions agreed to relative error below $7.1\times10^{-15}$
(\path{plaquette_gbp_cavity_benchmark.py}).

\paragraph{Worst-case exterior certificates.}
Testing the stronger exterior-worst-case intervals of
Theorem~\ref{thm:radiusfloor} at bulk root $(6,6)$ across $16$ independent
$13\times13$ tori gives mean log-widths $\log(u_{i,r}/l_{i,r})$ of
$2.178\pm0.108$, $1.881\pm0.103$, $1.509\pm0.086$ and $0.946\pm0.047$ at
$r=0,1,2,3$ (floating-point diagnostics). These narrow steadily with $r$,
though at $r=3$ they remain too wide to certify a product of $N$ ratios on
large tori. On a single $4\times4$ torus (where half the roots still have open
cuts at $r=3$), exact integer arithmetic on the stored binary coordinates
certified relative error below $0.667$, compared with a realized error of
$0.242$ (rounded upward) against exact single-layer contraction.

\paragraph{Multiscale full-norm error and translation averaging.}
On small i.i.d.\ tori we compared the multiscale estimator $\widehat Z_r$ of
Theorem~\ref{thm:meanorder} directly against exact contraction. Across $48$
inputs at $L=5$, $r=2$, the sample means of $\sum_i|\log(R_{i,r}/R_i)|$ and
$|\log(\widehat Z_r/Z)|$ were $0.2634$ and $0.0682$, with mean signed
predictable drift $0.00335\pm0.00070$. Translation averaging
(Theorem~\ref{thm:translationrisk}) at $r=3$ lowered the sample mean relative
error from $2.265\%$ to $1.635\%$ across $96$ inputs at $L=4$ (paired
reduction $0.630\pm0.158$ percentage points) and from $2.808\%$ to $2.121\%$
across $32$ inputs at $L=5$ ($0.687\pm0.333$ percentage points, with $30$ of
$32$ inputs exhibiting both overestimates and underestimates across origins).

Taken together, these finite-size results indicate that the obstacle to
proving Conjecture~\ref{conj:M} is methodological rather than slow physical
decay, matching the width-independent boundary entanglement observed by Chen
et al.~\cite{sm:chen} at zero bias and contrasting sharply with the
$\xi\propto W$ critical scaling of $p=1$ amplitudes at the same bond dimension
$D=2$ (Table~\ref{tab:xi}).

\subsection{Summary tables and scaling}

\paragraph{Cross-ratio decay (Section~\ref{sec:ampnumerics}).}
For the $D=3$ amplitude the fitted mean absolute log cross-ratio decays
at about $0.02$ per site over $d\le10$, compared with $0.7$--$1.4$
for the $p=2$ norm.
Table~\ref{tab:rates} compares the mean cross-ratio $\E|\log Q_U(v,w)|$
(with $U$ all other sites) for the norm and the amplitude. For the norm,
the decay rate per site grows with $W$ and saturates at $D=2$. For the
amplitude it decreases with $W$, reaching about $0.02$ at $D=3$, where
$\E|\log Q|$ stays between $0.8$ and $1$ over ten sites. At $D=2$ the rate
appears to level off near $0.04$ for $W=6,7,8$, an effect of the short
fitting window that disappears on the longer cylinders of
Table~\ref{tab:xi}.

\begin{table}[tbp]
\caption{Decay rate per site of $\E|\log Q_U(v,w)|$, fitted over
$d=2,\dots,10$, on cylinders of circumference $W$; 300--600 samples per
entry (40 at $D=3$, $W=5$). Bootstrap errors are at most $0.01$, except
$0.02$ and $0.007$ for the two $D=3$, $W=5$ entries.}
\label{tab:rates}
\centering
\small
\begin{tabular}{@{}lccccccc@{}}
\toprule
 & $W=2$ & $3$ & $4$ & $5$ & $6$ & $7$ & $8$\\
\midrule
norm, $p=2$, $D=2$ & 0.759 & 0.920 & 1.018 & 1.052 & 1.071 & 1.072 & 1.064\\
amplitude, $p=1$, $D=2$ & 0.132 & 0.087 & 0.060 & 0.060 & 0.043 & 0.043 & 0.042\\
norm, $p=2$, $D=3$ & 0.678 & 0.985 & 1.325 & 1.40 & & & \\
amplitude, $p=1$, $D=3$ & 0.057 & 0.023 & 0.016 & 0.021 & & & \\
\bottomrule
\end{tabular}
\end{table}

\paragraph{Quenched and annealed purity.}
Table~\ref{tab:purity} compares the quenched mean $\E P$ with the exact
transfer-matrix annealed ratio $\E X/\E Y$ at distance $d=10$. The
quenched means lie $11$--$14\%$ below the annealed ratios at $D=3$ for
$W=3,\dots,7$, and within $3\%$ of them at $D=4$ for $W=3,4$. Because a finite
cylinder is quasi-one-dimensional, $\E P$ still grows with $d$, but its
slope falls geometrically in $W$ (at $D=3$, from $0.047$ per site at $W=2$
to $0.0074$ at $W=7$). By $W=12$ the annealed ratio is nearly independent
of $d$: about $0.07$, $0.011$, $0.0039$ and $3.2\times10^{-4}$ at
$D=3,4,5,9$, compared with $P=D^{-4}=0.012$, $0.0039$, $0.0016$ and
$1.5\times10^{-4}$ for a maximally entangled pair of holes. Quenched means
at $D=5$ were computed only at $W=2$. At $D=2$, below the replica
transition, the annealed ratio approaches one while the quenched purity
rises only slowly (about $0.70$ at $d=10$ for $W=10$--$14$).
Table~\ref{tab:xi} resolves the growth of the original-law amplitude decay
length over the cylinder circumferences tested at $D=2$.

\begin{table}[tbp]
\caption{Marginal purity of the $p=1$ two-hole state at distance $d=10$ on
cylinders of circumference $W$ and length $L_x=14$ for $D=3,4$ or
$L_x=16$ for $D=2$. Here $P=1$ is a product and $P=D^{-4}$ is
maximally entangled. Standard errors of the quenched means are at most
$0.005$; sample sizes are 150--4000.}
\label{tab:purity}
\centering
\small
\begin{tabular}{@{}lccccccc@{}}
\toprule
 & \multicolumn{5}{c}{$D=3$} & \multicolumn{2}{c}{$D=4$}\\
\cmidrule(lr){2-6}\cmidrule(l){7-8}
 & $W=3$ & $4$ & $5$ & $6$ & $7$ & $W=3$ & $4$\\
\midrule
quenched $\E P$ & 0.504 & 0.322 & 0.214 & 0.156 & 0.120 & 0.218 & 0.084\\
annealed $\E X/\E Y$ & 0.579 & 0.362 & 0.242 & 0.176 & 0.140 & 0.224 & 0.086\\
\midrule
 & \multicolumn{5}{c}{$D=2$} & \multicolumn{2}{c}{}\\
\cmidrule(lr){2-6}
 & $W=4$ & $6$ & $8$ & $10$ & $12$ & & \\
\midrule
quenched $\E P$ & 0.859 & 0.784 & 0.740 & 0.719 & 0.702 & & \\
annealed $\E X/\E Y$ & 0.989 & 0.988 & 0.989 & 0.990 & 0.991 & & \\
\bottomrule
\end{tabular}
\end{table}

\paragraph{Typical and mean cross-ratios.}
The Lyapunov gap $\Delta(W)$ of Section~\ref{sec:ampnumerics} is the decay
rate of the typical cross-ratio. Fitted over $d=20,\dots,100$, the decay
rate of $\exp\E\log|\log Q|$ agrees with $\Delta(W)$ within errors for
every $W$ from $4$ to $18$, as does half the decay rate of the purity
deficit $1-P$. The mean $\E|\log Q|$ decays more slowly, at about $0.24/W$
per site, because the decay fluctuates from sample to sample. Over
$d\le10$ these rates are not yet reached, explaining the apparent plateau
in Table~\ref{tab:rates}.

\begin{table}[tbp]
\caption{Lyapunov decay lengths on cylinders of circumference $W$, with
complex Gaussian entries unless marked real. Relative standard errors of
$\xi$ are $1$--$5\%$ for the amplitude at $D=2$ ($3$--$9\%$ for real entries
at $W\ge12$), $3$--$13\%$ for $D=3$ at $W\le8$ and $20\%$ at $W=10$, and
below $0.3\%$ for the norm. At $D=3$, $W=12$ the gap is within two
standard errors of zero, and the entry is the corresponding lower bound.
The lower block gives $W$ times the gap and times the decay rates of
$\exp\E\log|\log Q|$ and $\E|\log Q|$ fitted over $d=20,\dots,100$, from
400 instances per width (200 at $W=18$); their standard errors are
$0.007$--$0.029$.}
\label{tab:xi}
\centering
\small
\setlength{\tabcolsep}{4.5pt}
\begin{tabular}{@{}lcccccccccc@{}}
\toprule
 & $W=2$ & $4$ & $6$ & $8$ & $10$ & $12$ & $14$ & $16$ & $18$ & $20$\\
\midrule
\multicolumn{11}{@{}l}{decay length $\xi=1/\Delta$}\\
\quad amplitude, $D=2$ & 4.8 & 10.1 & 15.2 & 21.3 & 25.7 & 30.5 & 39.0 & 41.9 & 46.8 & 53.5\\
\quad amplitude, $D=2$, real & 4.0 & 8.6 & 13.6 & 18.0 & 24.1 & 26.5 & 32.4 & 30.9 & 36.5 & \\
\quad amplitude, $D=3$ & 13.5 & 64 & 188 & 392 & 1500 & $>1900$ & & & & \\
\quad norm, $D=2$ & 1.25 & 0.99 & 0.97 & 0.97 & & & & & & \\
\midrule
\multicolumn{11}{@{}l}{amplitude, $D=2$: rates times $W$}\\
\quad $W\Delta$ & 0.416 & 0.397 & 0.395 & 0.376 & 0.389 & 0.394 & 0.359 & 0.381 & 0.384 & 0.374\\
\quad typical $|\log Q|$ & & 0.396 & 0.399 & 0.401 & 0.401 & 0.394 & 0.381 & 0.362 & 0.377 & \\
\quad mean $|\log Q|$ & & 0.235 & 0.239 & 0.243 & 0.238 & 0.253 & 0.214 & 0.235 & 0.235 & \\
\bottomrule
\end{tabular}
\end{table}

\paragraph{Data for Conjecture~\ref{conj:M} (Section~\ref{sec:frontiernumerics}).}
Table~\ref{tab:prefix} reports the left side of~\eqref{eq:apl} at
$p=D=2$, computed by exact contraction. The geometry is a cylinder of
circumference $W$ whose top virtual legs are traced. This reproduces the
prefix geometry of the torus except in the last row, since the sites
above row $0$ on the torus come after it in the order. Radii, bulk
averages and instance counts are as in the paragraph on actual-prefix
cavities above.

\begin{table}[tbp]
\caption{Actual-prefix locality at $p=D=2$ on cylinders of circumference
$W$ with traced top legs. Standard errors of the first three rows are at
most $1\%$ of each entry for $W=6,8$ and $2\%$ for $W=10$; the other rows
are means over the same instances. The last row repeats the first quantity
with every site measured.}
\label{tab:prefix}
\centering
\small
\begin{tabular}{@{}lcccc@{}}
\toprule
 & $r=1$ & $2$ & $3$ & $4$\\
\midrule
$\E\|\hat\rho_{v_i}[U_i]-\hat\rho_{v_i}[U_i\cap B_r]\|_1$, $W=6$ & 0.195 & 0.094 & & \\
\phantom{$\E\|\hat\rho_{v_i}[U_i]-\hat\rho_{v_i}[U_i\cap B_r]\|_1$,} $W=8$ & 0.196 & 0.095 & 0.046 & \\
\phantom{$\E\|\hat\rho_{v_i}[U_i]-\hat\rho_{v_i}[U_i\cap B_r]\|_1$,} $W=10$ & 0.195 & 0.095 & 0.046 & 0.022\\
worst column, $W=10$ & 0.235 & 0.113 & 0.053 & 0.026\\
$\E|\log R_{i,r}-\log R_i|$, $W=10$ & 0.031 & 0.015 & 0.0075 & 0.0035\\
$\E|\log\widehat Z_r-\log Z|$, $W=10$, $N=100$ & 0.33 & 0.18 & 0.073 & 0.036\\
\midrule
amplitude ($p=1$) for contrast, $W=10$ & 0.52 & 0.40 & 0.32 & 0.27\\
\bottomrule
\end{tabular}
\end{table}

The distance decays by a factor of about $0.48$ per unit radius, so
$\beta\approx0.73$, and it agrees across $W=6,8,10$ to two or three
digits. The worst column is the last one in each row, whose right
neighbor wraps into the prefix. It is about $20\%$ higher and decays at
the same rate. The log-ratio error is an order of magnitude below the
bound $2\,\E\|\cdot\|_1$ of Lemma~\ref{lem:probe}. Over the whole cylinder
the algorithm's error halves with each unit of radius.

\subsection{Paired noisy-readout pilot at \texorpdfstring{$D=2$}{D=2}}
\label{app:readoutpilot}

On a $6\times6$ cylinder periodic along each row, with separately
traced top and bottom legs, take the root at row and column $(3,3)$
in zero-based coordinates. Its row-major prefix has $21$ sites.
Prescribe report zero throughout, and use the same $64$ independent
Gaussian tensor samples at every $q$. The mean full trace-norm errors
from direct contraction are
\[
\begin{array}{c|ccc}
  r & q=0 & q=1/(1+e^2) & q=1/2\\ \hline
  1 & .4787 & .3289 & .1935\\
  2 & .3873 & .2094 & .0941
\end{array}
\]
At $r=2$, moving from $q=0$ to $q=1/2$ reduces the error in $63$
of $64$ pairs. The mean reduction is $.2932$, with a paired
$95\%$ percentile bootstrap interval $[.2600,.3282]$ from $10\,000$
resamples. The two radii test a finite-prefix effect; the four-width
sweep in Section~\ref{app:readout-diagnostics} extends this comparison across
radii and widths up to $W=12$.
The tensor samples, contraction checks and paired resampling are reproduced
by \path{readout_prefix_pilot.py}.

%

\begin{thebibliography}{37}%
\makeatletter
\providecommand \@ifxundefined [1]{%
 \@ifx{#1\undefined}
}%
\providecommand \@ifnum [1]{%
 \ifnum #1\expandafter \@firstoftwo
 \else \expandafter \@secondoftwo
 \fi
}%
\providecommand \@ifx [1]{%
 \ifx #1\expandafter \@firstoftwo
 \else \expandafter \@secondoftwo
 \fi
}%
\providecommand \natexlab [1]{#1}%
\providecommand \enquote  [1]{``#1''}%
\providecommand \bibnamefont  [1]{#1}%
\providecommand \bibfnamefont [1]{#1}%
\providecommand \citenamefont [1]{#1}%
\providecommand \href@noop [0]{\@secondoftwo}%
\providecommand \href [0]{\begingroup \@sanitize@url \@href}%
\providecommand \@href[1]{\@@startlink{#1}\@@href}%
\providecommand \@@href[1]{\endgroup#1\@@endlink}%
\providecommand \@sanitize@url [0]{\catcode `\\12\catcode `\$12\catcode
  `\&12\catcode `\#12\catcode `\^12\catcode `\_12\catcode `\%12\relax}%
\providecommand \@@startlink[1]{}%
\providecommand \@@endlink[0]{}%
\providecommand \url  [0]{\begingroup\@sanitize@url \@url }%
\providecommand \@url [1]{\endgroup\@href {#1}{\urlprefix }}%
\providecommand \urlprefix  [0]{URL }%
\providecommand \Eprint [0]{\href }%
\providecommand \doibase [0]{https://doi.org/}%
\providecommand \selectlanguage [0]{\@gobble}%
\providecommand \bibinfo  [0]{\@secondoftwo}%
\providecommand \bibfield  [0]{\@secondoftwo}%
\providecommand \translation [1]{[#1]}%
\providecommand \BibitemOpen [0]{}%
\providecommand \bibitemStop [0]{}%
\providecommand \bibitemNoStop [0]{.\EOS\space}%
\providecommand \EOS [0]{\spacefactor3000\relax}%
\providecommand \BibitemShut  [1]{\csname bibitem#1\endcsname}%
\let\auto@bib@innerbib\@empty
\bibitem [{\citenamefont {Verstraete}\ and\ \citenamefont
  {Cirac}(2004)}]{peps2004}%
  \BibitemOpen
  \bibfield  {author} {\bibinfo {author} {\bibfnamefont {F.}~\bibnamefont
  {Verstraete}}\ and\ \bibinfo {author} {\bibfnamefont {J.~I.}\ \bibnamefont
  {Cirac}},\ }\href@noop {} {\bibinfo {title} {{Renormalization algorithms for
  quantum-many body systems in two and higher dimensions}}} (\bibinfo {year}
  {2004}),\ \Eprint {https://arxiv.org/abs/cond-mat/0407066}
  {arXiv:cond-mat/0407066} \BibitemShut {NoStop}%
\bibitem [{\citenamefont {Schuch}\ \emph {et~al.}(2007)\citenamefont {Schuch},
  \citenamefont {Wolf}, \citenamefont {Verstraete},\ and\ \citenamefont
  {Cirac}}]{schuch}%
  \BibitemOpen
  \bibfield  {author} {\bibinfo {author} {\bibfnamefont {N.}~\bibnamefont
  {Schuch}}, \bibinfo {author} {\bibfnamefont {M.~M.}\ \bibnamefont {Wolf}},
  \bibinfo {author} {\bibfnamefont {F.}~\bibnamefont {Verstraete}},\ and\
  \bibinfo {author} {\bibfnamefont {J.~I.}\ \bibnamefont {Cirac}},\ }\bibfield
  {title} {\bibinfo {title} {{Computational complexity of projected entangled
  pair states}},\ }\href@noop {} {\bibfield  {journal} {\bibinfo  {journal}
  {Phys. Rev. Lett.}\ }\textbf {\bibinfo {volume} {98}},\ \bibinfo {pages}
  {140506} (\bibinfo {year} {2007})},\ \Eprint
  {https://arxiv.org/abs/quant-ph/0611050} {arXiv:quant-ph/0611050}
  \BibitemShut {NoStop}%
\bibitem [{\citenamefont {Harley}\ \emph {et~al.}(2025)\citenamefont {Harley},
  \citenamefont {Witteveen},\ and\ \citenamefont {Malz}}]{harley}%
  \BibitemOpen
  \bibfield  {author} {\bibinfo {author} {\bibfnamefont {D.}~\bibnamefont
  {Harley}}, \bibinfo {author} {\bibfnamefont {F.}~\bibnamefont {Witteveen}},\
  and\ \bibinfo {author} {\bibfnamefont {D.}~\bibnamefont {Malz}},\ }\href@noop
  {} {\bibinfo {title} {{Computational complexity of injective projected
  entangled pair states}}} (\bibinfo {year} {2025}),\ \Eprint
  {https://arxiv.org/abs/2509.19963} {arXiv:2509.19963} \BibitemShut {NoStop}%
\bibitem [{\citenamefont {Haferkamp}\ \emph {et~al.}(2020)\citenamefont
  {Haferkamp}, \citenamefont {Hangleiter}, \citenamefont {Eisert},\ and\
  \citenamefont {Gluza}}]{haferkamp}%
  \BibitemOpen
  \bibfield  {author} {\bibinfo {author} {\bibfnamefont {J.}~\bibnamefont
  {Haferkamp}}, \bibinfo {author} {\bibfnamefont {D.}~\bibnamefont
  {Hangleiter}}, \bibinfo {author} {\bibfnamefont {J.}~\bibnamefont {Eisert}},\
  and\ \bibinfo {author} {\bibfnamefont {M.}~\bibnamefont {Gluza}},\ }\bibfield
   {title} {\bibinfo {title} {{Contracting projected entangled pair states is
  average-case hard}},\ }\href@noop {} {\bibfield  {journal} {\bibinfo
  {journal} {Phys. Rev. Research}\ }\textbf {\bibinfo {volume} {2}},\ \bibinfo
  {pages} {013010} (\bibinfo {year} {2020})},\ \Eprint
  {https://arxiv.org/abs/1810.00738} {arXiv:1810.00738} \BibitemShut {NoStop}%
\bibitem [{\citenamefont {Lubasch}\ \emph {et~al.}(2014)\citenamefont
  {Lubasch}, \citenamefont {Cirac},\ and\ \citenamefont
  {Ba{\~n}uls}}]{lubaschenvironments}%
  \BibitemOpen
  \bibfield  {author} {\bibinfo {author} {\bibfnamefont {M.}~\bibnamefont
  {Lubasch}}, \bibinfo {author} {\bibfnamefont {J.~I.}\ \bibnamefont {Cirac}},\
  and\ \bibinfo {author} {\bibfnamefont {M.-C.}\ \bibnamefont {Ba{\~n}uls}},\
  }\bibfield  {title} {\bibinfo {title} {{Unifying projected entangled pair
  state contractions}},\ }\href {https://doi.org/10.1088/1367-2630/16/3/033014}
  {\bibfield  {journal} {\bibinfo  {journal} {New J. Phys.}\ }\textbf {\bibinfo
  {volume} {16}},\ \bibinfo {pages} {033014} (\bibinfo {year} {2014})},\
  \Eprint {https://arxiv.org/abs/1311.6696} {arXiv:1311.6696} \BibitemShut
  {NoStop}%
\bibitem [{\citenamefont {Alkabetz}\ and\ \citenamefont
  {Arad}(2021)}]{alkabetz}%
  \BibitemOpen
  \bibfield  {author} {\bibinfo {author} {\bibfnamefont {R.}~\bibnamefont
  {Alkabetz}}\ and\ \bibinfo {author} {\bibfnamefont {I.}~\bibnamefont
  {Arad}},\ }\bibfield  {title} {\bibinfo {title} {{Tensor networks contraction
  and the belief propagation algorithm}},\ }\href@noop {} {\bibfield  {journal}
  {\bibinfo  {journal} {Phys. Rev. Research}\ }\textbf {\bibinfo {volume}
  {3}},\ \bibinfo {pages} {023073} (\bibinfo {year} {2021})},\ \Eprint
  {https://arxiv.org/abs/2008.04433} {arXiv:2008.04433} \BibitemShut {NoStop}%
\bibitem [{\citenamefont {Tindall}\ and\ \citenamefont
  {Fishman}(2023)}]{tindallfishman}%
  \BibitemOpen
  \bibfield  {author} {\bibinfo {author} {\bibfnamefont {J.}~\bibnamefont
  {Tindall}}\ and\ \bibinfo {author} {\bibfnamefont {M.~T.}\ \bibnamefont
  {Fishman}},\ }\bibfield  {title} {\bibinfo {title} {{Gauging tensor networks
  with belief propagation}},\ }\href@noop {} {\bibfield  {journal} {\bibinfo
  {journal} {SciPost Phys.}\ }\textbf {\bibinfo {volume} {15}},\ \bibinfo
  {pages} {222} (\bibinfo {year} {2023})},\ \Eprint
  {https://arxiv.org/abs/2306.17837} {arXiv:2306.17837} \BibitemShut {NoStop}%
\bibitem [{\citenamefont {Anshu}\ \emph {et~al.}(2016)\citenamefont {Anshu},
  \citenamefont {Arad},\ and\ \citenamefont {Jain}}]{anshulocal}%
  \BibitemOpen
  \bibfield  {author} {\bibinfo {author} {\bibfnamefont {A.}~\bibnamefont
  {Anshu}}, \bibinfo {author} {\bibfnamefont {I.}~\bibnamefont {Arad}},\ and\
  \bibinfo {author} {\bibfnamefont {A.}~\bibnamefont {Jain}},\ }\bibfield
  {title} {\bibinfo {title} {{How local is the information in tensor networks
  of matrix product states or projected entangled pairs states}},\ }\href
  {https://doi.org/10.1103/PhysRevB.94.195143} {\bibfield  {journal} {\bibinfo
  {journal} {Phys. Rev. B}\ }\textbf {\bibinfo {volume} {94}},\ \bibinfo
  {pages} {195143} (\bibinfo {year} {2016})},\ \Eprint
  {https://arxiv.org/abs/1603.06049} {arXiv:1603.06049} \BibitemShut {NoStop}%
\bibitem [{\citenamefont {Schwarz}\ \emph {et~al.}(2017)\citenamefont
  {Schwarz}, \citenamefont {Buerschaper},\ and\ \citenamefont
  {Eisert}}]{schwarzlocal}%
  \BibitemOpen
  \bibfield  {author} {\bibinfo {author} {\bibfnamefont {M.}~\bibnamefont
  {Schwarz}}, \bibinfo {author} {\bibfnamefont {O.}~\bibnamefont
  {Buerschaper}},\ and\ \bibinfo {author} {\bibfnamefont {J.}~\bibnamefont
  {Eisert}},\ }\bibfield  {title} {\bibinfo {title} {{Approximating local
  observables on projected entangled pair states}},\ }\href
  {https://doi.org/10.1103/PhysRevA.95.060102} {\bibfield  {journal} {\bibinfo
  {journal} {Phys. Rev. A}\ }\textbf {\bibinfo {volume} {95}},\ \bibinfo
  {pages} {060102(R)} (\bibinfo {year} {2017})},\ \Eprint
  {https://arxiv.org/abs/1606.06301} {arXiv:1606.06301} \BibitemShut {NoStop}%
\bibitem [{\citenamefont {Midha}\ and\ \citenamefont
  {Zhang}(2026)}]{midhazhang}%
  \BibitemOpen
  \bibfield  {author} {\bibinfo {author} {\bibfnamefont {S.}~\bibnamefont
  {Midha}}\ and\ \bibinfo {author} {\bibfnamefont {Y.~F.}\ \bibnamefont
  {Zhang}},\ }\bibfield  {title} {\bibinfo {title} {{Beyond belief propagation:
  cluster-corrected tensor network contraction with exponential convergence}},\
  }\href@noop {} {\bibfield  {journal} {\bibinfo  {journal} {PRX Quantum}\
  }\textbf {\bibinfo {volume} {7}},\ \bibinfo {pages} {033010} (\bibinfo {year}
  {2026})},\ \Eprint {https://arxiv.org/abs/2510.02290} {arXiv:2510.02290}
  \BibitemShut {NoStop}%
\bibitem [{\citenamefont {Midha}\ \emph {et~al.}(2026)\citenamefont {Midha},
  \citenamefont {Zhang}, \citenamefont {Malz}, \citenamefont {Abanin},\ and\
  \citenamefont {Gopalakrishnan}}]{midhabp}%
  \BibitemOpen
  \bibfield  {author} {\bibinfo {author} {\bibfnamefont {S.}~\bibnamefont
  {Midha}}, \bibinfo {author} {\bibfnamefont {Y.~F.}\ \bibnamefont {Zhang}},
  \bibinfo {author} {\bibfnamefont {D.}~\bibnamefont {Malz}}, \bibinfo {author}
  {\bibfnamefont {D.~A.}\ \bibnamefont {Abanin}},\ and\ \bibinfo {author}
  {\bibfnamefont {S.}~\bibnamefont {Gopalakrishnan}},\ }\href@noop {} {\bibinfo
  {title} {{Algorithmic locality of quantum tensor network belief
  propagation}}} (\bibinfo {year} {2026}),\ \bibinfo {note} {accepted in Phys.
  Rev. B},\ \Eprint {https://arxiv.org/abs/2604.21919} {arXiv:2604.21919}
  \BibitemShut {NoStop}%
\bibitem [{\citenamefont {Jiang}\ \emph {et~al.}(2025)\citenamefont {Jiang},
  \citenamefont {Chen}, \citenamefont {Schuch},\ and\ \citenamefont
  {Hangleiter}}]{jiang}%
  \BibitemOpen
  \bibfield  {author} {\bibinfo {author} {\bibfnamefont {J.}~\bibnamefont
  {Jiang}}, \bibinfo {author} {\bibfnamefont {J.}~\bibnamefont {Chen}},
  \bibinfo {author} {\bibfnamefont {N.}~\bibnamefont {Schuch}},\ and\ \bibinfo
  {author} {\bibfnamefont {D.}~\bibnamefont {Hangleiter}},\ }\bibfield  {title}
  {\bibinfo {title} {{Positive bias makes tensor-network contraction
  tractable}},\ }in\ \href@noop {} {\emph {\bibinfo {booktitle} {Proceedings of
  STOC}}}\ (\bibinfo {year} {2025})\ pp.\ \bibinfo {pages} {471--482},\ \Eprint
  {https://arxiv.org/abs/2410.05414} {arXiv:2410.05414} \BibitemShut {NoStop}%
\bibitem [{\citenamefont {Napp}\ \emph {et~al.}(2022)\citenamefont {Napp},
  \citenamefont {La~Placa}, \citenamefont {Dalzell}, \citenamefont
  {Brand{\~a}o},\ and\ \citenamefont {Harrow}}]{napp}%
  \BibitemOpen
  \bibfield  {author} {\bibinfo {author} {\bibfnamefont {J.~C.}\ \bibnamefont
  {Napp}}, \bibinfo {author} {\bibfnamefont {R.~L.}\ \bibnamefont {La~Placa}},
  \bibinfo {author} {\bibfnamefont {A.~M.}\ \bibnamefont {Dalzell}}, \bibinfo
  {author} {\bibfnamefont {F.~G. S.~L.}\ \bibnamefont {Brand{\~a}o}},\ and\
  \bibinfo {author} {\bibfnamefont {A.~W.}\ \bibnamefont {Harrow}},\ }\bibfield
   {title} {\bibinfo {title} {{Efficient classical simulation of random shallow
  2D quantum circuits}},\ }\href@noop {} {\bibfield  {journal} {\bibinfo
  {journal} {Phys. Rev. X}\ }\textbf {\bibinfo {volume} {12}},\ \bibinfo
  {pages} {021021} (\bibinfo {year} {2022})},\ \Eprint
  {https://arxiv.org/abs/2001.00021} {arXiv:2001.00021} \BibitemShut {NoStop}%
\bibitem [{\citenamefont {Bravyi}\ \emph {et~al.}(2021)\citenamefont {Bravyi},
  \citenamefont {Gosset},\ and\ \citenamefont {Movassagh}}]{bgm}%
  \BibitemOpen
  \bibfield  {author} {\bibinfo {author} {\bibfnamefont {S.}~\bibnamefont
  {Bravyi}}, \bibinfo {author} {\bibfnamefont {D.}~\bibnamefont {Gosset}},\
  and\ \bibinfo {author} {\bibfnamefont {R.}~\bibnamefont {Movassagh}},\
  }\bibfield  {title} {\bibinfo {title} {{Classical algorithms for quantum mean
  values}},\ }\href@noop {} {\bibfield  {journal} {\bibinfo  {journal} {Nat.
  Phys.}\ }\textbf {\bibinfo {volume} {17}},\ \bibinfo {pages} {337} (\bibinfo
  {year} {2021})},\ \Eprint {https://arxiv.org/abs/1909.11485}
  {arXiv:1909.11485} \BibitemShut {NoStop}%
\bibitem [{\citenamefont {Hayden}\ \emph {et~al.}(2016)\citenamefont {Hayden},
  \citenamefont {Nezami}, \citenamefont {Qi}, \citenamefont {Thomas},
  \citenamefont {Walter},\ and\ \citenamefont {Yang}}]{hayden}%
  \BibitemOpen
  \bibfield  {author} {\bibinfo {author} {\bibfnamefont {P.}~\bibnamefont
  {Hayden}}, \bibinfo {author} {\bibfnamefont {S.}~\bibnamefont {Nezami}},
  \bibinfo {author} {\bibfnamefont {X.-L.}\ \bibnamefont {Qi}}, \bibinfo
  {author} {\bibfnamefont {N.}~\bibnamefont {Thomas}}, \bibinfo {author}
  {\bibfnamefont {M.}~\bibnamefont {Walter}},\ and\ \bibinfo {author}
  {\bibfnamefont {Z.}~\bibnamefont {Yang}},\ }\bibfield  {title} {\bibinfo
  {title} {{Holographic duality from random tensor networks}},\ }\href@noop {}
  {\bibfield  {journal} {\bibinfo  {journal} {J. High Energy Phys.}\ }\textbf
  {\bibinfo {volume} {2016}}\bibfield  {number} {\bibinfo  {number} { (11)},\
  \bibinfo {pages} {009}},\ }\Eprint {https://arxiv.org/abs/1601.01694}
  {arXiv:1601.01694} \BibitemShut {NoStop}%
\bibitem [{\citenamefont {Vasseur}\ \emph {et~al.}(2019)\citenamefont
  {Vasseur}, \citenamefont {Potter}, \citenamefont {You},\ and\ \citenamefont
  {Ludwig}}]{vasseur}%
  \BibitemOpen
  \bibfield  {author} {\bibinfo {author} {\bibfnamefont {R.}~\bibnamefont
  {Vasseur}}, \bibinfo {author} {\bibfnamefont {A.~C.}\ \bibnamefont {Potter}},
  \bibinfo {author} {\bibfnamefont {Y.-Z.}\ \bibnamefont {You}},\ and\ \bibinfo
  {author} {\bibfnamefont {A.~W.~W.}\ \bibnamefont {Ludwig}},\ }\bibfield
  {title} {\bibinfo {title} {{Entanglement transitions from holographic random
  tensor networks}},\ }\href@noop {} {\bibfield  {journal} {\bibinfo  {journal}
  {Phys. Rev. B}\ }\textbf {\bibinfo {volume} {100}},\ \bibinfo {pages}
  {134203} (\bibinfo {year} {2019})},\ \Eprint
  {https://arxiv.org/abs/1807.07082} {arXiv:1807.07082} \BibitemShut {NoStop}%
\bibitem [{\citenamefont {Gonz\'alez-Garc\'ia}\ \emph
  {et~al.}(2024)\citenamefont {Gonz\'alez-Garc\'ia}, \citenamefont {Sang},
  \citenamefont {Hsieh}, \citenamefont {Boixo}, \citenamefont {Vidal},
  \citenamefont {Potter},\ and\ \citenamefont {Vasseur}}]{gonzalez}%
  \BibitemOpen
  \bibfield  {author} {\bibinfo {author} {\bibfnamefont {S.}~\bibnamefont
  {Gonz\'alez-Garc\'ia}}, \bibinfo {author} {\bibfnamefont {S.}~\bibnamefont
  {Sang}}, \bibinfo {author} {\bibfnamefont {T.~H.}\ \bibnamefont {Hsieh}},
  \bibinfo {author} {\bibfnamefont {S.}~\bibnamefont {Boixo}}, \bibinfo
  {author} {\bibfnamefont {G.}~\bibnamefont {Vidal}}, \bibinfo {author}
  {\bibfnamefont {A.~C.}\ \bibnamefont {Potter}},\ and\ \bibinfo {author}
  {\bibfnamefont {R.}~\bibnamefont {Vasseur}},\ }\bibfield  {title} {\bibinfo
  {title} {{Random insights into the complexity of two-dimensional tensor
  network calculations}},\ }\href@noop {} {\bibfield  {journal} {\bibinfo
  {journal} {Phys. Rev. B}\ }\textbf {\bibinfo {volume} {109}},\ \bibinfo
  {pages} {235102} (\bibinfo {year} {2024})},\ \Eprint
  {https://arxiv.org/abs/2307.11053} {arXiv:2307.11053} \BibitemShut {NoStop}%
\bibitem [{\citenamefont {Levy}\ and\ \citenamefont {Clark}(2021)}]{levyclark}%
  \BibitemOpen
  \bibfield  {author} {\bibinfo {author} {\bibfnamefont {R.}~\bibnamefont
  {Levy}}\ and\ \bibinfo {author} {\bibfnamefont {B.~K.}\ \bibnamefont
  {Clark}},\ }\href@noop {} {\bibinfo {title} {{Entanglement entropy
  transitions with random tensor networks}}} (\bibinfo {year} {2021}),\ \Eprint
  {https://arxiv.org/abs/2108.02225} {arXiv:2108.02225} \BibitemShut {NoStop}%
\bibitem [{\citenamefont {McGinley}\ \emph {et~al.}(2025)\citenamefont
  {McGinley}, \citenamefont {Ho},\ and\ \citenamefont {Malz}}]{mcginley}%
  \BibitemOpen
  \bibfield  {author} {\bibinfo {author} {\bibfnamefont {M.}~\bibnamefont
  {McGinley}}, \bibinfo {author} {\bibfnamefont {W.~W.}\ \bibnamefont {Ho}},\
  and\ \bibinfo {author} {\bibfnamefont {D.}~\bibnamefont {Malz}},\ }\bibfield
  {title} {\bibinfo {title} {{Measurement-induced entanglement and complexity
  in random constant-depth 2D quantum circuits}},\ }\href@noop {} {\bibfield
  {journal} {\bibinfo  {journal} {Phys. Rev. X}\ }\textbf {\bibinfo {volume}
  {15}},\ \bibinfo {pages} {021059} (\bibinfo {year} {2025})},\ \Eprint
  {https://arxiv.org/abs/2410.23248} {arXiv:2410.23248} \BibitemShut {NoStop}%
\bibitem [{\citenamefont {Troyer}\ and\ \citenamefont {Wiese}(2005)}]{troyer}%
  \BibitemOpen
  \bibfield  {author} {\bibinfo {author} {\bibfnamefont {M.}~\bibnamefont
  {Troyer}}\ and\ \bibinfo {author} {\bibfnamefont {U.-J.}\ \bibnamefont
  {Wiese}},\ }\bibfield  {title} {\bibinfo {title} {{Computational complexity
  and fundamental limitations to fermionic quantum Monte Carlo simulations}},\
  }\href@noop {} {\bibfield  {journal} {\bibinfo  {journal} {Phys. Rev. Lett.}\
  }\textbf {\bibinfo {volume} {94}},\ \bibinfo {pages} {170201} (\bibinfo
  {year} {2005})},\ \Eprint {https://arxiv.org/abs/cond-mat/0408370}
  {arXiv:cond-mat/0408370} \BibitemShut {NoStop}%
\bibitem [{\citenamefont {Hangleiter}\ \emph {et~al.}(2020)\citenamefont
  {Hangleiter}, \citenamefont {Roth}, \citenamefont {Nagaj},\ and\
  \citenamefont {Eisert}}]{hangleiter}%
  \BibitemOpen
  \bibfield  {author} {\bibinfo {author} {\bibfnamefont {D.}~\bibnamefont
  {Hangleiter}}, \bibinfo {author} {\bibfnamefont {I.}~\bibnamefont {Roth}},
  \bibinfo {author} {\bibfnamefont {D.}~\bibnamefont {Nagaj}},\ and\ \bibinfo
  {author} {\bibfnamefont {J.}~\bibnamefont {Eisert}},\ }\bibfield  {title}
  {\bibinfo {title} {{Easing the Monte Carlo sign problem}},\ }\href@noop {}
  {\bibfield  {journal} {\bibinfo  {journal} {Sci. Adv.}\ }\textbf {\bibinfo
  {volume} {6}},\ \bibinfo {pages} {eabb8341} (\bibinfo {year} {2020})},\
  \Eprint {https://arxiv.org/abs/1906.02309} {arXiv:1906.02309} \BibitemShut
  {NoStop}%
\bibitem [{\citenamefont {Chen}\ \emph {et~al.}(2025)\citenamefont {Chen},
  \citenamefont {Jiang}, \citenamefont {Hangleiter},\ and\ \citenamefont
  {Schuch}}]{chen}%
  \BibitemOpen
  \bibfield  {author} {\bibinfo {author} {\bibfnamefont {J.}~\bibnamefont
  {Chen}}, \bibinfo {author} {\bibfnamefont {J.}~\bibnamefont {Jiang}},
  \bibinfo {author} {\bibfnamefont {D.}~\bibnamefont {Hangleiter}},\ and\
  \bibinfo {author} {\bibfnamefont {N.}~\bibnamefont {Schuch}},\ }\bibfield
  {title} {\bibinfo {title} {{Sign problem in tensor network contraction}},\
  }\href@noop {} {\bibfield  {journal} {\bibinfo  {journal} {PRX Quantum}\
  }\textbf {\bibinfo {volume} {6}},\ \bibinfo {pages} {010312} (\bibinfo {year}
  {2025})},\ \Eprint {https://arxiv.org/abs/2404.19023} {arXiv:2404.19023}
  \BibitemShut {NoStop}%
\bibitem [{\citenamefont {Ferris}\ and\ \citenamefont
  {Vidal}(2012)}]{ferrisvidal}%
  \BibitemOpen
  \bibfield  {author} {\bibinfo {author} {\bibfnamefont {A.~J.}\ \bibnamefont
  {Ferris}}\ and\ \bibinfo {author} {\bibfnamefont {G.}~\bibnamefont {Vidal}},\
  }\bibfield  {title} {\bibinfo {title} {{Perfect sampling with unitary tensor
  networks}},\ }\href@noop {} {\bibfield  {journal} {\bibinfo  {journal} {Phys.
  Rev. B}\ }\textbf {\bibinfo {volume} {85}},\ \bibinfo {pages} {165146}
  (\bibinfo {year} {2012})},\ \Eprint {https://arxiv.org/abs/1201.3974}
  {arXiv:1201.3974} \BibitemShut {NoStop}%
\bibitem [{\citenamefont {Koteck\'y}\ and\ \citenamefont {Preiss}(1986)}]{kp}%
  \BibitemOpen
  \bibfield  {author} {\bibinfo {author} {\bibfnamefont {R.}~\bibnamefont
  {Koteck\'y}}\ and\ \bibinfo {author} {\bibfnamefont {D.}~\bibnamefont
  {Preiss}},\ }\bibfield  {title} {\bibinfo {title} {{Cluster expansion for
  abstract polymer models}},\ }\href@noop {} {\bibfield  {journal} {\bibinfo
  {journal} {Commun. Math. Phys.}\ }\textbf {\bibinfo {volume} {103}},\
  \bibinfo {pages} {491} (\bibinfo {year} {1986})}\BibitemShut {NoStop}%
\bibitem [{\citenamefont {Weitz}(2006)}]{weitz}%
  \BibitemOpen
  \bibfield  {author} {\bibinfo {author} {\bibfnamefont {D.}~\bibnamefont
  {Weitz}},\ }\bibfield  {title} {\bibinfo {title} {{Counting independent sets
  up to the tree threshold}},\ }in\ \href@noop {} {\emph {\bibinfo {booktitle}
  {Proceedings of STOC}}}\ (\bibinfo {year} {2006})\ pp.\ \bibinfo {pages}
  {140--149}\BibitemShut {NoStop}%
\bibitem [{\citenamefont {Markov}\ and\ \citenamefont {Shi}(2008)}]{markovshi}%
  \BibitemOpen
  \bibfield  {author} {\bibinfo {author} {\bibfnamefont {I.~L.}\ \bibnamefont
  {Markov}}\ and\ \bibinfo {author} {\bibfnamefont {Y.}~\bibnamefont {Shi}},\
  }\bibfield  {title} {\bibinfo {title} {{Simulating quantum computation by
  contracting tensor networks}},\ }\href@noop {} {\bibfield  {journal}
  {\bibinfo  {journal} {SIAM J. Comput.}\ }\textbf {\bibinfo {volume} {38}},\
  \bibinfo {pages} {963} (\bibinfo {year} {2008})}\BibitemShut {NoStop}%
\bibitem [{\citenamefont {Boixo}\ \emph {et~al.}(2018)\citenamefont {Boixo},
  \citenamefont {Isakov}, \citenamefont {Smelyanskiy}, \citenamefont {Babbush},
  \citenamefont {Ding}, \citenamefont {Jiang}, \citenamefont {Bremner},
  \citenamefont {Martinis},\ and\ \citenamefont {Neven}}]{boixosampling}%
  \BibitemOpen
  \bibfield  {author} {\bibinfo {author} {\bibfnamefont {S.}~\bibnamefont
  {Boixo}}, \bibinfo {author} {\bibfnamefont {S.~V.}\ \bibnamefont {Isakov}},
  \bibinfo {author} {\bibfnamefont {V.~N.}\ \bibnamefont {Smelyanskiy}},
  \bibinfo {author} {\bibfnamefont {R.}~\bibnamefont {Babbush}}, \bibinfo
  {author} {\bibfnamefont {N.}~\bibnamefont {Ding}}, \bibinfo {author}
  {\bibfnamefont {Z.}~\bibnamefont {Jiang}}, \bibinfo {author} {\bibfnamefont
  {M.~J.}\ \bibnamefont {Bremner}}, \bibinfo {author} {\bibfnamefont {J.~M.}\
  \bibnamefont {Martinis}},\ and\ \bibinfo {author} {\bibfnamefont
  {H.}~\bibnamefont {Neven}},\ }\bibfield  {title} {\bibinfo {title}
  {{Characterizing quantum supremacy in near-term devices}},\ }\href
  {https://doi.org/10.1038/s41567-018-0124-x} {\bibfield  {journal} {\bibinfo
  {journal} {Nat. Phys.}\ }\textbf {\bibinfo {volume} {14}},\ \bibinfo {pages}
  {595} (\bibinfo {year} {2018})},\ \Eprint {https://arxiv.org/abs/1608.00263}
  {arXiv:1608.00263} \BibitemShut {NoStop}%
\bibitem [{\citenamefont {Vieijra}\ \emph {et~al.}(2021)\citenamefont
  {Vieijra}, \citenamefont {Haegeman}, \citenamefont {Verstraete},\ and\
  \citenamefont {Vanderstraeten}}]{vieijra}%
  \BibitemOpen
  \bibfield  {author} {\bibinfo {author} {\bibfnamefont {T.}~\bibnamefont
  {Vieijra}}, \bibinfo {author} {\bibfnamefont {J.}~\bibnamefont {Haegeman}},
  \bibinfo {author} {\bibfnamefont {F.}~\bibnamefont {Verstraete}},\ and\
  \bibinfo {author} {\bibfnamefont {L.}~\bibnamefont {Vanderstraeten}},\
  }\bibfield  {title} {\bibinfo {title} {{Direct sampling of projected
  entangled-pair states}},\ }\href
  {https://doi.org/10.1103/PhysRevB.104.235141} {\bibfield  {journal} {\bibinfo
   {journal} {Phys. Rev. B}\ }\textbf {\bibinfo {volume} {104}},\ \bibinfo
  {pages} {235141} (\bibinfo {year} {2021})},\ \Eprint
  {https://arxiv.org/abs/2109.07356} {arXiv:2109.07356} \BibitemShut {NoStop}%
\bibitem [{\citenamefont {Eldar}\ and\ \citenamefont
  {Mehraban}(2018)}]{eldarmehraban}%
  \BibitemOpen
  \bibfield  {author} {\bibinfo {author} {\bibfnamefont {L.}~\bibnamefont
  {Eldar}}\ and\ \bibinfo {author} {\bibfnamefont {S.}~\bibnamefont
  {Mehraban}},\ }\bibfield  {title} {\bibinfo {title} {{Approximating the
  permanent of a random matrix with vanishing mean}},\ }in\ \href@noop {}
  {\emph {\bibinfo {booktitle} {Proceedings of FOCS}}}\ (\bibinfo {year}
  {2018})\ pp.\ \bibinfo {pages} {23--34},\ \Eprint
  {https://arxiv.org/abs/1711.09457} {arXiv:1711.09457} \BibitemShut {NoStop}%
\bibitem [{\citenamefont {Onsager}(1944)}]{onsager}%
  \BibitemOpen
  \bibfield  {author} {\bibinfo {author} {\bibfnamefont {L.}~\bibnamefont
  {Onsager}},\ }\bibfield  {title} {\bibinfo {title} {{Crystal statistics. I. A
  two-dimensional model with an order-disorder transition}},\ }\href@noop {}
  {\bibfield  {journal} {\bibinfo  {journal} {Phys. Rev.}\ }\textbf {\bibinfo
  {volume} {65}},\ \bibinfo {pages} {117} (\bibinfo {year} {1944})}\BibitemShut
  {NoStop}%
\bibitem [{\citenamefont {Maciejewski}\ \emph {et~al.}(2020)\citenamefont
  {Maciejewski}, \citenamefont {Zimbor{\'a}s},\ and\ \citenamefont
  {Oszmaniec}}]{maciejewskireadout}%
  \BibitemOpen
  \bibfield  {author} {\bibinfo {author} {\bibfnamefont {F.~B.}\ \bibnamefont
  {Maciejewski}}, \bibinfo {author} {\bibfnamefont {Z.}~\bibnamefont
  {Zimbor{\'a}s}},\ and\ \bibinfo {author} {\bibfnamefont {M.}~\bibnamefont
  {Oszmaniec}},\ }\bibfield  {title} {\bibinfo {title} {{Mitigation of readout
  noise in near-term quantum devices by classical post-processing based on
  detector tomography}},\ }\href {https://doi.org/10.22331/q-2020-04-24-257}
  {\bibfield  {journal} {\bibinfo  {journal} {Quantum}\ }\textbf {\bibinfo
  {volume} {4}},\ \bibinfo {pages} {257} (\bibinfo {year} {2020})},\ \Eprint
  {https://arxiv.org/abs/1907.08518} {arXiv:1907.08518} \BibitemShut {NoStop}%
\bibitem [{\citenamefont {Bremner}\ \emph {et~al.}(2017)\citenamefont
  {Bremner}, \citenamefont {Montanaro},\ and\ \citenamefont
  {Shepherd}}]{bremnerreadout}%
  \BibitemOpen
  \bibfield  {author} {\bibinfo {author} {\bibfnamefont {M.~J.}\ \bibnamefont
  {Bremner}}, \bibinfo {author} {\bibfnamefont {A.}~\bibnamefont {Montanaro}},\
  and\ \bibinfo {author} {\bibfnamefont {D.~J.}\ \bibnamefont {Shepherd}},\
  }\bibfield  {title} {\bibinfo {title} {{Achieving quantum supremacy with
  sparse and noisy commuting quantum computations}},\ }\href
  {https://doi.org/10.22331/q-2017-04-25-8} {\bibfield  {journal} {\bibinfo
  {journal} {Quantum}\ }\textbf {\bibinfo {volume} {1}},\ \bibinfo {pages} {8}
  (\bibinfo {year} {2017})},\ \Eprint {https://arxiv.org/abs/1610.01808}
  {arXiv:1610.01808} \BibitemShut {NoStop}%
\bibitem [{\citenamefont {Kelman}\ \emph {et~al.}(2024)\citenamefont {Kelman},
  \citenamefont {Borla}, \citenamefont {Gomelski}, \citenamefont {Elyovich},
  \citenamefont {Roose}, \citenamefont {Emonts},\ and\ \citenamefont
  {Zohar}}]{kelmanggpeps}%
  \BibitemOpen
  \bibfield  {author} {\bibinfo {author} {\bibfnamefont {A.}~\bibnamefont
  {Kelman}}, \bibinfo {author} {\bibfnamefont {U.}~\bibnamefont {Borla}},
  \bibinfo {author} {\bibfnamefont {I.}~\bibnamefont {Gomelski}}, \bibinfo
  {author} {\bibfnamefont {J.}~\bibnamefont {Elyovich}}, \bibinfo {author}
  {\bibfnamefont {G.}~\bibnamefont {Roose}}, \bibinfo {author} {\bibfnamefont
  {P.}~\bibnamefont {Emonts}},\ and\ \bibinfo {author} {\bibfnamefont
  {E.}~\bibnamefont {Zohar}},\ }\bibfield  {title} {\bibinfo {title} {{Gauged
  Gaussian projected entangled pair states: A high dimensional tensor network
  formulation for lattice gauge theories}},\ }\href
  {https://doi.org/10.1103/PhysRevD.110.054511} {\bibfield  {journal} {\bibinfo
   {journal} {Phys. Rev. D}\ }\textbf {\bibinfo {volume} {110}},\ \bibinfo
  {pages} {054511} (\bibinfo {year} {2024})},\ \Eprint
  {https://arxiv.org/abs/2404.13123} {arXiv:2404.13123} \BibitemShut {NoStop}%
\bibitem [{\citenamefont {Kelman}\ \emph {et~al.}(2026)\citenamefont {Kelman},
  \citenamefont {Roose}, \citenamefont {Emonts},\ and\ \citenamefont
  {Zohar}}]{kelmansidestepping}%
  \BibitemOpen
  \bibfield  {author} {\bibinfo {author} {\bibfnamefont {A.}~\bibnamefont
  {Kelman}}, \bibinfo {author} {\bibfnamefont {G.}~\bibnamefont {Roose}},
  \bibinfo {author} {\bibfnamefont {P.}~\bibnamefont {Emonts}},\ and\ \bibinfo
  {author} {\bibfnamefont {E.}~\bibnamefont {Zohar}},\ }\href@noop {} {\bibinfo
  {title} {{Sidestepping the sign problem with tensor networks for lattice
  gauge theory}}} (\bibinfo {year} {2026}),\ \Eprint
  {https://arxiv.org/abs/2611.35237} {arXiv:2611.35237} \BibitemShut {NoStop}%
\bibitem [{\citenamefont {Lancien}\ and\ \citenamefont
  {P\'erez-Garc\'ia}(2022)}]{lancien}%
  \BibitemOpen
  \bibfield  {author} {\bibinfo {author} {\bibfnamefont {C.}~\bibnamefont
  {Lancien}}\ and\ \bibinfo {author} {\bibfnamefont {D.}~\bibnamefont
  {P\'erez-Garc\'ia}},\ }\bibfield  {title} {\bibinfo {title} {{Correlation
  length in random MPS and PEPS}},\ }\href@noop {} {\bibfield  {journal}
  {\bibinfo  {journal} {Ann. Henri Poincar\'e}\ }\textbf {\bibinfo {volume}
  {23}},\ \bibinfo {pages} {141} (\bibinfo {year} {2022})},\ \Eprint
  {https://arxiv.org/abs/1906.11682} {arXiv:1906.11682} \BibitemShut {NoStop}%
\bibitem [{\citenamefont {Haag}\ \emph {et~al.}(2023)\citenamefont {Haag},
  \citenamefont {Baccari},\ and\ \citenamefont {Styliaris}}]{haag}%
  \BibitemOpen
  \bibfield  {author} {\bibinfo {author} {\bibfnamefont {D.}~\bibnamefont
  {Haag}}, \bibinfo {author} {\bibfnamefont {F.}~\bibnamefont {Baccari}},\ and\
  \bibinfo {author} {\bibfnamefont {G.}~\bibnamefont {Styliaris}},\ }\bibfield
  {title} {\bibinfo {title} {{Typical correlation length of sequentially
  generated tensor network states}},\ }\href@noop {} {\bibfield  {journal}
  {\bibinfo  {journal} {PRX Quantum}\ }\textbf {\bibinfo {volume} {4}},\
  \bibinfo {pages} {030330} (\bibinfo {year} {2023})},\ \Eprint
  {https://arxiv.org/abs/2301.04624} {arXiv:2301.04624} \BibitemShut {NoStop}%
\bibitem [{\citenamefont {Wang}\ \emph {et~al.}(2026)\citenamefont {Wang},
  \citenamefont {Garratt},\ and\ \citenamefont {Altman}}]{wanggarratt}%
  \BibitemOpen
  \bibfield  {author} {\bibinfo {author} {\bibfnamefont {Y.-C.}\ \bibnamefont
  {Wang}}, \bibinfo {author} {\bibfnamefont {S.~J.}\ \bibnamefont {Garratt}},\
  and\ \bibinfo {author} {\bibfnamefont {E.}~\bibnamefont {Altman}},\
  }\href@noop {} {\bibinfo {title} {{Entanglement transitions in
  translation-invariant tensor networks}}} (\bibinfo {year} {2026}),\ \Eprint
  {https://arxiv.org/abs/2605.04026} {arXiv:2605.04026} \BibitemShut {NoStop}%
\end{thebibliography}

\begin{thebibliography}{54}%
\makeatletter
\providecommand \@ifxundefined [1]{%
 \@ifx{#1\undefined}
}%
\providecommand \@ifnum [1]{%
 \ifnum #1\expandafter \@firstoftwo
 \else \expandafter \@secondoftwo
 \fi
}%
\providecommand \@ifx [1]{%
 \ifx #1\expandafter \@firstoftwo
 \else \expandafter \@secondoftwo
 \fi
}%
\providecommand \natexlab [1]{#1}%
\providecommand \enquote  [1]{``#1''}%
\providecommand \bibnamefont  [1]{#1}%
\providecommand \bibfnamefont [1]{#1}%
\providecommand \citenamefont [1]{#1}%
\providecommand \href@noop [0]{\@secondoftwo}%
\providecommand \href [0]{\begingroup \@sanitize@url \@href}%
\providecommand \@href[1]{\@@startlink{#1}\@@href}%
\providecommand \@@href[1]{\endgroup#1\@@endlink}%
\providecommand \@sanitize@url [0]{\catcode `\\12\catcode `\$12\catcode
  `\&12\catcode `\#12\catcode `\^12\catcode `\_12\catcode `\%12\relax}%
\providecommand \@@startlink[1]{}%
\providecommand \@@endlink[0]{}%
\providecommand \url  [0]{\begingroup\@sanitize@url \@url }%
\providecommand \@url [1]{\endgroup\@href {#1}{\urlprefix }}%
\providecommand \urlprefix  [0]{URL }%
\providecommand \Eprint [0]{\href }%
\providecommand \doibase [0]{https://doi.org/}%
\providecommand \selectlanguage [0]{\@gobble}%
\providecommand \bibinfo  [0]{\@secondoftwo}%
\providecommand \bibfield  [0]{\@secondoftwo}%
\providecommand \translation [1]{[#1]}%
\providecommand \BibitemOpen [0]{}%
\providecommand \bibitemStop [0]{}%
\providecommand \bibitemNoStop [0]{.\EOS\space}%
\providecommand \EOS [0]{\spacefactor3000\relax}%
\providecommand \BibitemShut  [1]{\csname bibitem#1\endcsname}%
\let\auto@bib@innerbib\@empty
\bibitem [{\citenamefont {Onsager}(1944)}]{sm:onsager}%
  \BibitemOpen
  \bibfield  {author} {\bibinfo {author} {\bibfnamefont {L.}~\bibnamefont
  {Onsager}},\ }\bibfield  {title} {\bibinfo {title} {{Crystal statistics. I. A
  two-dimensional model with an order-disorder transition}},\ }\href@noop {}
  {\bibfield  {journal} {\bibinfo  {journal} {Phys. Rev.}\ }\textbf {\bibinfo
  {volume} {65}},\ \bibinfo {pages} {117} (\bibinfo {year} {1944})}\BibitemShut
  {NoStop}%
\bibitem [{\citenamefont {Hayden}\ \emph {et~al.}(2016)\citenamefont {Hayden},
  \citenamefont {Nezami}, \citenamefont {Qi}, \citenamefont {Thomas},
  \citenamefont {Walter},\ and\ \citenamefont {Yang}}]{sm:hayden}%
  \BibitemOpen
  \bibfield  {author} {\bibinfo {author} {\bibfnamefont {P.}~\bibnamefont
  {Hayden}}, \bibinfo {author} {\bibfnamefont {S.}~\bibnamefont {Nezami}},
  \bibinfo {author} {\bibfnamefont {X.-L.}\ \bibnamefont {Qi}}, \bibinfo
  {author} {\bibfnamefont {N.}~\bibnamefont {Thomas}}, \bibinfo {author}
  {\bibfnamefont {M.}~\bibnamefont {Walter}},\ and\ \bibinfo {author}
  {\bibfnamefont {Z.}~\bibnamefont {Yang}},\ }\bibfield  {title} {\bibinfo
  {title} {{Holographic duality from random tensor networks}},\ }\href@noop {}
  {\bibfield  {journal} {\bibinfo  {journal} {J. High Energy Phys.}\ }\textbf
  {\bibinfo {volume} {2016}}\bibfield  {number} {\bibinfo  {number} { (11)},\
  \bibinfo {pages} {009}},\ }\Eprint {https://arxiv.org/abs/1601.01694}
  {arXiv:1601.01694} \BibitemShut {NoStop}%
\bibitem [{\citenamefont {Vasseur}\ \emph {et~al.}(2019)\citenamefont
  {Vasseur}, \citenamefont {Potter}, \citenamefont {You},\ and\ \citenamefont
  {Ludwig}}]{sm:vasseur}%
  \BibitemOpen
  \bibfield  {author} {\bibinfo {author} {\bibfnamefont {R.}~\bibnamefont
  {Vasseur}}, \bibinfo {author} {\bibfnamefont {A.~C.}\ \bibnamefont {Potter}},
  \bibinfo {author} {\bibfnamefont {Y.-Z.}\ \bibnamefont {You}},\ and\ \bibinfo
  {author} {\bibfnamefont {A.~W.~W.}\ \bibnamefont {Ludwig}},\ }\bibfield
  {title} {\bibinfo {title} {{Entanglement transitions from holographic random
  tensor networks}},\ }\href@noop {} {\bibfield  {journal} {\bibinfo  {journal}
  {Phys. Rev. B}\ }\textbf {\bibinfo {volume} {100}},\ \bibinfo {pages}
  {134203} (\bibinfo {year} {2019})},\ \Eprint
  {https://arxiv.org/abs/1807.07082} {arXiv:1807.07082} \BibitemShut {NoStop}%
\bibitem [{\citenamefont {Gonz\'alez-Garc\'ia}\ \emph
  {et~al.}(2024)\citenamefont {Gonz\'alez-Garc\'ia}, \citenamefont {Sang},
  \citenamefont {Hsieh}, \citenamefont {Boixo}, \citenamefont {Vidal},
  \citenamefont {Potter},\ and\ \citenamefont {Vasseur}}]{sm:gonzalez}%
  \BibitemOpen
  \bibfield  {author} {\bibinfo {author} {\bibfnamefont {S.}~\bibnamefont
  {Gonz\'alez-Garc\'ia}}, \bibinfo {author} {\bibfnamefont {S.}~\bibnamefont
  {Sang}}, \bibinfo {author} {\bibfnamefont {T.~H.}\ \bibnamefont {Hsieh}},
  \bibinfo {author} {\bibfnamefont {S.}~\bibnamefont {Boixo}}, \bibinfo
  {author} {\bibfnamefont {G.}~\bibnamefont {Vidal}}, \bibinfo {author}
  {\bibfnamefont {A.~C.}\ \bibnamefont {Potter}},\ and\ \bibinfo {author}
  {\bibfnamefont {R.}~\bibnamefont {Vasseur}},\ }\bibfield  {title} {\bibinfo
  {title} {{Random insights into the complexity of two-dimensional tensor
  network calculations}},\ }\href@noop {} {\bibfield  {journal} {\bibinfo
  {journal} {Phys. Rev. B}\ }\textbf {\bibinfo {volume} {109}},\ \bibinfo
  {pages} {235102} (\bibinfo {year} {2024})},\ \Eprint
  {https://arxiv.org/abs/2307.11053} {arXiv:2307.11053} \BibitemShut {NoStop}%
\bibitem [{\citenamefont {Alkabetz}\ and\ \citenamefont
  {Arad}(2021)}]{sm:alkabetz}%
  \BibitemOpen
  \bibfield  {author} {\bibinfo {author} {\bibfnamefont {R.}~\bibnamefont
  {Alkabetz}}\ and\ \bibinfo {author} {\bibfnamefont {I.}~\bibnamefont
  {Arad}},\ }\bibfield  {title} {\bibinfo {title} {{Tensor networks contraction
  and the belief propagation algorithm}},\ }\href@noop {} {\bibfield  {journal}
  {\bibinfo  {journal} {Phys. Rev. Research}\ }\textbf {\bibinfo {volume}
  {3}},\ \bibinfo {pages} {023073} (\bibinfo {year} {2021})},\ \Eprint
  {https://arxiv.org/abs/2008.04433} {arXiv:2008.04433} \BibitemShut {NoStop}%
\bibitem [{\citenamefont {Tindall}\ and\ \citenamefont
  {Fishman}(2023)}]{sm:tindallfishman}%
  \BibitemOpen
  \bibfield  {author} {\bibinfo {author} {\bibfnamefont {J.}~\bibnamefont
  {Tindall}}\ and\ \bibinfo {author} {\bibfnamefont {M.~T.}\ \bibnamefont
  {Fishman}},\ }\bibfield  {title} {\bibinfo {title} {{Gauging tensor networks
  with belief propagation}},\ }\href@noop {} {\bibfield  {journal} {\bibinfo
  {journal} {SciPost Phys.}\ }\textbf {\bibinfo {volume} {15}},\ \bibinfo
  {pages} {222} (\bibinfo {year} {2023})},\ \Eprint
  {https://arxiv.org/abs/2306.17837} {arXiv:2306.17837} \BibitemShut {NoStop}%
\bibitem [{\citenamefont {Janson}(1997)}]{sm:janson}%
  \BibitemOpen
  \bibfield  {author} {\bibinfo {author} {\bibfnamefont {S.}~\bibnamefont
  {Janson}},\ }\href@noop {} {\emph {\bibinfo {title} {{Gaussian Hilbert
  Spaces}}}},\ \bibinfo {series} {Cambridge Tracts in Mathematics}, Vol.\
  \bibinfo {volume} {129}\ (\bibinfo  {publisher} {Cambridge University
  Press},\ \bibinfo {year} {1997})\BibitemShut {NoStop}%
\bibitem [{\citenamefont {Fr\"ohlich}\ and\ \citenamefont
  {Imbrie}(1984)}]{sm:frohlichimbrie}%
  \BibitemOpen
  \bibfield  {author} {\bibinfo {author} {\bibfnamefont {J.}~\bibnamefont
  {Fr\"ohlich}}\ and\ \bibinfo {author} {\bibfnamefont {J.~Z.}\ \bibnamefont
  {Imbrie}},\ }\bibfield  {title} {\bibinfo {title} {{Improved perturbation
  expansion for disordered systems: beating Griffiths singularities}},\
  }\href@noop {} {\bibfield  {journal} {\bibinfo  {journal} {Commun. Math.
  Phys.}\ }\textbf {\bibinfo {volume} {96}},\ \bibinfo {pages} {145} (\bibinfo
  {year} {1984})}\BibitemShut {NoStop}%
\bibitem [{\citenamefont {von Dreifus}\ \emph {et~al.}(1995)\citenamefont {von
  Dreifus}, \citenamefont {Klein},\ and\ \citenamefont {Perez}}]{sm:vdkp}%
  \BibitemOpen
  \bibfield  {author} {\bibinfo {author} {\bibfnamefont {H.}~\bibnamefont {von
  Dreifus}}, \bibinfo {author} {\bibfnamefont {A.}~\bibnamefont {Klein}},\ and\
  \bibinfo {author} {\bibfnamefont {J.~F.}\ \bibnamefont {Perez}},\ }\bibfield
  {title} {\bibinfo {title} {{Taming Griffiths' singularities: infinite
  differentiability of quenched correlation functions}},\ }\href@noop {}
  {\bibfield  {journal} {\bibinfo  {journal} {Commun. Math. Phys.}\ }\textbf
  {\bibinfo {volume} {170}},\ \bibinfo {pages} {21} (\bibinfo {year}
  {1995})}\BibitemShut {NoStop}%
\bibitem [{\citenamefont {Aizenman}\ and\ \citenamefont
  {Molchanov}(1993)}]{sm:aizenmanmolchanov}%
  \BibitemOpen
  \bibfield  {author} {\bibinfo {author} {\bibfnamefont {M.}~\bibnamefont
  {Aizenman}}\ and\ \bibinfo {author} {\bibfnamefont {S.}~\bibnamefont
  {Molchanov}},\ }\bibfield  {title} {\bibinfo {title} {{Localization at large
  disorder and at extreme energies: an elementary derivation}},\ }\href@noop {}
  {\bibfield  {journal} {\bibinfo  {journal} {Commun. Math. Phys.}\ }\textbf
  {\bibinfo {volume} {157}},\ \bibinfo {pages} {245} (\bibinfo {year}
  {1993})}\BibitemShut {NoStop}%
\bibitem [{\citenamefont {Guttmann}\ and\ \citenamefont
  {Jensen}(2009)}]{sm:guttmannjensen2009}%
  \BibitemOpen
  \bibfield  {author} {\bibinfo {author} {\bibfnamefont {A.~J.}\ \bibnamefont
  {Guttmann}}\ and\ \bibinfo {author} {\bibfnamefont {I.}~\bibnamefont
  {Jensen}},\ }\bibfield  {title} {\bibinfo {title} {{Series Analysis}},\ }in\
  \href@noop {} {\emph {\bibinfo {booktitle} {Polygons, Polyominoes and
  Polycubes}}},\ \bibinfo {series} {Lecture Notes in Physics}, Vol.\ \bibinfo
  {volume} {775},\ \bibinfo {editor} {edited by\ \bibinfo {editor}
  {\bibfnamefont {A.~J.}\ \bibnamefont {Guttmann}}}\ (\bibinfo  {publisher}
  {Springer},\ \bibinfo {year} {2009})\ \bibinfo {note} {and online data
  appendix (Table~4)}\BibitemShut {NoStop}%
\bibitem [{\citenamefont {Jensen}(2004)}]{sm:jensen2004}%
  \BibitemOpen
  \bibfield  {author} {\bibinfo {author} {\bibfnamefont {I.}~\bibnamefont
  {Jensen}},\ }\bibfield  {title} {\bibinfo {title} {{Enumeration of
  self-avoiding walks on the square lattice}},\ }\href
  {https://doi.org/10.1088/0305-4470/37/21/002} {\bibfield  {journal} {\bibinfo
   {journal} {J. Phys. A: Math. Gen.}\ }\textbf {\bibinfo {volume} {37}},\
  \bibinfo {pages} {5503} (\bibinfo {year} {2004})},\ \Eprint
  {https://arxiv.org/abs/cond-mat/0404728} {arXiv:cond-mat/0404728}
  \BibitemShut {NoStop}%
\bibitem [{\citenamefont {Barequet}\ and\ \citenamefont
  {Shalah}(2022)}]{sm:barequetshalah}%
  \BibitemOpen
  \bibfield  {author} {\bibinfo {author} {\bibfnamefont {G.}~\bibnamefont
  {Barequet}}\ and\ \bibinfo {author} {\bibfnamefont {M.}~\bibnamefont
  {Shalah}},\ }\bibfield  {title} {\bibinfo {title} {Improved upper bounds on
  the growth constants of polyominoes and polycubes},\ }\href
  {https://doi.org/10.1007/s00453-022-00948-6} {\bibfield  {journal} {\bibinfo
  {journal} {Algorithmica}\ }\textbf {\bibinfo {volume} {84}},\ \bibinfo
  {pages} {3559} (\bibinfo {year} {2022})}\BibitemShut {NoStop}%
\bibitem [{\citenamefont {Midha}\ \emph {et~al.}(2026)\citenamefont {Midha},
  \citenamefont {Zhang}, \citenamefont {Malz}, \citenamefont {Abanin},\ and\
  \citenamefont {Gopalakrishnan}}]{sm:midhabp}%
  \BibitemOpen
  \bibfield  {author} {\bibinfo {author} {\bibfnamefont {S.}~\bibnamefont
  {Midha}}, \bibinfo {author} {\bibfnamefont {Y.~F.}\ \bibnamefont {Zhang}},
  \bibinfo {author} {\bibfnamefont {D.}~\bibnamefont {Malz}}, \bibinfo {author}
  {\bibfnamefont {D.~A.}\ \bibnamefont {Abanin}},\ and\ \bibinfo {author}
  {\bibfnamefont {S.}~\bibnamefont {Gopalakrishnan}},\ }\href@noop {} {\bibinfo
  {title} {{Algorithmic locality of quantum tensor network belief
  propagation}}} (\bibinfo {year} {2026}),\ \bibinfo {note} {accepted in Phys.
  Rev. B},\ \Eprint {https://arxiv.org/abs/2604.21919} {arXiv:2604.21919}
  \BibitemShut {NoStop}%
\bibitem [{\citenamefont {Markov}\ and\ \citenamefont {Shi}(2008)}]{sm:markovshi}%
  \BibitemOpen
  \bibfield  {author} {\bibinfo {author} {\bibfnamefont {I.~L.}\ \bibnamefont
  {Markov}}\ and\ \bibinfo {author} {\bibfnamefont {Y.}~\bibnamefont {Shi}},\
  }\bibfield  {title} {\bibinfo {title} {{Simulating quantum computation by
  contracting tensor networks}},\ }\href@noop {} {\bibfield  {journal}
  {\bibinfo  {journal} {SIAM J. Comput.}\ }\textbf {\bibinfo {volume} {38}},\
  \bibinfo {pages} {963} (\bibinfo {year} {2008})}\BibitemShut {NoStop}%
\bibitem [{\citenamefont {Robertson}\ and\ \citenamefont
  {Seymour}(1995)}]{sm:rs13}%
  \BibitemOpen
  \bibfield  {author} {\bibinfo {author} {\bibfnamefont {N.}~\bibnamefont
  {Robertson}}\ and\ \bibinfo {author} {\bibfnamefont {P.~D.}\ \bibnamefont
  {Seymour}},\ }\bibfield  {title} {\bibinfo {title} {{Graph minors. XIII. The
  disjoint paths problem}},\ }\href@noop {} {\bibfield  {journal} {\bibinfo
  {journal} {J. Combin. Theory Ser. B}\ }\textbf {\bibinfo {volume} {63}},\
  \bibinfo {pages} {65} (\bibinfo {year} {1995})}\BibitemShut {NoStop}%
\bibitem [{\citenamefont {Cygan}\ \emph {et~al.}(2015)\citenamefont {Cygan},
  \citenamefont {Fomin}, \citenamefont {Kowalik}, \citenamefont {Lokshtanov},
  \citenamefont {Marx}, \citenamefont {Pilipczuk}, \citenamefont {Pilipczuk},\
  and\ \citenamefont {Saurabh}}]{sm:cygan}%
  \BibitemOpen
  \bibfield  {author} {\bibinfo {author} {\bibfnamefont {M.}~\bibnamefont
  {Cygan}}, \bibinfo {author} {\bibfnamefont {F.~V.}\ \bibnamefont {Fomin}},
  \bibinfo {author} {\bibfnamefont {{\L}.}~\bibnamefont {Kowalik}}, \bibinfo
  {author} {\bibfnamefont {D.}~\bibnamefont {Lokshtanov}}, \bibinfo {author}
  {\bibfnamefont {D.}~\bibnamefont {Marx}}, \bibinfo {author} {\bibfnamefont
  {M.}~\bibnamefont {Pilipczuk}}, \bibinfo {author} {\bibfnamefont
  {M.}~\bibnamefont {Pilipczuk}},\ and\ \bibinfo {author} {\bibfnamefont
  {S.}~\bibnamefont {Saurabh}},\ }\href@noop {} {\emph {\bibinfo {title}
  {{Parameterized Algorithms}}}}\ (\bibinfo  {publisher} {Springer},\ \bibinfo
  {year} {2015})\ \bibinfo {note} {section~7.6}\BibitemShut {NoStop}%
\bibitem [{\citenamefont {Robertson}\ and\ \citenamefont
  {Seymour}(1984)}]{sm:rs3}%
  \BibitemOpen
  \bibfield  {author} {\bibinfo {author} {\bibfnamefont {N.}~\bibnamefont
  {Robertson}}\ and\ \bibinfo {author} {\bibfnamefont {P.~D.}\ \bibnamefont
  {Seymour}},\ }\bibfield  {title} {\bibinfo {title} {{Graph minors. III.
  Planar tree-width}},\ }\href@noop {} {\bibfield  {journal} {\bibinfo
  {journal} {J. Combin. Theory Ser. B}\ }\textbf {\bibinfo {volume} {36}},\
  \bibinfo {pages} {49} (\bibinfo {year} {1984})}\BibitemShut {NoStop}%
\bibitem [{\citenamefont {Ferris}\ and\ \citenamefont
  {Vidal}(2012)}]{sm:ferrisvidal}%
  \BibitemOpen
  \bibfield  {author} {\bibinfo {author} {\bibfnamefont {A.~J.}\ \bibnamefont
  {Ferris}}\ and\ \bibinfo {author} {\bibfnamefont {G.}~\bibnamefont {Vidal}},\
  }\bibfield  {title} {\bibinfo {title} {{Perfect sampling with unitary tensor
  networks}},\ }\href@noop {} {\bibfield  {journal} {\bibinfo  {journal} {Phys.
  Rev. B}\ }\textbf {\bibinfo {volume} {85}},\ \bibinfo {pages} {165146}
  (\bibinfo {year} {2012})},\ \Eprint {https://arxiv.org/abs/1201.3974}
  {arXiv:1201.3974} \BibitemShut {NoStop}%
\bibitem [{\citenamefont {Hwang}(1976)}]{sm:hwang1976}%
  \BibitemOpen
  \bibfield  {author} {\bibinfo {author} {\bibfnamefont {F.~K.}\ \bibnamefont
  {Hwang}},\ }\bibfield  {title} {\bibinfo {title} {{On Steiner minimal trees
  with rectilinear distance}},\ }\href {https://doi.org/10.1137/0130013}
  {\bibfield  {journal} {\bibinfo  {journal} {SIAM J. Appl. Math.}\ }\textbf
  {\bibinfo {volume} {30}},\ \bibinfo {pages} {104} (\bibinfo {year}
  {1976})}\BibitemShut {NoStop}%
\bibitem [{\citenamefont {Koteck\'y}\ and\ \citenamefont {Preiss}(1986)}]{sm:kp}%
  \BibitemOpen
  \bibfield  {author} {\bibinfo {author} {\bibfnamefont {R.}~\bibnamefont
  {Koteck\'y}}\ and\ \bibinfo {author} {\bibfnamefont {D.}~\bibnamefont
  {Preiss}},\ }\bibfield  {title} {\bibinfo {title} {{Cluster expansion for
  abstract polymer models}},\ }\href@noop {} {\bibfield  {journal} {\bibinfo
  {journal} {Commun. Math. Phys.}\ }\textbf {\bibinfo {volume} {103}},\
  \bibinfo {pages} {491} (\bibinfo {year} {1986})}\BibitemShut {NoStop}%
\bibitem [{\citenamefont {Helmuth}\ \emph {et~al.}(2020)\citenamefont
  {Helmuth}, \citenamefont {Perkins},\ and\ \citenamefont {Regts}}]{sm:hpr}%
  \BibitemOpen
  \bibfield  {author} {\bibinfo {author} {\bibfnamefont {T.}~\bibnamefont
  {Helmuth}}, \bibinfo {author} {\bibfnamefont {W.}~\bibnamefont {Perkins}},\
  and\ \bibinfo {author} {\bibfnamefont {G.}~\bibnamefont {Regts}},\ }\bibfield
   {title} {\bibinfo {title} {{Algorithmic Pirogov--Sinai theory}},\
  }\href@noop {} {\bibfield  {journal} {\bibinfo  {journal} {Probab. Theory
  Relat. Fields}\ }\textbf {\bibinfo {volume} {176}},\ \bibinfo {pages} {851}
  (\bibinfo {year} {2020})},\ \Eprint {https://arxiv.org/abs/1806.11548}
  {arXiv:1806.11548} \BibitemShut {NoStop}%
\bibitem [{\citenamefont {Patel}\ and\ \citenamefont
  {Regts}(2017)}]{sm:patelregts}%
  \BibitemOpen
  \bibfield  {author} {\bibinfo {author} {\bibfnamefont {V.}~\bibnamefont
  {Patel}}\ and\ \bibinfo {author} {\bibfnamefont {G.}~\bibnamefont {Regts}},\
  }\bibfield  {title} {\bibinfo {title} {{Deterministic polynomial-time
  approximation algorithms for partition functions and graph polynomials}},\
  }\href@noop {} {\bibfield  {journal} {\bibinfo  {journal} {SIAM J. Comput.}\
  }\textbf {\bibinfo {volume} {46}},\ \bibinfo {pages} {1893} (\bibinfo {year}
  {2017})},\ \Eprint {https://arxiv.org/abs/1607.01167} {arXiv:1607.01167}
  \BibitemShut {NoStop}%
\bibitem [{\citenamefont {Barvinok}(2016)}]{sm:barvinok}%
  \BibitemOpen
  \bibfield  {author} {\bibinfo {author} {\bibfnamefont {A.}~\bibnamefont
  {Barvinok}},\ }\href@noop {} {\emph {\bibinfo {title} {{Combinatorics and
  Complexity of Partition Functions}}}},\ \bibinfo {series} {Algorithms and
  Combinatorics}, Vol.~\bibinfo {volume} {30}\ (\bibinfo  {publisher}
  {Springer},\ \bibinfo {year} {2016})\BibitemShut {NoStop}%
\bibitem [{\citenamefont {Midha}\ and\ \citenamefont
  {Zhang}(2026)}]{sm:midhazhang}%
  \BibitemOpen
  \bibfield  {author} {\bibinfo {author} {\bibfnamefont {S.}~\bibnamefont
  {Midha}}\ and\ \bibinfo {author} {\bibfnamefont {Y.~F.}\ \bibnamefont
  {Zhang}},\ }\bibfield  {title} {\bibinfo {title} {{Beyond belief propagation:
  cluster-corrected tensor network contraction with exponential convergence}},\
  }\href@noop {} {\bibfield  {journal} {\bibinfo  {journal} {PRX Quantum}\
  }\textbf {\bibinfo {volume} {7}},\ \bibinfo {pages} {033010} (\bibinfo {year}
  {2026})},\ \Eprint {https://arxiv.org/abs/2510.02290} {arXiv:2510.02290}
  \BibitemShut {NoStop}%
\bibitem [{\citenamefont {Bollob\'as}\ and\ \citenamefont
  {Riordan}(2006)}]{sm:harriskesten}%
  \BibitemOpen
  \bibfield  {author} {\bibinfo {author} {\bibfnamefont {B.}~\bibnamefont
  {Bollob\'as}}\ and\ \bibinfo {author} {\bibfnamefont {O.}~\bibnamefont
  {Riordan}},\ }\bibfield  {title} {\bibinfo {title} {{A short proof of the
  Harris--Kesten theorem}},\ }\href@noop {} {\bibfield  {journal} {\bibinfo
  {journal} {Bull. Lond. Math. Soc.}\ }\textbf {\bibinfo {volume} {38}},\
  \bibinfo {pages} {470} (\bibinfo {year} {2006})},\ \Eprint
  {https://arxiv.org/abs/math/0410359} {arXiv:math/0410359} \BibitemShut
  {NoStop}%
\bibitem [{\citenamefont {Duminil-Copin}\ and\ \citenamefont
  {Tassion}(2016)}]{sm:duminiltassion}%
  \BibitemOpen
  \bibfield  {author} {\bibinfo {author} {\bibfnamefont {H.}~\bibnamefont
  {Duminil-Copin}}\ and\ \bibinfo {author} {\bibfnamefont {V.}~\bibnamefont
  {Tassion}},\ }\bibfield  {title} {\bibinfo {title} {{A new proof of the
  sharpness of the phase transition for Bernoulli percolation and the Ising
  model}},\ }\href@noop {} {\bibfield  {journal} {\bibinfo  {journal} {Commun.
  Math. Phys.}\ }\textbf {\bibinfo {volume} {343}},\ \bibinfo {pages} {725}
  (\bibinfo {year} {2016})},\ \Eprint {https://arxiv.org/abs/1502.03050}
  {arXiv:1502.03050} \BibitemShut {NoStop}%
\bibitem [{\citenamefont {Couronn\'e}(2025)}]{sm:couronnesaw}%
  \BibitemOpen
  \bibfield  {author} {\bibinfo {author} {\bibfnamefont {O.}~\bibnamefont
  {Couronn\'e}},\ }\bibfield  {title} {\bibinfo {title} {{New upper bound for
  the connective constant for square-lattice self-avoiding walks}},\
  }\href@noop {} {\bibfield  {journal} {\bibinfo  {journal} {J. Stat. Phys.}\
  }\textbf {\bibinfo {volume} {192}},\ \bibinfo {pages} {153} (\bibinfo {year}
  {2025})},\ \Eprint {https://arxiv.org/abs/2211.16146} {arXiv:2211.16146}
  \BibitemShut {NoStop}%
\bibitem [{\citenamefont {Tomar}(2026)}]{sm:tomarsaw}%
  \BibitemOpen
  \bibfield  {author} {\bibinfo {author} {\bibfnamefont {T.~S.}\ \bibnamefont
  {Tomar}},\ }\href@noop {} {\bibinfo {title} {{An upper bound for the
  connective constant of the square lattice}}},\ \bibinfo {howpublished}
  {\href{https://hexagonmath.org/2611.00474v2}{Hexagon 2611.00474v2}} (\bibinfo
  {year} {2026})\BibitemShut {NoStop}%
\bibitem [{\citenamefont {Regts}(2018)}]{sm:regts}%
  \BibitemOpen
  \bibfield  {author} {\bibinfo {author} {\bibfnamefont {G.}~\bibnamefont
  {Regts}},\ }\bibfield  {title} {\bibinfo {title} {{Zero-free regions of
  partition functions with applications to algorithms and graph limits}},\
  }\href@noop {} {\bibfield  {journal} {\bibinfo  {journal} {Combinatorica}\
  }\textbf {\bibinfo {volume} {38}},\ \bibinfo {pages} {987} (\bibinfo {year}
  {2018})},\ \Eprint {https://arxiv.org/abs/1507.02089} {arXiv:1507.02089}
  \BibitemShut {NoStop}%
\bibitem [{\citenamefont {Lemmens}\ and\ \citenamefont
  {Nussbaum}(2012)}]{sm:lemmensnussbaum}%
  \BibitemOpen
  \bibfield  {author} {\bibinfo {author} {\bibfnamefont {B.}~\bibnamefont
  {Lemmens}}\ and\ \bibinfo {author} {\bibfnamefont {R.}~\bibnamefont
  {Nussbaum}},\ }\href@noop {} {\emph {\bibinfo {title} {{Nonlinear
  Perron--Frobenius Theory}}}},\ \bibinfo {series} {Cambridge Tracts in
  Mathematics}, Vol.\ \bibinfo {volume} {189}\ (\bibinfo  {publisher}
  {Cambridge University Press},\ \bibinfo {year} {2012})\BibitemShut {NoStop}%
\bibitem [{\citenamefont {Movassagh}\ and\ \citenamefont
  {Schenker}(2022)}]{sm:movassagh}%
  \BibitemOpen
  \bibfield  {author} {\bibinfo {author} {\bibfnamefont {R.}~\bibnamefont
  {Movassagh}}\ and\ \bibinfo {author} {\bibfnamefont {J.}~\bibnamefont
  {Schenker}},\ }\bibfield  {title} {\bibinfo {title} {{An ergodic theorem for
  quantum processes with applications to matrix product states}},\ }\href@noop
  {} {\bibfield  {journal} {\bibinfo  {journal} {Commun. Math. Phys.}\ }\textbf
  {\bibinfo {volume} {395}},\ \bibinfo {pages} {1175} (\bibinfo {year}
  {2022})},\ \Eprint {https://arxiv.org/abs/1909.11769} {arXiv:1909.11769}
  \BibitemShut {NoStop}%
\bibitem [{\citenamefont {Chen}\ \emph {et~al.}(2025)\citenamefont {Chen},
  \citenamefont {Jiang}, \citenamefont {Hangleiter},\ and\ \citenamefont
  {Schuch}}]{sm:chen}%
  \BibitemOpen
  \bibfield  {author} {\bibinfo {author} {\bibfnamefont {J.}~\bibnamefont
  {Chen}}, \bibinfo {author} {\bibfnamefont {J.}~\bibnamefont {Jiang}},
  \bibinfo {author} {\bibfnamefont {D.}~\bibnamefont {Hangleiter}},\ and\
  \bibinfo {author} {\bibfnamefont {N.}~\bibnamefont {Schuch}},\ }\bibfield
  {title} {\bibinfo {title} {{Sign problem in tensor network contraction}},\
  }\href@noop {} {\bibfield  {journal} {\bibinfo  {journal} {PRX Quantum}\
  }\textbf {\bibinfo {volume} {6}},\ \bibinfo {pages} {010312} (\bibinfo {year}
  {2025})},\ \Eprint {https://arxiv.org/abs/2404.19023} {arXiv:2404.19023}
  \BibitemShut {NoStop}%
\bibitem [{\citenamefont {Haferkamp}\ \emph {et~al.}(2020)\citenamefont
  {Haferkamp}, \citenamefont {Hangleiter}, \citenamefont {Eisert},\ and\
  \citenamefont {Gluza}}]{sm:haferkamp}%
  \BibitemOpen
  \bibfield  {author} {\bibinfo {author} {\bibfnamefont {J.}~\bibnamefont
  {Haferkamp}}, \bibinfo {author} {\bibfnamefont {D.}~\bibnamefont
  {Hangleiter}}, \bibinfo {author} {\bibfnamefont {J.}~\bibnamefont {Eisert}},\
  and\ \bibinfo {author} {\bibfnamefont {M.}~\bibnamefont {Gluza}},\ }\bibfield
   {title} {\bibinfo {title} {{Contracting projected entangled pair states is
  average-case hard}},\ }\href@noop {} {\bibfield  {journal} {\bibinfo
  {journal} {Phys. Rev. Research}\ }\textbf {\bibinfo {volume} {2}},\ \bibinfo
  {pages} {013010} (\bibinfo {year} {2020})},\ \Eprint
  {https://arxiv.org/abs/1810.00738} {arXiv:1810.00738} \BibitemShut {NoStop}%
\bibitem [{\citenamefont {Brylinski}\ and\ \citenamefont
  {Brylinski}(2001)}]{sm:brylinskiuniversality}%
  \BibitemOpen
  \bibfield  {author} {\bibinfo {author} {\bibfnamefont {J.-L.}\ \bibnamefont
  {Brylinski}}\ and\ \bibinfo {author} {\bibfnamefont {R.}~\bibnamefont
  {Brylinski}},\ }\href@noop {} {\bibinfo {title} {{Universal quantum gates}}}
  (\bibinfo {year} {2001}),\ \Eprint {https://arxiv.org/abs/quant-ph/0108062}
  {arXiv:quant-ph/0108062} \BibitemShut {NoStop}%
\bibitem [{\citenamefont {Fuchs}\ and\ \citenamefont {van~de
  Graaf}(1999)}]{sm:fuchs}%
  \BibitemOpen
  \bibfield  {author} {\bibinfo {author} {\bibfnamefont {C.~A.}\ \bibnamefont
  {Fuchs}}\ and\ \bibinfo {author} {\bibfnamefont {J.}~\bibnamefont {van~de
  Graaf}},\ }\bibfield  {title} {\bibinfo {title} {{Cryptographic
  distinguishability measures for quantum-mechanical states}},\ }\href@noop {}
  {\bibfield  {journal} {\bibinfo  {journal} {IEEE Trans. Inf. Theory}\
  }\textbf {\bibinfo {volume} {45}},\ \bibinfo {pages} {1216} (\bibinfo {year}
  {1999})}\BibitemShut {NoStop}%
\bibitem [{\citenamefont {Friedli}\ and\ \citenamefont
  {Velenik}(2017)}]{sm:friedli}%
  \BibitemOpen
  \bibfield  {author} {\bibinfo {author} {\bibfnamefont {S.}~\bibnamefont
  {Friedli}}\ and\ \bibinfo {author} {\bibfnamefont {Y.}~\bibnamefont
  {Velenik}},\ }\href@noop {} {\emph {\bibinfo {title} {{Statistical Mechanics
  of Lattice Systems: A Concrete Mathematical Introduction}}}}\ (\bibinfo
  {publisher} {Cambridge University Press},\ \bibinfo {year}
  {2017})\BibitemShut {NoStop}%
\bibitem [{\citenamefont {Peierls}(1936)}]{sm:peierls}%
  \BibitemOpen
  \bibfield  {author} {\bibinfo {author} {\bibfnamefont {R.}~\bibnamefont
  {Peierls}},\ }\bibfield  {title} {\bibinfo {title} {{On Ising's model of
  ferromagnetism}},\ }\href@noop {} {\bibfield  {journal} {\bibinfo  {journal}
  {Math. Proc. Cambridge Philos. Soc.}\ }\textbf {\bibinfo {volume} {32}},\
  \bibinfo {pages} {477} (\bibinfo {year} {1936})}\BibitemShut {NoStop}%
\bibitem [{\citenamefont {McGinley}\ \emph {et~al.}(2025)\citenamefont
  {McGinley}, \citenamefont {Ho},\ and\ \citenamefont {Malz}}]{sm:mcginley}%
  \BibitemOpen
  \bibfield  {author} {\bibinfo {author} {\bibfnamefont {M.}~\bibnamefont
  {McGinley}}, \bibinfo {author} {\bibfnamefont {W.~W.}\ \bibnamefont {Ho}},\
  and\ \bibinfo {author} {\bibfnamefont {D.}~\bibnamefont {Malz}},\ }\bibfield
  {title} {\bibinfo {title} {{Measurement-induced entanglement and complexity
  in random constant-depth 2D quantum circuits}},\ }\href@noop {} {\bibfield
  {journal} {\bibinfo  {journal} {Phys. Rev. X}\ }\textbf {\bibinfo {volume}
  {15}},\ \bibinfo {pages} {021059} (\bibinfo {year} {2025})},\ \Eprint
  {https://arxiv.org/abs/2410.23248} {arXiv:2410.23248} \BibitemShut {NoStop}%
\bibitem [{\citenamefont {Schuch}\ \emph {et~al.}(2007)\citenamefont {Schuch},
  \citenamefont {Wolf}, \citenamefont {Verstraete},\ and\ \citenamefont
  {Cirac}}]{sm:schuch}%
  \BibitemOpen
  \bibfield  {author} {\bibinfo {author} {\bibfnamefont {N.}~\bibnamefont
  {Schuch}}, \bibinfo {author} {\bibfnamefont {M.~M.}\ \bibnamefont {Wolf}},
  \bibinfo {author} {\bibfnamefont {F.}~\bibnamefont {Verstraete}},\ and\
  \bibinfo {author} {\bibfnamefont {J.~I.}\ \bibnamefont {Cirac}},\ }\bibfield
  {title} {\bibinfo {title} {{Computational complexity of projected entangled
  pair states}},\ }\href@noop {} {\bibfield  {journal} {\bibinfo  {journal}
  {Phys. Rev. Lett.}\ }\textbf {\bibinfo {volume} {98}},\ \bibinfo {pages}
  {140506} (\bibinfo {year} {2007})},\ \Eprint
  {https://arxiv.org/abs/quant-ph/0611050} {arXiv:quant-ph/0611050}
  \BibitemShut {NoStop}%
\bibitem [{\citenamefont {Levy}\ and\ \citenamefont {Clark}(2021)}]{sm:levyclark}%
  \BibitemOpen
  \bibfield  {author} {\bibinfo {author} {\bibfnamefont {R.}~\bibnamefont
  {Levy}}\ and\ \bibinfo {author} {\bibfnamefont {B.~K.}\ \bibnamefont
  {Clark}},\ }\href@noop {} {\bibinfo {title} {{Entanglement entropy
  transitions with random tensor networks}}} (\bibinfo {year} {2021}),\ \Eprint
  {https://arxiv.org/abs/2108.02225} {arXiv:2108.02225} \BibitemShut {NoStop}%
\bibitem [{\citenamefont {Yang}\ \emph {et~al.}(2022)\citenamefont {Yang},
  \citenamefont {Li}, \citenamefont {Fisher},\ and\ \citenamefont
  {Chen}}]{sm:yangstab}%
  \BibitemOpen
  \bibfield  {author} {\bibinfo {author} {\bibfnamefont {Z.-C.}\ \bibnamefont
  {Yang}}, \bibinfo {author} {\bibfnamefont {Y.}~\bibnamefont {Li}}, \bibinfo
  {author} {\bibfnamefont {M.~P.~A.}\ \bibnamefont {Fisher}},\ and\ \bibinfo
  {author} {\bibfnamefont {X.}~\bibnamefont {Chen}},\ }\bibfield  {title}
  {\bibinfo {title} {{Entanglement phase transitions in random stabilizer
  tensor networks}},\ }\href@noop {} {\bibfield  {journal} {\bibinfo  {journal}
  {Phys. Rev. B}\ }\textbf {\bibinfo {volume} {105}},\ \bibinfo {pages}
  {104306} (\bibinfo {year} {2022})},\ \Eprint
  {https://arxiv.org/abs/2107.12376} {arXiv:2107.12376} \BibitemShut {NoStop}%
\bibitem [{\citenamefont {Verstraete}\ and\ \citenamefont
  {Cirac}(2006)}]{sm:verstraetecirac}%
  \BibitemOpen
  \bibfield  {author} {\bibinfo {author} {\bibfnamefont {F.}~\bibnamefont
  {Verstraete}}\ and\ \bibinfo {author} {\bibfnamefont {J.~I.}\ \bibnamefont
  {Cirac}},\ }\bibfield  {title} {\bibinfo {title} {{Matrix product states
  represent ground states faithfully}},\ }\href@noop {} {\bibfield  {journal}
  {\bibinfo  {journal} {Phys. Rev. B}\ }\textbf {\bibinfo {volume} {73}},\
  \bibinfo {pages} {094423} (\bibinfo {year} {2006})},\ \Eprint
  {https://arxiv.org/abs/cond-mat/0505140} {arXiv:cond-mat/0505140}
  \BibitemShut {NoStop}%
\bibitem [{\citenamefont {Edelman}(1988)}]{sm:edelman}%
  \BibitemOpen
  \bibfield  {author} {\bibinfo {author} {\bibfnamefont {A.}~\bibnamefont
  {Edelman}},\ }\bibfield  {title} {\bibinfo {title} {{Eigenvalues and
  condition numbers of random matrices}},\ }\href
  {https://doi.org/10.1137/0609045} {\bibfield  {journal} {\bibinfo  {journal}
  {SIAM J. Matrix Anal. Appl.}\ }\textbf {\bibinfo {volume} {9}},\ \bibinfo
  {pages} {543} (\bibinfo {year} {1988})}\BibitemShut {NoStop}%
\bibitem [{\citenamefont {Carbery}\ and\ \citenamefont
  {Wright}(2001)}]{sm:carberywright}%
  \BibitemOpen
  \bibfield  {author} {\bibinfo {author} {\bibfnamefont {A.}~\bibnamefont
  {Carbery}}\ and\ \bibinfo {author} {\bibfnamefont {J.}~\bibnamefont
  {Wright}},\ }\bibfield  {title} {\bibinfo {title} {{Distributional and $L^q$
  norm inequalities for polynomials over convex bodies in $\mathbb R^n$}},\
  }\href@noop {} {\bibfield  {journal} {\bibinfo  {journal} {Math. Res. Lett.}\
  }\textbf {\bibinfo {volume} {8}},\ \bibinfo {pages} {233} (\bibinfo {year}
  {2001})}\BibitemShut {NoStop}%
\bibitem [{\citenamefont {{OpenAI}}(2026)}]{sm:openaieuclidean}%
  \BibitemOpen
  \bibfield  {author} {\bibinfo {author} {\bibnamefont {{OpenAI}}},\
  }\href@noop {} {\bibinfo {title} {{Euclidean geometry in the asymptotic
  spectrum of tensors}}},\ \bibinfo {howpublished}
  {\href{https://github.com/openai/math/blob/main/preprints/Euclidean-geometry-in-the-asymptotic-spectrum-of-tensors-November-24-2026/paper.pdf}{OpenAI
  Math Release preprint}} (\bibinfo {year} {2026})\BibitemShut {NoStop}%
\bibitem [{\citenamefont {Laslier}\ and\ \citenamefont
  {Lubetzky}(2026)}]{sm:laslierlubetzky}%
  \BibitemOpen
  \bibfield  {author} {\bibinfo {author} {\bibfnamefont {B.}~\bibnamefont
  {Laslier}}\ and\ \bibinfo {author} {\bibfnamefont {E.}~\bibnamefont
  {Lubetzky}},\ }\href@noop {} {\bibinfo {title} {{Radius decay and boundary
  polymers: cluster expansion for long-range many-body tilts}}} (\bibinfo
  {year} {2026}),\ \Eprint {https://arxiv.org/abs/2611.17193}
  {arXiv:2611.17193} \BibitemShut {NoStop}%
\bibitem [{\citenamefont {Aizenman}\ \emph {et~al.}(2001)\citenamefont
  {Aizenman}, \citenamefont {Schenker}, \citenamefont {Friedrich},\ and\
  \citenamefont {Hundertmark}}]{sm:asfh}%
  \BibitemOpen
  \bibfield  {author} {\bibinfo {author} {\bibfnamefont {M.}~\bibnamefont
  {Aizenman}}, \bibinfo {author} {\bibfnamefont {J.~H.}\ \bibnamefont
  {Schenker}}, \bibinfo {author} {\bibfnamefont {R.~M.}\ \bibnamefont
  {Friedrich}},\ and\ \bibinfo {author} {\bibfnamefont {D.}~\bibnamefont
  {Hundertmark}},\ }\bibfield  {title} {\bibinfo {title} {{Finite-volume
  fractional-moment criteria for Anderson localization}},\ }\href@noop {}
  {\bibfield  {journal} {\bibinfo  {journal} {Commun. Math. Phys.}\ }\textbf
  {\bibinfo {volume} {224}},\ \bibinfo {pages} {219} (\bibinfo {year}
  {2001})},\ \Eprint {https://arxiv.org/abs/math-ph/9910022}
  {arXiv:math-ph/9910022} \BibitemShut {NoStop}%
\bibitem [{\citenamefont {van~den Berg}\ and\ \citenamefont
  {Ermakov}(1996)}]{sm:vdbe}%
  \BibitemOpen
  \bibfield  {author} {\bibinfo {author} {\bibfnamefont {J.}~\bibnamefont
  {van~den Berg}}\ and\ \bibinfo {author} {\bibfnamefont {A.}~\bibnamefont
  {Ermakov}},\ }\bibfield  {title} {\bibinfo {title} {{A new lower bound for
  the critical probability of site percolation on the square lattice}},\
  }\href@noop {} {\bibfield  {journal} {\bibinfo  {journal} {Random Struct.
  Algorithms}\ }\textbf {\bibinfo {volume} {8}},\ \bibinfo {pages} {199}
  (\bibinfo {year} {1996})}\BibitemShut {NoStop}%
\bibitem [{\citenamefont {Menshikov}(1986)}]{sm:menshikov}%
  \BibitemOpen
  \bibfield  {author} {\bibinfo {author} {\bibfnamefont {M.~V.}\ \bibnamefont
  {Menshikov}},\ }\bibfield  {title} {\bibinfo {title} {{Coincidence of
  critical points in percolation problems}},\ }\href@noop {} {\bibfield
  {journal} {\bibinfo  {journal} {Sov. Math. Dokl.}\ }\textbf {\bibinfo
  {volume} {33}},\ \bibinfo {pages} {856} (\bibinfo {year} {1986})}\BibitemShut
  {NoStop}%
\bibitem [{\citenamefont {Aizenman}\ and\ \citenamefont
  {Barsky}(1987)}]{sm:aizenmanbarsky}%
  \BibitemOpen
  \bibfield  {author} {\bibinfo {author} {\bibfnamefont {M.}~\bibnamefont
  {Aizenman}}\ and\ \bibinfo {author} {\bibfnamefont {D.~J.}\ \bibnamefont
  {Barsky}},\ }\bibfield  {title} {\bibinfo {title} {{Sharpness of the phase
  transition in percolation models}},\ }\href@noop {} {\bibfield  {journal}
  {\bibinfo  {journal} {Commun. Math. Phys.}\ }\textbf {\bibinfo {volume}
  {108}},\ \bibinfo {pages} {489} (\bibinfo {year} {1987})}\BibitemShut
  {NoStop}%
\bibitem [{\citenamefont {Akemann}\ \emph {et~al.}(2014)\citenamefont
  {Akemann}, \citenamefont {Burda},\ and\ \citenamefont {Kieburg}}]{sm:abk}%
  \BibitemOpen
  \bibfield  {author} {\bibinfo {author} {\bibfnamefont {G.}~\bibnamefont
  {Akemann}}, \bibinfo {author} {\bibfnamefont {Z.}~\bibnamefont {Burda}},\
  and\ \bibinfo {author} {\bibfnamefont {M.}~\bibnamefont {Kieburg}},\
  }\bibfield  {title} {\bibinfo {title} {{Universal distribution of Lyapunov
  exponents for products of Ginibre matrices}},\ }\href@noop {} {\bibfield
  {journal} {\bibinfo  {journal} {J. Phys. A}\ }\textbf {\bibinfo {volume}
  {47}},\ \bibinfo {pages} {395202} (\bibinfo {year} {2014})},\ \Eprint
  {https://arxiv.org/abs/1406.0803} {arXiv:1406.0803} \BibitemShut {NoStop}%
\bibitem [{\citenamefont {Suchsland}\ \emph {et~al.}(2026)\citenamefont
  {Suchsland}, \citenamefont {Ware}, \citenamefont {Kurilovich}, \citenamefont
  {Smelyanskiy},\ and\ \citenamefont {Kechedzhi}}]{sm:suchslandinterference}%
  \BibitemOpen
  \bibfield  {author} {\bibinfo {author} {\bibfnamefont {P.}~\bibnamefont
  {Suchsland}}, \bibinfo {author} {\bibfnamefont {B.}~\bibnamefont {Ware}},
  \bibinfo {author} {\bibfnamefont {V.~D.}\ \bibnamefont {Kurilovich}},
  \bibinfo {author} {\bibfnamefont {V.}~\bibnamefont {Smelyanskiy}},\ and\
  \bibinfo {author} {\bibfnamefont {K.}~\bibnamefont {Kechedzhi}},\ }\href@noop
  {} {\bibinfo {title} {{Local interference algorithms for observables in large
  random circuits}}} (\bibinfo {year} {2026}),\ \Eprint
  {https://arxiv.org/abs/2611.23207} {arXiv:2611.23207} \BibitemShut {NoStop}%
\bibitem [{\citenamefont {Tindall}\ \emph {et~al.}(2026)\citenamefont
  {Tindall}, \citenamefont {Sommers},\ and\ \citenamefont
  {Kappen}}]{sm:tindallgbp}%
  \BibitemOpen
  \bibfield  {author} {\bibinfo {author} {\bibfnamefont {J.}~\bibnamefont
  {Tindall}}, \bibinfo {author} {\bibfnamefont {G.~M.}\ \bibnamefont
  {Sommers}},\ and\ \bibinfo {author} {\bibfnamefont {H.}~\bibnamefont
  {Kappen}},\ }\href@noop {} {\bibinfo {title} {{Contracting tensor networks
  with generalized belief propagation}}} (\bibinfo {year} {2026}),\ \Eprint
  {https://arxiv.org/abs/2604.24760} {arXiv:2604.24760} \BibitemShut {NoStop}%
\end{thebibliography}
\end{document}